\pdfoutput=1
\documentclass[10pt,twoside,openany]{book}
\def\MTQOcollected{}          
\newif\ifcollected
\ifdefined\MTQOcollected \collectedtrue \else \collectedfalse \fi

\usepackage[T1]{fontenc}
\usepackage[utf8]{inputenc}
\usepackage{lmodern}          
\usepackage[english]{babel}
\usepackage{microtype}

\ifdefined\MTQOafour
  \usepackage[a4paper,twoside,
              textwidth=30pc,textheight=44\baselineskip,
              inner=3.3cm,top=3.6cm,headsep=0.75cm,headheight=14pt,
              footskip=1.3cm,
              marginparwidth=2.4cm,marginparsep=0.5cm]{geometry}
\else
  \usepackage[paperwidth=7in,paperheight=10in,twoside,
              textwidth=30pc,textheight=44\baselineskip,
              inner=2.1cm,top=2.45cm,headsep=0.75cm,headheight=14pt,
              footskip=1.2cm,
              marginparwidth=2.0cm,marginparsep=0.35cm]{geometry}
\fi
\usepackage{mparhack}   
\usepackage{needspace}  
\usepackage{emptypage}        
\usepackage{enumitem}
\setlist{itemsep=2pt,topsep=4pt}
\newlength{\mtqohang}

\usepackage{amsmath,amssymb,amsthm,mathtools}
\usepackage{bm}

\usepackage[dvipsnames]{xcolor}
\usepackage{tikz}
\usetikzlibrary{arrows.meta,calc,decorations.pathreplacing,patterns}
\usepackage{pgfplots}
\pgfplotsset{compat=1.18}
\usepgfplotslibrary{groupplots}
\usepackage{caption}
\usepackage{subcaption}
\usepackage{csquotes}
\usepackage[numbers,sort&compress]{natbib}
\usepackage{titlesec}
\usepackage{titletoc}
\usepackage{fancyhdr}
\usepackage[colorlinks=true,linkcolor=black,citecolor=black,
            urlcolor=black,                  
            hypertexnames=false]{hyperref}   
\usepackage[capitalise,nameinlink]{cleveref}

\newcommand{\mtqolecname}{Lecture}
\newcommand{\mtqotocname}{LECTURE}
\newcommand{\mtqotitlefont}{\fontsize{28}{34}\selectfont\bfseries}

\newcommand{\mtqochaptitle}[1]{%
  \parbox[t]{0.82\linewidth}{\raggedright\mtqotitlefont #1}}
\titleformat{\chapter}[display]
  {\normalfont\raggedright}
  {\titlerule[0.4pt]\vspace{1.8cm}\normalsize\scshape \mtqolecname\ \thechapter}
  {0.9em}
  {\mtqochaptitle}
\titleformat{name=\chapter,numberless}[display]
  {\normalfont\raggedright}
  {\titlerule[0.4pt]\vspace{1.8cm}}
  {0pt}
  {\mtqochaptitle}
\titlespacing*{\chapter}{-\mtqohang}{0pt}{2.0cm}

\titleformat{\section}
  {\normalfont\large\bfseries\raggedright}{\thesection}{0.6em}{\MakeUppercase}
\titleformat{\subsection}
  {\normalfont\normalsize\bfseries\raggedright}{\thesubsection}{0.6em}{}
\titleformat{\paragraph}[runin]
  {\normalfont\normalsize\bfseries}{}{0pt}{}   
\titlespacing*{\section}{-\mtqohang}{4.0ex plus 1ex minus .2ex}{2.2ex plus .2ex}
\titlespacing*{\subsection}{-\mtqohang}{3.0ex plus 1ex minus .2ex}{1.4ex plus .2ex}
\titlespacing*{\paragraph}{0pt}{1.6ex plus .5ex minus .2ex}{0.6em}

\renewcommand{\sectionmark}[1]{\markright{Section \thesection}}
\newcommand{\mtqofootnumber}[1]{%
  \shortstack[#1]{\rule{1.1em}{2.6pt}\\[3pt]\thepage}}
\fancypagestyle{plain}{\fancyhf{}%
  \fancyfoot[RO]{\mtqofootnumber{r}}%
  \fancyfoot[LE]{\mtqofootnumber{l}}%
  }
\makeatletter
\renewcommand{\tableofcontents}{%
  \chapter*{\contentsname}\markboth{\contentsname}{\contentsname}%
  \@starttoc{toc}}
\makeatother

\makeatletter\renewcommand{\@pnumwidth}{2em}\makeatother 
\titlecontents{chapter}[0pt]
  {\addvspace{1.1em}\bfseries}
  {\mtqotocname\ \thecontentslabel.\enspace}
  {}
  {\hfill\contentspage}
\titlecontents{section}[4.8em]
  {\addvspace{0.1em}}
  {\contentslabel{2.8em}}{}
  {\hfill\contentspage}
\titlecontents{subsection}[7.8em]
  {\small}
  {\contentslabel{3.0em}}{}
  {\hfill\contentspage}
\titlecontents{lsection}[2.8em]
  {\small}{\contentslabel{2.8em}}{}{\hfill\contentspage}
\titlecontents{lsubsection}[5.4em]
  {\footnotesize}{\contentslabel{3.0em}}{}{\hfill\contentspage}

\newtheoremstyle{mtqo}
  {1.2ex plus .3ex}{1.2ex plus .3ex}
  {\normalfont}{0pt}
  {\scshape}{.}{0.6em}
  {\thmname{#1}\thmnumber{ #2}\thmnote{ \normalfont(#3)}}
\newtheoremstyle{mtqoremark}
  {1.0ex plus .3ex}{1.0ex plus .3ex}
  {\normalfont}{0pt}
  {\itshape}{.}{0.5em}
  {\thmname{#1}\thmnote{ \normalfont(#3)}}

\newif\ifsolutions    \solutionstrue     
\newif\ifreviewmarks  \reviewmarkstrue   

\newcommand{\origprefix}{}
\newcommand{\origpage}[1]{%
  \ifreviewmarks\leavevmode\marginpar{\raggedright\scriptsize
  \textcolor{gray}{\textsf{\origprefix#1}}}\fi\ignorespaces}

\newcommand{\dd}{\mathrm{d}}                       
\newcommand{\fd}[2]{\frac{\delta #1}{\delta #2}}   
\newcommand{\R}{\mathbb{R}}
\newcommand{\C}{\mathbb{C}}
\newcommand{\vy}{\vec{y}}
\newcommand{\dvy}{\delta\vec{y}}
\newcommand{\at}[1]{\Big|_{#1}}                    

\newcommand{\Id}{\hat{I}}                          
\newcommand{\ah}{\hat{a}}                          
\newcommand{\ad}{\hat{a}^{\dagger}}                
\newcommand{\no}[1]{\mathopen{:}\,#1\,\mathclose{:}}
\newcommand{\tvdots}{\vcenter{\offinterlineskip\hbox{.}\vskip0.42ex
                     \hbox{.}\vskip0.42ex\hbox{.}}}
\newcommand{\ano}[1]{\mathopen{\tvdots}\,#1\,\mathclose{\tvdots}}

\theoremstyle{mtqo}
\newtheorem{definition}{Definition}[chapter]
\newtheorem{example}{Example}[chapter]
\newtheorem{exercise}{Exercise}[chapter]
\newtheorem{theorem}{Theorem}[chapter]
\newtheorem{proposition}{Proposition}[chapter]
\theoremstyle{mtqoremark}
\newtheorem*{remark}{Remark}
\newtheorem*{histnote}{Historical note}

\crefname{chapter}{Lecture}{Lectures}
\Crefname{chapter}{Lecture}{Lectures}
\crefname{equation}{Eq.}{Eqs.}
\Crefname{equation}{Equation}{Equations}
\crefname{exercise}{Exercise}{Exercises}
\crefname{example}{Example}{Examples}
\crefname{definition}{Definition}{Definitions}
\crefname{theorem}{Theorem}{Theorems}
\crefname{proposition}{Proposition}{Propositions}

\newcommand{\mtqoauthor}{Andrea Aiello}
\newcommand{\mtqoinstitution}{Friedrich-Alexander-Universit\"at
  Erlangen-N\"urnberg}
\newcommand{\mtqocourse}{Methods in Theoretical Quantum Optics}

\newcommand{\lecture}[3][]{%
  \renewcommand{\thesection}{\thechapter.\arabic{section}}%
  \setcounter{chapter}{#2}\addtocounter{chapter}{-1}%
  \if\relax\detokenize{#1}\relax
    \chapter{#3}%
  \else
    \begingroup
      \renewcommand{\thechapter}{#1}\renewcommand{\mtqolecname}{Lectures}%
      \addtocontents{toc}{\protect\renewcommand{\protect\mtqotocname}{LECTURES}}%
      \chapter{#3}%
      \addtocontents{toc}{\protect\renewcommand{\protect\mtqotocname}{LECTURE}}%
    \endgroup
  \fi
  \ifcollected\else
    \startcontents[lecture]%
    \vspace*{-0.6cm}%
    \noindent{\small\scshape \mtqoauthor\ --- \mtqocourse\par}%
    \noindent{\small \mtqoinstitution\par}%
    \vspace{0.8cm}%
  \fi}
\newcommand{\appendixchapter}[2]{%
  \renewcommand{\thechapter}{\Alph{chapter}}%
  \renewcommand{\thesection}{\thechapter.\arabic{section}}%
  \renewcommand{\mtqolecname}{Appendix}%
  \crefname{chapter}{Appendix}{Appendices}%
  \Crefname{chapter}{Appendix}{Appendices}%
  \addtocontents{toc}{\protect\renewcommand{\protect\mtqotocname}{APPENDIX}}%
  \setcounter{chapter}{#1}\addtocounter{chapter}{-1}%
  \chapter{#2}%
  \ifcollected\else
    \startcontents[lecture]%
    \vspace*{-0.6cm}%
    \noindent{\small\scshape \mtqoauthor\ --- \mtqocourse\par}%
    \noindent{\small \mtqoinstitution\par}%
    \vspace{0.8cm}%
  \fi}
\newcommand{\lecturetoc}{%
  \ifcollected\else
    \begingroup
    \noindent{\scshape Contents}\par\vspace{0.4ex}
    \printcontents[lecture]{l}{1}{\setcounter{tocdepth}{1}}
    \endgroup
    \vspace{1.0em}%
  \fi}
\newcommand{\lectureappendix}{%
  \setcounter{section}{0}%
  \renewcommand{\thesection}{\thechapter.\Alph{section}}}
\newenvironment{lecturesummary}
  {\begin{quote}\small\noindent\textsc{Summary.}\ }
  {\end{quote}\vspace{0.6em}}

\reviewmarksfalse    

\begin{document}

\frontmatter
\begin{titlepage}
  \raggedright
  \vspace*{3.5cm}
  {\Huge\bfseries \mtqocourse\par}
  \vspace{0.8cm}
  \rule{\textwidth}{0.4pt}\par
  \vspace{0.8cm}
  {\Large\scshape Lecture Notes\par}
  \vfill
  {\Large \mtqoauthor\par}
  \vspace{0.4cm}
  {\large \mtqoinstitution\par}
  \vspace*{2cm}
\end{titlepage}

\cleardoublepage
\tableofcontents

\cleardoublepage
\chapter*{Preface}
\addcontentsline{toc}{chapter}{Preface}
\markboth{Preface}{Preface}

These notes grew out of the course \emph{Methods in Theoretical Quantum
Optics} at the Friedrich-Alexander-Universit\"at Erlangen-N\"urnberg. Their
aim is to give students the mathematical tools that theoretical quantum
optics uses every day, and to show these tools at work on the quantum
theory of light. The emphasis is on methods: how to manipulate operators,
how to change representation, how to turn a formal expression into a
number that can be compared with an experiment.

The lectures follow the order of the course. Lectures~1 and~2 introduce the
quantum harmonic oscillator and the quantization of the electromagnetic
field. Lectures~3 to~11 develop the algebra of operators: functions of
operators, normal ordering, disentanglement formulas, integration within
an ordered product, and the eigenstates of position and quadratures. Lectures~12 and~13 compare quantum observables
with classical random variables, and prepare the phase-space methods of
Lectures~14 to~18: the Wigner function, coherent states and the
Glauber--Sudarshan P~representation. Lecture~19 introduces functionals and
functional derivatives, and the last two lectures treat the beam splitter
and positive operator-valued measures. Three appendices collect background
material on linear spaces, probability and commutator identities.

Each lecture is a chapter of its own. It opens with a short summary and a
list of contents, and closes with exercises and their solutions, which can
be switched off when the lectures are used as problem sheets. Equations are
numbered separately in each lecture. Remarks and historical notes add
context and point to the original literature.
\ifreviewmarks
\else
The text was developed from the handwritten notes of the course; their
calculations have been checked, numerically wherever possible, and
complemented with explanations, figures and exercises.
\fi

The reader is assumed to be familiar with a first course in quantum
mechanics and in classical electrodynamics; Appendices~A and~B summarize
the linear algebra and the probability theory that are needed. Comments
and corrections are welcome.

\vspace{1em}
\noindent Erlangen, November 2026\hfill Andrea Aiello

\mainmatter
%
%
\lecture{1}{Introduction: The Quantum Harmonic Oscillator}
\renewcommand{\origprefix}{I}    

\begin{lecturesummary}
We write the Hamiltonian of the harmonic oscillator in dimensionless form,
by choosing natural units of length, momentum and energy, and introduce the
annihilation and creation operators by analogy with a complex number and its
conjugate. We then define normal and anti-normal ordering of operators, which
will be used throughout the course, review the number states and their wave
functions, and derive the main properties of the Hermite polynomials,
including their generating function and Mehler's formula, which we use to
write the thermal state of the oscillator in the position representation. As
a further application, we express a position eigenstate in terms of the
creation operator acting on the vacuum.
\end{lecturesummary}

\lecturetoc

\begin{quote}
\origpage{1}
\enquote{The career of a young theoretical physicist consists of treating the
harmonic oscillator in ever-increasing levels of abstraction.}
\hfill Sidney Coleman \citep[p.~21]{Coleman2019}
\end{quote}

\section{The harmonic oscillator in dimensionless form}\label{L01:sec:dimless}
\subsection{Hamiltonian and notation}

Let $\hat Q$ and $\hat P$ be the position and momentum operators of a particle
of mass $m$ moving in one dimension. They satisfy the canonical commutation
relation
\begin{equation}\label{L01:eq:QP}
  [\hat Q,\hat P] = i\hbar\,\Id ,
\end{equation}
where $\Id$ is the identity operator. Operators are indicated with a caret
\enquote{$\,\hat{}\,$} on top and, as a rule, with \textsc{capital} letters.
Following a universal convention, the only exceptions are the annihilation
and creation operators $\ah$, $\ad$ and the number operator $\hat n=\ad\ah$,
introduced in \cref{L01:sec:ladder,L01:sec:number}, which are written in lower
case.
The Hamiltonian of a harmonic oscillator of angular
frequency $\omega$ is
\begin{equation}\label{L01:eq:H}
  \hat H = \frac{\hat P^2}{2m} + \frac{m\omega^2}{2}\,\hat Q^2 .
\end{equation}

\subsection{Natural units}\label{L01:sec:units}
The Hamiltonian \eqref{L01:eq:H} contains three dimensional constants, $m$,
$\omega$ and (through the commutator) $\hbar$. It is convenient to measure
energies, momenta and lengths in units built from these constants. Let $E_0$
be a reference energy, with dimensions
\begin{align*}
  [E_0] &= \text{energy} = \text{force}\times\text{distance}
        = \text{mass}\times\text{acceleration}\times\text{distance}\\
        &= M\,\frac{L}{T^2}\,L = \frac{ML^2}{T^2},
\end{align*}
where $M$, $L$ and $T$ denote mass, length and time. Dividing \eqref{L01:eq:H}
by $E_0$ gives
\begin{equation}\label{L01:eq:H-E0}
  \frac{\hat H}{E_0} = \frac{1}{2}\left\{\frac{\hat P^2}{mE_0}
  + \frac{m\omega^2}{E_0}\,\hat Q^2\right\}.
\end{equation}
\origpage{2}
Let further $p_0$ be a reference momentum, $[p_0]=\text{mass}\times
\text{velocity}=ML/T$, and $q_0$ a reference length, $[q_0]=L$. Then
\begin{equation}\label{L01:eq:H-scaled}
  \frac{\hat H}{E_0} = \frac{1}{2}\left\{\frac{p_0^2}{mE_0}
  \left(\frac{\hat P}{p_0}\right)^{2}
  + \frac{m\omega^2q_0^2}{E_0}\left(\frac{\hat Q}{q_0}\right)^{2}\right\}.
\end{equation}
We introduce the dimensionless position and momentum operators
\begin{equation}\label{L01:eq:XY}
  \hat X \equiv \frac{\hat Q}{q_0}, \qquad
  \hat Y \equiv \frac{\hat P}{p_0}, \qquad [\hat X]=[\hat Y]=1 ,
\end{equation}
In quantum optics, where the oscillator is a mode of the electromagnetic
field, $\hat X$ and $\hat Y$ are the two \emph{quadratures} of the field (the
in-phase or amplitude quadrature and the out-of-phase or phase quadrature),
and the same letters are commonly used for them. Be aware, however, that the
normalisation varies from author to author: often one finds
$\ah=(\hat X+i\hat Y)/2$ and $[\hat X,\hat Y]=2i$ instead of our
\eqref{L01:eq:a} and \eqref{L01:eq:aad} below.
The operators \eqref{L01:eq:XY} satisfy
\begin{equation}\label{L01:eq:XY-comm}
  [\hat X,\hat Y] = i\,\frac{\hbar}{q_0p_0}\,\Id .
\end{equation}
We now choose $q_0$, $p_0$ and $E_0$ such that
\begin{subequations}\label{L01:eq:conditions}
\begin{align}
  q_0\,p_0 &= \hbar
    && \Longrightarrow\quad [\hat X,\hat Y] = i\,\Id ,\label{L01:eq:cond-a}\\
  \frac{p_0^2}{mE_0} &= 1 , \label{L01:eq:cond-b}\\
  \frac{m\omega^2q_0^2}{E_0} &= 1 . \label{L01:eq:cond-c}
\end{align}
\end{subequations}
Condition (a) makes the commutator as simple as possible; conditions (b) and
(c) make the kinetic and potential energies enter with the same weight.
\origpage{3}
From (a), $p_0=\hbar/q_0$. Inserting this into (b) gives
$1=\hbar^2/(q_0^2mE_0)$, i.e.\ $E_0=\hbar^2/(mq_0^2)$, while (c) gives
$E_0=m\omega^2q_0^2$. Equating the two expressions for $E_0$,
\begin{equation*}
  \frac{\hbar^2}{mq_0^2} = m\omega^2q_0^2
  \quad\Longleftrightarrow\quad
  \left(\frac{\hbar}{m\omega}\right)^{2} = q_0^4
  \quad\Longrightarrow\quad
  q_0 = \sqrt{\frac{\hbar}{m\omega}} ,
\end{equation*}
and then $p_0=\hbar/q_0=\sqrt{m\omega\hbar}$ and
$E_0=m\omega^2q_0^2=m\omega^2\,\hbar/(m\omega)=\hbar\omega$. So:
\begin{equation}\label{L01:eq:scales}
  q_0 = \sqrt{\frac{\hbar}{m\omega}}, \qquad
  p_0 = \sqrt{m\omega\hbar}, \qquad
  E_0 = \hbar\omega .
\end{equation}

\begin{remark}
The result \eqref{L01:eq:scales} could have been anticipated, up to numerical
factors, by dimensional analysis. From $m$ $[M]$, $\omega$ $[T^{-1}]$ and
$\hbar$ $[ML^2T^{-1}]$ no dimensionless combination $m^\alpha\omega^\beta
\hbar^\gamma$ can be formed (the exponents of $M$, $L$, $T$ give
$\alpha+\gamma=0$, $2\gamma=0$, $\beta+\gamma=0$, hence
$\alpha=\beta=\gamma=0$). Therefore there is only one length, one momentum
and one energy that can be built from the parameters of the problem, and the
three conditions \eqref{L01:eq:conditions} merely fix the numerical
prefactors, all equal to one. (The same dimensionless operators are used,
for example, in \citep[Ch.~V]{CohenTannoudji1977}.) The length $q_0$ is the width of the
ground-state wave function, see \eqref{L01:eq:psin}.
\end{remark}

\origpage{4}
We then define the dimensionless energy operator
\begin{equation}\label{L01:eq:E}
  \hat E \equiv \frac{\hat H}{\hbar\omega}
  = \frac{1}{2}\bigl(\hat X^2 + \hat Y^2\bigr),
  \qquad [\hat X,\hat Y] = i\,\Id .
\end{equation}
In these units the oscillator has no parameters left: all oscillators look
the same.

\section{Annihilation and creation operators}\label{L01:sec:ladder}
\subsection{The analogy with complex numbers}
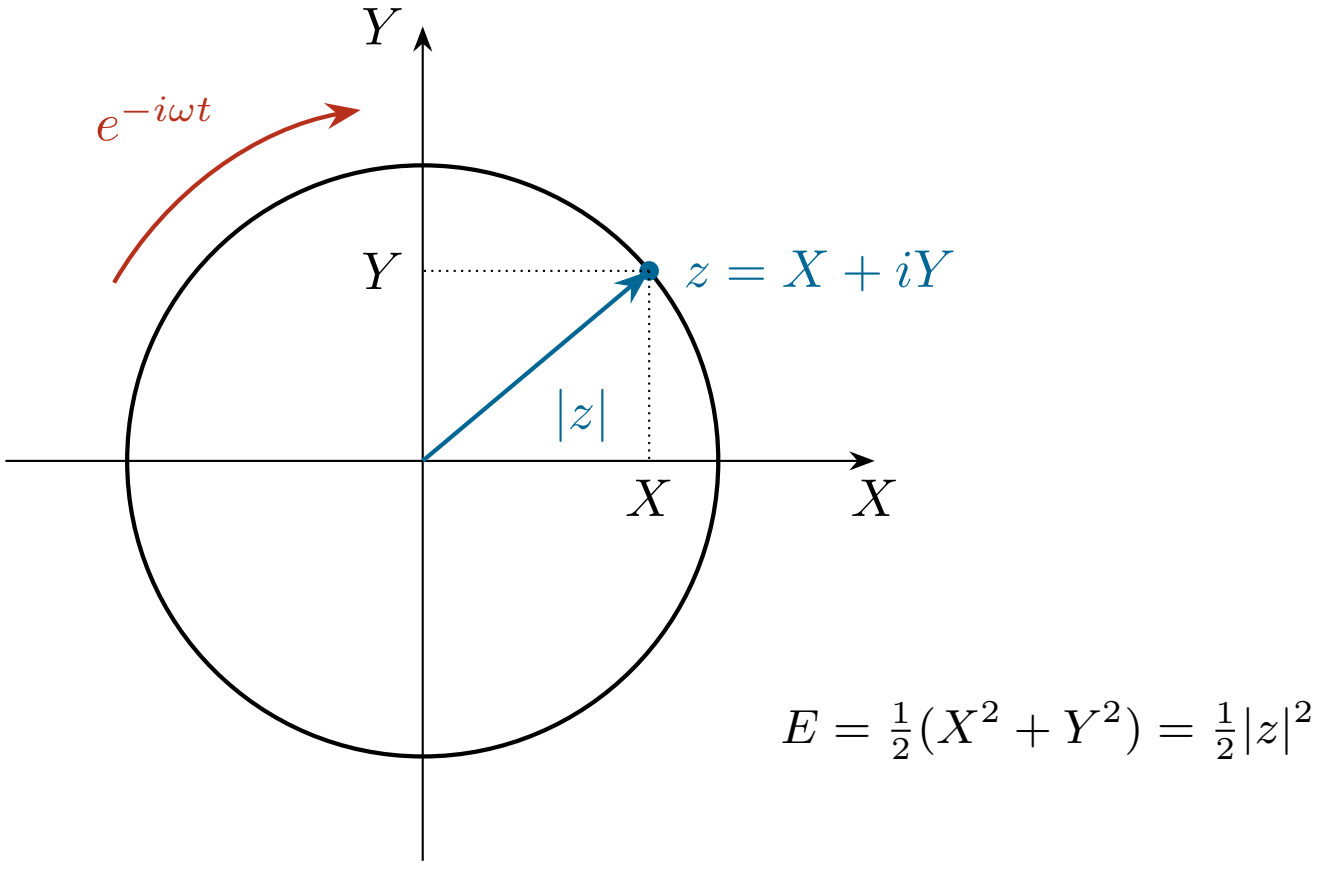
\begin{figure}[t]
\centering
\begin{tikzpicture}[>=Stealth,scale=1.15,dot/.style={circle,fill,inner sep=1.3pt}]
  \draw[->] (-2.4,0) -- (2.6,0) node[below] {$X$};
  \draw[->] (0,-2.3) -- (0,2.5) node[left] {$Y$};
  \draw[thick] (0,0) circle (1.7);
  \coordinate (z) at (40:1.7);
  \draw[MidnightBlue,thick,->] (0,0) -- (z);
  \node[dot,MidnightBlue] at (z) {};
  \node[MidnightBlue,right=3pt] at (z) {$z=X+iY$};
  \draw[densely dotted] (z) -- (z|-0,0) node[below] {$X$};
  \draw[densely dotted] (z) -- (0,0|-z) node[left] {$Y$};
  \node[MidnightBlue] at (16:0.95) {$|z|$};
  \draw[->,thick,BrickRed] (150:2.05) arc (150:100:2.05);
  \node[BrickRed] at (128:2.5) {$e^{-i\omega t}$};
  \node[align=left,anchor=west,font=\small] at (1.95,-1.55)
       {$E=\tfrac12(X^2+Y^2)=\tfrac12|z|^2$};
\end{tikzpicture}
\caption{Classical phase plane of the oscillator in the units
\eqref{L01:eq:scales}. The state is represented by the complex number
$z=X+iY$, which rotates clockwise, $z(t)=z(0)e^{-i\omega t}$, on a circle
whose radius is fixed by the energy. The annihilation operator $\ah$ is the
quantum version of $z/\sqrt2$.}
\label{L01:fig:phase}
\end{figure}

Given two real numbers $x$ and $y$, we can build the complex number $z$ and
its complex conjugate $z^*$,
\begin{equation}\label{L01:eq:z}
  z = x+iy , \qquad z^* = x-iy ,
\end{equation}
and $x^2+y^2=z^*z$.
This construction is not just a formal trick: it is the natural way of
describing the \emph{classical} oscillator. In the units
\eqref{L01:eq:scales}, Hamilton's equations $\dot Q=P/m$, $\dot P=-m\omega^2Q$
become
\begin{equation}\label{L01:eq:classical-XY}
  \dot X = \omega\,Y , \qquad \dot Y = -\omega\,X ,
\end{equation}
because $p_0/(mq_0)=\omega$ and $m\omega^2q_0/p_0=\omega$. The two real
equations \eqref{L01:eq:classical-XY} are equivalent to the single complex
equation
\begin{equation}\label{L01:eq:classical-z}
  \dot z = -i\omega\,z \quad\Longrightarrow\quad z(t) = z(0)\,e^{-i\omega t},
  \qquad z = X+iY ,
\end{equation}
and the energy is $E=\frac12(X^2+Y^2)=\frac12|z|^2$. The state of the
oscillator is therefore a point that rotates clockwise, with angular velocity
$\omega$, on a circle of the phase plane whose radius is fixed by the energy
(\cref{L01:fig:phase}): the complex amplitude $z$ contains the whole classical
motion. By analogy, we write in the quantum case
\begin{equation}\label{L01:eq:a}
  \ah = \frac{1}{\sqrt2}\bigl(\hat X+i\hat Y\bigr), \qquad
  \ad = \frac{1}{\sqrt2}\bigl(\hat X-i\hat Y\bigr),
\end{equation}
where the factor $1/\sqrt2$ is chosen to make the commutator below equal to
one. Since $\hat X$ and $\hat Y$ are Hermitian, $\ad$ is indeed the Hermitian
conjugate of $\ah$. Their commutator is
\begin{align}
  [\ah,\ad] &= \frac12\bigl[\hat X+i\hat Y,\ \hat X-i\hat Y\bigr]
   = \frac12\Bigl(\underbrace{[\hat X,\hat X]}_{=0}
     - i[\hat X,\hat Y] + i[\hat Y,\hat X]
     + \underbrace{[\hat Y,\hat Y]}_{=0}\Bigr) \notag\\
  &= -\frac{i}{2}[\hat X,\hat Y] + \frac{i}{2}[\hat Y,\hat X]
   = -i\,[\hat X,\hat Y] = -i\cdot i\,\Id = \Id . \label{L01:eq:aad}
\end{align}
The analogy also extends to the dynamics: with
$\hat H=\hbar\omega(\ad\ah+\frac12)$ (see \cref{L01:sec:ordering}) and
$[\ad\ah,\ah]=-\ah$, the Heisenberg equation
$\dd\ah/\dd t=(i/\hbar)[\hat H,\ah]=-i\omega\,\ah$ gives
$\ah(t)=\ah\,e^{-i\omega t}$, exactly as in \eqref{L01:eq:classical-z}. The
operator $\ah$ is the quantum counterpart of the classical complex amplitude
$z/\sqrt2$.

\subsection{Matrix form}
\origpage{5}
We can rewrite \eqref{L01:eq:a} in matrix form,
\begin{equation}\label{L01:eq:U}
  \begin{pmatrix}\ah\\ \ad\end{pmatrix}
  = \underbrace{\frac{1}{\sqrt2}\begin{pmatrix}1 & i\\ 1 & -i\end{pmatrix}}_{\equiv\,U}
    \begin{pmatrix}\hat X\\ \hat Y\end{pmatrix},
  \qquad
  U^\dagger = \frac{1}{\sqrt2}\begin{pmatrix}1 & 1\\ -i & i\end{pmatrix}.
\end{equation}
The matrix $U$ is unitary (\cref{L01:ex:unitary}), so the relation can be
inverted by multiplying with $U^\dagger$:
\begin{equation}\label{L01:eq:inverse}
  \begin{pmatrix}\hat X\\ \hat Y\end{pmatrix}
  = \frac{1}{\sqrt2}\begin{pmatrix}1 & 1\\ -i & i\end{pmatrix}
    \begin{pmatrix}\ah\\ \ad\end{pmatrix}
  = \frac{1}{\sqrt2}\begin{pmatrix}\ah+\ad\\[0.2em]
    \dfrac{\ah-\ad}{i}\end{pmatrix}.
\end{equation}

\subsection{The Hamiltonian in terms of \texorpdfstring{$\ah$}{a} and
\texorpdfstring{$\ad$}{a+}}
Inserting \eqref{L01:eq:inverse} into $\hat E=\frac12(\hat X^2+\hat Y^2)$,
and keeping the order of the operators, which do not commute, we find
\begin{align*}
  \frac12\hat X^2 &= \frac12\,\frac{\ah+\ad}{\sqrt2}\,\frac{\ah+\ad}{\sqrt2}
   = \frac14\bigl(\ah^2+\ah\ad+\ad\ah+\hat a^{\dagger 2}\bigr),\\
  \frac12\hat Y^2 &= \frac12\,\frac{\ah-\ad}{\sqrt2\,i}\,\frac{\ah-\ad}{\sqrt2\,i}
   = \frac14\bigl(-\ah^2+\ah\ad+\ad\ah-\hat a^{\dagger 2}\bigr).
\end{align*}
\origpage{6}
The terms $\ah^2$ and $\hat a^{\dagger2}$ cancel in the sum, and
\begin{equation}\label{L01:eq:E-sym}
  \hat E = \frac12\bigl(\ah\ad+\ad\ah\bigr).
\end{equation}

\section{Normal and anti-normal ordering}\label{L01:sec:ordering}
\subsection{Normally and anti-normally ordered forms}
$\hat E$ is a function of $\ah$ and $\ad$, $\hat E=f(\ah,\ad)$. From
$[\ah,\ad]=1$ (we write indifferently $\Id$ or $1$) we have
\begin{equation}\label{L01:eq:swap}
  \ah\ad-\ad\ah = 1 \quad\Longrightarrow\quad
  \begin{cases}
    \ah\ad = 1+\ad\ah ,\\
    \ad\ah = \ah\ad-1 .
  \end{cases}
\end{equation}
So, using the first or the second relation,
\begin{equation*}
  \hat E = \frac12\bigl(\ah\ad+\ad\ah\bigr) =
  \begin{cases}
    \frac12\bigl(1+\ad\ah+\ad\ah\bigr),\\[0.2em]
    \frac12\bigl(\ah\ad+\ah\ad-1\bigr),
  \end{cases}
\end{equation*}
that is,
\begin{equation}\label{L01:eq:E-NA}
  \hat E = f(\ah,\ad) =
  \begin{cases}
    \ad\ah+\frac12 \equiv f^{(N)}(\ah,\ad),\\[0.2em]
    \ah\ad-\frac12 \equiv f^{(A)}(\ah,\ad).
  \end{cases}
\end{equation}
It is then clear that
\begin{equation}\label{L01:eq:same-op}
  f(\ah,\ad) = f^{(N)}(\ah,\ad) = f^{(A)}(\ah,\ad)
\end{equation}
\noindent since, by construction, the three expressions are different ways
of writing the \emph{same} operator.

\origpage{7}
$f^{(N)}(\ah,\ad)$ is said to be in \textbf{normal order}: all creation
operators stand to the left of all annihilation operators.
$f^{(A)}(\ah,\ad)$ is said to be in \textbf{anti-normal order}: all
annihilation operators stand to the left of all creation operators. We can
pass from one form to the other using the commutator $[\ah,\ad]=1$.

Since $\hat E=\hat n+\frac12$, with $\hat n=\ad\ah$ the number operator of
\cref{L01:sec:number}, the normally ordered form immediately gives the
spectrum of the oscillator, $\hat H=\hbar\omega(\hat n+\frac12)$ with
eigenvalues $\hbar\omega(n+\frac12)$, $n=0,1,2,\dots$; the constant
$\hbar\omega/2$ is the zero-point energy.

\subsection{Normal-order and anti-normal-order symbols}
Suppose that the operator $f$ is given as a sum of products of $\ah$ and
$\ad$, in an arbitrary order. Each product is a sequence of alternating
blocks of $\ah$'s and $\ad$'s, so that
\begin{equation}\label{L01:eq:f-expansion}
  f(\ah,\ad) = \sum_{K=1}^{\infty}\,\sum_{n_1,\dots,n_{2K}}
  f_{n_1n_2\cdots n_{2K}}\,
  \ah^{n_1}(\ad)^{n_2}\ah^{n_3}(\ad)^{n_4}\cdots\ah^{n_{2K-1}}(\ad)^{n_{2K}} ,
\end{equation}
where the first and the last exponent take the values $n_1,n_{2K}=0,1,2,
\dots$, and the inner ones the values $n_2,\dots,n_{2K-1}=1,2,\dots$. The
indices of each coefficient list the lengths of the blocks in the order in
which they appear, starting with a (possibly empty) block of $\ah$'s and
ending with a (possibly empty) block of $\ad$'s. Since the inner blocks are
not empty, every product has exactly one label. For example,
\begin{gather*}
  \Id\to f_{00} , \qquad \ah\to f_{10} , \qquad \ad\to f_{01} , \qquad
  \ah\ad\to f_{11} ,\\
  \ad\ah=\ah^0(\ad)^1\ah^1(\ad)^0\to f_{0110} , \qquad
  \ah^2\ad\ah=\ah^2(\ad)^1\ah^1(\ad)^0\to f_{2110} .
\end{gather*}
The terms with $K=1$, $f_{mn}\,\ah^m(\ad)^n$, are those already in
anti-normal order.

The \textbf{normal-order symbol} $\no{\ \cdot\ }$ moves all annihilation
operators to the right, \emph{as if they commuted} with the creation
operators. On each product,
\begin{equation}\label{L01:eq:no}
  \no{\ah^{n_1}(\ad)^{n_2}\cdots\ah^{n_{2K-1}}(\ad)^{n_{2K}}}
  = (\ad)^{n_2+n_4+\cdots+n_{2K}}\,\ah^{n_1+n_3+\cdots+n_{2K-1}} ,
\end{equation}
and on a sum of products it acts term by term: it is linear. Collecting
the terms with the same number $m$ of $\ah$'s and the same number $n$ of
$\ad$'s, we get
\begin{equation}\label{L01:eq:no-f}
\begin{gathered}
  \no{f(\ah,\ad)} = \sum_{m,n=0}^{\infty}\tilde f_{mn}\,(\ad)^n\ah^m ,\\
  \tilde f_{mn} = \sum_{K=1}^{\infty}\ \sum_{\substack{n_1+n_3+\cdots+n_{2K-1}=m\\
  n_2+n_4+\cdots+n_{2K}=n}} f_{n_1n_2\cdots n_{2K}} .
\end{gathered}
\end{equation}
For instance, $\tilde f_{00}=f_{00}$, $\tilde f_{10}=f_{10}$, $\tilde f_{01}=
f_{01}$ and $\tilde f_{11}=f_{11}+f_{0110}$: both $\ah\ad$ and $\ad\ah$ become
$\ad\ah$. In other words,
\begin{equation}\label{L01:eq:no-comm}
  \no{[\ah,\ad]} = 0 .
\end{equation}
\origpage{8}
Similarly, the \textbf{anti-normal-order symbol} $\ano{\ \cdot\ }$ moves all
creation operators to the right:
\begin{equation}\label{L01:eq:ano}
\begin{gathered}
  \ano{\ah^{n_1}(\ad)^{n_2}\cdots\ah^{n_{2K-1}}(\ad)^{n_{2K}}}
  = \ah^{n_1+n_3+\cdots+n_{2K-1}}\,(\ad)^{n_2+n_4+\cdots+n_{2K}} ,\\
  \ano{f(\ah,\ad)} = \sum_{m,n=0}^{\infty}\tilde f_{mn}\,\ah^m(\ad)^n ,
\end{gathered}
\end{equation}
with the \emph{same} coefficients $\tilde f_{mn}$: the two symbols differ only
in the order of the factors in each term. Again, $\ano{[\ah,\ad]}=0$. It is
important to note that
\begin{equation}\label{L01:eq:no-idempotent}
  \no{f^{(N)}(\ah,\ad)} = f^{(N)}(\ah,\ad), \qquad
  \ano{f^{(A)}(\ah,\ad)} = f^{(A)}(\ah,\ad),
\end{equation}
but, in general,
\begin{equation}\label{L01:eq:no-neq}
  \no{f(\ah,\ad)} \neq f^{(N)}(\ah,\ad), \qquad
  \ano{f(\ah,\ad)} \neq f^{(A)}(\ah,\ad).
\end{equation}
The normally ordered \emph{form} $f^{(N)}$ is obtained by reordering with the
commutator and is equal to $f$; the normal-order \emph{symbol}
$\no{f}$ reorders without using the commutator and gives, in general, a
different operator.

\begin{remark}
The ordering symbols act on \emph{expressions}, not on operators. For
instance, $\ah\ad$ and $\ad\ah+1$ are the same operator, but
$\no{\ah\ad}=\ad\ah$ while $\no{\ad\ah+1}=\ad\ah+1$. This is why
\eqref{L01:eq:no-comm} does not contradict $[\ah,\ad]=1$. Normal ordering, and the
algebra of ordered operators in general \citep{Louisell1973}, is central in
quantum optics: photodetectors respond to normally ordered
products of field operators \citep{Glauber1963,MandelWolf1995}, and the
vacuum expectation value of a normally ordered operator is simply its
constant term, $\langle0|\no{f}|0\rangle=f_{00}$. Normal, symmetric and
anti-normal orderings will reappear later in the course in connection with
the quasi-probability distributions $P$, $W$ and $Q$
\citep{BarnettRadmore1997}.
\end{remark}

\subsection{Examples}
\begin{example}\label{L01:ex:normal}
Let $f(\ah,\ad)=(\ad\ah)^2=\ad\ah\ad\ah$. Using \eqref{L01:eq:swap},
\begin{align*}
  f(\ah,\ad) &= \ad\bigl(\ah\ad+\ad\ah-\ad\ah\bigr)\ah
   = \ad\bigl(\ad\ah+\underbrace{[\ah,\ad]}_{=1}\bigr)\ah\\
  &= (\ad)^2\ah^2 + \ad\ah
   \;\neq\; \no{\ad\ah\ad\ah} = (\ad)^2\ah^2 ,
\end{align*}
so that
\begin{equation}\label{L01:eq:fN-example}
  f^{(N)}(\ah,\ad) = (\ad)^2\ah^2 + \ad\ah .
\end{equation}
\end{example}

\begin{example}\label{L01:ex:antinormal}
\origpage{9}
Similarly, using the second relation in \eqref{L01:eq:swap},
\begin{align*}
  f(\ah,\ad) &= \ad\ah\ad\ah = (\ah\ad-1)(\ah\ad-1)
   = \ah\ad\ah\ad - 2\ah\ad + 1\\
  &= \ah\bigl(\ah\ad-1\bigr)\ad - 2\ah\ad + 1
   = \ah^2(\ad)^2 - \ah\ad - 2\ah\ad + 1\\
  &= \ah^2(\ad)^2 - 3\ah\ad + 1 ,
\end{align*}
so that
\begin{equation}\label{L01:eq:fA-example}
  f^{(A)}(\ah,\ad) = \ah^2(\ad)^2 - 3\ah\ad + 1
  \;\neq\; \ano{\ad\ah\ad\ah} = \ah^2(\ad)^2 .
\end{equation}
\end{example}

\section{Number states}\label{L01:sec:number}
\origpage{10}
\paragraph{Useful commutation relations.}
For $n=1,2,3,\dots$ (\cref{L01:ex:commutators}),
\begin{equation}\label{L01:eq:comm-n}
  [\ah,(\ad)^n] = n\,(\ad)^{n-1}, \qquad
  [\ah^n,\ad] = n\,\ah^{n-1} .
\end{equation}

\paragraph{Number states.}
The number operator is $\hat n\equiv\ad\ah$, and the number states are
\begin{equation}\label{L01:eq:number-states}
  |n\rangle = \frac{(\ad)^n}{\sqrt{n!}}\,|0\rangle, \qquad n=0,1,2,\dots,
\end{equation}
where the vacuum $|0\rangle$ is defined by $\ah|0\rangle=0$. By
construction,
\begin{equation}\label{L01:eq:number-action}
  \hat n|n\rangle = n|n\rangle, \qquad
  \ah|n\rangle = \sqrt{n}\,|n-1\rangle, \qquad
  \ad|n\rangle = \sqrt{n+1}\,|n+1\rangle, \qquad
  \ah|0\rangle = 0 .
\end{equation}
(The first relation follows from \eqref{L01:eq:comm-n}:
$\hat n(\ad)^n|0\rangle=\ad[\ah,(\ad)^n]|0\rangle=n(\ad)^n|0\rangle$.)

\paragraph{Orthogonality and completeness.}
\begin{equation}\label{L01:eq:ortho-complete}
  \langle n|m\rangle = \delta_{nm}, \qquad
  \sum_{n=0}^{\infty}|n\rangle\langle n| = \Id .
\end{equation}

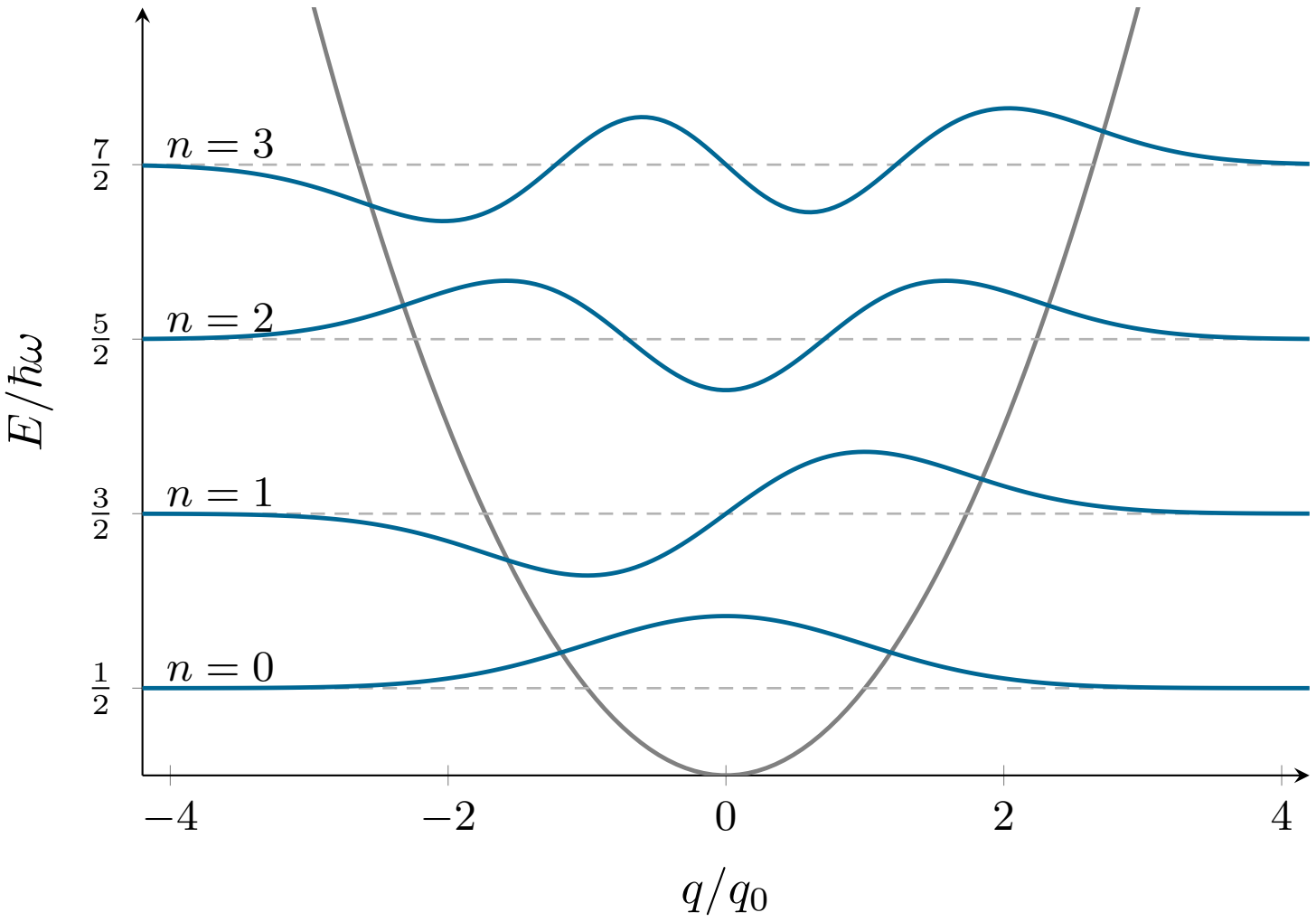
\begin{figure}[t]
\centering
\begin{tikzpicture}
\begin{axis}[
    width=0.8\textwidth, height=7.2cm,
    axis lines=left, xmin=-4.2, xmax=4.2, ymin=0, ymax=4.4,
    xlabel={$q/q_0$}, ylabel={$E/\hbar\omega$},
    xtick={-4,-2,0,2,4}, ytick={0.5,1.5,2.5,3.5},
    yticklabels={$\tfrac12$,$\tfrac32$,$\tfrac52$,$\tfrac72$},
    tick label style={font=\small},
    every axis plot/.append style={line width=0.9pt},
    clip=true]
  \addplot[gray,domain=-3.2:3.2,samples=100] {x^2/2};
  \foreach \n/\E in {0/0.5,1/1.5,2/2.5,3/3.5}{
    \addplot[gray!60,densely dashed,line width=0.5pt,domain=-4.2:4.2]{\E};
  }
  \addplot[MidnightBlue,domain=-4.2:4.2,samples=200]
     {0.5 + 0.55*exp(-x^2/2)/pi^0.25};
  \addplot[MidnightBlue,domain=-4.2:4.2,samples=200]
     {1.5 + 0.55*exp(-x^2/2)*2*x/(pi^0.25*sqrt(2))};
  \addplot[MidnightBlue,domain=-4.2:4.2,samples=200]
     {2.5 + 0.55*exp(-x^2/2)*(4*x^2-2)/(pi^0.25*sqrt(8))};
  \addplot[MidnightBlue,domain=-4.2:4.2,samples=200]
     {3.5 + 0.55*exp(-x^2/2)*(8*x^3-12*x)/(pi^0.25*sqrt(48))};
  \node[anchor=west,font=\small] at (axis cs:-4.15,0.62) {$n=0$};
  \node[anchor=west,font=\small] at (axis cs:-4.15,1.62) {$n=1$};
  \node[anchor=west,font=\small] at (axis cs:-4.15,2.62) {$n=2$};
  \node[anchor=west,font=\small] at (axis cs:-4.15,3.62) {$n=3$};
\end{axis}
\end{tikzpicture}
\caption{The wave functions $\psi_n(q)$ of \cref{L01:eq:psin} for
$n=0,\dots,3$ (in units $q_0^{-1/2}$, arbitrary scale), each drawn at the
height of its energy $\hbar\omega(n+\frac12)$, together with the potential
$\frac12m\omega^2q^2$ (grey parabola). The wave function $\psi_n$ has $n$
nodes and the parity $(-1)^n$.}
\label{L01:fig:psin}
\end{figure}

\paragraph{Coordinate representation.}
\origpage{11}
The wave functions of the number states are
\begin{equation}\label{L01:eq:psin-def}
  \psi_n(q) \equiv \langle q|n\rangle ,
\end{equation}
where $|q\rangle$ is an eigenstate of the position operator,
$\hat Q|q\rangle=q|q\rangle$, with $\int_{\R}|q\rangle\langle q|\,\dd q=\Id$.
Then
\begin{equation}\label{L01:eq:psin}
  \psi_n(q) = \frac{1}{\sqrt{2^n\,n!}}\,\frac{1}{(\pi q_0^2)^{1/4}}\,
  \exp\!\left(-\frac12\,\frac{q^2}{q_0^2}\right) H_n\!\left(\frac{q}{q_0}\right),
  \qquad n=0,1,2,\dots,
\end{equation}
with $q_0=\sqrt{\hbar/(m\omega)}$, and where $H_n(x)$ are the Hermite
polynomials, discussed in
\cref{L01:sec:hermite}. The first four wave functions are shown in
\cref{L01:fig:psin}. Using $\langle n|m\rangle=\delta_{nm}$ and
$\int_{\R}|q\rangle\langle q|\,\dd q=\Id$ one can show that
$\int_{\R}\psi_n^*(q)\,\psi_m(q)\,\dd q=\delta_{nm}$
(\cref{L01:ex:psi-ortho}).

\section{Hermite polynomials}\label{L01:sec:hermite}
\subsection{Some useful properties}
\origpage{12}
The following properties of the Hermite polynomials will be used often
\citep{DLMF}:
\begin{itemize}
  \item The values $H_n(0)\equiv H_n$ are called \emph{Hermite numbers}:
  \begin{equation}\label{L01:eq:Hn0}
    H_n = \begin{cases}
      0 & \text{for odd } n,\\[0.2em]
      \dfrac{(-1)^{n/2}\,n!}{(n/2)!} & \text{for even } n,
    \end{cases}
  \end{equation}
  i.e.\ $H_{2n}(0)=(-1)^n(2n)!/n!$ and $H_{2n+1}(0)=0$.
  \item $H_0(x)=1$, and $H_n(-x)=(-1)^nH_n(x)$.
  \item Orthogonality:
  $\displaystyle\int_{\R}H_m(x)\,H_n(x)\,e^{-x^2}\,\dd x
   = \delta_{mn}\,2^n\,n!\,\sqrt{\pi}$.
  \item Recurrence relation: $H_{n+1}(x)=2xH_n(x)-2nH_{n-1}(x)$.
  \item Derivative: $\dfrac{\dd}{\dd x}H_n(x)=2nH_{n-1}(x)$.
  \item Rodrigues' formula:
  \begin{equation}\label{L01:eq:rodrigues}
    H_n(x) = (-1)^n\,e^{x^2}\,\frac{\dd^n}{\dd x^n}\,e^{-x^2},
    \qquad n=0,1,2,\dots
  \end{equation}
\end{itemize}
The first few polynomials are $H_0=1$, $H_1=2x$, $H_2=4x^2-2$,
$H_3=8x^3-12x$.

\subsection{Generating function}\label{L01:sec:genfun}
\origpage{13}
We look for a function $F(x,s)$ such that
\begin{equation}\label{L01:eq:F-def}
  F(x,s) = \sum_{n=0}^{\infty}\frac{H_n(x)}{n!}\,s^n .
\end{equation}
Differentiating both sides with respect to $x$ and using
$H_n'(x)=2nH_{n-1}(x)$,
\begin{equation*}
  \frac{\partial F(x,s)}{\partial x}
  = \sum_{n=0}^{\infty}\frac{s^n}{n!}\,
    \underbrace{\frac{\dd H_n(x)}{\dd x}}_{=\,2nH_{n-1}(x)}
  = 2s\sum_{n=1}^{\infty}\frac{s^{n-1}}{(n-1)!}\,H_{n-1}(x)
  = 2s\,F(x,s).
\end{equation*}
This differential equation in $x$ implies that
\begin{equation*}
  F(x,s) = F(0,s)\,\exp(2sx),
\end{equation*}
where, since only even $n$ contribute by \eqref{L01:eq:Hn0},
\begin{align*}
  F(0,s) &= \sum_{n=0}^{\infty}\frac{H_n(0)}{n!}\,s^n
  = \sum_{p=0}^{\infty}\frac{H_{2p}(0)}{(2p)!}\,s^{2p}\\
  &= \sum_{p=0}^{\infty}\frac{(-1)^p\,(2p)!}{p!}\,\frac{s^{2p}}{(2p)!}
  = \sum_{p=0}^{\infty}\frac{(-s^2)^p}{p!} = \exp(-s^2).
\end{align*}
\origpage{14}
Therefore
\begin{equation}\label{L01:eq:genfun}
  F(x,s) = \exp\bigl(-s^2+2sx\bigr)
  = \sum_{n=0}^{\infty}\frac{H_n(x)}{n!}\,s^n .
\end{equation}
This equation is very useful in many applications; for instance, all the
properties listed above can be derived from it (\cref{L01:ex:genfun}).

\subsection{Mehler's formula}\label{L01:sec:mehler}
Even more useful is the generating function for the \emph{product} of two
Hermite polynomials, also known as Mehler's formula
\citep{Mehler1866},
\begin{equation}\label{L01:eq:mehler-stated}
  \sum_{n=0}^{\infty}\frac{H_n(x)\,H_n(y)}{2^n\,n!}\,t^n
  = \frac{1}{\sqrt{1-t^2}}\,
    \exp\!\left[\frac{2xyt-(x^2+y^2)\,t^2}{1-t^2}\right],
  \qquad |t|<1 .
\end{equation}
If $x=y$ we obtain
\begin{equation}\label{L01:eq:mehler-diag}
  \sum_{n=0}^{\infty}\frac{H_n^2(x)}{2^n\,n!}\,t^n
  = \frac{1}{\sqrt{1-t^2}}\,\exp\!\left(\frac{2x^2t}{1+t}\right),
  \qquad |t|<1 .
\end{equation}
Physically, Mehler's formula is closely related to the propagator of the
harmonic oscillator: by \eqref{L01:eq:psin}, the left-hand side with
$t=e^{-i\omega\tau}$ is, up to Gaussian factors, the sum
$\sum_n\psi_n(q)\psi_n(q')e^{-i\omega(n+1/2)\tau}=
\langle q|e^{-i\hat H\tau/\hbar}|q'\rangle$ (on the circle $|t|=1$ the
formula has to be understood as a limit from $|t|<1$).

The proof of \eqref{L01:eq:mehler-stated} is given in
\cref{L01:app:mehler}. Here we use it to obtain an important result for
quantum optics.

\subsection{An application: the thermal state}\label{L01:sec:thermal}
A single mode of the electromagnetic field in equilibrium with its
surroundings at temperature $T$ (thermal, or chaotic, light) is described by
the density operator
\begin{equation}\label{L01:eq:rho-th}
  \hat\rho_{\text{th}} = \frac{e^{-\beta\hat H}}{\operatorname{Tr}e^{-\beta\hat H}}
  = (1-t)\sum_{n=0}^{\infty}t^n\,|n\rangle\langle n| ,
  \qquad t\equiv e^{-\beta\hbar\omega}, \quad \beta=\frac{1}{k_BT},
\end{equation}
where we used $\hat H|n\rangle=\hbar\omega(n+\frac12)|n\rangle$ and
$\sum_nt^n=1/(1-t)$. What does this state look like in the position
representation? Using \eqref{L01:eq:psin} with $x=q/q_0$ and $y=q'/q_0$,
\begin{align*}
  \langle q|\hat\rho_{\text{th}}|q'\rangle
  &= (1-t)\sum_{n=0}^{\infty}t^n\,\psi_n(q)\,\psi_n(q')\\
  &= \frac{1-t}{\sqrt\pi\,q_0}\,e^{-(x^2+y^2)/2}
    \sum_{n=0}^{\infty}\frac{H_n(x)\,H_n(y)}{2^n\,n!}\,t^n ,
\end{align*}
and the series is exactly Mehler's sum, with $0<t<1$ for every finite
temperature. Inserting \eqref{L01:eq:mehler-stated} and collecting the
exponents,
\begin{equation}\label{L01:eq:rho-q}
  \langle q|\hat\rho_{\text{th}}|q'\rangle
  = \frac{1-t}{\sqrt{\pi(1-t^2)}\,q_0}\,
    \exp\!\left[-\frac{(x^2+y^2)(1+t^2)-4xyt}{2(1-t^2)}\right].
\end{equation}
On the diagonal, $q=q'$, the exponent becomes $-x^2(1-t)/(1+t)$, and with
$(1-t)/(1+t)=\tanh(\beta\hbar\omega/2)$ we obtain the probability density of
the position,
\begin{equation}\label{L01:eq:Pq-th}
  P(q) = \langle q|\hat\rho_{\text{th}}|q\rangle
  = \frac{1}{q_0}\sqrt{\frac{\tanh(\beta\hbar\omega/2)}{\pi}}\;
    \exp\!\left[-\frac{q^2}{q_0^2}\,\tanh\!\left(\frac{\beta\hbar\omega}{2}\right)
    \right].
\end{equation}
The thermal state is a Gaussian in $q$, with variance
\begin{equation}\label{L01:eq:Q2-th}
  \langle\hat Q^2\rangle = \frac{q_0^2}{2}\coth\!\left(\frac{\beta\hbar\omega}{2}\right)
  = \frac{\hbar}{2m\omega}\coth\!\left(\frac{\hbar\omega}{2k_BT}\right).
\end{equation}
For $T\to0$ it reduces to the ground state, $\langle\hat Q^2\rangle=q_0^2/2$
(zero-point fluctuations), while for $k_BT\gg\hbar\omega$ it gives
$\langle\hat Q^2\rangle\simeq k_BT/(m\omega^2)$, i.e.\
$\frac12m\omega^2\langle\hat Q^2\rangle\simeq\frac12k_BT$: the classical
equipartition theorem (\cref{L01:ex:thermal}).

\section{Position eigenstates in terms of the creation operator}
\label{L01:sec:position}
As a formal application of the generating function
\begin{equation*}
  \exp\bigl(-t^2+2tx\bigr) = \sum_{n=0}^{\infty}\frac{H_n(x)}{n!}\,t^n ,
\end{equation*}
let $|q\rangle$ be the eigenstate of the position operator $\hat Q$,
\begin{equation*}
  \hat Q|q\rangle = q|q\rangle, \qquad q\in\R ,
\end{equation*}
and write the identity operator as $\Id=\sum_{n=0}^{\infty}|n\rangle\langle n|$,
where $|n\rangle=(\ad)^n|0\rangle/\sqrt{n!}$ $(n=0,1,2,\dots)$. Then we can
write
\begin{equation*}
  |q\rangle = \Id\,|q\rangle = \sum_{n=0}^{\infty}|n\rangle\langle n|q\rangle ,
\end{equation*}
\origpage{23}
where, from \eqref{L01:eq:psin},
\begin{equation*}
  \langle n|q\rangle = \psi_n^*(q)
  = \frac{1}{\sqrt{2^n\,n!}}\,\frac{1}{(\pi q_0^2)^{1/4}}\,
    \exp\!\left(-\frac12\,\frac{q^2}{q_0^2}\right) H_n\!\left(\frac{q}{q_0}\right)
\end{equation*}
(the wave functions are real). So that
\begin{align*}
  |q\rangle &= \frac{1}{(\pi q_0^2)^{1/4}}\,
     \exp\!\left(-\frac12\,\frac{q^2}{q_0^2}\right)
     \sum_{n=0}^{\infty}|n\rangle\,\frac{1}{\sqrt{2^n\,n!}}\,
     H_n\!\left(\frac{q}{q_0}\right),
\end{align*}
where
\begin{align*}
  \sum_{n=0}^{\infty}|n\rangle\,\frac{H_n(q/q_0)}{\sqrt{2^n\,n!}}
  &= \left[\sum_{n=0}^{\infty}\frac{1}{\sqrt{2^n\,n!}}\,
     H_n\!\left(\frac{q}{q_0}\right)\frac{(\ad)^n}{\sqrt{n!}}\right]|0\rangle\\
  &= \left[\sum_{n=0}^{\infty}\frac{H_n(q/q_0)}{n!}
     \left(\frac{\ad}{\sqrt2}\right)^{n}\right]|0\rangle\\
  &= \exp\!\left[-\left(\frac{\ad}{\sqrt2}\right)^{2}
     + 2\,\frac{q}{q_0}\,\frac{\ad}{\sqrt2}\right]|0\rangle\\
  &= \exp\!\left[-\frac12(\ad)^2 + \sqrt2\,\frac{q}{q_0}\,\ad\right]|0\rangle ,
\end{align*}
where the use of the generating function with the operator $\ad/\sqrt2$ in
place of the number $t$ is a formal step that will be justified later.
Therefore
\begin{equation}\label{L01:eq:q-state}
  |q\rangle = \frac{1}{(\pi q_0^2)^{1/4}}\,
  \exp\!\left[-\frac12(\ad)^2 + \sqrt2\,\frac{q}{q_0}\,\ad
  - \frac12\,\frac{q^2}{q_0^2}\right]|0\rangle .
\end{equation}

\begin{remark}
The state \eqref{L01:eq:q-state} is not normalisable, as expected for an
eigenstate of an operator with continuous spectrum
($\langle q|q'\rangle=\delta(q-q')$). The origin of the divergence is the
term $-\frac12(\ad)^2$. Indeed, for a complex number $\zeta$ the state
$\exp(-\frac12\zeta(\ad)^2)|0\rangle$ has squared norm
$\sum_k\binom{2k}{k}|\zeta|^{2k}/4^k=(1-|\zeta|^2)^{-1/2}$, which is finite
only for $|\zeta|<1$. States of this form are \emph{squeezed vacuum states},
which we shall study later; the position eigenstate corresponds to the
limiting case $\zeta=1$ of infinite squeezing.
\end{remark}

\section{Exercises}\label{L01:sec:exercises}
\ifsolutions
Solutions are given in \cref{L01:sec:solutions}.
\fi

\begin{exercise}\label{L01:ex:unitary}
\origpage{5}
Show that the matrix $U$ of \cref{L01:eq:U} is unitary,
$UU^\dagger=U^\dagger U=I$, where
$U^\dagger=\frac{1}{\sqrt2}\left(\begin{smallmatrix}1&1\\-i&i
\end{smallmatrix}\right)$.
\end{exercise}

\begin{exercise}[Generalised ladder operators]\label{L01:ex:general-U}
Generalising \eqref{L01:eq:U}, consider an arbitrary linear combination of
$\hat X$ and $\hat Y$,
\begin{equation*}
  \hat z = u\,\hat X + v\,\hat Y , \qquad u,v\in\C ,
\end{equation*}
i.e.
\begin{equation*}
  \begin{pmatrix}\hat z\\ \hat z^\dagger\end{pmatrix}
  = M\begin{pmatrix}\hat X\\ \hat Y\end{pmatrix},
  \qquad
  M = \begin{pmatrix}u & v\\ u^* & v^*\end{pmatrix}.
\end{equation*}
\begin{enumerate}[label=(\alph*)]
  \item Explain why the second row of $M$ must be the complex conjugate of
  the first one.
  \item Show that $[\hat z,\hat z^\dagger]=(\det M)\,[\hat X,\hat Y]$, and
  that $[\hat z,\hat z^\dagger]=1$ if and only if
  $\operatorname{Im}(uv^*)=-\frac12$.
  \item Show that $\hat z=\mu\,\ah+\nu\,\ad$ with
  $\mu=(u-iv)/\sqrt2$, $\nu=(u+iv)/\sqrt2$, and that the condition of (b) is
  equivalent to $|\mu|^2-|\nu|^2=1$.
  \item Show that $M$ is unitary and $[\hat z,\hat z^\dagger]=1$ if and only
  if $\hat z=e^{i\varphi}\,\ah$ for some real $\varphi$.
\end{enumerate}
\end{exercise}

\begin{exercise}\label{L01:ex:psi-ortho}
\origpage{11}
Using $\langle n|m\rangle=\delta_{nm}$ and
$\int_{\R}|q\rangle\langle q|\,\dd q=\Id$, show that
\begin{equation*}
  \int_{\R}\psi_n^*(q)\,\psi_m(q)\,\dd q = \delta_{nm}.
\end{equation*}
\end{exercise}

\begin{exercise}\label{L01:ex:commutators}
Prove the commutation relations \eqref{L01:eq:comm-n} by induction on $n$.
More generally, show that $[\ah,g(\ad)]=g'(\ad)$ for any polynomial $g$.
\end{exercise}

\begin{exercise}\label{L01:ex:genfun}
Starting from the generating function \eqref{L01:eq:genfun}, prove the
parity relation $H_n(-x)=(-1)^nH_n(x)$, the derivative formula
$H_n'(x)=2nH_{n-1}(x)$ and the recurrence relation
$H_{n+1}(x)=2xH_n(x)-2nH_{n-1}(x)$.
\end{exercise}

\begin{exercise}[Thermal state]\label{L01:ex:thermal}
(a) Check that $P(q)$ of \cref{L01:eq:Pq-th} is normalised and derive the
variance \eqref{L01:eq:Q2-th}. (b) Derive the same variance directly from
$\hat Q=q_0(\ah+\ad)/\sqrt2$ and the mean photon number
$\bar n=\operatorname{Tr}(\hat\rho_{\text{th}}\,\hat n)=1/(e^{\beta\hbar\omega}-1)$.
(c) Discuss the limits $T\to0$ and $k_BT\gg\hbar\omega$.
\end{exercise}

\begin{exercise}\label{L01:ex:q-check}
Verify that the state \eqref{L01:eq:q-state} reproduces the wave functions
\eqref{L01:eq:psin}, i.e.\ that $\langle n|q\rangle=\psi_n(q)$.
\end{exercise}

\ifsolutions
\section{Solutions to the exercises}\label{L01:sec:solutions}

\paragraph{Exercise~\ref*{L01:ex:unitary}.}
\begin{gather*}
  UU^\dagger = \frac12\begin{pmatrix}1&i\\1&-i\end{pmatrix}
               \begin{pmatrix}1&1\\-i&i\end{pmatrix}
  = \frac12\begin{pmatrix}1+1 & 1-1\\ 1-1 & 1+1\end{pmatrix} = I,
  \\
  U^\dagger U = \frac12\begin{pmatrix}1&1\\-i&i\end{pmatrix}
               \begin{pmatrix}1&i\\1&-i\end{pmatrix}
  = \frac12\begin{pmatrix}1+1 & i-i\\ -i+i & 1+1\end{pmatrix} = I .
\end{gather*}

\paragraph{Exercise~\ref*{L01:ex:general-U}.}
(a) Since $\hat X$ and $\hat Y$ are Hermitian,
$\hat z^\dagger=u^*\hat X+v^*\hat Y$: its coefficients are the complex
conjugates of those of $\hat z$.

(b) For any linear transformation $(\hat z_1,\hat z_2)^T=M(\hat X,\hat Y)^T$,
bilinearity of the commutator gives
$[\hat z_1,\hat z_2]=(M_{11}M_{22}-M_{12}M_{21})[\hat X,\hat Y]
=\det M\,[\hat X,\hat Y]$. Here $\det M=uv^*-vu^*=2i\operatorname{Im}(uv^*)$,
so $[\hat z,\hat z^\dagger]=i\cdot2i\operatorname{Im}(uv^*)
=-2\operatorname{Im}(uv^*)$, which equals $1$ if and only if
$\operatorname{Im}(uv^*)=-\frac12$. For the matrix \eqref{L01:eq:U},
$u=1/\sqrt2$, $v=i/\sqrt2$, $\det U=-i$ and $[\ah,\ad]=1$.

(c) Inserting \eqref{L01:eq:inverse},
\begin{equation*}
  \hat z = \frac{u}{\sqrt2}(\ah+\ad) + \frac{v}{i\sqrt2}(\ah-\ad)
  = \frac{u-iv}{\sqrt2}\,\ah + \frac{u+iv}{\sqrt2}\,\ad
  \equiv \mu\,\ah+\nu\,\ad ,
\end{equation*}
and $[\hat z,\hat z^\dagger]=|\mu|^2[\ah,\ad]+|\nu|^2[\ad,\ah]
=|\mu|^2-|\nu|^2$. (Directly: $|\mu|^2-|\nu|^2=\frac12(|u-iv|^2-|u+iv|^2)
=-2\operatorname{Im}(uv^*)$.) A transformation $\hat z=\mu\ah+\nu\ad$ with
$|\mu|^2-|\nu|^2=1$, for instance $\mu=\cosh r$, $\nu=e^{i\theta}\sinh r$,
is called a \emph{Bogoliubov transformation}; it preserves the commutator but
mixes annihilation and creation operators, and it is the mathematical core of
squeezing, which we shall study later.

(d) Unitarity of $M$ requires orthonormal rows: $|u|^2+|v|^2=1$ and
$u\,(u^*)^*+v\,(v^*)^*=u^2+v^2=0$. The second condition gives $v=\pm iu$,
and then the first gives $|u|=1/\sqrt2$, i.e.\ $u=e^{i\varphi}/\sqrt2$. With
$v=+iu$ one has $\operatorname{Im}(uv^*)=\operatorname{Im}(-i|u|^2)=-\frac12$,
as required by (b), whereas $v=-iu$ would give $[\hat z,\hat z^\dagger]=-1$.
Then $\mu=\sqrt2\,u=e^{i\varphi}$ and $\nu=0$: $\hat z=e^{i\varphi}\ah$.
Among the unitary transformations of $(\hat X,\hat Y)$, the annihilation
operator is therefore unique up to a phase, which corresponds to a rotation
of the phase plane of \cref{L01:fig:phase}.

\emph{Remark on the matrix of the handwritten notes.} With the matrix
$U=(|\alpha|^2+|\beta|^2)^{-1/2}\left(\begin{smallmatrix}\alpha&-\beta^*\\
\beta&\alpha^*\end{smallmatrix}\right)$ one has $\det U=1$, so the two
components satisfy $[\hat z,\hat z^{+}]=[\hat X,\hat Y]=i$ for every
$\alpha,\beta$: they form a canonical pair like $(\hat X,\hat Y)$, but the
second component is never the Hermitian conjugate of the first, by (a). For
real $\alpha=\cos\theta$, $\beta=\sin\theta$ they are the Hermitian
quadratures rotated by the angle $\theta$.

\paragraph{Exercise~\ref*{L01:ex:psi-ortho}.}
Since $\psi_n^*(q)=\langle q|n\rangle^*=\langle n|q\rangle$,
\begin{align*}
  \int_{\R}\psi_n^*(q)\,\psi_m(q)\,\dd q
  &= \int_{\R}\langle n|q\rangle\langle q|m\rangle\,\dd q\\
  &= \langle n|\Bigl(\int_{\R}|q\rangle\langle q|\,\dd q\Bigr)|m\rangle
  = \langle n|m\rangle = \delta_{nm}.
\end{align*}

\paragraph{Exercise~\ref*{L01:ex:commutators}.}
For $n=1$ the relation is $[\ah,\ad]=1$. If it holds for $n$, then
\begin{equation*}
  [\ah,(\ad)^{n+1}] = [\ah,(\ad)^n]\,\ad + (\ad)^n[\ah,\ad]
  = n(\ad)^{n-1}\ad + (\ad)^n = (n+1)(\ad)^n .
\end{equation*}
The second relation follows by Hermitian conjugation, using
$[\hat A,\hat B]^\dagger=[\hat B^\dagger,\hat A^\dagger]$. By linearity,
$[\ah,g(\ad)]=g'(\ad)$ for every polynomial $g$.

\paragraph{Exercise~\ref*{L01:ex:genfun}.}
With $F(x,s)=e^{2xs-s^2}$: (i) $F(-x,s)=F(x,-s)$; comparing the
coefficients of $s^n$ gives $H_n(-x)=(-1)^nH_n(x)$. (ii)
$\partial_xF=2sF$ gives $H_n'=2nH_{n-1}$ (this is the step used in
\cref{L01:sec:genfun}, read backwards). (iii) $\partial_sF=(2x-2s)F$; the
coefficient of $s^n/n!$ gives $H_{n+1}=2xH_n-2nH_{n-1}$.

\paragraph{Exercise~\ref*{L01:ex:thermal}.}
(a) With $\gamma=\tanh(\beta\hbar\omega/2)/q_0^2$, $P(q)=\sqrt{\gamma/\pi}\,
e^{-\gamma q^2}$, so $\int P\,\dd q=1$ by \eqref{L01:eq:gauss-int} and
$\langle\hat Q^2\rangle=1/(2\gamma)$, which is \eqref{L01:eq:Q2-th}.
(b) Since $\operatorname{Tr}(\hat\rho_{\text{th}}\ah^2)=
\operatorname{Tr}(\hat\rho_{\text{th}}\hat a^{\dagger2})=0$ (the state is
diagonal in $|n\rangle$),
$\langle\hat Q^2\rangle=\frac{q_0^2}{2}\langle\ah\ad+\ad\ah\rangle
=\frac{q_0^2}{2}(2\bar n+1)$. With
$\bar n=(1-t)\sum_n n\,t^n=t/(1-t)=1/(e^{\beta\hbar\omega}-1)$ one finds
$2\bar n+1=(1+t)/(1-t)=\coth(\beta\hbar\omega/2)$, in agreement with (a).
(c) For $T\to0$, $\coth\to1$ and $\langle\hat Q^2\rangle\to q_0^2/2$, the
ground-state value. For $k_BT\gg\hbar\omega$, $\coth u\simeq1/u$ and
$\langle\hat Q^2\rangle\simeq k_BT/(m\omega^2)$, i.e.\
$\frac12m\omega^2\langle\hat Q^2\rangle\simeq\frac12k_BT$ (equipartition).

\paragraph{Exercise~\ref*{L01:ex:q-check}.}
Expanding the exponential in \eqref{L01:eq:q-state} as in
\cref{L01:sec:position},
\begin{equation*}
  |q\rangle=\frac{e^{-q^2/2q_0^2}}{(\pi q_0^2)^{1/4}}\sum_{k=0}^{\infty}
  \frac{H_k(q/q_0)}{k!\,2^{k/2}}\,(\ad)^k|0\rangle .
\end{equation*}
Since $\langle n|(\ad)^k|0\rangle=\sqrt{n!}\,\delta_{nk}$,
\begin{equation*}
  \langle n|q\rangle = \frac{1}{(\pi q_0^2)^{1/4}}\,e^{-q^2/2q_0^2}\,
  \frac{\sqrt{n!}}{n!\,2^{n/2}}\,H_n\!\left(\frac{q}{q_0}\right)
  = \psi_n(q).
\end{equation*}
\fi

\lectureappendix
\section{Proof of Mehler's formula}\label{L01:app:mehler}
The proof of Mehler's formula \eqref{L01:eq:mehler-stated} proceeds in
three steps: an integral representation of $e^{-x^2}$, an integral
representation of $H_n(x)$, and finally the summation of the series. Along
the way we obtain the integral representation \eqref{L01:eq:Hn-int} of the
Hermite polynomials, which is useful in its own right.

\paragraph{Step 1: an integral representation of the Gaussian.}
First, we show that
\begin{equation}\label{L01:eq:gauss-cos}
  e^{-x^2} = \frac{2}{\sqrt\pi}\int_0^\infty e^{-t^2}\cos(2xt)\,\dd t .
\end{equation}
\origpage{15}
Writing the cosine in terms of exponentials,
\begin{equation*}
  \frac{2}{\sqrt\pi}\int_0^\infty e^{-t^2}\cos(2xt)\,\dd t
  = \frac{1}{\sqrt\pi}\int_0^\infty e^{-t^2+i2xt}\,\dd t
  + \frac{1}{\sqrt\pi}\int_0^\infty e^{-t^2-i2xt}\,\dd t .
\end{equation*}
In the second integral we change variable, $t\to-t$:
\begin{equation*}
  \int_0^\infty e^{-t^2-i2xt}\,\dd t
  = -\int_0^{-\infty} e^{-t^2+i2xt}\,\dd t
  = \int_{-\infty}^{0} e^{-t^2+i2xt}\,\dd t ,
\end{equation*}
so that the two integrals combine into
\begin{equation*}
  \frac{2}{\sqrt\pi}\int_0^\infty e^{-t^2}\cos(2xt)\,\dd t
  = \frac{1}{\sqrt\pi}\int_{-\infty}^{\infty} e^{-t^2+i2xt}\,\dd t .
\end{equation*}
But we know that
\begin{equation}\label{L01:eq:gauss-int}
  \int_{-\infty}^{\infty} e^{-ay^2+by}\,\dd y
  = \sqrt{\frac{\pi}{a}}\,\exp\!\left(\frac{b^2}{4a}\right),
  \qquad \operatorname{Re}a>0 ,
\end{equation}
and with $a=1$, $b=i2x$ we obtain
\begin{equation*}
  \frac{1}{\sqrt\pi}\int_{-\infty}^{\infty} e^{-t^2+i2xt}\,\dd t
  = \frac{1}{\sqrt\pi}\,\sqrt{\frac{\pi}{1}}\,
    \exp\!\left(\frac{-4x^2}{4}\right) = e^{-x^2},
\end{equation*}
which proves \eqref{L01:eq:gauss-cos}.

\paragraph{Step 2: an integral representation of
\texorpdfstring{$H_n(x)$}{Hn(x)}.}
\origpage{16}
We differentiate both sides of \eqref{L01:eq:gauss-cos} $2n$ times with
respect to $x$:
\begin{equation}\label{L01:eq:diff2n}
  \underbrace{\frac{\dd^{2n}e^{-x^2}}{\dd x^{2n}}}_{=\,e^{-x^2}H_{2n}(x)}
  = \frac{2}{\sqrt\pi}\int_0^\infty e^{-t^2}\,
    \frac{\dd^{2n}\cos(2xt)}{\dd x^{2n}}\,\dd t ,
\end{equation}
where on the left we have used Rodrigues' formula \eqref{L01:eq:rodrigues}.
Since
\begin{equation*}
  \frac{\dd^m}{\dd x^m}\,e^{i2xt}
  = i2t\,\frac{\dd^{m-1}}{\dd x^{m-1}}\,e^{i2xt}
  = (i2t)^2\,\frac{\dd^{m-2}}{\dd x^{m-2}}\,e^{i2xt}
  = \cdots = (i2t)^m\,e^{i2xt},
\end{equation*}
we have
\begin{align*}
  m=2n:&\qquad (i2t)^{2n} = (-1)^n\,2^{2n}\,t^{2n},\\
  m=2n+1:&\qquad (i2t)^{2n+1} = (i2t)(-1)^n\,2^{2n}t^{2n}
     = \frac{(-1)^{n+1}}{i}\,2^{2n+1}t^{2n+1}.
\end{align*}
\origpage{17}
Therefore
\begin{align*}
  \frac{\dd^{2n}\cos(2xt)}{\dd x^{2n}}
  &= \frac12\Bigl\{(-1)^n\,2^{2n}t^{2n}\bigl(e^{i2xt}+e^{-i2xt}\bigr)\Bigr\}
   = (-1)^n\,2^{2n}t^{2n}\cos(2xt),\\
  \frac{\dd^{2n+1}\cos(2xt)}{\dd x^{2n+1}}
  &= \frac12\left\{\frac{(-1)^{n+1}}{i}\,2^{2n+1}t^{2n+1}
     \bigl(e^{i2xt}-e^{-i2xt}\bigr)\right\}\\
  &= (-1)^{n+1}\,2^{2n+1}t^{2n+1}\sin(2xt).
\end{align*}
So we have, from \eqref{L01:eq:diff2n},
\begin{equation*}
  e^{-x^2}H_{2n}(x) = \frac{2}{\sqrt\pi}\int_0^\infty e^{-t^2}\,
  (-1)^n\,2^{2n}t^{2n}\cos(2xt)\,\dd t ,
\end{equation*}
that is,
\begin{equation}\label{L01:eq:H2n}
  H_{2n}(x) = \frac{2^{2n+1}(-1)^n\,e^{x^2}}{\sqrt\pi}
  \int_0^\infty e^{-t^2}\,t^{2n}\cos(2xt)\,\dd t .
\end{equation}
Similarly, differentiating both sides of \eqref{L01:eq:gauss-cos} $2n+1$
times with respect to $x$, and taking into account the factor
$(-1)^{2n+1}=-1$ in Rodrigues' formula, we get
\origpage{18}
\begin{equation}\label{L01:eq:H2n1}
  H_{2n+1}(x) = \frac{2^{2n+2}(-1)^n\,e^{x^2}}{\sqrt\pi}
  \int_0^\infty e^{-t^2}\,t^{2n+1}\sin(2xt)\,\dd t .
\end{equation}
Since $i^2=-1$, we can rewrite \eqref{L01:eq:H2n} and \eqref{L01:eq:H2n1}
as
\begin{align*}
  H_{2n}(x) &= \frac{2}{\sqrt\pi}\,2^{2n}\,i^{2n}\,e^{x^2}
     \int_0^\infty e^{-t^2}\,t^{2n}\cos(2xt)\,\dd t ,\\
  H_{2n+1}(x) &= \frac{2}{\sqrt\pi}\,2^{2n+1}\,\frac{i^{2n+1}}{i}\,e^{x^2}
     \int_0^\infty e^{-t^2}\,t^{2n+1}\sin(2xt)\,\dd t .
\end{align*}
Next, as in Step 1, the integrals can be extended to the whole real axis.
For the even case,
\begin{align*}
  \int_0^\infty e^{-t^2}t^{2n}\cos(2xt)\,\dd t
  &= \frac12\int_0^\infty e^{-t^2}t^{2n}\bigl(e^{i2xt}+e^{-i2xt}\bigr)\dd t\\
  &= \frac12\int_{-\infty}^{\infty} e^{-t^2}t^{2n}\,e^{i2xt}\,\dd t ,
\end{align*}
\origpage{19}
and for the odd case, with $t\to-t$ in the second term and
$(-1)^{2n+1}=-1$,
\begin{align*}
  \int_0^\infty e^{-t^2}t^{2n+1}\sin(2xt)\,\dd t
  &= \frac{1}{2i}\int_0^\infty e^{-t^2}t^{2n+1}e^{i2xt}\,\dd t\\
  &\qquad - \frac{1}{2i}\int_0^\infty e^{-t^2}t^{2n+1}e^{-i2xt}\,\dd t\\
  &= \frac{1}{2i}\int_{-\infty}^{\infty} e^{-t^2+i2xt}\,t^{2n+1}\,\dd t .
\end{align*}
Therefore
\begin{align*}
  H_{2n}(x) &= \frac{1}{\sqrt\pi}\,2^{2n}\,i^{2n}\,e^{x^2}
     \int_{-\infty}^{\infty} e^{-t^2+i2xt}\,t^{2n}\,\dd t ,\\
  H_{2n+1}(x) &= \frac{1}{\sqrt\pi}\,2^{2n+1}\,\frac{i^{2n+1}}{i^2}\,e^{x^2}
     \int_{-\infty}^{\infty} e^{-t^2+i2xt}\,t^{2n+1}\,\dd t .
\end{align*}
Since $1/i^2=-1$, these two formulas can be combined into one. For both even
and odd $n$ the prefactor is $2^n(-1)^n\,i^n=2^n(-i)^n$, because the factor
$(-1)^n$ equals $-1$ only for odd $n$:
\origpage{20}
\begin{equation}\label{L01:eq:Hn-int}
  H_n(x) = \frac{2^n\,(-i)^n\,e^{x^2}}{\sqrt\pi}
  \int_{-\infty}^{\infty} e^{-t^2+2itx}\,t^n\,\dd t ,
  \qquad n=0,1,2,\dots
\end{equation}
So we have found a useful representation for $H_n(x)$.
(Check: for $n=1$, \eqref{L01:eq:gauss-int} differentiated with respect to
$b$ gives $\int t\,e^{-t^2+bt}\dd t=\sqrt\pi\,(b/2)\,e^{b^2/4}$; with $b=2ix$
this yields $H_1(x)=(-2i)(ix)=2x$.)

\paragraph{Step 3: summation.}
We use \eqref{L01:eq:Hn-int} for both $H_n(x)$ and $H_n(y)$, with
integration variables $u$ and $v$, and we call
\begin{equation*}
  S(x,y;t) \equiv \sum_{n=0}^{\infty}\frac{H_n(x)\,H_n(y)}{2^n\,n!}\,t^n
\end{equation*}
the left-hand side of \eqref{L01:eq:mehler-stated}. Since
$(-i)^{2n}=(-1)^n$,
\begin{align*}
  S(x,y;t)
  &= \frac{e^{x^2+y^2}}{\pi}\sum_{n=0}^{\infty}\frac{(-1)^n(2t)^n}{n!}
     \int_{\R^2} e^{-u^2-v^2+2iux+2ivy}\,(uv)^n\,\dd u\,\dd v\\
  &= \frac{e^{x^2+y^2}}{\pi}\int_{\R^2} e^{-u^2-v^2+2iux+2ivy}\,
     \underbrace{\sum_{n=0}^{\infty}\frac{(-1)^n(2uvt)^n}{n!}}_{=\,\exp(-2uvt)}
     \,\dd u\,\dd v\\
  &= \frac{e^{x^2+y^2}}{\pi}\int_{\R^2}
     \exp\bigl(-u^2-v^2+2iux+2ivy-2uvt\bigr)\,\dd u\,\dd v\\
  &= \frac{e^{x^2+y^2}}{\pi}\int_{\R}\dd u\left\{e^{-u^2+2iux}
     \left[\int_{\R}\dd v\,e^{-v^2+2v(iy-ut)}\right]\right\}.
\end{align*}
\origpage{21}
From \eqref{L01:eq:gauss-int} with $a=1$ and $b=2(iy-ut)$,
\begin{equation*}
  \int_{\R} e^{-v^2+2v(iy-ut)}\,\dd v
  = \sqrt\pi\,\exp\bigl[(iy-ut)^2\bigr]
  = \sqrt\pi\,\exp\bigl(-y^2+u^2t^2-2iyut\bigr).
\end{equation*}
Then, the factor $e^{y^2}$ cancels and
\begin{align*}
  S(x,y;t)
  &= \frac{e^{x^2+y^2}}{\pi}\int_{\R}\dd u\,\sqrt\pi\,
     \exp\bigl(-u^2+2iux-y^2+u^2t^2-2iyut\bigr)\\
  &= \frac{\sqrt\pi\,e^{x^2}}{\pi}\int_{\R}\dd u\,
     \exp\bigl[-u^2(1-t^2)+u\,(2ix-2iyt)\bigr].
\end{align*}
This is again a Gaussian integral of the type \eqref{L01:eq:gauss-int}, with
\begin{equation*}
  a = 1-t^2 , \qquad b = 2i(x-yt) \quad\Longrightarrow\quad
  \frac{b^2}{4} = -(x-yt)^2 = -x^2-y^2t^2+2xyt .
\end{equation*}
The condition $\operatorname{Re}a>0$ requires $1>t^2$, i.e.\ $|t|<1$. Hence
\begin{align*}
  S(x,y;t)
  &= \frac{e^{x^2}}{\sqrt\pi}\,\frac{\sqrt\pi}{\sqrt{1-t^2}}\,
     \exp\!\left(\frac{-x^2-y^2t^2+2xyt}{1-t^2}\right)\\
  &= \frac{1}{\sqrt{1-t^2}}\,
     \exp\!\left\{\frac{x^2(1-t^2)-x^2-y^2t^2+2xyt}{1-t^2}\right\}\\
  &= \frac{1}{\sqrt{1-t^2}}\,
     \exp\!\left(\frac{-x^2t^2-y^2t^2+2xyt}{1-t^2}\right).
\end{align*}
\origpage{22}
So, in the end,
\begin{equation}\label{L01:eq:mehler}
  \sum_{n=0}^{\infty}\frac{H_n(x)\,H_n(y)}{2^n\,n!}\,t^n
  = \frac{1}{\sqrt{1-t^2}}\,
    \exp\!\left[\frac{-(x^2+y^2)\,t^2+2xyt}{1-t^2}\right],
  \qquad |t|<1 ,
\end{equation}
which is \eqref{L01:eq:mehler-stated}.

%
%
%
\lecture{2}{Quantization of the Electromagnetic Field}
\renewcommand{\origprefix}{T}    

\begin{lecturesummary}
Starting from Maxwell's equations in vacuum, we expand the electric and
magnetic fields in plane waves and show that each Fourier component is
transverse and oscillates harmonically with frequency $\omega=c|\bm k|$.
The magnetic amplitudes are fixed by the electric ones, $\bm b=\hat{\bm k}
\times\bm a$, and both can be written in a local polarization basis attached
to each wave vector. The total energy of the field then takes the form of a
continuous sum of harmonic-oscillator energies. Quantization consists in
replacing the normalized amplitudes by annihilation and creation operators
with bosonic commutation relations; we give two intuitive justifications of
this postulate. Finally, we decompose the field operator into its two
Hermitian \emph{quadrature} components, which oscillate in quadrature with
each other.
\end{lecturesummary}

\lecturetoc

\section{Maxwell's equations and the wave equation}\label{L02:sec:maxwell}
\origpage{1}
Maxwell's equations in vacuum, with no sources (no charges and no currents),
are \citep{Jackson1999}
\begin{subequations}\label{L02:eq:maxwell}
\begin{align}
  \nabla\cdot\bm E(\bm r,t) &= 0 , \label{L02:eq:maxwell-a}\\
  \nabla\cdot\bm B(\bm r,t) &= 0 , \label{L02:eq:maxwell-b}\\
  \nabla\times\bm E(\bm r,t) &= -\frac{\partial}{\partial t}\,\bm B(\bm r,t) ,
    \label{L02:eq:maxwell-c}\\
  \nabla\times\bm B(\bm r,t) &= \frac{1}{c^2}\,\frac{\partial}{\partial t}\,
    \bm E(\bm r,t) . \label{L02:eq:maxwell-d}
\end{align}
\end{subequations}
Taking the curl $(\nabla\times)$ of both sides of \eqref{L02:eq:maxwell-c},
using the vector identity
\begin{equation}\label{L02:eq:curlcurl}
  \nabla\times(\nabla\times\bm v) = \nabla(\nabla\cdot\bm v) - \nabla^2\bm v ,
\end{equation}
together with \eqref{L02:eq:maxwell-a} and \eqref{L02:eq:maxwell-d}, we
obtain the \textbf{electromagnetic wave equation}
\begin{equation}\label{L02:eq:wave}
  \nabla^2\bm E(\bm r,t) - \frac{1}{c^2}\,\frac{\partial^2}{\partial t^2}\,
  \bm E(\bm r,t) = 0 .
\end{equation}

\paragraph{Proof.}
\origpage{2}
From \eqref{L02:eq:maxwell-c} and then \eqref{L02:eq:maxwell-d},
\begin{equation*}
  \nabla\times(\nabla\times\bm E)
  = -\frac{\partial}{\partial t}\,(\nabla\times\bm B)
  = -\frac{1}{c^2}\,\frac{\partial^2\bm E}{\partial t^2}
  \quad\Longleftrightarrow\quad
  \nabla\times(\nabla\times\bm E) + \frac{1}{c^2}\,
  \frac{\partial^2\bm E}{\partial t^2} = 0 .
\end{equation*}
But, by \eqref{L02:eq:curlcurl} and \eqref{L02:eq:maxwell-a},
$\nabla\times(\nabla\times\bm E)=\nabla(\nabla\cdot\bm E)-\nabla^2\bm E
=-\nabla^2\bm E$, which gives \eqref{L02:eq:wave}.
Similarly, from \eqref{L02:eq:maxwell-d}, \eqref{L02:eq:maxwell-c} and
\eqref{L02:eq:maxwell-b},
\begin{equation*}
  \underbrace{\nabla\times(\nabla\times\bm B)}_{=\,-\nabla^2\bm B}
  = \frac{1}{c^2}\,\frac{\partial}{\partial t}\,(\nabla\times\bm E)
  = -\frac{1}{c^2}\,\frac{\partial^2\bm B}{\partial t^2}
  \quad\Longrightarrow\quad
\end{equation*}
\begin{equation}\label{L02:eq:wave-B}
  \nabla^2\bm B(\bm r,t) - \frac{1}{c^2}\,\frac{\partial^2}{\partial t^2}\,
  \bm B(\bm r,t) = 0 .
\end{equation}

\section{Plane-wave expansion of the electric field}\label{L02:sec:fourier}
\subsection{Spatial Fourier transform}
\origpage{3}
Let $\tilde{\bm E}(\bm k,t)$ be the spatial Fourier transform of
$\bm E(\bm r,t)$, that is
\begin{subequations}\label{L02:eq:FT}
\begin{align}
  \bm E(\bm r,t) &= \int_{\R^3}\frac{\dd^3k}{(2\pi)^{3/2}}\;
    \tilde{\bm E}(\bm k,t)\,\exp(i\bm k\cdot\bm r) , \label{L02:eq:FT-a}\\
  \tilde{\bm E}(\bm k,t) &= \int_{\R^3}\frac{\dd^3r}{(2\pi)^{3/2}}\;
    \bm E(\bm r,t)\,\exp(-i\bm k\cdot\bm r) , \label{L02:eq:FT-b}
\end{align}
\end{subequations}
where $\bm r=(x,y,z)$ and $\bm k=(k_x,k_y,k_z)$. (This is the symmetric
convention, $a=\frac12$ in the exercise on the Fourier transform of
Lecture~19, applied to each Cartesian coordinate.)
Note that, since $\bm E(\bm r,t)\in\R^3$,
\begin{equation}\label{L02:eq:reality}
  \tilde{\bm E}(-\bm k,t) = \tilde{\bm E}^*(\bm k,t) ,
\end{equation}
and that \eqref{L02:eq:maxwell-a} implies the \textbf{transversality
condition}
\begin{equation}\label{L02:eq:transverse}
  \bm k\cdot\tilde{\bm E}(\bm k,t) = 0 .
\end{equation}
Indeed, the complex conjugate of \eqref{L02:eq:FT-b} is the same integral
with $\bm k\to-\bm k$; and, since $\nabla\cdot(\tilde{\bm E}e^{i\bm k\cdot
\bm r})=i\bm k\cdot\tilde{\bm E}\,e^{i\bm k\cdot\bm r}$, the divergence of
\eqref{L02:eq:FT-a} vanishes for all $\bm r$ only if $\bm k\cdot
\tilde{\bm E}=0$ for all $\bm k$. Each Fourier component of the field is
perpendicular to its own wave vector.

\subsection{The wave equation in Fourier space}
\origpage{4}
Substituting \eqref{L02:eq:FT-a} into \eqref{L02:eq:wave}, we find
\begin{equation*}
  \int\frac{\dd^3k}{(2\pi)^{3/2}}\left\{\tilde{\bm E}(\bm k,t)\,
  \bigl(\nabla^2e^{i\bm k\cdot\bm r}\bigr)
  - \frac{1}{c^2}\left[\frac{\partial^2}{\partial t^2}\tilde{\bm E}(\bm k,t)
  \right]e^{i\bm k\cdot\bm r}\right\} = 0 ,
\end{equation*}
where
\begin{align*}
  \nabla^2e^{i\bm k\cdot\bm r}
  &= \left(\frac{\partial^2}{\partial x^2}+\frac{\partial^2}{\partial y^2}
    +\frac{\partial^2}{\partial z^2}\right)e^{i(xk_x+yk_y+zk_z)}\\
  &= \bigl(-k_x^2-k_y^2-k_z^2\bigr)\,e^{i\bm k\cdot\bm r}
   = -|\bm k|^2\,e^{i\bm k\cdot\bm r} .
\end{align*}
Hence
\begin{equation*}
  \int\frac{\dd^3k}{(2\pi)^{3/2}}\;e^{i\bm k\cdot\bm r}
  \left\{|\bm k|^2\,\tilde{\bm E}(\bm k,t) + \frac{1}{c^2}\,
  \frac{\partial^2}{\partial t^2}\tilde{\bm E}(\bm k,t)\right\} = 0 .
\end{equation*}
From the uniqueness of the Fourier transform, it follows that
\begin{equation}\label{L02:eq:oscillator}
  \left(\frac{\partial^2}{\partial t^2}+\omega^2\right)
  \tilde{\bm E}(\bm k,t) = 0 ,
\end{equation}
where we have defined the \textbf{angular frequency}
\begin{equation}\label{L02:eq:dispersion}
  \omega \equiv |\bm k|\,c .
\end{equation}
Each Fourier component of the field thus obeys the equation of motion of a
harmonic oscillator of frequency $\omega=c|\bm k|$. This observation is the
key to the quantization of the field.

\subsection{General solution and initial conditions}
\origpage{5}
\Cref{L02:eq:oscillator} is a second-order linear differential equation,
whose general solution can be written as
\begin{subequations}\label{L02:eq:solution}
\begin{align}
  \tilde{\bm E}(\bm k,t) &= \bm a(\bm k)\,e^{-i\omega t}
    + \bm a^*(-\bm k)\,e^{i\omega t} , \label{L02:eq:solution-a}
\end{align}
where \eqref{L02:eq:transverse} requires
\begin{align}
  \bm k\cdot\bm a(\bm k) &= 0 . \label{L02:eq:solution-b}
\end{align}
\end{subequations}
Note that \eqref{L02:eq:solution-a} satisfies \eqref{L02:eq:reality}:
$\tilde{\bm E}(-\bm k,t)=\tilde{\bm E}^*(\bm k,t)$, because $\omega$
depends only on $|\bm k|$. The coefficients $\bm a(\bm k)$ must be determined
by imposing the initial conditions on the field $\tilde{\bm E}(\bm k,t)$ and
on its first time derivative $\partial\tilde{\bm E}(\bm k,t)/\partial t$,
evaluated at $t=0$. Thus, \eqref{L02:eq:solution-a} gives
\begin{subequations}\label{L02:eq:initial}
\begin{align}
  \tilde{\bm E}(\bm k,0) \equiv \tilde{\bm E}(\bm k,t)\at{t=0}
    &= \bm a(\bm k) + \bm a^*(-\bm k) , \label{L02:eq:initial-a}\\
  \dot{\tilde{\bm E}}(\bm k,0) \equiv
  \frac{\partial\tilde{\bm E}(\bm k,t)}{\partial t}\at{t=0}
    &= -i\omega\bigl[\bm a(\bm k)-\bm a^*(-\bm k)\bigr] .
    \label{L02:eq:initial-b}
\end{align}
\end{subequations}
\origpage{6}
We have thus found the algebraic system of equations
\begin{equation}\label{L02:eq:system}
  \begin{pmatrix}1 & 1\\ 1 & -1\end{pmatrix}
  \begin{pmatrix}\bm a(\bm k)\\ \bm a^*(-\bm k)\end{pmatrix}
  = \begin{pmatrix}\tilde{\bm E}(\bm k,0)\\[0.2em]
    \dfrac{i}{\omega}\,\dot{\tilde{\bm E}}(\bm k,0)\end{pmatrix} .
\end{equation}
Since $\det\left(\begin{smallmatrix}1&1\\1&-1\end{smallmatrix}\right)
=-2\neq0$, we have the solution
\begin{subequations}\label{L02:eq:a-initial}
\begin{align}
  \bm a(\bm k) &= \frac12\left[\tilde{\bm E}(\bm k,0)
    + \frac{i}{\omega}\,\dot{\tilde{\bm E}}(\bm k,0)\right] ,
    \label{L02:eq:a-initial-a}\\
  \bm a^*(-\bm k) &= \frac12\left[\tilde{\bm E}(\bm k,0)
    - \frac{i}{\omega}\,\dot{\tilde{\bm E}}(\bm k,0)\right] .
    \label{L02:eq:a-initial-b}
\end{align}
\end{subequations}
Clearly, \eqref{L02:eq:a-initial-b} is correct but redundant: it is the
complex conjugate of \eqref{L02:eq:a-initial-a} with $\bm k\to-\bm k$, by
\eqref{L02:eq:reality}. Substituting \eqref{L02:eq:FT-b} into
\eqref{L02:eq:a-initial-a} we obtain
\begin{equation}\label{L02:eq:a-t0}
  \bm a(\bm k) = \frac12\int\frac{\dd^3r}{(2\pi)^{3/2}}
  \left[\bm E(\bm r,t)+\frac{i}{\omega}\,
  \frac{\partial\bm E(\bm r,t)}{\partial t}\right]_{t=0}
  e^{-i\bm k\cdot\bm r} .
\end{equation}
This equation is correct, but it would be better to write $\bm a(\bm k)$ in
terms of the fields at any time $t$, and not only at $t=0$.
\origpage{7}
As a matter of fact, it is not difficult to show that \eqref{L02:eq:a-t0}
can be rewritten as
\begin{equation}\label{L02:eq:a-t}
  \bm a(\bm k) = \frac12\int\frac{\dd^3r}{(2\pi)^{3/2}}
  \left[\bm E(\bm r,t)+\frac{i}{\omega}\,
  \frac{\partial\bm E(\bm r,t)}{\partial t}\right]
  e^{-i(\bm k\cdot\bm r-\omega t)} .
\end{equation}

\paragraph{Proof.}
We must simply show that the right-hand side of \eqref{L02:eq:a-t} is
time-independent, that is $\partial\bm a(\bm k)/\partial t=0$; then its
value at any $t$ equals its value at $t=0$, which is \eqref{L02:eq:a-t0}.
Differentiating, and writing $\dot{\bm E}=\partial\bm E/\partial t$,
$\ddot{\bm E}=\partial^2\bm E/\partial t^2$ for brevity, we find
\begin{align*}
  \frac{\partial}{\partial t}\bm a(\bm k)
  &= \frac{e^{i\omega t}}{2}\int\frac{\dd^3r}{(2\pi)^{3/2}}\,
     e^{-i\bm k\cdot\bm r}\left\{\dot{\bm E}+\frac{i}{\omega}\,\ddot{\bm E}
     + i\omega\,\bm E - \dot{\bm E}\right\}\\
  &= \frac{i\,e^{i\omega t}}{2\omega}\int\frac{\dd^3r}{(2\pi)^{3/2}}\,
     e^{-i\bm k\cdot\bm r}\,\bigl\{\ddot{\bm E}+\omega^2\bm E\bigr\}\\
  &= \frac{i\,e^{i\omega t}}{2\omega}\left[\frac{\partial^2}{\partial t^2}
     \tilde{\bm E}(\bm k,t)+\omega^2\tilde{\bm E}(\bm k,t)\right] = 0 ,
\end{align*}
because of \eqref{L02:eq:FT-b} and \eqref{L02:eq:oscillator}. (In the first
line, the two terms $\pm\dot{\bm E}$ cancel.)

\begin{remark}
\origpage{8}
The amplitude $\bm a(\bm k)$ defined by \eqref{L02:eq:a-t} is a
\textsc{non-local} quantity, because it depends on the field
$\bm E(\bm r,t)$ and on its time derivative evaluated at \emph{all} points
of space.
\end{remark}

Now, substituting \eqref{L02:eq:solution-a} into \eqref{L02:eq:FT-a}, we
obtain
\begin{equation*}
  \bm E(\bm r,t) = \int_{\R^3}\frac{\dd^3k}{(2\pi)^{3/2}}\;
  \bm a(\bm k)\,e^{i(\bm k\cdot\bm r-\omega t)}
  + \underbrace{\int_{\R^3}\frac{\dd^3k}{(2\pi)^{3/2}}\;
  \bm a^*(-\bm k)\,e^{i(\bm k\cdot\bm r+\omega t)}}_{\text{here we change
  variables, }\bm k\to-\bm k} ,
\end{equation*}
so that
\begin{equation}\label{L02:eq:E-expansion}
  \bm E(\bm r,t) = \int_{\R^3}\frac{\dd^3k}{(2\pi)^{3/2}}
  \left\{\bm a(\bm k)\,e^{i(\bm k\cdot\bm r-\omega t)}
  + \bm a^*(\bm k)\,e^{-i(\bm k\cdot\bm r-\omega t)}\right\} .
\end{equation}
The field is a superposition of plane waves; the first term contains the
\emph{positive-frequency} part ($e^{-i\omega t}$), the second its complex
conjugate.

\section{The magnetic field}\label{L02:sec:magnetic}
\origpage{9}
All these steps can be repeated for the magnetic field $\bm B(\bm r,t)$,
thus obtaining
\begin{equation}\label{L02:eq:B-expansion}
  \bm B(\bm r,t) = \frac1c\int_{\R^3}\frac{\dd^3k}{(2\pi)^{3/2}}
  \left\{\bm b(\bm k)\,e^{i(\bm k\cdot\bm r-\omega t)}
  + \bm b^*(\bm k)\,e^{-i(\bm k\cdot\bm r-\omega t)}\right\} ,
\end{equation}
where
\begin{equation}\label{L02:eq:b-t}
  \bm b(\bm k) = \frac c2\int\frac{\dd^3r}{(2\pi)^{3/2}}
  \left[\bm B(\bm r,t)+\frac{i}{\omega}\,
  \frac{\partial\bm B(\bm r,t)}{\partial t}\right]
  e^{-i(\bm k\cdot\bm r-\omega t)} ,
\end{equation}
with $\bm k\cdot\bm b(\bm k)=0$. (The factor $1/c$ is introduced so that
$\bm b$ has the same physical dimensions as $\bm a$.)
Substituting \eqref{L02:eq:E-expansion} and \eqref{L02:eq:B-expansion} into
both \eqref{L02:eq:maxwell-c} and \eqref{L02:eq:maxwell-d}, and using, for a
constant vector $\bm v$,
\begin{align}
  \nabla\times\bigl[\bm v\,e^{i\bm k\cdot\bm r}\bigr]
  &= \hat{\bm e}_k\,\epsilon_{klm}\,\frac{\partial}{\partial x_l}
     \bigl(v_m\,e^{i\bm k\cdot\bm r}\bigr)
   = \hat{\bm e}_k\,\epsilon_{klm}\,(ik_l)\,v_m\,e^{i\bm k\cdot\bm r}
   \notag\\
  &= i\,(\bm k\times\bm v)\,e^{i\bm k\cdot\bm r} , \label{L02:eq:curl-plane}
\end{align}
where $\hat{\bm e}_k$ ($k=1,2,3$) are the Cartesian unit vectors and we use
\emph{Einstein's summation convention}: a repeated index must be summed, as
in $u_jv_j=\sum_{j=1}^3u_jv_j$. We find that $\bm a(\bm k)$ and $\bm b(\bm k)$
are not independent, and satisfy the two (equivalent) relations
\origpage{10}
\begin{subequations}\label{L02:eq:ab}
\begin{align}
  \frac{1}{|\bm k|}\,\bm k\times\bm a(\bm k) - \bm b(\bm k) &= 0 ,
    \label{L02:eq:ab-a}\\
  \bm a(\bm k) + \frac{1}{|\bm k|}\,\bm k\times\bm b(\bm k) &= 0 .
    \label{L02:eq:ab-b}
\end{align}
\end{subequations}
Indeed, the coefficients of $e^{i(\bm k\cdot\bm r-\omega t)}$ in
\eqref{L02:eq:maxwell-c} give $i\bm k\times\bm a=i\omega\bm b/c$, and in
\eqref{L02:eq:maxwell-d} they give $i\bm k\times\bm b/c=-i\omega\bm a/c^2$;
with $\omega=c|\bm k|$ these are \eqref{L02:eq:ab-a} and
\eqref{L02:eq:ab-b}. Note that \eqref{L02:eq:ab} automatically implies
\begin{equation}\label{L02:eq:ab-transverse}
  \bm k\cdot\bm a(\bm k) = 0 = \bm k\cdot\bm b(\bm k) .
\end{equation}
From \eqref{L02:eq:ab-a} we write
\begin{equation}\label{L02:eq:b-ka}
  \bm b(\bm k) = \hat{\bm k}\times\bm a(\bm k) ,
\end{equation}
where here and hereafter the caret symbol \enquote{$\,\hat{}\,$} on a vector
means that the vector has unit norm:
\begin{equation*}
  \hat{\bm k} = \frac{\bm k}{|\bm k|} \quad\Longrightarrow\quad
  \hat{\bm k}\cdot\hat{\bm k} = 1 .
\end{equation*}
This symbol should not be confused with the same symbol used to denote
quantum operators. (Using \eqref{L02:eq:b-ka}, $\hat{\bm k}\times\bm b
=\hat{\bm k}(\hat{\bm k}\cdot\bm a)-\bm a=-\bm a$, which is
\eqref{L02:eq:ab-b}: the two relations are indeed equivalent.)

\Cref{L02:eq:b-ka} shows that $\bm a(\bm k)$ and $\bm b(\bm k)$ are
orthogonal:
\begin{equation}\label{L02:eq:ab-orthogonal}
  \bm a(\bm k)\cdot\bm b(\bm k) = a_ib_i = a_i\,\epsilon_{imn}\,\hat k_m\,a_n
  = -\hat k_m\,\underbrace{\epsilon_{min}}_{\text{antisym.}}\,
    \underbrace{a_ia_n}_{\text{sym.}} = 0 .
\end{equation}

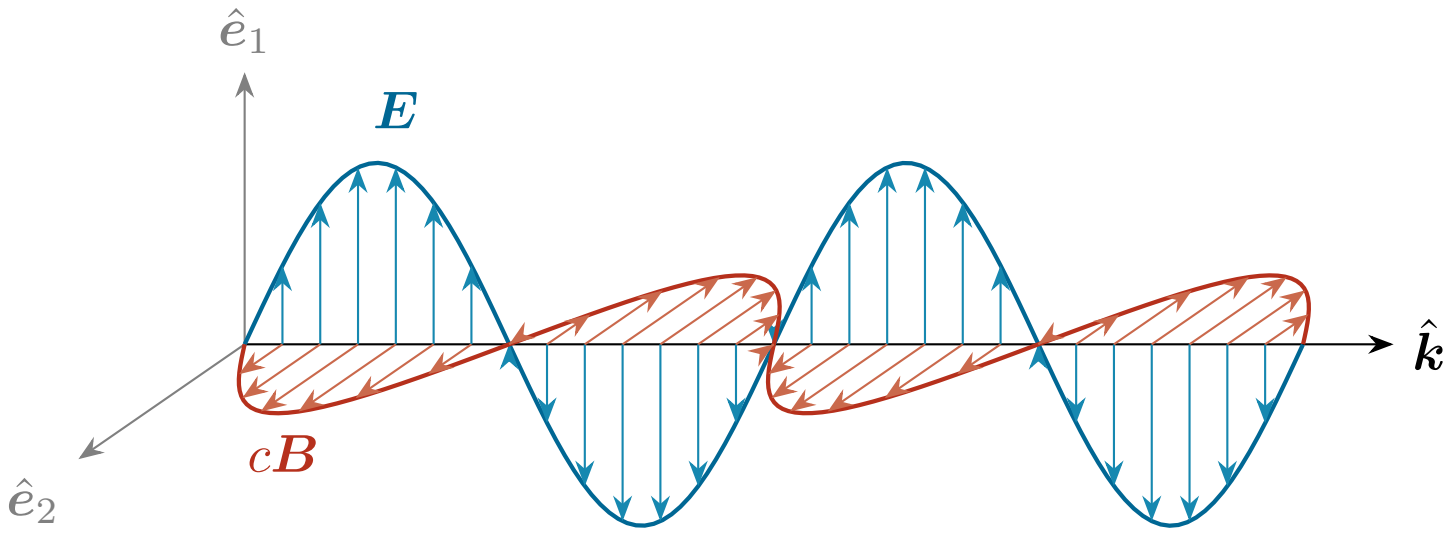
\begin{figure}[t]
\centering
\begin{tikzpicture}[>=Stealth, scale=1.0,
    x={(1cm,0cm)}, y={(0cm,1cm)}, z={(-0.55cm,-0.38cm)}]
  \draw[->] (0,0,0) -- (7.6,0,0) node[right] {$\hat{\bm k}$};
  \draw[->,gray] (0,0,0) -- (0,1.8,0) node[above] {$\hat{\bm e}_1$};
  \draw[->,gray] (0,0,0) -- (0,0,2.0) node[below left] {$\hat{\bm e}_2$};
  \draw[thick,MidnightBlue,domain=0:7,samples=120]
       plot (\x,{1.2*sin(deg(1.795*\x))},0);
  \foreach \xx in {0.25,0.5,...,6.75}{
    \pgfmathsetmacro{\yy}{1.2*sin(deg(1.795*\xx))}
    \draw[->,MidnightBlue!70,thin] (\xx,0,0) -- (\xx,\yy,0);
  }
  \draw[thick,BrickRed,domain=0:7,samples=120]
       plot (\x,0,{1.2*sin(deg(1.795*\x))});
  \foreach \xx in {0.25,0.5,...,6.75}{
    \pgfmathsetmacro{\zz}{1.2*sin(deg(1.795*\xx))}
    \draw[->,BrickRed!70,thin] (\xx,0,0) -- (\xx,0,\zz);
  }
  \node[MidnightBlue] at (1.0,1.55,0) {$\bm E$};
  \node[BrickRed] at (1.3,0,1.9) {$c\bm B$};
\end{tikzpicture}
\caption{A linearly polarized plane wave travelling along $\hat{\bm k}$, with
$\bm a(\bm k)$ parallel to $\hat{\bm e}_1$. The electric field (blue)
oscillates along $\hat{\bm e}_1$, the magnetic field (red) along
$\hat{\bm e}_2=\hat{\bm k}\times\hat{\bm e}_1$, in phase and with
$|c\bm B|=|\bm E|$, as required by $\bm b=\hat{\bm k}\times\bm a$.}
\label{L02:fig:planewave}
\end{figure}

\begin{remark}
Since $\bm a$ and $\bm b$ are complex, \eqref{L02:eq:ab-orthogonal} is a
statement about the bilinear product $\bm a\cdot\bm b$, without complex
conjugation. The Hermitian product $\bm a^*\cdot\bm b$ need not vanish: for
circular polarization, $\bm a\propto(\hat{\bm e}_1+i\hat{\bm e}_2)/\sqrt2$
(see \cref{L02:sec:polarization}), one finds $\bm b=-i\bm a$, so that
$\bm a\cdot\bm b=0$ but $\bm a^*\cdot\bm b=-i|\bm a|^2$. The physical content
of \eqref{L02:eq:b-ka} is that for every plane wave the \emph{real} fields
satisfy $\bm B=\hat{\bm k}\times\bm E/c$: the vectors $\bm E$, $\bm B$ and
$\bm k$ are mutually orthogonal and form a right-handed triad, with
$|\bm B|=|\bm E|/c$ (\cref{L02:fig:planewave}).
\end{remark}

\section{The polarization basis}\label{L02:sec:polarization}
\origpage{11}
Therefore it is convenient to attach to each wave vector $\bm k$ a
\enquote{local} Cartesian frame, whose axes are parallel to the three unit
vectors
\begin{equation*}
  \hat{\bm e}_1(\hat{\bm k}) , \qquad \hat{\bm e}_2(\hat{\bm k})
  \qquad\text{and}\qquad \hat{\bm e}_3(\hat{\bm k})\equiv\hat{\bm k} ,
\end{equation*}
such that
\begin{equation}\label{L02:eq:frame}
  \hat{\bm e}_a(\hat{\bm k})\cdot\hat{\bm e}_b(\hat{\bm k}) = \delta_{ab} ,
  \qquad
  \hat{\bm e}_a(\hat{\bm k})\times\hat{\bm e}_b(\hat{\bm k})
  = \epsilon_{abc}\,\hat{\bm e}_c(\hat{\bm k}) ,
\end{equation}
with $a,b,c=1,2,3$; see \cref{L02:fig:frame}.
A simple, practical way to build the basis
$\{\hat{\bm e}_1(\hat{\bm k}),\hat{\bm e}_2(\hat{\bm k}),
\hat{\bm e}_3(\hat{\bm k})\}$ is to take an arbitrary unit vector
$\hat{\bm n}$ not parallel to $\hat{\bm k}$, $|\hat{\bm n}\cdot\hat{\bm k}|<1$,
and define
\begin{equation}\label{L02:eq:frame-construction}
  \hat{\bm e}_2(\hat{\bm k}) = \frac{\hat{\bm n}\times\hat{\bm k}}
  {|\hat{\bm n}\times\hat{\bm k}|} , \qquad
  \hat{\bm e}_1(\hat{\bm k}) = \hat{\bm e}_2(\hat{\bm k})\times
  \hat{\bm e}_3(\hat{\bm k}) .
\end{equation}
(No single choice of $\hat{\bm n}$ works for \emph{all} directions: the
construction fails for $\hat{\bm k}=\pm\hat{\bm n}$. This is unavoidable,
because a continuous field of unit vectors tangent to the sphere of
directions does not exist (the \enquote{hairy ball} theorem). In practice
this is harmless, since a single direction has zero measure in the
integrals over $\bm k$.)

\begin{figure}[t]
\centering
\begin{tikzpicture}[>=Stealth, x={(1cm,0cm)}, y={(0cm,1cm)},
                    z={(0.55cm,0.40cm)}, scale=1.25]
  \fill[MidnightBlue!8] (0,-1.3,-1.3) -- (0,1.6,-1.3) -- (0,1.6,1.9)
        -- (0,-1.3,1.9) -- cycle;
  \draw[MidnightBlue!40] (0,-1.3,-1.3) -- (0,1.6,-1.3) -- (0,1.6,1.9)
        -- (0,-1.3,1.9) -- cycle;
  \draw[->,thick] (0,0,0) -- (3.2,0,0) node[right]
        {$\hat{\bm k}=\hat{\bm e}_3(\hat{\bm k})$};
  \draw[->,thick] (0,0,0) -- (0,1.45,0) node[above left]
        {$\hat{\bm e}_2(\hat{\bm k})$};
  \draw[->,thick] (0,0,0) -- (0,0,1.75) node[above right]
        {$\hat{\bm e}_1(\hat{\bm k})$};
  \draw[->,BrickRed,thick] (0,0,0) -- (0,0.9,1.2) node[right=2pt]
        {$\bm a(\bm k)$};
  \node[MidnightBlue,font=\small,anchor=west] at (0,-1.15,-1.2)
        {plane $\perp\hat{\bm k}$};
\end{tikzpicture}
\caption{The local frame attached to the wave vector $\bm k$. The unit
vectors $\hat{\bm e}_1(\hat{\bm k})$ and $\hat{\bm e}_2(\hat{\bm k})$ span
the plane perpendicular to $\hat{\bm k}$ (shaded), in which the transverse
amplitudes $\bm a(\bm k)$ and $\bm b(\bm k)$ lie (the real part of
$\bm a(\bm k)$ is drawn). The frame is right-handed:
$\hat{\bm e}_1\times\hat{\bm e}_2=\hat{\bm k}$; in the perspective of the
drawing $\hat{\bm e}_1$ points into the page.}
\label{L02:fig:frame}
\end{figure}

\origpage{12}
Since $\hat{\bm k}\cdot\bm a(\bm k)=0=\hat{\bm k}\cdot\bm b(\bm k)$ and
$\hat{\bm k}=\hat{\bm e}_3(\hat{\bm k})$, we can write
\begin{equation}\label{L02:eq:a-components}
  \bm a(\bm k) = a_1(\bm k)\,\hat{\bm e}_1(\hat{\bm k})
  + a_2(\bm k)\,\hat{\bm e}_2(\hat{\bm k}) ,
\end{equation}
where $a_\alpha(\bm k)=\hat{\bm e}_\alpha(\hat{\bm k})\cdot\bm a(\bm k)$
$(\alpha=1,2)$.
Then \eqref{L02:eq:b-ka} gives
\begin{align}
  \bm b(\bm k) &\equiv b_1(\bm k)\,\hat{\bm e}_1(\hat{\bm k})
     + b_2(\bm k)\,\hat{\bm e}_2(\hat{\bm k})
     \qquad\text{(by definition)} \label{L02:eq:b-components}\\
  &= \hat{\bm e}_3(\hat{\bm k})\times\bm a(\bm k)
   = a_1(\bm k)\,\underbrace{\hat{\bm e}_3(\hat{\bm k})\times
     \hat{\bm e}_1(\hat{\bm k})}_{=\,\hat{\bm e}_2(\hat{\bm k})}
   + a_2(\bm k)\,\underbrace{\hat{\bm e}_3(\hat{\bm k})\times
     \hat{\bm e}_2(\hat{\bm k})}_{=\,-\hat{\bm e}_1(\hat{\bm k})} \notag\\
  &= -a_2(\bm k)\,\hat{\bm e}_1(\hat{\bm k})
     + a_1(\bm k)\,\hat{\bm e}_2(\hat{\bm k}) , \notag
\end{align}
that is,
\begin{equation}\label{L02:eq:b-a-components}
  \left\{\begin{aligned}
    b_1(\bm k) &= -a_2(\bm k) ,\\
    b_2(\bm k) &= a_1(\bm k) .
  \end{aligned}\right.
\end{equation}
The \enquote{local} frame and the corresponding components are thus a
convenient book-keeping device for the two independent polarization
degrees of freedom of each plane wave. A second, very useful choice, the
\emph{helicity} basis of circularly polarized unit vectors, is the subject
of \cref{L02:ex:helicity}.

\section{The energy of the field}\label{L02:sec:energy}
\origpage{14}
Substituting \eqref{L02:eq:a-components} and \eqref{L02:eq:b-components}
into \eqref{L02:eq:E-expansion} and \eqref{L02:eq:B-expansion} we get
\begin{subequations}\label{L02:eq:EB-modes}
\begin{align}
  \bm E(\bm r,t) &= \sum_{\alpha=1}^{2}\int\frac{\dd^3k}{(2\pi)^{3/2}}\;
    \hat{\bm e}_\alpha(\hat{\bm k})\,a_\alpha(\bm k)\,
    e^{i(\bm k\cdot\bm r-\omega t)} + \text{c.c.} , \label{L02:eq:E-modes}\\
  \bm B(\bm r,t) &= \frac1c\sum_{\beta=1}^{2}\int\frac{\dd^3k}{(2\pi)^{3/2}}\;
    \hat{\bm e}_\beta(\hat{\bm k})\,b_\beta(\bm k)\,
    e^{i(\bm k\cdot\bm r-\omega t)} + \text{c.c.} \label{L02:eq:B-modes}
\end{align}
\end{subequations}
Now we can calculate the \textsc{total energy} $U$ of the electromagnetic
field, defined by \citep{Jackson1999}
\begin{equation}\label{L02:eq:energy}
  U = \frac{\varepsilon_0}{2}\int\dd^3r\,\bigl[\bm E\cdot\bm E
  + c^2\,\bm B\cdot\bm B\bigr]
  \equiv \frac{\varepsilon_0}{2}\,\bigl(U_E+U_B\bigr) .
\end{equation}

\subsection{Calculation of \texorpdfstring{$U_E$}{UE}}
\origpage{15}
Inserting \eqref{L02:eq:E-modes} we have
\begin{equation}\label{L02:eq:UE-start}
  U_E = \int\dd^3r\;\bm E\cdot\bm E
  = \sum_{\alpha,\alpha'=1}^{2}\int\dd^3k\int\dd^3k'
    \int\frac{\dd^3r}{(2\pi)^{3}}\,
    \bigl(\#1+\#2\bigr)\cdot\bigl(\#3+\#4\bigr) ,
\end{equation}
where
\begin{alignat*}{2}
  \#1 &= \hat{\bm e}_\alpha(\hat{\bm k})\,a_\alpha(\bm k)\,
         e^{i(\bm k\cdot\bm r-\omega t)} , &\qquad
  \#2 &= \hat{\bm e}_\alpha(\hat{\bm k})\,a^*_\alpha(\bm k)\,
         e^{-i(\bm k\cdot\bm r-\omega t)} ,\\
  \#3 &= \hat{\bm e}_{\alpha'}(\hat{\bm k}')\,a_{\alpha'}(\bm k')\,
         e^{i(\bm k'\cdot\bm r-\omega' t)} , &\qquad
  \#4 &= \hat{\bm e}_{\alpha'}(\hat{\bm k}')\,a^*_{\alpha'}(\bm k')\,
         e^{-i(\bm k'\cdot\bm r-\omega' t)} ,
\end{alignat*}
we have defined $\omega'\equiv c|\bm k'|$, and the dot denotes the scalar
product of the two vectors $\#1+\#2$ and $\#3+\#4$. (The polarization
vectors are real, so complex conjugation does not act on them.) First, we
make the spatial integration, using
\begin{equation}\label{L02:eq:delta-r}
  \int\frac{\dd^3r}{(2\pi)^3}\;e^{i(\bm k\pm\bm k')\cdot\bm r}
  = \delta(\bm k\pm\bm k') ,
\end{equation}
which sets $\bm k'=\mp\bm k$ and therefore $\omega'=\omega$. Denoting
$I_{ij}\equiv\int\dd^3r\,(\#i\cdot\#j)/(2\pi)^3$, we find
\begin{align*}
  I_{13} &= e^{-i(\omega+\omega')t}\,a_\alpha(\bm k)\,a_{\alpha'}(\bm k')\,
     \hat{\bm e}_\alpha(\hat{\bm k})\cdot\hat{\bm e}_{\alpha'}(\hat{\bm k}')\,
     \delta(\bm k+\bm k')\\
  &= \delta(\bm k+\bm k')\,e^{-2i\omega t}\,a_\alpha(\bm k)\,
     a_{\alpha'}(-\bm k)\,\hat{\bm e}_\alpha(\hat{\bm k})\cdot
     \hat{\bm e}_{\alpha'}(-\hat{\bm k}) ,
\end{align*}
\origpage{16}
and, using \eqref{L02:eq:frame},
\begin{align*}
  I_{14} &= e^{-i(\omega-\omega')t}\,a_\alpha(\bm k)\,a^*_{\alpha'}(\bm k')\,
     \hat{\bm e}_\alpha(\hat{\bm k})\cdot\hat{\bm e}_{\alpha'}(\hat{\bm k}')\,
     \delta(\bm k-\bm k')\\
  &= \delta(\bm k-\bm k')\,a_\alpha(\bm k)\,a^*_{\alpha'}(\bm k)\,
     \hat{\bm e}_\alpha(\hat{\bm k})\cdot\hat{\bm e}_{\alpha'}(\hat{\bm k})
   = \delta_{\alpha\alpha'}\,\delta(\bm k-\bm k')\,a_\alpha(\bm k)\,
     a^*_\alpha(\bm k) .
\end{align*}
In the same way we obtain
\begin{align*}
  I_{23} &= \delta_{\alpha\alpha'}\,\delta(\bm k-\bm k')\,a^*_\alpha(\bm k)\,
     a_\alpha(\bm k) ,\\
  I_{24} &= \delta(\bm k+\bm k')\,e^{2i\omega t}\,a^*_\alpha(\bm k)\,
     a^*_{\alpha'}(-\bm k)\,\hat{\bm e}_\alpha(\hat{\bm k})\cdot
     \hat{\bm e}_{\alpha'}(-\hat{\bm k}) .
\end{align*}
For $U_B$ the results are the same, with the caveat of replacing
$a_\alpha(\bm k)$ with $b_\alpha(\bm k)$ (the factor $c^2$ in
\eqref{L02:eq:energy} cancels the factor $1/c^2$ coming from
\eqref{L02:eq:B-modes}).

\subsection{Sum of the electric and magnetic contributions}
\origpage{17 (missing)}
Integrating over $\bm k'$ with the delta functions and summing the four
contributions, we obtain
\begin{equation*}
  U_E = \sum_{\alpha=1}^{2}\int\dd^3k\,\bigl[a_\alpha(\bm k)\,a^*_\alpha(\bm k)
     + a^*_\alpha(\bm k)\,a_\alpha(\bm k)\bigr]
   + \int\dd^3k\,\Bigl\{e^{-2i\omega t}\,T_a(\bm k) + \text{c.c.}\Bigr\},
\end{equation*}
where, since $\sum_\alpha a_\alpha(\pm\bm k)\,\hat{\bm e}_\alpha(\pm\hat{\bm k})
=\bm a(\pm\bm k)$ by \eqref{L02:eq:a-components},
\begin{equation*}
  T_a(\bm k) \equiv \sum_{\alpha,\alpha'=1}^{2}a_\alpha(\bm k)\,
  a_{\alpha'}(-\bm k)\,\hat{\bm e}_\alpha(\hat{\bm k})\cdot
  \hat{\bm e}_{\alpha'}(-\hat{\bm k}) = \bm a(\bm k)\cdot\bm a(-\bm k) .
\end{equation*}
Similarly for $U_B$, with $a\to b$ and $T_b(\bm k)=\bm b(\bm k)\cdot
\bm b(-\bm k)$. By \eqref{L02:eq:b-a-components},
$\sum_\alpha b_\alpha b^*_\alpha=|a_2|^2+|a_1|^2=\sum_\alpha a_\alpha
a^*_\alpha$, so that the time-independent parts of $U_E$ and $U_B$ are equal,
and
\begin{align}
  U_E + U_B &= 2\sum_{\alpha=1}^{2}\int\dd^3k\,\bigl[a_\alpha(\bm k)\,
  a^*_\alpha(\bm k) + a^*_\alpha(\bm k)\,a_\alpha(\bm k)\bigr] \notag\\
  &\quad + \int\dd^3k\,\Bigl\{e^{-2i\omega t}\bigl[\bm a(\bm k)\cdot
  \bm a(-\bm k)+\bm b(\bm k)\cdot\bm b(-\bm k)\bigr] + \text{c.c.}\Bigr\}.
  \label{L02:eq:UEUB}
\end{align}
(We keep $a_\alpha a^*_\alpha+a^*_\alpha a_\alpha$ instead of
$2|a_\alpha|^2$: for numbers the two are equal, but after quantization, when
the amplitudes become non-commuting operators, this symmetric form is the
correct one.)

\paragraph{The time-dependent terms vanish.}
\origpage{18}
Now we note that, from \eqref{L02:eq:b-ka} applied to $\bm k$ and to
$-\bm k$, $\bm b(-\bm k)=(-\hat{\bm k})\times\bm a(-\bm k)$, and therefore
\begin{align*}
  \bm b(\bm k)\cdot\bm b(-\bm k)
  &= -\bigl[\hat{\bm k}\times\bm a(\bm k)\bigr]\cdot
     \bigl[\hat{\bm k}\times\bm a(-\bm k)\bigr]\\
  &= -(\hat{\bm k}\cdot\hat{\bm k})\;\bm a(\bm k)\cdot\bm a(-\bm k)
     + \bigl[\hat{\bm k}\cdot\bm a(-\bm k)\bigr]
       \bigl[\hat{\bm k}\cdot\bm a(\bm k)\bigr]\\
  &= -\,\bm a(\bm k)\cdot\bm a(-\bm k) ,
\end{align*}
because $\hat{\bm k}\cdot\hat{\bm k}=1$ and $\hat{\bm k}\cdot\bm a(\pm\bm k)=0$.
Hence the bracket in \eqref{L02:eq:UEUB} vanishes,
$\bm a(\bm k)\cdot\bm a(-\bm k)+\bm b(\bm k)\cdot\bm b(-\bm k)=0$. Here we
have used the identity
\begin{equation*}
  (\bm u_1\times\bm v_1)\cdot(\bm u_2\times\bm v_2)
  = (\bm u_1\cdot\bm u_2)(\bm v_1\cdot\bm v_2)
  - (\bm u_1\cdot\bm v_2)(\bm v_1\cdot\bm u_2) ,
\end{equation*}
with $\bm u_1=\bm u_2=\hat{\bm k}$, $\bm v_1=\bm a(\bm k)$ and
$\bm v_2=\bm a(-\bm k)$. Thus, the time-dependent terms sum to zero
(as they must: the energy of the free field is conserved), and inserting
\eqref{L02:eq:UEUB} into \eqref{L02:eq:energy} we get
\begin{equation}\label{L02:eq:U-a}
  U = \varepsilon_0\sum_{\alpha=1}^{2}\int\dd^3k\,
  \bigl[a_\alpha(\bm k)\,a^*_\alpha(\bm k)+a^*_\alpha(\bm k)\,a_\alpha(\bm k)
  \bigr] .
\end{equation}

\section{Normalized amplitudes}\label{L02:sec:normalized}
\origpage{19}
Before proceeding further, let us look at the physical dimensions in
\eqref{L02:eq:U-a}. By definition $[U]=\text{energy}$, and from
\eqref{L02:eq:energy} we get, denoting by $\mathcal E$ the dimension of an
electric field,
\begin{equation*}
  [U] = [\varepsilon_0]\,L^3\,\mathcal E^2
  \qquad\Longrightarrow\qquad
  [\varepsilon_0] = \frac{[U]}{L^3\,\mathcal E^2} .
\end{equation*}
Similarly, \eqref{L02:eq:U-a} gives $[U]=[\varepsilon_0]\,[\dd^3k]\,
[a_\alpha]^2=[\varepsilon_0]\,L^{-3}\,[a_\alpha]^2$. So, if we define
\begin{equation}\label{L02:eq:A-def}
  A_\alpha(\bm k) \equiv \sqrt{\frac{2\varepsilon_0}{\hbar\omega}}\;
  a_\alpha(\bm k) ,
\end{equation}
we have
\begin{equation*}
  [U] = [\varepsilon_0]\,[\dd^3k]\,\frac{[\hbar\omega]}{[\varepsilon_0]}\,
  [A_\alpha]^2
  \quad\Longleftrightarrow\quad
  1 = [\dd^3k]\,[A_\alpha]^2
\end{equation*}
\origpage{20}
(since $[\hbar\omega]=[U]$), that is
\begin{equation}\label{L02:eq:A-dim}
  [A_\alpha] = L^{3/2} .
\end{equation}
This is consistent with the commutation relation \eqref{L02:eq:commutator}
below, because the three-dimensional delta function $\delta(\bm k-\bm k')$
has the dimensions of $1/[\dd^3k]=L^3$.

Substituting \eqref{L02:eq:A-def} into \eqref{L02:eq:U-a} gives
\begin{equation*}
  U = \varepsilon_0\sum_{\alpha=1}^{2}\int\dd^3k\,
  \frac{\hbar\omega}{2\varepsilon_0}\,
  \bigl[A_\alpha(\bm k)\,A^*_\alpha(\bm k)+A^*_\alpha(\bm k)\,A_\alpha(\bm k)
  \bigr] ,
\end{equation*}
that is,
\begin{equation}\label{L02:eq:U-A}
  U = \sum_{\alpha=1}^{2}\int\dd^3k\;\frac{\hbar\omega}{2}\,
  \bigl[A_\alpha(\bm k)\,A^*_\alpha(\bm k)+A^*_\alpha(\bm k)\,A_\alpha(\bm k)
  \bigr] .
\end{equation}
Substituting \eqref{L02:eq:A-def} into \eqref{L02:eq:E-modes} we get
\begin{align}
  \bm E(\bm r,t) &= \sum_{\alpha=1}^{2}\int\frac{\dd^3k}{(2\pi)^{3/2}}\;
    \hat{\bm e}_\alpha(\hat{\bm k})\sqrt{\frac{\hbar\omega}{2\varepsilon_0}}
    \Bigl[A_\alpha(\bm k)\,e^{i(\bm k\cdot\bm r-\omega t)}+\text{c.c.}\Bigr]
    \notag\\
  &= \frac{1}{\sqrt{\varepsilon_0(2\pi)^3}}\sum_{\alpha=1}^{2}\int\dd^3k
    \left(\frac{\hbar\omega}{2}\right)^{1/2}\hat{\bm e}_\alpha(\hat{\bm k})
    \notag\\
  &\qquad\times\Bigl[A_\alpha(\bm k)\,e^{i(\bm k\cdot\bm r-\omega t)}
    + A^*_\alpha(\bm k)\,e^{-i(\bm k\cdot\bm r-\omega t)}\Bigr] .
    \label{L02:eq:E-A}
\end{align}
Similarly, by \eqref{L02:eq:B-modes} and \eqref{L02:eq:b-ka}, i.e.\
$\sum_\beta\hat{\bm e}_\beta b_\beta=\hat{\bm k}\times\sum_\alpha
\hat{\bm e}_\alpha a_\alpha$,
\begin{multline}\label{L02:eq:B-A}
  \bm B(\bm r,t) = \frac{1}{c\sqrt{\varepsilon_0(2\pi)^3}}
  \sum_{\alpha=1}^{2}\int\dd^3k\left(\frac{\hbar\omega}{2}\right)^{1/2}
  \bigl[\hat{\bm k}\times\hat{\bm e}_\alpha(\hat{\bm k})\bigr]\\
  \times\Bigl[A_\alpha(\bm k)\,e^{i(\bm k\cdot\bm r-\omega t)}
  + A^*_\alpha(\bm k)\,e^{-i(\bm k\cdot\bm r-\omega t)}\Bigr] .
\end{multline}

\origpage{21}
We remark that the definition \eqref{L02:eq:A-def} is arbitrary, and we have
chosen $\hbar\omega$ as unit of energy by analogy with the harmonic
oscillator, where $\hbar\omega$ is the \enquote{natural} unit of energy
(Lecture~1). The factor $2$ in the square root is there because it permits
to rewrite \eqref{L02:eq:U-A} as
\begin{equation}\label{L02:eq:U-A2}
  U = \sum_{\alpha=1}^{2}\int\dd^3k\;\hbar\omega\,|A_\alpha(\bm k)|^2 ,
\end{equation}
so that $|A_\alpha(\bm k)|^2\,\dd^3k$ plays the role of a number of quanta
of energy $\hbar\omega$.

\section{Quantization}\label{L02:sec:quantization}
In the canonical field quantization, the amplitudes
\begin{equation*}
  A_\alpha(\bm k) ,\quad A^*_\alpha(\bm k) \qquad
  (\alpha=1,2;\ \bm k\in\R^3)
\end{equation*}
are replaced by the operators
\begin{equation*}
  \hat A_\alpha(\bm k) ,\quad \hat A^\dagger_\alpha(\bm k) .
\end{equation*}
These operators are \textsc{postulated} to satisfy the \textsc{bosonic}
commutation relations
\begin{subequations}\label{L02:eq:commutator}
\begin{align}
  \bigl[\hat A_\alpha(\bm k),\hat A^\dagger_{\alpha'}(\bm k')\bigr]
    &= \delta_{\alpha\alpha'}\,\delta(\bm k-\bm k') ,
    \label{L02:eq:commutator-a}\\
  \bigl[\hat A_\alpha(\bm k),\hat A_{\alpha'}(\bm k')\bigr]
    &= 0 = \bigl[\hat A^\dagger_\alpha(\bm k),\hat A^\dagger_{\alpha'}(\bm k')
    \bigr] . \label{L02:eq:commutator-b}
\end{align}
\end{subequations}
\origpage{22}
Therefore, the energy $U$ in \eqref{L02:eq:U-A} is replaced by the
Hamiltonian $\hat H$ defined by
\begin{equation}\label{L02:eq:H}
  \hat H = \sum_{\alpha=1}^{2}\int_{\R^3}\dd^3k\;\frac{\hbar\omega}{2}
  \Bigl[\hat A_\alpha(\bm k)\,\hat A^\dagger_\alpha(\bm k)
  + \hat A^\dagger_\alpha(\bm k)\,\hat A_\alpha(\bm k)\Bigr] ,
\end{equation}
and the electric field $\bm E(\bm r,t)$ in \eqref{L02:eq:E-A} becomes the
operator
\begin{equation}\label{L02:eq:E-op}
\begin{aligned}
  \hat{\bm E}(\bm r,t) &= \frac{1}{\sqrt{\varepsilon_0(2\pi)^3}}
  \sum_{\alpha=1}^{2}\int_{\R^3}\dd^3k\left(\frac{\hbar\omega}{2}\right)^{1/2}
  \hat{\bm e}_\alpha(\hat{\bm k})\\
  &\qquad\times\Bigl[\hat A_\alpha(\bm k)\,e^{i(\bm k\cdot\bm r-\omega t)}
  + \hat A^\dagger_\alpha(\bm k)\,e^{-i(\bm k\cdot\bm r-\omega t)}\Bigr] .
\end{aligned}
\end{equation}
In the same way, \eqref{L02:eq:B-A} gives the magnetic field operator
$\hat{\bm B}(\bm r,t)$, with $\hat{\bm k}\times\hat{\bm e}_\alpha(\hat{\bm k})$
in place of $\hat{\bm e}_\alpha(\hat{\bm k})$ and an extra factor $1/c$.

\begin{remark}
By \eqref{L02:eq:commutator-a}, $\hat A_\alpha(\bm k)\hat A^\dagger_\alpha(\bm k)
=\hat A^\dagger_\alpha(\bm k)\hat A_\alpha(\bm k)+\delta(\bm 0)$, so that
\begin{equation*}
  \hat H = \sum_{\alpha=1}^{2}\int\dd^3k\;\hbar\omega\,
  \hat A^\dagger_\alpha(\bm k)\hat A_\alpha(\bm k)
  + \sum_{\alpha=1}^{2}\int\dd^3k\;\frac{\hbar\omega}{2}\,\delta(\bm 0) .
\end{equation*}
The second term, the zero-point energy of infinitely many oscillators, is
an infinite constant. It has no effect on the dynamics and is usually
removed by replacing $\hat H$ with its normally ordered form
(Lecture~1), $\no{\hat H}=\sum_\alpha\int\dd^3k\,\hbar\omega\,
\hat A^\dagger_\alpha(\bm k)\hat A_\alpha(\bm k)$, whose vacuum expectation
value vanishes.
\end{remark}

\section{Intuitive justification, I: the Heisenberg equation}
\label{L02:sec:justification1}
We recall that the Hamiltonian of $N$ \emph{uncoupled} harmonic oscillators
is given by the sum of the Hamiltonians of the individual oscillators, that is
\begin{equation}\label{L02:eq:H-N}
  \hat H = \sum_{n=1}^{N}\hat H_n
  = \sum_{n=1}^{N}\frac{\hbar\omega_n}{2}\,\bigl(\ah_n\ad_n+\ad_n\ah_n\bigr) .
\end{equation}
This expression is very similar to \eqref{L02:eq:U-A}; therefore we make the
ansatz that the amplitudes $A_\alpha(\bm k)$, $A^*_\alpha(\bm k)$ should
somehow correspond to the operators $\ah_n$, $\ad_n$. We want to determine
such a correspondence. First, we note that
\begin{equation}\label{L02:eq:an-comm}
  [\ah_n,\ad_m] = \delta_{nm} .
\end{equation}
\origpage{23}
Next, using the commutator rule
\begin{equation*}
  [\hat A,\hat B\hat C] = [\hat A,\hat B]\,\hat C + \hat B\,[\hat A,\hat C] ,
\end{equation*}
we calculate, for $j=1,\dots,N$,
\begin{equation*}
  [\ah_j,\hat H] = \sum_{n=1}^{N}\frac{\hbar\omega_n}{2}\Bigl\{
  [\ah_j,\ah_n\ad_n] + [\ah_j,\ad_n\ah_n]\Bigr\},
\end{equation*}
where
\begin{equation*}
  [\ah_j,\ah_n\ad_n] = \ah_n\,[\ah_j,\ad_n] = \delta_{jn}\,\ah_n ,
  \qquad
  [\ah_j,\ad_n\ah_n] = [\ah_j,\ad_n]\,\ah_n = \delta_{jn}\,\ah_n .
\end{equation*}
Therefore
\begin{equation}\label{L02:eq:aj-H}
  [\ah_j,\hat H] = \sum_{n=1}^{N}\frac{\hbar\omega_n}{2}\,2\delta_{jn}\,\ah_n
  = \hbar\omega_j\,\ah_j .
\end{equation}
(Equivalently, the Heisenberg equation $\dd\ah_j/\dd t=(i/\hbar)[\hat H,
\ah_j]=-i\omega_j\ah_j$ gives $\ah_j(t)=\ah_j\,e^{-i\omega_jt}$: the
correct harmonic time dependence.)

Now, let us pass from amplitudes to operators according to
\begin{equation*}
  \bigl\{A_\alpha(\bm k),A^*_\alpha(\bm k)\bigr\} \;\longrightarrow\;
  \bigl\{\hat A_\alpha(\bm k),\hat A^\dagger_\alpha(\bm k)\bigr\},
\end{equation*}
where the operators are supposed to satisfy, by analogy with the algebra of
the harmonic oscillator,
\begin{subequations}\label{L02:eq:ansatz}
\begin{align}
  \bigl[\hat A_\alpha(\bm k),\hat A^\dagger_{\alpha'}(\bm k')\bigr]
    &= \eta_{\alpha\alpha'}\,f(\bm k,\bm k') , \label{L02:eq:ansatz-a}\\
  \bigl[\hat A_\alpha(\bm k),\hat A_{\alpha'}(\bm k')\bigr]
    &= 0 = \bigl[\hat A^\dagger_\alpha(\bm k),\hat A^\dagger_{\alpha'}(\bm k')
    \bigr] , \label{L02:eq:ansatz-b}
\end{align}
\end{subequations}
\origpage{24}
where $\eta_{\alpha\alpha'}$ are four unknown coefficients, and
$f(\bm k,\bm k')$ is an unknown function (both are numbers, i.e.\ multiples
of the identity operator). We want to determine $\eta_{\alpha\alpha'}$ and
$f(\bm k,\bm k')$ by analogy with \eqref{L02:eq:aj-H}, that is by imposing
\begin{equation}\label{L02:eq:impose}
  \bigl[\hat A_\alpha(\bm k),\hat H\bigr] = \hbar\omega\,\hat A_\alpha(\bm k) ,
\end{equation}
where $\hat H$ is given by \eqref{L02:eq:H} and, as usual, $\omega=c|\bm k|$.
So, let us calculate \eqref{L02:eq:impose} using \eqref{L02:eq:ansatz}:
\begin{align}
  \bigl[\hat A_\alpha(\bm k),\hat H\bigr]
  &= \sum_{\alpha'=1}^{2}\int_{\R^3}\dd^3k'\,\frac{\hbar\omega'}{2}
     \Bigl\{\bigl[\hat A_\alpha(\bm k),\hat A_{\alpha'}(\bm k')
     \hat A^\dagger_{\alpha'}(\bm k')\bigr] \notag\\
  &\hspace{8em} + \bigl[\hat A_\alpha(\bm k),\hat A^\dagger_{\alpha'}(\bm k')
     \hat A_{\alpha'}(\bm k')\bigr]\Bigr\} \notag\\
  &= \sum_{\alpha'=1}^{2}\int_{\R^3}\dd^3k'\;\hbar\omega'\,
     f(\bm k,\bm k')\,\eta_{\alpha\alpha'}\,\hat A_{\alpha'}(\bm k') ,
     \label{L02:eq:A-H}
\end{align}
because, by \eqref{L02:eq:ansatz} and the commutator rule, each of the two
commutators in braces equals $\eta_{\alpha\alpha'}f(\bm k,\bm k')\,
\hat A_{\alpha'}(\bm k')$.
Now, we impose the condition \eqref{L02:eq:impose}:
\begin{equation}\label{L02:eq:condition}
  \sum_{\alpha'=1}^{2}\eta_{\alpha\alpha'}\int\dd^3k'\;\hbar\omega'\,
  f(\bm k,\bm k')\,\hat A_{\alpha'}(\bm k') = \hbar\omega\,\hat A_\alpha(\bm k) .
\end{equation}
\origpage{25}
This equality is satisfied if
\begin{equation}\label{L02:eq:eta-f}
  \eta_{\alpha\alpha'} = \delta_{\alpha\alpha'} \qquad\text{and}\qquad
  f(\bm k,\bm k') = \delta(\bm k-\bm k') .
\end{equation}
Substituting these values in \eqref{L02:eq:ansatz-a} we find the
commutation relations \eqref{L02:eq:commutator}.

\section{Intuitive justification, II: discretization}
\label{L02:sec:justification2}
\begin{figure}[t]
\centering
\begin{tikzpicture}[>=Stealth, scale=0.9]
  \foreach \i in {0,...,6}{\draw[gray!50] (\i*0.7,0) -- (\i*0.7,4.2);}
  \foreach \j in {0,...,6}{\draw[gray!50] (0,\j*0.7) -- (4.2,\j*0.7);}
  \fill[MidnightBlue!25] (2.8,2.1) rectangle (3.5,2.8);
  \draw[MidnightBlue,thick] (2.8,2.1) rectangle (3.5,2.8);
  \fill[MidnightBlue] (3.15,2.45) circle (1.6pt);
  \draw[->] (-0.3,-0.3) -- (4.8,-0.3) node[right] {$k_x$};
  \draw[->] (-0.3,-0.3) -- (-0.3,4.7) node[above] {$k_y$};
  \draw[->,thin] (-0.3,-0.3) -- node[pos=0.5,above left=-1pt] {$\bm k_n$}
       (3.1,2.4);
  \node[MidnightBlue,above right] at (3.5,2.8) {$\Delta_n^3$};
  \draw[decorate,decoration={brace,amplitude=3pt,mirror}]
       (2.8,1.95) -- (3.5,1.95) node[midway,below=3pt] {\small$\Delta_n$};
\end{tikzpicture}
\caption{Discretization of $\bm k$-space (a two-dimensional section is
shown): the integral over $\bm k$ is replaced by a sum over small cells of
side $\Delta_n$ and volume $\Delta_n^3$, centred at the wave vectors
$\bm k_n$. Each cell and each polarization correspond to one harmonic
oscillator.}
\label{L02:fig:cells}
\end{figure}
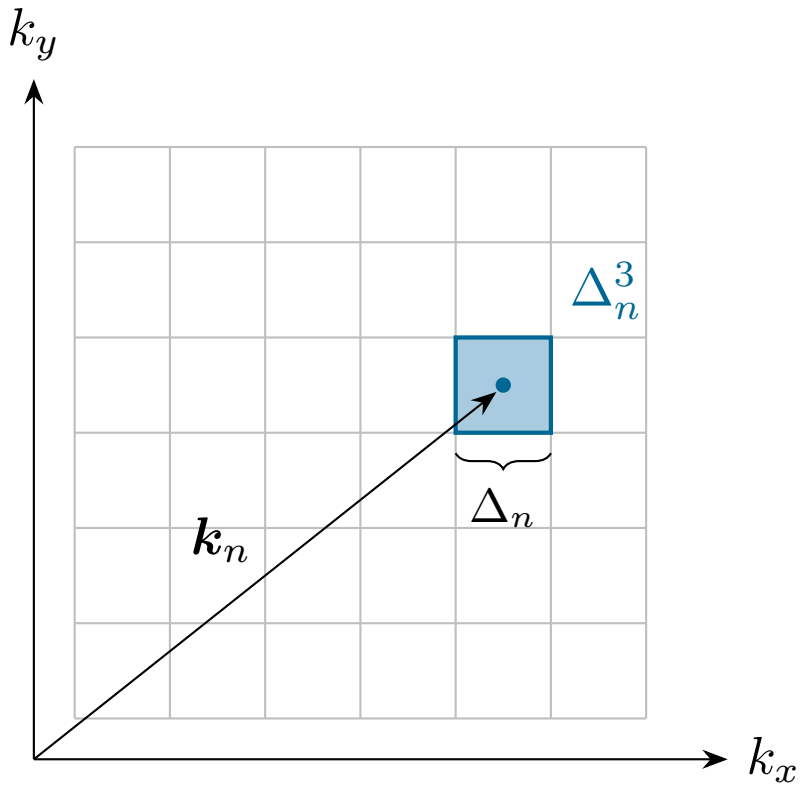

Consider again the energy $U$ in \eqref{L02:eq:U-A}. If the integral is
approximated by a sum over $N$ small cells of volume $\Delta_n^3$ centred
at the wave vectors $\bm k_n$ (\cref{L02:fig:cells}),
\begin{multline*}
  \sum_{\alpha=1}^{2}\int\dd^3k\;\frac{\hbar\omega}{2}\,
  \bigl[A_\alpha(\bm k)\,A^*_\alpha(\bm k)+A^*_\alpha(\bm k)\,A_\alpha(\bm k)
  \bigr]\\
  \simeq \sum_{\alpha=1}^{2}\sum_{n=1}^{N}\Delta_n^3\;
  \frac{\hbar\omega_n}{2}\,
  \bigl[A_\alpha(\bm k_n)\,A^*_\alpha(\bm k_n)+A^*_\alpha(\bm k_n)\,
  A_\alpha(\bm k_n)\bigr],
\end{multline*}
with $\omega_n=c|\bm k_n|$, we can rewrite
\begin{equation}\label{L02:eq:U-discrete}
  U \simeq \sum_{\alpha=1}^{2}\sum_{n=1}^{N}\frac{\hbar\omega_n}{2}\,
  \bigl[a_{n\alpha}\,a^*_{n\alpha}+a^*_{n\alpha}\,a_{n\alpha}\bigr] ,
\end{equation}
where we have defined the dimensionless amplitudes
\begin{equation}\label{L02:eq:a-discrete}
  a_{n\alpha} \equiv \Delta_n^{3/2}\,A_\alpha(\bm k_n) .
\end{equation}
(They are dimensionless because $[\Delta_n^3]=L^{-3}$ and
$[A_\alpha]=L^{3/2}$.) \Cref{L02:eq:U-discrete} is formally identical to
\eqref{L02:eq:H-N}, with one oscillator for each cell $n$ and each
polarization $\alpha$; therefore we quantize \eqref{L02:eq:U-discrete} by
\textsc{postulating}
\origpage{26}
\begin{equation}\label{L02:eq:discrete-quant}
  a_{n\alpha} \;\longrightarrow\; \ah_{n\alpha} ,
  \qquad\text{where}\qquad
  \bigl[\ah_{n\alpha},\ad_{m\beta}\bigr] = \delta_{\alpha\beta}\,\delta_{nm} .
\end{equation}
Substituting \eqref{L02:eq:a-discrete} into \eqref{L02:eq:discrete-quant},
with $A_\alpha(\bm k_n)\to\hat A_\alpha(\bm k_n)$, we find
\begin{equation}\label{L02:eq:A-discrete-comm}
  \bigl[\hat A_\alpha(\bm k_n),\hat A^\dagger_\beta(\bm k_m)\bigr]
  = \delta_{\alpha\beta}\,\frac{\delta_{nm}}{\Delta_n^3} .
\end{equation}
In the limit $N\to\infty$, $\Delta_n\to0$, with $\bm k_n\to\bm k$ and
$\bm k_m\to\bm k'$, we have (\cref{L02:ex:delta})
\begin{equation}\label{L02:eq:kronecker-dirac}
  \lim_{\substack{N\to\infty\\ \Delta_n\to0}}\frac{\delta_{nm}}{\Delta_n^3}
  = \delta(\bm k-\bm k') ,
\end{equation}
which is the three-dimensional version of the relation between Kronecker
and Dirac deltas found in Lecture~19. So we recover the quantization rule
\eqref{L02:eq:commutator}:
\begin{equation*}
  \bigl[\hat A_\alpha(\bm k_n),\hat A^\dagger_\beta(\bm k_m)\bigr]
  \;\xrightarrow[\substack{N\to\infty\\ \Delta_n\to0}]{}\;
  \bigl[\hat A_\alpha(\bm k),\hat A^\dagger_\beta(\bm k')\bigr]
  = \delta_{\alpha\beta}\,\delta(\bm k-\bm k') .
\end{equation*}
The operators $\ah_{n\alpha}$ describe the modes of a field confined in a
box (discrete modes), the operators $\hat A_\alpha(\bm k)$ the continuum of
modes of free space; the relation between the two descriptions, and the
use of continuum fields in quantum optics, are discussed in detail in
\citep{Blow1990}. For the quantization of the free field see also
\citep{MandelWolf1995,Loudon2000,CohenTannoudjiPhotons1989,%
BarnettRadmore1997,GreinerReinhardt1996}.

\section{Quadratures of the field}\label{L02:sec:quadratures}
\origpage{28}
The field operator \eqref{L02:eq:E-op} can be written as
\begin{equation}\label{L02:eq:E-op2}   
  \hat{\bm E}(\bm r,t) = \sum_{\alpha=1}^{2}\int_{\R^3}\frac{\dd^3k}{(2\pi)^{3/2}}
  \sqrt{\frac{\hbar\omega}{2\varepsilon_0}}\;\hat{\bm e}_\alpha(\hat{\bm k})\Bigl[
  \hat A_\alpha(\bm k)\,e^{i(\bm k\cdot\bm r-\omega t)}+\hat A^\dagger_\alpha(\bm k)\,
  e^{-i(\bm k\cdot\bm r-\omega t)}\Bigr] ,
\end{equation}
where
\begin{equation}\label{L02:eq:commutator2}   
  \bigl[\hat A_\alpha(\bm k),\hat A^\dagger_{\alpha'}(\bm k')\bigr] =
  \delta_{\alpha\alpha'}\,\delta(\bm k-\bm k') .
\end{equation}
By definition, we can write
\begin{equation}\label{L02:eq:Epm}   
  \hat{\bm E}(\bm r,t) = \hat{\bm E}^{(+)}(\bm r,t)+\hat{\bm E}^{(-)}(\bm r,t) ,
\end{equation}
where
\begin{subequations}\label{L02:eq:Eplus}   
\begin{align}
  \hat{\bm E}^{(+)}(\bm r,t) &= \sum_{\alpha=1}^{2}\int_{\R^3}\frac{\dd^3k}{(2\pi
  )^{3/2}}\sqrt{\frac{\hbar\omega}{2\varepsilon_0}}\;\hat{\bm e}_\alpha(\hat{\bm k})
  \,\hat A_\alpha(\bm k)\,e^{i(\bm k\cdot\bm r-\omega t)} ,\\
  \hat{\bm E}^{(-)}(\bm r,t) &= \bigl[\hat{\bm E}^{(+)}(\bm r,t)\bigr]^\dagger .
\end{align}
\end{subequations}
$\hat{\bm E}^{(+)}$ contains only annihilation operators and the
\emph{positive-frequency} factors $e^{-i\omega t}$; $\hat{\bm E}^{(-)}$ contains
only creation operators. This splitting is the basis of Glauber's theory of
photodetection, which we will meet in later lectures.

We define the phase
\begin{equation}\label{L02:eq:chi}   
  \chi \equiv \chi(\bm k;\bm r,t) = \omega t-\bm k\cdot\bm r ,
  \qquad\text{so that}\qquad \bm k\cdot\bm r-\omega t = \bm k\cdot\bm r-c|\bm k|t
  = -\chi ,
\end{equation}
and we look for two operators $\hat X_\alpha$, $\hat Y_\alpha$ such that
\begin{equation}\label{L02:eq:XYdef}   
  \frac1Z\Bigl[\hat A_\alpha(\bm k)\,e^{-i\chi}+\hat A^\dagger_\alpha(\bm k)\,e^{i\chi}
  \Bigr] \equiv \hat X_\alpha\cos\chi+\hat Y_\alpha\sin\chi ,
\end{equation}
where $Z>0$ is a constant.
\origpage{29}
To find $\hat X_\alpha$ and $\hat Y_\alpha$ we rewrite the left-hand side of
\eqref{L02:eq:XYdef} as
\begin{align*}
  &\frac1Z\Bigl\{\hat A_\alpha(\bm k)\bigl(\cos\chi-i\sin\chi\bigr)+\hat A^\dagger_\alpha
  (\bm k)\bigl(\cos\chi+i\sin\chi\bigr)\Bigr\}\\
  &\qquad= \cos\chi\,\Bigl\{\frac{\hat A_\alpha(\bm k)+\hat A^\dagger_\alpha(\bm k)}{Z}
    \Bigr\}+\sin\chi\,\Bigl\{\frac{\hat A_\alpha(\bm k)-\hat A^\dagger_\alpha(\bm k)}{
    iZ}\Bigr\} .
\end{align*}
So
\begin{equation*}
  \hat X_\alpha(\bm k) = \frac{\hat A_\alpha(\bm k)+\hat A^\dagger_\alpha(\bm k)}{Z}
  = \hat X^\dagger_\alpha(\bm k) , \qquad
  \hat Y_\alpha(\bm k) = \frac{\hat A_\alpha(\bm k)-\hat A^\dagger_\alpha(\bm k)}{iZ}
  = \hat Y^\dagger_\alpha(\bm k) :
\end{equation*}
both operators are Hermitian. By definition,
\begin{align*}
  \bigl[\hat X_\alpha(\bm k),\hat Y_{\alpha'}(\bm k')\bigr]
  &= \frac{1}{iZ^2}\bigl[\hat A_\alpha(\bm k)+\hat A^\dagger_\alpha(\bm k),\hat A_{\alpha'}
   (\bm k')-\hat A^\dagger_{\alpha'}(\bm k')\bigr]\\
  &= \frac{i}{Z^2}\Bigl\{\bigl[\hat A_\alpha(\bm k),\hat A^\dagger_{\alpha'}(\bm k')
   \bigr]+\bigl[\hat A_{\alpha'}(\bm k'),\hat A^\dagger_\alpha(\bm k)\bigr]\Bigr\}\\
  &= \frac{2i}{Z^2}\,\delta_{\alpha\alpha'}\,\delta(\bm k-\bm k')\,\Id .
\end{align*}
\origpage{30}
Remembering from Lecture~1 that $[\hat Q/q_0,\hat P/p_0]=i\Id$, it is convenient
to choose $Z=\sqrt2$, so that
\begin{equation}\label{L02:eq:XYcomm}   
  \bigl[\hat X_\alpha(\bm k),\hat Y_{\alpha'}(\bm k')\bigr] = i\,\delta_{\alpha
  \alpha'}\,\delta(\bm k-\bm k')\,\Id .
\end{equation}
Therefore,
\begin{equation}\label{L02:eq:XY}   
  \hat X_\alpha(\bm k) = \frac{\hat A_\alpha(\bm k)+\hat A^\dagger_\alpha(\bm k)}{
  \sqrt2} , \qquad
  \hat Y_\alpha(\bm k) = \frac{\hat A_\alpha(\bm k)-\hat A^\dagger_\alpha(\bm k)}{
  i\sqrt2} .
\end{equation}
For each mode $(\bm k,\alpha)$, $\hat X_\alpha(\bm k)$ and $\hat Y_\alpha(\bm k)$ play
the role of the dimensionless position and momentum of the corresponding
harmonic oscillator. Often, it is convenient to introduce the
\emph{generalized quadrature}
\begin{equation}\label{L02:eq:Xtheta}   
  \hat X_\alpha(\bm k;\theta) \equiv \frac{1}{\sqrt2}\Bigl[\hat A_\alpha(\bm k)\,
  e^{-i\theta}+\hat A^\dagger_\alpha(\bm k)\,e^{i\theta}\Bigr] , \qquad \theta\in\R .
\end{equation}
In this way,
\begin{equation}\label{L02:eq:Xtheta-special}   
  \hat X_\alpha(\bm k;0) = \hat X_\alpha(\bm k) , \qquad
  \hat X_\alpha\bigl(\bm k;\tfrac\pi2\bigr) = \hat Y_\alpha(\bm k) .
\end{equation}

\paragraph{The field in terms of quadratures.}
With $Z=\sqrt2$, \eqref{L02:eq:XYdef} gives $\hat A_\alpha e^{-i\chi}+\hat A^\dagger_\alpha
e^{i\chi}=\sqrt2\,(\hat X_\alpha\cos\chi+\hat Y_\alpha\sin\chi)$, so that
\eqref{L02:eq:E-op2} becomes
\begin{equation}\label{L02:eq:E-quad}
\begin{split}
  \hat{\bm E}(\bm r,t) &= \sum_{\alpha=1}^{2}\int_{\R^3}\frac{\dd^3k}{(2\pi)^{3/2}}
  \sqrt{\frac{\hbar\omega}{\varepsilon_0}}\;\hat{\bm e}_\alpha(\hat{\bm k})\\
  &\qquad\times\Bigl[\hat X_\alpha(\bm k)\cos(\omega t-\bm k\cdot\bm r)+\hat Y_\alpha(
  \bm k)\sin(\omega t-\bm k\cdot\bm r)\Bigr] .
\end{split}
\end{equation}
At a fixed point, each plane wave is the sum of two components that
oscillate $90^\circ$ out of phase, \enquote{in quadrature}, with amplitudes
$\hat X_\alpha(\bm k)$ and $\hat Y_\alpha(\bm k)$: this is the origin of the
name. Since \eqref{L02:eq:XYdef} with $Z=\sqrt2$ is $\hat X_\alpha(\bm k;\chi)$, we
can also write the bracket as $\hat X_\alpha(\bm k;\omega t-\bm k\cdot\bm r)$: the
free evolution simply rotates the quadrature angle at the rate $\omega$. The
operators \eqref{L02:eq:Xtheta} are the rotated quadratures studied in detail
in Lecture~11, where we find their eigenstates. They are the quantities
measured by balanced homodyne detection, the angle $\theta$ being fixed by the
phase of the local oscillator \citep{Loudon2000}.

\section{Exercises}\label{L02:sec:exercises}
\ifsolutions
Solutions are given in \cref{L02:sec:solutions}.
\fi

\begin{exercise}[Helicity basis]\label{L02:ex:helicity}
\origpage{13}
Rewrite \eqref{L02:eq:b-a-components} as
\begin{equation}\label{L02:eq:aMb}
  \begin{pmatrix}a_1\\ a_2\end{pmatrix}
  + M\begin{pmatrix}b_1\\ b_2\end{pmatrix} = 0 ,
  \qquad\text{where}\qquad
  M = \begin{pmatrix}0 & -1\\ 1 & 0\end{pmatrix}.
\end{equation}
\begin{enumerate}[label=(\arabic*)]
  \item Find the unitary matrix $U$ that diagonalizes $M$:
  \begin{equation*}
    UMU^\dagger = \begin{pmatrix}\lambda_+ & 0\\ 0 & \lambda_-\end{pmatrix}.
  \end{equation*}
  Calculate $\lambda_\pm$.
  \item Use this result to rewrite \eqref{L02:eq:aMb} as
  \begin{equation*}
    U\begin{pmatrix}a_1\\ a_2\end{pmatrix}
    + \bigl(UMU^\dagger\bigr)\,U\begin{pmatrix}b_1\\ b_2\end{pmatrix} = 0 .
  \end{equation*}
  Define
  \begin{equation*}
    \begin{pmatrix}a_+\\ a_-\end{pmatrix} = U\begin{pmatrix}a_1\\ a_2
    \end{pmatrix}, \qquad
    \begin{pmatrix}b_+\\ b_-\end{pmatrix} = U\begin{pmatrix}b_1\\ b_2
    \end{pmatrix}.
  \end{equation*}
  Then the equation above reads $a_\pm+\lambda_\pm b_\pm=0$.
  \item Find the complex-valued basis
  $\{\hat{\bm\epsilon}_+(\hat{\bm k}),\hat{\bm\epsilon}_-(\hat{\bm k}),
  \hat{\bm e}_3(\hat{\bm k})\}$ such that
  \begin{equation*}
    a_\sigma(\bm k) = \hat{\bm\epsilon}^*_\sigma(\hat{\bm k})\cdot\bm a(\bm k) ,
    \qquad
    b_\sigma(\bm k) = \hat{\bm\epsilon}^*_\sigma(\hat{\bm k})\cdot\bm b(\bm k) ,
    \qquad (\sigma=+,-).
  \end{equation*}
\end{enumerate}
\end{exercise}

\begin{exercise}[Kronecker and Dirac deltas]\label{L02:ex:delta}
\origpage{26}
Justify the validity of \eqref{L02:eq:kronecker-dirac}. \emph{Hint:} let
$f(\bm x)$ be any smooth function, which satisfies the trivial identity
$f(\bm x)=\int_{\R^3}\dd^3y\,\delta(\bm x-\bm y)\,f(\bm y)$, and approximate
the integral with a sum.
\end{exercise}

\begin{exercise}[Time dependence of the field operator]\label{L02:ex:heisenberg}
Using \eqref{L02:eq:commutator} and \eqref{L02:eq:H}, show that in the
Heisenberg picture $\hat A_\alpha(\bm k,t)=\hat A_\alpha(\bm k)\,
e^{-i\omega t}$, and hence that the time dependence written explicitly in
\eqref{L02:eq:E-op} is the correct one.
\end{exercise}

\begin{exercise}[Independence of the polarization basis]
\label{L02:ex:basis}
Define $\hat A_\sigma(\bm k)=\sum_\alpha\bigl[\hat{\bm\epsilon}^*_\sigma
(\hat{\bm k})\cdot\hat{\bm e}_\alpha(\hat{\bm k})\bigr]\hat A_\alpha(\bm k)$
$(\sigma=\pm)$ with the helicity vectors of \cref{L02:ex:helicity}. Show that
the operators $\hat A_\sigma(\bm k)$ satisfy the same commutation relations
\eqref{L02:eq:commutator}, and that $\hat H$ and $\hat{\bm E}$ have the same
form \eqref{L02:eq:H}, \eqref{L02:eq:E-op} with $\alpha\to\sigma$ and
$\hat{\bm e}_\alpha\to\hat{\bm\epsilon}_\sigma$.
\end{exercise}

\begin{exercise}[Rotated quadratures]\label{L02:ex:quad}
\begin{enumerate}[label=(\alph*)]
\item Show that $\hat X_\alpha(\bm k;\theta)=\hat X_\alpha(\bm k)\cos\theta+\hat Y_\alpha(
  \bm k)\sin\theta$, and that
  \begin{equation*}
    \bigl[\hat X_\alpha(\bm k;\theta),\hat X_{\alpha'}(\bm k';\theta+\tfrac\pi2)\bigr]
    = i\,\delta_{\alpha\alpha'}\,\delta(\bm k-\bm k')\,\Id .
  \end{equation*}
\item Using the result of \cref{L02:ex:heisenberg}, show that in the
  Heisenberg picture $\hat X_\alpha(\bm k;\theta)$ evolves into $\hat X_\alpha(\bm k;
  \theta+\omega t)$.
\end{enumerate}
\end{exercise}

\begin{exercise}[Quadrature fluctuations of a single mode]\label{L02:ex:fluct}
For a single mode, discretized as in \cref{L02:sec:justification2}, with
$[\ah,\ad]=1$ and $\hat X(\theta)=(\ah e^{-i\theta}+\ad e^{i\theta})/\sqrt2$, show
that in the number state $|n\rangle$
\begin{equation*}
  \langle n|\hat X(\theta)|n\rangle = 0 , \qquad \langle n|\hat X(\theta)^2|n\rangle =
  n+\frac12 ,
\end{equation*}
for every $\theta$. In particular, the vacuum has the same fluctuations, $\frac12$,
in all quadratures. Why must a single mode be used here?
\end{exercise}

\ifsolutions
\section{Solutions to the exercises}\label{L02:sec:solutions}

\paragraph{Exercise~\ref*{L02:ex:helicity}.}
(1) $M$ is real and antisymmetric, hence normal, with eigenvalues $\pm i$:
$M(1,i)^T/\sqrt2=-i\,(1,i)^T/\sqrt2$ and $M(1,-i)^T/\sqrt2=i\,(1,-i)^T/\sqrt2$.
The rows of $U$ are the complex conjugates of the normalized eigenvectors.
Choosing
\begin{equation*}
  U = \frac{1}{\sqrt2}\begin{pmatrix}1 & -i\\ 1 & i\end{pmatrix}
  \qquad\Longrightarrow\qquad
  UMU^\dagger = \begin{pmatrix}-i & 0\\ 0 & i\end{pmatrix},
  \qquad \lambda_\pm = \mp i .
\end{equation*}
(The opposite order of the rows gives $\lambda_\pm=\pm i$ and simply
exchanges the labels $+$ and $-$ below.)
(2) Then $a_\pm=(a_1\mp ia_2)/\sqrt2$, $b_\pm=(b_1\mp ib_2)/\sqrt2$ and
$a_\pm\mp ib_\pm=0$, i.e.\ $b_\pm=\mp i\,a_\pm$. Check:
$b_+=(-a_2-ia_1)/\sqrt2=-i(a_1-ia_2)/\sqrt2=-ia_+$.
(3) Since $a_\pm=(\hat{\bm e}_1\mp i\hat{\bm e}_2)\cdot\bm a/\sqrt2$, we need
$\hat{\bm\epsilon}^*_\pm=(\hat{\bm e}_1\mp i\hat{\bm e}_2)/\sqrt2$, i.e.
\begin{equation*}
  \hat{\bm\epsilon}_\pm(\hat{\bm k})
  = \frac{1}{\sqrt2}\bigl[\hat{\bm e}_1(\hat{\bm k})
    \pm i\,\hat{\bm e}_2(\hat{\bm k})\bigr],
  \qquad
  \hat{\bm\epsilon}^*_\sigma\cdot\hat{\bm\epsilon}_{\sigma'}=\delta_{\sigma\sigma'},
  \qquad
  \bm a = \sum_{\sigma=\pm}a_\sigma\,\hat{\bm\epsilon}_\sigma .
\end{equation*}
These are the circular polarization (helicity) vectors: a wave
$\hat{\bm\epsilon}_+e^{i(\bm k\cdot\bm r-\omega t)}+\text{c.c.}$ has an
electric field of constant length that rotates counterclockwise in the
$(\hat{\bm e}_1,\hat{\bm e}_2)$ plane when seen with the wave coming towards
the observer (positive helicity). They are eigenvectors of
$\hat{\bm k}\times$: $\hat{\bm k}\times\hat{\bm\epsilon}_\pm=\mp i\,
\hat{\bm\epsilon}_\pm$, which is the vector form of $b_\pm=\mp ia_\pm$.

\paragraph{Exercise~\ref*{L02:ex:delta}.}
\origpage{27}
Let us approximate the integral in
\begin{equation}\label{L02:eq:f-delta}
  f(\bm x) = \int_{\R^3}\dd^3y\;\delta(\bm x-\bm y)\,f(\bm y)
\end{equation}
with a sum, with the proviso
\begin{equation*}
  \bm x\to\bm x_n ,\qquad \bm y\to\bm y_m ,\qquad
  \delta(\bm x-\bm y)\to\delta_D(\bm x_n-\bm y_m) ,
\end{equation*}
where the points $\bm x_n$ and $\bm y_m$ belong to the same grid of $M$
cells and $\delta_D(\bm x_n-\bm y_m)$ is \emph{any} finite, discrete
representation of the Dirac delta distribution. Then
\begin{equation*}
  \eqref{L02:eq:f-delta}\;\longrightarrow\;
  f(\bm x_n) = \sum_{m=1}^{M}\Delta_m^3\,\delta_D(\bm x_n-\bm y_m)\,f(\bm y_m) ,
\end{equation*}
which becomes an identity, for every $f$, if
$\Delta_m^3\,\delta_D(\bm x_n-\bm y_m)=\delta_{nm}$, that is
$\delta_D(\bm x_n-\bm y_m)=\delta_{nm}/\Delta_m^3$. Taking the continuum
limit $M\to\infty$, $\Delta_m\to0$, we have
\begin{equation*}
  \lim_{\substack{M\to\infty\\ \Delta_m\to0}}\delta_D(\bm x_n-\bm y_m)
  = \lim_{\substack{M\to\infty\\ \Delta_m\to0}}\frac{\delta_{nm}}{\Delta_m^3}
  = \delta(\bm x-\bm y) .
\end{equation*}

\paragraph{Exercise~\ref*{L02:ex:heisenberg}.}
From \eqref{L02:eq:impose}, which holds with \eqref{L02:eq:commutator}, the
Heisenberg equation reads $\dd\hat A_\alpha(\bm k,t)/\dd t=(i/\hbar)[\hat H,
\hat A_\alpha(\bm k,t)]=-i\omega\,\hat A_\alpha(\bm k,t)$, whose solution is
$\hat A_\alpha(\bm k,t)=\hat A_\alpha(\bm k)e^{-i\omega t}$; taking the
adjoint, $\hat A^\dagger_\alpha(\bm k,t)=\hat A^\dagger_\alpha(\bm k)
e^{i\omega t}$. These are exactly the factors $e^{\mp i\omega t}$ that
multiply $\hat A_\alpha$ and $\hat A^\dagger_\alpha$ in \eqref{L02:eq:E-op}.

\paragraph{Exercise~\ref*{L02:ex:basis}.}
Let $V_{\sigma\alpha}=\hat{\bm\epsilon}^*_\sigma\cdot\hat{\bm e}_\alpha$; by
(3) of \cref{L02:ex:helicity}, $V=\frac{1}{\sqrt2}\left(
\begin{smallmatrix}1&-i\\1&i\end{smallmatrix}\right)$ is unitary. Then
$[\hat A_\sigma(\bm k),\hat A^\dagger_{\sigma'}(\bm k')]=\sum_{\alpha\alpha'}
V_{\sigma\alpha}V^*_{\sigma'\alpha'}\delta_{\alpha\alpha'}\delta(\bm k-\bm k')
=(VV^\dagger)_{\sigma\sigma'}\delta(\bm k-\bm k')=\delta_{\sigma\sigma'}
\delta(\bm k-\bm k')$. Since $\hat A_\alpha=\sum_\sigma V^*_{\sigma\alpha}
\hat A_\sigma$, one has $\sum_\alpha\hat A^\dagger_\alpha\hat A_\alpha=
\sum_\sigma\hat A^\dagger_\sigma\hat A_\sigma$ (and the same with the
opposite order), and $\sum_\alpha\hat{\bm e}_\alpha\hat A_\alpha=\sum_\sigma
\bigl(\sum_\alpha V^*_{\sigma\alpha}\hat{\bm e}_\alpha\bigr)\hat A_\sigma
=\sum_\sigma\hat{\bm\epsilon}_\sigma\hat A_\sigma$.
\paragraph{Exercise~\ref*{L02:ex:quad}.}
(a)~Write $e^{\mp i\theta}=\cos\theta\mp i\sin\theta$ in \eqref{L02:eq:Xtheta} and use
\eqref{L02:eq:XY}, exactly as in the derivation of \eqref{L02:eq:XYdef}. Then
$\hat X(\theta+\frac\pi2)=-\hat X\sin\theta+\hat Y\cos\theta$, and with
\eqref{L02:eq:XYcomm} and $[\hat X_\alpha(\bm k),\hat X_{\alpha'}(\bm k')]=0=[\hat Y_\alpha(
\bm k),\hat Y_{\alpha'}(\bm k')]$ the commutator is $(\cos^2\theta+\sin^2\theta)\,i\,
\delta_{\alpha\alpha'}\delta(\bm k-\bm k')$.
(b)~$\hat A_\alpha(\bm k,t)=\hat A_\alpha(\bm k)e^{-i\omega t}$ gives $\hat A_\alpha e^{-i\omega
t}e^{-i\theta}+\text{h.c.}=\hat A_\alpha e^{-i(\theta+\omega t)}+\text{h.c.}$, i.e.\
$\hat X_\alpha(\bm k;\theta+\omega t)$.

\paragraph{Exercise~\ref*{L02:ex:fluct}.}
$\hat X(\theta)|n\rangle$ is a combination of $|n-1\rangle$ and $|n+1\rangle$, so its
expectation value vanishes. Next, $\hat X(\theta)^2=\frac12[\ah^2e^{-2i\theta}+
(\ad)^2e^{2i\theta}+\ah\ad+\ad\ah]$, and only the last two terms have nonzero
diagonal elements: $\langle n|\ah\ad+\ad\ah|n\rangle=(n+1)+n$. Hence $\langle n|\hat X(
\theta)^2|n\rangle=n+\frac12$, independent of $\theta$: number states have no
preferred phase. For the continuum operators $\hat A_\alpha(\bm k)$ the same
calculation gives $\delta(\bm0)$ in place of $\frac12$, because $\hat A_\alpha(\bm k)
\hat A^\dagger_\alpha(\bm k)$ contains $\delta(\bm k-\bm k)$. Finite fluctuations
require a normalizable mode, as in the discretized description.
\fi

%
%
\lecture{3}{Functions of Operators}
\renewcommand{\origprefix}{F}    

\begin{lecturesummary}
We define functions of an operator, first for a Hermitian operator through
its spectral decomposition and then, for an arbitrary operator, through the
Taylor series. We then derive the main tools of the operator calculus used
throughout quantum optics: the operator expansion theorem, similarity
transformations, derivatives with respect to $\ah$ and $\ad$, and the
Baker--Campbell--Hausdorff formula. Along the way we meet three operators
that will accompany us for the rest of the course: the translation operator,
the displacement operator and the phase-rotation operator.
\end{lecturesummary}

\lecturetoc

\section{Functions of a Hermitian operator}\label{L03:sec:hermitian}
\origpage{1}
Let $\hat A=\hat A^\dagger$ be a Hermitian operator. Then there exist real
eigenvalues $a_n$ and orthonormal eigenvectors $|a_n\rangle$,
\begin{equation}\label{L03:eq:eigen}
  \hat A\,|a_n\rangle = a_n\,|a_n\rangle , \qquad
  \langle a_n|a_m\rangle = \delta_{nm} \qquad (n,m=1,2,\dots),
\end{equation}
which form a complete set:
\begin{equation}\label{L03:eq:completeness}
  \Id = \sum_n |a_n\rangle\langle a_n| .
\end{equation}
(For simplicity we assume a discrete spectrum. A degenerate eigenvalue only
requires an extra index, and a continuous spectrum, as for the position
and momentum operators $\hat Q$ and $\hat P$, replaces the sums by
integrals.) Then
\begin{equation*}
  \hat A = \hat A\,\Id = \sum_n \underbrace{\hat A\,|a_n\rangle}_{=\,a_n|a_n\rangle}
  \langle a_n| ,
\end{equation*}
that is,
\begin{equation}\label{L03:eq:spectral}
  \hat A = \sum_n a_n\,|a_n\rangle\langle a_n| .
\end{equation}
This is the \textbf{spectral decomposition} of $\hat A$. It suggests the
following definition.

\begin{definition}[Function of a Hermitian operator]\label{L03:def:spectral}
Let $f(x)$ be a function defined on the spectrum of $\hat A$. The operator
$f(\hat A)$ is
\begin{equation}\label{L03:eq:def-spectral}
  f(\hat A) \equiv \sum_n f(a_n)\,|a_n\rangle\langle a_n| .
\end{equation}
\end{definition}

The operator $f(\hat A)$ has the same eigenvectors as $\hat A$ and
eigenvalues $f(a_n)$: $f(\hat A)|a_n\rangle=f(a_n)|a_n\rangle$. Hence
$[f(\hat A),\hat A]=0$, and $f(\hat A)^\dagger=\sum_nf^*(a_n)|a_n\rangle
\langle a_n|$, so that $f(\hat A)$ is Hermitian if $f$ is real on the
spectrum. For $f(x)=x^2$, \eqref{L03:eq:def-spectral} gives $\sum_na_n^2
|a_n\rangle\langle a_n|$, which by orthonormality is the same as
$\hat A\hat A$: the definition agrees with the ordinary product of
operators.

\section{Functions of an arbitrary operator}\label{L03:sec:taylor}
In optics we often deal with operators that are \emph{not} Hermitian, as,
for example, $\ah$ and $\ad$. How, then, should we define $f(\ah)$, or
$f(\ad)$, or $f(\ah,\ad)$? We start from \eqref{L03:eq:def-spectral} and
perform a Taylor expansion around $a_n=0$:
\begin{equation}\label{L03:eq:taylor}
  f(a_n) = f(0) + f'(0)\,a_n + \frac{1}{2!}\,f''(0)\,a_n^2 + \cdots
  = \sum_{k=0}^{\infty}\frac{f^{(k)}(0)}{k!}\,(a_n)^k .
\end{equation}
\origpage{2}
Substituting \eqref{L03:eq:taylor} into \eqref{L03:eq:def-spectral} we get
\begin{equation*}
  f(\hat A) = \sum_n\sum_{k=0}^{\infty}\frac{f^{(k)}(0)}{k!}\,(a_n)^k\,
  |a_n\rangle\langle a_n| .
\end{equation*}
By definition of the power of an operator,
\begin{align*}
  \hat A^k|a_n\rangle &= \hat A^{k-1}\,\underbrace{\hat A|a_n\rangle}_{=\,a_n
    |a_n\rangle}
   = a_n\,\hat A^{k-1}|a_n\rangle
   = a_n\,\hat A^{k-2}\,\hat A|a_n\rangle
   = a_n^2\,\hat A^{k-2}|a_n\rangle\\
  &\;\;\vdots\\
  &= (a_n)^k\,|a_n\rangle ,
\end{align*}
so that
\begin{equation*}
  f(\hat A) = \sum_n\sum_{k=0}^{\infty}\frac{f^{(k)}(0)}{k!}\,\hat A^k\,
  |a_n\rangle\langle a_n| .
\end{equation*}
Interchanging the two sums we get
\begin{equation*}
  f(\hat A) = \left[\sum_{k=0}^{\infty}\frac{f^{(k)}(0)}{k!}\,\hat A^k\right]
  \underbrace{\sum_n|a_n\rangle\langle a_n|}_{=\,\Id\text{ by
  \eqref{L03:eq:completeness}}} ,
\end{equation*}
that is,
\begin{equation}\label{L03:eq:def-taylor-herm}
  f(\hat A) = \sum_{k=0}^{\infty}\frac{f^{(k)}(0)}{k!}\,\hat A^k .
\end{equation}

\begin{remark}
Can we interchange the two sums? Yes, provided the double series converges
absolutely. This is guaranteed, for example, when $\hat A$ is bounded
($|a_n|\le\|\hat A\|$ for all $n$) and the radius of convergence $R$ of the
Taylor series of $f$ is larger than $\|\hat A\|$; in particular, it always
holds for entire functions such as $e^x$, $\sin x$ and $\cos x$ and bounded
operators. Otherwise the two definitions can differ. For
$f(x)=1/(1-x)=\sum_kx^k$ ($R=1$) and an eigenvalue $a_n=2$,
\eqref{L03:eq:def-spectral} gives the eigenvalue $f(2)=-1$, while the
series \eqref{L03:eq:def-taylor-herm} diverges on $|a_n\rangle$. For
unbounded operators such as $\hat Q$, $\hat P$ or $\hat n$, the series
converges only on suitable vectors, and the spectral definition is the safer
one \citep{Higham2008}.
\end{remark}

\origpage{3}
\Cref{L03:eq:def-taylor-herm} contains only powers of $\hat A$, which are
well defined for \emph{any} operator. We therefore take it as the
definition of a function of an operator when the operator is not
Hermitian.

\begin{definition}[Function of an arbitrary operator]\label{L03:def:taylor}
Let $f(x)$ be a function with a Taylor expansion around $x=0$. For an
arbitrary operator $\hat A$,
\begin{equation}\label{L03:eq:def-taylor}
  f(\hat A) \equiv \sum_{k=0}^{\infty}\frac{f^{(k)}(0)}{k!}\,\hat A^k .
\end{equation}
\end{definition}

Of course, if $f(x)$ is not smooth at $x=0$ and does not possess a Taylor
expansion, we cannot use \eqref{L03:eq:def-taylor}. Examples are $|x|$,
$\sqrt x$, $\ln x$ and the Dirac delta \enquote{function} $\delta(x)$
(\cref{L03:ex:delta}).
Sometimes it is enough to expand around another point $x_0$,
$f(\hat A)=\sum_kf^{(k)}(x_0)(\hat A-x_0\Id)^k/k!$; for instance $\ln\hat A$
can be defined by expanding around $x_0=1$, provided $\hat A$ is close
enough to $\Id$.

\section{Exponentials and unitary operators}\label{L03:sec:unitary}
Particularly important are \emph{exponential} functions of operators,
because if $\hat H=\hat H^\dagger$ is a Hermitian operator, then
\begin{equation}\label{L03:eq:U}
  \hat U = \exp(i\hat H) , \qquad \hat U^\dagger = \exp(-i\hat H) ,
\end{equation}
is unitary:
\begin{equation}\label{L03:eq:unitary}
  \hat U\hat U^\dagger = \hat U^\dagger\hat U = \Id .
\end{equation}
The form of $\hat U^\dagger$ follows from \eqref{L03:eq:def-taylor}: for any
operator $\hat X$,
\begin{equation*}
  \bigl(e^{\hat X}\bigr)^\dagger
  = \sum_{k=0}^{\infty}\frac{(\hat X^k)^\dagger}{k!}
  = \sum_{k=0}^{\infty}\frac{(\hat X^\dagger)^k}{k!} = e^{\hat X^\dagger} ,
\end{equation*}
and $(i\hat H)^\dagger=-i\hat H$. Then, because $[\hat H,\hat H]=0$,
\begin{equation*}
  \hat U\hat U^\dagger = e^{i\hat H}\,e^{-i\hat H} = e^{i(\hat H-\hat H)}
  = e^{i\,0\,\Id} = \Id .
\end{equation*}
The rule $e^{\hat X}e^{\hat Y}=e^{\hat X+\hat Y}$ used here holds whenever
$[\hat X,\hat Y]=0$: multiplying the two series and collecting the terms of
order $n$ gives $\sum_{j}\binom nj\hat X^j\hat Y^{n-j}/n!$, which is
$(\hat X+\hat Y)^n/n!$ by the binomial theorem, and the binomial theorem
needs $\hat X\hat Y=\hat Y\hat X$. For non-commuting operators the rule is
false; its correct generalization is the Baker--Campbell--Hausdorff formula
of \cref{L03:sec:bch}. Equivalently, by \eqref{L03:eq:def-spectral},
$\hat U=\sum_ne^{ia_n}|a_n\rangle\langle a_n|$: the eigenvalues of a unitary
operator lie on the unit circle. The most important example is the
time-evolution operator $\exp(-i\hat Ht/\hbar)$ generated by a Hamiltonian
$\hat H$.

\section{Powers of an operator}\label{L03:sec:powers}
\origpage{6}
Note that when dealing with a single operator, or with commuting operators,
the rules for powers of operators are the trivial extension of the same
rules for real or complex numbers. If $n,m,\dots$ denote positive integers,
then
\begin{equation*}
  \hat A^n = \underbrace{\hat A\,\hat A\cdots\hat A}_{n\text{ times}} ,
  \qquad
  \hat A^{-n} = \underbrace{\hat A^{-1}\hat A^{-1}\cdots\hat A^{-1}}_{n
  \text{ times}} ,
\end{equation*}
where the second definition requires $\hat A$ to be invertible, and
$\hat A^0\equiv\Id$. So, trivially,
\begin{equation}\label{L03:eq:powers-rule}
  \hat A^n\hat A^m
  = \underbrace{\hat A\cdots\hat A}_{n\text{ times}}\,
    \underbrace{\hat A\cdots\hat A}_{m\text{ times}}
  = \hat A^{n+m} ,
\end{equation}
and
\begin{equation}\label{L03:eq:powers-inverse}
  \hat A^n\hat A^{-n}
  = \hat A\cdots\hat A\,\underbrace{\hat A\,\hat A^{-1}}_{=\,\Id}\,
    \hat A^{-1}\cdots\hat A^{-1}
  = \cdots = \hat A\,\hat A^{-1} = \Id ,
\end{equation}
where the innermost pair is eliminated first, then the next one, and so on.
In particular, powers of the same operator commute with each other. For two
non-commuting operators, instead, $(\hat A\hat B)^2=\hat A\hat B\hat A\hat B
\neq\hat A^2\hat B^2$ in general: it is to deal with such products that we
need the theorems of the following sections.

\section{Equality of two operators}\label{L03:sec:equality}
\origpage{7}
Two operators $\hat A$ and $\hat B$ acting on the Hilbert space $\mathcal H$
are \emph{equal} if their matrix elements between any two basis states
$|x_i\rangle$ and $|x_j\rangle$ are equal, for all possible pairs of basis
states. Here $\{|x_1\rangle,|x_2\rangle,\dots\}$ is an orthonormal basis of
$\mathcal H$, so that $\sum_k|x_k\rangle\langle x_k|=\Id$:
\begin{equation}\label{L03:eq:equal}
  \hat A = \hat B \quad\Longleftrightarrow\quad
  \langle x_i|\hat A|x_j\rangle = \langle x_i|\hat B|x_j\rangle
  \qquad \forall\,i,j .
\end{equation}
Of course, if \eqref{L03:eq:equal} holds in the specific basis
$\{|x_i\rangle\}$, then it holds in \emph{any other} basis
$\{|y_i\rangle\}$. The proof is a trivial calculation:
\begin{align*}
  \langle y_i|\hat A|y_j\rangle
  &= \langle y_i|\,\Id\,\hat A\,\Id\,|y_j\rangle
   = \sum_{k,l}\langle y_i|x_k\rangle\,
     \underbrace{\langle x_k|\hat A|x_l\rangle}_{=\,\langle x_k|\hat B|x_l
     \rangle\text{ by \eqref{L03:eq:equal}}}\,\langle x_l|y_j\rangle\\
  &= \langle y_i|\Bigl(\sum_k|x_k\rangle\langle x_k|\Bigr)\,\hat B\,
     \Bigl(\sum_l|x_l\rangle\langle x_l|\Bigr)|y_j\rangle
   = \langle y_i|\hat B|y_j\rangle .
\end{align*}
In practice, to prove an operator identity it is enough to check it on a
basis, or to show that both sides satisfy the same differential equation
with the same initial condition. We shall use the second method in
\cref{L03:sec:bch}.

\section{The operator expansion theorem}\label{L03:sec:oet}
\origpage{8}
Let $\hat A$ and $\hat B$ be two operators that do not necessarily commute,
\begin{equation}\label{L03:eq:AB-C}
  [\hat A,\hat B] = \hat C ,
\end{equation}
and consider the new operator $\hat f(x)$ defined by
\begin{equation}\label{L03:eq:fx}
  \hat f(x) = \exp(x\hat A)\,\hat B\,\exp(-x\hat A) ,
\end{equation}
where $x$ is either a real or a complex number. We make a Taylor expansion
of $\hat f(x)$ about $x=0$:
\begin{equation}\label{L03:eq:fx-taylor}
  \hat f(x) = \hat f(0) + x\,\hat f'(0) + \frac{x^2}{2!}\,\hat f''(0)
  + \cdots ,
\end{equation}
where $\hat f(0)=\hat B$ and, since $\dd e^{x\hat A}/\dd x=\hat A\,e^{x\hat A}
=e^{x\hat A}\hat A$ (differentiate the series term by term),
\begin{align}
  \hat f'(0) &= \frac{\dd\hat f(x)}{\dd x}\at{x=0}
   = \Bigl[e^{x\hat A}\,\hat A\hat B\,e^{-x\hat A}
   + e^{x\hat A}\,\hat B(-\hat A)\,e^{-x\hat A}\Bigr]_{x=0} \notag\\
  &= \Bigl[e^{x\hat A}\,[\hat A,\hat B]\,e^{-x\hat A}\Bigr]_{x=0}
   = [\hat A,\hat B] . \label{L03:eq:f1}
\end{align}
\origpage{9}
Similarly,
\begin{align}
  \hat f''(0) &= \frac{\dd}{\dd x}\Bigl\{e^{x\hat A}\,[\hat A,\hat B]\,
    e^{-x\hat A}\Bigr\}_{x=0} \notag\\
  &= \Bigl\{e^{x\hat A}\hat A\,[\hat A,\hat B]\,e^{-x\hat A}
   + e^{x\hat A}\,[\hat A,\hat B](-\hat A)\,e^{-x\hat A}\Bigr\}_{x=0}
   \notag\\
  &= \Bigl\{e^{x\hat A}\,\bigl[\hat A,[\hat A,\hat B]\bigr]\,
     e^{-x\hat A}\Bigr\}_{x=0}
   = \bigl[\hat A,[\hat A,\hat B]\bigr] . \label{L03:eq:f2}
\end{align}
Then $\hat f'''(0)=[\hat A,[\hat A,[\hat A,\hat B]]]$, and so on.
Substituting into \eqref{L03:eq:fx-taylor} we obtain the
\textbf{operator expansion theorem}
\begin{equation}\label{L03:eq:oet}
  e^{x\hat A}\,\hat B\,e^{-x\hat A}
  = \hat B + x\,[\hat A,\hat B] + \frac{x^2}{2!}\,\bigl[\hat A,[\hat A,\hat B]
  \bigr] + \cdots .
\end{equation}

The general term is obtained by induction. Define the nested commutators
$[\hat A,\hat B]_0=\hat B$ and $[\hat A,\hat B]_{k+1}=[\hat A,[\hat A,
\hat B]_k]$. If $\hat f^{(k)}(x)=e^{x\hat A}[\hat A,\hat B]_ke^{-x\hat A}$,
the same calculation as in \eqref{L03:eq:f1} gives $\hat f^{(k+1)}(x)=
e^{x\hat A}[\hat A,\hat B]_{k+1}e^{-x\hat A}$, so that
\begin{equation}\label{L03:eq:oet-general}
  e^{x\hat A}\,\hat B\,e^{-x\hat A}
  = \sum_{k=0}^{\infty}\frac{x^k}{k!}\,[\hat A,\hat B]_k .
\end{equation}
This result is also known as \emph{Hadamard's lemma}
\citep{Louisell1973,Wilcox1967,Hall2015}. It is most useful when the
nested commutators vanish beyond some order, or repeat themselves, so that
the series can be summed. Both cases occur in the examples below.

\subsection{Special case: a c-number commutator}\label{L03:sec:cnumber}
\origpage{10}
If $[\hat A,\hat B]=c\,\Id$, where $c$ is any complex number, then all the
nested commutators of order $k\ge2$ vanish, and \eqref{L03:eq:oet} becomes
\begin{equation}\label{L03:eq:oet-c}
  \exp(x\hat A)\,\hat B\,\exp(-x\hat A) = \hat B + c\,x\,\Id .
\end{equation}
So $\exp(x\hat A)$ acts as a \emph{translation} operator for $\hat B$.

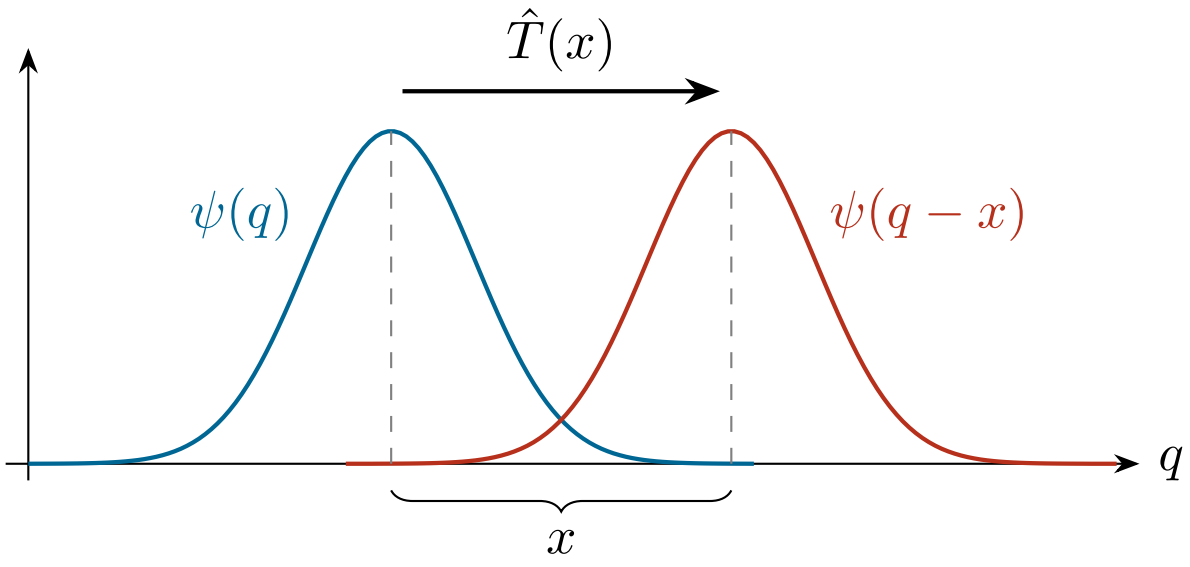
\begin{figure}[t]
\centering
\begin{tikzpicture}[>=Stealth, x=0.75cm, y=2.2cm]
  \draw[->] (-3.4,0) -- (6.6,0) node[right] {$q$};
  \draw[->] (-3.2,-0.05) -- (-3.2,1.25);
  \draw[thick,MidnightBlue,domain=-3.2:3.2,samples=120]
       plot (\x,{exp(-0.9*\x*\x)});
  \draw[thick,BrickRed,domain=-0.4:6.4,samples=120]
       plot (\x,{exp(-0.9*(\x-3)*(\x-3))});
  \draw[dashed,gray] (0,0) -- (0,1); \draw[dashed,gray] (3,0) -- (3,1);
  \draw[->,thick] (0.1,1.12) -- node[above] {$\hat T(x)$} (2.9,1.12);
  \node[MidnightBlue,left] at (-0.7,0.75) {$\psi(q)$};
  \node[BrickRed,right] at (3.7,0.75) {$\psi(q-x)$};
  \draw[decorate,decoration={brace,amplitude=4pt,mirror}]
       (0,-0.08) -- node[below=4pt] {$x$} (3,-0.08);
\end{tikzpicture}
\caption{The translation operator $\hat T(x)=e^{-ix\hat P/\hbar}$ shifts a
wave function rigidly by $x$: $\langle q|\hat T(x)|\psi\rangle=\psi(q-x)$.
Correspondingly, $\hat T^\dagger(x)\hat Q\hat T(x)=\hat Q+x$.}
\label{L03:fig:translation}
\end{figure}

\begin{example}[The translation operator]\label{L03:ex:translation}
Let $\hat B=\hat Q$ be the position operator and $\hat A=\hat P$ the
momentum operator, so that $[\hat Q,\hat P]=i\hbar$, i.e.\ $[\hat P,\hat Q]
=-i\hbar$. Replacing $x$ by $ix/\hbar$ in \eqref{L03:eq:oet-c}, with
$x\in\R$, we obtain
\begin{equation}\label{L03:eq:translation}
  e^{ix\hat P/\hbar}\,\hat Q\,e^{-ix\hat P/\hbar}
  = \hat Q + \underbrace{[\hat P,\hat Q]}_{=\,-i\hbar}\,\frac{ix}{\hbar}
  = \hat Q + x\,\Id .
\end{equation}
This is a translation.
The operator $\hat T(x)\equiv e^{-ix\hat P/\hbar}$ is unitary, by
\eqref{L03:eq:U}, and \eqref{L03:eq:translation} reads $\hat T^\dagger(x)
\hat Q\hat T(x)=\hat Q+x$. Applying $\hat Q$ to $\hat T(x)|q\rangle$, where
$\hat Q|q\rangle=q|q\rangle$, we find $\hat Q\,\hat T(x)|q\rangle=\hat T(x)
\bigl[\hat T^\dagger(x)\hat Q\hat T(x)\bigr]|q\rangle=(q+x)\,\hat T(x)
|q\rangle$, so that, with the usual choice of phases, $\hat T(x)|q\rangle=
|q+x\rangle$. For a wave function $\psi(q)=\langle q|\psi\rangle$ this
means $\langle q|\hat T(x)|\psi\rangle=\langle q-x|\psi\rangle=\psi(q-x)$:
the wave function is rigidly shifted by $x$ (\cref{L03:fig:translation}).
Momentum is the generator of translations \citep{SakuraiNapolitano2020}.
\end{example}

\begin{figure}[t]
\centering
\begin{tikzpicture}[>=Stealth, scale=0.95]
  \begin{scope}
    \draw[->] (-0.4,0) -- (4.2,0) node[below] {\small$\operatorname{Re}
      \langle\ah\rangle$};
    \draw[->] (0,-0.4) -- (0,3.4) node[left] {\small$\operatorname{Im}
      \langle\ah\rangle$};
    \fill[MidnightBlue!15] (0.9,0.6) circle (0.45);
    \draw[MidnightBlue] (0.9,0.6) circle (0.45);
    \fill[MidnightBlue] (0.9,0.6) circle (1.2pt);
    \fill[BrickRed!15] (3.1,2.4) circle (0.45);
    \draw[BrickRed] (3.1,2.4) circle (0.45);
    \fill[BrickRed] (3.1,2.4) circle (1.2pt);
    \draw[->,thick] (0.9,0.6) -- node[above left=-1pt] {$\alpha$} (3.1,2.4);
    \node[MidnightBlue,below] at (0.9,0.12) {\small$|\psi\rangle$};
    \node[BrickRed,right] at (3.55,2.4) {\small$\hat D(\alpha)|\psi\rangle$};
    \node at (2.0,-1.0) {(a)};
  \end{scope}
  \begin{scope}[xshift=6.6cm,yshift=1.5cm]
    \draw[->] (-1.9,0) -- (2.4,0) node[below] {\small$\operatorname{Re}
      \langle\ah\rangle$};
    \draw[->] (0,-1.9) -- (0,1.9) node[left] {\small$\operatorname{Im}
      \langle\ah\rangle$};
    \draw[gray,dashed] (0,0) circle (1.5);
    \fill[MidnightBlue!15] (68:1.5) circle (0.28);
    \draw[MidnightBlue] (68:1.5) circle (0.28);
    \fill[MidnightBlue] (68:1.5) circle (1.2pt);
    \fill[BrickRed!15] (18:1.5) circle (0.28);
    \draw[BrickRed] (18:1.5) circle (0.28);
    \fill[BrickRed] (18:1.5) circle (1.2pt);
    \draw[gray] (0,0) -- (68:1.5); \draw[gray] (0,0) -- (18:1.5);
    \draw[->,thick] (64:0.8) arc (64:22:0.8);
    \node at (43:1.08) {$\theta$};
    \node[MidnightBlue,right] at ($(68:1.5)+(0.28,0.05)$) {\small$|\psi\rangle$};
    \node[BrickRed,right] at ($(18:1.5)+(0.28,0.05)$)
         {\small$\hat R(\theta)|\psi\rangle$};
    \node at (0,-2.5) {(b)};
  \end{scope}
\end{tikzpicture}
\caption{The action of (a) the displacement operator $\hat D(\alpha)$ and
(b) the phase-rotation operator $\hat R(\theta)=e^{-i\theta\hat n}$ on the
expectation value of $\ah$, represented as a point of the complex plane;
the disks are only a reminder that a quantum state is never a point.
(a) $\langle\ah\rangle\to\langle\ah\rangle+\alpha$, by
\eqref{L03:eq:D-action}. (b) $\langle\ah\rangle\to\langle\ah\rangle
e^{-i\theta}$, a clockwise rotation, by \eqref{L03:eq:rotation}.}
\label{L03:fig:phasespace}
\end{figure}
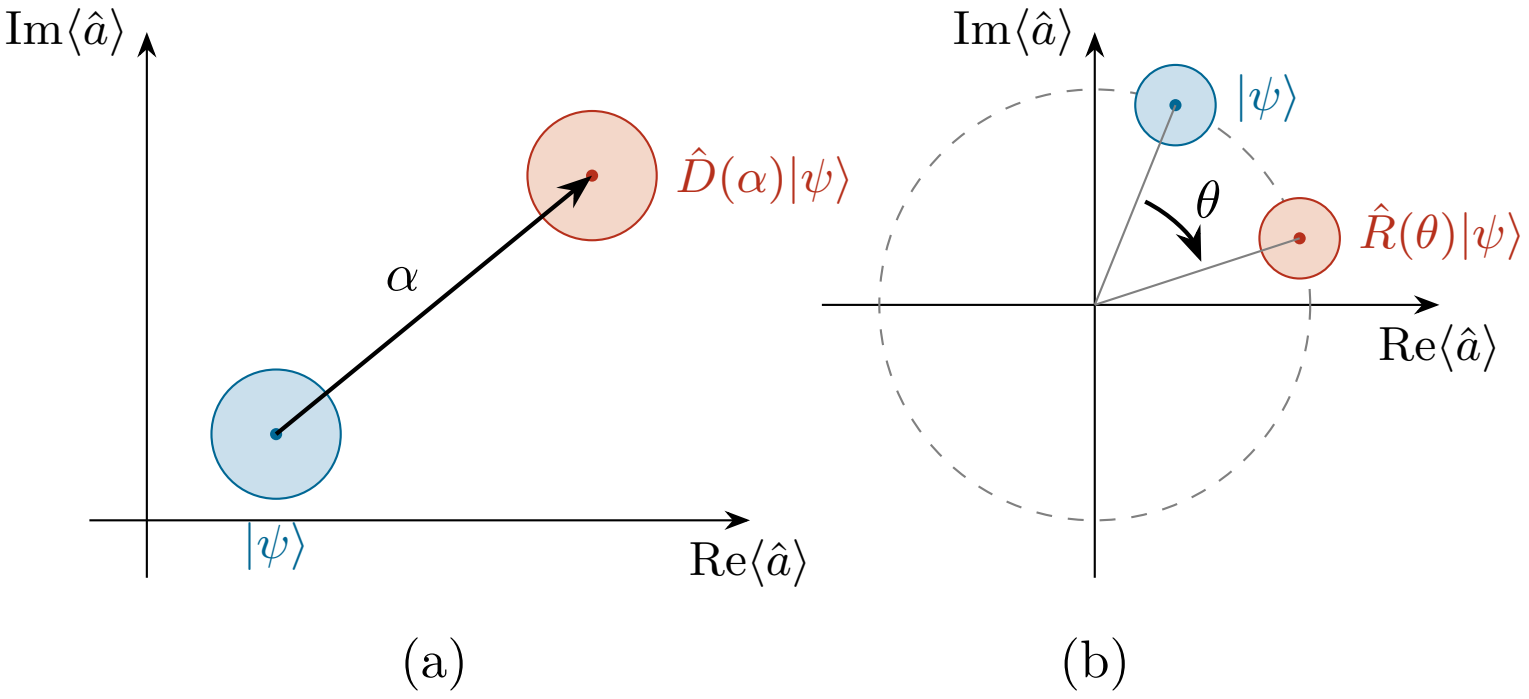

\begin{example}[The displacement operator]\label{L03:ex:displacement}
\origpage{11}
Let us put $x=1$ in \eqref{L03:eq:oet-c} and take
\begin{equation}\label{L03:eq:A-alpha}
  \hat A = -\alpha\,\ad + \alpha^*\ah ,
\end{equation}
where $\alpha\in\C$ is a complex number. Using $[\ah,\ad]=1$:
\begin{subequations}\label{L03:eq:A-alpha-comm}
\begin{alignat}{2}
  &\text{if we choose }\hat B=\ah, &\qquad
    [\hat A,\hat B] &= -\alpha\,[\ad,\ah] = \alpha ,
    \label{L03:eq:A-alpha-comm-a}\\
  &\text{if we choose }\hat B=\ad, &\qquad
    [\hat A,\hat B] &= \alpha^*[\ah,\ad] = \alpha^* .
    \label{L03:eq:A-alpha-comm-b}
\end{alignat}
\end{subequations}
Then \eqref{L03:eq:oet-c} gives
\begin{subequations}\label{L03:eq:disp}
\begin{align}
  e^{-\alpha\ad+\alpha^*\ah}\;\ah\;e^{\alpha\ad-\alpha^*\ah}
    &= \ah + \alpha\,\Id , \label{L03:eq:disp-a}\\
  e^{-\alpha\ad+\alpha^*\ah}\;\ad\;e^{\alpha\ad-\alpha^*\ah}
    &= \ad + \alpha^*\Id . \label{L03:eq:disp-b}
\end{align}
\end{subequations}
The operator
\begin{equation}\label{L03:eq:D}
  \hat D(\alpha) \equiv \exp\bigl(\alpha\,\ad - \alpha^*\ah\bigr)
  = e^{-\hat A}
\end{equation}
is called the \textbf{displacement operator}
\citep{Glauber1963,BarnettRadmore1997}. We will see that it is relevant
for the construction of coherent states. Note that
$\hat A^\dagger=-\alpha^*\ah+\alpha\,\ad=-\hat A$, so that, by
\eqref{L03:eq:U}, $\hat D(\alpha)$ is unitary and
\begin{equation}\label{L03:eq:D-inverse}
  \hat D^{-1}(\alpha) = \hat D^\dagger(\alpha) = e^{\hat A}
  = \hat D(-\alpha) .
\end{equation}
Hence \eqref{L03:eq:disp} can be written as
\begin{equation}\label{L03:eq:D-action}
  \hat D^\dagger(\alpha)\,\ah\,\hat D(\alpha) = \ah + \alpha\,\Id , \qquad
  \hat D^\dagger(\alpha)\,\ad\,\hat D(\alpha) = \ad + \alpha^*\Id .
\end{equation}
If $|\psi'\rangle=\hat D(\alpha)|\psi\rangle$, then $\langle\psi'|\ah
|\psi'\rangle=\langle\psi|\ah|\psi\rangle+\alpha$: the expectation value of
$\ah$ is displaced by $\alpha$ in the complex plane
(\cref{L03:fig:phasespace}a), exactly as $\hat T(x)$ displaces
$\langle\hat Q\rangle$ by $x$.
\end{example}

\begin{example}[The number operator]\label{L03:ex:number}
\origpage{12}
As a special case of \eqref{L03:eq:oet}, let $\hat A=\hat n=\ad\ah$ and
$\hat B=\ah$, or $\hat B=\ad$. Then, since $\ad\ah-\ah\ad=-\Id$ commutes
with everything,
\begin{align*}
  [\hat A,\hat B] = [\ad\ah,\ah]
  &= [\ad\ah-\ah\ad+\ah\ad,\ah] = [\ah\ad,\ah]
   = \ah\ad\ah - \ah\ah\ad\\
  &= \ah\,(\ad\ah-\ah\ad) = -\ah .
\end{align*}
For the second commutator we use a general property: if $\hat A=
\hat A^\dagger$, then
\begin{equation*}
  [\hat A,\hat B]^\dagger = (\hat A\hat B)^\dagger - (\hat B\hat A)^\dagger
  = \hat B^\dagger\hat A - \hat A\hat B^\dagger = -[\hat A,\hat B^\dagger] ,
\end{equation*}
that is, $[\hat A,\hat B^\dagger]=-([\hat A,\hat B])^\dagger$.
So $[\ad\ah,\ad]=-([\ad\ah,\ah])^\dagger=-(-\ah)^\dagger=\ad$, and
\begin{equation}\label{L03:eq:n-comm}
  [\hat n,\ah] = -\ah , \qquad [\hat n,\ad] = \ad .
\end{equation}
\origpage{13}
Therefore, by \eqref{L03:eq:oet},
\begin{align*}
  e^{x\hat n}\,\ah\,e^{-x\hat n}
  &= \ah + x\,[\hat n,\ah] + \frac{x^2}{2}\,\bigl[\hat n,[\hat n,\ah]\bigr]
     + \cdots
   = \ah - x\,\ah + \frac{x^2}{2}\,\ah - \cdots\\
  &= \ah\left(1 - x + \frac{x^2}{2} - \cdots\right) ,
\end{align*}
that is,
\begin{equation}\label{L03:eq:n-a}
  e^{x\hat n}\,\ah\,e^{-x\hat n} = \ah\,e^{-x} .
\end{equation}
Then, trivially, for real $x$,
\begin{equation*}
  \ad\,e^{-x} = \bigl(\ah\,e^{-x}\bigr)^\dagger
  = \bigl(e^{x\hat n}\,\ah\,e^{-x\hat n}\bigr)^\dagger
  = e^{-x\hat n}\,\ad\,e^{x\hat n} ,
\end{equation*}
and replacing $x\to-x$,
\begin{equation}\label{L03:eq:n-ad}
  e^{x\hat n}\,\ad\,e^{-x\hat n} = \ad\,e^{x} .
\end{equation}
The Hermitian conjugation used here requires $x$ to be real, since
$(e^{x\hat n})^\dagger=e^{x^*\hat n}$. However, \eqref{L03:eq:n-ad} holds for
every complex $x$, as follows directly from \eqref{L03:eq:oet-general} and
\eqref{L03:eq:n-comm}: all the nested commutators are equal to $\ad$, and
the series sums to $\ad e^x$.
\end{example}

\paragraph{Phase rotations.}
For $x=i\theta$, with $\theta\in\R$, the unitary operator $\hat R(\theta)
\equiv e^{-i\theta\hat n}$ satisfies, by \eqref{L03:eq:n-a},
\begin{equation}\label{L03:eq:rotation}
  \hat R^\dagger(\theta)\,\ah\,\hat R(\theta) = \ah\,e^{-i\theta} .
\end{equation}
It rotates the expectation value of $\ah$ clockwise by the angle $\theta$
in the complex plane (\cref{L03:fig:phasespace}b). With $\theta=\omega t$
and the oscillator Hamiltonian $\hat H=\hbar\omega(\hat n+\frac12)$,
$e^{-i\hat Ht/\hbar}=e^{-i\omega t/2}\hat R(\omega t)$, and
\eqref{L03:eq:rotation} is the Heisenberg evolution $\ah(t)=\ah\,
e^{-i\omega t}$: the quantum counterpart of the classical motion $z(t)=z(0)
e^{-i\omega t}$ of Lecture~1.

\section{Similarity transformations}\label{L03:sec:similarity}
\origpage{14}
Let $\hat A$ and $\hat B$ be two operators and define
\begin{equation*}
  \hat V = e^{x\hat A} \quad\Longrightarrow\quad \hat V^{-1} = e^{-x\hat A} .
\end{equation*}
Then, for every integer $n\ge0$,
\begin{equation}\label{L03:eq:sim-power}
  \bigl[\exp(x\hat A)\,\hat B\,\exp(-x\hat A)\bigr]^n
  = \exp(x\hat A)\,\hat B^n\,\exp(-x\hat A) ,
\end{equation}
because
\begin{equation*}
  \bigl(\hat V\hat B\hat V^{-1}\bigr)^n
  = \hat V\hat B\underbrace{\hat V^{-1}\hat V}_{=\,\Id}\hat B
    \underbrace{\hat V^{-1}\hat V}_{=\,\Id}\hat B\cdots
    \underbrace{\hat V^{-1}\hat V}_{=\,\Id}\hat B\hat V^{-1}
  = \hat V\hat B^n\hat V^{-1} .
\end{equation*}
(This holds for any invertible operator $\hat V$, not only for
exponentials, and no assumption on $[\hat A,\hat B]$ is needed.) Now let
$f(\hat B)$ be such that
\begin{equation*}
  f(\hat B) = \sum_{n=0}^{\infty}\frac{f^{(n)}(0)}{n!}\,\hat B^n .
\end{equation*}
Then
\begin{align}
  \exp(x\hat A)\,f(\hat B)\,\exp(-x\hat A)
  &= \sum_{n=0}^{\infty}\frac{f^{(n)}(0)}{n!}\,\underbrace{\exp(x\hat A)\,
     \hat B^n\,\exp(-x\hat A)}_{=\,[\exp(x\hat A)\hat B\exp(-x\hat A)]^n}
     \notag\\
  &= f\bigl(\exp(x\hat A)\,\hat B\,\exp(-x\hat A)\bigr) .
     \label{L03:eq:sim-f}
\end{align}

\subsection{Functions of \texorpdfstring{$\ah$}{a} and
  \texorpdfstring{$\ad$}{a+}}\label{L03:sec:fa}
\origpage{15}
Let $f(x,y)$ be a given function, regular at $x=0$ and $y=0$. Then
\begin{equation*}
  f(x,y) = f(0,0) + x\,f_x(0,0) + y\,f_y(0,0) + \cdots ,
\end{equation*}
where $f_x=\partial f/\partial x$ and $f_y=\partial f/\partial y$.
Therefore
\begin{equation}\label{L03:eq:f-aad}
\begin{split}
  f(\ah,\ad) &= f_{00}\,\Id + f_{10}\,\ah + f_{01}\,\ad + \cdots\\
  &= \sum_{K=1}^{\infty}\,\sum_{n_1,\dots,n_{2K}} f_{n_1n_2\cdots n_{2K}}\,
  \ah^{n_1}(\ad)^{n_2}\ah^{n_3}\cdots\ah^{n_{2K-1}}(\ad)^{n_{2K}} ,
\end{split}
\end{equation}
where, as in Lecture~1, $n_1,n_{2K}=0,1,2,\dots$ and $n_2,\dots,n_{2K-1}=1,2,
\dots$: the indices of each coefficient list the lengths of the alternating
blocks of $\ah$'s and $\ad$'s, so that every product has exactly one label
(for instance, $\ad\ah$ has the coefficient $f_{0110}$).
Since $\ah$ and $\ad$ do not commute, the passage from $f(x,y)$ to
$f(\ah,\ad)$ is not unique: the monomial $xy$, for instance, may become
$\ah\ad$, $\ad\ah$ or $\frac12(\ah\ad+\ad\ah)$, which are different
operators. A function of $\ah$ and $\ad$ is therefore specified by an
expression with a definite ordering, as in Lecture~1, where we met the
normal and anti-normal orderings \citep{AgarwalWolf1970}. Whatever the
ordering, inserting $\hat V^{-1}\hat V=\Id$ between the factors of each
monomial in \eqref{L03:eq:f-aad} gives
\begin{equation}\label{L03:eq:sim-aad}
  \hat V\,f(\ah,\ad)\,\hat V^{-1}
  = f\bigl(\hat V\ah\hat V^{-1},\,\hat V\ad\hat V^{-1}\bigr) ,
\end{equation}
with the same ordering on both sides. Then, from \eqref{L03:eq:D-action}
with $\hat V=\hat D^\dagger(\alpha)=\hat D^{-1}(\alpha)$,
\begin{align}
  \hat D^\dagger(\alpha)\,f(\ah,\ad)\,\hat D(\alpha)
  &= f\bigl(\hat D^\dagger\ah\hat D,\,\hat D^\dagger\ad\hat D\bigr) \notag\\
  &= f\bigl(\ah+\alpha\,\Id,\,\ad+\alpha^*\Id\bigr) .
  \label{L03:eq:D-f}
\end{align}
Similarly, from \eqref{L03:eq:n-a} and \eqref{L03:eq:n-ad},
\begin{equation}\label{L03:eq:n-f}
  e^{x\hat n}\,f(\ah,\ad)\,e^{-x\hat n} = f\bigl(\ah\,e^{-x},\,\ad\,e^{x}
  \bigr) .
\end{equation}

\section{Derivatives with respect to \texorpdfstring{$\ah$}{a} and
  \texorpdfstring{$\ad$}{a+}}\label{L03:sec:derivatives}
\origpage{16}
Consider \eqref{L03:eq:D-f} with $\alpha^*=0$, that is, treating $\alpha$
and $\alpha^*$ as two independent parameters:
\begin{equation}\label{L03:eq:shift-a}
  e^{-\alpha\ad}\,f(\ah,\ad)\,e^{\alpha\ad} = f\bigl(\ah+\alpha\,\Id,\,\ad
  \bigr) ,
\end{equation}
while, with $\alpha=0$, we get
\begin{equation}\label{L03:eq:shift-ad}
  e^{\alpha^*\ah}\,f(\ah,\ad)\,e^{-\alpha^*\ah} = f\bigl(\ah,\,\ad+\alpha^*
  \Id\bigr) .
\end{equation}
Both relations also follow directly from \eqref{L03:eq:oet-c} and
\eqref{L03:eq:sim-aad}, since
\begin{equation*}
  [-\alpha\ad,\ah] = \alpha , \qquad [-\alpha\ad,\ad] = 0 , \qquad
  [\alpha^*\ah,\ad] = \alpha^* , \qquad [\alpha^*\ah,\ah] = 0 .
\end{equation*}
If $|\alpha|\ll1$, then
\begin{subequations}\label{L03:eq:small}
\begin{align}
  e^{-\alpha\ad} &\simeq \Id - \alpha\,\ad , \label{L03:eq:small-a}\\
  e^{\alpha^*\ah} &\simeq \Id + \alpha^*\ah . \label{L03:eq:small-b}
\end{align}
\end{subequations}
Suppose that $f(z,w)$ is analytic with respect to both complex variables
$z$ and $w$. Then we define
\begin{equation}\label{L03:eq:def-derivative}
  \frac{\partial f(\ah,\ad)}{\partial\ah}
  \equiv \lim_{\alpha\to0}\frac{f(\ah+\alpha\,\Id,\ad)-f(\ah,\ad)}{\alpha} .
\end{equation}
From \eqref{L03:eq:shift-a} and then \eqref{L03:eq:small-a},
\begin{align}
  \frac{\partial f(\ah,\ad)}{\partial\ah}
  &= \lim_{\alpha\to0}\frac{e^{-\alpha\ad}f(\ah,\ad)\,e^{\alpha\ad}
     - f(\ah,\ad)}{\alpha} \notag\\
  &= \lim_{\alpha\to0}\frac{(\Id-\alpha\ad)\,f(\ah,\ad)\,(\Id+\alpha\ad)
     - f(\ah,\ad)}{\alpha} , \notag
\end{align}
\origpage{17}
that is, expanding the product and cancelling $f(\ah,\ad)$,
\begin{align}
  \frac{\partial f(\ah,\ad)}{\partial\ah}
  &= \lim_{\alpha\to0}\frac{-\alpha\,\bigl[\ad f(\ah,\ad)-f(\ah,\ad)\,\ad
     \bigr] - \alpha^2\,\ad f(\ah,\ad)\,\ad}{\alpha} \notag\\
  &= -\bigl[\ad,f(\ah,\ad)\bigr] . \label{L03:eq:d-da}
\end{align}
In the same way (\cref{L03:ex:dad}) one shows that
\begin{equation}\label{L03:eq:d-dad}
  \frac{\partial f(\ah,\ad)}{\partial\ad} = \bigl[\ah,f(\ah,\ad)\bigr] .
\end{equation}

\begin{remark}
\Cref{L03:eq:d-da,L03:eq:d-dad} say that $\partial/\partial\ah$ and
$\partial/\partial\ad$ act on the expression \eqref{L03:eq:f-aad} like
ordinary derivatives, with the \emph{order of the factors preserved}.
Indeed, a commutator obeys the product rule
$[\hat X_1\cdots\hat X_m,\ad]=\sum_j\hat X_1\cdots[\hat X_j,\ad]\cdots
\hat X_m$, and $[\ah,\ad]=1$, $[\ad,\ad]=0$: each $\ah$ in a monomial is
replaced in turn by $1$, the others are left in place. For example,
$\partial(\ad\ah^2\ad)/\partial\ah=\ad\ah\ad+\ad\ah\ad=2\,\ad\ah\ad$.
\end{remark}

From \eqref{L03:eq:d-da} and \eqref{L03:eq:d-dad} it follows that, if
$f(\ah,\ad)=(\ad)^n$ or $f(\ah,\ad)=\ah^n$, with $n=1,2,3,\dots$, then
\begin{equation}\label{L03:eq:comm-powers}
  [\ad,\ah^n] = -n\,\ah^{n-1} , \qquad [\ah,(\ad)^n] = n\,(\ad)^{n-1} .
\end{equation}
If $f(\ah,\ad)=e^{\alpha\ad}$ or $f(\ah,\ad)=e^{-\alpha^*\ah}$, then
\begin{equation}\label{L03:eq:comm-exp}
  \bigl[\ah,e^{\alpha\ad}\bigr] = \alpha\,e^{\alpha\ad} , \qquad
  \bigl[\ad,e^{-\alpha^*\ah}\bigr] = \alpha^*e^{-\alpha^*\ah} .
\end{equation}
Since $\ah|0\rangle=0$, the first of \eqref{L03:eq:comm-exp} gives
$\ah\,e^{\alpha\ad}|0\rangle=[\ah,e^{\alpha\ad}]|0\rangle=\alpha\,
e^{\alpha\ad}|0\rangle$: the state $e^{\alpha\ad}|0\rangle$ is an
eigenstate of the annihilation operator with eigenvalue $\alpha$. Once
normalized, this is a \emph{coherent state}, and \cref{L03:ex:normal-D}
shows that it equals $\hat D(\alpha)|0\rangle$.

\section{The Baker--Campbell--Hausdorff formula}\label{L03:sec:bch}
\origpage{18}
Let $\hat A$ and $\hat B$ be two operators such that $[\hat A,\hat B]=
\hat C$ and
\begin{equation}\label{L03:eq:bch-cond}
  [\hat A,\hat C] = 0 = [\hat B,\hat C] .
\end{equation}
Then
\begin{subequations}\label{L03:eq:bch}
\begin{align}
  \exp\bigl[x(\hat A+\hat B)\bigr]
  &= \exp(x\hat A)\,\exp(x\hat B)\,\exp\Bigl(-\frac{x^2}{2}\,
     [\hat A,\hat B]\Bigr) \label{L03:eq:bch-a}\\
  &= \exp(x\hat B)\,\exp(x\hat A)\,\exp\Bigl(\frac{x^2}{2}\,
     [\hat A,\hat B]\Bigr) . \label{L03:eq:bch-b}
\end{align}
\end{subequations}

\paragraph{Proof.}
Define
\begin{equation*}
  \hat G(x) = e^{x\hat A}\,e^{x\hat B} .
\end{equation*}
Then
\begin{align*}
  \frac{\dd\hat G(x)}{\dd x}
  &= \hat A\,\underbrace{e^{x\hat A}e^{x\hat B}}_{=\,\hat G}
   + e^{x\hat A}\hat B\,e^{x\hat B}
   = \hat A\,\hat G + e^{x\hat A}\hat B\,e^{-x\hat A}\,
     \underbrace{e^{x\hat A}e^{x\hat B}}_{=\,\hat G}\\
  &= \hat A\,\hat G + \bigl(e^{x\hat A}\hat B\,e^{-x\hat A}\bigr)\,\hat G ,
\end{align*}
and, by \eqref{L03:eq:oet}, whose series stops after the second term because
$[\hat A,[\hat A,\hat B]]=0$, $e^{x\hat A}\hat B\,e^{-x\hat A}=\hat B+x\,
[\hat A,\hat B]$. Hence
\begin{equation}\label{L03:eq:G-left}
  \frac{\dd\hat G(x)}{\dd x} = \bigl\{\hat A+\hat B+x\,[\hat A,\hat B]\bigr\}
  \,\hat G(x) .
\end{equation}
\origpage{19}
On the other hand,
\begin{align*}
  \frac{\dd\hat G(x)}{\dd x}
  &= e^{x\hat A}\hat A\,e^{x\hat B} + \underbrace{e^{x\hat A}e^{x\hat B}}_{=\,
     \hat G}\hat B
   = e^{x\hat A}e^{x\hat B}\,e^{-x\hat B}\hat A\,e^{x\hat B} + \hat G\,\hat B
   \\
  &= \hat G\,\Bigl[\bigl(e^{-x\hat B}\hat A\,e^{x\hat B}\bigr)
     + \hat B\Bigr] ,
\end{align*}
where $e^{-x\hat B}\hat A\,e^{x\hat B}=\hat A-x\,[\hat B,\hat A]=\hat A+x\,
[\hat A,\hat B]$, so that
\begin{equation}\label{L03:eq:G-right}
  \frac{\dd\hat G(x)}{\dd x} = \hat G(x)\,\bigl\{\hat A+\hat B+x\,[\hat A,
  \hat B]\bigr\} .
\end{equation}
Comparing \eqref{L03:eq:G-left} and \eqref{L03:eq:G-right},
\begin{equation*}
  \bigl[\hat G(x),\,\hat A+\hat B+x\,[\hat A,\hat B]\bigr] = 0 .
\end{equation*}
Moreover, from \eqref{L03:eq:bch-cond} it follows that
\begin{equation*}
  \bigl[\hat A+\hat B,\,[\hat A,\hat B]\bigr] = 0 .
\end{equation*}
So, we can integrate \eqref{L03:eq:G-left} as an ordinary differential
equation.
More precisely: the coefficient $\hat M(x)=\hat A+\hat B+x\hat C$ commutes
with itself at different values of $x$, $[\hat M(x),\hat M(x')]=(x'-x)\,
[\hat A+\hat B,\hat C]=0$, so everything happens in the commutative algebra
generated by $\hat A+\hat B$ and $\hat C$. In that algebra a scalar
calculation is legitimate.

For a function $g(x)$ (not an operator) satisfying
\begin{equation*}
  \frac{\dd g(x)}{\dd x} = g(x)\,(a+x\,b) ,
\end{equation*}
the analogues of $\hat A+\hat B$ and $[\hat A,\hat B]$ being $a$ and $b$,
\origpage{20}
we have $\dd g/g=(a+x\,b)\,\dd x$; integrating,
\begin{equation*}
  \int\frac{\dd g}{g} = \int(a+x\,b)\,\dd x
  \quad\Longleftrightarrow\quad
  \ln g + c_1 = a\,x + b\,\frac{x^2}{2} + c_2 .
\end{equation*}
Let $c_3=c_2-c_1$; then $\ln g(x)=c_3+a\,x+b\,x^2/2$, or $g(x)=e^{c_3}\,
e^{ax+bx^2/2}$, where $g(0)=e^{c_3}$, so that
\begin{equation}\label{L03:eq:scalar}
  g(x) = g(0)\,e^{a x + b x^2/2} .
\end{equation}
In our case, since $\hat G(x)=e^{x\hat A}e^{x\hat B}$, we have $\hat G(0)=
\Id$, and then
\begin{equation*}
  \hat G(x) = e^{(\hat A+\hat B)x+\frac{x^2}{2}[\hat A,\hat B]}
  = e^{(\hat A+\hat B)x}\,e^{\frac{x^2}{2}[\hat A,\hat B]}
  = e^{x\hat A}e^{x\hat B} ,
\end{equation*}
where the exponential could be split because $(\hat A+\hat B)x$ and
$x^2[\hat A,\hat B]/2$ commute.
(One can also check directly that $e^{(\hat A+\hat B)x}e^{x^2\hat C/2}$
satisfies \eqref{L03:eq:G-left} and equals $\Id$ at $x=0$. The solution of
a linear differential equation with a given initial value is unique, so it
must coincide with $\hat G(x)$.)
\origpage{21}
Therefore
\begin{equation*}
  e^{x\hat A}e^{x\hat B} = e^{(\hat A+\hat B)x}\,e^{\frac{x^2}{2}
  [\hat A,\hat B]}
  \quad\Longleftrightarrow\quad
  e^{x\hat A}e^{x\hat B}e^{-\frac{x^2}{2}[\hat A,\hat B]}
  = e^{(\hat A+\hat B)x} ,
\end{equation*}
which is \eqref{L03:eq:bch-a}. Since $\hat A+\hat B=\hat B+\hat A$, we can
exchange $\hat A$ and $\hat B$ to get
\begin{equation*}
  e^{x\hat B}e^{x\hat A}e^{-\frac{x^2}{2}[\hat B,\hat A]}
  = e^{(\hat B+\hat A)x}
  \quad\Longleftrightarrow\quad
  e^{(\hat A+\hat B)x} = e^{x\hat B}e^{x\hat A}e^{\frac{x^2}{2}
  [\hat A,\hat B]} ,
\end{equation*}
which is \eqref{L03:eq:bch-b}. This completes the proof.

\begin{remark}
\Cref{L03:eq:bch} is the simplest case of the
\emph{Baker--Campbell--Hausdorff} formula, which in general expresses
$\ln(e^{\hat X}e^{\hat Y})$ as a series of nested commutators
\citep{Hall2015},
\begin{equation*}
  e^{\hat X}e^{\hat Y} = \exp\Bigl(\hat X+\hat Y+\frac12[\hat X,\hat Y]
  + \frac1{12}\bigl[\hat X,[\hat X,\hat Y]\bigr]
  + \frac1{12}\bigl[\hat Y,[\hat Y,\hat X]\bigr] + \cdots\Bigr) .
\end{equation*}
Under the conditions \eqref{L03:eq:bch-cond} all the terms beyond the first
commutator vanish, and we recover \eqref{L03:eq:bch-a} with $x=1$. In
quantum optics the special case \eqref{L03:eq:bch} is the one used most
often, sometimes under the name of Glauber's formula
\citep{Louisell1973,GerryKnight2005}. Equating \eqref{L03:eq:bch-a} and
\eqref{L03:eq:bch-b} with $x=1$ we also obtain the \emph{Weyl form}
$e^{\hat A}e^{\hat B}=e^{\hat B}e^{\hat A}e^{[\hat A,\hat B]}$: the two
exponentials commute up to a c-number factor.
\end{remark}

\section{Exercises}\label{L03:sec:exercises}
\ifsolutions
Solutions are given in \cref{L03:sec:solutions}.
\fi

\begin{exercise}[Two definitions, one operator]\label{L03:ex:pauli}
Let $\sigma_x=\left(\begin{smallmatrix}0&1\\1&0\end{smallmatrix}\right)$.
Compute $e^{i\theta\sigma_x}$, with $\theta\in\R$, in two ways: with the
spectral definition \eqref{L03:eq:def-spectral} and with the Taylor series
\eqref{L03:eq:def-taylor}. Check that the result is unitary.
\end{exercise}

\begin{exercise}[The delta function of an operator]\label{L03:ex:delta}
\origpage{3}
Given the generic operator $\hat A$, define $\delta(\hat A)$, where
$\delta(x)$ is the Dirac delta \enquote{function} such that
\begin{equation*}
  g(0) = \int_{-\infty}^{\infty}g(x)\,\delta(x)\,\dd x
\end{equation*}
for any smooth function $g(x)$. Is $\delta(x)$ regular at $x=0$?
\end{exercise}

\begin{exercise}[Derivative with respect to $\ad$]\label{L03:ex:dad}
\origpage{17}
Prove \cref{L03:eq:d-dad}, that is, show that
\begin{equation*}
  \frac{\partial f(\ah,\ad)}{\partial\ad} = \bigl[\ah,f(\ah,\ad)\bigr] .
\end{equation*}
\end{exercise}

\begin{exercise}[Ordered forms of the displacement operator]
\label{L03:ex:normal-D}
\origpage{21}
Using \eqref{L03:eq:bch-a} and \eqref{L03:eq:bch-b}, show that
$\hat D(\alpha)=\exp(\alpha\ad-\alpha^*\ah)$ can be written as
\begin{align*}
  \hat D(\alpha)
  &= e^{\alpha\ad}\,e^{-\alpha^*\ah}\,e^{-|\alpha|^2/2}
   = \no{\hat D(\alpha)}\,e^{-|\alpha|^2/2}\\
  &= e^{-\alpha^*\ah}\,e^{\alpha\ad}\,e^{|\alpha|^2/2}
   = \ano{\hat D(\alpha)}\,e^{|\alpha|^2/2} .
\end{align*}
Deduce that $\langle0|\hat D(\alpha)|0\rangle=e^{-|\alpha|^2/2}$ and that
$\hat D(\alpha)|0\rangle=e^{-|\alpha|^2/2}\,e^{\alpha\ad}|0\rangle$.
\end{exercise}

\begin{exercise}[Product of two displacements]\label{L03:ex:DD}
Show that
\begin{equation*}
  \hat D(\alpha)\,\hat D(\beta)
  = e^{(\alpha\beta^*-\alpha^*\beta)/2}\,\hat D(\alpha+\beta) ,
\end{equation*}
and hence that $\hat D(\alpha)\hat D(\beta)=e^{\alpha\beta^*-\alpha^*\beta}
\,\hat D(\beta)\hat D(\alpha)$: two displacements commute only up to a
phase factor.
\end{exercise}

\begin{exercise}[Rotating a displacement]\label{L03:ex:RD}
Using \eqref{L03:eq:n-f}, show that
\begin{equation*}
  e^{i\theta\hat n}\,\hat D(\alpha)\,e^{-i\theta\hat n}
  = \hat D(\alpha e^{i\theta}) ,
\end{equation*}
and interpret the result with the help of \cref{L03:fig:phasespace}.
\end{exercise}

\ifsolutions
\section{Solutions to the exercises}\label{L03:sec:solutions}

\paragraph{Exercise~\ref*{L03:ex:pauli}.}
\emph{Spectral definition.} The eigenvalues of $\sigma_x$ are $\pm1$, with
eigenvectors $|\pm\rangle=(1,\pm1)^T/\sqrt2$ and projectors
$|\pm\rangle\langle\pm|=\frac12(\Id\pm\sigma_x)$. Then
\begin{equation*}
  e^{i\theta\sigma_x} = e^{i\theta}\,\tfrac12(\Id+\sigma_x)
  + e^{-i\theta}\,\tfrac12(\Id-\sigma_x)
  = \cos\theta\,\Id + i\sin\theta\,\sigma_x .
\end{equation*}
\emph{Taylor series.} Since $\sigma_x^2=\Id$, the even powers are $\Id$ and
the odd ones are $\sigma_x$:
\begin{equation*}
  e^{i\theta\sigma_x} = \sum_{k\text{ even}}\frac{(i\theta)^k}{k!}\,\Id
  + \sum_{k\text{ odd}}\frac{(i\theta)^k}{k!}\,\sigma_x
  = \cos\theta\,\Id + i\sin\theta\,\sigma_x .
\end{equation*}
The two definitions agree, as they must for an entire function of a
bounded operator. In matrix form, $e^{i\theta\sigma_x}=\left(
\begin{smallmatrix}\cos\theta&i\sin\theta\\ i\sin\theta&\cos\theta
\end{smallmatrix}\right)$, whose columns are orthonormal: the matrix is
unitary, as \eqref{L03:eq:unitary} predicts.

\paragraph{Exercise~\ref*{L03:ex:delta}.}
No: $\delta(x)$ is not even a function. It has no finite value at $x=0$
and certainly no Taylor expansion, so \eqref{L03:eq:def-taylor} cannot be
used. For a Hermitian $\hat A$ we may try the spectral definition. With a
discrete spectrum, $\delta(\hat A)=\sum_n\delta(a_n)|a_n\rangle\langle a_n|$
is meaningless as an operator: the coefficient is zero if $a_n\neq0$ and
infinite if $a_n=0$. The delta of an operator makes sense only for a
continuous spectrum, where it lives under an integral. If $\hat A=\int\dd a
\,a\,|a\rangle\langle a|$, with $\langle a|a'\rangle=\delta(a-a')$, then
$f(\hat A)=\int\dd a\,f(a)\,|a\rangle\langle a|$ and
\begin{equation*}
  \delta(\hat A-a_0\Id) = \int\dd a\;\delta(a-a_0)\,|a\rangle\langle a|
  = |a_0\rangle\langle a_0| .
\end{equation*}
For example, $\delta(\hat Q-q\Id)=|q\rangle\langle q|$, and
$\langle\psi|\delta(\hat Q-q\Id)|\psi\rangle=|\psi(q)|^2$ is the probability
density of finding the particle at $q$. Alternatively, the Fourier
representation $\delta(x)=(2\pi)^{-1}\int\dd k\,e^{ikx}$ suggests
\begin{equation*}
  \delta(\hat A-a_0\Id) = \frac{1}{2\pi}\int_{-\infty}^{\infty}\dd k\;
  e^{ik(\hat A-a_0\Id)} ,
\end{equation*}
which needs only the exponential, defined by its everywhere-convergent
Taylor series. For a Hermitian $\hat A$ it reproduces the result above,
since $(2\pi)^{-1}\int\dd k\,e^{ik(a-a_0)}=\delta(a-a_0)$.

\paragraph{Exercise~\ref*{L03:ex:dad}.}
By \eqref{L03:eq:shift-ad} and \eqref{L03:eq:small-b}, writing $f$ for
$f(\ah,\ad)$,
\begin{align*}
  f(\ah,\ad+\alpha^*\Id) &= e^{\alpha^*\ah}f\,e^{-\alpha^*\ah}
  \simeq (\Id+\alpha^*\ah)\,f\,(\Id-\alpha^*\ah)\\
  &= f + \alpha^*(\ah f-f\ah) - (\alpha^*)^2\,\ah f\ah .
\end{align*}
Hence
\begin{equation*}
  \frac{\partial f(\ah,\ad)}{\partial\ad}
  = \lim_{\alpha^*\to0}\frac{f(\ah,\ad+\alpha^*\Id)-f(\ah,\ad)}{\alpha^*}
  = \bigl[\ah,f(\ah,\ad)\bigr] .
\end{equation*}
Check: for $f=(\ad)^n$ the left-hand side is $n(\ad)^{n-1}$, which agrees
with \eqref{L03:eq:comm-powers}.

\paragraph{Exercise~\ref*{L03:ex:normal-D}.}
Take $x=1$, $\hat A=\alpha\ad$ and $\hat B=-\alpha^*\ah$. Then
$[\hat A,\hat B]=-|\alpha|^2[\ad,\ah]=|\alpha|^2\,\Id$ is a c-number, so
that \eqref{L03:eq:bch-cond} holds, and \eqref{L03:eq:bch-a},
\eqref{L03:eq:bch-b} give
\begin{equation*}
  \hat D(\alpha) = e^{\alpha\ad}e^{-\alpha^*\ah}e^{-|\alpha|^2/2}
  = e^{-\alpha^*\ah}e^{\alpha\ad}e^{|\alpha|^2/2} .
\end{equation*}
In the
notation of Lecture~1 the normal-order symbol moves all the $\ah$ to the
right as if they commuted with the $\ad$, so that
$\no{\exp(\alpha\ad-\alpha^*\ah)}=e^{\alpha\ad}e^{-\alpha^*\ah}$; similarly,
$\ano{\exp(\alpha\ad-\alpha^*\ah)}=e^{-\alpha^*\ah}e^{\alpha\ad}$. (b) Since
$\ah|0\rangle=0$, $e^{-\alpha^*\ah}|0\rangle=|0\rangle$, so that
$\hat D(\alpha)|0\rangle=e^{-|\alpha|^2/2}e^{\alpha\ad}|0\rangle$. Also,
$\langle0|e^{\alpha\ad}=(e^{\alpha^*\ah}|0\rangle)^\dagger=\langle0|$, so
that $\langle0|\hat D(\alpha)|0\rangle=e^{-|\alpha|^2/2}$.

\paragraph{Exercise~\ref*{L03:ex:DD}.}
Let $\hat X=\alpha\ad-\alpha^*\ah$ and $\hat Y=\beta\ad-\beta^*\ah$. Then
\begin{equation*}
  [\hat X,\hat Y] = -\alpha\beta^*[\ad,\ah] - \alpha^*\beta\,[\ah,\ad]
  = (\alpha\beta^*-\alpha^*\beta)\,\Id = 2i\operatorname{Im}(\alpha\beta^*)
  \,\Id ,
\end{equation*}
a c-number. \Cref{L03:eq:bch-a} with $x=1$ gives $e^{\hat X}e^{\hat Y}=
e^{\hat X+\hat Y}e^{[\hat X,\hat Y]/2}$, that is,
\begin{equation*}
  \hat D(\alpha)\hat D(\beta)
  = e^{(\alpha\beta^*-\alpha^*\beta)/2}\,\hat D(\alpha+\beta) .
\end{equation*}
Exchanging $\alpha$ and $\beta$ changes the sign of the exponent, and
combining the two relations we obtain $\hat D(\alpha)\hat D(\beta)=
e^{\alpha\beta^*-\alpha^*\beta}\,\hat D(\beta)\hat D(\alpha)$. The phase
$\operatorname{Im}(\alpha\beta^*)$ is, up to the sign, the area of the
parallelogram spanned by $\alpha$ and $\beta$ in the complex plane.

\paragraph{Exercise~\ref*{L03:ex:RD}.}
With $x=i\theta$, \eqref{L03:eq:n-f} reads $e^{i\theta\hat n}f(\ah,\ad)
e^{-i\theta\hat n}=f(\ah e^{-i\theta},\ad e^{i\theta})$. (Note that this
uses \eqref{L03:eq:n-ad} for an imaginary $x$.) Applied to
$\hat D(\alpha)=\exp(\alpha\ad-\alpha^*\ah)$ it gives
\begin{equation*}
  e^{i\theta\hat n}\,\hat D(\alpha)\,e^{-i\theta\hat n}
  = \exp\bigl(\alpha e^{i\theta}\ad - \alpha^*e^{-i\theta}\ah\bigr)
  = \hat D(\alpha e^{i\theta}) .
\end{equation*}
In words, $\hat R^\dagger(\theta)\hat D(\alpha)\hat R(\theta)=\hat D(\alpha
e^{i\theta})$, i.e.\ $\hat R(\theta)\hat D(\alpha e^{i\theta})\hat R^\dagger
(\theta)=\hat D(\alpha)$. Equivalently, $\hat R(\theta)\hat D(\alpha)
\hat R^\dagger(\theta)=\hat D(\alpha e^{-i\theta})$: rotating, displacing
by $\alpha$ and rotating back is the same as displacing by the rotated
vector $\alpha e^{-i\theta}$, in agreement with the clockwise rotation of
\cref{L03:fig:phasespace}b.
\fi

%
%
\lecture{4}{More Operator Theorems}
\renewcommand{\origprefix}{M}    

\begin{lecturesummary}
In Lecture~3 we proved the Baker--Campbell--Hausdorff formula by solving a
differential equation for $e^{x\hat A}e^{x\hat B}$. Here we learn a more
systematic version of the same idea, the \emph{disentangling} technique. We
write an exponential of a sum of operators as a product of exponentials
with unknown coefficients, differentiate, and reduce the problem to
ordinary differential equations for the coefficients. We re-derive the
Baker--Campbell--Hausdorff formula, treat the case $[\hat A,\hat B]=-\hat A$,
and prove the two disentangling theorems for the algebras $\mathfrak{su}(2)$
and $\mathfrak{su}(1,1)$. In quantum optics the first one describes the
beam splitter; the second one gives the photon-number expansion of the
squeezed vacuum.
\end{lecturesummary}

\lecturetoc

\section{A second proof of the Baker--Campbell--Hausdorff formula}
\label{L04:sec:bch}
\origpage{1}
Let us see a different demonstration of the Campbell--Baker--Hausdorff
(CBH) theorem of Lecture~3, in order to learn a new technique. Let
$\hat A$ and $\hat B$ be such that
\begin{equation}\label{L04:eq:cond1}
  \bigl[\hat A,[\hat A,\hat B]\bigr] = 0 = \bigl[\hat B,[\hat A,\hat B]\bigr] ,
\end{equation}
and consider the function
\begin{equation}\label{L04:eq:F1}
  \hat F_1(\theta) = \exp\bigl[\theta(\hat A+\hat B)\bigr] , \qquad
  \theta\in\R .
\end{equation}
We would like to rewrite $\hat F_1(\theta)$ in such a way that all the
$\hat A$ operators appear to the left of the $\hat B$ operators. In
principle we know how to do this, because
\begin{equation}\label{L04:eq:swap}
  \hat B\hat A = \hat B\hat A - \hat A\hat B + \hat A\hat B
  = \hat A\hat B - [\hat A,\hat B] .
\end{equation}
So we can use this relation many times in the expansion
\begin{equation*}
  \hat F_1(\theta) = \sum_{n=0}^{\infty}\frac{\theta^n}{n!}\,
  (\hat A+\hat B)^n ,
\end{equation*}
where
\begin{align*}
  (\hat A+\hat B)^n &= (\hat A+\hat B)(\hat A+\hat B)(\hat A+\hat B)^{n-2}
   = \bigl(\hat A^2+\hat A\hat B+\hat B\hat A+\hat B^2\bigr)
     (\hat A+\hat B)^{n-2}\\
  &= \bigl(\hat A^2+2\hat A\hat B-[\hat A,\hat B]+\hat B^2\bigr)
     (\hat A+\hat B)^{n-2} ,
\end{align*}
\origpage{2}
that is,
\begin{equation*}
  (\hat A+\hat B)^n
  = \bigl(\hat A^2+2\hat A\hat B+\hat B^2\bigr)(\hat A+\hat B)^{n-2}
   - (\hat A+\hat B)^{n-2}\,[\hat A,\hat B] ,
\end{equation*}
because, by \eqref{L04:eq:cond1}, $[\hat A,\hat B]$ commutes with both
$\hat A$ and $\hat B$. Proceeding in this way, we expect that
$\hat F_1(\theta)$ can be expressed as a function of $\hat A$, times a
function of $\hat B$, times a function of $[\hat A,\hat B]$, that is
\begin{equation}\label{L04:eq:ansatz1}
  \hat F_1(\theta) = \exp\bigl[p(\theta)\hat A\bigr]\,
  \exp\bigl[q(\theta)\hat B\bigr]\,\exp\bigl\{r(\theta)[\hat A,\hat B]\bigr\} ,
\end{equation}
where $p=p(\theta)$, $q=q(\theta)$ and $r=r(\theta)$ are functions to be
determined by imposing the equality \eqref{L04:eq:ansatz1}. Let us
differentiate both sides of \eqref{L04:eq:ansatz1} with respect to
$\theta$. On the left,
\begin{equation}\label{L04:eq:dF1-left}
  \frac{\dd\hat F_1(\theta)}{\dd\theta}
  = \frac{\dd}{\dd\theta}\exp\bigl[\theta(\hat A+\hat B)\bigr]
  = (\hat A+\hat B)\,\hat F_1(\theta) .
\end{equation}
On the right, writing $p'=\dd p/\dd\theta$, etc.,
\begin{align*}
  \frac{\dd\hat F_1(\theta)}{\dd\theta}
  &= p'\hat A\,\hat F_1(\theta)
   + e^{p\hat A}\,q'\hat B\,e^{q\hat B}e^{r[\hat A,\hat B]}
   + e^{p\hat A}e^{q\hat B}e^{r[\hat A,\hat B]}\,r'[\hat A,\hat B]\\
  &= \Bigl\{p'\hat A + q'\,\bigl(e^{p\hat A}\hat B\,e^{-p\hat A}\bigr)
   + r'[\hat A,\hat B]\Bigr\}\,\hat F_1(\theta) .
\end{align*}
(In the second term we inserted $e^{-p\hat A}e^{p\hat A}=\Id$ after
$\hat B$; in the third term we moved $[\hat A,\hat B]$ to the far left,
which is allowed because it commutes with $\hat A$ and $\hat B$.) From the
operator expansion theorem of Lecture~3, $e^{p\hat A}\hat B\,e^{-p\hat A}=
\hat B+p\,[\hat A,\hat B]$.
\origpage{3}
So we can rewrite the last expression as
\begin{equation}\label{L04:eq:dF1-right}
  \frac{\dd\hat F_1(\theta)}{\dd\theta}
  = \Bigl\{p'\hat A + q'\hat B + (p\,q'+r')\,[\hat A,\hat B]\Bigr\}\,
  \hat F_1(\theta) .
\end{equation}
Equating \eqref{L04:eq:dF1-left} and \eqref{L04:eq:dF1-right}, and
multiplying both sides from the right by $\hat F_1^{-1}(\theta)=
\exp[-\theta(\hat A+\hat B)]$, we find
\begin{equation}\label{L04:eq:match1}
  \hat A + \hat B = p'\hat A + q'\hat B + (p\,q'+r')\,[\hat A,\hat B] ,
\end{equation}
which implies
(provided $\hat A$, $\hat B$ and $[\hat A,\hat B]$ are linearly
independent, so that their coefficients can be compared one by one)
\begin{equation}\label{L04:eq:ode1}
  \frac{\dd p}{\dd\theta} = 1 , \qquad \frac{\dd q}{\dd\theta} = 1 , \qquad
  p(\theta) + \frac{\dd r}{\dd\theta} = 0 ,
\end{equation}
where in the last equation we have used $q'=1$. We have to solve these
differential equations with the initial conditions
\begin{equation*}
  \hat F_1(0) = e^{\theta(\hat A+\hat B)}\at{\theta=0} = \Id
  = e^{p(0)\hat A}\,e^{q(0)\hat B}\,e^{r(0)[\hat A,\hat B]} ,
\end{equation*}
that is, $p(0)=0$, $q(0)=0$ and $r(0)=0$.
Therefore
\begin{equation*}
  \frac{\dd p}{\dd\theta} = 1 \quad\Longrightarrow\quad
  \int\frac{\dd p}{\dd\theta}\,\dd\theta = \int\dd\theta + c
  \quad\Longleftrightarrow\quad p(\theta) = \theta + c ;
\end{equation*}
$p(0)=0$ gives $c=0$, so that $p(\theta)=\theta$. Similarly,
$q(\theta)=\theta$.
\origpage{4}
The last one is
\begin{equation*}
  p(\theta) + \frac{\dd r}{\dd\theta} = 0
  \quad\Longleftrightarrow\quad
  r(\theta) = -\int p(\theta)\,\dd\theta + c = -\int\theta\,\dd\theta + c
  = -\frac{\theta^2}{2} + c ,
\end{equation*}
and $r(0)=0$ gives $c=0$, so that $r(\theta)=-\theta^2/2$. Therefore, we can
rewrite \eqref{L04:eq:ansatz1} as
\begin{equation}\label{L04:eq:bch}
  e^{\theta(\hat A+\hat B)} = e^{\theta\hat A}\,e^{\theta\hat B}\,
  e^{-\frac{\theta^2}{2}[\hat A,\hat B]} .
\end{equation}
We have thus found again the CBH theorem. Now we are going to apply this
technique to other functions of operators.

\begin{remark}
The method works because $\hat A$, $\hat B$ and $[\hat A,\hat B]$ span a
space of operators which is closed under commutation: a \emph{Lie
algebra}, here the Heisenberg--Weyl algebra. Every similarity
transformation $e^{p\hat A}\hat Xe^{-p\hat A}$ of an element $\hat X$ of the
algebra stays in the algebra, so that the differential equation for
$\hat F(\theta)$ reduces to a finite set of \emph{ordinary} differential
equations for the coefficients. The solution is unique, because both sides
of \eqref{L04:eq:ansatz1} satisfy $\dd\hat F/\dd\theta=(\hat A+\hat B)
\hat F$ with $\hat F(0)=\Id$. However, the factorized form may exist only
for a restricted range of $\theta$, as we shall see in
\cref{L04:sec:su2}. This technique goes back to the work of Wei and Norman
\citep{WeiNorman1963} and is reviewed in \citep{Wilcox1967}.
\end{remark}

\section{A second theorem: \texorpdfstring{$[\hat A,\hat B]=-\hat A$}{[A,B]=-A}}
\label{L04:sec:second}
\origpage{5}
Let again
\begin{equation}\label{L04:eq:F2}
  \hat F_2(\theta) = \exp\bigl[\theta(\hat A+\hat B)\bigr] ,
\end{equation}
but now
\begin{equation}\label{L04:eq:cond2}
  [\hat A,\hat B] = -\hat A ,
\end{equation}
so that
\begin{equation*}
  \bigl[\hat A,[\hat A,\hat B]\bigr] = 0 , \qquad
  \bigl[\hat B,[\hat A,\hat B]\bigr] = [\hat B,-\hat A] = [\hat A,\hat B]
  = -\hat A \neq 0 .
\end{equation*}
The conditions \eqref{L04:eq:cond1} are not satisfied, and the CBH theorem
cannot be used. However, $\hat A$ and $\hat B$ alone already form a Lie
algebra, and therefore we expect to write
\begin{equation}\label{L04:eq:ansatz2}
  \hat F_2(\theta) = \exp\bigl[\theta(\hat A+\hat B)\bigr]
  = \exp\bigl[p(\theta)\hat A\bigr]\,\exp\bigl[q(\theta)\hat B\bigr] .
\end{equation}
We proceed as before:
\begin{equation}\label{L04:eq:dF2-left}
  \frac{\dd\hat F_2(\theta)}{\dd\theta}
  = \frac{\dd}{\dd\theta}\,e^{\theta(\hat A+\hat B)}
  = (\hat A+\hat B)\,\hat F_2(\theta) ,
\end{equation}
and
\begin{align*}
  \frac{\dd\hat F_2(\theta)}{\dd\theta}
  &= p'\hat A\,\hat F_2(\theta) + e^{p\hat A}\,q'\hat B\,e^{q\hat B}
   = p'\hat A\,\hat F_2(\theta) + q'\,\bigl(e^{p\hat A}\hat B\,e^{-p\hat A}
     \bigr)\,e^{p\hat A}e^{q\hat B}\\
  &= \Bigl[p'\hat A + q'\,e^{p\hat A}\hat B\,e^{-p\hat A}\Bigr]\,
     \hat F_2(\theta) .
\end{align*}
\origpage{6}
We use again the operator expansion theorem:
\begin{equation*}
  e^{p\hat A}\hat B\,e^{-p\hat A}
  = \hat B + p\,\underbrace{[\hat A,\hat B]}_{=\,-\hat A}
  + \frac{p^2}{2}\,\underbrace{[\hat A,-\hat A]}_{=\,0} + 0
  = \hat B - p\,\hat A ,
\end{equation*}
so that
\begin{equation}\label{L04:eq:dF2-right}
  \frac{\dd\hat F_2(\theta)}{\dd\theta}
  = \Bigl[p'\hat A + q'\,(\hat B - p\,\hat A)\Bigr]\,\hat F_2(\theta) .
\end{equation}
Equating \eqref{L04:eq:dF2-left} with \eqref{L04:eq:dF2-right} we get
\begin{equation*}
  \hat A + \hat B = \hat A\,(p'-q'p) + q'\hat B
  \quad\Longrightarrow\quad
  \frac{\dd q}{\dd\theta} = 1 , \qquad
  \frac{\dd p}{\dd\theta} - \frac{\dd q}{\dd\theta}\,p = 1
  = \frac{\dd p}{\dd\theta} - p ,
\end{equation*}
with the initial conditions
\begin{equation*}
  \hat F_2(0) = \exp\bigl[0\,(\hat A+\hat B)\bigr] = \Id
  = e^{p(0)\hat A}\,e^{q(0)\hat B}
  \quad\Longrightarrow\quad p(0) = 0 = q(0) .
\end{equation*}
Therefore, we find $q(\theta)=\theta$,
and
\begin{equation*}
  \frac{\dd p}{1+p} = \dd\theta
  \quad\Longleftrightarrow\quad
  \frac{\dd(1+p)}{1+p} = \dd\theta
  \quad\Longrightarrow\quad \ln(1+p) = \theta + c_1 ,
\end{equation*}
that is, $1+p(\theta)=c_2\,e^\theta$ and $p(\theta)=c_2\,e^\theta-1$. Then
$p(0)=c_2-1=0$ gives $c_2=1$.
\origpage{7}
Thus,
\begin{equation*}
  q(\theta) = \theta , \qquad p(\theta) = e^\theta - 1 ,
\end{equation*}
and
\begin{equation}\label{L04:eq:thm2a}
  \exp\bigl[\theta(\hat A+\hat B)\bigr]
  = \exp\bigl[(e^\theta-1)\hat A\bigr]\,\exp\bigl(\theta\hat B\bigr) ,
  \qquad [\hat A,\hat B] = -\hat A .
\end{equation}
To obtain the same formula but with the opposite ordering of $\hat A$ and
$\hat B$, we rewrite, using the similarity transformation of Lecture~3,
\begin{align*}
  e^{(e^\theta-1)\hat A}\,e^{\theta\hat B}
  &= e^{\theta\hat B}\Bigl[e^{-\theta\hat B}\,e^{(e^\theta-1)\hat A}\,
     e^{\theta\hat B}\Bigr]
   = e^{\theta\hat B}\exp\Bigl\{e^{-\theta\hat B}\,(e^\theta-1)\hat A\,
     e^{\theta\hat B}\Bigr\}\\
  &= e^{\theta\hat B}\exp\Bigl\{(e^\theta-1)\bigl(e^{-\theta\hat B}\hat A\,
     e^{\theta\hat B}\bigr)\Bigr\} ,
\end{align*}
where, since $[-\theta\hat B,\hat A]=\theta[\hat A,\hat B]=-\theta\hat A$,
\begin{align*}
  e^{-\theta\hat B}\hat A\,e^{\theta\hat B}
  &= \hat A + [-\theta\hat B,\hat A]
   + \frac{1}{2!}\bigl[-\theta\hat B,[-\theta\hat B,\hat A]\bigr]\\
  &\qquad + \frac{1}{3!}\bigl[-\theta\hat B,[-\theta\hat B,[-\theta\hat B,
     \hat A]]\bigr] + \cdots\\
  &= \hat A - \theta\hat A + \frac{\theta^2}{2!}\,\hat A
   - \frac{\theta^3}{3!}\,\hat A + \cdots = \hat A\,e^{-\theta} .
\end{align*}
\origpage{8}
Therefore
\begin{equation*}
  e^{(e^\theta-1)\hat A}\,e^{\theta\hat B}
  = e^{\theta\hat B}\,e^{(e^\theta-1)\hat A e^{-\theta}}
  = e^{\theta\hat B}\,e^{\hat A(1-e^{-\theta})} ,
\end{equation*}
that is,
\begin{equation}\label{L04:eq:thm2b}
  \exp\bigl[\theta(\hat A+\hat B)\bigr]
  = \exp\bigl(\theta\hat B\bigr)\,\exp\bigl\{\bigl[1-\exp(-\theta)\bigr]\hat A
  \bigr\} , \qquad [\hat A,\hat B] = -\hat A .
\end{equation}

\begin{example}\label{L04:ex:adn}
Since $[\hat n,\ad]=\ad$ (Lecture~3), the pair $\hat A=\ad$, $\hat B=\hat n$
satisfies $[\hat A,\hat B]=-\hat A$, and \eqref{L04:eq:thm2a},
\eqref{L04:eq:thm2b} give
\begin{equation*}
  e^{\theta(\ad+\hat n)} = e^{(e^\theta-1)\ad}\,e^{\theta\hat n}
  = e^{\theta\hat n}\,e^{(1-e^{-\theta})\ad} .
\end{equation*}
Acting on the vacuum, since $e^{\theta\hat n}|0\rangle=|0\rangle$, the
first form gives $e^{\theta(\ad+\hat n)}|0\rangle=e^{(e^\theta-1)\ad}|0\rangle$: an
unnormalized coherent state (Lecture~3). The second form gives the same
result, since $e^{\theta\hat n}(\ad)^k|0\rangle=e^{k\theta}(\ad)^k|0\rangle$
and $(1-e^{-\theta})^ke^{k\theta}=(e^\theta-1)^k$.
\end{example}

\section{Angular momentum: an \texorpdfstring{$\mathfrak{su}(2)$}{su(2)}
  disentangling theorem}\label{L04:sec:su2}
Consider the angular momentum operators
\begin{equation*}
  \hat J_3 , \qquad \hat J_+ = \hat J_1 + i\hat J_2 , \qquad
  \hat J_- = \hat J_1 - i\hat J_2 = (\hat J_+)^\dagger ,
\end{equation*}
such that
\begin{equation}\label{L04:eq:su2}
  [\hat J_3,\hat J_\pm] = \pm\hat J_\pm , \qquad
  [\hat J_+,\hat J_-] = 2\hat J_3 .
\end{equation}
(These follow from $[\hat J_j,\hat J_k]=i\epsilon_{jkl}\hat J_l$, in units
$\hbar=1$; they define the Lie algebra $\mathfrak{su}(2)$.) Consider the
function
\begin{equation}\label{L04:eq:F3}
  \hat F_3(\theta) = \exp\bigl[i\theta(\hat J_++\hat J_-)\bigr] .
\end{equation}
\origpage{9}
We would like to express this function as
\begin{equation}\label{L04:eq:ansatz3}
  \hat F_3(\theta)
  = \exp\bigl[ip(\theta)\hat J_+\bigr]\,\exp\bigl[iq(\theta)\hat J_3\bigr]\,
    \exp\bigl[ir(\theta)\hat J_-\bigr] .
\end{equation}
As we now know,
\begin{equation}\label{L04:eq:dF3-left}
  \frac{\dd\hat F_3}{\dd\theta} = i\,(\hat J_++\hat J_-)\,\hat F_3(\theta) ,
\end{equation}
and
\begin{align}
  \frac{\dd\hat F_3}{\dd\theta}
  &= i\Bigl[p'\hat J_+\hat F_3 + e^{ip\hat J_+}q'\hat J_3\,e^{iq\hat J_3}
     e^{ir\hat J_-} + e^{ip\hat J_+}e^{iq\hat J_3}r'\hat J_-\,e^{ir\hat J_-}
     \Bigr] \notag\\
  &= i\Bigl[p'\hat J_+ + q'\bigl(e^{ip\hat J_+}\hat J_3\,e^{-ip\hat J_+}\bigr)
     \notag\\
  &\qquad + r'\,e^{ip\hat J_+}\bigl\{e^{iq\hat J_3}\hat J_-e^{-iq\hat J_3}
     \bigr\}e^{-ip\hat J_+}\Bigr]\,\hat F_3(\theta) ,
     \label{L04:eq:dF3-right}
\end{align}
where, since $[ip\hat J_+,\hat J_3]=-ip\hat J_+$ commutes with $\hat J_+$,
\begin{equation}\label{L04:eq:J3-rot}
  e^{ip\hat J_+}\hat J_3\,e^{-ip\hat J_+} = \hat J_3 - ip\,\hat J_+ .
\end{equation}
\origpage{10}
Moreover,
\begin{equation*}
  e^{iq\hat J_3}\hat J_-e^{-iq\hat J_3} \equiv e^{\hat A}\hat B\,e^{-\hat A}
  \qquad\text{with}\qquad \hat A = iq\hat J_3 , \quad \hat B = \hat J_- ,
\end{equation*}
so that $[\hat A,\hat B]=iq[\hat J_3,\hat J_-]=-iq\hat J_-$ and
$[\hat A,[\hat A,\hat B]]=q^2[\hat J_3,\hat J_-]=-q^2\hat J_-$. Then
\begin{equation}\label{L04:eq:Jm-rot1}
  e^{iq\hat J_3}\hat J_-e^{-iq\hat J_3}
  = \hat J_- - iq\,\hat J_- + \frac{1}{2!}\,(-q^2)\,\hat J_- + \cdots
  = \hat J_-\,e^{-iq} .
\end{equation}
Next,
\begin{equation*}
  e^{ip\hat J_+}\bigl\{e^{iq\hat J_3}\hat J_-e^{-iq\hat J_3}\bigr\}
  e^{-ip\hat J_+}
  = e^{-iq}\,e^{ip\hat J_+}\hat J_-e^{-ip\hat J_+} ,
\end{equation*}
where now $\hat A=ip\hat J_+$ and $\hat B=\hat J_-$, so that
\begin{align*}
  [\hat A,\hat B] &= ip\,[\hat J_+,\hat J_-] = 2ip\,\hat J_3 ,\\
  \bigl[\hat A,[\hat A,\hat B]\bigr] &= ip\,(2ip)\,
    \underbrace{[\hat J_+,\hat J_3]}_{=\,-\hat J_+} = 2p^2\,\hat J_+ ,\\
  \bigl[\hat A,[\hat A,[\hat A,\hat B]]\bigr] &= 0 .
\end{align*}
\origpage{11}
Thus
\begin{equation}\label{L04:eq:Jm-rot2}
  e^{ip\hat J_+}\hat J_-e^{-ip\hat J_+} = \hat J_- + 2ip\,\hat J_3
  + p^2\,\hat J_+ .
\end{equation}
As usual, equating \eqref{L04:eq:dF3-left} with \eqref{L04:eq:dF3-right}
we get
\begin{align*}
  \hat J_+ + \hat J_-
  &= p'\hat J_+ + q'\bigl(\hat J_3 - ip\hat J_+\bigr)
   + r'e^{-iq}\bigl(\hat J_- + 2ip\hat J_3 + p^2\hat J_+\bigr)\\
  &= \hat J_3\bigl(q' + 2ip\,e^{-iq}r'\bigr)
   + \hat J_+\bigl(p' - ip\,q' + r'e^{-iq}p^2\bigr)
   + \hat J_-\,r'e^{-iq} ,
\end{align*}
so that the coefficient of $\hat J_3$ must vanish and those of $\hat J_+$
and $\hat J_-$ must be equal to $1$. The initial conditions are
\begin{equation*}
  \hat F_3(0) = \Id = e^{ip(0)\hat J_+}\,e^{iq(0)\hat J_3}\,
  e^{ir(0)\hat J_-}
  \quad\Longrightarrow\quad p(0) = q(0) = r(0) = 0 .
\end{equation*}
From $r'e^{-iq}=1$ we get
\begin{equation}\label{L04:eq:r-su2}
  r' = e^{iq} ,
\end{equation}
and we substitute this into the other two equations:
\begin{subequations}\label{L04:eq:qp-su2}
\begin{align}
  q' + 2ip\,r'e^{-iq} &= q' + 2ip = 0 , \label{L04:eq:q-su2}\\
  p' - ip\,q' + r'e^{-iq}p^2 &= p' - ip\,q' + p^2 = 1 . \label{L04:eq:p-su2}
\end{align}
\end{subequations}
\origpage{12}
\Cref{L04:eq:q-su2} gives $q'=-2ip$, so that \eqref{L04:eq:p-su2} becomes
\begin{equation*}
  p' - ip\,\underbrace{(-2ip)}_{q'} + p^2 = p' - 2p^2 + p^2 = 1
  \quad\Longleftrightarrow\quad p' - p^2 = 1 ,
\end{equation*}
that is,
\begin{equation*}
  \frac{\dd p}{\dd\theta} = 1 + p^2
  \quad\Longrightarrow\quad
  \int\frac{\dd p}{1+p^2} = \tan^{-1}p = \theta + c
  \quad\Longrightarrow\quad p(\theta) = \tan(\theta+c) .
\end{equation*}
But $p(0)=\tan c=0$ gives $c=0$, so that $p(\theta)=\tan\theta$. Then
\eqref{L04:eq:q-su2} gives
\begin{equation*}
  \frac{\dd q}{\dd\theta} = -2i\tan\theta
  \quad\Longrightarrow\quad
  q(\theta) = -2i\underbrace{\int\tan\theta\,\dd\theta}_{=\,-\ln\cos\theta}
  + c = 2i\ln(\cos\theta) + c ,
\end{equation*}
and $q(0)=2i\ln1+c=0$ gives $c=0$. Then
\begin{equation*}
  q(\theta) = i\ln(\cos^2\theta) .
\end{equation*}
\origpage{13}
Finally, from \eqref{L04:eq:r-su2},
\begin{equation*}
  \frac{\dd r}{\dd\theta} = e^{iq(\theta)} = e^{i[2i\ln(\cos\theta)]}
  = e^{-\ln(\cos^2\theta)} = \frac{1}{\cos^2\theta} ,
\end{equation*}
so that
\begin{equation*}
  r(\theta) = \int\frac{\dd\theta}{\cos^2\theta} + c = \tan\theta + c ,
\end{equation*}
and $r(0)=0$ gives $c=0$: $r(\theta)=\tan\theta$. Gathering all these
results, and noting that $iq(\theta)=-\ln(\cos^2\theta)$, we get
\begin{align}
  \hat F_3(\theta) &= \exp\bigl[i\theta(\hat J_++\hat J_-)\bigr] \notag\\
  &= \exp\bigl(i\tan\theta\,\hat J_+\bigr)\,
     \exp\bigl[-\ln(\cos^2\theta)\,\hat J_3\bigr]\,
     \exp\bigl(i\tan\theta\,\hat J_-\bigr) . \label{L04:eq:su2-dis}
\end{align}

\begin{remark}
\Cref{L04:eq:su2-dis} holds for $|\theta|<\pi/2$ only. The left-hand side
is a regular unitary operator for every $\theta$: since $\hat J_++\hat J_-=
2\hat J_1$, it is $e^{2i\theta\hat J_1}$, a rotation by the angle $-2\theta$
about the axis $1$. The right-hand side, instead, diverges as
$\theta\to\pm\pi/2$. The reason is easy to see. Let $|j,-j\rangle$ be the
state with the lowest value of $\hat J_3$, so that $\hat J_-|j,-j\rangle=0$
and $\langle j,-j|\hat J_+=0$. Then the outer exponentials in
\eqref{L04:eq:su2-dis} act trivially on it, and $\langle j,-j|\hat F_3(\theta)
|j,-j\rangle=e^{j\ln(\cos^2\theta)}=\cos^{2j}\theta$, which vanishes at
$\theta=\pi/2$ (the rotation by $\pi$ maps $|j,-j\rangle$ onto
$|j,j\rangle$). No finite middle factor $\exp[iq\hat J_3]$ can produce a
vanishing diagonal element, so the factorized form cannot exist at
$\theta=\pm\pi/2$. Disentangling formulas are, in general, only local.
\end{remark}

\subsection{Two-mode realization: the beam splitter}\label{L04:sec:bs}
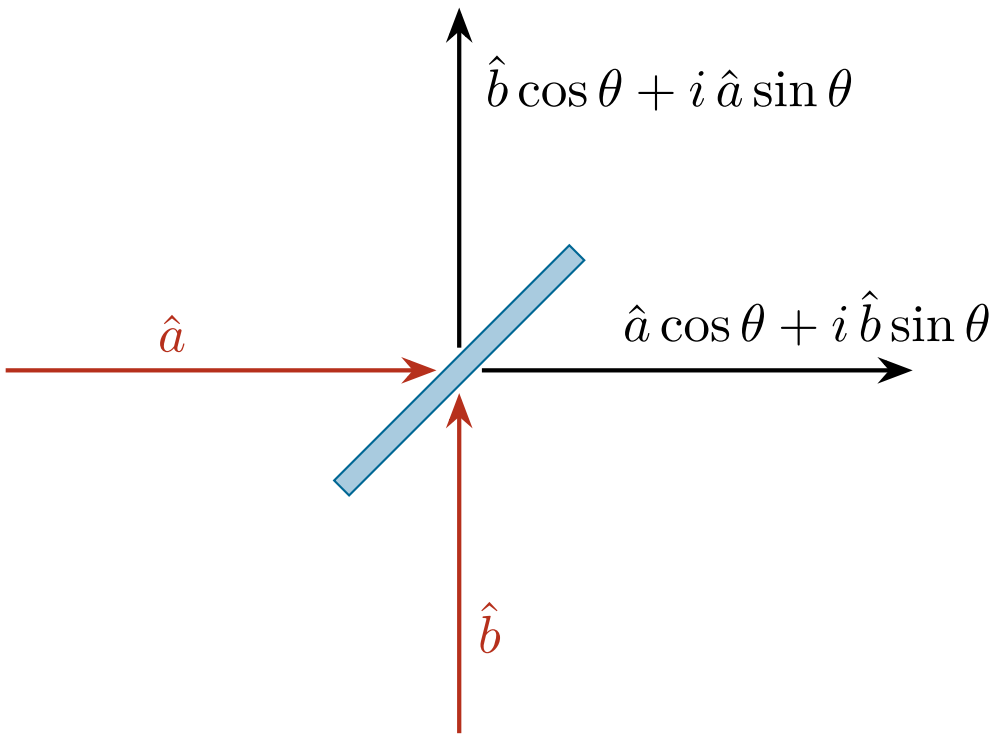
\begin{figure}[t]
\centering
\begin{tikzpicture}[>=Stealth, scale=1.0]
  \begin{scope}[rotate=-45]
    \fill[MidnightBlue!25] (-0.07,-1.1) rectangle (0.07,1.1);
    \draw[MidnightBlue] (-0.07,-1.1) rectangle (0.07,1.1);
  \end{scope}
  \draw[->,thick,BrickRed] (-3.0,0) -- (-0.15,0);
  \draw[->,thick,BrickRed] (0,-2.4) -- (0,-0.15);
  \draw[->,thick] (0.15,0) -- (3.0,0);
  \draw[->,thick] (0,0.15) -- (0,2.4);
  \node[BrickRed,above] at (-1.9,0) {$\ah$};
  \node[BrickRed,right] at (0,-1.7) {$\hat b$};
  \node[above] at (2.3,0.04) {$\ah\cos\theta+i\,\hat b\sin\theta$};
  \node[right] at (0.05,1.9) {$\hat b\cos\theta+i\,\ah\sin\theta$};
\end{tikzpicture}
\caption{A lossless beam splitter mixes two modes $\ah$ and $\hat b$. In the
Heisenberg picture the output modes are given by \eqref{L04:eq:bs-heis},
with transmission amplitude $\cos\theta$ and reflection amplitude
$i\sin\theta$. The operator $\hat{\mathcal B}(\theta)$ of \eqref{L04:eq:bs}
is $\hat F_3(\theta)$ in Schwinger's representation
\eqref{L04:eq:schwinger} of $\mathfrak{su}(2)$.}
\label{L04:fig:bs}
\end{figure}

\origpage{14}
How is this result related to quantum optics? If $\ah$ and $\hat b$ are
the annihilation operators of two modes of the electromagnetic field, with
\begin{equation*}
  [\ah,\ad] = 1 = [\hat b,\hat b^\dagger]
\end{equation*}
(and all the other commutators between $\ah$, $\ad$, $\hat b$, $\hat b^\dagger$
equal to zero), then it is easy to see that
\begin{equation}\label{L04:eq:schwinger}
  \hat J_3 = \frac12\bigl(\ad\ah - \hat b^\dagger\hat b\bigr) , \qquad
  \hat J_+ = \ad\hat b = (\hat J_-)^\dagger ,
\end{equation}
satisfy the commutation relations \eqref{L04:eq:su2}.
This is \emph{Schwinger's representation} of angular momentum
\citep{Schwinger1965} (\cref{L04:ex:bs}). With it,
\begin{equation}\label{L04:eq:bs}
  \hat F_3(\theta) = \exp\bigl[i\theta\bigl(\ad\hat b+\hat b^\dagger\ah
  \bigr)\bigr] \equiv \hat{\mathcal B}(\theta)
\end{equation}
is the operator of a lossless \textbf{beam splitter}
\citep{Yurke1986,Campos1989}. Indeed, by the operator expansion theorem
(\cref{L04:ex:bs}),
\begin{equation}\label{L04:eq:bs-heis}
  \hat{\mathcal B}^\dagger(\theta)\,\ah\,\hat{\mathcal B}(\theta)
  = \ah\cos\theta + i\,\hat b\sin\theta , \qquad
  \hat{\mathcal B}^\dagger(\theta)\,\hat b\,\hat{\mathcal B}(\theta)
  = \hat b\cos\theta + i\,\ah\sin\theta ,
\end{equation}
so that $\cos\theta$ and $i\sin\theta$ are the transmission and reflection
amplitudes, and $\cos^2\theta$ is the transmissivity
(\cref{L04:fig:bs}). The disentangled form \eqref{L04:eq:su2-dis} is a
convenient tool to calculate the output states of the beam splitter, as in
\cref{L04:ex:bs}.

\section{The \texorpdfstring{$\mathfrak{su}(1,1)$}{su(1,1)} disentanglement
  theorem}\label{L04:sec:su11}
\origpage{15}
In the study of \textsc{squeezed states} the following result is
particularly important:
\begin{align}
  \exp\bigl[i\theta(\hat K_++\hat K_-)\bigr]
  &= \exp\bigl[i(\tanh\theta)\hat K_+\bigr]\,
     \exp\bigl[-\ln(\cosh^2\theta)\,\hat K_3\bigr] \notag\\
  &\qquad\times\exp\bigl[i(\tanh\theta)\hat K_-\bigr] ,
     \label{L04:eq:su11-dis}
\end{align}
where
\begin{equation}\label{L04:eq:su11}
  [\hat K_3,\hat K_\pm] = \pm\hat K_\pm , \qquad
  [\hat K_+,\hat K_-] = -2\hat K_3 .
\end{equation}
The minus sign in the second relation is very important: it distinguishes
the algebra $\mathfrak{su}(1,1)$ from $\mathfrak{su}(2)$, \cref{L04:eq:su2}.

\paragraph{Proof.}
We proceed as before:
\begin{equation*}
  \hat F_4(\theta) = \exp\bigl[i\theta(\hat K_++\hat K_-)\bigr]
  = \exp\bigl[ip(\theta)\hat K_+\bigr]\,\exp\bigl[iq(\theta)\hat K_3\bigr]\,
    \exp\bigl[ir(\theta)\hat K_-\bigr] .
\end{equation*}
\origpage{16}
Then
\begin{equation}\label{L04:eq:dF4-left}
  \frac{\dd\hat F_4}{\dd\theta} = i\,(\hat K_++\hat K_-)\,\hat F_4(\theta) ,
\end{equation}
and, exactly as in \eqref{L04:eq:dF3-right},
\begin{align}
  \frac{\dd\hat F_4}{\dd\theta}
  &= i\Bigl\{p'\hat K_+ + q'\bigl(e^{ip\hat K_+}\hat K_3\,e^{-ip\hat K_+}\bigr)
     \notag\\
  &\qquad + r'\bigl[e^{ip\hat K_+}\bigl(e^{iq\hat K_3}\hat K_-\,e^{-iq\hat K_3}
     \bigr)e^{-ip\hat K_+}\bigr]\Bigr\}\,\hat F_4(\theta) ,
     \label{L04:eq:dF4-right}
\end{align}
where
\begin{equation*}
  e^{ip\hat K_+}\hat K_3\,e^{-ip\hat K_+} = e^{\hat A}\hat B\,e^{-\hat A}
  \qquad\text{with}\qquad \hat A = ip\hat K_+ , \quad \hat B = \hat K_3 ,
\end{equation*}
so that $[\hat A,\hat B]=ip[\hat K_+,\hat K_3]=-ip\hat K_+=-\hat A$ and
$[\hat A,[\hat A,\hat B]]=0$. Therefore
\begin{equation}\label{L04:eq:K3-rot}
  e^{ip\hat K_+}\hat K_3\,e^{-ip\hat K_+} = \hat K_3 - ip\,\hat K_+ .
\end{equation}
\origpage{17}
Next, $e^{iq\hat K_3}\hat K_-e^{-iq\hat K_3}=e^{\hat A}\hat B\,e^{-\hat A}$
with $\hat A=iq\hat K_3$, $\hat B=\hat K_-$, so that
\begin{align*}
  [\hat A,\hat B] &= iq\,[\hat K_3,\hat K_-] = -iq\,\hat K_- = -iq\,\hat B ,\\
  \bigl[\hat A,[\hat A,\hat B]\bigr] &= -iq\,[\hat A,\hat B] = -q^2\,\hat B ,\\
  \bigl[\hat A,[\hat A,[\hat A,\hat B]]\bigr] &= -q^2\,[\hat A,\hat B]
    = -q^2(-iq\,\hat B) = iq^3\,\hat B ,\\
  \bigl[\hat A,[\hat A,[\hat A,[\hat A,\hat B]]]\bigr] &= iq^3\,[\hat A,\hat B]
    = iq^3(-iq\,\hat B) = q^4\,\hat B ,
\end{align*}
etc. So
\begin{align*}
  e^{\hat A}\hat B\,e^{-\hat A}
  &= \hat B - iq\,\hat B - \frac{q^2}{2!}\,\hat B + \frac{iq^3}{3!}\,\hat B
   + \frac{q^4}{4!}\,\hat B + \cdots\\
  &= \hat B\left[1 - iq + \frac{(-iq)^2}{2!} + \frac{(-iq)^3}{3!}
   + \frac{(-iq)^4}{4!} + \cdots\right] = \hat B\,e^{-iq} ,
\end{align*}
that is,
\begin{equation}\label{L04:eq:Km-rot1}
  e^{iq\hat K_3}\hat K_-\,e^{-iq\hat K_3} = \hat K_-\,e^{-iq} .
\end{equation}
(This is the same as \eqref{L04:eq:Jm-rot1}: it uses only $[\hat K_3,
\hat K_-]=-\hat K_-$.)
\origpage{18}
Next,
\begin{equation*}
  e^{ip\hat K_+}\bigl(e^{iq\hat K_3}\hat K_-\,e^{-iq\hat K_3}\bigr)
  e^{-ip\hat K_+}
  = e^{-iq}\bigl(e^{ip\hat K_+}\hat K_-\,e^{-ip\hat K_+}\bigr) ,
\end{equation*}
where $e^{ip\hat K_+}\hat K_-e^{-ip\hat K_+}=e^{\hat A}\hat B\,e^{-\hat A}$
with $\hat A=ip\hat K_+$ and $\hat B=\hat K_-$, so that
\begin{align*}
  [\hat A,\hat B] &= ip\,[\hat K_+,\hat K_-] = -2ip\,\hat K_3 ,\\
  \bigl[\hat A,[\hat A,\hat B]\bigr] &= [ip\hat K_+,-2ip\hat K_3]
    = 2p^2\,[\hat K_+,\hat K_3] = -2p^2\,\hat K_+ ,\\
  \bigl[\hat A,[\hat A,[\hat A,\hat B]]\bigr] &= [ip\hat K_+,-2p^2\hat K_+]
    = 0 ,
\end{align*}
so that
\begin{equation}\label{L04:eq:Km-rot2}
  e^{ip\hat K_+}\hat K_-\,e^{-ip\hat K_+}
  = \hat K_- - 2ip\,\hat K_3 - p^2\,\hat K_+ .
\end{equation}
\origpage{19}
Then \eqref{L04:eq:dF4-right} becomes
\begin{align*}
  \frac{\dd\hat F_4}{\dd\theta}
  &= i\Bigl\{p'\hat K_+ + q'\bigl(\hat K_3-ip\hat K_+\bigr)
   + r'e^{-iq}\bigl(\hat K_--2ip\hat K_3-p^2\hat K_+\bigr)\Bigr\}\,
     \hat F_4(\theta)\\
  &= i\Bigl\{\hat K_+\bigl(p'-ip\,q'-r'e^{-iq}p^2\bigr)
   + \hat K_-\bigl(r'e^{-iq}\bigr)
   + \hat K_3\bigl(q'-2ip\,r'e^{-iq}\bigr)\Bigr\}\,\hat F_4(\theta)\\
  &= i\bigl\{\hat K_++\hat K_-\bigr\}\,\hat F_4(\theta) ,
\end{align*}
so that
\begin{equation*}
  p' - ip\,q' - \underbrace{r'e^{-iq}}_{=\,1}\,p^2 = 1 , \qquad
  r'e^{-iq} = 1 , \qquad
  q' - 2ip\,\underbrace{r'e^{-iq}}_{=\,1} = 0 .
\end{equation*}
In summary,
\begin{subequations}\label{L04:eq:su11-odes}
\begin{align}
  r' &= e^{iq} , \label{L04:eq:su11-a}\\
  q' - 2ip &= 0 , \label{L04:eq:su11-b}\\
  p' - ip\,q' - p^2 &= 1 . \label{L04:eq:su11-c}
\end{align}
\end{subequations}
\origpage{20}
Inserting \eqref{L04:eq:su11-b} into \eqref{L04:eq:su11-c},
\begin{equation*}
  p' - ip\,(2ip) - p^2 = 1
  \quad\Longleftrightarrow\quad p' + 2p^2 - p^2 = 1
  \quad\Longrightarrow\quad \frac{\dd p}{\dd\theta} = 1 - p^2 ,
\end{equation*}
so that
\begin{equation*}
  \int\frac{\dd p}{1-p^2} = \frac12\ln\left(\frac{1+p}{1-p}\right)
  = \theta + c
  \quad\Longrightarrow\quad
  \sqrt{\frac{1+p}{1-p}} = c_2\,e^\theta .
\end{equation*}
The initial condition $p(0)=0$ gives $c_2=1$, and then
\begin{equation*}
  p(\theta) = -\frac{1-e^{2\theta}}{1+e^{2\theta}}
  = \frac{e^\theta-e^{-\theta}}{e^\theta+e^{-\theta}} = \tanh\theta .
\end{equation*}
Then \eqref{L04:eq:su11-b} gives
\begin{equation*}
  \frac{\dd q}{\dd\theta} = 2i\tanh\theta
  \quad\Longrightarrow\quad
  q(\theta) = 2i\underbrace{\int\tanh\theta\,\dd\theta}_{=\,\ln(\cosh\theta)}
  + c ,
\end{equation*}
and $q(0)=0$ gives $c=0$, because $\cosh0=1$. So
\begin{equation*}
  q(\theta) = i\ln(\cosh^2\theta) , \qquad p(\theta) = \tanh\theta , \qquad
  \frac{\dd r}{\dd\theta} = e^{iq} = e^{-\ln(\cosh^2\theta)}
  = \frac{1}{\cosh^2\theta} .
\end{equation*}
\origpage{21}
Therefore
\begin{equation*}
  r(\theta) = \int\frac{\dd\theta}{\cosh^2\theta} + c = \tanh\theta + c ,
\end{equation*}
and $r(0)=0$ gives $c=0$. Since $iq(\theta)=-\ln(\cosh^2\theta)$,
\cref{L04:eq:su11-dis} is demonstrated!

\begin{remark}
Compare the two proofs. The only difference is the sign of $[\hat K_+,
\hat K_-]$, which turns $p'=1+p^2$ into $p'=1-p^2$, and the trigonometric
functions of \eqref{L04:eq:su2-dis} into the hyperbolic functions of
\eqref{L04:eq:su11-dis}. Unlike \eqref{L04:eq:su2-dis},
\eqref{L04:eq:su11-dis} holds for \emph{every} real $\theta$, because
$|\tanh\theta|<1$ and $\cosh\theta\ge1$. Disentangling theorems of this kind
are the basis of the theory of generalized coherent states
\citep{Perelomov1986}.
\end{remark}

\section{Squeezed vacuum states}\label{L04:sec:squeezed}
There are two connections with quantum optics.
\begin{enumerate}[label=\arabic*)]
\item A single mode $\ah$:
\begin{equation}\label{L04:eq:K-single}
  \hat K_3 = \frac14\bigl(\ad\ah+\ah\ad\bigr) , \qquad
  \hat K_+ = \frac12\,(\ad)^2 = (\hat K_-)^\dagger .
\end{equation}
\item Two modes $\ah$ and $\hat b$:
\begin{equation}\label{L04:eq:K-two}
  \hat K_3 = \frac12\bigl(\ad\ah+\hat b\hat b^\dagger\bigr) , \qquad
  \hat K_+ = \ad\hat b^\dagger = (\hat K_-)^\dagger .
\end{equation}
\end{enumerate}
For instance, for the single mode, using $[\ah^2,(\ad)^2]=4\ad\ah+2$ (which
follows from $[\ah,(\ad)^n]=n(\ad)^{n-1}$ of Lecture~3),
\begin{equation*}
  [\hat K_+,\hat K_-] = \frac14\,\bigl[(\ad)^2,\ah^2\bigr]
  = -\Bigl(\ad\ah+\frac12\Bigr) = -\frac12\bigl(\ad\ah+\ah\ad\bigr)
  = -2\hat K_3 ,
\end{equation*}
and similarly $[\hat K_3,\hat K_\pm]=\pm\hat K_\pm$.

These operators are relevant for the construction of the single-mode
\textbf{squeezed states} $|\zeta\rangle$, defined by
\begin{equation}\label{L04:eq:S}
  \zeta = r\,e^{i\varphi}\in\C , \qquad |\zeta\rangle\equiv\hat S(\zeta)
  |0\rangle , \qquad
  \hat S(\zeta) = \exp\Bigl[-\frac{\zeta}{2}\,(\ad)^2
  + \frac{\zeta^*}{2}\,\ah^2\Bigr] ,
\end{equation}
and of the two-mode squeezed states
\begin{equation}\label{L04:eq:SAB}
  |\zeta_{AB}\rangle = \hat S_{AB}(\zeta)\,|0\rangle_A|0\rangle_B ,
  \qquad
  \hat S_{AB}(\zeta) = \exp\bigl[-\zeta\,\ad\hat b^\dagger
  + \zeta^*\,\hat b\ah\bigr] ,
\end{equation}
where $|0\rangle_A|0\rangle_B$ is a shorthand for $|0\rangle_A\otimes
|0\rangle_B$.
The exponents are anti-Hermitian, so that the \emph{squeeze operators}
$\hat S(\zeta)$ and $\hat S_{AB}(\zeta)$ are unitary
\citep{LoudonKnight1987,GerryKnight2005,BarnettRadmore1997}. (Beware: the
sign convention for $\zeta$ varies in the literature.)

\origpage{22}
Using \eqref{L04:eq:su11-dis} we can calculate $|\zeta\rangle$. First we
write
\begin{equation}\label{L04:eq:S-K}
  \hat S(\zeta)
  = \exp\Bigl\{ir\Bigl[\underbrace{e^{i(\varphi+\frac\pi2)}\,
    \frac{(\ad)^2}{2}}_{\equiv\,\hat K_+}
  + \underbrace{e^{-i(\varphi+\frac\pi2)}\,\frac{\ah^2}{2}}_{\equiv\,
    \hat K_-}\Bigr]\Bigr\} ,
\end{equation}
since $ir\,e^{i(\varphi+\pi/2)}=-r\,e^{i\varphi}=-\zeta$. The additional
phase factor $e^{i(\varphi+\pi/2)}$ does not change the definition of
$\hat K_3$ in \eqref{L04:eq:K-single}, and also the commutation relations
\eqref{L04:eq:su11} remain invariant: the phase factors cancel in
$[\hat K_+,\hat K_-]$ and appear on both sides of $[\hat K_3,\hat K_\pm]=
\pm\hat K_\pm$. Then we can use \eqref{L04:eq:su11-dis} with $\theta=r$ and
\begin{subequations}\label{L04:eq:iK}
\begin{align}
  i(\tanh r)\,\hat K_+ &= i\tanh r\,\Bigl[i\,e^{i\varphi}\,
    \frac{(\ad)^2}{2}\Bigr] = -e^{i\varphi}\tanh r\,\frac{(\ad)^2}{2} ,\\
  i(\tanh r)\,\hat K_- &= i\tanh r\,\Bigl[-i\,e^{-i\varphi}\,
    \frac{\ah^2}{2}\Bigr] = e^{-i\varphi}\tanh r\,\frac{\ah^2}{2} .
\end{align}
\end{subequations}
So:
\begin{align}
  |\zeta\rangle = \hat S(\zeta)|0\rangle
  &= \exp\Bigl[-e^{i\varphi}\tanh r\,\frac{(\ad)^2}{2}\Bigr]\,
     \exp\Bigl[-\frac12\ln(\cosh r)\,\bigl(\ad\ah+\ah\ad\bigr)\Bigr] \notag\\
  &\qquad\times\exp\Bigl[e^{-i\varphi}\tanh r\,\frac{\ah^2}{2}\Bigr]\,
     |0\rangle . \label{L04:eq:S-dis}
\end{align}
\origpage{23}
Since $\ah|0\rangle=0$,
\begin{equation*}
  \exp\Bigl[e^{-i\varphi}\tanh r\,\frac{\ah^2}{2}\Bigr]|0\rangle = |0\rangle .
\end{equation*}
Moreover,
\begin{equation*}
  \ad\ah + \ah\ad = \ad\ah + \underbrace{\ah\ad - \ad\ah}_{=\,1} + \ad\ah
  = 2\ad\ah + 1 ,
\end{equation*}
so that
\begin{equation*}
  \exp\Bigl[-\frac12\ln(\cosh r)\,\bigl(\ad\ah+\ah\ad\bigr)\Bigr]|0\rangle
  = \exp\Bigl[-\frac12\ln(\cosh r)\Bigr]|0\rangle .
\end{equation*}
Therefore, with $x\equiv-\frac12\,e^{i\varphi}\tanh r$,
\begin{equation*}
  |\zeta\rangle = e^{-\frac12\ln(\cosh r)}\exp\bigl[x\,(\ad)^2\bigr]|0\rangle
  = e^{-\frac12\ln(\cosh r)}\sum_{n=0}^{\infty}\frac{x^n}{n!}\,
    \underbrace{(\ad)^{2n}|0\rangle}_{=\,\sqrt{(2n)!}\,|2n\rangle} .
\end{equation*}
\origpage{24}
Thus
\begin{equation*}
  |\zeta\rangle = e^{-\frac12\ln(\cosh r)}\sum_{n=0}^{\infty}
  \frac{(-1)^n e^{in\varphi}(\tanh r)^n}{2^n}\,\frac{\sqrt{(2n)!}}{n!}\,
  |2n\rangle ,
\end{equation*}
where
\begin{equation*}
  e^{-\frac12\ln(\cosh r)} = \frac{1}{e^{\ln\sqrt{\cosh r}}}
  = \frac{1}{\sqrt{\cosh r}} = \sqrt{\operatorname{sech}r} .
\end{equation*}
So
\begin{equation}\label{L04:eq:sqz-vac}
  |\zeta\rangle = \sqrt{\operatorname{sech}r}\,\sum_{n=0}^{\infty}
  \frac{\sqrt{(2n)!}}{n!}\left[-\frac12\,e^{i\varphi}\tanh r\right]^n
  |2n\rangle .
\end{equation}

\begin{figure}[t]
\centering
\begin{tikzpicture}
\begin{axis}[
    width=0.82\linewidth, height=4.6cm,
    ybar, bar width=5pt, ymin=0, ymax=0.72,
    xmin=-0.8, xmax=16.8,
    xtick={0,2,...,16}, minor xtick={1,3,...,15},
    ytick={0,0.2,0.4,0.6},
    xlabel={photon number $m$}, ylabel={$P_m$},
    axis lines=left, tick style={gray},
    every axis label/.style={font=\small},
    ticklabel style={font=\footnotesize},
    ymajorgrids, grid style={gray!25},
    enlargelimits=false, clip=false]
  \addplot[draw=MidnightBlue, fill=MidnightBlue!60] coordinates
    {(0,0.6481) (2,0.1879) (4,0.0818) (6,0.0395) (8,0.0201)
     (10,0.0105) (12,0.0056) (14,0.0030) (16,0.0016)};
\end{axis}
\end{tikzpicture}
\caption{Photon-number distribution $P_m=|\langle m|\zeta\rangle|^2$ of the
squeezed vacuum \eqref{L04:eq:sqz-vac} for $r=1$, from \eqref{L04:eq:P2n}.
Only even photon numbers occur; the mean photon number is
$\sinh^2 1\approx1.38$.}
\label{L04:fig:sqz}
\end{figure}
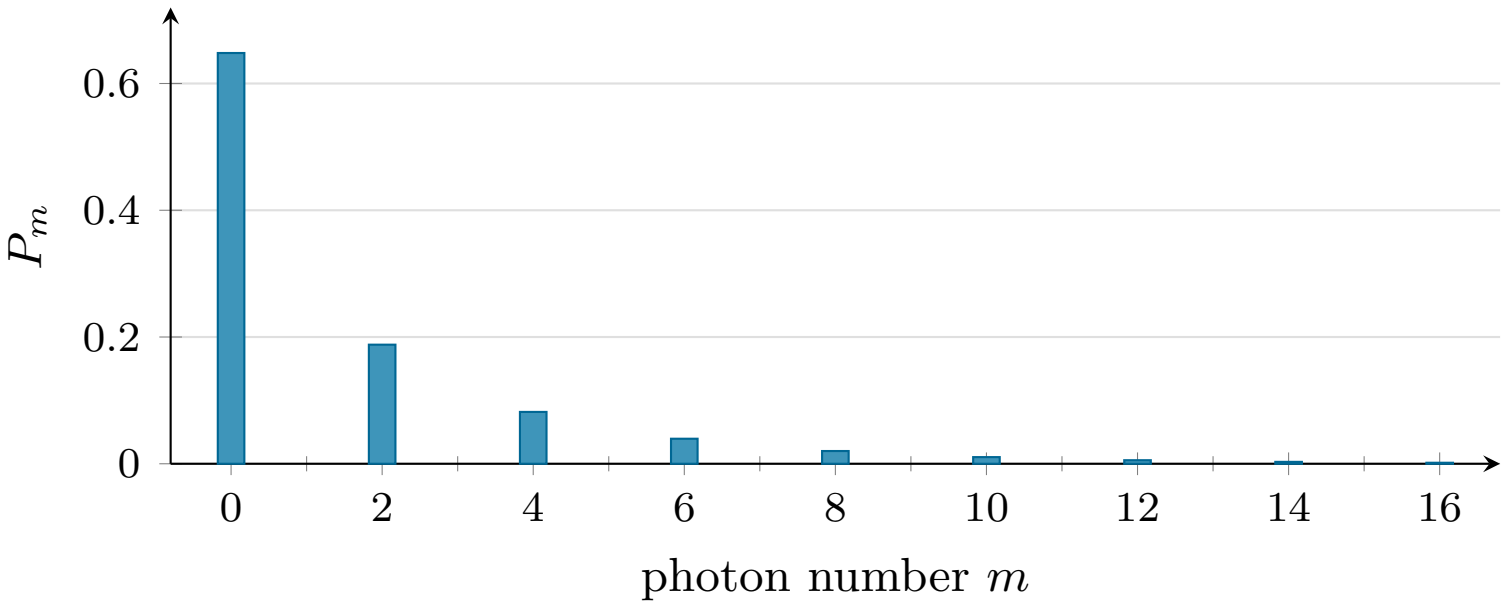

Only even photon numbers appear: the operator $(\ad)^2$ in $\hat S(\zeta)$
creates photons in pairs. The probability of finding $2n$ photons is
\begin{equation}\label{L04:eq:P2n}
  P_{2n} = |\langle2n|\zeta\rangle|^2
  = \operatorname{sech}r\,\frac{(2n)!}{(n!)^2}\left(\frac{\tanh r}{2}
  \right)^{2n} ,
\end{equation}
and $P_{2n+1}=0$ (\cref{L04:fig:sqz}). The distribution is normalized and
the mean photon number is $\langle\hat n\rangle=\sinh^2r$
(\cref{L04:ex:stat}): unlike the vacuum, the squeezed vacuum contains
photons.

\section{Exercises}\label{L04:sec:exercises}
\ifsolutions
Solutions are given in \cref{L04:sec:solutions}.
\fi

\begin{exercise}[A matrix check of the second theorem]\label{L04:ex:matrix}
Let $\hat A=\left(\begin{smallmatrix}0&1\\0&0\end{smallmatrix}\right)$ and
$\hat B=\left(\begin{smallmatrix}1&0\\0&0\end{smallmatrix}\right)$. Show that
$[\hat A,\hat B]=-\hat A$, compute $\exp[\theta(\hat A+\hat B)]$ directly,
and verify \eqref{L04:eq:thm2a} and \eqref{L04:eq:thm2b}.
\end{exercise}

\begin{exercise}[Spin one-half]\label{L04:ex:spin}
For $j=\frac12$, $\hat{\bm J}=\frac12\bm\sigma$ with the Pauli matrices
$\bm\sigma$. Verify \eqref{L04:eq:su2-dis} by computing both sides as
$2\times2$ matrices, for $|\theta|<\pi/2$.
\end{exercise}

\begin{exercise}[The beam splitter]\label{L04:ex:bs}
(a) Show that the operators \eqref{L04:eq:schwinger} satisfy
\eqref{L04:eq:su2}. (b) Using the operator expansion theorem, prove
\eqref{L04:eq:bs-heis}. (c) Using \eqref{L04:eq:su2-dis}, show that a single
photon entering port $\ah$ leaves the beam splitter in the state
\begin{equation*}
  \hat{\mathcal B}(\theta)\,|1\rangle_a|0\rangle_b
  = \cos\theta\,|1\rangle_a|0\rangle_b + i\sin\theta\,|0\rangle_a|1\rangle_b .
\end{equation*}
\end{exercise}

\begin{exercise}[Two-mode squeezed vacuum]\label{L04:ex:twomode}
\origpage{24}
Show that
\begin{equation*}
  |\zeta_{AB}\rangle = \hat S_{AB}(\zeta)\,|0\rangle_A|0\rangle_B
  = \operatorname{sech}r\sum_{n=0}^{\infty}\bigl[-e^{i\varphi}\tanh r
  \bigr]^n\,|n\rangle_A|n\rangle_B .
\end{equation*}
\end{exercise}

\begin{exercise}[Photon statistics of the squeezed vacuum]\label{L04:ex:stat}
Using the generating function $\sum_{n=0}^{\infty}\binom{2n}{n}y^n=
(1-4y)^{-1/2}$, valid for $|y|<\frac14$, show that the distribution
\eqref{L04:eq:P2n} is normalized and that $\langle\zeta|\hat n|\zeta\rangle
=\sinh^2r$.
\end{exercise}

\ifsolutions
\section{Solutions to the exercises}\label{L04:sec:solutions}

\paragraph{Exercise~\ref*{L04:ex:matrix}.}
$\hat A\hat B=0$ and $\hat B\hat A=\hat A$, so that $[\hat A,\hat B]=
-\hat A$. Moreover $\hat A+\hat B=\left(\begin{smallmatrix}1&1\\0&0
\end{smallmatrix}\right)$ satisfies $(\hat A+\hat B)^2=\hat A+\hat B$, so
that all its powers are equal and
\begin{equation*}
  e^{\theta(\hat A+\hat B)} = \Id + (e^\theta-1)(\hat A+\hat B)
  = \begin{pmatrix}e^\theta & e^\theta-1\\ 0 & 1\end{pmatrix} .
\end{equation*}
Since $\hat A^2=0$, $e^{c\hat A}=\Id+c\hat A$, while $e^{\theta\hat B}=
\operatorname{diag}(e^\theta,1)$. Then
\begin{align*}
  e^{(e^\theta-1)\hat A}\,e^{\theta\hat B}
  &= \begin{pmatrix}1 & e^\theta-1\\ 0 & 1\end{pmatrix}
     \begin{pmatrix}e^\theta & 0\\ 0 & 1\end{pmatrix}
   = \begin{pmatrix}e^\theta & e^\theta-1\\ 0 & 1\end{pmatrix} ,\\
  e^{\theta\hat B}\,e^{(1-e^{-\theta})\hat A}
  &= \begin{pmatrix}e^\theta & 0\\ 0 & 1\end{pmatrix}
     \begin{pmatrix}1 & 1-e^{-\theta}\\ 0 & 1\end{pmatrix}
   = \begin{pmatrix}e^\theta & e^\theta-1\\ 0 & 1\end{pmatrix} ,
\end{align*}
in agreement with \eqref{L04:eq:thm2a} and \eqref{L04:eq:thm2b}.

\paragraph{Exercise~\ref*{L04:ex:spin}.}
Here $\hat J_+=\left(\begin{smallmatrix}0&1\\0&0\end{smallmatrix}\right)$,
$\hat J_-=\left(\begin{smallmatrix}0&0\\1&0\end{smallmatrix}\right)$ and
$\hat J_3=\operatorname{diag}(\frac12,-\frac12)$. The left-hand side is
$e^{i\theta\sigma_x}=\cos\theta\,\Id+i\sin\theta\,\sigma_x$ (Exercise~3.1 of
Lecture~3). On the right-hand side, $\hat J_\pm^2=0$, so that
$e^{it\hat J_\pm}=\Id+it\hat J_\pm$ with $t=\tan\theta$, and, for
$\cos\theta>0$, $e^{-\ln(\cos^2\theta)\hat J_3}=\operatorname{diag}(1/\cos\theta,
\cos\theta)$. Writing $c=\cos\theta$ and $s=\sin\theta$,
\begin{equation*}
  \begin{pmatrix}1 & it\\ 0 & 1\end{pmatrix}
  \begin{pmatrix}1/c & 0\\ 0 & c\end{pmatrix}
  \begin{pmatrix}1 & 0\\ it & 1\end{pmatrix}
  = \begin{pmatrix}1/c-t^2c & itc\\ itc & c\end{pmatrix}
  = \begin{pmatrix}c & is\\ is & c\end{pmatrix} ,
\end{equation*}
because $1/c-s^2/c=c$. This is the left-hand side. Note the
$(2,2)$ element $\cos\theta=\cos^{2j}\theta$, as predicted in the remark
after \eqref{L04:eq:su2-dis}.

\paragraph{Exercise~\ref*{L04:ex:bs}.}
(a) With $[\ad\ah,\ad]=\ad$ and $[\hat b^\dagger\hat b,\hat b]=-\hat b$,
$[\hat J_3,\hat J_+]=\frac12(\ad\hat b+\ad\hat b)=\hat J_+$, and
$[\hat J_3,\hat J_-]=-\hat J_-$ follows by Hermitian conjugation. Moreover,
\begin{equation*}
  [\hat J_+,\hat J_-] = \ad\hat b\,\hat b^\dagger\ah - \hat b^\dagger\ah\,
  \ad\hat b
  = \ad\ah\,(1+\hat b^\dagger\hat b) - \hat b^\dagger\hat b\,(1+\ad\ah)
  = \ad\ah - \hat b^\dagger\hat b = 2\hat J_3 .
\end{equation*}
(b) Let $\hat G=\ad\hat b+\hat b^\dagger\ah$, so that $[\hat G,\ah]=-\hat b$
and $[\hat G,\hat b]=-\ah$. The nested commutators of $\hat G$ with $\ah$
are alternately $-\hat b$ and $\ah$, and the operator expansion theorem with
$x=-i\theta$ gives
\begin{equation*}
  e^{-i\theta\hat G}\,\ah\,e^{i\theta\hat G}
  = \ah\Bigl(1-\frac{\theta^2}{2!}+\cdots\Bigr)
  + i\,\hat b\Bigl(\theta-\frac{\theta^3}{3!}+\cdots\Bigr)
  = \ah\cos\theta + i\,\hat b\sin\theta ,
\end{equation*}
and the same with $\ah\leftrightarrow\hat b$. (c) Write $|m,n\rangle\equiv
|m\rangle_a|n\rangle_b$. Apply the three factors of \eqref{L04:eq:su2-dis}
from the right, with $t=\tan\theta$. First, $\hat J_-|1,0\rangle=
\hat b^\dagger\ah|1,0\rangle=|0,1\rangle$ and $\hat J_-^2|1,0\rangle=0$, so
that $e^{it\hat J_-}|1,0\rangle=|1,0\rangle+it|0,1\rangle$. Second,
$\hat J_3=\pm\frac12$ on $|1,0\rangle$ and $|0,1\rangle$, respectively,
which gives $|1,0\rangle/\cos\theta+i\sin\theta\,|0,1\rangle$. Third,
$\hat J_+|1,0\rangle=0$ and $\hat J_+|0,1\rangle=|1,0\rangle$, so that
\begin{equation*}
  \hat{\mathcal B}(\theta)|1,0\rangle
  = \Bigl(\frac{1}{\cos\theta}-\frac{\sin^2\theta}{\cos\theta}\Bigr)
    |1,0\rangle + i\sin\theta\,|0,1\rangle
  = \cos\theta\,|1,0\rangle + i\sin\theta\,|0,1\rangle .
\end{equation*}
The photon is transmitted with probability $\cos^2\theta$ and reflected
with probability $\sin^2\theta$.

\paragraph{Exercise~\ref*{L04:ex:twomode}.}
As in \eqref{L04:eq:S-K}, $\hat S_{AB}(\zeta)=\exp\{ir[\hat K_++\hat K_-]\}$
with $\hat K_+=e^{i(\varphi+\pi/2)}\ad\hat b^\dagger$ and $\hat K_-=
\hat K_+^\dagger$, while $\hat K_3$ is given by \eqref{L04:eq:K-two}; these
operators satisfy \eqref{L04:eq:su11}. In \eqref{L04:eq:su11-dis} with
$\theta=r$, the right factor $\exp[e^{-i\varphi}\tanh r\,\ah\hat b]$ leaves
$|0\rangle_A|0\rangle_B$ unchanged. Since $\hat b\hat b^\dagger=
\hat b^\dagger\hat b+1$, $\hat K_3|0\rangle_A|0\rangle_B=\frac12|0\rangle_A
|0\rangle_B$, and the middle factor gives $e^{-\frac12\ln(\cosh^2r)}=
\operatorname{sech}r$. Finally, $\exp[i\tanh r\,\hat K_+]=\exp[-e^{i\varphi}
\tanh r\,\ad\hat b^\dagger]$ and $(\ad\hat b^\dagger)^n|0\rangle_A|0\rangle_B
=n!\,|n\rangle_A|n\rangle_B$, so that
\begin{equation*}
  |\zeta_{AB}\rangle = \operatorname{sech}r\sum_{n=0}^{\infty}
  \frac{(-e^{i\varphi}\tanh r)^n}{n!}\,n!\,|n\rangle_A|n\rangle_B
  = \operatorname{sech}r\sum_{n=0}^{\infty}\bigl[-e^{i\varphi}\tanh r
  \bigr]^n|n\rangle_A|n\rangle_B .
\end{equation*}
The photon numbers in the two modes are perfectly correlated. Tracing over
mode $B$ leaves mode $A$ in the state $\operatorname{sech}^2r\sum_n
\tanh^{2n}r\,|n\rangle\langle n|$, a thermal state (Lecture~1) with mean
photon number $\sinh^2r$.

\paragraph{Exercise~\ref*{L04:ex:stat}.}
Let $y=\frac14\tanh^2r<\frac14$. Then $P_{2n}=\operatorname{sech}r\,
\binom{2n}{n}y^n$, and
\begin{equation*}
  \sum_{n=0}^{\infty}P_{2n} = \operatorname{sech}r\,(1-\tanh^2r)^{-1/2}
  = \operatorname{sech}r\,\cosh r = 1 .
\end{equation*}
Differentiating the generating function, $\sum_nn\binom{2n}{n}y^n=y\,
\frac{\dd}{\dd y}(1-4y)^{-1/2}=2y\,(1-4y)^{-3/2}$, so that
\begin{equation*}
  \langle\hat n\rangle = \sum_{n=0}^{\infty}2n\,P_{2n}
  = \operatorname{sech}r\cdot4y\,(1-4y)^{-3/2}
  = \operatorname{sech}r\,\tanh^2r\,\cosh^3r = \sinh^2r .
\end{equation*}
\fi

%
%
%
\lecture[5\textendash6]{5}{A Theorem on Normal Ordering}
\renewcommand{\origprefix}{A}    

\begin{lecturesummary}
We prove a theorem that brings the product $e^{z\hat P}e^{x\hat Q\hat P}
e^{y\hat Q}$ into normally ordered form, for any two operators $\hat P$ and
$\hat Q$ whose commutator is a c-number. The proof combines the operator
expansion theorem of Lecture~3 with the differentiation technique of
Lecture~4, now applied inside the normal-ordering symbol. As applications we
find the normally ordered form of $e^{x\hat n}$ and the remarkable
representation of the vacuum projector, $|0\rangle\langle0|=\no{e^{-\ad\ah}}$.
\end{lecturesummary}

\lecturetoc

\section{The theorem}\label{L05:sec:theorem}
\origpage{1}
Let $\hat P$ and $\hat Q$ be two operators such that
\begin{equation}\label{L05:eq:PQ}
  [\hat P,\hat Q] = c\,\Id , \qquad c\in\C ,
\end{equation}
where $\Id$ is the identity operator. Prove that, for any complex numbers
$x$, $y$ and $z$,
\begin{equation}\label{L05:eq:thm}
  e^{z\hat P}\,e^{x\hat Q\hat P}\,e^{y\hat Q}
  = \no{\exp\bigl[f(x)\,\hat Q\hat P + g(x)\,\hat P + h(x)\,\hat Q
  + s(x)\,\Id\bigr]} ,
\end{equation}
where $\no{\;\cdot\;}$ denotes normal ordering, and $f$, $g$, $h$ and $s$
are functions to be determined (they depend also on $y$ and $z$).
Here $\hat P$ and $\hat Q$ are generic operators, not position and
momentum. The prototype is $\hat P=\ah$, $\hat Q=\ad$ and $c=1$, and,
accordingly, \emph{normal ordering} means that all the $\hat Q$ operators
are moved to the left of all the $\hat P$ operators, as if they commuted, as
in Lecture~1. Remember that the ordering symbol acts on \emph{expressions},
not on operators.

\section{Auxiliary results}\label{L05:sec:aux}
We shall need two similarity transformations, both consequences of the
operator expansion theorem of Lecture~3.

\paragraph{1)} Since $[\hat Q,\hat P]=-c\,\Id$ commutes with everything,
\begin{equation}\label{L05:eq:aux1}
  e^{\alpha\hat Q}\,\hat P\,e^{-\alpha\hat Q}
  = \hat P + \alpha\,[\hat Q,\hat P] + \frac{\alpha^2}{2!}\,
    \bigl[\hat Q,[\hat Q,\hat P]\bigr] + \cdots
  = \hat P - \alpha c\,\Id .
\end{equation}

\paragraph{2)} Similarly,
\begin{equation*}
  e^{\alpha\hat Q\hat P}\,\hat P\,e^{-\alpha\hat Q\hat P}
  = \hat P + \alpha\,[\hat Q\hat P,\hat P] + \frac{\alpha^2}{2}\,
    \bigl[\hat Q\hat P,[\hat Q\hat P,\hat P]\bigr] + \cdots ,
\end{equation*}
where
\begin{equation*}
  [\hat Q\hat P,\hat P] = -[\hat P,\hat Q\hat P]
  = -\bigl\{[\hat P,\hat Q]\,\hat P + \hat Q\,[\hat P,\hat P]\bigr\}
  = -c\,\hat P .
\end{equation*}
\origpage{2}
Therefore
\begin{align*}
  \bigl[\hat Q\hat P,[\hat Q\hat P,\hat P]\bigr]
  &= -c\,\underbrace{[\hat Q\hat P,\hat P]}_{=\,-c\hat P} = c^2\,\hat P ,\\
  \bigl[\hat Q\hat P,\underbrace{[\hat Q\hat P,[\hat Q\hat P,\hat P]]}_{=\,
    c^2\hat P}\bigr]
  &= c^2\,[\hat Q\hat P,\hat P] = -c^3\,\hat P .
\end{align*}
Iterating the procedure,
\begin{align}
  e^{\alpha\hat Q\hat P}\,\hat P\,e^{-\alpha\hat Q\hat P}
  &= \hat P + \alpha\,(-c\hat P) + \frac{\alpha^2}{2!}\,(c^2\hat P)
   + \frac{\alpha^3}{3!}\,(-c^3\hat P) + \cdots \notag\\
  &= \hat P\left(1 - \alpha c + \frac{(\alpha c)^2}{2!}
   + \frac{(-\alpha c)^3}{3!} + \cdots\right)
   = \hat P\,\exp(-\alpha c) . \label{L05:eq:aux2}
\end{align}
(For $\hat P=\ah$ and $\hat Q=\ad$ this is $e^{\alpha\hat n}\ah\,e^{-\alpha
\hat n}=\ah\,e^{-\alpha}$, found in Lecture~3.) We shall also need
\begin{equation}\label{L05:eq:aux3}
  e^{z\hat P}\,\hat Q\,e^{-z\hat P}
  = \hat Q + z\,[\hat P,\hat Q] + \frac{z^2}{2}\,\bigl[\hat P,[\hat P,\hat Q]
  \bigr] + \cdots = \hat Q + z c\,\Id .
\end{equation}

\section{Derivatives and normal ordering}\label{L05:sec:derivative}
Let us differentiate both sides of \eqref{L05:eq:thm} with respect to $x$:
\begin{equation}\label{L05:eq:deriv}
  e^{z\hat P}\,\hat Q\hat P\,e^{x\hat Q\hat P}\,e^{y\hat Q}
  = \frac{\dd}{\dd x}\,\no{e^{f\hat Q\hat P+g\hat P+h\hat Q+s\Id}} .
\end{equation}

\subsection{The derivative goes through the normal ordering}
\origpage{3}
To calculate the derivative on the right we must first show that the
derivative goes through a normal ordering. Let
\begin{equation*}
  F(\hat P,\hat Q;x) = \alpha_0(x)\,\Id + \alpha_1(x)\,\hat P
  + \alpha_2(x)\,\hat Q + \alpha_3(x)\,\hat P\hat Q + \alpha_4(x)\,\hat Q\hat P
  + \cdots .
\end{equation*}
Then
\begin{equation*}
  \no{F(\hat P,\hat Q;x)} = \alpha_0\,\Id + \alpha_1\,\hat P + \alpha_2\,\hat Q
  + (\alpha_3+\alpha_4)\,\hat Q\hat P + \cdots ,
\end{equation*}
because within normal ordering we can move all the $\hat P$ to the right.
So
\begin{align*}
  \no{\frac{\dd}{\dd x}\,F(\hat P,\hat Q;x)}
  &= \no{\alpha_0'\,\Id + \alpha_1'\,\hat P + \alpha_2'\,\hat Q
     + \alpha_3'\,\hat P\hat Q + \alpha_4'\,\hat Q\hat P + \cdots}\\
  &= \alpha_0'\,\Id + \alpha_1'\,\hat P + \alpha_2'\,\hat Q
     + (\alpha_3'+\alpha_4')\,\hat Q\hat P + \cdots
   = \frac{\dd}{\dd x}\,\no{F(\hat P,\hat Q;x)} .
\end{align*}
In words: the ordering symbol is linear and rearranges only the operators,
while the derivative acts only on the c-number coefficients, so the two
operations commute.

\subsection{Derivative of a normally ordered exponential}
\origpage{4}
To calculate
\begin{equation*}
  \frac{\dd}{\dd x}\,\no{e^{f\hat Q\hat P+g\hat P+h\hat Q+s\Id}} ,
\end{equation*}
let us first notice that, if $\hat A$ and $\hat B$ are two operators with
$[\hat A,\hat B]=\hat C\neq0$, then
\begin{align*}
  \frac{\dd}{\dd x}\,\no{e^{\alpha(x)\hat A+\beta(x)\hat B}}
  &= \frac{\dd}{\dd x}\,\no{\sum_{n=0}^{\infty}\frac{1}{n!}\,
     (\alpha\hat A+\beta\hat B)^n}\\
  &= \frac{\dd}{\dd x}\,\no{\sum_{n=0}^{\infty}\frac{1}{n!}\,
     \underbrace{(\alpha\hat A+\beta\hat B)}_{1}
     \underbrace{(\alpha\hat A+\beta\hat B)}_{2}\cdots
     \underbrace{(\alpha\hat A+\beta\hat B)}_{n}} .
\end{align*}
Now we move $\dd/\dd x$ within the normally ordered product:
\begin{align*}
  &= \no{\sum_{n=0}^{\infty}\frac{1}{n!}\,\frac{\dd}{\dd x}\Bigl[
     (\alpha\hat A+\beta\hat B)\cdots(\alpha\hat A+\beta\hat B)\Bigr]}\\
  &= \sum_{n=0}^{\infty}\frac{1}{n!}\,\no{\Bigl[(\alpha'\hat A+\beta'\hat B)
     (\alpha\hat A+\beta\hat B)^{n-1} + \cdots + (\alpha\hat A+\beta\hat B)^{n-1}
     (\alpha'\hat A+\beta'\hat B)\Bigr]}\\
  &= \sum_{n=1}^{\infty}\frac{1}{n!}\,\no{n\,(\alpha'\hat A+\beta'\hat B)
     (\alpha\hat A+\beta\hat B)^{n-1}} ,
\end{align*}
because inside the ordering symbol the $n$ terms in square brackets are all
equal. Hence
\begin{align*}
  \frac{\dd}{\dd x}\,\no{e^{\alpha\hat A+\beta\hat B}}
  &= \sum_{n=1}^{\infty}\frac{1}{(n-1)!}\,\no{(\alpha'\hat A+\beta'\hat B)
     (\alpha\hat A+\beta\hat B)^{n-1}}\\
  &= \no{(\alpha'\hat A+\beta'\hat B)\sum_{n=1}^{\infty}
     \frac{(\alpha\hat A+\beta\hat B)^{n-1}}{(n-1)!}}\\
  &= \no{(\alpha'\hat A+\beta'\hat B)\exp(\alpha\hat A+\beta\hat B)} ,
\end{align*}
\origpage{5}
that is,
\begin{align*}
  \frac{\dd}{\dd x}\,\no{e^{\alpha\hat A+\beta\hat B}}
  &= \no{\alpha'\hat A\,e^{\alpha\hat A+\beta\hat B}
     + e^{\alpha\hat A+\beta\hat B}\,\beta'\hat B}
   = \alpha'\hat A\,\no{e^{\alpha\hat A+\beta\hat B}}
   + \no{e^{\alpha\hat A+\beta\hat B}}\,\beta'\hat B ,
\end{align*}
assuming that the normal ordering moves $\hat B$ to the right (and $\hat A$ to
the left).
In the last step we used the fact that a factor which is already in its
normal position, at the far left for $\hat A$ or at the far right for
$\hat B$, can be taken out of the ordering symbol.

Therefore, in our case, writing $\hat X\equiv f\hat Q\hat P+g\hat P+h\hat Q
+s\Id$ for the exponent, and splitting $f'\hat Q\hat P=\hat Q\,(f'\hat P)$ into
a left factor $\hat Q$ and a right factor $\hat P$,
\begin{align*}
  \frac{\dd}{\dd x}\,\no{e^{\hat X}}
  &= \no{\bigl(f'\hat Q\hat P+g'\hat P+h'\hat Q+s'\Id\bigr)\,e^{\hat X}}\\
  &= \no{\hat Q\,e^{\hat X}\,(f'\hat P+h'\Id)}
   + \no{e^{\hat X}\,(g'\hat P+s'\Id)}\\
  &= \hat Q\,\no{e^{\hat X}}\,(f'\hat P+h'\Id)
   + \no{e^{\hat X}}\,(g'\hat P+s'\Id)\\
  &= \hat Q\,e^{z\hat P}e^{x\hat Q\hat P}e^{y\hat Q}\,(f'\hat P+h'\Id)
   + e^{z\hat P}e^{x\hat Q\hat P}e^{y\hat Q}\,(g'\hat P+s'\Id) ,
\end{align*}
where in the last step we used the hypothesis \eqref{L05:eq:thm}.

\section{Proof of the theorem}\label{L05:sec:proof}
\subsection{Equations for the coefficients}
\origpage{6}
So, from \eqref{L05:eq:deriv}, we have found that
\begin{equation*}
  e^{z\hat P}\hat Q\hat P\,e^{x\hat Q\hat P}e^{y\hat Q}
  = \hat Q\,e^{z\hat P}e^{x\hat Q\hat P}e^{y\hat Q}\,(f'\hat P+h'\Id)
  + e^{z\hat P}e^{x\hat Q\hat P}e^{y\hat Q}\,(g'\hat P+s'\Id) .
\end{equation*}
Multiply both sides from the right by $e^{-y\hat Q}e^{-x\hat Q\hat P}
e^{-z\hat P}$. On the left,
\begin{equation*}
  e^{z\hat P}\hat Q\hat P\,\underbrace{e^{x\hat Q\hat P}\,
  \underbrace{e^{y\hat Q}e^{-y\hat Q}}_{=\,\Id}\,e^{-x\hat Q\hat P}}_{=\,\Id}
  \,e^{-z\hat P} = e^{z\hat P}\hat Q\hat P\,e^{-z\hat P} ;
\end{equation*}
on the right, writing $\hat G\equiv e^{z\hat P}e^{x\hat Q\hat P}e^{y\hat Q}$,
\begin{align*}
  &\hat Q\,\hat G\,(f'\hat P+h'\Id)\,\hat G^{-1}
   + \hat G\,(g'\hat P+s'\Id)\,\hat G^{-1}\\
  &\qquad= f'\hat Q\,e^{z\hat P}\Bigl[e^{x\hat Q\hat P}\bigl(e^{y\hat Q}\hat P
   e^{-y\hat Q}\bigr)e^{-x\hat Q\hat P}\Bigr]e^{-z\hat P} + h'\hat Q\\
  &\qquad\phantom{=}\;+ g'\,e^{z\hat P}\Bigl[e^{x\hat Q\hat P}\bigl(
   e^{y\hat Q}\hat P e^{-y\hat Q}\bigr)e^{-x\hat Q\hat P}\Bigr]e^{-z\hat P}
   + s'\Id .
\end{align*}
So:
\begin{equation}\label{L05:eq:main}
  e^{z\hat P}\hat Q\hat P\,e^{-z\hat P}
  = f'\hat Q\,\hat{\mathcal A} + h'\hat Q + g'\hat{\mathcal A} + s'\Id ,
\end{equation}
where we have defined
\begin{equation*}
  \hat{\mathcal A} = e^{z\hat P}e^{x\hat Q\hat P}e^{y\hat Q}\,\hat P\,
  e^{-y\hat Q}e^{-x\hat Q\hat P}e^{-z\hat P} .
\end{equation*}
\origpage{7}
From \eqref{L05:eq:aux1} with $\alpha=y$ we have
\begin{align}
  \hat{\mathcal A}
  &= e^{z\hat P}e^{x\hat Q\hat P}\,(\hat P-yc\,\Id)\,e^{-x\hat Q\hat P}
     e^{-z\hat P}
   = -yc\,\Id + e^{z\hat P}\,\underbrace{\bigl(e^{x\hat Q\hat P}\hat P\,
     e^{-x\hat Q\hat P}\bigr)}_{=\,\hat P e^{-xc}\text{ from
     \eqref{L05:eq:aux2}}}\,e^{-z\hat P} \notag\\
  &= -yc\,\Id + \underbrace{e^{z\hat P}\,\hat P e^{-xc}\,e^{-z\hat P}}_{=\,
     \hat P e^{-xc}}
   = -yc\,\Id + \hat P\,e^{-xc} . \label{L05:eq:calA}
\end{align}
Next, by \eqref{L05:eq:aux3},
\begin{equation*}
  e^{z\hat P}\hat Q\hat P\,e^{-z\hat P}
  = \bigl(e^{z\hat P}\hat Q\,e^{-z\hat P}\bigr)\,\hat P
  = (\hat Q+zc\,\Id)\,\hat P .
\end{equation*}
Then \eqref{L05:eq:main} becomes
\begin{equation*}
  \hat Q\hat P + zc\,\hat P = f'\hat Q\,\bigl(-yc\,\Id+\hat P e^{-xc}\bigr)
  + h'\hat Q + g'\bigl(-yc\,\Id+\hat P e^{-xc}\bigr) + s'\Id ,
\end{equation*}
\origpage{8}
that is,
\begin{equation*}
  \hat Q\hat P + zc\,\hat P = -yc f'\hat Q + f'e^{-xc}\,\hat Q\hat P
  + h'\hat Q - yc g'\,\Id + s'\Id + g'e^{-xc}\,\hat P ,
\end{equation*}
or
\begin{equation}\label{L05:eq:coeffs}
  \hat Q\hat P\,\bigl(1-f'e^{-xc}\bigr) + \hat P\,\bigl(zc-g'e^{-xc}\bigr)
  - \hat Q\,\bigl(h'-ycf'\bigr) - \bigl(s'-ycg'\bigr)\,\Id = 0 .
\end{equation}
Since $\Id$, $\hat P$, $\hat Q$ and $\hat Q\hat P$ are linearly independent
(for $\hat P=\ah$, $\hat Q=\ad$ they have different effects on the number
states), each coefficient must vanish. This yields
\begin{subequations}\label{L05:eq:odes}
\begin{alignat}{2}
  1-f'e^{-xc} &= 0 &\quad&\Longrightarrow\quad f' = e^{xc} ,
    \label{L05:eq:ode-f}\\
  zc-g'e^{-xc} &= 0 &&\Longrightarrow\quad g' = zc\,e^{xc} ,
    \label{L05:eq:ode-g}\\
  h'-ycf' &= 0 &&\Longrightarrow\quad h' = ycf' = yc\,e^{xc} ,
    \label{L05:eq:ode-h}\\
  s'-ycg' &= 0 &&\Longrightarrow\quad s' = ycg' = yzc^2\,e^{xc} .
    \label{L05:eq:ode-s}
\end{alignat}
\end{subequations}

\subsection{Initial conditions}
We must integrate these equations. To this end we must know $f(0)$, $g(0)$,
$h(0)$ and $s(0)$. To find them we go back to \eqref{L05:eq:thm} and
evaluate both sides at $x=0$:
\begin{equation}\label{L05:eq:x0}
  e^{z\hat P}\,e^{y\hat Q}
  = \no{\exp\bigl[f(0)\,\hat Q\hat P + g(0)\,\hat P + h(0)\,\hat Q
  + s(0)\,\Id\bigr]} .
\end{equation}
\origpage{9}
Now we use the CBH identity of Lectures~3 and~4,
\begin{equation*}
  e^{\hat A+\hat B} = e^{\hat A}e^{\hat B}e^{-\frac12[\hat A,\hat B]}
  = e^{\hat B}e^{\hat A}e^{\frac12[\hat A,\hat B]} \qquad\text{if}\qquad
  \bigl[\hat A,[\hat A,\hat B]\bigr] = 0 = \bigl[\hat B,[\hat A,\hat B]\bigr] ,
\end{equation*}
with $\hat A=z\hat P$ and $\hat B=y\hat Q$, so that $[\hat A,\hat B]=
[z\hat P,y\hat Q]=zyc\,\Id$. Then
\begin{equation*}
  e^{z\hat P}e^{y\hat Q} = e^{y\hat Q}e^{z\hat P}e^{zyc\Id}
  = \no{e^{y\hat Q}e^{z\hat P}}\,e^{zyc\Id}
  = e^{zyc\Id}\,\no{e^{y\hat Q+z\hat P}} ,
\end{equation*}
where the second equality holds because $\hat P$ is already to the right,
and the last one is proved in \cref{L05:sec:product} below. So
\eqref{L05:eq:x0} becomes
\begin{equation*}
  \no{e^{zyc\Id}\,e^{y\hat Q+z\hat P}}
  = \no{\exp\bigl[f(0)\,\hat Q\hat P + g(0)\,\hat P + h(0)\,\hat Q
  + s(0)\,\Id\bigr]} ,
\end{equation*}
which implies
\begin{equation*}
  zyc\,\Id + y\,\hat Q + z\,\hat P
  = f(0)\,\hat Q\hat P + g(0)\,\hat P + h(0)\,\hat Q + s(0)\,\Id ,
\end{equation*}
that is,
\begin{equation}\label{L05:eq:init}
  f(0) = 0 , \qquad g(0) = z , \qquad h(0) = y , \qquad s(0) = zyc .
\end{equation}
(Inside the ordering symbol, $\hat Q$ and $\hat P$ behave as commuting
variables, and the normally ordered monomials $\hat Q^m\hat P^n$ are
linearly independent. Two normally ordered expressions are therefore equal
only if the corresponding functions of commuting variables are equal. For
exponentials this fixes the exponents, up to an irrelevant multiple of
$2\pi i$ in $s(0)$.)

\subsection{Normal ordering of a product of exponentials}
\label{L05:sec:product}
\origpage{10}
Is it true that
\begin{equation*}
  \no{e^{y\hat Q}e^{z\hat P}} \overset{?}{=} \no{e^{y\hat Q+z\hat P}} \,?
\end{equation*}
Let us calculate:
\begin{equation}\label{L05:eq:prod1}
  \no{e^{y\hat Q}e^{z\hat P}}
  = \no{\sum_{n,m=0}^{\infty}\frac{1}{n!\,m!}\,y^nz^m\,\hat Q^n\hat P^m}
  = \sum_{n,m=0}^{\infty}\frac{y^nz^m}{n!\,m!}\,\hat Q^n\hat P^m ,
\end{equation}
and
\begin{equation*}
  \no{e^{y\hat Q+z\hat P}} = \sum_{n=0}^{\infty}\frac{1}{n!}\,
  \no{(y\hat Q+z\hat P)^n} ,
  \qquad
  \no{(y\hat Q+z\hat P)^n} = \sum_{k=0}^{n}\binom nk\,(y\hat Q)^k\,
  (z\hat P)^{n-k} ,
\end{equation*}
by the binomial theorem \citep{GradshteynRyzhik2007}, which holds inside
the ordering symbol because there $\hat Q$ and $\hat P$ behave as commuting
quantities. Then
\begin{align*}
  \no{e^{y\hat Q+z\hat P}}
  &= \sum_{n=0}^{\infty}\sum_{k=0}^{n}\underbrace{\frac{1}{n!}\binom nk}_{=
     \,\frac{1}{k!\,(n-k)!}}\,(y\hat Q)^k\,(z\hat P)^{n-k}
   = \sum_{n=0}^{\infty}\underbrace{\sum_{k=0}^{n}\frac{(y\hat Q)^k}{k!}\,
     \frac{(z\hat P)^{n-k}}{(n-k)!}}_{\equiv\,c_n} .
\end{align*}
The Cauchy product of two series is
\begin{equation*}
  \Bigl(\sum_{i=0}^{\infty}a_i\Bigr)\Bigl(\sum_{j=0}^{\infty}b_j\Bigr)
  = \sum_{n=0}^{\infty}c_n , \qquad\text{where}\qquad
  c_n = \sum_{k=0}^{n}a_k\,b_{n-k} ,
\end{equation*}
so that, with $a_k=(y\hat Q)^k/k!$ and $b_{n-k}=(z\hat P)^{n-k}/(n-k)!$,
\begin{equation}\label{L05:eq:prod2}
  \no{e^{y\hat Q+z\hat P}}
  = \sum_{i=0}^{\infty}\frac{(y\hat Q)^i}{i!}\,
    \sum_{j=0}^{\infty}\frac{(z\hat P)^j}{j!} ,
\end{equation}
which coincides with \eqref{L05:eq:prod1}. This proves the statement.
In general, inside the normal-ordering symbol the exponential of a sum is
the product of the exponentials, exactly as for numbers.

\subsection{Integration}
\origpage{11}
So, \eqref{L05:eq:odes} with \eqref{L05:eq:init} give:
\begin{itemize}
\item $\dfrac{\dd f}{\dd x}=e^{xc}$ $\Longrightarrow$ $f(x)=\int e^{xc}\,
  \dd x+\text{const}=\dfrac{e^{xc}}{c}+\text{const}$, and
  $f(0)=\dfrac1c+\text{const}=0$ gives $\text{const}=-\dfrac1c$, so that
  \begin{equation*}
    f(x) = \frac1c\,\bigl(e^{xc}-1\bigr) ;
  \end{equation*}
\item $\dfrac{\dd g}{\dd x}=zc\,e^{xc}$ $\Longrightarrow$ $g(x)=z\,e^{xc}+
  \text{const}$, and $g(0)=z+\text{const}=z$ gives $\text{const}=0$, so that
  $g(x)=z\,e^{xc}$;
\item $\dfrac{\dd h}{\dd x}=yc\,e^{xc}$ $\Longrightarrow$ $h(x)=y\,e^{xc}+
  \text{const}$, and $h(0)=y$ gives $h(x)=y\,e^{xc}$;
\item $\dfrac{\dd s}{\dd x}=yzc^2\,e^{xc}$ $\Longrightarrow$ $s(x)=yzc\,e^{xc}
  +\text{const}$, and $s(0)=zyc$ gives $\text{const}=0$, so that
  $s(x)=zyc\,e^{xc}$.
\end{itemize}

\Needspace{8\baselineskip}
\subsection{The result}
\origpage{12}
Finally:
\begin{align}
  e^{z\hat P}\,e^{x\hat Q\hat P}\,e^{y\hat Q}
  &= \no{\exp\Bigl[\frac1c\,\bigl(e^{xc}-1\bigr)\,\hat Q\hat P + z\,e^{xc}\,
     \hat P + y\,e^{xc}\,\hat Q + zyc\,e^{xc}\,\Id\Bigr]} \notag\\
  &= \no{\exp\Bigl[\frac1c\,\bigl(e^{cx}-1\bigr)\,\hat Q\hat P
     + e^{cx}\bigl(z\hat P+y\hat Q+cyz\,\Id\bigr)\Bigr]} .
     \label{L05:eq:result}
\end{align}
As a check, in the limit $c\to0$ the operators commute, and
\eqref{L05:eq:result} gives $\no{\exp(x\hat Q\hat P+z\hat P+y\hat Q)}$, which
is indeed equal to $e^{z\hat P}e^{x\hat Q\hat P}e^{y\hat Q}$ when $\hat P$ and
$\hat Q$ commute. Theorems of this kind, which bring operator products into
a definite order, are the basis of the ordered expansions of quantum optics
\citep{Louisell1973,CahillGlauber1969,AgarwalWolf1970}.

\section{Applications}\label{L05:sec:applications}
Take $z=0$, $\hat P=\ah$ and $\hat Q=\ad$, so that $[\hat P,\hat Q]=
[\ah,\ad]=\Id$, that is $c=1$, and $\hat Q\hat P=\ad\ah=\hat n$. Then
\eqref{L05:eq:result} gives
\begin{align}
  e^{x\ad\ah}\,e^{y\ad}
  &= \no{\exp\bigl[(e^{x}-1)\,\ad\ah + e^{x}\,y\,\ad\bigr]}
   = \no{\exp\bigl(e^{x}y\,\ad\bigr)\exp\bigl[(e^{x}-1)\,\ad\ah\bigr]}
   \notag\\
  &= \exp\bigl(e^{x}y\,\ad\bigr)\,\no{\exp\bigl[(e^{x}-1)\,\ad\ah\bigr]} ,
     \label{L05:eq:app1}
\end{align}
because $\exp(e^xy\,\ad)$ is already to the left.
This is consistent with Lecture~3, where we found $e^{x\hat n}e^{y\ad}
e^{-x\hat n}=\exp(y\,e^x\ad)$ (\cref{L05:ex:consistency}).

\begin{figure}[t]
\centering
\begin{tikzpicture}
\begin{axis}[
    width=0.82\linewidth, height=4.6cm,
    xmin=-0.4, xmax=8.4, ymin=0, ymax=1.08,
    xtick={0,1,...,8}, ytick={0,0.5,1},
    xlabel={$n$}, ylabel={eigenvalue $e^{xn}$},
    axis lines=left, tick style={gray},
    every axis label/.style={font=\small},
    ticklabel style={font=\footnotesize},
    ymajorgrids, grid style={gray!25},
    legend style={font=\footnotesize, draw=none, fill=none,
                  at={(0.98,0.97)}, anchor=north east},
    legend cell align=left, clip=false]
  \addplot[thick, MidnightBlue!30, mark=*, mark size=2pt,
           domain=0:8, samples=9] {exp(-0.25*x)};
  \addlegendentry{$x=-0.25$}
  \addplot[thick, MidnightBlue!60, mark=*, mark size=2pt,
           domain=0:8, samples=9] {exp(-0.75*x)};
  \addlegendentry{$x=-0.75$}
  \addplot[thick, MidnightBlue, mark=*, mark size=2pt,
           domain=0:8, samples=9] {exp(-2*x)};
  \addlegendentry{$x=-2$}
  \addplot[thick, BrickRed, mark=square*, mark size=2pt]
           coordinates {(0,1) (1,0) (2,0) (3,0) (4,0) (5,0) (6,0) (7,0)
           (8,0)};
  \addlegendentry{$x\rightarrow-\infty$}
\end{axis}
\end{tikzpicture}
\caption{Eigenvalues $e^{xn}$ of $e^{x\hat n}$ in the number states
$|n\rangle$. As $x\to-\infty$ all of them vanish except the one for $n=0$,
which is always $1$: the operator tends to the vacuum projector
$|0\rangle\langle0|$. Through \eqref{L05:eq:exp-n} the same limit gives
$\no{e^{-\hat n}}$, \cref{L05:eq:vacuum}.}
\label{L05:fig:limit}
\end{figure}
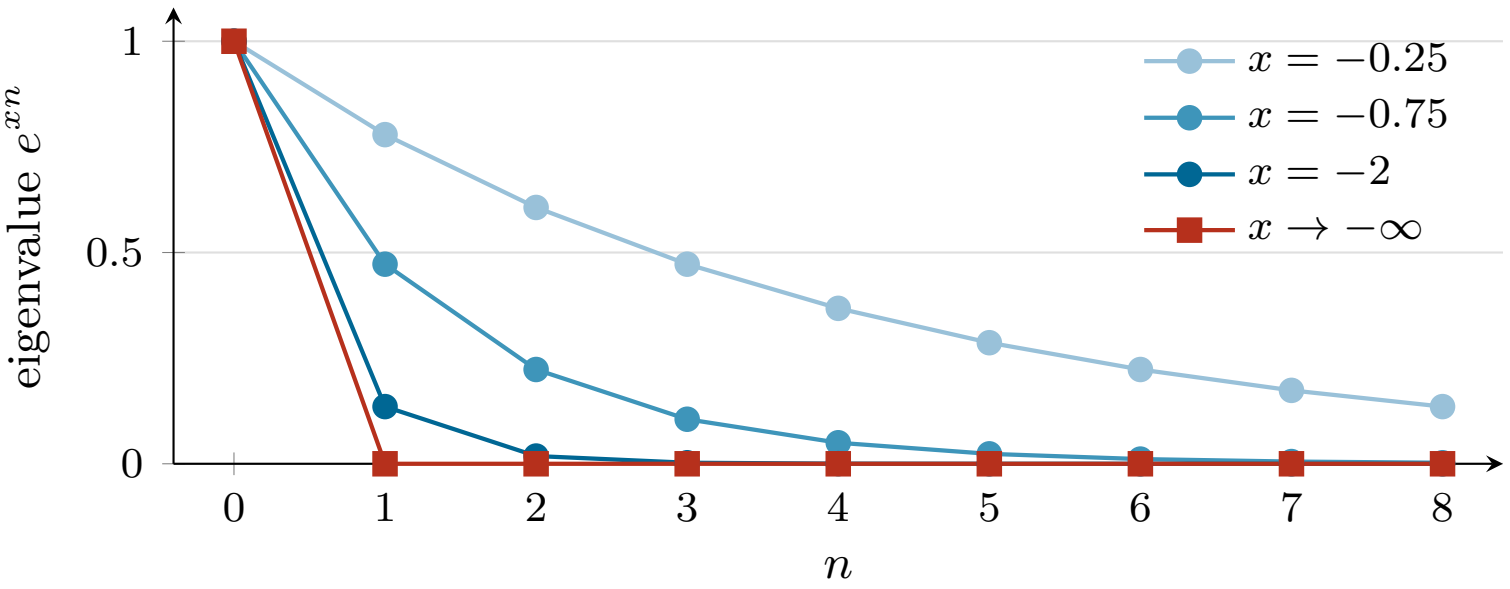

\origpage{13}
If in this case we also put $y=0$, we find
\begin{equation}\label{L05:eq:exp-n}
  e^{x\ad\ah} = \no{\exp\bigl[(e^{x}-1)\,\ad\ah\bigr]} .
\end{equation}
What happens when $x\to-\infty$? The left side of \eqref{L05:eq:exp-n} can
always be written in the Fock basis $\{|n\rangle\}$ as
\begin{equation*}
  e^{x\ad\ah} = e^{x\ad\ah}\sum_{n=0}^{\infty}|n\rangle\langle n|
  = \sum_{n=0}^{\infty}e^{xn}\,|n\rangle\langle n|
  = |0\rangle\langle0| + \sum_{n=1}^{\infty}e^{xn}\,|n\rangle\langle n| ,
\end{equation*}
because $\ad\ah|n\rangle=n|n\rangle$. Therefore
\begin{equation*}
  \lim_{x\to-\infty}e^{x\ad\ah} = |0\rangle\langle0|
\end{equation*}
(\cref{L05:fig:limit}). On the other hand, from \eqref{L05:eq:exp-n},
\begin{equation*}
  \lim_{x\to-\infty}\no{\exp\bigl[(e^{x}-1)\,\ad\ah\bigr]}
  = \no{\exp\bigl[-\ad\ah\bigr]} .
\end{equation*}
So, we have demonstrated that
\begin{equation}\label{L05:eq:vacuum}
  \no{e^{-\ad\ah}} = |0\rangle\langle0| .
\end{equation}

\begin{remark}
\Cref{L05:eq:vacuum} is a very useful tool. For instance, since
$|n\rangle=(\ad)^n|0\rangle/\sqrt{n!}$, every operator $|n\rangle\langle m|$
can be written in normally ordered form,
\begin{equation*}
  |n\rangle\langle m| = \frac{1}{\sqrt{n!\,m!}}\,(\ad)^n|0\rangle\langle0|
  \ah^m = \frac{1}{\sqrt{n!\,m!}}\,\no{(\ad)^n\,e^{-\ad\ah}\,\ah^m} ,
\end{equation*}
and hence every operator acting on a single mode
\citep{Louisell1973,CahillGlauber1969}. With $x=\ln t$ in
\eqref{L05:eq:exp-n}, where $t=e^{-\beta\hbar\omega}$, the thermal state of
Lecture~1 becomes $\hat\rho_{\text{th}}=(1-t)\,t^{\hat n}=(1-t)\,
\no{\exp[-(1-t)\,\hat n]}$ (\cref{L05:ex:thermal}).
\end{remark}

\section{Exercises}\label{L05:sec:exercises}
\ifsolutions
Solutions are given in \cref{L05:sec:solutions}.
\fi

\begin{exercise}[A direct proof]\label{L05:ex:direct}
Show that $(\ad)^k\ah^k|n\rangle=\frac{n!}{(n-k)!}\,|n\rangle$ for $k\le n$,
and zero for $k>n$, and hence that
$\no{e^{\lambda\hat n}}\,|n\rangle=(1+\lambda)^n\,|n\rangle$ for every
$\lambda\in\C$. Deduce \eqref{L05:eq:exp-n} and \eqref{L05:eq:vacuum}
without taking any limit.
\end{exercise}

\begin{exercise}[Consistency with Lecture~3]\label{L05:ex:consistency}
Differentiate \eqref{L05:eq:app1} with respect to $y$ at $y=0$ and recover
$e^{x\hat n}\ad e^{-x\hat n}=\ad e^{x}$.
\end{exercise}

\begin{exercise}[A vacuum matrix element]\label{L05:ex:vacuum}
Compute $\langle0|e^{z\ah}e^{x\hat n}e^{y\ad}|0\rangle$ in two ways: from
\eqref{L05:eq:result}, and directly in the Fock basis.
\end{exercise}

\begin{exercise}[The thermal state in normal order]\label{L05:ex:thermal}
Show that the thermal state $\hat\rho_{\text{th}}=(1-t)\sum_nt^n|n\rangle
\langle n|$ of Lecture~1 can be written as
\begin{equation*}
  \hat\rho_{\text{th}} = \frac{1}{1+\bar n}\,\no{\exp\Bigl(-\frac{\hat n}
  {1+\bar n}\Bigr)} , \qquad \bar n = \frac{t}{1-t} ,
\end{equation*}
and check that $\bar n=\operatorname{Tr}(\hat\rho_{\text{th}}\hat n)$ is the
mean photon number.
\end{exercise}

\ifsolutions
\section{Solutions to the exercises}\label{L05:sec:solutions}

\paragraph{Exercise~\ref*{L05:ex:direct}.}
Since
\begin{equation*}
  \ah^k|n\rangle = \sqrt{\frac{n!}{(n-k)!}}\;|n-k\rangle , \qquad
  (\ad)^k|n-k\rangle = \sqrt{\frac{n!}{(n-k)!}}\;|n\rangle ,
\end{equation*}
we get $(\ad)^k\ah^k|n\rangle=\frac{n!}{(n-k)!}|n\rangle$, while
$\ah^k|n\rangle=0$ for $k>n$. The normal-order symbol turns
$\hat n^k=(\ad\ah)^k$ into $(\ad)^k\ah^k$, so that
\begin{equation*}
  \no{e^{\lambda\hat n}}\,|n\rangle
  = \sum_{k=0}^{\infty}\frac{\lambda^k}{k!}\,(\ad)^k\ah^k|n\rangle
  = \sum_{k=0}^{n}\binom nk\lambda^k\,|n\rangle = (1+\lambda)^n\,|n\rangle .
\end{equation*}
Both sides of \eqref{L05:eq:exp-n} are diagonal in the Fock basis; with
$\lambda=e^x-1$ the eigenvalue is $(1+\lambda)^n=e^{xn}$, which is that of
$e^{x\hat n}$. With $\lambda=-1$ the eigenvalue is $0^n=\delta_{n0}$ (with
$0^0=1$), so that $\no{e^{-\hat n}}=|0\rangle\langle0|$.

\paragraph{Exercise~\ref*{L05:ex:consistency}.}
On the left, $\partial_y\bigl(e^{x\hat n}e^{y\ad}\bigr)_{y=0}=e^{x\hat n}\ad$.
On the right, using \eqref{L05:eq:exp-n},
$\partial_y\bigl(e^{e^xy\ad}\bigr)_{y=0}\,\no{e^{(e^x-1)\hat n}}=e^x\ad\,
e^{x\hat n}$. Hence $e^{x\hat n}\ad=e^x\ad\,e^{x\hat n}$, that is,
$e^{x\hat n}\ad e^{-x\hat n}=\ad e^x$.

\paragraph{Exercise~\ref*{L05:ex:vacuum}.}
From \eqref{L05:eq:result} with $c=1$: in a normally ordered expression,
$\langle0|\ad=0$ on the left and $\ah|0\rangle=0$ on the right kill every
term containing $\hat Q=\ad$ or $\hat P=\ah$, so that only the constant
term survives and
\begin{equation*}
  \langle0|e^{z\ah}e^{x\hat n}e^{y\ad}|0\rangle = e^{s(x)} = \exp\bigl(zy\,
  e^{x}\bigr) .
\end{equation*}
Directly: $e^{y\ad}|0\rangle=\sum_ny^n|n\rangle/\sqrt{n!}$,
$\langle0|e^{z\ah}=\sum_nz^n\langle n|/\sqrt{n!}$ and
$e^{x\hat n}|n\rangle=e^{xn}|n\rangle$, so that the matrix element is
$\sum_n(zye^x)^n/n!=\exp(zye^x)$.

\paragraph{Exercise~\ref*{L05:ex:thermal}.}
$\hat\rho_{\text{th}}=(1-t)\,t^{\hat n}=(1-t)\,e^{\hat n\ln t}$, and
\eqref{L05:eq:exp-n} with $x=\ln t$ gives $t^{\hat n}=\no{\exp[-(1-t)\hat n]}$.
Since $\bar n=t/(1-t)$, we have $1-t=1/(1+\bar n)$, which gives the stated
form. Finally,
\begin{equation*}
  \operatorname{Tr}(\hat\rho_{\text{th}}\hat n) = (1-t)\sum_{n=0}^{\infty}
  n\,t^n = (1-t)\,\frac{t}{(1-t)^2} = \frac{t}{1-t} = \bar n .
\end{equation*}
\fi

%
%
%
\lecture[7\textendash8]{7}{Disentanglement Formulas II}
\renewcommand{\origprefix}{D}    

\begin{lecturesummary}
In Lecture~4 we found disentangling formulas by solving differential
equations for the coefficients. Here we learn a much faster route. A
disentangling formula is a consequence of the commutation relations alone,
so it can be derived in any \emph{faithful} matrix representation of the
algebra, for instance with $2\times2$ matrices, where all the exponentials
can be computed explicitly. We introduce the necessary notions
(algebras, representations, one-to-one and onto maps) and apply the method to
the groups $\mathrm{SU}(2)$ and $\mathrm{SU}(1,1)$.
\end{lecturesummary}

\lecturetoc

\section{Algebras and their representations}\label{L07:sec:algebras}
\origpage{1}
When a set of operators is closed under commutation, it is an
\textbf{algebra} (more precisely, a Lie algebra). For example, the three
generators $\hat J_+$, $\hat J_-$ and $\hat J_3$ of the $\mathrm{SU}(2)$
group form an algebra, because
\begin{equation}\label{L07:eq:su2}
  [\hat J_+,\hat J_-] = 2\hat J_3 , \qquad
  [\hat J_3,\hat J_\pm] = \pm\hat J_\pm .
\end{equation}
The elements of an algebra can be mapped into matrices, in such a way that
the commutation relations are preserved. Such a map is a
\textbf{representation} of the algebra. For example, it is easy to verify
that the three matrices
\begin{equation}\label{L07:eq:su2-rep}
  \hat J_+ \;\mapsto\; \begin{pmatrix}0&1\\0&0\end{pmatrix} , \qquad
  \hat J_- \;\mapsto\; \begin{pmatrix}0&0\\1&0\end{pmatrix}
  = (\hat J_+)^\dagger , \qquad
  \hat J_3 \;\mapsto\; \frac12\begin{pmatrix}1&0\\0&-1\end{pmatrix} ,
\end{equation}
satisfy \eqref{L07:eq:su2} (\cref{L07:ex:reps}). These are the matrices of
the angular momentum $j=\frac12$, i.e.\ $\hat{\bm J}=\frac12\bm\sigma$
(Lecture~4).

\begin{definition}[Faithful representation]\label{L07:def:faithful}
A representation is \textbf{faithful} if the mapping is one-to-one: distinct
elements of the algebra are mapped into distinct matrices.
\end{definition}
(A one-to-one map is automatically a bijection between the algebra and its
image, that is, the set of matrices that it actually reaches.)

\subsection{One-to-one and onto maps}
\begin{figure}[t]
\centering
\begin{tikzpicture}[>=Stealth, scale=0.8,
    pt/.style={circle, fill, inner sep=1.1pt}]
  \foreach \dx/\lab/\cap in {0/a/{one-to-one, not onto},
                             5.0/b/{onto, not one-to-one},
                             10.0/c/{one-to-one and onto}}{
    \begin{scope}[xshift=\dx cm]
      \draw[MidnightBlue] (0,0) ellipse (0.75 and 1.45);
      \draw[BrickRed] (2.6,0) ellipse (0.75 and 1.45);
      \node[MidnightBlue] at (0,1.75) {$X$};
      \node[BrickRed] at (2.6,1.75) {$Y$};
      \node[font=\small] at (1.3,-2.05) {(\lab) \cap};
    \end{scope}}
  \foreach \y in {0.8,0,-0.8}{\node[pt,MidnightBlue] at (0,\y) {};}
  \foreach \y in {0.9,0.3,-0.3,-0.9}{\node[pt,BrickRed] at (2.6,\y) {};}
  \draw[->] (0.1,0.8) -- (2.48,0.9);
  \draw[->] (0.1,0) -- (2.48,0.3);
  \draw[->] (0.1,-0.8) -- (2.48,-0.9);
  \foreach \y in {0.8,0,-0.8}{\node[pt,MidnightBlue] at (5,\y) {};}
  \foreach \y in {0.5,-0.5}{\node[pt,BrickRed] at (7.6,\y) {};}
  \draw[->] (5.1,0.8) -- (7.48,0.52);
  \draw[->] (5.1,0) -- (7.48,0.48);
  \draw[->] (5.1,-0.8) -- (7.48,-0.5);
  \foreach \y in {0.8,0,-0.8}{\node[pt,MidnightBlue] at (10,\y) {};
                               \node[pt,BrickRed] at (12.6,\y) {};}
  \draw[->] (10.1,0.8) -- (12.48,0);
  \draw[->] (10.1,0) -- (12.48,-0.8);
  \draw[->] (10.1,-0.8) -- (12.48,0.8);
\end{tikzpicture}
\caption{A function $f:X\to Y$ from its domain $X$ to its codomain $Y$.
(a) One-to-one: distinct points have distinct images, but not every point
of $Y$ is reached. (b) Onto: every point of $Y$ is reached, but two points
of $X$ have the same image. (c) Bijective: one-to-one and onto.}
\label{L07:fig:maps}
\end{figure}
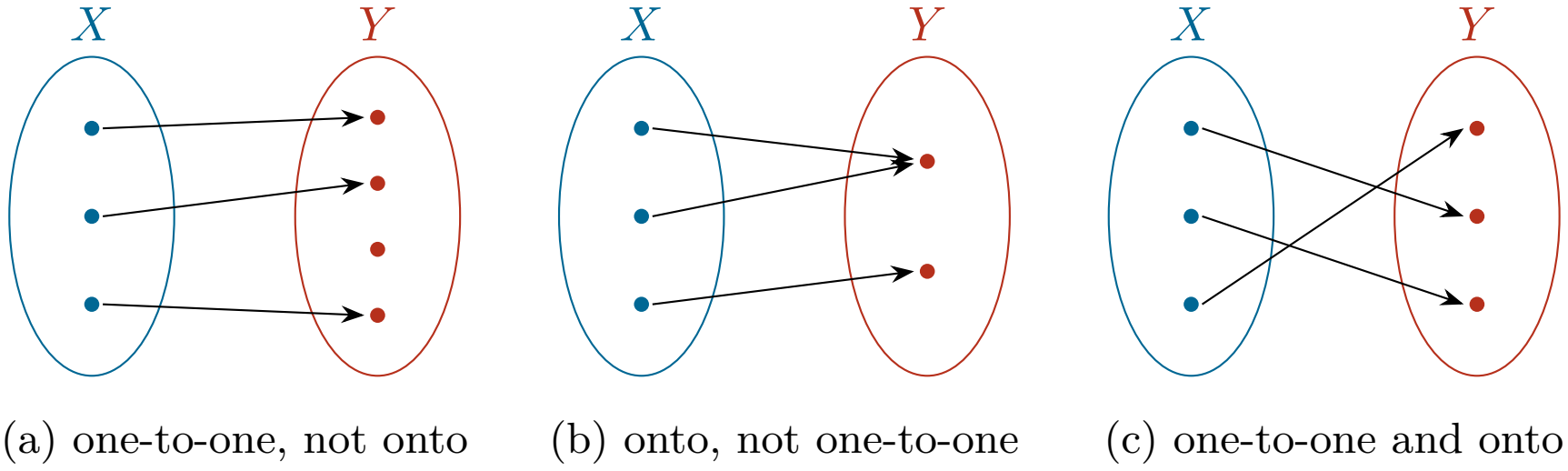

Let us recall the definitions. A \textbf{one-to-one} (or injective) function
is a function (also called a map, or a mapping) $f$ that maps distinct
elements of its \emph{domain} to distinct elements of its \emph{codomain}.
That is,
\origpage{2}
\begin{equation*}
  x_1 \neq x_2 \quad(x_1,x_2\in\text{domain of }f)
  \quad\text{implies}\quad f(x_1) \neq f(x_2) .
\end{equation*}
A function $f$ is \textbf{onto} (or surjective) when, for each element
$y\in$ codomain of $f$, there exists \emph{at least} one element $x\in$
domain of $f$ such that
\begin{equation*}
  f(x) = y .
\end{equation*}
When a function $f$ is one-to-one and onto, it is said to be
\textbf{bijective} (\cref{L07:fig:maps}).

\subsection{Representation independence}
It turns out that calculations performed in a faithful representation of a
group are \textsc{representation-independent}. So, if we derive a certain
theorem for a faithful representation of a certain group, this theorem is
valid for all the representations of the group.

\begin{remark}
Why is this true? A disentangling formula such as those of Lecture~4 is
derived using only the commutation relations: the coefficients obey
ordinary differential equations whose form depends only on the structure of
the algebra. In Lecture~4 we obtained them by comparing the coefficients of
$\hat J_+$, $\hat J_-$ and $\hat J_3$, which is allowed only if these
operators are linearly independent. In a faithful representation they are,
and the matrix calculation determines the coefficients unambiguously. In a
non-faithful representation information is lost (\cref{L07:ex:trivial}).
Two caveats are worth remembering. First, a factorized form may exist only
for a restricted range of the parameters, as we saw for $\mathrm{SU}(2)$ in
Lecture~4. Second, in infinite-dimensional representations, such as those
built from $\ah$ and $\ad$, the identities hold between operators acting on
suitable states (for instance, finite superpositions of number states). The
method is discussed in \citep{Mufti1993}; for the mathematical background see
\citep{Gilmore1974,Hall2015}.
\end{remark}

\section{Example 1: the group \texorpdfstring{$\mathrm{SU}(2)$}{SU(2)}}
\label{L07:sec:su2}
\origpage{3}
We know \eqref{L07:eq:su2}, and that the matrices \eqref{L07:eq:su2-rep}
form a faithful representation of $\mathrm{SU}(2)$. Then, given the complex
number $\zeta$, we want to determine the coefficients $\beta$, $\gamma$ and
$\delta$ in the disentanglement formula
\begin{equation}\label{L07:eq:su2-dis}
  \exp\bigl(\zeta\hat J_+-\zeta^*\hat J_-\bigr)
  = \exp\bigl(\beta\hat J_+\bigr)\,\exp\bigl(\gamma\hat J_3\bigr)\,
    \exp\bigl(\delta\hat J_-\bigr) .
\end{equation}
To this end, we calculate the exponentials of the matrices on both sides of
\eqref{L07:eq:su2-dis} and find $\beta$, $\gamma$ and $\delta$ by equating
the results.

\subsection{The left-hand side}
In the representation \eqref{L07:eq:su2-rep},
\begin{equation*}
  \hat A = \zeta\hat J_+ - \zeta^*\hat J_- =
  \begin{pmatrix}0&\zeta\\-\zeta^*&0\end{pmatrix} .
\end{equation*}
By definition,
\begin{equation*}
  \hat A^2 = \begin{pmatrix}0&\zeta\\-\zeta^*&0\end{pmatrix}
  \begin{pmatrix}0&\zeta\\-\zeta^*&0\end{pmatrix}
  = \begin{pmatrix}-|\zeta|^2&0\\0&-|\zeta|^2\end{pmatrix} = -|\zeta|^2\,\Id .
\end{equation*}
\origpage{4}
Therefore
\begin{gather*}
  \hat A^3 = -|\zeta|^2\hat A , \qquad
  \hat A^4 = -|\zeta|^2(-|\zeta|^2)\,\Id = |\zeta|^4\,\Id ,\\
  \hat A^5 = |\zeta|^4\hat A , \qquad
  \hat A^6 = -|\zeta|^6\,\Id , \qquad \dots
\end{gather*}
Therefore
\begin{align*}
  e^{\hat A} &= \sum_{n=0}^{\infty}\frac{\hat A^n}{n!}
   = \sum_{p=0}^{\infty}\frac{\hat A^{2p}}{(2p)!}
   + \sum_{k=0}^{\infty}\frac{\hat A^{2k+1}}{(2k+1)!}\\
  &= \Bigl(\Id + \frac{\hat A^2}{2!} + \frac{\hat A^4}{4!} + \cdots\Bigr)
   + \Bigl(\hat A + \frac{\hat A^3}{3!} + \frac{\hat A^5}{5!} + \cdots\Bigr)\\
  &= \Id\,\underbrace{\Bigl(1 - \frac{|\zeta|^2}{2!} + \frac{|\zeta|^4}{4!}
     - \cdots\Bigr)}_{=\,\cos|\zeta|}
   + \hat A\,\underbrace{\Bigl(1 - \frac{|\zeta|^2}{3!} + \frac{|\zeta|^4}{5!}
     - \cdots\Bigr)}_{=\,\sin|\zeta|/|\zeta|}\\
  &= \Id\cos|\zeta| + \hat A\,\frac{\sin|\zeta|}{|\zeta|} ,
\end{align*}
that is,
\begin{equation}\label{L07:eq:su2-lhs}
  \exp\bigl(\zeta\hat J_+-\zeta^*\hat J_-\bigr) =
  \begin{pmatrix}
    \cos|\zeta| & \dfrac{\zeta}{|\zeta|}\sin|\zeta|\\[0.8em]
    -\dfrac{\zeta^*}{|\zeta|}\sin|\zeta| & \cos|\zeta|
  \end{pmatrix} .
\end{equation}

\subsection{The right-hand side}
\origpage{5}
Similarly, since the matrices of $\hat J_\pm$ square to zero and that of
$\hat J_3$ is diagonal, we calculate
\begin{gather*}
  \exp\begin{pmatrix}0&\beta\\0&0\end{pmatrix}
  = \begin{pmatrix}1&\beta\\0&1\end{pmatrix} , \qquad
  \exp\begin{pmatrix}0&0\\\delta&0\end{pmatrix}
  = \begin{pmatrix}1&0\\\delta&1\end{pmatrix} ,\\
  \exp\begin{pmatrix}\gamma/2&0\\0&-\gamma/2\end{pmatrix}
  = \begin{pmatrix}e^{\gamma/2}&0\\0&e^{-\gamma/2}\end{pmatrix} .
\end{gather*}
Next, we equate:
\begin{align*}
  \begin{pmatrix}
    \cos|\zeta| & \dfrac{\zeta}{|\zeta|}\sin|\zeta|\\[0.8em]
    -\dfrac{\zeta^*}{|\zeta|}\sin|\zeta| & \cos|\zeta|
  \end{pmatrix}
  &= \begin{pmatrix}1&\beta\\0&1\end{pmatrix}
     \begin{pmatrix}e^{\gamma/2}&0\\0&e^{-\gamma/2}\end{pmatrix}
     \begin{pmatrix}1&0\\\delta&1\end{pmatrix}\\
  &= \begin{pmatrix}
       e^{\gamma/2}+\beta\delta\,e^{-\gamma/2} & \beta\,e^{-\gamma/2}\\
       \delta\,e^{-\gamma/2} & e^{-\gamma/2}
     \end{pmatrix} .
\end{align*}
By equating the individual matrix elements we find:
\begin{align*}
  e^{-\gamma/2} = \cos|\zeta| &\quad\Longrightarrow\quad
    \gamma = -2\ln(\cos|\zeta|) = -\ln(\cos^2|\zeta|) ,\\
  \beta\,e^{-\gamma/2} = \frac{\zeta}{|\zeta|}\sin|\zeta|
    &\quad\Longrightarrow\quad \beta = \frac{\zeta}{|\zeta|}\tan|\zeta| ,\\
  \delta\,e^{-\gamma/2} = -\frac{\zeta^*}{|\zeta|}\sin|\zeta|
    &\quad\Longrightarrow\quad \delta = -\frac{\zeta^*}{|\zeta|}\tan|\zeta| .
\end{align*}
The $(1,1)$ element provides a check: since $\beta\delta=-\tan^2|\zeta|$, it
gives $1/\cos|\zeta|-\tan^2|\zeta|\cos|\zeta|=\cos|\zeta|$, as it must. In
summary,
\begin{equation}\label{L07:eq:su2-coeff}
  \beta = \frac{\zeta}{|\zeta|}\tan|\zeta| , \qquad
  \gamma = -\ln(\cos^2|\zeta|) , \qquad
  \delta = -\frac{\zeta^*}{|\zeta|}\tan|\zeta| , \qquad |\zeta| < \frac\pi2 .
\end{equation}
For $\zeta=i\theta$, with $\theta$ real, $\zeta\hat J_+-\zeta^*\hat J_-=
i\theta(\hat J_++\hat J_-)$ and \eqref{L07:eq:su2-coeff} gives
$\beta=\delta=i\tan\theta$ and $\gamma=-\ln(\cos^2\theta)$: the result of
Lecture~4, found here with a few $2\times2$ multiplications. In Schwinger's
representation $\hat J_+=\ad\hat b$, $\hat J_-=\hat b^\dagger\ah$,
\eqref{L07:eq:su2-dis} describes a lossless beam splitter whose
reflection amplitude carries the adjustable phase of $\zeta$
(\cref{L07:ex:bs}).

\section{Example 2: the group \texorpdfstring{$\mathrm{SU}(1,1)$}{SU(1,1)}}
\label{L07:sec:su11}
\origpage{6}
Let $\hat K_+$, $\hat K_-$ and $\hat K_3$ be the generators of
$\mathrm{SU}(1,1)$. They satisfy
\begin{equation}\label{L07:eq:su11}
  [\hat K_+,\hat K_-] = -2\hat K_3 , \qquad
  [\hat K_3,\hat K_\pm] = \pm\hat K_\pm .
\end{equation}
An \emph{infinite}-dimensional representation of this group is
\begin{equation}\label{L07:eq:su11-boson}
  \hat K_+ = \frac12\,\ad\ad , \qquad \hat K_- = \frac12\,\ah\ah , \qquad
  \hat K_3 = \frac12\,\ad\ah + \frac14 ,
\end{equation}
with $\hat K_-=(\hat K_+)^\dagger$ (this is the single-mode representation of
Lecture~4, since $\frac14(\ad\ah+\ah\ad)=\frac12\ad\ah+\frac14$). A $2\times2$
matrix faithful representation is
\begin{equation}\label{L07:eq:su11-rep}
  \hat K_+ \;\mapsto\; \begin{pmatrix}0&1\\0&0\end{pmatrix} , \qquad
  \hat K_- \;\mapsto\; \begin{pmatrix}0&0\\-1&0\end{pmatrix} , \qquad
  \hat K_3 \;\mapsto\; \frac12\begin{pmatrix}1&0\\0&-1\end{pmatrix} .
\end{equation}
Notice that for this representation $\hat K_-\mapsto-(\hat K_+)^\dagger$,
but this is not important, as it does not change the commutation relations
\eqref{L07:eq:su11}.
(No finite-dimensional faithful representation of $\mathrm{SU}(1,1)$ can
satisfy $\hat K_-=\hat K_+^\dagger$ with Hermitian $\hat K_3$, because the
group is not compact; the minus sign is the price to pay for working with
$2\times2$ matrices.)

As before, we look for three coefficients $\beta$, $\gamma$ and $\delta$ such
that, given $\zeta\in\C$, the following relation holds:
\begin{equation}\label{L07:eq:su11-dis}
  \exp\bigl(\zeta\hat K_+-\zeta^*\hat K_-\bigr)
  = \exp\bigl(\beta\hat K_+\bigr)\,\exp\bigl(\gamma\hat K_3\bigr)\,
    \exp\bigl(\delta\hat K_-\bigr) .
\end{equation}

\subsection{Matrix calculation}
\origpage{7}
Substituting \eqref{L07:eq:su11-rep} into \eqref{L07:eq:su11-dis} we get
\begin{equation}\label{L07:eq:su11-matrix}
  \exp\begin{pmatrix}0&\zeta\\\zeta^*&0\end{pmatrix}
  = \exp\begin{pmatrix}0&\beta\\0&0\end{pmatrix}\,
    \exp\begin{pmatrix}\gamma/2&0\\0&-\gamma/2\end{pmatrix}\,
    \exp\begin{pmatrix}0&0\\-\delta&0\end{pmatrix} .
\end{equation}
Now
\begin{equation*}
  \hat B = \zeta\hat K_+-\zeta^*\hat K_- =
  \begin{pmatrix}0&\zeta\\\zeta^*&0\end{pmatrix}
  \quad\Longrightarrow\quad \hat B^2 = |\zeta|^2\,\Id ,
\end{equation*}
so that, separating again even and odd powers and recalling
\begin{align*}
  \sin x &= x - \frac{x^3}{3!} + \frac{x^5}{5!} - \frac{x^7}{7!} + \cdots ,
  &
  \sinh x &= x + \frac{x^3}{3!} + \frac{x^5}{5!} + \frac{x^7}{7!} + \cdots ,\\
  \cos x &= 1 - \frac{x^2}{2!} + \frac{x^4}{4!} - \frac{x^6}{6!} + \cdots ,
  &
  \cosh x &= 1 + \frac{x^2}{2!} + \frac{x^4}{4!} + \frac{x^6}{6!} + \cdots ,
\end{align*}
we find $e^{\hat B}=\Id\cosh|\zeta|+\hat B\,\sinh|\zeta|/|\zeta|$. Then,
calculating the exponentials of the matrices, \cref{L07:eq:su11-matrix}
becomes
\begin{align*}
  \begin{pmatrix}
    \cosh|\zeta| & \zeta\,\dfrac{\sinh|\zeta|}{|\zeta|}\\[0.8em]
    \zeta^*\dfrac{\sinh|\zeta|}{|\zeta|} & \cosh|\zeta|
  \end{pmatrix}
  &= \begin{pmatrix}1&\beta\\0&1\end{pmatrix}
     \begin{pmatrix}e^{\gamma/2}&0\\0&e^{-\gamma/2}\end{pmatrix}
     \begin{pmatrix}1&0\\-\delta&1\end{pmatrix}\\
  &= \begin{pmatrix}
       e^{\gamma/2}-\beta\delta\,e^{-\gamma/2} & \beta\,e^{-\gamma/2}\\
       -\delta\,e^{-\gamma/2} & e^{-\gamma/2}
     \end{pmatrix} ,
\end{align*}
which gives
\begin{equation*}
  e^{-\gamma/2} = \cosh|\zeta| , \qquad
  \beta\,e^{-\gamma/2} = \zeta\,\frac{\sinh|\zeta|}{|\zeta|} , \qquad
  \delta = -\beta^* .
\end{equation*}
\origpage{8}
So that
\begin{subequations}\label{L07:eq:su11-coeff}
\begin{align}
  \gamma &= -\ln(\cosh^2|\zeta|) , \label{L07:eq:su11-g}\\
  \beta &= \frac{\zeta}{|\zeta|}\tanh|\zeta| , \label{L07:eq:su11-b}\\
  \delta &= -\frac{\zeta^*}{|\zeta|}\tanh|\zeta| . \label{L07:eq:su11-d}
\end{align}
\end{subequations}
Again, the $(1,1)$ element provides a check, $1/\cosh|\zeta|+\tanh^2|\zeta|
\cosh|\zeta|=\cosh|\zeta|$, and for $\zeta=i\theta$ we recover the
$\mathfrak{su}(1,1)$ disentanglement theorem of Lecture~4. Unlike
\eqref{L07:eq:su2-coeff}, the result holds for every $\zeta$.

\begin{remark}
The squeeze operator of Lecture~4, $\hat S(\zeta)=\exp[-\frac\zeta2(\ad)^2+
\frac{\zeta^*}{2}\ah^2]$ with $\zeta=re^{i\varphi}$, is
$\exp(\zeta'\hat K_+-\zeta'^*\hat K_-)$ in the representation
\eqref{L07:eq:su11-boson}, with $\zeta'=-\zeta$. Then
\eqref{L07:eq:su11-coeff} gives $\beta=-e^{i\varphi}\tanh r$, $\gamma=
-\ln(\cosh^2r)$ and $\delta=e^{-i\varphi}\tanh r$, that is,
\begin{equation*}
  \hat S(\zeta) = \exp\Bigl[-e^{i\varphi}\tanh r\,\frac{(\ad)^2}{2}\Bigr]\,
  \exp\Bigl[-\ln(\cosh^2r)\,\hat K_3\Bigr]\,
  \exp\Bigl[e^{-i\varphi}\tanh r\,\frac{\ah^2}{2}\Bigr] ,
\end{equation*}
exactly the disentangled form used in Lecture~4 to compute the squeezed
vacuum. The $2\times2$ calculation is valid in the infinite-dimensional
representation, as promised by representation independence; we have also
checked this numerically in a truncated Fock space.
\end{remark}

\section{Exercises}\label{L07:sec:exercises}
\ifsolutions
Solutions are given in \cref{L07:sec:solutions}.
\fi

\begin{exercise}[Checking the representations]\label{L07:ex:reps}
(a) Verify that the matrices \eqref{L07:eq:su2-rep} satisfy
\eqref{L07:eq:su2}, and that the matrices \eqref{L07:eq:su11-rep} satisfy
\eqref{L07:eq:su11}. (b) Show that the matrix
$\exp(\zeta\hat K_+-\zeta^*\hat K_-)$ of \cref{L07:sec:su11} has the form
$\left(\begin{smallmatrix}u&v\\v^*&u^*\end{smallmatrix}\right)$ with
$|u|^2-|v|^2=1$, which characterizes the elements of $\mathrm{SU}(1,1)$.
\end{exercise}

\begin{exercise}[A representation that is not faithful]\label{L07:ex:trivial}
Show that the map that sends $\hat J_+$, $\hat J_-$ and $\hat J_3$ to the
$1\times1$ matrix $0$ is a representation of \eqref{L07:eq:su2}. What
happens if one tries to determine $\beta$, $\gamma$ and $\delta$ of
\eqref{L07:eq:su2-dis} with it?
\end{exercise}

\begin{exercise}[Anti-normal ordering]\label{L07:ex:reorder}
\origpage{8}
Given $\gamma$, $\beta$ and $\delta$, find the three coefficients $\mu$,
$\epsilon$ and $\chi$ such that
\begin{equation*}
  \exp\bigl(\beta\hat K_+\bigr)\,\exp\bigl(\gamma\hat K_3\bigr)\,
  \exp\bigl(\delta\hat K_-\bigr)
  = \exp\bigl(\mu\hat K_-\bigr)\,\exp\bigl(\epsilon\hat K_3\bigr)\,
    \exp\bigl(\chi\hat K_+\bigr) .
\end{equation*}
\end{exercise}

\begin{exercise}[A beam splitter with a phase]\label{L07:ex:bs}
With $\hat J_+=\ad\hat b$, $\hat J_-=\hat b^\dagger\ah$ and $\hat J_3=
\frac12(\ad\ah-\hat b^\dagger\hat b)$ (Lecture~4), use
\eqref{L07:eq:su2-dis} and \eqref{L07:eq:su2-coeff} to show that
\begin{equation*}
  \exp\bigl(\zeta\,\ad\hat b-\zeta^*\,\hat b^\dagger\ah\bigr)\,
  |1\rangle_a|0\rangle_b
  = \cos|\zeta|\,|1\rangle_a|0\rangle_b
  - \frac{\zeta^*}{|\zeta|}\sin|\zeta|\,|0\rangle_a|1\rangle_b ,
\end{equation*}
and check the result against Lecture~4 for $\zeta=i\theta$.
\end{exercise}

\begin{exercise}[The vacuum amplitude of the squeezed vacuum]
\label{L07:ex:vacuum}
Using the disentangled form of $\hat S(\zeta)$ in the remark at the end of
\cref{L07:sec:su11}, show that $\langle0|\hat S(\zeta)|0\rangle=
(\cosh r)^{-1/2}$, in agreement with the coefficient of $|0\rangle$ in the
squeezed vacuum of Lecture~4.
\end{exercise}

\ifsolutions
\section{Solutions to the exercises}\label{L07:sec:solutions}

\paragraph{Exercise~\ref*{L07:ex:reps}.}
(a) With $E_{12}=\left(\begin{smallmatrix}0&1\\0&0\end{smallmatrix}\right)$,
$E_{21}=\left(\begin{smallmatrix}0&0\\1&0\end{smallmatrix}\right)$ and
$\sigma_z=\operatorname{diag}(1,-1)$, one has $[E_{12},E_{21}]=\sigma_z$,
$[\frac12\sigma_z,E_{12}]=E_{12}$ and $[\frac12\sigma_z,E_{21}]=-E_{21}$.
These are \eqref{L07:eq:su2} for $\hat J_+=E_{12}$, $\hat J_-=E_{21}$,
$\hat J_3=\frac12\sigma_z$. With $\hat K_-=-E_{21}$ instead, $[\hat K_+,
\hat K_-]=-\sigma_z=-2\hat K_3$ and $[\hat K_3,\hat K_-]=E_{21}=
-\hat K_-$, which are \eqref{L07:eq:su11}. (b) From
\cref{L07:sec:su11}, $u=\cosh|\zeta|$ and $v=\zeta\sinh|\zeta|/|\zeta|$, so
that the lower row is $(v^*,u^*)$ and $|u|^2-|v|^2=\cosh^2|\zeta|-
\sinh^2|\zeta|=1$.

\paragraph{Exercise~\ref*{L07:ex:trivial}.}
All commutators of zero matrices vanish, and so do $2\hat J_3$ and
$\pm\hat J_\pm$: the relations \eqref{L07:eq:su2} are satisfied. But both
sides of \eqref{L07:eq:su2-dis} become $e^0=1$ for \emph{every} $\beta$,
$\gamma$ and $\delta$, so that nothing can be learned about the
coefficients. The trivial representation is not faithful: all the elements
of the algebra are mapped into the same matrix.

\paragraph{Exercise~\ref*{L07:ex:reorder}.}
In the representation \eqref{L07:eq:su11-rep}, the left-hand side is the
matrix computed in \cref{L07:sec:su11},
\begin{equation*}
  \begin{pmatrix}
    e^{\gamma/2}-\beta\delta\,e^{-\gamma/2} & \beta\,e^{-\gamma/2}\\
    -\delta\,e^{-\gamma/2} & e^{-\gamma/2}
  \end{pmatrix} ,
\end{equation*}
while the right-hand side is
\begin{equation*}
  \begin{pmatrix}1&0\\-\mu&1\end{pmatrix}
  \begin{pmatrix}e^{\epsilon/2}&0\\0&e^{-\epsilon/2}\end{pmatrix}
  \begin{pmatrix}1&\chi\\0&1\end{pmatrix}
  = \begin{pmatrix}
      e^{\epsilon/2} & \chi\,e^{\epsilon/2}\\
      -\mu\,e^{\epsilon/2} & e^{-\epsilon/2}-\mu\chi\,e^{\epsilon/2}
    \end{pmatrix} .
\end{equation*}
Let $D\equiv1-\beta\delta\,e^{-\gamma}$. The $(1,1)$ elements give
$e^{\epsilon/2}=e^{\gamma/2}D$, and then the off-diagonal elements give
$\chi$ and $\mu$:
\begin{equation*}
  \epsilon = \gamma + 2\ln D , \qquad
  \chi = \frac{\beta\,e^{-\gamma}}{D} , \qquad
  \mu = \frac{\delta\,e^{-\gamma}}{D} .
\end{equation*}
The $(2,2)$ element is then automatically correct, because both matrices
have unit determinant. For example, for the squeeze operator with
$\zeta=i\theta$ one has $\beta=\delta=i\tanh\theta$ and $e^{-\gamma}=
\cosh^2\theta$, so that $D=1+\sinh^2\theta=\cosh^2\theta$, $\epsilon=
\ln(\cosh^2\theta)$ and $\chi=\mu=i\tanh\theta$.

\paragraph{Exercise~\ref*{L07:ex:bs}.}
Write $|m,n\rangle\equiv|m\rangle_a|n\rangle_b$. The right factor gives
$e^{\delta\hat J_-}|1,0\rangle=|1,0\rangle+\delta|0,1\rangle$, since
$\hat J_-|1,0\rangle=|0,1\rangle$ and $\hat J_-^2|1,0\rangle=0$. Since
$\hat J_3=\pm\frac12$ on $|1,0\rangle$ and $|0,1\rangle$, the middle factor
gives $e^{\gamma/2}|1,0\rangle+\delta\,e^{-\gamma/2}|0,1\rangle=|1,0\rangle/
\cos|\zeta|+\delta\cos|\zeta|\,|0,1\rangle$. Finally $\hat J_+|0,1\rangle=
|1,0\rangle$ and $\hat J_+|1,0\rangle=0$, so that
\begin{equation*}
  \Bigl(\frac{1}{\cos|\zeta|}+\beta\delta\cos|\zeta|\Bigr)|1,0\rangle
  + \delta\cos|\zeta|\,|0,1\rangle
  = \cos|\zeta|\,|1,0\rangle - \frac{\zeta^*}{|\zeta|}\sin|\zeta|\,
  |0,1\rangle ,
\end{equation*}
using $\beta\delta=-\tan^2|\zeta|$. For $\zeta=i\theta$ the second
coefficient is $i\sin\theta$, as in Lecture~4.

\paragraph{Exercise~\ref*{L07:ex:vacuum}.}
Since $\ah|0\rangle=0$, the right factor acts trivially on $|0\rangle$; since
$\langle0|\ad=0$, so does the left factor on $\langle0|$. Then, with
$\hat K_3|0\rangle=\frac14|0\rangle$,
\begin{equation*}
  \langle0|\hat S(\zeta)|0\rangle = \langle0|e^{-\ln(\cosh^2r)\hat K_3}|0\rangle
  = e^{-\frac14\ln(\cosh^2r)} = (\cosh r)^{-1/2} ,
\end{equation*}
which is the coefficient $\sqrt{\operatorname{sech}r}$ of $|0\rangle$ found
in Lecture~4.
\fi

%
%
%
\lecture{9}{Position Eigenstates: Another Derivation}
\renewcommand{\origprefix}{B}    

\begin{lecturesummary}
In Lecture~1 we wrote a position eigenstate $|q\rangle$ as a function of the
creation operator acting on the vacuum, using the generating function of
the Hermite polynomials. Here we derive the same result in a completely
different way, which uses the tools developed since then. We use the Fourier
representation of the operator $\delta(\hat Q-q)$ (Lecture~3), the
Campbell--Baker--Hausdorff formula (Lectures~3 and~4), and the normally
ordered form of the vacuum projector, $|0\rangle\langle0|=
\no{e^{-\ad\ah}}$ (Lectures~5--6). We then check the result with the
help of coherent states.
\end{lecturesummary}

\lecturetoc

\section{The position projector}\label{L09:sec:projector}
\origpage{1}
Here we work with dimensionless quantities.
(The operator $\hat Q$ of this lecture is the dimensionless position
$\hat X=\hat Q/q_0$ of Lecture~1, so that $\hat Q=(\ah+\ad)/\sqrt2$.)
Let $\hat Q$ be such that
\begin{equation}\label{L09:eq:eigen}
  \hat Q\,|q\rangle = q\,|q\rangle , \qquad q\in\R ,
\end{equation}
with
\begin{equation}\label{L09:eq:ortho-complete}
  \langle q|q'\rangle = \delta(q-q') \quad\text{(orthogonality)} ,
  \qquad
  \int_{\R}\dd q\;|q\rangle\langle q| = \Id \quad\text{(completeness)} .
\end{equation}
The Dirac delta operator $\delta(\hat Q-q)$ is defined by
\begin{equation}\label{L09:eq:delta-def}
  \delta(\hat Q-q) = \frac{1}{2\pi}\int_{\R}e^{i\lambda(\hat Q-q)}\,
  \dd\lambda ,
\end{equation}
as in the exercise on the delta function of an operator of Lecture~3. Then
\begin{equation}\label{L09:eq:delta-proj}
  \delta(\hat Q-q) = |q\rangle\langle q| .
\end{equation}

\paragraph{Proof.}
Inserting the completeness relation \eqref{L09:eq:ortho-complete},
\begin{align*}
  \delta(\hat Q-q) &= \delta(\hat Q-q)\,\Id
   = \delta(\hat Q-q)\int_{\R}\dd q'\;|q'\rangle\langle q'| ,
\end{align*}
\origpage{2}
that is,
\begin{align*}
  \delta(\hat Q-q)
  &= \int_{\R}\dd q'\;\underbrace{\delta(\hat Q-q)\,|q'\rangle}_{=\,
     \delta(q'-q)\,|q'\rangle}\langle q'|
   = \int_{\R}\dd q'\;\delta(q'-q)\,|q'\rangle\langle q'|
   = |q\rangle\langle q| ,
\end{align*}
where we used $e^{i\lambda\hat Q}|q'\rangle=e^{i\lambda q'}|q'\rangle$ in
\eqref{L09:eq:delta-def}. This proves the statement.

\section{The delta operator in normal order}\label{L09:sec:normal}
We remember that
\begin{equation}\label{L09:eq:Q}
  \hat Q = \frac{\ah+\ad}{\sqrt2} ,
\end{equation}
so that
\begin{align*}
  \delta(\hat Q-q) &= \frac{1}{2\pi}\int_{\R}\dd\lambda\;
   e^{i(\hat Q-q)\lambda}
   = \frac{1}{2\pi}\int_{\R}e^{i\bigl(\frac{\ah+\ad}{\sqrt2}-q\bigr)\lambda}\,
     \dd\lambda\\
  &= \frac{1}{2\pi}\int_{\R}e^{-i\lambda q}\,
     e^{i\frac{\lambda}{\sqrt2}(\ah+\ad)}\,\dd\lambda .
\end{align*}
\origpage{3}
From the Campbell--Baker--Hausdorff theorem,
\begin{equation*}
  e^{\hat A+\hat B} = e^{\hat A}e^{\hat B}e^{-\frac12[\hat A,\hat B]}
  = e^{\hat B}e^{\hat A}e^{\frac12[\hat A,\hat B]} ,
\end{equation*}
with
\begin{equation*}
  \hat A = \frac{i\lambda}{\sqrt2}\,\ah , \qquad
  \hat B = \frac{i\lambda}{\sqrt2}\,\ad
  \quad\Longrightarrow\quad
  [\hat A,\hat B] = -\frac{\lambda^2}{2}\,[\ah,\ad] = -\frac{\lambda^2}{2} ,
\end{equation*}
we get
\begin{equation*}
  e^{\frac{i\lambda}{\sqrt2}\ah+\frac{i\lambda}{\sqrt2}\ad}
  = e^{\frac{i\lambda}{\sqrt2}\ad}\,e^{\frac{i\lambda}{\sqrt2}\ah}\,
    e^{-\lambda^2/4} ,
\end{equation*}
so that
\begin{equation*}
  \delta(\hat Q-q) = \frac{1}{2\pi}\int_{\R}e^{-\lambda^2/4}\,e^{-i\lambda q}\,
  \underbrace{e^{\frac{i\lambda}{\sqrt2}\ad}\,e^{\frac{i\lambda}{\sqrt2}\ah}}
  \,\dd\lambda .
\end{equation*}
The underbraced quantity is already in normal form; therefore
\begin{equation*}
  e^{\frac{i\lambda}{\sqrt2}\ad}\,e^{\frac{i\lambda}{\sqrt2}\ah}
  = \no{e^{\frac{i\lambda}{\sqrt2}\ad}\,e^{\frac{i\lambda}{\sqrt2}\ah}}
  = \no{e^{i\lambda\frac{\ah+\ad}{\sqrt2}}} ,
\end{equation*}
where the last step uses the result of Lectures~5--6: inside the
normal-ordering symbol, the exponential of a sum is the product of the
exponentials.
\origpage{4}
This implies
\begin{align*}
  \delta(\hat Q-q) &= \frac{1}{2\pi}\int_{\R}e^{-\lambda^2/4-i\lambda q}\,
   \no{e^{i\lambda\frac{\ah+\ad}{\sqrt2}}}\,\dd\lambda\\
  &= \frac{1}{2\pi}\,\no{\int_{\R}\exp\Bigl(-\frac{\lambda^2}{4}\Bigr)\,
   \exp\Bigl[-i\lambda\Bigl(q-\frac{\ah+\ad}{\sqrt2}\Bigr)\Bigr]\,\dd\lambda} .
\end{align*}
(The ordering symbol is linear and does not act on the c-number $\lambda$,
so the integral can be moved inside it. Inside the symbol, $\ah$ and $\ad$
behave as commuting numbers.) Using
\begin{equation}\label{L09:eq:gauss}
  \int_{\R}e^{-ax^2+bx}\,\dd x = \sqrt{\frac{\pi}{a}}\,
  \exp\Bigl(\frac{b^2}{4a}\Bigr) , \qquad \operatorname{Re}a>0 ,
\end{equation}
with
\begin{equation*}
  a = \frac14 \qquad\text{and}\qquad
  b = -i\Bigl(q-\frac{\ah+\ad}{\sqrt2}\Bigr) ,
\end{equation*}
we obtain
\begin{align}
  \delta(\hat Q-q) &= \frac{1}{2\pi}\,2\sqrt\pi\;
   \no{\exp\Bigl[-\Bigl(q-\frac{\ah+\ad}{\sqrt2}\Bigr)^2\Bigr]}
   = \frac{1}{\sqrt\pi}\,\no{\exp\Bigl[-\Bigl(q-\frac{\ah+\ad}{\sqrt2}\Bigr)^2
   \Bigr]} \notag\\
  &= \frac{1}{\sqrt\pi}\,\no{\exp\Bigl[-q^2+\sqrt2\,q\,(\ah+\ad)
   -\frac{\ah^2+(\ad)^2+2\ad\ah}{2}\Bigr]} . \label{L09:eq:delta-NO}
\end{align}
In compact form, $\delta(\hat Q-q)=\pi^{-1/2}\no{e^{-(q-\hat Q)^2}}$. This is
remarkable: inside the normal-ordering symbol the delta function has become
a smooth Gaussian of unit width. The width is due to the difference between
$\hat Q^2$ and $\no{\hat Q^2}=\hat Q^2-\frac12$, that is, to the vacuum
fluctuations. As a check, the vacuum expectation value of a normally
ordered expression is obtained by setting $\ah\to0$ and $\ad\to0$, so that
\eqref{L09:eq:delta-NO} gives $\langle0|\delta(\hat Q-q)|0\rangle=
\pi^{-1/2}e^{-q^2}$. By \eqref{L09:eq:delta-proj} this is
$|\langle q|0\rangle|^2=|\psi_0(q)|^2$, in agreement with Lecture~1. The
use of normal ordering to evaluate such operator functions is discussed in
\citep{Louisell1973,CahillGlauber1969}.

\section{The position eigenstate}\label{L09:sec:eigenstate}
\origpage{5}
Let us rewrite \eqref{L09:eq:delta-NO} in a more symmetric way:
\begin{equation*}
  \delta(\hat Q-q) = \no{f(\ad)\,\exp\bigl(-\ad\ah\bigr)\,f(\ah)} ,
\end{equation*}
where
\begin{equation}\label{L09:eq:f}
  f(\ad) \equiv \frac{1}{\pi^{1/4}}\exp\Bigl[-\frac{q^2}{2}+\sqrt2\,q\,\ad
  -\frac{(\ad)^2}{2}\Bigr] , \qquad
  f(\ah) \equiv \frac{1}{\pi^{1/4}}\exp\Bigl[-\frac{q^2}{2}+\sqrt2\,q\,\ah
  -\frac{\ah^2}{2}\Bigr] .
\end{equation}
Now, we notice that
\begin{equation*}
  \no{f(\ad)\,e^{-\ad\ah}f(\ah)} = f(\ad)\,\no{e^{-\ad\ah}}\,f(\ah) ,
\end{equation*}
because $f(\ad)$ and $f(\ah)$ are already in their normal positions, at the
far left and at the far right, where
\begin{equation*}
  \no{e^{-\ad\ah}} = |0\rangle\langle0|
\end{equation*}
(Lectures~5--6). Therefore, we can rewrite
\begin{align*}
  \delta(\hat Q-q)
  &= \frac{1}{\pi^{1/4}}\exp\Bigl[-\frac{q^2}{2}+\sqrt2\,q\,\ad
     -\frac{(\ad)^2}{2}\Bigr]|0\rangle\;
     \langle0|\,\frac{1}{\pi^{1/4}}\exp\Bigl[-\frac{q^2}{2}+\sqrt2\,q\,\ah
     -\frac{\ah^2}{2}\Bigr]\\
  &\equiv |g\rangle\langle g| ,
\end{align*}
\origpage{6}
where we have defined
\begin{equation}\label{L09:eq:g}
  |g\rangle = \frac{1}{\pi^{1/4}}\exp\Bigl[-\frac{q^2}{2}+\sqrt2\,q\,\ad
  -\frac{(\ad)^2}{2}\Bigr]|0\rangle = f(\ad)\,|0\rangle .
\end{equation}
(The bra $\langle0|f(\ah)$ is indeed $\langle g|$, because $q$ is real and
therefore $[f(\ad)]^\dagger=f(\ah)$.) Thus:
\begin{equation}\label{L09:eq:delta-g}
  \delta(\hat Q-q) = |g\rangle\langle g| .
\end{equation}
Comparing \eqref{L09:eq:delta-g} with \eqref{L09:eq:delta-proj} we infer
that
\begin{equation}\label{L09:eq:q-state}
  |g\rangle = |q\rangle = f(\ad)\,|0\rangle
  = \frac{1}{\pi^{1/4}}\exp\Bigl[-\frac{q^2}{2}+\sqrt2\,q\,\ad
  -\frac{(\ad)^2}{2}\Bigr]|0\rangle .
\end{equation}
Strictly speaking, $|g\rangle\langle g|=|q\rangle\langle q|$ fixes
$|g\rangle$ only up to a phase factor $e^{i\phi(q)}$. With the convention of
Lecture~1, in which the wave functions $\langle q|n\rangle=\psi_n(q)$ are real
and $\psi_0(q)>0$, the phase is $1$, because $\langle0|g\rangle=\pi^{-1/4}
e^{-q^2/2}>0$. The verification below confirms this. \Cref{L09:eq:q-state}
coincides with the result of Lecture~1, here in units $q_0=1$; see also
\citep{BarnettRadmore1997}.

\section{Verification with coherent states}\label{L09:sec:check}
\subsection{What we need about coherent states}
We shall use the coherent states
\begin{equation}\label{L09:eq:coherent}
  |\alpha\rangle \equiv \hat D(\alpha)|0\rangle
  = e^{-|\alpha|^2/2}\,e^{\alpha\ad}|0\rangle
  = e^{-|\alpha|^2/2}\sum_{n=0}^{\infty}\frac{\alpha^n}{\sqrt{n!}}\,|n\rangle ,
  \qquad \alpha\in\C ,
\end{equation}
where the second equality was proved in the exercise on the ordered forms
of the displacement operator of Lecture~3. They are eigenstates of $\ah$,
$\ah|\alpha\rangle=\alpha|\alpha\rangle$, so that $\langle\alpha|\ad=\alpha^*
\langle\alpha|$, and
\begin{equation}\label{L09:eq:alpha-n}
  \langle\alpha|n\rangle = e^{-|\alpha|^2/2}\,\frac{(\alpha^*)^n}{\sqrt{n!}} ,
  \qquad \langle\alpha|0\rangle = e^{-|\alpha|^2/2} .
\end{equation}
Although they are not orthogonal, they satisfy the completeness relation
\begin{equation}\label{L09:eq:coherent-complete}
  \frac1\pi\int_{\C}\dd^2\alpha\;|\alpha\rangle\langle\alpha| = \Id ,
  \qquad \dd^2\alpha = \dd(\operatorname{Re}\alpha)\,\dd(\operatorname{Im}
  \alpha)
\end{equation}
(\cref{L09:ex:complete}) \citep{Glauber1963,KlauderSudarshan1968}. Hence
every state is determined by its overlaps with the coherent states:
$|\psi\rangle=\pi^{-1}\int\dd^2\alpha\,|\alpha\rangle\langle\alpha|\psi
\rangle$.

\subsection{The calculation}
Let us verify \eqref{L09:eq:q-state} using the completeness of coherent
states:
\begin{equation*}
  |g\rangle = \frac1\pi\int\dd^2\alpha\;|\alpha\rangle\langle\alpha|g\rangle
  = \frac1\pi\int\dd^2\alpha\;|\alpha\rangle\,
    \underbrace{\langle\alpha|f(\ad)|0\rangle}_{=\,f(\alpha^*)\langle\alpha|
    0\rangle\,=\,f(\alpha^*)\,e^{-|\alpha|^2/2}} .
\end{equation*}
\origpage{7}
On the other hand,
\begin{equation*}
  |q\rangle = \frac1\pi\int\dd^2\alpha\;|\alpha\rangle\langle\alpha|q\rangle ,
\end{equation*}
where
\begin{equation*}
  \langle\alpha|q\rangle = \sum_{n=0}^{\infty}\langle\alpha|n\rangle
  \langle n|q\rangle ,
\end{equation*}
with $\langle\alpha|n\rangle$ given by \eqref{L09:eq:alpha-n} and, from
Lecture~1 (with $q_0=1$),
\begin{equation*}
  \langle n|q\rangle = \frac{1}{\pi^{1/4}}\,\frac{1}{\sqrt{2^n\,n!}}\,
  e^{-q^2/2}\,H_n(q) .
\end{equation*}
Then
\begin{align*}
  |q\rangle
  &= \frac1\pi\int\dd^2\alpha\;|\alpha\rangle\sum_{n=0}^{\infty}
     e^{-|\alpha|^2/2}\,\frac{(\alpha^*)^n}{\sqrt{n!}}\,
     \frac{1}{\pi^{1/4}}\,\frac{1}{\sqrt{2^n\,n!}}\,e^{-q^2/2}\,H_n(q)\\
  &= \frac1\pi\int\dd^2\alpha\;|\alpha\rangle\,\Biggl\{
     e^{(-|\alpha|^2-q^2)/2}\,\frac{1}{\pi^{1/4}}\,
     \underbrace{\sum_{n=0}^{\infty}\Bigl(\frac{\alpha^*}{\sqrt2}\Bigr)^n
     \frac{H_n(q)}{n!}}_{=\,\exp\bigl[-\frac{(\alpha^*)^2}{2}
     +\frac{2\alpha^*}{\sqrt2}\,q\bigr]}\Biggr\} ,
\end{align*}
where we have used the generating function of the Hermite polynomials
(Lecture~1 and \citep{DLMF}),
\begin{equation*}
  \sum_{n=0}^{\infty}\frac{H_n(q)}{n!}\,t^n = \exp\bigl(2qt-t^2\bigr) ,
  \qquad t = \frac{\alpha^*}{\sqrt2} .
\end{equation*}
\origpage{8}
Therefore
\begin{align*}
  |q\rangle &= \frac1\pi\int\dd^2\alpha\;|\alpha\rangle\,
  \underbrace{\Bigl\{\frac{1}{\pi^{1/4}}\exp\Bigl[-\frac{q^2}{2}
  +\sqrt2\,\alpha^*q-\frac12(\alpha^*)^2\Bigr]\Bigr\}}_{=\,f(\alpha^*)}\,
  e^{-|\alpha|^2/2}\\
  &= \frac1\pi\int\dd^2\alpha\;|\alpha\rangle\,f(\alpha^*)\,e^{-|\alpha|^2/2} .
\end{align*}
So, we have found that
\begin{equation}\label{L09:eq:overlaps}
  \langle\alpha|g\rangle = \langle\alpha|q\rangle \qquad
  \forall\,\alpha\in\C ,
\end{equation}
and therefore, by the completeness relation \eqref{L09:eq:coherent-complete},
$|g\rangle=|q\rangle$, including the phase.

\begin{figure}[t]
\centering
\begin{tikzpicture}
\begin{axis}[
    width=0.82\linewidth, height=5.0cm,
    xmin=-2.2, xmax=2.2, ymin=0, ymax=1.75,
    xtick={-2,-1,0,1,2}, ytick={0,0.5,1,1.5},
    xlabel={$x$}, ylabel={$\langle x|\zeta\rangle$},
    axis lines=left, tick style={gray},
    every axis label/.style={font=\small},
    ticklabel style={font=\footnotesize},
    ymajorgrids, grid style={gray!25},
    legend style={font=\footnotesize, draw=none, fill=none,
                  at={(0.99,0.97)}, anchor=north east},
    legend cell align=left]
  \addplot[thick, MidnightBlue!30, domain=-2.2:2.2, samples=200]
     {(exp(0)/pi)^0.25*exp(-exp(0)*x^2/2)};
  \addlegendentry{$r=0$ (vacuum)}
  \addplot[thick, MidnightBlue!55, domain=-2.2:2.2, samples=200]
     {(exp(1)/pi)^0.25*exp(-exp(1)*x^2/2)};
  \addlegendentry{$r=0.5$}
  \addplot[thick, MidnightBlue!80, domain=-2.2:2.2, samples=200]
     {(exp(2)/pi)^0.25*exp(-exp(2)*x^2/2)};
  \addlegendentry{$r=1$}
  \addplot[thick, MidnightBlue, domain=-2.2:2.2, samples=300]
     {(exp(3)/pi)^0.25*exp(-exp(3)*x^2/2)};
  \addlegendentry{$r=1.5$}
\end{axis}
\end{tikzpicture}
\caption{Position wave functions of the squeezed vacuum $|\zeta\rangle$ of
Lecture~4, with $\varphi=0$, for increasing squeezing $r$. As
$r\to\infty$ the Gaussian becomes infinitely narrow: up to normalization
the state tends to the position eigenstate $|q=0\rangle$ of
\cref{L09:eq:q-state}, whose wave function is $\delta(x)$.}
\label{L09:fig:squeeze}
\end{figure}
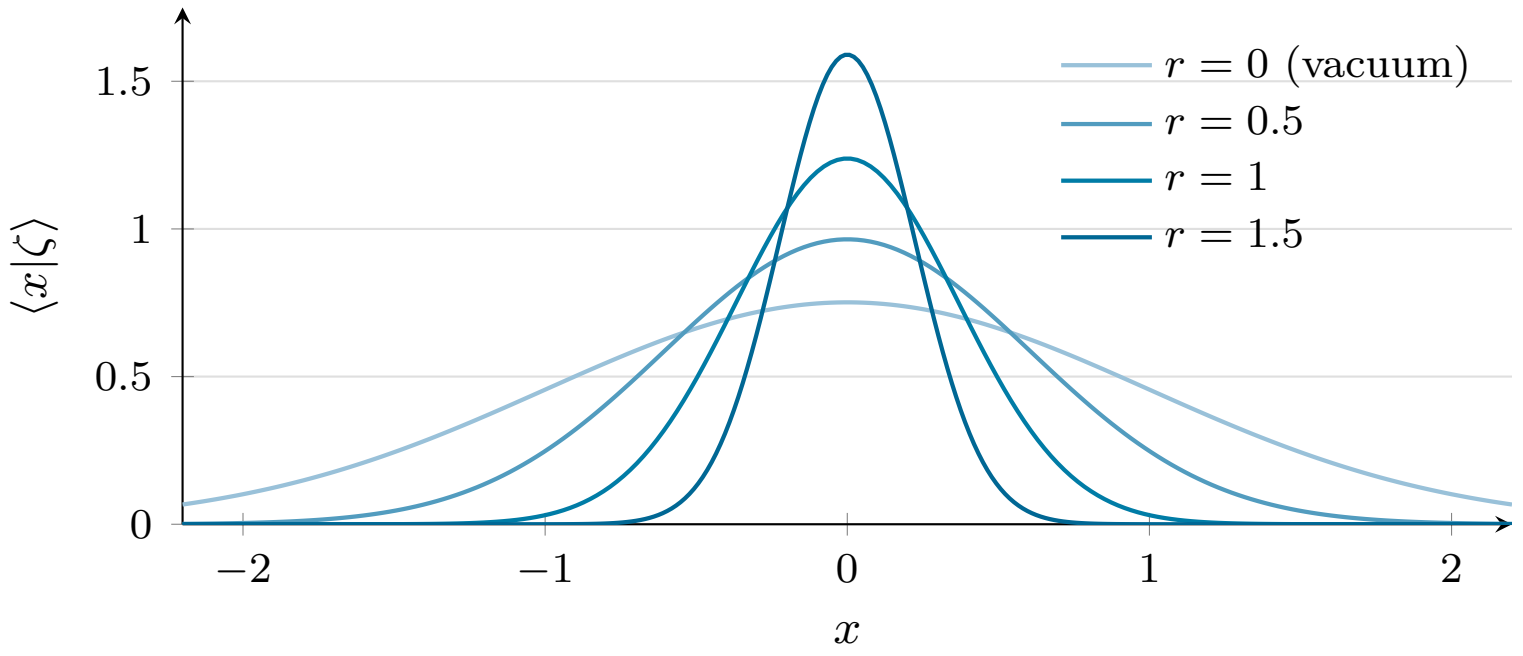

\begin{remark}
In Lecture~1 we noticed that the factor $\exp[-\frac12(\ad)^2]$ makes
$|q\rangle$ an infinitely squeezed state. We can now make this precise with
the squeezed vacuum of Lecture~4. For $\varphi=0$,
$|\zeta\rangle=\sqrt{\operatorname{sech}r}\,\exp[-\frac12\tanh r\,(\ad)^2]
|0\rangle$, and as $r\to\infty$, $\tanh r\to1$:
\begin{align*}
  \pi^{-1/4}\sqrt{\cosh r}\;|\zeta\rangle
  &= \pi^{-1/4}\exp\Bigl[-\frac12\tanh r\,(\ad)^2\Bigr]|0\rangle\\
  &\xrightarrow[r\to\infty]{}\;
  \pi^{-1/4}\exp\Bigl[-\frac12(\ad)^2\Bigr]|0\rangle = |q=0\rangle ,
\end{align*}
coefficient by coefficient in the number basis (\cref{L09:ex:squeeze}). In
the position representation the squeezed vacuum is the Gaussian
$\langle x|\zeta\rangle=(e^{2r}/\pi)^{1/4}\exp(-e^{2r}x^2/2)$, which becomes
narrower and narrower and tends to $\delta(x)$ (\cref{L09:fig:squeeze}).
Similarly, $|q\rangle$ is the displaced state $\hat D(q/\sqrt2)|q=0\rangle$.
\end{remark}

\section{Exercises}\label{L09:sec:exercises}
\ifsolutions
Solutions are given in \cref{L09:sec:solutions}.
\fi

\begin{exercise}[Completeness of coherent states]\label{L09:ex:complete}
Using \eqref{L09:eq:coherent} and polar coordinates $\alpha=\rho\,e^{i\phi}$,
prove the completeness relation \eqref{L09:eq:coherent-complete}.
\end{exercise}

\begin{exercise}[The wave function of a coherent state]\label{L09:ex:wave}
From the result $\langle\alpha|q\rangle=f(\alpha^*)\,e^{-|\alpha|^2/2}$ of
\cref{L09:sec:check}, find $\langle q|\alpha\rangle$ and show that
\begin{equation*}
  |\langle q|\alpha\rangle|^2 = \frac{1}{\sqrt\pi}\,
  \exp\Bigl[-\bigl(q-\sqrt2\operatorname{Re}\alpha\bigr)^2\Bigr] .
\end{equation*}
Interpret the result.
\end{exercise}

\begin{exercise}[Momentum eigenstates]\label{L09:ex:momentum}
Let $\hat P=(\ah-\ad)/(i\sqrt2)$, the dimensionless momentum, with
$\hat P|p\rangle=p|p\rangle$. Repeating the steps of
\cref{L09:sec:normal,L09:sec:eigenstate}, show that
\begin{equation*}
  \delta(\hat P-p) = \frac{1}{\sqrt\pi}\,\no{e^{-(p-\hat P)^2}} , \qquad
  |p\rangle = \frac{1}{\pi^{1/4}}\exp\Bigl[-\frac{p^2}{2}+i\sqrt2\,p\,\ad
  +\frac{(\ad)^2}{2}\Bigr]|0\rangle ,
\end{equation*}
and that $\langle n|p\rangle=i^n\psi_n(p)$.
\end{exercise}

\begin{exercise}[Infinite squeezing]\label{L09:ex:squeeze}
Show that the number-state coefficients of $\pi^{-1/4}\sqrt{\cosh r}\,
|\zeta\rangle$, with $\varphi=0$, tend to those of $|q=0\rangle$ as
$r\to\infty$.
\end{exercise}

\ifsolutions
\section{Solutions to the exercises}\label{L09:sec:solutions}

\paragraph{Exercise~\ref*{L09:ex:complete}.}
From \eqref{L09:eq:coherent},
\begin{equation*}
  \frac1\pi\int\dd^2\alpha\;|\alpha\rangle\langle\alpha|
  = \sum_{n,m=0}^{\infty}\frac{|n\rangle\langle m|}{\sqrt{n!\,m!}}\;
    \frac1\pi\int\dd^2\alpha\;e^{-|\alpha|^2}\alpha^n(\alpha^*)^m .
\end{equation*}
With $\alpha=\rho e^{i\phi}$ and $\dd^2\alpha=\rho\,\dd\rho\,\dd\phi$, the
angular integral $\int_0^{2\pi}e^{i(n-m)\phi}\dd\phi=2\pi\delta_{nm}$ leaves
\begin{equation*}
  \frac1\pi\,2\pi\int_0^\infty e^{-\rho^2}\rho^{2n+1}\,\dd\rho
  = \int_0^\infty e^{-u}u^n\,\dd u = n! \qquad (u=\rho^2) ,
\end{equation*}
so that the double sum reduces to $\sum_n|n\rangle\langle n|=\Id$.

\paragraph{Exercise~\ref*{L09:ex:wave}.}
Since $q$ is real, $\langle q|\alpha\rangle=\langle\alpha|q\rangle^*=
f(\alpha)\,e^{-|\alpha|^2/2}$, that is,
\begin{equation*}
  \langle q|\alpha\rangle = \frac{1}{\pi^{1/4}}\exp\Bigl[-\frac{q^2}{2}
  +\sqrt2\,\alpha q-\frac{\alpha^2}{2}-\frac{|\alpha|^2}{2}\Bigr] .
\end{equation*}
The real part of the exponent is $-\frac{q^2}{2}+\sqrt2\,q\operatorname{Re}
\alpha-\frac12[(\operatorname{Re}\alpha)^2-(\operatorname{Im}\alpha)^2]-
\frac12|\alpha|^2=-\frac12(q-\sqrt2\operatorname{Re}\alpha)^2$, which gives
the result. The probability density is the vacuum Gaussian
$|\psi_0(q)|^2=\pi^{-1/2}e^{-q^2}$ displaced to $\langle\hat Q\rangle=
\sqrt2\operatorname{Re}\alpha$: a coherent state is a displaced vacuum, with
the same width.

\paragraph{Exercise~\ref*{L09:ex:momentum}.}
Now $e^{i\lambda\hat P}=\exp[\frac{\lambda}{\sqrt2}(\ah-\ad)]$. With
$\hat A=\frac{\lambda}{\sqrt2}\ah$ and $\hat B=-\frac{\lambda}{\sqrt2}\ad$,
$[\hat A,\hat B]=-\frac{\lambda^2}{2}$, and the CBH formula gives again
$e^{i\lambda\hat P}=e^{-\lambda^2/4}\no{e^{i\lambda\hat P}}$. The Gaussian
integral is the same as before, so that $\delta(\hat P-p)=\pi^{-1/2}
\no{e^{-(p-\hat P)^2}}$. Since $\no{\hat P^2}=-\frac12(\ah^2+(\ad)^2-
2\ad\ah)$,
\begin{equation*}
  -\no{(p-\hat P)^2} = \Bigl[-\frac{p^2}{2}+i\sqrt2\,p\,\ad
  +\frac{(\ad)^2}{2}\Bigr] - \ad\ah + \Bigl[-\frac{p^2}{2}-i\sqrt2\,p\,\ah
  +\frac{\ah^2}{2}\Bigr] ,
\end{equation*}
and the same steps as in \cref{L09:sec:eigenstate} give $|p\rangle$; the bra
factor is indeed the adjoint of the ket factor. Finally, with
$t=i\sqrt2\,s$, $\exp(i\sqrt2\,p\,t+t^2/2)=\exp[2(-p)s-s^2]=\sum_nH_n(-p)
s^n/n!$, so that the coefficient of $(\ad)^n|0\rangle$ is
$H_n(-p)(-i)^n/(2^{n/2}n!)$, and
\begin{equation*}
  \langle n|p\rangle = \frac{\sqrt{n!}}{\pi^{1/4}}\,e^{-p^2/2}\,
  \frac{(-i)^nH_n(-p)}{2^{n/2}\,n!} = i^n\,\psi_n(p) ,
\end{equation*}
because $H_n(-p)=(-1)^nH_n(p)$. This is the standard phase convention, in
which $\langle q|p\rangle=e^{ipq}/\sqrt{2\pi}$.

\paragraph{Exercise~\ref*{L09:ex:squeeze}.}
Expanding the exponentials,
\begin{equation*}
  \pi^{-1/4}\sqrt{\cosh r}\,|\zeta\rangle = \pi^{-1/4}\sum_{k=0}^{\infty}
  \frac{\sqrt{(2k)!}}{k!}\Bigl(-\frac{\tanh r}{2}\Bigr)^k|2k\rangle ,
\end{equation*}
whose coefficients tend, for each $k$, to $\pi^{-1/4}\sqrt{(2k)!}\,
(-\frac12)^k/k!$ as $\tanh r\to1$. These are the coefficients of
$\pi^{-1/4}\exp[-\frac12(\ad)^2]|0\rangle=|q=0\rangle$, i.e.\ $\langle2k|0
\rangle_Q=\psi_{2k}(0)=\pi^{-1/4}H_{2k}(0)/\sqrt{2^{2k}(2k)!}$, since
$H_{2k}(0)=(-1)^k(2k)!/k!$. The limit is not uniform in $k$: the norm of the
left-hand side, $\pi^{-1/2}\cosh r$, diverges, as it must for a state that
tends to a non-normalizable one.
\fi

%
%
%
\lecture{10}{Disentanglement Formulas III: IWOP}
\renewcommand{\origprefix}{IW}    

\begin{lecturesummary}
In Lecture~4 we disentangled exponentials of operators by solving
differential equations, and in Lectures~7--8 by means of faithful matrix
representations. Here we learn a third method: the technique of
\emph{integration within an ordered product} (IWOP) of operators,
introduced by Fan Hong-yi. An operator is written as an integral of
ket--bra products, the integrand is brought into normal order, and the
integral is then performed as if the creation and annihilation operators
were ordinary numbers. We apply the method to the scaling operator
$\int\dd x\,\mu^{-1/2}|x/\mu\rangle\langle x|$, find its normally ordered
and disentangled forms, and recognize in it the squeeze operator of
Lecture~4. As a by-product we learn how the squeeze operator acts on
position and momentum eigenstates: it squeezes the former and stretches
the latter.
\end{lecturesummary}

\lecturetoc

\section{Integration within an ordered product}\label{L10:sec:idea}
\origpage{1}
IWOP stands for \emph{Integration Within an Ordered Product}.
We have already met the idea in Lecture~9: to find the normally ordered
form of $\delta(\hat Q-q)$, we first wrote the integrand $e^{i\lambda(\hat
Q-q)}$ in normal order and then moved the integral over $\lambda$ inside
the normal-ordering symbol, where $\ah$ and $\ad$ can be treated as
commuting numbers. The IWOP technique turns this trick into a systematic
method \citep{FanZaidiKlauder1987,Fan2003,FanLuFan2006}. It rests on a few
properties of the normal-ordering symbol $\no{\cdots}$, which moves all
creation operators to the left of all annihilation operators:
\begin{enumerate}[label=(\roman*)]
\item Inside $\no{\cdots}$ the bosonic operators commute: $\no{\ah\ad}=
  \no{\ad\ah}=\ad\ah$. Within the symbol we can therefore do algebra with
  $\ah$ and $\ad$ as with c-numbers, although the result is still an
  operator.
\item The symbol is linear. Hence c-number factors can be taken out of it,
  and integrals and derivatives with respect to c-number parameters can be
  taken inside or outside it, provided that the integrals converge.
\item An operator that is already normally ordered is not changed:
  $\no{\hat A}=\hat A$. In particular, $f(\ad)\,\no{\hat G}\,h(\ah)=
  \no{f(\ad)\,\hat G\,h(\ah)}$ for any $f$ and $h$, because $f(\ad)$ is
  already on the far left and $h(\ah)$ on the far right.
\item The projector onto the vacuum is $|0\rangle\langle0|=\no{e^{-\ad\ah}}$
  (Lectures~5--6).
\end{enumerate}
One rule must never be forgotten: inside the symbol the commutation
relation $[\ah,\ad]=1$ \emph{cannot} be used. For example, $\ah\ad=\ad\ah+1$
is a true operator identity, but $\no{\ah\ad}=\ad\ah$ while $\no{\ad\ah+1}=
\ad\ah+1$. The symbol acts on an expression written in a definite form as
a function of $\ah$ and $\ad$, not on the operator it represents.

The strategy is then the following. (1)~Write the operator of interest as
an integral of ket--bra products $|\cdots\rangle\langle\cdots|$ over a
continuous parameter. (2)~Express kets and bras as functions of $\ad$ and
$\ah$ acting on $|0\rangle$ and $\langle0|$. (3)~Replace $|0\rangle\langle0|$
by $\no{e^{-\ad\ah}}$, so that the whole integrand becomes normally
ordered. (4)~Perform the integral as an ordinary integral. (5)~Remove the
normal-ordering symbol from the result. The foundations of the method,
which can always be checked by expanding in powers of $\ad$ and $\ah$, are
discussed in \citep{Wunsche1999}.

\section{A scaling operator}\label{L10:sec:scaling}
Consider the integral
\begin{equation}\label{L10:eq:U}
  \hat U = \int_{\R}\frac{\dd x}{\sqrt\mu}\;\Bigl|\frac{x}{\mu}\Bigr\rangle
  \langle x| , \qquad (\mu>0) ,
\end{equation}
where
\begin{equation}\label{L10:eq:x}
  |x\rangle = \frac{1}{\pi^{1/4}}\exp\Bigl[-\frac{x^2}{2}+\sqrt2\,x\,\ad
  -\frac{\ad\ad}{2}\Bigr]|0\rangle
\end{equation}
is the eigenstate of the dimensionless position operator $\hat X=(\ah+\ad)
/\sqrt2$ found in Lectures~1 and~9.
What does $\hat U$ do? Acting on a position eigenstate $|x'\rangle$ and
using $\langle x|x'\rangle=\delta(x-x')$, we find
\begin{equation*}
  \hat U|x'\rangle = \int_{\R}\frac{\dd x}{\sqrt\mu}\,\Bigl|\frac{x}{\mu}
  \Bigr\rangle\delta(x-x') = \frac{1}{\sqrt\mu}\,\Bigl|\frac{x'}{\mu}
  \Bigr\rangle .
\end{equation*}
So $\hat U$ maps every position eigenstate into another position
eigenstate, with the eigenvalue rescaled by $1/\mu$; the factor
$\mu^{-1/2}$ makes $\hat U$ unitary (\cref{L10:ex:group}). It is the
quantum counterpart of the classical scaling $x\to x/\mu$, $p\to\mu p$,
which preserves the area of phase space. Dirac stressed that unitary
transformations in quantum mechanics are the analogue of canonical
(contact) transformations in classical mechanics \citep{Dirac1958}; the
IWOP technique allows us to compute such operators explicitly
\citep{Fan2003}. Definition \eqref{L10:eq:U} is simple, but it does not
tell us how to write $\hat U$ in terms of $\ah$ and $\ad$. This is what we
want to find.

Substituting \eqref{L10:eq:x} into \eqref{L10:eq:U}, and using
$\langle x|=\pi^{-1/4}\langle0|\exp[-x^2/2+\sqrt2\,x\,\ah-\ah^2/2]$ (since
$x$ is real), we obtain
\begin{align}
  \hat U &= \frac{1}{\sqrt{\pi\mu}}\int_{\R}\dd x\;
   \exp\Bigl[-\frac{x^2}{2\mu^2}+\frac{\sqrt2}{\mu}\,x\,\ad
   -\frac{\ad\ad}{2}\Bigr]|0\rangle\langle0| \notag\\
  &\qquad\qquad\times\exp\Bigl[-\frac{x^2}{2}+\sqrt2\,x\,\ah
   -\frac{\ah^2}{2}\Bigr] \notag\\
  &= \frac{1}{\sqrt{\pi\mu}}\int_{\R}\dd x\;g(\ad)\,|0\rangle\langle0|\,
   f(\ah) , \label{L10:eq:U-gf}
\end{align}
where
\begin{equation}\label{L10:eq:gf}
  g(\ad) = e^{-\frac{x^2}{2\mu^2}+\frac{\sqrt2}{\mu}x\ad-\frac{(\ad)^2}{2}} ,
  \qquad
  f(\ah) = e^{-\frac{x^2}{2}+\sqrt2\,x\ah-\frac{\ah^2}{2}} .
\end{equation}

\origpage{2}
We know that $|0\rangle\langle0|=\no{e^{-\ad\ah}}$ (Lectures~5--6).
Therefore
\begin{align*}
  \hat U &= \frac{1}{\sqrt{\pi\mu}}\int_{\R}\dd x\;g(\ad)\,
   \no{e^{-\ad\ah}}\,f(\ah)\\
  &= \frac{1}{\sqrt{\pi\mu}}\;\no{\int_{\R}\dd x\;g(\ad)\,e^{-\ad\ah}\,
   f(\ah)} ,
\end{align*}
because $g(\ad)$ is already on the left and $f(\ah)$ on the right (rule
(iii) of \cref{L10:sec:idea}), and the integral over the c-number $x$ can
be moved inside the symbol (rule (ii)). So, $\ah$ and $\ad$ can be
considered commuting c-numbers within the ordered product. Then
\begin{align}
  \hat U &= \frac{1}{\sqrt{\pi\mu}}\;\no{\int_{\R}\dd x\,\exp\Bigl\{
   -\frac{x^2}{2\mu^2}+\frac{\sqrt2}{\mu}\,x\,\ad-\frac{(\ad)^2}{2}-\ad\ah
   -\frac{x^2}{2}+\sqrt2\,x\,\ah-\frac{\ah^2}{2}\Bigr\}} \notag\\
  &= \frac{1}{\sqrt{\pi\mu}}\;\no{\int_{\R}\dd x\,\exp\Bigl\{
   -\frac{x^2}{2}\Bigl(1+\frac{1}{\mu^2}\Bigr)
   +\sqrt2\,x\Bigl(\frac{\ad}{\mu}+\ah\Bigr)
   -\frac12\bigl(\ah+\ad\bigr)^2\Bigr\}} . \label{L10:eq:U-int}
\end{align}
In the last step we used $-\frac12(\ad)^2-\ad\ah-\frac12\ah^2=-\frac12
(\ah+\ad)^2$, which holds \emph{inside} the symbol only. Outside it,
$(\ah+\ad)^2=\ah^2+(\ad)^2+2\ad\ah+1$.

\origpage{3}
Using
\begin{equation}\label{L10:eq:gauss}
  \int_{\R}\exp\bigl\{-Ax^2+Bx\bigr\}\,\dd x = \sqrt{\frac{\pi}{A}}\,
  \exp\Bigl(\frac{B^2}{4A}\Bigr) , \qquad \operatorname{Re}A>0
\end{equation}
(the same formula used in Lecture~9), we can calculate the integral
\eqref{L10:eq:U-int} with
\begin{equation*}
  A = \Bigl(1+\frac{1}{\mu^2}\Bigr)\frac12 , \qquad
  B = \sqrt2\Bigl(\frac{\ad}{\mu}+\ah\Bigr) ,
\end{equation*}
where $B$ is treated as a number, being inside the ordered product, and
$A>0$ guarantees convergence. So that
\begin{align}
  \hat U &= \frac{1}{\sqrt{\pi\mu}}\,\sqrt{\frac{\pi}{\frac12\bigl(1+
   \frac{1}{\mu^2}\bigr)}}\;\no{\exp\Biggl\{\frac{2\bigl(\frac{\ad}{\mu}+\ah
   \bigr)^2}{2\bigl(1+\frac{1}{\mu^2}\bigr)}-\frac12\bigl(\ah+\ad\bigr)^2
   \Biggr\}} \notag\\
  &= \sqrt{\frac{2\mu}{1+\mu^2}}\;\no{\exp\Biggl\{\frac{\bigl(\frac{\ad}{\mu}
   +\ah\bigr)^2}{1+\frac{1}{\mu^2}}-\frac12\bigl(\ah+\ad\bigr)^2\Biggr\}} .
   \label{L10:eq:U-NO1}
\end{align}

Since by hypothesis $\mu>0$, we can introduce the parameter $\lambda\in\R$
defined by
\begin{equation}\label{L10:eq:mu}
  \mu = e^{\lambda} .
\end{equation}
This implies
\begin{equation}\label{L10:eq:sech}
  \frac{2\mu}{1+\mu^2} = \frac{2e^{\lambda}}{1+e^{2\lambda}}
  = \frac{2e^{\lambda}}{e^{\lambda}\bigl(e^{-\lambda}+e^{\lambda}\bigr)}
  = \frac{1}{\cosh\lambda} = \operatorname{sech}\lambda .
\end{equation}
The parameter $\lambda$ is natural because two successive scalings
multiply, $\hat U(\mu_1)\hat U(\mu_2)=\hat U(\mu_1\mu_2)$
(\cref{L10:ex:group}), so that the $\lambda$'s add; moreover $\mu\to1/\mu$
corresponds to $\lambda\to-\lambda$.

\origpage{4}
And, expanding the square inside the symbol,
\begin{align*}
  &\no{\Bigl(\frac{\ad}{\mu}+\ah\Bigr)^2\frac{1}{1+\frac{1}{\mu^2}}
   -\frac12\bigl(\ah+\ad\bigr)^2}\\
  &\quad= \no{\frac{(\ad)^2}{\mu^2}\,\frac{1}{1+\frac{1}{\mu^2}}
   +\frac{\ah^2}{1+\frac{1}{\mu^2}}
   +\frac{2}{\mu\bigl(1+\frac{1}{\mu^2}\bigr)}\,\ad\ah
   -\frac{(\ad)^2}{2}-\frac{\ah^2}{2}-\ad\ah}\\
  &\quad= \no{(\ad)^2\Bigl[\frac{1}{1+\mu^2}-\frac12\Bigr]
   +\ah^2\Bigl[\frac{1}{1+\frac{1}{\mu^2}}-\frac12\Bigr]
   +\ad\ah\Bigl[\frac{2}{\mu+\frac{1}{\mu}}-1\Bigr]} ,
\end{align*}
where
\begin{align*}
  \frac{1}{1+\mu^2}-\frac12 &= \frac{2-1-\mu^2}{2(1+\mu^2)}
   = \frac12\,\frac{1-\mu^2}{1+\mu^2} = \frac12\,\frac{1-e^{2\lambda}}
   {1+e^{2\lambda}} = -\frac{\tanh\lambda}{2} ,\\
  \frac{1}{1+\frac{1}{\mu^2}}-\frac12 &= \frac{\mu^2}{1+\mu^2}-\frac12
   = \frac{2\mu^2-1-\mu^2}{2(1+\mu^2)}
   = -\frac12\,\frac{1-\mu^2}{1+\mu^2} = +\frac{\tanh\lambda}{2} ,\\
  \frac{2}{\mu+\frac{1}{\mu}}-1 &= \frac{2\mu}{1+\mu^2}-1
   = \frac{2e^{\lambda}}{1+e^{2\lambda}}-1
   = \frac{2}{e^{-\lambda}+e^{\lambda}}-1 = \operatorname{sech}\lambda-1 .
\end{align*}

\origpage{5}
Gathering all together:
\begin{align}
  \hat U &= \sqrt{\operatorname{sech}\lambda}\;\no{\exp\Bigl\{
   -\frac{(\ad)^2}{2}\tanh\lambda+(\operatorname{sech}\lambda-1)\,\ad\ah
   +\frac{\ah^2}{2}\tanh\lambda\Bigr\}} \label{L10:eq:U-NO}\\
  &= \sqrt{\operatorname{sech}\lambda}\;\exp\Bigl\{-\frac{(\ad)^2}{2}
   \tanh\lambda\Bigr\}\,\no{\exp\bigl\{(\operatorname{sech}\lambda-1)\,
   \ad\ah\bigr\}}\,\exp\Bigl\{\frac{\ah^2}{2}\tanh\lambda\Bigr\} .
   \label{L10:eq:U-NO2}
\end{align}
In the second line we split the exponential, which is allowed inside the
symbol, and took the outer factors out of it by rule (iii): the factor
with $\ad$ is already on the left and the factor with $\ah$ on the right.
\Cref{L10:eq:U-NO} is the \emph{normally ordered form} of $\hat U$. Its
vacuum expectation value, obtained by setting $\ah\to0$ and $\ad\to0$, is
$\langle0|\hat U|0\rangle=\sqrt{\operatorname{sech}\lambda}$
(\cref{L10:ex:vacuum}).

\section{Removing the normal ordering}\label{L10:sec:remove}
To calculate $\no{\exp\{(\operatorname{sech}\lambda-1)\,\ad\ah\}}$ we notice
that, for any $s\in\C$,
\begin{align}
  e^{s\ad\ah} &= \sum_{n=0}^{\infty}e^{sn}\,|n\rangle\langle n|
   = \sum_{n=0}^{\infty}e^{sn}\,\frac{(\ad)^n}{\sqrt{n!}}\,|0\rangle
     \langle0|\,\frac{\ah^n}{\sqrt{n!}} \notag\\
  &= \sum_{n=0}^{\infty}e^{sn}\,\frac{(\ad)^n}{n!}\,\no{e^{-\ad\ah}}\,
     \ah^n
   = \no{\sum_{n=0}^{\infty}e^{sn}\,\frac{(\ad)^n}{n!}\,e^{-\ad\ah}\,\ah^n}
     \notag\\
  &= \no{\Bigl[\sum_{n=0}^{\infty}\frac{\bigl(e^{s}\ad\ah\bigr)^n}{n!}
     \Bigr]e^{-\ad\ah}}
   = \no{\exp\bigl\{(e^{s}-1)\,\ad\ah\bigr\}} . \label{L10:eq:exp-n}
\end{align}
This is the result found in Lectures~5--6 as a corollary of a general
theorem on normal ordering; with the IWOP rules it takes a few lines.

\origpage{6}
Then, if we impose
\begin{equation*}
  e^{s} = \operatorname{sech}\lambda \quad\Longrightarrow\quad
  s = \ln(\operatorname{sech}\lambda) = -\ln(\cosh\lambda) ,
\end{equation*}
we have $e^{s}-1=\operatorname{sech}\lambda-1$ and therefore
\begin{equation*}
  \no{\exp\bigl\{(\operatorname{sech}\lambda-1)\,\ad\ah\bigr\}}
  = \exp\bigl\{-\ln(\cosh\lambda)\,\ad\ah\bigr\} .
\end{equation*}
Inserting this in \eqref{L10:eq:U-NO2}:
\begin{equation}\label{L10:eq:U-dis}
  \hat U = \sqrt{\operatorname{sech}\lambda}\;
  \exp\Bigl\{-\frac{(\ad)^2}{2}\tanh\lambda\Bigr\}\,
  \exp\bigl\{-\ln(\cosh\lambda)\,\ad\ah\bigr\}\,
  \exp\Bigl\{\frac{\ah^2}{2}\tanh\lambda\Bigr\} .
\end{equation}
This is a \emph{disentangled} form of $\hat U$, which contains no ordering
symbol.
As a check, for $\lambda=0$ we have $\mu=1$ and \eqref{L10:eq:U} becomes
the completeness relation $\int\dd x\,|x\rangle\langle x|=\Id$, while
\eqref{L10:eq:U-dis} gives $\hat U=\Id$, because $\tanh0=0$ and
$\cosh0=1$. In fact, for $\mu=1$ the integrand of \eqref{L10:eq:U-int} is
$\pi^{-1/2}\no{e^{-(x-\hat X)^2}}=|x\rangle\langle x|$, as found in
Lecture~9, and \eqref{L10:eq:U-NO1} reduces to $\Id=\no{1}$.

\section{The squeeze operator}\label{L10:sec:squeeze}
Now we remember that for a squeezed state $|\zeta\rangle$, with
$\zeta=r\,e^{i\varphi}$, we found in Lecture~4
\begin{align}
  |\zeta\rangle = \hat S(\zeta)|0\rangle
  &= \exp\Bigl[-e^{i\varphi}\tanh r\,\frac{(\ad)^2}{2}\Bigr]\,
     \exp\Bigl[-\frac12\ln(\cosh r)\,\bigl(\ad\ah+\ah\ad\bigr)\Bigr]
     \notag\\
  &\qquad\times\exp\Bigl[e^{-i\varphi}\tanh r\,\frac{\ah^2}{2}\Bigr]\,
     |0\rangle , \label{L10:eq:S-dis}
\end{align}
where $\hat S(\zeta)=\exp[-\frac{\zeta}{2}(\ad)^2+\frac{\zeta^*}{2}\ah^2]$.
In Lecture~4 we applied this formula to the vacuum, but the disentangled
form in \eqref{L10:eq:S-dis} is an \emph{operator identity}: it follows from
the $\mathfrak{su}(1,1)$ disentanglement theorem, which holds for the
operators themselves (Lectures~4 and~7--8). We can therefore drop
$|0\rangle$ on both sides. Since
\begin{equation*}
  \ad\ah+\ah\ad = \ad\ah+\ah\ad-\ad\ah+\ad\ah = 1+2\ad\ah ,
\end{equation*}
we have
\begin{equation*}
  -\frac12\ln(\cosh r)\,\bigl(\ad\ah+\ah\ad\bigr)
  = -\frac12\ln(\cosh r)-\ln(\cosh r)\,\ad\ah ,
\end{equation*}
with
\begin{equation*}
  \exp\Bigl\{-\frac12\ln\cosh r\Bigr\}
  = \exp\bigl\{\ln\sqrt{\operatorname{sech}r}\bigr\}
  = \sqrt{\operatorname{sech}r} ,
\end{equation*}
\origpage{7}
so that
\begin{align}
  \hat S(\zeta) &= \sqrt{\operatorname{sech}r}\;
   \exp\Bigl[-\tanh r\,\frac{\bigl(\ad e^{i\varphi/2}\bigr)^2}{2}\Bigr]\,
   \exp\bigl[-\ln(\cosh r)\,\ad\ah\bigr] \notag\\
  &\qquad\times\exp\Bigl[\tanh r\,\frac{\bigl(\ah e^{-i\varphi/2}\bigr)^2}
   {2}\Bigr] . \label{L10:eq:S-dis2}
\end{align}
If we compare \eqref{L10:eq:U-dis} with \eqref{L10:eq:S-dis2} we see that
if we define
\begin{equation}\label{L10:eq:b}
  \hat b = \ah\,e^{-i\varphi/2} , \qquad \lambda = r>0 ,
\end{equation}
then $\hat S(\zeta)$ has exactly the form \eqref{L10:eq:U-dis}, with
$\ah$ replaced by $\hat b$.
The operator $\hat b$ is again an annihilation operator: $[\hat b,\hat
b^\dagger]=1$, $\hat b^\dagger\hat b=\ad\ah$, and $\hat b$ annihilates the
same vacuum, $\hat b|0\rangle=0$. Everything we did in
\cref{L10:sec:scaling,L10:sec:remove} used only these properties, so it
can be repeated word for word with $\hat b$ in place of $\ah$. Then we can
rewrite
\begin{equation}\label{L10:eq:S=U}
  \hat S(\zeta) = \hat U = \int_{\R}\frac{\dd x}{\sqrt\mu}\;
  \Bigl|\frac{x}{\mu}\Bigr\rangle\langle x| , \qquad \mu = e^{r} ,
\end{equation}
and, in particular, $|\zeta\rangle=\hat U|0\rangle$, where now
\begin{equation}\label{L10:eq:x-phi}
  |x\rangle = \frac{1}{\pi^{1/4}}\exp\Bigl[-\frac{x^2}{2}+\sqrt2\,x\,
  e^{i\varphi/2}\ad-e^{i\varphi}\,\frac{(\ad)^2}{2}\Bigr]|0\rangle .
\end{equation}
Notice that \eqref{L10:eq:x-phi} is \eqref{L10:eq:x} with $\ad$ replaced by
$\hat b^\dagger$: it is the eigenstate, with eigenvalue $x$, of the
\emph{rotated quadrature}
\begin{equation}\label{L10:eq:Xphi}
  \hat X_\varphi = \frac{\hat b+\hat b^\dagger}{\sqrt2}
  = \frac{\ah\,e^{-i\varphi/2}+\ad\,e^{i\varphi/2}}{\sqrt2} ,
\end{equation}
and not of the position operator $\hat X$, unless $\varphi=0$. For real
squeezing parameter, $\zeta=r$, it is the position eigenstate of
Lectures~1 and~9.

\Cref{L10:eq:S=U} is the central result of the lecture. Two operator
identities, the disentangled forms \eqref{L10:eq:U-dis} and
\eqref{L10:eq:S-dis2}, show that the squeeze operator is nothing but the
scaling operator of \cref{L10:sec:scaling}, written in the eigenbasis of
the quadrature $\hat X_\varphi$. This is the approach of
\citep{FanZaidiKlauder1987}, where it is used to obtain the normally
ordered form of single- and two-mode squeeze operators; in its light the
squeezing property is manifest from the outset. Conversely, if one shows
independently that $\hat S(\zeta)$ acts on the eigenstates of $\hat
X_\varphi$ as a scaling (for instance from $\hat S^\dagger\hat X\hat S=
e^{-r}\hat X$, which follows from the operator expansion theorem of
Lecture~3; see \cref{L10:ex:heisenberg}), then
\eqref{L10:eq:U}--\eqref{L10:eq:U-dis} give the disentangled form of
$\hat S(\zeta)$ with neither differential equations (Lecture~4) nor matrix
representations (Lectures~7--8). A different short route to the same
normally ordered form is given in \citep{Diosi2018}.

\section{Squeezing position eigenstates}\label{L10:sec:position}
\origpage{8}
From now on we take $\varphi=0$, so that $\hat b=\ah$, $\hat X_0=\hat X$
and $|x\rangle$ is a position eigenstate.
(For $\varphi\neq0$ all the following formulas remain true with $\hat X$
replaced by $\hat X_\varphi$, and the momentum $\hat P$ of
\cref{L10:sec:momentum} by $\hat X_{\varphi+\pi}=(\hat b-\hat b^\dagger)/
(i\sqrt2)$.)
We want to find how $\hat S(\zeta)$ acts on $|x\rangle$. In the integral
\begin{equation*}
  \hat U = \int_{\R}\frac{\dd x}{\sqrt\mu}\;\Bigl|\frac{x}{\mu}\Bigr\rangle
  \langle x|
\end{equation*}
we define $x/\mu=y$, so that $x=\mu y$ and $\dd x=\mu\,\dd y$. Then
\begin{equation*}
  \hat U = \sqrt\mu\int_{\R}\dd y\;|y\rangle\langle\mu y| ,
\end{equation*}
and
\begin{equation}\label{L10:eq:zeta1}
  |\zeta\rangle = \hat U|0\rangle
  = \sqrt\mu\int_{\R}\dd y\;|y\rangle\langle\mu y|0\rangle .
\end{equation}
On the other hand, inserting the completeness relation,
\begin{align}
  |\zeta\rangle = \hat S(\zeta)|0\rangle
  &= \hat S(\zeta)\int_{\R}\dd x\;|x\rangle\langle x|0\rangle
   = \int_{\R}\dd x\;\hat S(\zeta)|x\rangle\langle x|0\rangle \notag\\
  &= \mu\int_{\R}\dd y\;\hat S(\zeta)|\mu y\rangle\langle\mu y|0\rangle ,
   \label{L10:eq:zeta2}
\end{align}
where we defined again $x=\mu y$, $\dd x=\mu\,\dd y$.

\origpage{9}
Equating the integrands of \eqref{L10:eq:zeta1} and \eqref{L10:eq:zeta2}
we get
\begin{equation*}
  \sqrt\mu\,|y\rangle = \mu\,\hat S(\zeta)|\mu y\rangle
  \quad\Longleftrightarrow\quad
  \hat S(\zeta)|\mu y\rangle = \frac{1}{\sqrt\mu}\,|y\rangle ,
\end{equation*}
that is, with $\mu y=x$,
\begin{equation}\label{L10:eq:Sx}
  \hat S(\zeta)\,|x\rangle = \frac{1}{\sqrt\mu}\,\Bigl|\frac{x}{\mu}
  \Bigr\rangle .
\end{equation}
\begin{remark}
The equality of two integrals does not, by itself, imply the equality of
the integrands: \eqref{L10:eq:zeta1} and \eqref{L10:eq:zeta2} are a single
vector equation. Result \eqref{L10:eq:Sx} is nevertheless correct, and the
cleanest way to see it is to use the \emph{operator} identity
\eqref{L10:eq:S=U} directly, as we did for $\hat U$ at the beginning of
\cref{L10:sec:scaling}:
\begin{equation*}
  \hat S(\zeta)|x'\rangle = \hat U|x'\rangle
  = \int_{\R}\frac{\dd x}{\sqrt\mu}\,\Bigl|\frac{x}{\mu}\Bigr\rangle
    \langle x|x'\rangle
  = \frac{1}{\sqrt\mu}\,\Bigl|\frac{x'}{\mu}\Bigr\rangle .
\end{equation*}
The argument through the vacuum is still instructive: it shows that the
state $\hat S(\zeta)|0\rangle$ is the same superposition of the vectors
$\mu^{-1/2}|x/\mu\rangle$ as $|0\rangle$ is of the vectors $|x\rangle$.
\end{remark}

As a check, $\hat S(\zeta)$ is unitary, so that
\begin{equation*}
  \langle y|\underbrace{\hat S^\dagger(\zeta)\hat S(\zeta)}_{=\,\Id}
  |x\rangle = \langle y|x\rangle = \delta(y-x) .
\end{equation*}
On the other hand, from \eqref{L10:eq:Sx},
\begin{equation*}
  \langle y|\hat S^\dagger(\zeta)\hat S(\zeta)|x\rangle
  = \frac{1}{\mu}\,\Bigl\langle\frac{y}{\mu}\Bigl|\frac{x}{\mu}\Bigr\rangle
  = \frac{1}{\mu}\,\delta\Bigl(\frac{y-x}{\mu}\Bigr) = \delta(y-x) ,
\end{equation*}
because $\delta(t/\mu)=\mu\,\delta(t)$ for $\mu>0$. The two results agree:
the factor $\mu^{-1/2}$ in \eqref{L10:eq:Sx} is exactly what is needed to
map a $\delta$-normalized basis into a $\delta$-normalized basis.

In terms of wave functions, since $\hat S^\dagger(\zeta)=\hat S(-\zeta)$
corresponds to $\mu\to1/\mu$ (\cref{L10:ex:group}), we have
$\langle x|\hat S(\zeta)=[\hat S^\dagger(\zeta)|x\rangle]^\dagger=
\sqrt\mu\,\langle\mu x|$ and therefore
\begin{equation}\label{L10:eq:wave}
  \langle x|\hat S(\zeta)|\psi\rangle = \sqrt\mu\;\psi(\mu x) ,
  \qquad \psi(x)=\langle x|\psi\rangle .
\end{equation}
For $r>0$ ($\mu>1$) the wave function is compressed by the factor $\mu$
and its height is increased by $\sqrt\mu$, so that the norm is preserved.
For the vacuum, $\psi_0(x)=\pi^{-1/4}e^{-x^2/2}$, we recover the
Gaussian $\langle x|\zeta\rangle=(e^{2r}/\pi)^{1/4}\exp(-e^{2r}x^2/2)$ of
the squeezed vacuum drawn in Lecture~9.

\section{Stretching momentum eigenstates}\label{L10:sec:momentum}
The lecture ended with the following
\begin{quote}
\textsc{Assignment.} Calculate $\hat S(\zeta)|p\rangle$, where $|p\rangle$
is the eigenstate of the momentum operator $\hat P/p_0$.
\end{quote}
Here $p_0$ is the unit of momentum of Lecture~1, so that $\hat P/p_0$ is
the dimensionless momentum $\hat P=(\ah-\ad)/(i\sqrt2)$, with
$[\hat X,\hat P]=i$; below we simply write $\hat P$. The solution was
presented at the beginning of the following lecture, in an addendum that
we reproduce here.

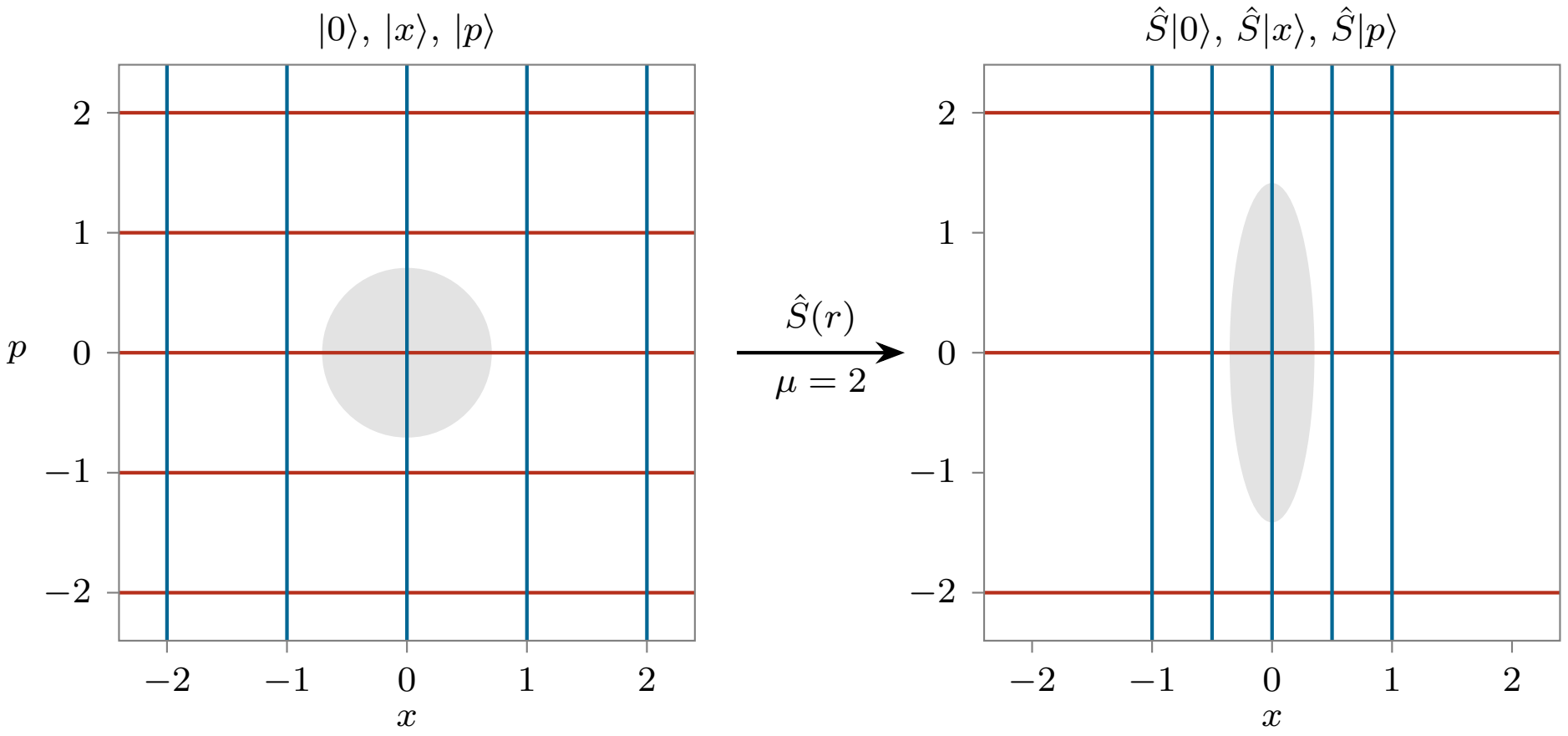
\begin{figure}[t]
\centering
\begin{tikzpicture}[>=Stealth, x=0.95cm, y=0.95cm, font=\footnotesize]
  \begin{scope}
    \begin{scope}
      \clip (-2.4,-2.4) rectangle (2.4,2.4);
      \fill[gray!22] (0,0) circle (0.7071);
      \foreach \p in {-2,-1,0,1,2}
        \draw[BrickRed, line width=0.8pt] (-2.4,\p) -- (2.4,\p);
      \foreach \x in {-2,-1,0,1,2}
        \draw[MidnightBlue, line width=0.8pt] (\x,-2.4) -- (\x,2.4);
    \end{scope}
    \draw[gray] (-2.4,-2.4) rectangle (2.4,2.4);
    \foreach \t in {-2,-1,0,1,2} {
      \draw[gray] (\t,-2.4) -- (\t,-2.5) node[below, black] {$\t$};
      \draw[gray] (-2.4,\t) -- (-2.5,\t) node[left, black] {$\t$};}
    \node at (0,-3.05) {$x$};
    \node at (-3.25,0) {$p$};
    \node[above] at (0,2.4) {$|0\rangle$,\ $|x\rangle$,\ $|p\rangle$};
  \end{scope}
  \draw[->, thick] (2.75,0) -- node[above] {$\hat S(r)$}
                              node[below] {$\mu=2$} (4.15,0);
  \begin{scope}[xshift=6.85cm]
    \begin{scope}
      \clip (-2.4,-2.4) rectangle (2.4,2.4);
      \fill[gray!22] (0,0) ellipse (0.3536 and 1.4142);
      \foreach \p in {-4,-2,0,2,4}
        \draw[BrickRed, line width=0.8pt] (-2.4,\p) -- (2.4,\p);
      \foreach \x in {-1,-0.5,0,0.5,1}
        \draw[MidnightBlue, line width=0.8pt] (\x,-2.4) -- (\x,2.4);
    \end{scope}
    \draw[gray] (-2.4,-2.4) rectangle (2.4,2.4);
    \foreach \t in {-2,-1,0,1,2} {
      \draw[gray] (\t,-2.4) -- (\t,-2.5) node[below, black] {$\t$};
      \draw[gray] (-2.4,\t) -- (-2.5,\t) node[left, black] {$\t$};}
    \node at (0,-3.05) {$x$};
    \node[above] at (0,2.4)
      {$\hat S|0\rangle$,\ $\hat S|x\rangle$,\ $\hat S|p\rangle$};
  \end{scope}
\end{tikzpicture}
\caption{Phase-space picture of \eqref{L10:eq:summary} for real squeezing
parameter $\zeta=r$ with $\mu=e^r=2$. Left: the position eigenstates
$|x\rangle$, $x=-2,\dots,2$ (blue vertical lines), the momentum
eigenstates $|p\rangle$, $p=-2,\dots,2$ (red horizontal lines) and the
uncertainty disk of the vacuum (grey, radius $1/\sqrt2$). Right: after the
action of $\hat S(r)$ the blue lines are moved to $x/\mu$ (squeezing),
the red lines to $\mu p$ (stretching; only $\mu p=0,\pm2$ remain in the
frame), and the disk becomes an ellipse of the same area, with semi-axes
$e^{-r}/\sqrt2$ and $e^{r}/\sqrt2$: the squeezed vacuum.}
\label{L10:fig:phase}
\end{figure}

\renewcommand{\origprefix}{AW}    
\origpage{1}
Last time we found $\hat S(\zeta)|x\rangle=\mu^{-1/2}|x/\mu\rangle$, and
now we want to calculate $\hat S(\zeta)|p\rangle$, where
\begin{equation}\label{L10:eq:xp}
  \hat P|p\rangle = p\,|p\rangle , \qquad
  \langle x|p\rangle = \frac{e^{ixp}}{\sqrt{2\pi}} .
\end{equation}
Inserting two resolutions of the identity, in the momentum and in the
position basis,
\begin{align*}
  \hat S(\zeta)|p\rangle &= \Id\,\hat S(\zeta)\,\Id\,|p\rangle
   = \Bigl(\int_{\R}\dd p'\,|p'\rangle\langle p'|\Bigr)\,\hat S(\zeta)\,
     \Bigl(\int_{\R}\dd x'\,|x'\rangle\langle x'|\Bigr)|p\rangle\\
  &= \int_{\R\times\R}\dd p'\,\dd x'\;|p'\rangle\langle p'|\hat S(\zeta)
     |x'\rangle\langle x'|p\rangle ,
\end{align*}
\origpage{2}
where
\begin{align*}
  \langle p'|\hat S(\zeta)|x'\rangle\langle x'|p\rangle
  &= \frac{1}{\sqrt\mu}\,\Bigl\langle p'\Bigl|\frac{x'}{\mu}\Bigr\rangle
     \langle x'|p\rangle
   = \frac{1}{\sqrt\mu}\,\frac{1}{2\pi}\,e^{-ix'p'/\mu}\,e^{ix'p}\\
  &= \frac{1}{\sqrt\mu}\,\frac{1}{2\pi}\,\exp\Bigl[ix'\Bigl(p-
     \frac{p'}{\mu}\Bigr)\Bigr] .
\end{align*}
Therefore
\begin{align}
  \hat S(\zeta)|p\rangle
  &= \frac{1}{\sqrt\mu}\int_{\R}\dd p'\,|p'\rangle\;
     \underbrace{\frac{1}{2\pi}\int_{\R}\dd x'\,\exp\Bigl[ix'\Bigl(p-
     \frac{p'}{\mu}\Bigr)\Bigr]}_{=\,\delta(p-p'/\mu)\,=\,\mu\,\delta(p'-\mu p)}
     \notag\\
  &= \sqrt\mu\;|\mu p\rangle . \label{L10:eq:Sp}
\end{align}
In summary:
\begin{subequations}\label{L10:eq:summary}
\begin{alignat}{2}
  \hat S(\zeta)\,|x\rangle &= \frac{1}{\sqrt\mu}\,\Bigl|\frac{x}{\mu}
  \Bigr\rangle &\quad&\to\quad\text{squeezing} ,\\
  \hat S(\zeta)\,|p\rangle &= \sqrt\mu\,|\mu p\rangle &&\to\quad
  \text{stretching} .
\end{alignat}
\end{subequations}
For $\mu>1$ the position eigenvalues are compressed towards the origin and
the momentum eigenvalues are pushed away from it, by the same factor, as
in the classical scaling $x\to x/\mu$, $p\to\mu p$ (\cref{L10:fig:phase}).
Phase-space areas are preserved, and so is the uncertainty product: the
squeezed vacuum has $\Delta X=e^{-r}/\sqrt2$ and $\Delta P=e^{r}/\sqrt2$,
so that $\Delta X\,\Delta P=\frac12$ (\cref{L10:ex:heisenberg}).
Equivalently, by \eqref{L10:eq:S=U} and \eqref{L10:eq:Sp}, the squeeze
operator has the two integral representations
\begin{equation}\label{L10:eq:S-xp}
  \hat S(\zeta) = \frac{1}{\sqrt\mu}\int_{\R}\dd x\;\Bigl|\frac{x}{\mu}
  \Bigr\rangle\langle x| = \sqrt\mu\int_{\R}\dd p\;|\mu p\rangle\langle p| ,
\end{equation}
and the second one can also be evaluated by IWOP (\cref{L10:ex:momentum}).

\paragraph{A quick mnemonic derivation.}
\origpage{3}
Let
\begin{equation*}
  \hat S(\zeta)|p\rangle = |\phi\rangle ,
\end{equation*}
with $|\phi\rangle$ to be determined. Since $\hat S(\zeta)$ is unitary,
\begin{equation*}
  \hat S^\dagger(\zeta)\hat S(\zeta) = \hat S(\zeta)\hat S^\dagger(\zeta)
  = \Id .
\end{equation*}
This implies
\begin{equation*}
  \bigl(\hat S(\zeta)|p\rangle\bigr)^\dagger\,\hat S(\zeta)|x\rangle
  = \langle p|\hat S^\dagger(\zeta)\hat S(\zeta)|x\rangle ,
\end{equation*}
and
\begin{equation*}
  \langle p|\underbrace{\hat S^\dagger(\zeta)\hat S(\zeta)}_{=\,\Id}
  |x\rangle =
  \begin{cases}
    \langle p|x\rangle = \dfrac{e^{-ixp}}{\sqrt{2\pi}} ,\\[2ex]
    \dfrac{1}{\sqrt\mu}\,\Bigl\langle\phi\Bigl|\dfrac{x}{\mu}\Bigr\rangle ,
  \end{cases}
\end{equation*}
where in the second line we used $\hat S(\zeta)|p\rangle=|\phi\rangle$ and
\eqref{L10:eq:Sx}. Therefore
\begin{equation*}
  \Bigl\langle\phi\Bigl|\frac{x}{\mu}\Bigr\rangle
  = \sqrt{\frac{\mu}{2\pi}}\;e^{-ixp}
  \quad\Longleftrightarrow\quad
  \langle\phi|x\rangle = \sqrt\mu\;\frac{e^{-ix(\mu p)}}{\sqrt{2\pi}} ,
\end{equation*}
where we replaced $x$ by $\mu x$. But $e^{-ix(\mu p)}/\sqrt{2\pi}=
\langle\mu p|x\rangle$, so that $\langle\phi|x\rangle=\sqrt\mu\,\langle\mu
p|x\rangle$ for every $x$ and, by the completeness of $\{|x\rangle\}$,
\begin{equation*}
  |\phi\rangle = \sqrt\mu\;|\mu p\rangle ,
\end{equation*}
in agreement with \eqref{L10:eq:Sp}.
The derivation shows why the result is easy to remember: a unitary
operator preserves all scalar products, and $\langle x/\mu|\mu p\rangle=
\langle x|p\rangle$ because the phase $e^{ixp}$ depends only on the
product $xp$. If positions are divided by $\mu$, momenta must be
multiplied by $\mu$; the prefactors $\mu^{\mp1/2}$ then follow from the
$\delta$-normalization.

\section{Exercises}\label{L10:sec:exercises}
\ifsolutions
Solutions are given in \cref{L10:sec:solutions}.
\fi

\begin{exercise}[Unitarity and group law]\label{L10:ex:group}
Write $\hat U(\mu)$ for the operator \eqref{L10:eq:U}.
\begin{enumerate}[label=(\alph*)]
\item Show that $\hat U^\dagger(\mu)=\hat U(1/\mu)$ and $\hat U^\dagger(\mu)
  \hat U(\mu)=\hat U(\mu)\hat U^\dagger(\mu)=\Id$.
\item Show that $\hat U(\mu_1)\,\hat U(\mu_2)=\hat U(\mu_1\mu_2)$.
\item For real squeezing parameters, $\hat S(r)=\exp[\frac r2(\ah^2-
  (\ad)^2)]$, so that $\hat S(r_1)\hat S(r_2)=\hat S(r_1+r_2)$ and
  $\hat S^\dagger(r)=\hat S(-r)$ are obvious. Show that (a) and (b) are
  consistent with these relations and with the identification
  \eqref{L10:eq:S=U}. Would the group law be equally easy to check with
  the disentangled form \eqref{L10:eq:U-dis}?
\end{enumerate}
\end{exercise}

\begin{exercise}[A vacuum amplitude in two ways]\label{L10:ex:vacuum}
Calculate $\langle0|\hat U|0\rangle$ (a)~from the integral
\eqref{L10:eq:U}, using $\langle x|0\rangle=\pi^{-1/4}e^{-x^2/2}$, and
(b)~from the normally ordered form \eqref{L10:eq:U-NO}. Compare with the
coefficient of $|0\rangle$ in the squeezed vacuum of Lecture~4.
\end{exercise}

\begin{exercise}[The translation operator by IWOP]\label{L10:ex:translation}
Let $x_0\in\R$. Using \eqref{L10:eq:x} and the IWOP technique, show that
\begin{equation*}
  \int_{\R}\dd x\;|x+x_0\rangle\langle x|
  = e^{-x_0^2/4}\,e^{x_0\ad/\sqrt2}\,e^{-x_0\ah/\sqrt2}
  = \hat D\Bigl(\frac{x_0}{\sqrt2}\Bigr) = e^{-ix_0\hat P} ,
\end{equation*}
where $\hat D(\alpha)=\exp(\alpha\ad-\alpha^*\ah)$ is the displacement
operator of Lecture~3.
\end{exercise}

\begin{exercise}[The momentum representation by IWOP]\label{L10:ex:momentum}
Using the momentum eigenstates of Lecture~9,
\begin{equation*}
  |p\rangle = \frac{1}{\pi^{1/4}}\exp\Bigl[-\frac{p^2}{2}+i\sqrt2\,p\,\ad
  +\frac{(\ad)^2}{2}\Bigr]|0\rangle ,
\end{equation*}
evaluate $\sqrt\mu\int\dd p\,|\mu p\rangle\langle p|$ by IWOP and show that
the result coincides with the normally ordered form \eqref{L10:eq:U-NO}.
This confirms the second representation in \eqref{L10:eq:S-xp}.
\end{exercise}

\begin{exercise}[Heisenberg picture and generator]\label{L10:ex:heisenberg}
Let $\zeta=r$ be real and $\mu=e^r$.
\begin{enumerate}[label=(\alph*)]
\item From \eqref{L10:eq:Sx} and \eqref{L10:eq:Sp}, show that
  $\hat S^\dagger\hat X\hat S=e^{-r}\hat X$ and $\hat S^\dagger\hat P\hat S=
  e^{r}\hat P$, and deduce $\hat S^\dagger\ah\hat S=\ah\cosh r-\ad\sinh r$.
\item Show that the squeezed vacuum $|\zeta\rangle=\hat S|0\rangle$ has
  $(\Delta X)^2=\frac12e^{-2r}$ and $(\Delta P)^2=\frac12e^{2r}$.
\item Verify that $\ah^2-(\ad)^2=i(\hat X\hat P+\hat P\hat X)$, so that
  $\hat S(r)=\exp[\frac{ir}{2}(\hat X\hat P+\hat P\hat X)]$: the squeeze
  operator is generated by the \emph{dilation} operator
  $\frac12(\hat X\hat P+\hat P\hat X)$.
\end{enumerate}
\end{exercise}

\ifsolutions
\section{Solutions to the exercises}\label{L10:sec:solutions}

\paragraph{Exercise~\ref*{L10:ex:group}.}
(a)~Taking the adjoint of \eqref{L10:eq:U} and setting $x=\mu y$,
\begin{equation*}
  \hat U^\dagger(\mu) = \int_{\R}\frac{\dd x}{\sqrt\mu}\,|x\rangle
  \Bigl\langle\frac{x}{\mu}\Bigr|
  = \sqrt\mu\int_{\R}\dd y\,|\mu y\rangle\langle y| = \hat U(1/\mu) ,
\end{equation*}
since $\hat U(1/\mu)=\int\dd y\,\sqrt\mu\,|\mu y\rangle\langle y|$. Then
\begin{equation*}
  \hat U^\dagger\hat U = \int\!\!\int\frac{\dd x\,\dd x'}{\mu}\,|x\rangle
  \underbrace{\Bigl\langle\frac{x}{\mu}\Bigl|\frac{x'}{\mu}\Bigr\rangle}
  _{=\,\mu\,\delta(x-x')}\langle x'|
  = \int\dd x\,|x\rangle\langle x| = \Id ,
\end{equation*}
and $\hat U\hat U^\dagger=\hat U(\mu)\hat U(1/\mu)=\hat U(1)=\Id$ by part
(b).
(b)~Using $\langle x|x'/\mu_2\rangle=\delta(x-x'/\mu_2)$,
\begin{equation*}
  \hat U(\mu_1)\hat U(\mu_2)
  = \int\!\!\int\frac{\dd x\,\dd x'}{\sqrt{\mu_1\mu_2}}\,
    \Bigl|\frac{x}{\mu_1}\Bigr\rangle\Bigl\langle x\Bigl|\frac{x'}{\mu_2}
    \Bigr\rangle\langle x'|
  = \int\frac{\dd x'}{\sqrt{\mu_1\mu_2}}\,\Bigl|\frac{x'}{\mu_1\mu_2}
    \Bigr\rangle\langle x'| = \hat U(\mu_1\mu_2) .
\end{equation*}
(c)~The derivation of \cref{L10:sec:scaling,L10:sec:remove} holds for
every real $\lambda$, and \eqref{L10:eq:U-dis} with $\lambda=-r$ is the
disentangled form of $\hat S(-r)$ ($\tanh$ is odd and $\cosh$ even).
Hence $\hat S(r)=\hat U(e^{r})$ for all $r\in\R$. Then (b) reads $\hat
S(r_1)\hat S(r_2)=\hat U(e^{r_1}e^{r_2})=\hat S(r_1+r_2)$ and (a) reads
$\hat S^\dagger(r)=\hat U(e^{-r})=\hat S(-r)$: the multiplication of the
scale factors $\mu$ corresponds to the addition of the squeezing
parameters, which is why $\mu=e^\lambda$ is the natural parametrization.
Checking the group law with \eqref{L10:eq:U-dis} is much harder: the
product of two disentangled forms contains $\exp[\frac{\tanh\lambda_1}{2}
\ah^2]\exp[-\frac{\tanh\lambda_2}{2}(\ad)^2]$ in the wrong order, which
must be re-ordered by a further disentanglement formula before the factors
can be combined. In the integral representation it is a one-line
calculation.

\paragraph{Exercise~\ref*{L10:ex:vacuum}.}
(a)~With \eqref{L10:eq:gauss} and $A=\frac12(1+1/\mu^2)$, $B=0$,
\begin{equation*}
  \langle0|\hat U|0\rangle = \frac{1}{\sqrt{\pi\mu}}\int_{\R}\dd x\,
  e^{-\frac{x^2}{2\mu^2}-\frac{x^2}{2}}
  = \frac{1}{\sqrt{\pi\mu}}\sqrt{\frac{2\pi}{1+1/\mu^2}}
  = \sqrt{\frac{2\mu}{1+\mu^2}} = \sqrt{\operatorname{sech}\lambda} .
\end{equation*}
(b)~The vacuum expectation value of a normally ordered operator is
obtained by setting $\ah\to0$ and $\ad\to0$ inside the symbol, because
$\ah|0\rangle=0$ and $\langle0|\ad=0$. From \eqref{L10:eq:U-NO},
$\langle0|\hat U|0\rangle=\sqrt{\operatorname{sech}\lambda}$. This is the
$n=0$ coefficient $\sqrt{\operatorname{sech}r}$ of the squeezed vacuum of
Lecture~4, as it must be, since $\hat U=\hat S(r)$ with $r=\lambda$.

\paragraph{Exercise~\ref*{L10:ex:translation}.}
As in \cref{L10:sec:scaling},
\begin{equation*}
  \int_{\R}\dd x\,|x+x_0\rangle\langle x|
  = \frac{1}{\sqrt\pi}\,\no{\int_{\R}\dd x\,e^{E(x)}} ,
\end{equation*}
where
\begin{equation*}
  E(x) = -\frac{(x+x_0)^2}{2}+\sqrt2\,(x+x_0)\,\ad-\frac{x^2}{2}
  +\sqrt2\,x\,\ah-\frac{(\ah+\ad)^2}{2} .
\end{equation*}
The exponent is $E(x)=-x^2+Bx+C$, with $B=\sqrt2(\ah+\ad)-x_0$ and $C=-\frac
{x_0^2}{2}+\sqrt2\,x_0\ad-\frac12(\ah+\ad)^2$. With $A=1$,
\eqref{L10:eq:gauss} gives $\sqrt\pi\,e^{B^2/4+C}$, and
\begin{equation*}
  \frac{B^2}{4}+C = \frac{(\ah+\ad)^2}{2}-\frac{x_0(\ah+\ad)}{\sqrt2}
  +\frac{x_0^2}{4}+C = -\frac{x_0^2}{4}+\frac{x_0}{\sqrt2}\,(\ad-\ah) .
\end{equation*}
Hence the integral is $e^{-x_0^2/4}\no{e^{x_0(\ad-\ah)/\sqrt2}}=
e^{-x_0^2/4}e^{x_0\ad/\sqrt2}e^{-x_0\ah/\sqrt2}$, which is $\hat D(\alpha)$
with $\alpha=x_0/\sqrt2$, by the normally ordered form of the displacement
operator found in Lecture~3 ($|\alpha|^2/2=x_0^2/4$). Finally, with
$\hat P=(\ah-\ad)/(i\sqrt2)$, $-ix_0\hat P=x_0(\ad-\ah)/\sqrt2=\alpha\ad-
\alpha^*\ah$. Thus $e^{-ix_0\hat P}|x\rangle=|x+x_0\rangle$, the
translation operator of Lecture~3.

\paragraph{Exercise~\ref*{L10:ex:momentum}.}
The bra is $\langle p|=\pi^{-1/4}\langle0|\exp[-p^2/2-i\sqrt2\,p\,\ah+
\ah^2/2]$. By IWOP,
\begin{equation*}
  \sqrt\mu\int_{\R}\dd p\,|\mu p\rangle\langle p|
  = \sqrt{\frac{\mu}{\pi}}\;\no{\int_{\R}\dd p\,e^{F(p)}} ,
\end{equation*}
where
\begin{equation*}
  F(p) = -\frac{1+\mu^2}{2}\,p^2+i\sqrt2\,p\,(\mu\ad-\ah)
  +\frac{(\ad)^2}{2}-\ad\ah+\frac{\ah^2}{2} .
\end{equation*}
Now $A=\frac12(1+\mu^2)$ and $B=i\sqrt2(\mu\ad-\ah)$, so that $\sqrt{\mu/
\pi}\sqrt{\pi/A}=\sqrt{2\mu/(1+\mu^2)}=\sqrt{\operatorname{sech}\lambda}$
and $B^2/(4A)=-(\mu\ad-\ah)^2/(1+\mu^2)$. The coefficients of $(\ad)^2$,
$\ah^2$ and $\ad\ah$ in the exponent are
\begin{equation*}
  -\frac{\mu^2}{1+\mu^2}+\frac12 = -\frac{\tanh\lambda}{2} , \qquad
  -\frac{1}{1+\mu^2}+\frac12 = \frac{\tanh\lambda}{2} , \qquad
  \frac{2\mu}{1+\mu^2}-1 = \operatorname{sech}\lambda-1 ,
\end{equation*}
which reproduce \eqref{L10:eq:U-NO} exactly.

\paragraph{Exercise~\ref*{L10:ex:heisenberg}.}
(a)~From \eqref{L10:eq:Sx}, $\hat X\hat S|x\rangle=\mu^{-1/2}\hat X|x/\mu
\rangle=(x/\mu)\,\hat S|x\rangle$, so that $\hat S^\dagger\hat X\hat S|x
\rangle=e^{-r}x|x\rangle=e^{-r}\hat X|x\rangle$ for every $x$; since the
$|x\rangle$ form a basis, $\hat S^\dagger\hat X\hat S=e^{-r}\hat X$. In the
same way \eqref{L10:eq:Sp} gives $\hat S^\dagger\hat P\hat S=e^{r}\hat P$.
With $\ah=(\hat X+i\hat P)/\sqrt2$,
\begin{equation*}
  \hat S^\dagger\ah\hat S = \frac{e^{-r}\hat X+ie^{r}\hat P}{\sqrt2}
  = \cosh r\,\frac{\hat X+i\hat P}{\sqrt2}-\sinh r\,\frac{\hat X-i\hat P}
  {\sqrt2} = \ah\cosh r-\ad\sinh r .
\end{equation*}
(b)~$\langle\zeta|\hat X|\zeta\rangle=e^{-r}\langle0|\hat X|0\rangle=0$
and $\langle\zeta|\hat X^2|\zeta\rangle=e^{-2r}\langle0|\hat X^2|0\rangle
=\frac12e^{-2r}$, because $\langle0|\hat X^2|0\rangle=\frac12\langle0|\ah
\ad|0\rangle=\frac12$. Likewise $(\Delta P)^2=\frac12e^{2r}$. The product
$\Delta X\,\Delta P=\frac12$ is the minimum allowed by the uncertainty
relation: the squeezed vacuum is a minimum-uncertainty state with unequal
variances.
(c)~With $\ah=(\hat X+i\hat P)/\sqrt2$ and $\ad=(\hat X-i\hat P)/\sqrt2$,
\begin{equation*}
  \ah^2-(\ad)^2 = \frac{(\hat X+i\hat P)^2-(\hat X-i\hat P)^2}{2}
  = i\bigl(\hat X\hat P+\hat P\hat X\bigr) ,
\end{equation*}
so that $\hat S(r)=\exp[\frac r2(\ah^2-(\ad)^2)]=\exp[\frac{ir}{2}(\hat
X\hat P+\hat P\hat X)]$. Since $[\frac12(\hat X\hat P+\hat P\hat X),
\hat X]=-i\hat X$, the operator expansion theorem of Lecture~3 gives
$\hat S\hat X\hat S^\dagger=e^{r}\hat X$, consistent with part (a). The
operator $\frac12(\hat X\hat P+\hat P\hat X)$ generates dilations, just as
$\hat P$ generates translations.
\fi

%
%
%
\lecture{11}{Quadrature Eigenstates}
\renewcommand{\origprefix}{Q}    

\begin{lecturesummary}
Position and momentum are two members of a one-parameter family of
observables, the rotated quadratures $\hat X(\lambda)$. In this lecture we
find their eigenstates directly in the number basis. The eigenvalue
equation becomes a three-term recurrence for the coefficients $\langle
n|x_\lambda\rangle$, which we solve by recognizing in it the recursion of
the Hermite polynomials. The normalization follows from the completeness
of the Hermite functions, and the completeness of the eigenstates from the
orthogonality of the Hermite polynomials. The generating function then
gives $|x_\lambda\rangle$ in closed form; for $\lambda=0$ and $\lambda=
\pi/2$ we recover the position and momentum eigenstates of Lectures~1
and~9. Finally, we restore the physical dimensions.
\end{lecturesummary}

\lecturetoc

\section{Rotated quadratures}\label{L11:sec:quadratures}
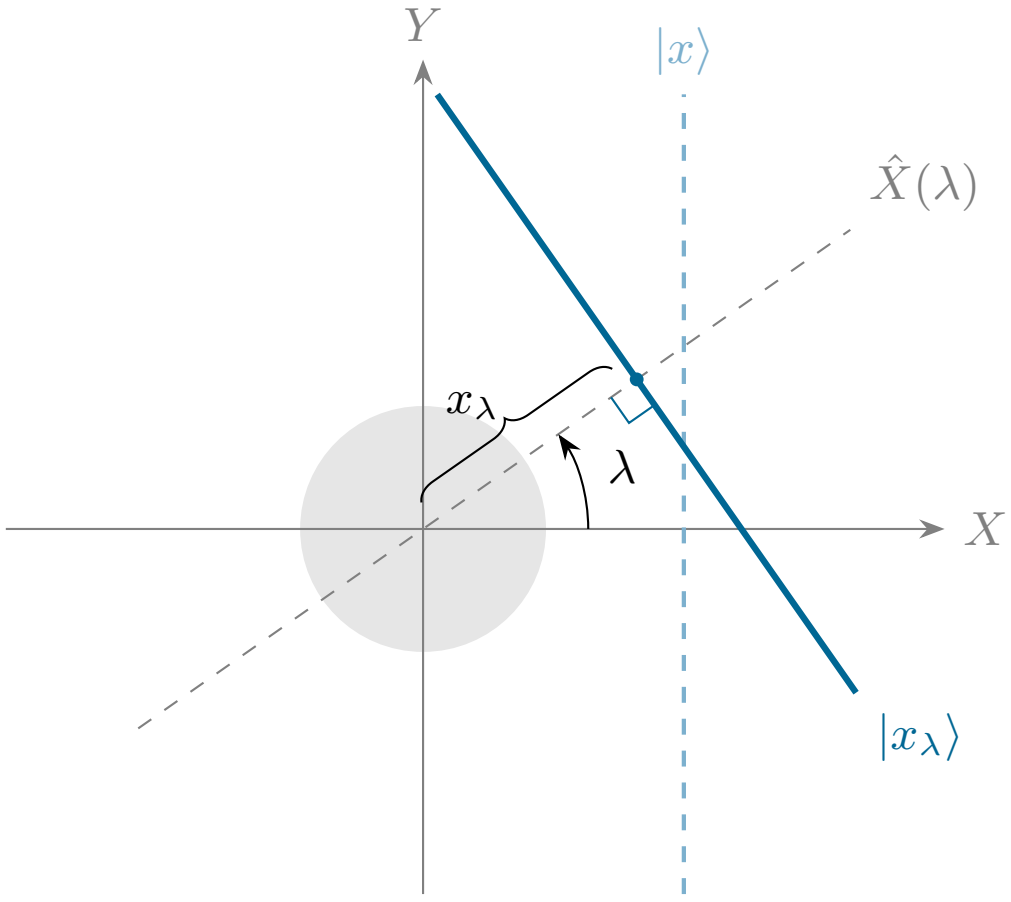
\begin{figure}[t]
\centering
\begin{tikzpicture}[>=Stealth, font=\small, x=1.15cm, y=1.15cm]
  \def\lam{35}
  \def\xl{1.5}
  \fill[gray!20] (0,0) circle (0.7071);
  \draw[->, gray] (-2.4,0) -- (3.0,0) node[right] {$X$};
  \draw[->, gray] (0,-2.1) -- (0,2.7) node[above] {$Y$};
  \draw[MidnightBlue!40, thick, dashed] (\xl,-2.1) -- (\xl,2.5)
       node[above] {$|x\rangle$};
  \draw[gray, dashed] ({-2.0*cos(\lam)},{-2.0*sin(\lam)})
       -- ({3.0*cos(\lam)},{3.0*sin(\lam)})
       node[above right] {$\hat X(\lambda)$};
  \draw[MidnightBlue, very thick]
       ({\xl*cos(\lam)-2.0*sin(\lam)},{\xl*sin(\lam)+2.0*cos(\lam)})
       -- ({\xl*cos(\lam)+2.2*sin(\lam)},{\xl*sin(\lam)-2.2*cos(\lam)})
       node[below right] {$|x_\lambda\rangle$};
  \draw[MidnightBlue] ({(\xl-0.18)*cos(\lam)},{(\xl-0.18)*sin(\lam)})
       -- ++({0.18*sin(\lam)},{-0.18*cos(\lam)})
       -- ++({0.18*cos(\lam)},{0.18*sin(\lam)});
  \fill[MidnightBlue] ({\xl*cos(\lam)},{\xl*sin(\lam)}) circle (1.3pt);
  \draw[decorate, decoration={brace, amplitude=4pt}]
       ({0.08*cos(\lam)-0.13*sin(\lam)},{0.08*sin(\lam)+0.13*cos(\lam)})
       -- ({(\xl-0.08)*cos(\lam)-0.13*sin(\lam)},
           {(\xl-0.08)*sin(\lam)+0.13*cos(\lam)})
       node[midway, above left, inner sep=3pt] {$x_\lambda$};
  \draw[->] (0.95,0) arc (0:\lam:0.95);
  \node at ({1.2*cos(\lam/2)},{1.2*sin(\lam/2)}) {$\lambda$};
\end{tikzpicture}
\caption{Phase-space picture of a quadrature eigenstate. The rotated
quadrature $\hat X(\lambda)=\hat X\cos\lambda+\hat Y\sin\lambda$ is the
component along the dashed axis at angle $\lambda$. Its eigenstate
$|x_\lambda\rangle$ corresponds to the line $X\cos\lambda+Y\sin\lambda=
x_\lambda$ (solid), perpendicular to that axis: the value of $\hat
X(\lambda)$ is sharp, the conjugate quadrature $\hat X(\lambda+\pi/2)$ is
completely undetermined. The line is the vertical line of the position
eigenstate $|x\rangle$ with $x=x_\lambda$ (light, dashed) rotated by
$\lambda$; the rotation is performed by $e^{i\lambda\hat n}$
(\cref{L11:rem:rotation}). The grey disk is the vacuum.}
\label{L11:fig:phase}
\end{figure}

\origpage{1}
Let
\begin{equation}\label{L11:eq:Xl}
  \hat X(\lambda) = \frac{1}{\sqrt2}\bigl(\ah\,e^{-i\lambda}+\ad\,e^{i\lambda}
  \bigr) , \qquad \lambda\in\R .
\end{equation}
The two terms are the adjoint of each other, so $\hat X(\lambda)$ is
Hermitian. With the dimensionless position and momentum of Lecture~1,
$\hat X=\hat Q/q_0$ and $\hat Y=\hat P/p_0$, we have $\ah=(\hat X+i\hat Y)
/\sqrt2$, and \eqref{L11:eq:Xl} becomes
\begin{equation}\label{L11:eq:Xl-XY}
  \hat X(\lambda) = \hat X\cos\lambda + \hat Y\sin\lambda
\end{equation}
(\cref{L11:ex:rotation}). Thus $\hat X(0)=\hat X$ is the position,
$\hat X(\pi/2)=\hat Y$ is the momentum, and in general $\hat X(\lambda)$ is
the component of the phase-space ``vector'' $(\hat X,\hat Y)$ along the
direction at angle $\lambda$ (\cref{L11:fig:phase}). Since $\hat X(\lambda+
\pi/2)=-\hat X\sin\lambda+\hat Y\cos\lambda$,
\begin{equation}\label{L11:eq:canonical}
  \bigl[\hat X(\lambda),\hat X(\lambda+\tfrac\pi2)\bigr]
  = (\cos^2\lambda+\sin^2\lambda)\,[\hat X,\hat Y] = i :
\end{equation}
any two orthogonal quadratures form a canonical pair, exactly like position
and momentum. In quantum optics $\ah$ is the complex amplitude of a mode
of the field, and the $\hat X(\lambda)$ are its \emph{quadrature
components}. They are what a balanced homodyne detector measures, the angle
$\lambda$ being set by the phase of the local oscillator. Knowing the
probability distributions of $\hat X(\lambda)$ for all $\lambda$ in
$[0,\pi)$ determines the quantum state completely \citep{VogelRisken1989};
this is the basis of optical homodyne tomography
\citep{LvovskyRaymer2009}. (In Lecture~10 we met the same operator as
$\hat X_\varphi$, with $\varphi=2\lambda$.)

We look for $x_\lambda\in\R$ and $|x_\lambda\rangle$ such that
\begin{equation}\label{L11:eq:eigen}
  \hat X(\lambda)\,|x_\lambda\rangle = x_\lambda\,|x_\lambda\rangle .
\end{equation}
The eigenvalues of a Hermitian operator are real. We shall find that
\emph{every} real number $x_\lambda$ is an eigenvalue, and that the
eigenvectors, like those of the position operator, are not normalizable
but can be normalized to a $\delta$ function.

\section{The eigenvalue equation in the number basis}
\label{L11:sec:number}
Let
\begin{equation*}
  |x_\lambda\rangle = \sum_{n=0}^{\infty}|n\rangle\langle n|x_\lambda\rangle .
\end{equation*}
Then \eqref{L11:eq:eigen} reads
\begin{equation}\label{L11:eq:eigen-n}
  \sum_{n=0}^{\infty}\hat X(\lambda)\,|n\rangle\langle n|x_\lambda\rangle
  = \sum_{n=0}^{\infty}x_\lambda\,|n\rangle\langle n|x_\lambda\rangle .
\end{equation}
But
\begin{align*}
  \hat X(\lambda)|n\rangle
  &= \frac{1}{\sqrt2}\Bigl(\underbrace{\ah|n\rangle}_{=\,\sqrt n\,|n-1\rangle}
     e^{-i\lambda}+\underbrace{\ad|n\rangle}_{=\,\sqrt{n+1}\,|n+1\rangle}
     e^{i\lambda}\Bigr)\\
  &= \frac{1}{\sqrt2}\bigl(\sqrt n\,|n-1\rangle\,e^{-i\lambda}
     +\sqrt{n+1}\,|n+1\rangle\,e^{i\lambda}\bigr) .
\end{align*}
Therefore, \eqref{L11:eq:eigen-n} becomes
\begin{equation}\label{L11:eq:eigen-n2}
  \sum_{n=0}^{\infty}\frac{1}{\sqrt2}\bigl(\sqrt n\,|n-1\rangle\,e^{-i\lambda}
  +\sqrt{n+1}\,|n+1\rangle\,e^{i\lambda}\bigr)\langle n|x_\lambda\rangle
  = x_\lambda\sum_{n=0}^{\infty}|n\rangle\langle n|x_\lambda\rangle ,
\end{equation}
\origpage{2}
that is
\begin{multline*}
  \sum_{n=1}^{\infty}\sqrt{\frac n2}\,|n-1\rangle\,e^{-i\lambda}\langle n|
  x_\lambda\rangle
  + \sum_{n=0}^{\infty}\sqrt{\frac{n+1}{2}}\,|n+1\rangle\,e^{i\lambda}
  \langle n|x_\lambda\rangle\\
  - x_\lambda\sum_{n=0}^{\infty}|n\rangle\langle n|x_\lambda\rangle = 0 ,
\end{multline*}
where the first sum starts at $n=1$ because the term $n=0$ vanishes.
Setting $n'=n-1$ in the first sum and $n''=n+1$ in the second,
\begin{multline*}
  \sum_{n'=0}^{\infty}\sqrt{\frac{n'+1}{2}}\,|n'\rangle\,e^{-i\lambda}
  \langle n'+1|x_\lambda\rangle
  + \sum_{n''=1}^{\infty}\sqrt{\frac{n''}{2}}\,|n''\rangle\,e^{i\lambda}
  \langle n''-1|x_\lambda\rangle\\
  - x_\lambda\sum_{n=0}^{\infty}|n\rangle\langle n|x_\lambda\rangle = 0 ,
\end{multline*}
and, separating the terms with $n=0$,
\begin{multline*}
  \sqrt{\frac12}\,|0\rangle\,e^{-i\lambda}\langle1|x_\lambda\rangle
  - x_\lambda|0\rangle\langle0|x_\lambda\rangle\\
  + \sum_{n=1}^{\infty}|n\rangle\Bigl\{\sqrt{\frac{n+1}{2}}\,e^{-i\lambda}
  \langle n+1|x_\lambda\rangle+\sqrt{\frac n2}\,e^{i\lambda}\langle n-1|
  x_\lambda\rangle-x_\lambda\langle n|x_\lambda\rangle\Bigr\} = 0 .
\end{multline*}
Since the $|n\rangle$ are linearly independent, every coefficient must
vanish. This leads to two equations:
\begin{subequations}\label{L11:eq:system}
\begin{align}
  &\frac{e^{-i\lambda}}{\sqrt2}\,\langle1|x_\lambda\rangle
   - x_\lambda\langle0|x_\lambda\rangle = 0 , \label{L11:eq:system-a}\\
  &\sqrt{\frac{n+1}{2}}\,e^{-i\lambda}\langle n+1|x_\lambda\rangle
   + \sqrt{\frac n2}\,e^{i\lambda}\langle n-1|x_\lambda\rangle
   - x_\lambda\langle n|x_\lambda\rangle = 0 , \quad n\geq1 .
   \label{L11:eq:system-b}
\end{align}
\end{subequations}

\section{Removing the phase}\label{L11:sec:phase}
\origpage{3}
To remove the explicit and $n$-independent $\lambda$-dependence, we must
require that $\langle n|x_\lambda\rangle\propto e^{in\lambda}$, so we
define
\begin{equation}\label{L11:eq:c}
  \langle n|x_\lambda\rangle \equiv c_n(x_\lambda)\,e^{in\lambda} ,
\end{equation}
to rewrite \eqref{L11:eq:system} as
\begin{align*}
  &\frac{e^{-i\lambda}}{\sqrt2}\,c_1(x_\lambda)\,e^{i\lambda}
   - x_\lambda\,c_0(x_\lambda) = 0 ,\\
  &\sqrt{\frac{n+1}{2}}\,e^{-i\lambda}c_{n+1}(x_\lambda)\,e^{i(n+1)\lambda}
   + \sqrt{\frac n2}\,e^{i\lambda}c_{n-1}(x_\lambda)\,e^{i(n-1)\lambda}
   - x_\lambda\,c_n(x_\lambda)\,e^{in\lambda} = 0 .
\end{align*}
All the phase factors cancel, and we are left with
\begin{subequations}\label{L11:eq:rec}
\begin{align}
  c_1(x_\lambda) &= \sqrt2\,x_\lambda\,c_0(x_\lambda) , \label{L11:eq:rec-a}\\
  \sqrt{\frac{n+1}{2}}\,c_{n+1}(x_\lambda)+\sqrt{\frac n2}\,c_{n-1}(x_\lambda)
  -x_\lambda\,c_n(x_\lambda) &= 0 , \qquad n\geq1 . \label{L11:eq:rec-b}
\end{align}
\end{subequations}

\begin{remark}\label{L11:rem:rotation}
The phases $e^{in\lambda}$ have a simple meaning. By the operator expansion
theorem (Lecture~3), $e^{i\lambda\hat n}\ah\,e^{-i\lambda\hat n}=e^{-i\lambda}
\ah$ and $e^{i\lambda\hat n}\ad e^{-i\lambda\hat n}=e^{i\lambda}\ad$, so that
\begin{equation}\label{L11:eq:rotation}
  \hat X(\lambda) = e^{i\lambda\hat n}\,\hat X\,e^{-i\lambda\hat n} .
\end{equation}
The rotated quadrature is the position operator rotated by the angle
$\lambda$ in phase space, and its eigenstates are rotated position
eigenstates, $|x_\lambda\rangle=e^{i\lambda\hat n}|x\rangle$ with $x=
x_\lambda$. Their components $\langle n|e^{i\lambda\hat n}|x\rangle=
e^{in\lambda}\langle n|x\rangle$ carry exactly the phases of
\eqref{L11:eq:c} (\cref{L11:ex:rotation}). The coefficients $c_n$ are
therefore the same for all $\lambda$: they are the components of the
position eigenstate.
\end{remark}

Notice also that the system \eqref{L11:eq:rec} determines all the $c_n$
once $c_0$ is given: \eqref{L11:eq:rec-a} gives $c_1$, and
\eqref{L11:eq:rec-b}, written as
\begin{equation*}
  c_{n+1} = \frac{\sqrt2\,x_\lambda\,c_n-\sqrt n\,c_{n-1}}{\sqrt{n+1}} ,
\end{equation*}
gives $c_2,c_3,\dots$ in turn (\cref{L11:ex:recursion}). Hence, for each
$x_\lambda$ there is exactly one solution, up to a multiplicative constant:
the eigenvalues of $\hat X(\lambda)$ are non-degenerate. The trial form we
use below is a convenient way to find this solution in closed form; it
entails no loss of generality.

\section{Hermite polynomials}\label{L11:sec:hermite}
Now we remember the recursion formula for Hermite polynomials (Lecture~1):
\begin{equation}\label{L11:eq:hermite-rec}
  H_{n+1}(x) + 2n\,H_{n-1}(x) - 2x\,H_n(x) = 0 .
\end{equation}
\origpage{4}
So, we would like to bring \eqref{L11:eq:rec} to the form
\eqref{L11:eq:hermite-rec}. To this end let us try to write $c_n(x_\lambda)$
as
\begin{equation}\label{L11:eq:ansatz}
  c_n(x_\lambda) = g(x_\lambda)\,d_n\,H_n(x_\lambda) ,
\end{equation}
where $g(x_\lambda)$ is a normalization function independent of $n$, $d_n$
are numerical coefficients independent of $x_\lambda$, and $H_n(x_\lambda)$
are the Hermite polynomials.
Substituting \eqref{L11:eq:ansatz} into \eqref{L11:eq:rec-b} and dividing
by $g(x_\lambda)$ we obtain
\begin{equation*}
  \sqrt{\frac{n+1}{2}}\,d_{n+1}H_{n+1}(x_\lambda)
  + \sqrt{\frac n2}\,d_{n-1}H_{n-1}(x_\lambda)
  - x_\lambda\,d_n H_n(x_\lambda) = 0 ,
\end{equation*}
that is
\begin{equation*}
  H_{n+1}(x_\lambda)\Bigl(d_{n+1}\sqrt{\frac{n+1}{2}}\Bigr)
  + 2n\,H_{n-1}(x_\lambda)\underbrace{\Bigl(\frac{1}{2n}\,d_{n-1}
    \sqrt{\frac n2}\Bigr)}_{=\,d_{n-1}/\sqrt{8n}}
  - 2x_\lambda H_n(x_\lambda)\Bigl(\frac{d_n}{2}\Bigr) = 0 .
\end{equation*}
We multiply by $2/d_n$ to get:
\begin{equation}\label{L11:eq:rec-H}
  H_{n+1}(x_\lambda)\Bigl(\frac{d_{n+1}}{d_n}\sqrt{2(n+1)}\Bigr)
  + 2n\,H_{n-1}(x_\lambda)\Bigl(\frac{d_{n-1}}{d_n}\,\frac{1}{\sqrt{2n}}\Bigr)
  - 2x_\lambda H_n(x_\lambda) = 0 .
\end{equation}

\origpage{5}
Clearly, \eqref{L11:eq:rec-H} coincides with \eqref{L11:eq:hermite-rec} if
and only if
\begin{equation}\label{L11:eq:d-cond}
  \text{(a)}\quad \frac{d_{n+1}}{d_n}\sqrt{2(n+1)} = 1
  \qquad\text{and}\qquad
  \text{(b)}\quad \frac{d_{n-1}}{d_n}\,\frac{1}{\sqrt{2n}} = 1 .
\end{equation}
It is easy to see that (a) and (b) are consistent: (b) is equivalent to
$d_n\sqrt{2n}/d_{n-1}=1$, which becomes (a) under $n\to n+1$. So, we got
the recurrence relation
\begin{equation}\label{L11:eq:d-rec}
  d_{n+1} = \frac{1}{\sqrt{2(n+1)}}\,d_n , \qquad (n=0,1,2,\dots) .
\end{equation}
(The case $n=0$, $d_1=d_0/\sqrt2$, is condition (b) for $n=1$.) Iterating,
\begin{align*}
  d_n &= \frac{1}{\sqrt2}\frac{1}{\sqrt n}\,d_{n-1}
   = \Bigl(\frac{1}{\sqrt2}\frac{1}{\sqrt n}\Bigr)\Bigl(\frac{1}{\sqrt2}
     \frac{1}{\sqrt{n-1}}\Bigr)d_{n-2}\\
  &= \Bigl(\frac{1}{\sqrt2}\frac{1}{\sqrt n}\Bigr)\Bigl(\frac{1}{\sqrt2}
     \frac{1}{\sqrt{n-1}}\Bigr)\cdots\Bigl(\frac{1}{\sqrt2}
     \frac{1}{\sqrt{n-p}}\Bigr)d_{n-p-1} .
\end{align*}
We must stop this sequence at $n-p=1$, i.e.\ $p=n-1$:
\begin{equation*}
  d_n = \Bigl(\frac{1}{\sqrt2}\Bigr)^n\frac{1}{\sqrt{n(n-1)\cdots1}}\,d_0
  = \frac{1}{\sqrt{2^n\,n!}}\,d_0 .
\end{equation*}
\origpage{6}
That is:
\begin{equation}\label{L11:eq:dn}
  d_n = \frac{d_0}{\sqrt{2^n\,n!}} ,
\end{equation}
where $d_0$ is undetermined at this stage. So, from \eqref{L11:eq:c},
\eqref{L11:eq:ansatz} and \eqref{L11:eq:dn} we get:
\begin{equation}\label{L11:eq:nx-d0}
  \langle n|x_\lambda\rangle = e^{in\lambda}\,d_0\,g(x_\lambda)\,
  \frac{H_n(x_\lambda)}{\sqrt{2^n\,n!}} .
\end{equation}

\section{Normalization}\label{L11:sec:normalization}
\begin{figure}[t]
\centering
\begin{tikzpicture}
\begin{axis}[
    width=0.86\linewidth, height=5.2cm,
    xmin=-3, xmax=3, ymin=-0.8, ymax=3.1,
    xtick={-3,-2,-1,0,1,2,3}, ytick={0,1,2,3},
    xlabel={$x$}, ylabel={$K_N(x,0)$},
    axis lines=left, tick style={gray},
    every axis label/.style={font=\small},
    ticklabel style={font=\footnotesize},
    ymajorgrids, grid style={gray!25},
    legend style={font=\footnotesize, draw=none, fill=none,
                  at={(0.99,0.97)}, anchor=north east},
    legend cell align=left]
  \addplot[thick, MidnightBlue!45, smooth] coordinates {(-3.00,0.0886) (-2.98,0.0827) (-2.96,0.0762) (-2.94,0.0692) (-2.92,0.0616) (-2.90,0.0537) (-2.88,0.0453) (-2.86,0.0365) (-2.84,0.0273) (-2.82,0.0179) (-2.80,0.0082) (-2.78,-0.0016) (-2.76,-0.0116) (-2.74,-0.0217) (-2.72,-0.0318) (-2.70,-0.0418) (-2.68,-0.0517) (-2.66,-0.0614) (-2.64,-0.0709) (-2.62,-0.0801) (-2.60,-0.0889) (-2.58,-0.0972) (-2.56,-0.1051) (-2.54,-0.1123) (-2.52,-0.1190) (-2.50,-0.1249) (-2.48,-0.1301) (-2.46,-0.1345) (-2.44,-0.1380) (-2.42,-0.1407) (-2.40,-0.1424) (-2.38,-0.1432) (-2.36,-0.1430) (-2.34,-0.1417) (-2.32,-0.1395) (-2.30,-0.1362) (-2.28,-0.1319) (-2.26,-0.1266) (-2.24,-0.1202) (-2.22,-0.1129) (-2.20,-0.1046) (-2.18,-0.0954) (-2.16,-0.0853) (-2.14,-0.0744) (-2.12,-0.0628) (-2.10,-0.0504) (-2.08,-0.0375) (-2.06,-0.0240) (-2.04,-0.0100) (-2.02,0.0043) (-2.00,0.0188) (-1.98,0.0335) (-1.96,0.0483) (-1.94,0.0629) (-1.92,0.0774) (-1.90,0.0916) (-1.88,0.1054) (-1.86,0.1186) (-1.84,0.1312) (-1.82,0.1430) (-1.80,0.1540) (-1.78,0.1639) (-1.76,0.1728) (-1.74,0.1805) (-1.72,0.1869) (-1.70,0.1920) (-1.68,0.1956) (-1.66,0.1977) (-1.64,0.1982) (-1.62,0.1971) (-1.60,0.1944) (-1.58,0.1900) (-1.56,0.1839) (-1.54,0.1761) (-1.52,0.1666) (-1.50,0.1555) (-1.48,0.1427) (-1.46,0.1285) (-1.44,0.1127) (-1.42,0.0955) (-1.40,0.0771) (-1.38,0.0574) (-1.36,0.0367) (-1.34,0.0150) (-1.32,-0.0074) (-1.30,-0.0305) (-1.28,-0.0540) (-1.26,-0.0779) (-1.24,-0.1018) (-1.22,-0.1256) (-1.20,-0.1490) (-1.18,-0.1720) (-1.16,-0.1943) (-1.14,-0.2156) (-1.12,-0.2358) (-1.10,-0.2547) (-1.08,-0.2719) (-1.06,-0.2874) (-1.04,-0.3010) (-1.02,-0.3124) (-1.00,-0.3214) (-0.98,-0.3280) (-0.96,-0.3318) (-0.94,-0.3329) (-0.92,-0.3309) (-0.90,-0.3259) (-0.88,-0.3177) (-0.86,-0.3062) (-0.84,-0.2914) (-0.82,-0.2733) (-0.80,-0.2517) (-0.78,-0.2267) (-0.76,-0.1983) (-0.74,-0.1665) (-0.72,-0.1314) (-0.70,-0.0931) (-0.68,-0.0517) (-0.66,-0.0073) (-0.64,0.0399) (-0.62,0.0898) (-0.60,0.1422) (-0.58,0.1969) (-0.56,0.2536) (-0.54,0.3121) (-0.52,0.3723) (-0.50,0.4337) (-0.48,0.4961) (-0.46,0.5592) (-0.44,0.6228) (-0.42,0.6864) (-0.40,0.7499) (-0.38,0.8128) (-0.36,0.8748) (-0.34,0.9357) (-0.32,0.9952) (-0.30,1.0528) (-0.28,1.1083) (-0.26,1.1615) (-0.24,1.2119) (-0.22,1.2594) (-0.20,1.3037) (-0.18,1.3446) (-0.16,1.3818) (-0.14,1.4151) (-0.12,1.4444) (-0.10,1.4694) (-0.08,1.4901) (-0.06,1.5063) (-0.04,1.5179) (-0.02,1.5249) (0.00,1.5273) (0.02,1.5249) (0.04,1.5179) (0.06,1.5063) (0.08,1.4901) (0.10,1.4694) (0.12,1.4444) (0.14,1.4151) (0.16,1.3818) (0.18,1.3446) (0.20,1.3037) (0.22,1.2594) (0.24,1.2119) (0.26,1.1615) (0.28,1.1083) (0.30,1.0528) (0.32,0.9952) (0.34,0.9357) (0.36,0.8748) (0.38,0.8128) (0.40,0.7499) (0.42,0.6864) (0.44,0.6228) (0.46,0.5592) (0.48,0.4961) (0.50,0.4337) (0.52,0.3723) (0.54,0.3121) (0.56,0.2536) (0.58,0.1969) (0.60,0.1422) (0.62,0.0898) (0.64,0.0399) (0.66,-0.0073) (0.68,-0.0517) (0.70,-0.0931) (0.72,-0.1314) (0.74,-0.1665) (0.76,-0.1983) (0.78,-0.2267) (0.80,-0.2517) (0.82,-0.2733) (0.84,-0.2914) (0.86,-0.3062) (0.88,-0.3177) (0.90,-0.3259) (0.92,-0.3309) (0.94,-0.3329) (0.96,-0.3318) (0.98,-0.3280) (1.00,-0.3214) (1.02,-0.3124) (1.04,-0.3010) (1.06,-0.2874) (1.08,-0.2719) (1.10,-0.2547) (1.12,-0.2358) (1.14,-0.2156) (1.16,-0.1943) (1.18,-0.1720) (1.20,-0.1490) (1.22,-0.1256) (1.24,-0.1018) (1.26,-0.0779) (1.28,-0.0540) (1.30,-0.0305) (1.32,-0.0074) (1.34,0.0150) (1.36,0.0367) (1.38,0.0574) (1.40,0.0771) (1.42,0.0955) (1.44,0.1127) (1.46,0.1285) (1.48,0.1427) (1.50,0.1555) (1.52,0.1666) (1.54,0.1761) (1.56,0.1839) (1.58,0.1900) (1.60,0.1944) (1.62,0.1971) (1.64,0.1982) (1.66,0.1977) (1.68,0.1956) (1.70,0.1920) (1.72,0.1869) (1.74,0.1805) (1.76,0.1728) (1.78,0.1639) (1.80,0.1540) (1.82,0.1430) (1.84,0.1312) (1.86,0.1186) (1.88,0.1054) (1.90,0.0916) (1.92,0.0774) (1.94,0.0629) (1.96,0.0483) (1.98,0.0335) (2.00,0.0188) (2.02,0.0043) (2.04,-0.0100) (2.06,-0.0240) (2.08,-0.0375) (2.10,-0.0504) (2.12,-0.0628) (2.14,-0.0744) (2.16,-0.0853) (2.18,-0.0954) (2.20,-0.1046) (2.22,-0.1129) (2.24,-0.1202) (2.26,-0.1266) (2.28,-0.1319) (2.30,-0.1362) (2.32,-0.1395) (2.34,-0.1417) (2.36,-0.1430) (2.38,-0.1432) (2.40,-0.1424) (2.42,-0.1407) (2.44,-0.1380) (2.46,-0.1345) (2.48,-0.1301) (2.50,-0.1249) (2.52,-0.1190) (2.54,-0.1123) (2.56,-0.1051) (2.58,-0.0972) (2.60,-0.0889) (2.62,-0.0801) (2.64,-0.0709) (2.66,-0.0614) (2.68,-0.0517) (2.70,-0.0418) (2.72,-0.0318) (2.74,-0.0217) (2.76,-0.0116) (2.78,-0.0016) (2.80,0.0082) (2.82,0.0179) (2.84,0.0273) (2.86,0.0365) (2.88,0.0453) (2.90,0.0537) (2.92,0.0616) (2.94,0.0692) (2.96,0.0762) (2.98,0.0827) (3.00,0.0886)};
  \addlegendentry{$N=10$}
  \addplot[thick, MidnightBlue, smooth] coordinates {(-3.00,0.1083) (-2.98,0.1098) (-2.96,0.1080) (-2.94,0.1029) (-2.92,0.0947) (-2.90,0.0836) (-2.88,0.0698) (-2.86,0.0537) (-2.84,0.0358) (-2.82,0.0165) (-2.80,-0.0035) (-2.78,-0.0237) (-2.76,-0.0435) (-2.74,-0.0623) (-2.72,-0.0794) (-2.70,-0.0944) (-2.68,-0.1067) (-2.66,-0.1160) (-2.64,-0.1219) (-2.62,-0.1241) (-2.60,-0.1226) (-2.58,-0.1173) (-2.56,-0.1083) (-2.54,-0.0958) (-2.52,-0.0802) (-2.50,-0.0619) (-2.48,-0.0413) (-2.46,-0.0192) (-2.44,0.0039) (-2.42,0.0273) (-2.40,0.0502) (-2.38,0.0719) (-2.36,0.0918) (-2.34,0.1091) (-2.32,0.1234) (-2.30,0.1340) (-2.28,0.1406) (-2.26,0.1430) (-2.24,0.1409) (-2.22,0.1343) (-2.20,0.1234) (-2.18,0.1084) (-2.16,0.0897) (-2.14,0.0679) (-2.12,0.0435) (-2.10,0.0172) (-2.08,-0.0101) (-2.06,-0.0376) (-2.04,-0.0645) (-2.02,-0.0898) (-2.00,-0.1128) (-1.98,-0.1327) (-1.96,-0.1487) (-1.94,-0.1603) (-1.92,-0.1671) (-1.90,-0.1686) (-1.88,-0.1648) (-1.86,-0.1557) (-1.84,-0.1413) (-1.82,-0.1221) (-1.80,-0.0985) (-1.78,-0.0712) (-1.76,-0.0410) (-1.74,-0.0088) (-1.72,0.0244) (-1.70,0.0576) (-1.68,0.0898) (-1.66,0.1198) (-1.64,0.1467) (-1.62,0.1695) (-1.60,0.1873) (-1.58,0.1995) (-1.56,0.2056) (-1.54,0.2051) (-1.52,0.1979) (-1.50,0.1840) (-1.48,0.1638) (-1.46,0.1377) (-1.44,0.1063) (-1.42,0.0706) (-1.40,0.0315) (-1.38,-0.0097) (-1.36,-0.0518) (-1.34,-0.0935) (-1.32,-0.1333) (-1.30,-0.1700) (-1.28,-0.2023) (-1.26,-0.2289) (-1.24,-0.2488) (-1.22,-0.2611) (-1.20,-0.2652) (-1.18,-0.2607) (-1.16,-0.2474) (-1.14,-0.2254) (-1.12,-0.1952) (-1.10,-0.1574) (-1.08,-0.1129) (-1.06,-0.0630) (-1.04,-0.0092) (-1.02,0.0472) (-1.00,0.1042) (-0.98,0.1600) (-0.96,0.2128) (-0.94,0.2608) (-0.92,0.3021) (-0.90,0.3351) (-0.88,0.3584) (-0.86,0.3708) (-0.84,0.3713) (-0.82,0.3593) (-0.80,0.3346) (-0.78,0.2974) (-0.76,0.2482) (-0.74,0.1879) (-0.72,0.1180) (-0.70,0.0401) (-0.68,-0.0438) (-0.66,-0.1313) (-0.64,-0.2198) (-0.62,-0.3065) (-0.60,-0.3886) (-0.58,-0.4630) (-0.56,-0.5270) (-0.54,-0.5777) (-0.52,-0.6125) (-0.50,-0.6290) (-0.48,-0.6253) (-0.46,-0.5998) (-0.44,-0.5512) (-0.42,-0.4789) (-0.40,-0.3828) (-0.38,-0.2632) (-0.36,-0.1212) (-0.34,0.0418) (-0.32,0.2237) (-0.30,0.4219) (-0.28,0.6336) (-0.26,0.8552) (-0.24,1.0831) (-0.22,1.3133) (-0.20,1.5418) (-0.18,1.7643) (-0.16,1.9769) (-0.14,2.1753) (-0.12,2.3559) (-0.10,2.5152) (-0.08,2.6500) (-0.06,2.7578) (-0.04,2.8363) (-0.02,2.8840) (0.00,2.9000) (0.02,2.8840) (0.04,2.8363) (0.06,2.7578) (0.08,2.6500) (0.10,2.5152) (0.12,2.3559) (0.14,2.1753) (0.16,1.9769) (0.18,1.7643) (0.20,1.5418) (0.22,1.3133) (0.24,1.0831) (0.26,0.8552) (0.28,0.6336) (0.30,0.4219) (0.32,0.2237) (0.34,0.0418) (0.36,-0.1212) (0.38,-0.2632) (0.40,-0.3828) (0.42,-0.4789) (0.44,-0.5512) (0.46,-0.5998) (0.48,-0.6253) (0.50,-0.6290) (0.52,-0.6125) (0.54,-0.5777) (0.56,-0.5270) (0.58,-0.4630) (0.60,-0.3886) (0.62,-0.3065) (0.64,-0.2198) (0.66,-0.1313) (0.68,-0.0438) (0.70,0.0401) (0.72,0.1180) (0.74,0.1879) (0.76,0.2482) (0.78,0.2974) (0.80,0.3346) (0.82,0.3593) (0.84,0.3713) (0.86,0.3708) (0.88,0.3584) (0.90,0.3351) (0.92,0.3021) (0.94,0.2608) (0.96,0.2128) (0.98,0.1600) (1.00,0.1042) (1.02,0.0472) (1.04,-0.0092) (1.06,-0.0630) (1.08,-0.1129) (1.10,-0.1574) (1.12,-0.1952) (1.14,-0.2254) (1.16,-0.2474) (1.18,-0.2607) (1.20,-0.2652) (1.22,-0.2611) (1.24,-0.2488) (1.26,-0.2289) (1.28,-0.2023) (1.30,-0.1700) (1.32,-0.1333) (1.34,-0.0935) (1.36,-0.0518) (1.38,-0.0097) (1.40,0.0315) (1.42,0.0706) (1.44,0.1063) (1.46,0.1377) (1.48,0.1638) (1.50,0.1840) (1.52,0.1979) (1.54,0.2051) (1.56,0.2056) (1.58,0.1995) (1.60,0.1873) (1.62,0.1695) (1.64,0.1467) (1.66,0.1198) (1.68,0.0898) (1.70,0.0576) (1.72,0.0244) (1.74,-0.0088) (1.76,-0.0410) (1.78,-0.0712) (1.80,-0.0985) (1.82,-0.1221) (1.84,-0.1413) (1.86,-0.1557) (1.88,-0.1648) (1.90,-0.1686) (1.92,-0.1671) (1.94,-0.1603) (1.96,-0.1487) (1.98,-0.1327) (2.00,-0.1128) (2.02,-0.0898) (2.04,-0.0645) (2.06,-0.0376) (2.08,-0.0101) (2.10,0.0172) (2.12,0.0435) (2.14,0.0679) (2.16,0.0897) (2.18,0.1084) (2.20,0.1234) (2.22,0.1343) (2.24,0.1409) (2.26,0.1430) (2.28,0.1406) (2.30,0.1340) (2.32,0.1234) (2.34,0.1091) (2.36,0.0918) (2.38,0.0719) (2.40,0.0502) (2.42,0.0273) (2.44,0.0039) (2.46,-0.0192) (2.48,-0.0413) (2.50,-0.0619) (2.52,-0.0802) (2.54,-0.0958) (2.56,-0.1083) (2.58,-0.1173) (2.60,-0.1226) (2.62,-0.1241) (2.64,-0.1219) (2.66,-0.1160) (2.68,-0.1067) (2.70,-0.0944) (2.72,-0.0794) (2.74,-0.0623) (2.76,-0.0435) (2.78,-0.0237) (2.80,-0.0035) (2.82,0.0165) (2.84,0.0358) (2.86,0.0537) (2.88,0.0698) (2.90,0.0836) (2.92,0.0947) (2.94,0.1029) (2.96,0.1080) (2.98,0.1098) (3.00,0.1083)};
  \addlegendentry{$N=40$}
\end{axis}
\end{tikzpicture}
\caption{The truncated completeness sum $K_N(x,y)=\sum_{n=0}^{N}\psi_n(x)\,
\psi_n(y)$ of \eqref{L11:eq:hermite-complete}, for $y=0$. As $N$ grows the
peak at $x=y$ becomes higher (as $\sqrt{2N}/\pi$) and narrower, while the
area under the curve tends to~1: $K_N(x,y)\to\delta(x-y)$.}
\label{L11:fig:kernel}
\end{figure}
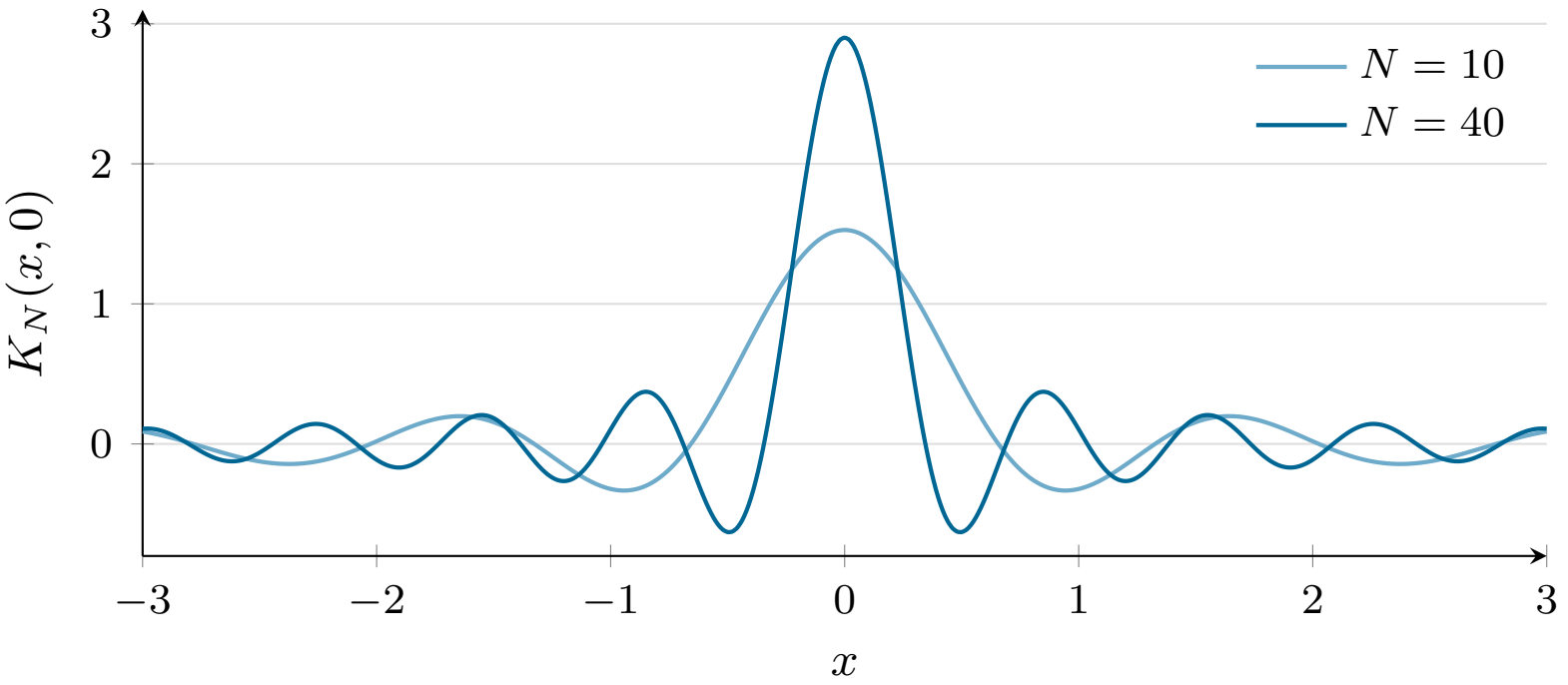

The quantities $d_0\,g(x_\lambda)$ are found by imposing the normalization
condition
\begin{equation*}
  \langle x_\lambda|y_\lambda\rangle = \delta(x_\lambda-y_\lambda)
  \quad\Longleftrightarrow\quad
  \sum_{n=0}^{\infty}\langle x_\lambda|n\rangle\langle n|y_\lambda\rangle
  = \delta(x_\lambda-y_\lambda) ,
\end{equation*}
where $|y_\lambda\rangle$ is another eigenstate of the same $\hat
X(\lambda)$. With \eqref{L11:eq:nx-d0} and $\langle x_\lambda|n\rangle=
\langle n|x_\lambda\rangle^*$ (the Hermite polynomials are real),
\begin{equation*}
  \sum_{n=0}^{\infty}e^{-in\lambda}\,d_0^*\,g^*(x_\lambda)\,
  \frac{H_n(x_\lambda)}{\sqrt{2^n\,n!}}\;e^{in\lambda}\,d_0\,g(y_\lambda)\,
  \frac{H_n(y_\lambda)}{\sqrt{2^n\,n!}} = \delta(x_\lambda-y_\lambda) ,
\end{equation*}
that is
\begin{equation}\label{L11:eq:norm}
  |d_0|^2\sum_{n=0}^{\infty}g^*(x_\lambda)\,\frac{H_n(x_\lambda)\,
  H_n(y_\lambda)}{2^n\,n!}\,g(y_\lambda) = \delta(x_\lambda-y_\lambda) .
\end{equation}
The phases $e^{\pm in\lambda}$ cancel: the normalization is the same for all
$\lambda$. Now, we remind that the Hermite functions are complete, that is
\begin{equation}\label{L11:eq:hermite-complete}
  \frac{1}{\sqrt\pi}\sum_{n=0}^{\infty}\frac{H_n(x)\,e^{-x^2/2}\,H_n(y)\,
  e^{-y^2/2}}{2^n\,n!} = \delta(x-y) .
\end{equation}
In terms of the normalized Hermite functions of Lecture~1 (with $q_0=1$),
\begin{equation}\label{L11:eq:psin}
  \psi_n(x) = \frac{1}{\pi^{1/4}}\,\frac{1}{\sqrt{2^n\,n!}}\,e^{-x^2/2}
  H_n(x) ,
\end{equation}
\cref{L11:eq:hermite-complete} reads $\sum_n\psi_n(x)\,\psi_n(y)=\delta(x-y)$.
The factor $1/(2^n\,n!)$ is essential: it comes from the normalization
$\int e^{-x^2}H_n^2(x)\,\dd x=2^n\,n!\sqrt\pi$, which we shall use in the
next section. \Cref{L11:fig:kernel} shows how the truncated sum approaches
the $\delta$ function.

\origpage{7}
Comparing \eqref{L11:eq:norm} with \eqref{L11:eq:hermite-complete} we infer
that
\begin{subequations}\label{L11:eq:d0g}
\begin{align}
  d_0 &= \frac{1}{\pi^{1/4}} , \label{L11:eq:d0}\\
  g(x_\lambda) &= \exp\Bigl(-\frac{x_\lambda^2}{2}\Bigr) . \label{L11:eq:g}
\end{align}
\end{subequations}
\begin{remark}
Strictly speaking, since $\delta(x-y)$ vanishes for $x\neq y$, the
comparison fixes only the modulus, $|d_0\,g(x)|^2=\pi^{-1/2}e^{-x^2}$: each
eigenvector is defined up to its own phase factor $e^{i\theta(x)}$, as any
eigenvector is. \Cref{L11:eq:d0g} is the natural choice, which makes
$\langle0|x_\lambda\rangle$ real and positive. With this choice the
coefficients for $\lambda=0$ are the real wave functions $\langle x|n\rangle
=\psi_n(x)$ of Lecture~1.
\end{remark}

So, eventually, we have found that:
\begin{equation}\label{L11:eq:nx}
  \langle n|x_\lambda\rangle = \frac{1}{\pi^{1/4}}\,\frac{1}{\sqrt{2^n\,n!}}
  \exp\Bigl(-\frac{x_\lambda^2}{2}\Bigr)H_n(x_\lambda)\,e^{in\lambda}
  , \qquad (n=0,1,2,\dots) ,
\end{equation}
that is, $\langle n|x_\lambda\rangle=e^{in\lambda}\,\psi_n(x_\lambda)$.

For completeness, let us show that \eqref{L11:eq:rec-a} becomes an
identity:
\begin{align*}
  c_1(x_\lambda) = \sqrt2\,x_\lambda\,c_0(x_\lambda)
  &\quad\Longleftrightarrow\quad
  g(x_\lambda)\,d_1H_1(x_\lambda) = \sqrt2\,x_\lambda\,g(x_\lambda)\,d_0
  H_0(x_\lambda) ,
\end{align*}
and since $d_1=d_0/\sqrt2$ by \eqref{L11:eq:dn},
\begin{equation*}
  \frac{d_0}{\sqrt2}\,H_1(x_\lambda) = \sqrt2\,x_\lambda\,d_0\,H_0(x_\lambda)
  \quad\Longleftrightarrow\quad
  H_1(x_\lambda)-2x_\lambda H_0(x_\lambda) = 0 ,
\end{equation*}
which is a trivial identity, being $H_1(x)=2x$ and $H_0(x)=1$.
In other words, \eqref{L11:eq:rec-a} is the case $n=0$ of the Hermite
recursion \eqref{L11:eq:hermite-rec}, whose middle term $2nH_{n-1}$ vanishes
for $n=0$.

Finally, $\sum_n|\langle n|x_\lambda\rangle|^2=\sum_n\psi_n^2(x_\lambda)$ is
the value at $y=x$ of the left-hand side of
\eqref{L11:eq:hermite-complete}, which diverges: the peak in
\cref{L11:fig:kernel} grows without bound. So $|x_\lambda\rangle$ is not a
normalizable vector, but, as anticipated, an improper eigenvector
normalized to a $\delta$ function, like the position eigenstates.

\section{Completeness}\label{L11:sec:completeness}
\origpage{8}
Now we show that the $|x_\lambda\rangle$ form a complete basis, that is
\begin{equation}\label{L11:eq:complete}
  \int_{\R}|x_\lambda\rangle\langle x_\lambda|\,\dd x_\lambda = \Id .
\end{equation}
Let
\begin{equation*}
  \hat W = \int_{\R}|x_\lambda\rangle\langle x_\lambda|\,\dd x_\lambda ;
\end{equation*}
then
\begin{equation*}
  W_{nm} \equiv \langle n|\hat W|m\rangle
  = \int_{\R}\langle n|x_\lambda\rangle\langle x_\lambda|m\rangle\,
    \dd x_\lambda ,
\end{equation*}
that is, by \eqref{L11:eq:nx},
\begin{align*}
  W_{nm} &= \int_{\R}\frac{1}{\sqrt\pi}\,\frac{1}{\sqrt{2^{n+m}\,n!\,m!}}\,
   e^{i(n-m)\lambda}\,e^{-x_\lambda^2}H_n(x_\lambda)H_m(x_\lambda)\,
   \dd x_\lambda\\
  &= e^{i(n-m)\lambda}\,\frac{1}{\sqrt\pi}\,\frac{1}{\sqrt{2^{n+m}\,n!\,m!}}
   \underbrace{\int_{\R}e^{-x_\lambda^2}H_n(x_\lambda)H_m(x_\lambda)\,
   \dd x_\lambda}_{=\,n!\,2^n\sqrt\pi\,\delta_{nm}}
   = \delta_{nm} .
\end{align*}
That is,
\begin{equation*}
  \langle n|\Bigl(\int_{\R}|x_\lambda\rangle\langle x_\lambda|\,\dd x_\lambda
  \Bigr)|m\rangle = \delta_{nm} = \langle n|m\rangle = \langle n|\Id|m\rangle ,
\end{equation*}
and, since an operator is determined by its matrix elements in a basis,
\eqref{L11:eq:complete} follows. \qed
\begin{remark}
Note the duality between the two calculations. The orthonormality of the
eigenstates, $\langle x_\lambda|y_\lambda\rangle=\delta(x_\lambda-
y_\lambda)$, is equivalent to the \emph{completeness}
\eqref{L11:eq:hermite-complete} of the Hermite functions, while the
completeness \eqref{L11:eq:complete} of the eigenstates is equivalent to the
\emph{orthogonality} of the Hermite polynomials. The array $\langle n|
x_\lambda\rangle$, with one discrete and one continuous index, plays the
role of a unitary matrix connecting the orthonormal basis $\{|n\rangle\}$
with the $\delta$-normalized basis $\{|x_\lambda\rangle\}$.
\end{remark}

\section{The eigenstates in closed form}\label{L11:sec:closed}
\origpage{9}
Using the generating function of the Hermite polynomials (Lecture~1),
\begin{equation}\label{L11:eq:genfun}
  \exp\bigl(-t^2+2tx\bigr) = \sum_{n=0}^{\infty}\frac{H_n(x)}{n!}\,t^n ,
\end{equation}
we can rewrite, with $|n\rangle=(\ad)^n|0\rangle/\sqrt{n!}$ and
\eqref{L11:eq:nx},
\begin{align*}
  |x_\lambda\rangle &= \sum_{n=0}^{\infty}|n\rangle\langle n|x_\lambda\rangle
   = \sum_{n=0}^{\infty}\langle n|x_\lambda\rangle\,\frac{(\ad)^n}{\sqrt{n!}}
     \,|0\rangle\\
  &= \frac{e^{-x_\lambda^2/2}}{\pi^{1/4}}\sum_{n=0}^{\infty}
     \frac{H_n(x_\lambda)}{n!}\Bigl(\frac{e^{i\lambda}\ad}{\sqrt2}\Bigr)^n
     |0\rangle\\
  &= \frac{e^{-x_\lambda^2/2}}{\pi^{1/4}}\exp\Bigl[-\frac{e^{2i\lambda}
     (\ad)^2}{2}+\frac{2\,e^{i\lambda}\ad}{\sqrt2}\,x_\lambda\Bigr]|0\rangle ,
\end{align*}
where we used \eqref{L11:eq:genfun} with $t=e^{i\lambda}\ad/\sqrt2$.
(This is legitimate because only powers of the single operator $\ad$
appear, which commute with each other: the series in $t$ is the same as for
a number.) So
\begin{equation}\label{L11:eq:x-closed}
  |x_\lambda\rangle = \frac{1}{\pi^{1/4}}\exp\Bigl[-\frac{x_\lambda^2}{2}
  -\frac{e^{2i\lambda}}{2}\,(\ad)^2+\sqrt2\,x_\lambda\,e^{i\lambda}\ad\Bigr]
  |0\rangle .
\end{equation}
This coincides with the eigenstate of the rotated quadrature $\hat
X_\varphi$ found in Lecture~10 with the IWOP technique, for $\varphi=
2\lambda$: the same state, by a completely different route. It can
also be obtained from the position eigenstate in one line, by the rotation
$|x_\lambda\rangle=e^{i\lambda\hat n}|x\rangle$ (\cref{L11:ex:rotation}).

From this we can obtain the eigenstates of both the position operator
\begin{equation*}
  \hat Q = q_0\,\frac{\ah+\ad}{\sqrt2} = q_0\,\hat X(0)
\end{equation*}
and the momentum operator
\begin{equation*}
  \hat P = p_0\,\frac{e^{-i\pi/2}\ah-e^{-i\pi/2}\ad}{\sqrt2}
  = p_0\,\frac{e^{-i\pi/2}\ah+e^{i\pi/2}\ad}{\sqrt2}
  = p_0\,\hat X(\pi/2) .
\end{equation*}
\origpage{10}
So,
\begin{equation*}
  \frac{\hat Q}{q_0} = \hat X(0) \equiv \hat X ,
  \qquad\text{such that}\qquad \hat X|x\rangle = x\,|x\rangle ,
\end{equation*}
where
\begin{equation}\label{L11:eq:x-state}
  |x\rangle = \frac{1}{\pi^{1/4}}\exp\Bigl[-\frac{x^2}{2}-\frac12(\ad)^2
  +\sqrt2\,x\,\ad\Bigr]|0\rangle .
\end{equation}
Similarly,
\begin{equation*}
  \frac{\hat P}{p_0} = \hat X(\pi/2) :
  \qquad \frac{\hat P}{p_0}\,|p\rangle = p\,|p\rangle ,
\end{equation*}
where
\begin{equation}\label{L11:eq:p-state}
  |p\rangle = \frac{1}{\pi^{1/4}}\exp\Bigl[-\frac{p^2}{2}+\frac12(\ad)^2
  +\sqrt2\,i\,p\,\ad\Bigr]|0\rangle .
\end{equation}
These are the position eigenstate of Lectures~1 and~9 and the momentum
eigenstate of the exercise on momentum eigenstates of Lecture~9, here
obtained in one stroke from \eqref{L11:eq:x-closed} with $e^{i\lambda}=1$
and with $e^{i\lambda}=i$, $e^{2i\lambda}=-1$. By \eqref{L11:eq:nx}, their
number-state components are $\langle n|x\rangle=\psi_n(x)$ and $\langle n|p
\rangle=i^n\psi_n(p)$; from these, Mehler's formula of Lecture~1 gives the
familiar overlap $\langle x|p\rangle=e^{ixp}/\sqrt{2\pi}$
(\cref{L11:ex:fourier}).

\section{Restoring the dimensions}\label{L11:sec:dimensions}
\origpage{11}
To restore the dimensions we note that
\begin{equation*}
  \hat X|x\rangle = x\,|x\rangle
\end{equation*}
is completely dimensionless. Multiplying by $q_0$,
\begin{equation*}
  \underbrace{q_0\hat X}_{=\,\hat Q}|x\rangle
  = \underbrace{q_0\,x}_{\equiv\,q}|x\rangle
  \quad\Longleftrightarrow\quad \hat Q|x\rangle = q\,|x\rangle .
\end{equation*}
But we rewrite $|x\rangle$ as ($x=q/q_0$)
\begin{equation}\label{L11:eq:x-dim}
  |x\rangle = \frac{1}{\pi^{1/4}}\exp\Bigl[-\frac{q^2}{2q_0^2}
  -\frac12(\ad)^2+\frac{\sqrt2}{q_0}\,q\,\ad\Bigr]|0\rangle ,
\end{equation}
where (first lecture)
\begin{equation*}
  q_0 = \sqrt{\frac{\hbar}{m\omega}} , \qquad p_0 = \sqrt{m\omega\hbar} ,
\end{equation*}
although any pair of constants $(q_0,p_0)$ such that
\begin{equation*}
  q_0\,p_0 = \hbar
\end{equation*}
could work fine.
(Only this product enters the commutation relation $[\hat X,\hat Y]=i\hbar/
(q_0p_0)$, which must equal $i$. For a material oscillator the choice of
Lecture~1 also makes the Hamiltonian $\frac12\hbar\omega(\hat X^2+\hat Y^2)$;
for a mode of the electromagnetic field the natural scales follow from the
mode normalization.)

Similarly, for the momentum eigenstates,
\begin{equation*}
  \hat P|p\rangle = \underbrace{p\,p_0}_{\equiv\,P}|p\rangle ,
  \qquad [P]=[p_0]=\text{momentum} ,
  \qquad p=\frac{P}{p_0} ,
\end{equation*}
with
\begin{equation}\label{L11:eq:p-dim}
  |p\rangle = \frac{1}{\pi^{1/4}}\exp\Bigl[-\frac{P^2}{2p_0^2}
  +\frac12(\ad)^2+i\sqrt2\,\frac{P}{p_0}\,\ad\Bigr]|0\rangle .
\end{equation}

\origpage{12}
However, while $|x\rangle$ and $|p\rangle$ are dimensionless, we have a
constraint given by the completeness relation. If $\hat Q|q\rangle=q|q
\rangle$ and $\hat P|P\rangle=P|P\rangle$, then
\begin{equation*}
  \int\dd q\;|q\rangle\langle q| = \Id = \int\dd P\;|P\rangle\langle P| .
\end{equation*}
Since $[\dd q]=L$ and $[\dd P]=\text{momentum}$, then
\begin{equation*}
  \bigl[|q\rangle\bigr] = \frac{1}{\sqrt L} , \qquad
  \bigl[|P\rangle\bigr] = \frac{1}{\sqrt{\text{momentum}}} ,
\end{equation*}
while $[|x\rangle]=1=[|p\rangle]$. Then we define
\begin{equation}\label{L11:eq:q-def}
  |q\rangle = \frac{|x\rangle}{\sqrt{q_0}} , \qquad
  |P\rangle = \frac{|p\rangle}{\sqrt{p_0}} ,
\end{equation}
so that
\begin{equation*}
  \Id = \int\dd x\;|x\rangle\langle x|
  = \int\dd(q_0x)\,\frac{|x\rangle}{\sqrt{q_0}}\,\frac{\langle x|}{\sqrt{q_0}}
  = \int\dd q\;|q\rangle\langle q| .
\end{equation*}
Moreover
\begin{equation*}
  \langle q|q'\rangle = \frac{1}{q_0}\,\langle x|x'\rangle
  = \frac{1}{q_0}\,\delta(x-x') = \delta(q_0x-q_0x') = \delta(q-q') .
  \qquad\qed
\end{equation*}
Explicitly,
\begin{equation}\label{L11:eq:q-state}
  |q\rangle = \frac{1}{(\pi q_0^2)^{1/4}}\exp\Bigl[-\frac{q^2}{2q_0^2}
  -\frac12(\ad)^2+\frac{\sqrt2}{q_0}\,q\,\ad\Bigr]|0\rangle ,
\end{equation}
which is the position eigenstate of Lecture~1. Its number-state components
$\langle q|n\rangle=\psi_n(q/q_0)/\sqrt{q_0}$ reproduce the wave functions
of the harmonic oscillator of Lecture~1, including the factor
$(\pi q_0^2)^{-1/4}$, and the familiar overlap becomes $\langle q|P\rangle=
e^{iqP/\hbar}/\sqrt{2\pi\hbar}$ (\cref{L11:ex:dimensions}).

\section{Exercises}\label{L11:sec:exercises}
\ifsolutions
Solutions are given in \cref{L11:sec:solutions}.
\fi

\begin{exercise}[Quadratures and rotations]\label{L11:ex:rotation}
\begin{enumerate}[label=(\alph*)]
\item Prove \eqref{L11:eq:Xl-XY} and \eqref{L11:eq:canonical}.
\item Prove \eqref{L11:eq:rotation}. Deduce that $e^{i\lambda\hat n}|x
  \rangle$ is an eigenstate of $\hat X(\lambda)$ with eigenvalue $x$, and
  obtain \eqref{L11:eq:nx} and \eqref{L11:eq:x-closed} from
  \eqref{L11:eq:x-state} in a few lines.
\item Show that $\hat X(\lambda+\pi)=-\hat X(\lambda)$ and, using the
  parity of the Hermite functions, that $|x\rangle_{\lambda+\pi}=
  |{-x}\rangle_\lambda$, where $|x\rangle_\lambda$ denotes the eigenstate of
  $\hat X(\lambda)$ with eigenvalue $x$. Why is it enough to consider
  $0\leq\lambda<\pi$?
\end{enumerate}
\end{exercise}

\begin{exercise}[Solving the recurrence directly]\label{L11:ex:recursion}
Starting from $c_0$, compute $c_1$, $c_2$ and $c_3$ from \eqref{L11:eq:rec}
and check that they agree with \eqref{L11:eq:ansatz} and \eqref{L11:eq:dn},
with $H_2(x)=4x^2-2$ and $H_3(x)=8x^3-12x$.
\end{exercise}

\begin{exercise}[Fourier and fractional Fourier transforms]
\label{L11:ex:fourier}
\begin{enumerate}[label=(\alph*)]
\item Using $\langle x|n\rangle=\psi_n(x)$, $\langle n|p\rangle=i^n\psi_n(p)$
  and Mehler's formula of Lecture~1 with $t\to i$ (as a limit from
  $|t|<1$), show that $\langle x|p\rangle=e^{ixp}/\sqrt{2\pi}$.
\item More generally, let $0<\theta<\pi$. Show that the overlap between a
  position eigenstate and an eigenstate of $\hat X(\theta)$ is
  \begin{equation*}
    \langle x|y\rangle_\theta
    = \frac{e^{i(\pi/2-\theta)/2}}{\sqrt{2\pi\sin\theta}}\,
    \exp\Bigl\{\frac{i\,[2xy-(x^2+y^2)\cos\theta]}{2\sin\theta}\Bigr\} ,
  \end{equation*}
  where $|y\rangle_\theta$ is the eigenstate of $\hat X(\theta)$ with
  eigenvalue $y$. This is the kernel of the \emph{fractional Fourier
  transform} of order $\theta$ \citep{Namias1980}: the wave function of a
  state in the $\hat X(\theta)$ representation is the fractional Fourier
  transform of its position wave function.
\end{enumerate}
\end{exercise}

\begin{exercise}[Homodyne distributions of a coherent state]
\label{L11:ex:homodyne}
Let $|\alpha\rangle$ be a coherent state. Using $|x_\lambda\rangle=
e^{i\lambda\hat n}|x\rangle$ and $e^{-i\lambda\hat n}|\alpha\rangle=
|\alpha e^{-i\lambda}\rangle$, show that the probability density of the
quadrature $\hat X(\lambda)$ is
\begin{equation*}
  P_\lambda(x) = |\langle x_\lambda|\alpha\rangle|^2
  = \frac{1}{\sqrt\pi}\exp\Bigl\{-\bigl[x-\sqrt2\,|\alpha|\cos(\lambda-
  \arg\alpha)\bigr]^2\Bigr\} .
\end{equation*}
Discuss how the mean and the variance depend on the local-oscillator phase
$\lambda$.
\end{exercise}

\begin{exercise}[Physical dimensions]\label{L11:ex:dimensions}
Using \eqref{L11:eq:q-def}, show that
\begin{equation*}
  \langle q|n\rangle = \frac{1}{\sqrt{q_0}}\,\psi_n\Bigl(\frac{q}{q_0}\Bigr)
  , \qquad
  \langle q|P\rangle = \frac{e^{iqP/\hbar}}{\sqrt{2\pi\hbar}} ,
\end{equation*}
and that $\int\dd P\,|P\rangle\langle P|=\Id$ and $\langle P|P'\rangle=
\delta(P-P')$. Where does the condition $q_0p_0=\hbar$ enter?
\end{exercise}

\ifsolutions
\section{Solutions to the exercises}\label{L11:sec:solutions}

\paragraph{Exercise~\ref*{L11:ex:rotation}.}
(a)~With $\ah=(\hat X+i\hat Y)/\sqrt2$ and $\ad=(\hat X-i\hat Y)/\sqrt2$,
\begin{equation*}
  \ah\,e^{-i\lambda}+\ad\,e^{i\lambda}
  = \frac{\hat X\,(e^{-i\lambda}+e^{i\lambda})+i\hat Y\,(e^{-i\lambda}-
    e^{i\lambda})}{\sqrt2}
  = \sqrt2\,(\hat X\cos\lambda+\hat Y\sin\lambda) ,
\end{equation*}
which gives \eqref{L11:eq:Xl-XY}. Then $\hat X(\lambda+\pi/2)=-\hat X\sin
\lambda+\hat Y\cos\lambda$ and, with $[\hat X,\hat Y]=i$,
$[\hat X(\lambda),\hat X(\lambda+\pi/2)]=\cos^2\lambda\,[\hat X,\hat Y]-
\sin^2\lambda\,[\hat Y,\hat X]=i$.

(b)~From $[\hat n,\ah]=-\ah$ and $[\hat n,\ad]=\ad$ (Lecture~3), the
operator expansion theorem gives $e^{i\lambda\hat n}\ah\,e^{-i\lambda\hat n}
=e^{-i\lambda}\ah$ and $e^{i\lambda\hat n}\ad e^{-i\lambda\hat n}=
e^{i\lambda}\ad$; hence \eqref{L11:eq:rotation}. Then
\begin{equation*}
  \hat X(\lambda)\,e^{i\lambda\hat n}|x\rangle
  = e^{i\lambda\hat n}\hat X\,e^{-i\lambda\hat n}e^{i\lambda\hat n}|x\rangle
  = e^{i\lambda\hat n}\hat X|x\rangle = x\,e^{i\lambda\hat n}|x\rangle .
\end{equation*}
Since $\hat n|n\rangle=n|n\rangle$, $\langle n|e^{i\lambda\hat n}|x\rangle=
e^{in\lambda}\langle n|x\rangle=e^{in\lambda}\psi_n(x)$, which is
\eqref{L11:eq:nx}. Moreover, $e^{i\lambda\hat n}f(\ad)e^{-i\lambda\hat n}=
f(e^{i\lambda}\ad)$ and $e^{-i\lambda\hat n}|0\rangle=|0\rangle$, so that
$e^{i\lambda\hat n}f(\ad)|0\rangle=f(e^{i\lambda}\ad)|0\rangle$: replacing
$\ad$ by $e^{i\lambda}\ad$ in \eqref{L11:eq:x-state} gives
\eqref{L11:eq:x-closed}.

(c)~$\hat X(\lambda+\pi)=-\hat X(\lambda)$ is evident from
\eqref{L11:eq:Xl}. By \eqref{L11:eq:nx}, $\langle n|x\rangle_{\lambda+\pi}=
e^{in(\lambda+\pi)}\psi_n(x)=e^{in\lambda}(-1)^n\psi_n(x)=e^{in\lambda}
\psi_n(-x)=\langle n|{-x}\rangle_\lambda$, because $H_n(-x)=(-1)^nH_n(x)$.
So $\hat X(\lambda+\pi)$ has the same eigenstates as $\hat X(\lambda)$, with
opposite eigenvalues, and the distributions of $\hat X(\lambda)$ for
$\lambda\in[0,\pi)$ already contain all the information. This is why
homodyne tomography scans the local-oscillator phase over an interval of
length $\pi$.

\paragraph{Exercise~\ref*{L11:ex:recursion}.}
From \eqref{L11:eq:rec}, $c_1=\sqrt2\,x\,c_0$ and $c_{n+1}=(\sqrt2\,x\,
c_n-\sqrt n\,c_{n-1})/\sqrt{n+1}$. Hence
\begin{equation*}
  c_2 = \frac{2x^2-1}{\sqrt2}\,c_0 , \qquad
  c_3 = \frac{\sqrt2\,x\,c_2-\sqrt2\,c_1}{\sqrt3}
      = \frac{2x^3-3x}{\sqrt3}\,c_0 .
\end{equation*}
On the other hand, with $c_0=g\,d_0$ and $d_n=d_0/\sqrt{2^n\,n!}$:
$d_1H_1=d_0\,2x/\sqrt2=\sqrt2\,x\,d_0$, $d_2H_2=d_0(4x^2-2)/\sqrt8=d_0(2x^2-
1)/\sqrt2$ and $d_3H_3=d_0(8x^3-12x)/\sqrt{48}=d_0(2x^3-3x)/\sqrt3$, in
agreement.

\paragraph{Exercise~\ref*{L11:ex:fourier}.}
(a)~Inserting $\sum_n|n\rangle\langle n|=\Id$ and using \eqref{L11:eq:psin},
\begin{equation*}
  \langle x|p\rangle = \sum_{n=0}^{\infty}\psi_n(x)\,i^n\,\psi_n(p)
  = \frac{e^{-(x^2+p^2)/2}}{\sqrt\pi}\sum_{n=0}^{\infty}
    \frac{H_n(x)H_n(p)}{2^n\,n!}\,t^n\Big|_{t=i} .
\end{equation*}
Mehler's formula with $t^2=-1$ gives $(1-t^2)^{-1/2}=1/\sqrt2$ and the
exponent $[2xp\,i+(x^2+p^2)]/2$, so that $\langle x|p\rangle=
(2\pi)^{-1/2}e^{ixp}$. (On $|t|=1$ the series converges only in the sense of
distributions; the result is the limit $t=ri$, $r\to1^-$, as discussed in
Lecture~1.)

(b)~Now $\langle n|y\rangle_\theta=e^{in\theta}\psi_n(y)$, and Mehler's
formula with $t=e^{i\theta}$ gives
\begin{equation*}
  \langle x|y\rangle_\theta = \frac{1}{\sqrt{\pi(1-t^2)}}\,
  \exp\Bigl[\frac{2xyt-\frac12(x^2+y^2)(1+t^2)}{1-t^2}\Bigr] .
\end{equation*}
With $1-t^2=-2i\,e^{i\theta}\sin\theta=2\sin\theta\,e^{i(\theta-\pi/2)}$ and
$1+t^2=2e^{i\theta}\cos\theta$, the exponent becomes $i[2xy-(x^2+y^2)\cos
\theta]/(2\sin\theta)$. For $|t|<1$ the real part of $1-t^2$ is positive, so
the principal square root is the correct branch; since $|\theta-\pi/2|<
\pi/2$, it gives $\sqrt{1-t^2}=\sqrt{2\sin\theta}\,e^{i(\theta-\pi/2)/2}$,
i.e.\ the prefactor $e^{i(\pi/2-\theta)/2}/\sqrt{2\pi\sin\theta}$. For $\theta=\pi/2$
this reduces to (a).

\paragraph{Exercise~\ref*{L11:ex:homodyne}.}
Since $|x_\lambda\rangle=e^{i\lambda\hat n}|x\rangle$, $\langle x_\lambda|=
\langle x|e^{-i\lambda\hat n}$. With $|\alpha\rangle=e^{-|\alpha|^2/2}
e^{\alpha\ad}|0\rangle$ and Exercise~\ref*{L11:ex:rotation}(b),
$e^{-i\lambda\hat n}|\alpha\rangle=e^{-|\alpha|^2/2}e^{\alpha e^{-i\lambda}
\ad}|0\rangle=|\alpha e^{-i\lambda}\rangle$. So $\langle x_\lambda|\alpha
\rangle=\langle x|\beta\rangle$ with $\beta=\alpha e^{-i\lambda}$, and by
the exercise on the wave function of a coherent state of Lecture~9,
$|\langle x|\beta\rangle|^2=\pi^{-1/2}\exp[-(x-\sqrt2\operatorname{Re}
\beta)^2]$, with $\operatorname{Re}\beta=|\alpha|\cos(\lambda-\arg\alpha)$.
The mean $\langle\hat X(\lambda)\rangle=\sqrt2\,|\alpha|\cos(\lambda-
\arg\alpha)$ oscillates with the local-oscillator phase, like the
corresponding quadrature of a classical field, while the variance
$\frac12$ is the same for all $\lambda$: it is the vacuum noise. A squeezed
state, instead, shows a variance that depends on $\lambda$.

\paragraph{Exercise~\ref*{L11:ex:dimensions}.}
With $x=q/q_0$, $\langle q|n\rangle=\langle x|n\rangle/\sqrt{q_0}=
\psi_n(q/q_0)/\sqrt{q_0}$, which is the wave function of Lecture~1. With
$p=P/p_0$,
\begin{equation*}
  \langle q|P\rangle = \frac{\langle x|p\rangle}{\sqrt{q_0\,p_0}}
  = \frac{e^{ixp}}{\sqrt{2\pi\,q_0p_0}}
  = \frac{e^{iqP/(q_0p_0)}}{\sqrt{2\pi\,q_0p_0}}
  = \frac{e^{iqP/\hbar}}{\sqrt{2\pi\hbar}} ,
\end{equation*}
where $q_0p_0=\hbar$ was used twice. The completeness and the
normalization of $|P\rangle$ follow exactly as for $|q\rangle$, with
$\dd P=p_0\,\dd p$ and $\delta(p-p')/p_0=\delta(P-P')$.
\fi

%
%
%
%
\lecture{12}{Quantum and Classical Random Variables I}
\renewcommand{\origprefix}{p.\,}   
\providecommand{\Hv}{\mathrm{H}}             
\providecommand{\Prob}{\operatorname{prob}}  
\providecommand{\N}{\mathbb{N}}               

\begin{lecturesummary}
Von Neumann's spectral theorem connects expectation values of
self-adjoint operators with expected values of real-valued random
variables. In this lecture and in the next one we present it in Dirac's
bra and ket notation, with an eye to actual calculations, and use it to
compare the use of random variables in classical and quantum mechanics.
This first lecture deals with a single observable. After a review of random variable theory, we show that the
probability density of the random variable associated with a Hermitian
operator $\hat X$ in the state $|\psi\rangle$ is $\langle\psi|\delta(x-\hat X)
|\psi\rangle$, the exact counterpart of the classical formula $f_X(x)=
\langle\delta(x-X)\rangle$. Lecture~13 deals with two or more observables,
with special emphasis on functions of noncommuting operators.
\end{lecturesummary}

\lecturetoc

\section{Introduction}\label{L12:sec:intro}
\origpage{1}
In the teaching of quantum mechanics it is customary to point out the
differences it has with respect to classical mechanics. In contrast, the
similarities between the two mechanics are rarely highlighted, if not
altogether neglected. Nevertheless, such similarities do exist
\citep{Dragoman2004}, and there are no serious pedagogical reasons for
ignoring them. One very important similarity between classical
\origpage{2}
and quantum mechanics concerns the use of random variables. In classical
mechanics random variables typically characterize physical observables that
have given but unknown values. Conversely, in quantum mechanics random
variables describe observables whose values are uncertain. In spite of this
profound conceptual difference, the actual use of random variables is quite
similar in both cases.

The purpose of this lecture and of the next one is to provide for a
constructive discussion on the practical use of random variables in
classical and quantum mechanics, highlighting both similarities and
differences. This presentation should help students clarify some seemingly
murky and bizarre aspects of quantum mechanics. For this purpose we will
use von Neumann's spectral theorem \citep{vonNeumann2018}. A rigorous
mathematical exposition of this theorem is normally not accessible to
undergraduate students, because it requires the knowledge of advanced
techniques from functional analysis \citep{RieszNagy1990}. Therefore, here
we take a pragmatic approach and present the spectral theorem using the
well-known but non-rigorous Dirac's methods \citep{Dirac1958}. The spirit
and level of our presentation strives to conform to that of Sakurai's
excellent book on quantum mechanics \citep{Sakurai1994}. The emphasis is on
concepts and computations, rather than on mathematical rigour
\citep{KronzLupher2021}, and most calculations are presented in
step-by-step detail. As a rule, we leave out the explicit computation of
integrals and, instead of providing references to standard tables of
integrals, we suggest the reader to use Wolfram Mathematica to perform the
calculations \citep{Mathematica2022}.

The structure of this lecture is as follows. We begin in
\cref{L12:sec:prelude} with a propaedeutical exposition of the spectral
theorem for Hermitian matrices of dimension $2\times2$.
\origpage{3}
Then, we continue in \cref{L12:sec:rv} by presenting a few fundamental
concepts and results about random variable theory, which will be used
later. In \cref{L12:sec:results} we rewrite some key results from random
variable theory in a form suitable for showing the connection between
classical and quantum probability distributions. \Cref{L12:sec:examples}
gives two examples in which these results are applied to the sum and the
product of a pair of random variables that follow a normal distribution.
So far the presentation is devoted to the mathematical theory of random
variables only. In \cref{L12:sec:spectral} physics enters, with von
Neumann's celebrated spectral theorem for self-adjoint operators, which
\cref{L12:sec:continuous,L12:sec:discrete} illustrate for operators with
continuous and discrete spectra, respectively. In Lecture~13 we use the
spectral theorem to discuss quantum and classical probability distributions
for two or more observables, compatible and incompatible. There we consider
the sum and the product of two noncommuting operators, introduce the
concept of quasi-probability distributions, and finally reconsider the two
examples of \cref{L12:sec:examples} from a quantum-mechanical perspective.

\section{Prelude: spectral decomposition of \texorpdfstring{$2\times2$}{2x2}
  matrices}\label{L12:sec:prelude}
In a junior-level algebra course students learn that a square matrix can
be written in many different ways. For example, given the matrix
\begin{equation}\label{L12:eq:A}   
  A = \begin{pmatrix} a & b\\ c & d \end{pmatrix} ,
\end{equation}
we can write it in the so-called standard basis as
\begin{equation}\label{L12:eq:A-standard}   
  A = a\begin{pmatrix}1&0\\0&0\end{pmatrix}
    + b\begin{pmatrix}0&1\\0&0\end{pmatrix}
    + c\begin{pmatrix}0&0\\1&0\end{pmatrix}
    + d\begin{pmatrix}0&0\\0&1\end{pmatrix} .
\end{equation}
Alternatively, we could write $A$ in the Pauli matrices basis
\citep{Sakurai1994} as
\begin{align}
  A &= \frac{a+d}{2}\begin{pmatrix}1&0\\0&1\end{pmatrix}
     + \frac{b+c}{2}\begin{pmatrix}0&1\\1&0\end{pmatrix} \notag\\
    &\quad + i\,\frac{b-c}{2}\begin{pmatrix}0&-i\\i&0\end{pmatrix}
     + \frac{a-d}{2}\begin{pmatrix}1&0\\0&-1\end{pmatrix} .
     \label{L12:eq:A-pauli}   
\end{align}

\origpage{4}
There is also a third way to write the matrix $A$ when the latter is
Hermitian, that is when $A=A^\dagger$, where $A^\dagger$ denotes the
Hermitian adjoint of $A$ \citep{HornJohnson1985}. In this case we can find a
set of real eigenvalues $\{a_1,a_2\}$ associated with a set of orthogonal
eigenvectors $\{|a_1\rangle,|a_2\rangle\}$, such that
\begin{equation}\label{L12:eq:eigen2}   
  A|a_i\rangle = a_i|a_i\rangle , \qquad (i=1,2) ,
\end{equation}
with $\langle a_i|a_j\rangle=\delta_{ij}$, $(i,j=1,2)$. For clarity, let us
assume that the eigenvalues are non-degenerate, that is $a_1\neq a_2$. Then
it is a simple linear algebra exercise to verify that $A$ can be written in
the orthogonal projectors basis $\{P_1=|a_1\rangle\langle a_1|,\,P_2=
|a_2\rangle\langle a_2|\}$ as
\begin{equation}\label{L12:eq:spectral2}   
  A = a_1P_1 + a_2P_2 ,
\end{equation}
where $P_i^2=P_i$, $P_iP_j=P_i\,\delta_{ij}$ and $P_1+P_2=I$, with $I$ the
$2\times2$ identity matrix. For example, if
\begin{equation}\label{L12:eq:sigmay}   
  A = \begin{pmatrix}0&-i\\i&0\end{pmatrix} ,
\end{equation}
then $A^2=I$, so that its eigenvalues are $a_1=1$ and $a_2=-1$. It is easy
to verify via a direct calculation that
\begin{equation}\label{L12:eq:sigmay-dec}   
  \begin{pmatrix}0&-i\\i&0\end{pmatrix}
  = (+1)\,\frac12\bigl(I+A\bigr) + (-1)\,\frac12\bigl(I-A\bigr) ,
\end{equation}
where $P_1=(I+A)/2$ and $P_2=(I-A)/2$ are indeed orthogonal projectors
(\cref{L12:ex:pauli}).

\Cref{L12:eq:spectral2} provides the simplest example of the so-called
\emph{spectral decomposition} of a Hermitian matrix. Such a decomposition is
not just a mathematical exercise, but has relevant physical consequences.
For example, suppose $A$ represents the projection of the spin of an
electron along a fixed direction. Let us call $\sigma$ such an observable.
Let us also assume that the electron has been prepared in a quantum state
represented by the normalized vector $|v\rangle$: $\langle v|v\rangle=1$.
Then, if we measure $\sigma$ on a collection of many identically prepared
electrons, its measured mean value $\langle\sigma\rangle_{\text{measured}}$
\origpage{5}
will be given by $\langle\sigma\rangle_{\text{measured}}\approx\langle v|A
|v\rangle$, where
\begin{align}
  \langle v|A|v\rangle &= \langle v|a_1P_1+a_2P_2|v\rangle
   = a_1\langle v|P_1|v\rangle + a_2\langle v|P_2|v\rangle \notag\\
  &= a_1|\langle a_1|v\rangle|^2 + a_2|\langle a_2|v\rangle|^2
   \equiv a_1w_1 + a_2w_2 . \label{L12:eq:mean2}   
\end{align}
All the quantities in \eqref{L12:eq:mean2} have a clear physical meaning:
$a_1$ and $a_2$ are the values that $\sigma$ may take when measured, and
$w_i$ is the relative frequency of occurrence of $a_i$ when several
measurements of $\sigma$ are made. This interpretation makes sense because
by definition the $w_i=|\langle a_i|v\rangle|^2$ are nonnegative and add
to~1:
\begin{equation}\label{L12:eq:w-sum}   
  w_1+w_2 = \langle v|P_1|v\rangle + \langle v|P_2|v\rangle
  = \langle v|P_1+P_2|v\rangle = \langle v|v\rangle = 1 .
\end{equation}
Therefore, we may infer that $w_i$ gives the probability that a measurement
of $\sigma$ yields the value $a_i$. Thus, the importance of the spectral
decomposition \eqref{L12:eq:spectral2} over the other ways of writing the
matrix $A$ lies in the fact that it provides both the values of the
observable represented by $A$, and the probability that each of these
values occurs when the observable is measured.

\begin{figure}[t]
\centering
\begin{tikzpicture}
\begin{axis}[
    width=0.8\linewidth, height=4.4cm,
    xmin=-2.5, xmax=2.5, ymin=-0.05, ymax=1.15,
    xtick={-1,1}, xticklabels={$a_1$,$a_2$},
    ytick={0,0.3,1}, yticklabels={$0$,$w_1$,$1$},
    xlabel={$\lambda$}, ylabel={$\langle v|E_A(\lambda)|v\rangle$},
    axis lines=left, tick style={gray},
    every axis label/.style={font=\small},
    ticklabel style={font=\footnotesize},
    ymajorgrids, grid style={gray!25}, clip=false]
  \addplot[very thick, MidnightBlue] coordinates {(-2.5,0) (-1,0)};
  \addplot[very thick, MidnightBlue] coordinates {(-1,0.3) (1,0.3)};
  \addplot[very thick, MidnightBlue] coordinates {(1,1) (2.5,1)};
  \addplot[dashed, MidnightBlue!50] coordinates {(-1,0) (-1,0.3)};
  \addplot[dashed, MidnightBlue!50] coordinates {(1,0.3) (1,1)};
  \addplot[only marks, mark=*, mark size=2pt, MidnightBlue]
     coordinates {(-1,0.3) (1,1)};
  \addplot[only marks, mark=*, mark size=2pt, fill=white,
           draw=MidnightBlue] coordinates {(-1,0) (1,0.3)};
  \node[font=\footnotesize, anchor=west] at (axis cs:1.05,0.65)
       {jump $w_2$};
\end{axis}
\end{tikzpicture}
\caption{The spectral family \eqref{L12:eq:EA} of a $2\times2$ Hermitian
matrix in a state $|v\rangle$ (here $w_1=0.3$). With $\Hv(0)=1$ the
staircase is continuous from the right (filled dots): it is the cumulative
distribution function of a random variable that takes the value $a_i$ with
probability $w_i=|\langle a_i|v\rangle|^2$.}
\label{L12:fig:staircase}
\end{figure}
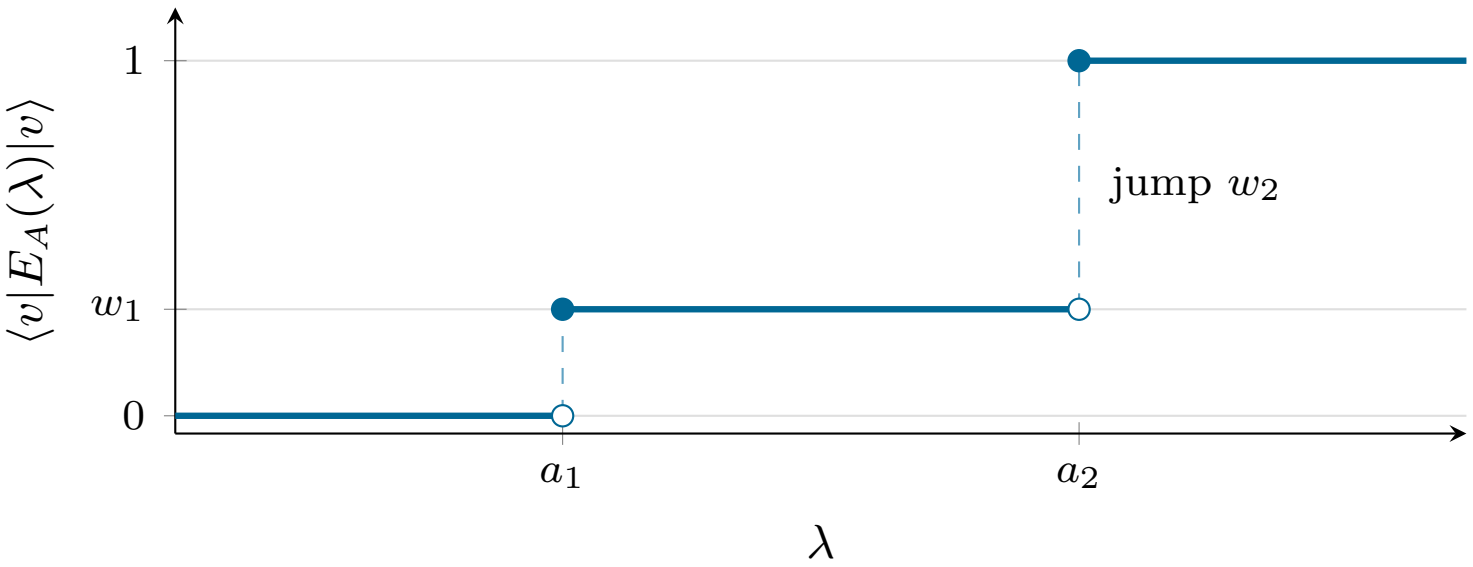

In quantum mechanics we often deal with spaces of infinite dimension,
where the concept of matrix as representation of linear transformations is
replaced by the more general concept of linear operator. Moreover, while
every matrix on a finite-dimensional space has a discrete spectrum and is
bounded, a linear operator in an infinite-dimensional space may possess a
continuous spectrum and also be unbounded. Therefore, rather than dealing
with linear operators with discrete and continuous spectra separately, it
is more convenient to rewrite the spectral decomposition
\eqref{L12:eq:spectral2} in a slightly different form that includes both
cases. For this purpose we introduce the
\origpage{6}
concept of \emph{spectral family} generated by $A$, denoted $E_A(\lambda)$
and defined by
\begin{equation}\label{L12:eq:EA}   
  E_A(\lambda) := P_1\,\Hv(\lambda-a_1) + P_2\,\Hv(\lambda-a_2) ,
\end{equation}
where $\lambda$ is a real parameter and $\Hv(x)$ is the Heaviside step
function \citep{Lighthill1958,WeissteinHeaviside}, with the convention
$\Hv(0)=1$. Assuming $a_1<a_2$, from the definition \eqref{L12:eq:EA} it
follows that
\begin{equation}\label{L12:eq:EA-cases}   
  E_A(\lambda) =
  \begin{cases}
    O , & \lambda < a_1 ,\\
    P_1 , & a_1 \leq \lambda < a_2 ,\\
    P_1+P_2 = I , & \lambda \geq a_2 ,
  \end{cases}
\end{equation}
where $O$ denotes the $2\times2$ matrix that has all its elements equal to
zero.
The convention $\Hv(0)=1$ makes $E_A(\lambda)$ continuous from the right,
as are the cumulative distribution functions of \cref{L12:sec:rv}. Indeed,
in the state $|v\rangle$ the function $\langle v|E_A(\lambda)|v\rangle$ is a
staircase that starts at $0$, jumps by $w_1$ at $\lambda=a_1$ and by $w_2$
at $\lambda=a_2$, and ends at $1$ (\cref{L12:fig:staircase}): it is the
cumulative distribution function of the measured values of $\sigma$.

Using $\dd\Hv(x)/\dd x=\delta(x)$, where $\delta(x)$ is the Dirac delta
distribution \citep{WeissteinDelta}, we can rewrite
\eqref{L12:eq:spectral2} as
\begin{align}
  A &= a_1P_1+a_2P_2
     = \int_{-\infty}^{\infty}\lambda\,\bigl[P_1\,\delta(\lambda-a_1)
       +P_2\,\delta(\lambda-a_2)\bigr]\,\dd\lambda \notag\\
    &= \int_{-\infty}^{\infty}\lambda\,\frac{\dd E_A(\lambda)}{\dd\lambda}\,
       \dd\lambda
     = \int_{O}^{I}\lambda\,\dd E_A(\lambda) , \label{L12:eq:stieltjes}
\end{align}
where the last integral must be understood in the sense of a Stieltjes
integral\footnote{For our purposes it is not important to explain what a
Stieltjes integral is, because we will never use it in practical
calculations. The interested reader can find a non-mathematical
definition of the Stieltjes integral in section~1.3 of
\citep{Ballentine1998}, and a rigorous mathematical one in
\citep{RieszNagy1990}.}, and \eqref{L12:eq:EA-cases} has been used.

It was a remarkable achievement of von Neumann to have shown that in
infinite-dimensional spaces there exist unbounded self-adjoint operators
for which the decomposition \eqref{L12:eq:stieltjes} is still valid
\citep{vonNeumann2018}. This result is known in quantum mechanics as ``the
spectral theorem''. In the following, after a short review of random
variable theory, we will present this theorem in a mathematically
non-rigorous way and, more importantly, explore its physical consequences.

\section{A few facts about random variable theory}\label{L12:sec:rv}
\origpage{7}
In this section we briefly review some key concepts in probability and
random variable theory that we will use later. The principal references
used to prepare this section are the books by Feller \citep{Feller1971},
Papoulis and Pillai \citep{PapoulisPillai2002}, and Taboga
\citep{Taboga2017}, and the articles by Gillespie \citep{Gillespie1983},
Ramshaw \citep{Ramshaw1985}, and Paveri-Fontana \citep{PaveriFontana1991}.

\subsection{One random variable}\label{L12:sec:one}
In everyday life we often observe things happening in an apparently
unpredictable way, as the variations of the stock market prices, the
result of a sport game, or the results of a measurement in a quantum
physics experiment. Henceforth, by the word ``experiment'' we will denote
the observation and recording of something happening. The way the observed
thing turns out is called an ``outcome'' or a ``result'' of the experiment.
The set of all possible outcomes of an experiment, here recorded and
labelled as $\omega,\omega',\omega'',\dots$, is called the \emph{sample
space} of the experiment, and it is usually denoted by $\Omega=\{\omega,
\omega',\omega'',\dots\}$. A \emph{random variable} $X$ is a function from the
sample space $\Omega$ to the set of real numbers $\R$, that assigns a real
number $x$ to every outcome $\omega$ of an experiment, that is
\begin{equation*}
  X:\Omega\to\R .
\end{equation*}
Here and hereafter we will use capital and lowercase letters, as $X$ and
$x$, to distinguish a random variable $X$ from the value $x$ that it may
take, so that $x=X(\omega)$, $x'=X(\omega')$, et cetera.

When $X$ takes a countable number of values, it is called a \emph{discrete}
random variable. Conversely, if the image of $X$ is uncountably infinite,
like an interval of $\R$, then $X$ is called a \emph{continuous} random
variable. In both cases, the probability that $X$ takes a value less than or
equal to $x$ is called the \emph{cumulative distribution function} (CDF)
$F_X(x)$ of $X$:
\origpage{8}
\begin{equation}\label{L12:eq:cdf}   
  F_X(x) := \Prob\{X\leq x\} = \int_{-\infty}^{x}f_X(x')\,\dd x' ,
\end{equation}
where ``$\Prob$'' stands for probability, and
\begin{equation}\label{L12:eq:pdf}   
  f_X(x)\,\dd x = \dd F_X(x)
\end{equation}
defines the \emph{probability density function} (PDF) $f_X(x)$ of $X$. By
definition, $f_X(x)$ is normalized according to
\begin{equation}\label{L12:eq:norm}   
  F_X(\infty) := \Prob\{X<\infty\} = \int_{-\infty}^{\infty}f_X(x')\,\dd x'
  = 1 ,
\end{equation}
because every time we run the experiment one possible outcome $\omega$ will
certainly occur, so that the probability that $X$ takes any value
$-\infty<x=X(\omega)<\infty$ is equal to one.

While $F_X(x)$ is always an ordinary function, $f_X(x)$ is not when $X$ is a
discrete random variable. Suppose that $X$ takes the denumerable values
$x_m$ with probability $p_m\geq0$, where $m=1,2,\dots,M$, with $M\in\N$
either finite or infinite (here and hereafter $\N$ denotes the natural
numbers $\{1,2,3,\dots\}$). Then, $f_X(x)$ is a generalized function defined
by
\begin{equation}\label{L12:eq:pdf-discrete}   
  f_X(x) = \sum_{m=1}^{M}p_m\,\delta(x-x_m) ,
\end{equation}
where $\delta(x)$ is the Dirac delta distribution \citep{WeissteinDelta},
and
\begin{equation}\label{L12:eq:pm-sum}   
  \sum_{m=1}^{M}p_m = 1 .
\end{equation}
The probability $p_m$ is often written in terms of the so-called
\emph{probability mass function} $p_X(x)$, defined by
\begin{equation}\label{L12:eq:pmf}   
  p_X(x) = \Prob\{X=x\} ,
\end{equation}
\origpage{9}
so that $p_m=p_X(x_m)$, and
\begin{equation}\label{L12:eq:pdf-pmf}   
  f_X(x) = \sum_{m=1}^{M}p_X(x_m)\,\delta(x-x_m) .
\end{equation}
Next, using \eqref{L12:eq:cdf} we readily find
\begin{equation}\label{L12:eq:cdf-discrete}   
  F_X(x) = \sum_{m=1}^{M}\int_{-\infty}^{x}p_X(x_m)\,\delta(x'-x_m)\,\dd x'
  = \sum_{m=1}^{M}p_m\,\Hv(x-x_m) ,
\end{equation}
where $\Hv(x)$ is the Heaviside step function
\citep{Lighthill1958,WeissteinHeaviside}, with $\Hv(0)=1$. This shows that
although $f_X(x)$ is a generalized function, $F_X(x)$ is an ordinary
function, even if discontinuous.

The \emph{expected value} of $X$, denoted as either $E[X]$ or $\langle X
\rangle$, is given by
\begin{equation}\label{L12:eq:mean}   
  \langle X\rangle = \int_{\R}x\,f_X(x)\,\dd x .
\end{equation}
Let $g(x)$ be a real-valued function of the real variable $x$: $g:\R\to\R$.
The expected value of the new random variable $G=g(X)$ is given by
\begin{equation}\label{L12:eq:mean-g}   
  \langle g(X)\rangle = \int_{\R}g(x)\,f_X(x)\,\dd x .
\end{equation}
This and \eqref{L12:eq:norm} imply
\begin{equation}\label{L12:eq:linear}   
  \langle\alpha+\beta\,g(X)\rangle = \alpha+\beta\,\langle g(X)\rangle ,
  \qquad (\alpha,\beta\in\C) .
\end{equation}
If $\zeta(x)$ is a complex-valued function of $x\in\R$, that is $\zeta:\R\to
\C$, then \eqref{L12:eq:mean-g} is still valid, because we can always write
$\zeta(x)=u(x)+i\,v(x)$, where $u(x)$ and $v(x)$ are real-valued functions,
so that
\begin{equation}\label{L12:eq:complex}   
  \langle\zeta(X)\rangle = \langle u(X)\rangle + i\,\langle v(X)\rangle .
\end{equation}
\origpage{10}
A very useful complex-valued function is $\zeta(x)=\exp(isx)=\cos(sx)+i\sin
(sx)$, with $s,x\in\R$. In this case
\begin{equation}\label{L12:eq:charfun}   
  \langle\exp(isX)\rangle = \int_{\R}e^{isx}f_X(x)\,\dd x := \phi_X(s) ,
\end{equation}
where $\phi_X(s)$ is the so-called \emph{characteristic function} of the
random variable $X$. By definition, $\phi_X(s)$ is the Fourier transform of
$f_X(x)$ when the latter exists. When $\phi_X(s)$ is known, then $f_X(x)$ is
univocally determined via Fourier inversion, and vice versa:
\begin{equation}\label{L12:eq:inversion}   
  f_X(x) = \frac{1}{2\pi}\int_{\R}e^{-isx}\phi_X(s)\,\dd s .
\end{equation}
Characteristic functions are valuable because they allow us to derive
important results about moments and sums of random variables without
knowing their PDFs explicitly \citep{Feller1971}. For example, it follows
from \eqref{L12:eq:mean-g} and \eqref{L12:eq:charfun} that the $n$th moment
of a random variable $X$ distributed according to $f_X(x)$ is given by
\begin{equation}\label{L12:eq:moments}   
  \frac{1}{i^n}\,\frac{\dd^n\phi_X(s)}{\dd s^n}\Big|_{s=0}
  = \int_{\R}x^n f_X(x)\,\dd x .
\end{equation}
We leave it to the reader to calculate the characteristic function of a
discrete random variable and verify that in this case
\eqref{L12:eq:inversion} correctly reproduces \eqref{L12:eq:pdf-discrete}
(\cref{L12:ex:discrete}).

\subsection{Two or more random variables}\label{L12:sec:many}
All the concepts above generalize directly to the case of a set of two or
more random variables, that is the so-called vector random variables, or
random vectors for short. A random vector $\bm X=(X_1,X_2,\dots,X_N)$ is a
function from the sample space $\Omega$ to the set of $N$-dimensional real
vectors $\R^N$, that assigns a real vector $\bm x=(x_1,x_2,\dots,x_N)$ to every
outcome $\omega$ of an experiment, that is
\begin{equation*}
  \bm X:\Omega\to\R^N .
\end{equation*}
\origpage{11}
The joint cumulative distribution function $F_{X_1\cdots X_N}(\bm x)=
F_{X_1\cdots X_N}(x_1,\dots,x_N)$ of $\bm X$ is defined as
\begin{align}
  F_{X_1\cdots X_N}(\bm x)
  &= \Prob\{X_1\leq x_1,X_2\leq x_2,\dots,X_N\leq x_N\} \notag\\
  &= \int_{-\infty}^{x_N}\!\!\cdots\int_{-\infty}^{x_1}f_{X_1\cdots X_N}
     (\bm x')\,\dd x_1'\cdots\dd x_N' , \label{L12:eq:cdf-N}   
\end{align}
where
\begin{equation}\label{L12:eq:pdf-N}   
  f_{X_1\cdots X_N}(\bm x) = f_{X_1\cdots X_N}(x_1,\dots,x_N)
  = \frac{\partial^NF_{X_1\cdots X_N}(x_1,\dots,x_N)}{\partial x_1\cdots
    \partial x_N}
\end{equation}
is the \emph{joint probability density function} of $\bm X$.

Let $g(\bm x)=g(x_1,\dots,x_N)$ be an ordinary function of the real
$N$-dimensional vector $\bm x$: $g:\R^N\to\R$. The expected value of
$g(\bm X)$ is
\begin{equation}\label{L12:eq:mean-N}   
  \langle g(\bm X)\rangle = \int_{\R^N}g(\bm x)\,f_{X_1\cdots X_N}(\bm x)\,
  \dd^N x ,
\end{equation}
where $\dd^Nx=\dd x_1\cdots\dd x_N$. If $h(x_1,\dots,x_K)$ is a real function
from $\R^K$ to $\R$, with $K<N$, then \eqref{L12:eq:mean-N} implies
\begin{align}
  \langle h(X_1,\dots,X_K)\rangle
  &= \int_{\R^N}h(x_1,\dots,x_K)\,f_{X_1\cdots X_N}(\bm x)\,\dd^Nx
     \notag\\
  &= \int_{\R^K}h(x_1,\dots,x_K)\Bigl\{\int_{\R^{N-K}}f_{X_1\cdots X_N}
     (\bm x)\,\dd x_{K+1}\cdots\dd x_N\Bigr\} \notag\\
  &\qquad\times\dd x_1\cdots\dd x_K .
     \label{L12:eq:mean-K}   
\end{align}
\origpage{12}
This equation may be rewritten as
\begin{equation}\label{L12:eq:mean-marg}   
  \langle h(X_1,\dots,X_K)\rangle = \int_{\R^K}h(x_1,\dots,x_K)\,
  f_{X_1\cdots X_K}(x_1,\dots,x_K)\,\dd^Kx ,
\end{equation}
where $\dd^Kx=\dd x_1\cdots\dd x_K$, and we have introduced the
\emph{marginal probability density function} $f_{X_1\cdots X_K}(x_1,\dots,
x_K)$, defined as
\begin{equation}\label{L12:eq:marginal}   
  f_{X_1\cdots X_K}(x_1,\dots,x_K) := \int_{\R^{N-K}}f_{X_1\cdots X_N}(x_1,
  \dots,x_N)\,\dd x_{K+1}\cdots\dd x_N .
\end{equation}

\section{Some fundamental results}\label{L12:sec:results}
The following results are key to establishing a connection between
classical and quantum probability distributions. From the trivial identity
\begin{equation}\label{L12:eq:trivial}   
  g(x') = \int_{\R}g(x)\,\delta(x-x')\,\dd x ,
\end{equation}
the less trivial relation follows:
\begin{align}
  \langle g(X)\rangle &= \int_{\R}g(x')\,f_X(x')\,\dd x'
   = \int_{\R}\Bigl[\int_{\R}g(x)\,\delta(x-x')\,\dd x\Bigr]f_X(x')\,\dd x'
   \notag\\
  &= \int_{\R}g(x)\Bigl[\int_{\R}\delta(x-x')\,f_X(x')\,\dd x'\Bigr]\dd x
   = \int_{\R}g(x)\,\langle\delta(x-X)\rangle\,\dd x ,
   \label{L12:eq:g-delta}   
\end{align}
where \eqref{L12:eq:mean-g} has been used, and we passed from the first to
the second line by interchanging the $x$ and $x'$ integrations. By equating
the right-hand side of \eqref{L12:eq:mean-g}
\origpage{13}
with the right-hand side of \eqref{L12:eq:g-delta}, we obtain
\begin{equation}\label{L12:eq:compare}   
  \int_{\R}g(x)\,f_X(x)\,\dd x = \int_{\R}g(x)\,\langle\delta(x-X)\rangle\,
  \dd x .
\end{equation}
Since this must hold for any $g(x)$, we infer the important relation
\citep{Ramshaw1985}
\begin{equation}\label{L12:eq:f-delta}   
  f_X(x) = \langle\delta(x-X)\rangle .
\end{equation}
Here and hereafter, when we write an expression like this, we always intend
that the expected value is taken with respect to the PDF of the random
variable shown in the equation ($X$ in this case).

It is not difficult to show that \eqref{L12:eq:f-delta} is fully consistent
with \eqref{L12:eq:cdf} and \eqref{L12:eq:pdf}. Since by definition
\begin{equation}\label{L12:eq:F-int}   
  \int_{-\infty}^{x}f_X(x')\,\dd x' = \int_{\R}\Hv(x-x')\,f_X(x')\,\dd x'
  = \langle\Hv(x-X)\rangle ,
\end{equation}
then from \eqref{L12:eq:cdf} it follows that \citep{PaveriFontana1991}
\begin{equation}\label{L12:eq:F-H}   
  F_X(x) = \langle\Hv(x-X)\rangle .
\end{equation}
Taking the derivative of both sides of this equation with respect to $x$,
and using \eqref{L12:eq:pdf}, we obtain again \eqref{L12:eq:f-delta}.

The validity of \eqref{L12:eq:f-delta} can be also verified using the
integral representation of the delta distribution
\begin{equation}\label{L12:eq:delta-int}   
  \delta(x-y) = \frac{1}{2\pi}\int_{\R}e^{-is(x-y)}\,\dd s ,
\end{equation}
and the characteristic function of $X$. Substituting the left-hand side of
\eqref{L12:eq:charfun} into \eqref{L12:eq:inversion}, and using
\eqref{L12:eq:linear}, we obtain
\begin{equation}\label{L12:eq:f-delta2}   
  f_X(x) = \frac{1}{2\pi}\int_{\R}e^{-isx}\,\langle e^{isX}\rangle\,\dd s
  = \Bigl\langle\frac{1}{2\pi}\int_{\R}e^{-is(x-X)}\,\dd s\Bigr\rangle
  = \langle\delta(x-X)\rangle ,
\end{equation}
\origpage{14}
which coincides with \eqref{L12:eq:f-delta}.

The key results \eqref{L12:eq:f-delta} and \eqref{L12:eq:F-H} can be
directly generalized to the case of two or more random variables. It is a
simple exercise to show that it is always possible to write
\begin{align}
  f_{X_1\cdots X_N}(\bm x) &= \langle\delta(\bm x-\bm X)\rangle ,
   \label{L12:eq:f-delta-N}\\   
  F_{X_1\cdots X_N}(\bm x) &= \langle\Hv(\bm x-\bm X)\rangle ,
   \label{L12:eq:F-H-N}   
\end{align}
where
\begin{equation}\label{L12:eq:prod}   
  \delta(\bm x-\bm X) = \prod_{n=1}^{N}\delta(x_n-X_n) , \qquad
  \Hv(\bm x-\bm X) = \prod_{n=1}^{N}\Hv(x_n-X_n) .
\end{equation}

A straightforward byproduct of \eqref{L12:eq:f-delta-N} is the so-called
\emph{random variable transformation} (RVT) \emph{theorem}. Any real-valued
function of random variables, say $g(\bm X)=g(X_1,\dots,X_N)$, is itself a
random variable, say $Y=g(X_1,\dots,X_N)$. The RVT theorem states that the
PDF $f_Y(y)$ of $Y$ is
\begin{equation}\label{L12:eq:rvt}   
  f_Y(y) = \bigl\langle\delta\bigl(y-g(X_1,\dots,X_N)\bigr)\bigr\rangle
  = \int_{\R^N}\delta\bigl(y-g(\bm x)\bigr)\,f_{X_1\cdots X_N}(\bm x)\,
    \dd^Nx ,
\end{equation}
where $\bm x=(x_1,\dots,x_N)$. The straightforward proof of this theorem
can be found in \citep{Gillespie1983,Ramshaw1985}.
(In words: $\delta(y-g(\bm X))$ is a function of $\bm X$, and
\eqref{L12:eq:f-delta}, applied to the random variable $Y$, says that its
expected value is the PDF of $Y$.)

The integral in \eqref{L12:eq:rvt} can be calculated in two different ways.
In the first way we choose one of the $N$ variables $\{x_1,\dots,x_N\}$,
say $x_n$, and consider the quantity $y-g(\bm x)$ as a function of $x_n$:
$h(x_n):=y-g(x_1,\dots,x_n,\dots,x_N)$. We then apply the formula for the
delta distribution of a function of $x_n$, which is given by
\citep{WeissteinDelta}
\begin{equation}\label{L12:eq:delta-h}   
  \delta\bigl(h(x_n)\bigr) = \sum_{r=1}^{R}\frac{\delta\bigl(x_n-x_n^{(r)}
  \bigr)}{\bigl|\dd h(x_n)/\dd x_n\bigr|_{x_n=x_n^{(r)}}} ,
\end{equation}
\origpage{15}
where $\{x_n^{(1)},x_n^{(2)},\dots,x_n^{(R)}\}$ are the $R$ (supposedly
simple) roots of the equation $h(x_n)=0$. These roots, by definition,
depend on both the variable $y$ and the remaining $N-1$ variables
$\{x_1,\dots,x_{n-1},x_{n+1},\dots,x_N\}$. Substituting the right-hand side
of \eqref{L12:eq:delta-h} into the right-hand side of \eqref{L12:eq:rvt}, we
can perform the $x_n$ integration trivially, and then we must hope that the
remaining $N-1$ integrals are feasible. Of course, a judicious or an unwise
choice of $x_n$ may make it easier or more difficult to calculate the
remaining $N-1$ integrals.

The second method of performing the integral in \eqref{L12:eq:rvt} is more
elegant, and is based on the integral representation
\eqref{L12:eq:delta-int} of the delta distribution and on the definition
\eqref{L12:eq:charfun} of the characteristic function. Using
\eqref{L12:eq:delta-int} in \eqref{L12:eq:rvt} and interchanging the $\bm x$
and $s$ integrations, we get
\begin{equation}\label{L12:eq:rvt-fourier}   
  f_Y(y) = \frac{1}{2\pi}\int_{\R^{N+1}}e^{-is(y-g(\bm x))}\,
  f_{X_1\cdots X_N}(\bm x)\,\dd s\,\dd^Nx
  = \frac{1}{2\pi}\int_{\R}e^{-isy}\,\phi_Y(s)\,\dd s ,
\end{equation}
where by definition
\begin{equation}\label{L12:eq:phiY-def}   
  \phi_Y(s) = \int_{\R^N}e^{isg(\bm x)}\,f_{X_1\cdots X_N}(\bm x)\,\dd^Nx
\end{equation}
is the characteristic function of $Y$. In the next section we will use both
methods of integration for illustrative purposes.

\section{Two elementary examples}\label{L12:sec:examples}
The following two applications of the formulas given in the previous
sections are trivial from the point of view of random variable theory.
However, as we will see in Lecture~13, they become challenging in the
framework of quantum mechanics. Therefore, it is instructive to present them
first in detail here. In both examples $\bm X=(X_1,X_2)$ is a
two-dimensional Gaussian random vector
\origpage{16}
with means $\bm\mu=(\mu_1,\mu_2)$ and covariance matrix $V$ defined by
\begin{equation}\label{L12:eq:V}   
  V = \begin{pmatrix}\sigma_1^2 & \rho\,\sigma_1\sigma_2\\
      \rho\,\sigma_1\sigma_2 & \sigma_2^2\end{pmatrix} ,
\end{equation}
with $\sigma_1,\sigma_2>0$ and $-1\leq\rho\leq1$. It is customary to write
either $\bm X\sim\mathcal N_2(\bm\mu,V)$ or $\bm X\sim f_{X_1X_2}(x_1,x_2)$,
to indicate that the random vector $\bm X$ follows a normal bivariate
distribution characterized by $\bm\mu$ and $V$ \citep{PapoulisPillai2002},
where
\begin{equation}\label{L12:eq:gauss2}   
  f_{X_1X_2}(x_1,x_2) = \frac{1}{2\pi\sqrt{\det V}}\,\exp\Bigl[-\frac12
  (\bm x-\bm\mu)^{\mathsf T}V^{-1}(\bm x-\bm\mu)\Bigr] ,
\end{equation}
with $\bm x=(x_1,x_2)$ (for $|\rho|<1$), and
\begin{subequations}\label{L12:eq:mu-V}   
\begin{align}
  \mu_n &:= \langle X_n\rangle = \int_{\R^2}x_n\,f_{X_1X_2}(x_1,x_2)\,\dd x_1
   \dd x_2 ,\\
  V_{nm} &:= \langle(X_n-\mu_n)(X_m-\mu_m)\rangle
   = \int_{\R^2}(x_n-\mu_n)(x_m-\mu_m)\,f_{X_1X_2}(x_1,x_2)\,\dd x_1\dd x_2 ,
\end{align}
\end{subequations}
where $n,m=1,2$.
From \eqref{L12:eq:marginal} and a straightforward integration it follows
that the marginal distributions $f_{X_1}(x_1)$ and $f_{X_2}(x_2)$ are given
by
\begin{equation}\label{L12:eq:marg-gauss}   
  f_{X_1}(x_1) = \frac{1}{\sqrt{2\pi}\,\sigma_1}\exp\Bigl[-\frac{(x_1-
  \mu_1)^2}{2\sigma_1^2}\Bigr] , \qquad
  f_{X_2}(x_2) = \frac{1}{\sqrt{2\pi}\,\sigma_2}\exp\Bigl[-\frac{(x_2-
  \mu_2)^2}{2\sigma_2^2}\Bigr] ,
\end{equation}
so that $X_n\sim\mathcal N_1(\mu_n,\sigma_n^2)$, $(n=1,2)$.

\subsection{Sum of two random variables}\label{L12:sec:sum}
\origpage{17}
Consider the sum of $X_1$ and $X_2$: $g(X_1,X_2)=X_1+X_2$. From
\eqref{L12:eq:mean-N} it follows that
\begin{equation}\label{L12:eq:sum-mean}   
  \langle X_1+X_2\rangle = \int_{\R^2}(x_1+x_2)\,f_{X_1X_2}(x_1,x_2)\,
  \dd x_1\dd x_2 = \mu_1+\mu_2 .
\end{equation}
However, we could also consider $X_1+X_2$ as a single random variable, say
$W=X_1+X_2$. By hypothesis, $W\sim f_W(w)$, so that we could calculate
$\langle W\rangle$ not only from \eqref{L12:eq:sum-mean}, but also as
\begin{equation}\label{L12:eq:W-mean}   
  \langle W\rangle = \int_{\R}w\,f_W(w)\,\dd w .
\end{equation}
To find $f_W(w)$ we use the RVT theorem \eqref{L12:eq:rvt} with $g(x_1,x_2)
=x_1+x_2$. We apply the first method of integration choosing $x_2$ as first
integration variable and find
\begin{align}
  f_W(w) &= \bigl\langle\delta(w-X_1-X_2)\bigr\rangle
   = \int_{\R}f_{X_1X_2}(x_1,w-x_1)\,\dd x_1 \notag\\
  &= \frac{1}{\sqrt{2\pi}\,\sigma}\exp\Bigl[-\frac12\Bigl(\frac{w-\mu_1-
    \mu_2}{\sigma}\Bigr)^2\Bigr] , \label{L12:eq:fW}   
\end{align}
where $\sigma:=\sqrt{\sigma_1^2+2\rho\,\sigma_1\sigma_2+\sigma_2^2}$. This is
the univariate normal distribution $\mathcal N_1(\mu_1+\mu_2,\sigma^2)$, so
that using \eqref{L12:eq:mu-V} we find $\langle W\rangle=\mu_1+\mu_2$, in
agreement with \eqref{L12:eq:sum-mean}.

Next, we use the second method of integration to calculate the
characteristic function $\phi_W(s)$. From \eqref{L12:eq:phiY-def} we have
\begin{equation}\label{L12:eq:phiW}   
  \phi_W(s) = \int_{\R^2}e^{is(x_1+x_2)}\,f_{X_1X_2}(x_1,x_2)\,\dd x_1\dd x_2
  = \exp\Bigl[-\frac12\bigl(s^2\sigma^2-2is(\mu_1+\mu_2)\bigr)\Bigr] ,
\end{equation}
\origpage{18}
where, as before, $\sigma:=\sqrt{\sigma_1^2+2\rho\,\sigma_1\sigma_2+
\sigma_2^2}$. Substituting \eqref{L12:eq:phiW} into
\eqref{L12:eq:rvt-fourier} we obtain again \eqref{L12:eq:fW}.

We will see in Lecture~13 that the situation is radically different in
quantum mechanics, where the real random variables $X_1$ and $X_2$ are
replaced by the Hermitian operators $\hat X_1$ and $\hat X_2$. In this case
the sum $\hat X_1+\hat X_2$ is also a Hermitian operator. This implies that
the quantum analogue of $f_W(w)$ does exist, but the joint PDF
$f_{X_1X_2}(x_1,x_2)$ does not if $\hat X_1\hat X_2-\hat X_2\hat X_1\neq0$.

\subsection{Product of two random variables}\label{L12:sec:product}
\begin{figure}[t]
\centering
\begin{tikzpicture}
\begin{axis}[
    width=0.86\linewidth, height=5.2cm,
    xmin=-3, xmax=3, ymin=0, ymax=1.2,
    xtick={-3,-2,-1,0,1,2,3}, ytick={0,0.4,0.8,1.2},
    xlabel={$y$}, ylabel={$f_Y(y)$},
    axis lines=left, tick style={gray},
    every axis label/.style={font=\small},
    ticklabel style={font=\footnotesize},
    ymajorgrids, grid style={gray!25},
    legend style={font=\footnotesize, draw=none, fill=none,
                  at={(0.99,0.97)}, anchor=north east},
    legend cell align=left, restrict y to domain=0:1.25]
  \addplot[thick, MidnightBlue] coordinates {(-4.0000,0.0001) (-3.9500,0.0001) (-3.9000,0.0001) (-3.8500,0.0001) (-3.8000,0.0001) (-3.7500,0.0002) (-3.7000,0.0002) (-3.6500,0.0002) (-3.6000,0.0002) (-3.5500,0.0002) (-3.5000,0.0003) (-3.4500,0.0003) (-3.4000,0.0003) (-3.3500,0.0004) (-3.3000,0.0004) (-3.2500,0.0005) (-3.2000,0.0005) (-3.1500,0.0006) (-3.1000,0.0006) (-3.0500,0.0007) (-3.0000,0.0008) (-2.9500,0.0009) (-2.9000,0.0010) (-2.8500,0.0011) (-2.8000,0.0012) (-2.7500,0.0014) (-2.7000,0.0015) (-2.6500,0.0017) (-2.6000,0.0019) (-2.5500,0.0021) (-2.5000,0.0023) (-2.4500,0.0026) (-2.4000,0.0029) (-2.3500,0.0033) (-2.3000,0.0036) (-2.2500,0.0041) (-2.2000,0.0046) (-2.1500,0.0051) (-2.1000,0.0057) (-2.0500,0.0064) (-2.0000,0.0071) (-1.9500,0.0079) (-1.9000,0.0089) (-1.8500,0.0100) (-1.8000,0.0111) (-1.7500,0.0125) (-1.7000,0.0140) (-1.6500,0.0157) (-1.6000,0.0176) (-1.5500,0.0197) (-1.5000,0.0221) (-1.4500,0.0248) (-1.4000,0.0279) (-1.3500,0.0314) (-1.3000,0.0353) (-1.2500,0.0397) (-1.2000,0.0447) (-1.1500,0.0504) (-1.1000,0.0568) (-1.0500,0.0642) (-1.0000,0.0725) (-0.9500,0.0820) (-0.9000,0.0929) (-0.8500,0.1054) (-0.8000,0.1197) (-0.7500,0.1361) (-0.7000,0.1551) (-0.6500,0.1771) (-0.6000,0.2028) (-0.5500,0.2327) (-0.5000,0.2680) (-0.4340,0.3249) (-0.3767,0.3867) (-0.3270,0.4528) (-0.2838,0.5229) (-0.2463,0.5963) (-0.2138,0.6726) (-0.1856,0.7514) (-0.1611,0.8323) (-0.1398,0.9149) (-0.1214,0.9990) (-0.1053,1.0842) (-0.0914,1.1704) (-0.0794,1.2574) (-0.0689,1.3450) (-0.0598,1.4331) (-0.0519,1.5217) (-0.0451,1.6106) (-0.0391,1.6997) (-0.0339,1.7891) (-0.0295,1.8786) (-0.0256,1.9682) (-0.0222,2.0580) (-0.0193,2.1478) (-0.0167,2.2377) (-0.0145,2.3277) (-0.0126,2.4177) (-0.0109,2.5077) (-0.0095,2.5977) (-0.0082,2.6878) (-0.0072,2.7779) (-0.0062,2.8680) (-0.0054,2.9581) (-0.0047,3.0482) (-0.0041,3.1383) (-0.0035,3.2284) (-0.0031,3.3185) (-0.0027,3.4086) (-0.0023,3.4988) (-0.0020,3.5889)};
  \addlegendentry{$\rho=0$}
  \addplot[thick, BrickRed, dashed] coordinates {(-4.0000,0.0000) (-3.9500,0.0000) (-3.9000,0.0000) (-3.8500,0.0000) (-3.8000,0.0000) (-3.7500,0.0000) (-3.7000,0.0000) (-3.6500,0.0000) (-3.6000,0.0000) (-3.5500,0.0000) (-3.5000,0.0000) (-3.4500,0.0000) (-3.4000,0.0000) (-3.3500,0.0000) (-3.3000,0.0000) (-3.2500,0.0000) (-3.2000,0.0000) (-3.1500,0.0000) (-3.1000,0.0000) (-3.0500,0.0000) (-3.0000,0.0000) (-2.9500,0.0000) (-2.9000,0.0000) (-2.8500,0.0000) (-2.8000,0.0000) (-2.7500,0.0000) (-2.7000,0.0000) (-2.6500,0.0000) (-2.6000,0.0000) (-2.5500,0.0000) (-2.5000,0.0000) (-2.4500,0.0000) (-2.4000,0.0000) (-2.3500,0.0000) (-2.3000,0.0000) (-2.2500,0.0000) (-2.2000,0.0000) (-2.1500,0.0000) (-2.1000,0.0000) (-2.0500,0.0000) (-2.0000,0.0000) (-1.9500,0.0000) (-1.9000,0.0000) (-1.8500,0.0000) (-1.8000,0.0001) (-1.7500,0.0001) (-1.7000,0.0001) (-1.6500,0.0001) (-1.6000,0.0001) (-1.5500,0.0002) (-1.5000,0.0002) (-1.4500,0.0003) (-1.4000,0.0004) (-1.3500,0.0006) (-1.3000,0.0007) (-1.2500,0.0009) (-1.2000,0.0012) (-1.1500,0.0016) (-1.1000,0.0021) (-1.0500,0.0028) (-1.0000,0.0037) (-0.9500,0.0048) (-0.9000,0.0064) (-0.8500,0.0084) (-0.8000,0.0111) (-0.7500,0.0146) (-0.7000,0.0194) (-0.6500,0.0258) (-0.6000,0.0343) (-0.5500,0.0459) (-0.5000,0.0615) (-0.4340,0.0910) (-0.3767,0.1290) (-0.3270,0.1759) (-0.2838,0.2319) (-0.2463,0.2969) (-0.2138,0.3704) (-0.1856,0.4519) (-0.1611,0.5405) (-0.1398,0.6355) (-0.1214,0.7360) (-0.1053,0.8411) (-0.0914,0.9501) (-0.0794,1.0622) (-0.0689,1.1767) (-0.0598,1.2931) (-0.0519,1.4109) (-0.0451,1.5297) (-0.0391,1.6491) (-0.0339,1.7690) (-0.0295,1.8890) (-0.0256,2.0090) (-0.0222,2.1288) (-0.0193,2.2485) (-0.0167,2.3678) (-0.0145,2.4868) (-0.0126,2.6054) (-0.0109,2.7236) (-0.0095,2.8414) (-0.0082,2.9589) (-0.0072,3.0760) (-0.0062,3.1927) (-0.0054,3.3090) (-0.0047,3.4250) (-0.0041,3.5408) (-0.0035,3.6562) (-0.0031,3.7714) (-0.0027,3.8863) (-0.0023,4.0010) (-0.0020,4.1155)};
  \addlegendentry{$\rho=0.6$}
  \addplot[thick, MidnightBlue, forget plot] coordinates {(0.0020,3.5889) (0.0023,3.4988) (0.0027,3.4086) (0.0031,3.3185) (0.0035,3.2284) (0.0041,3.1383) (0.0047,3.0482) (0.0054,2.9581) (0.0062,2.8680) (0.0072,2.7779) (0.0082,2.6878) (0.0095,2.5977) (0.0109,2.5077) (0.0126,2.4177) (0.0145,2.3277) (0.0167,2.2377) (0.0193,2.1478) (0.0222,2.0580) (0.0256,1.9682) (0.0295,1.8786) (0.0339,1.7891) (0.0391,1.6997) (0.0451,1.6106) (0.0519,1.5217) (0.0598,1.4331) (0.0689,1.3450) (0.0794,1.2574) (0.0914,1.1704) (0.1053,1.0842) (0.1214,0.9990) (0.1398,0.9149) (0.1611,0.8323) (0.1856,0.7514) (0.2138,0.6726) (0.2463,0.5963) (0.2838,0.5229) (0.3270,0.4528) (0.3767,0.3867) (0.4340,0.3249) (0.5000,0.2680) (0.5500,0.2327) (0.6000,0.2028) (0.6500,0.1771) (0.7000,0.1551) (0.7500,0.1361) (0.8000,0.1197) (0.8500,0.1054) (0.9000,0.0929) (0.9500,0.0820) (1.0000,0.0725) (1.0500,0.0642) (1.1000,0.0568) (1.1500,0.0504) (1.2000,0.0447) (1.2500,0.0397) (1.3000,0.0353) (1.3500,0.0314) (1.4000,0.0279) (1.4500,0.0248) (1.5000,0.0221) (1.5500,0.0197) (1.6000,0.0176) (1.6500,0.0157) (1.7000,0.0140) (1.7500,0.0125) (1.8000,0.0111) (1.8500,0.0100) (1.9000,0.0089) (1.9500,0.0079) (2.0000,0.0071) (2.0500,0.0064) (2.1000,0.0057) (2.1500,0.0051) (2.2000,0.0046) (2.2500,0.0041) (2.3000,0.0036) (2.3500,0.0033) (2.4000,0.0029) (2.4500,0.0026) (2.5000,0.0023) (2.5500,0.0021) (2.6000,0.0019) (2.6500,0.0017) (2.7000,0.0015) (2.7500,0.0014) (2.8000,0.0012) (2.8500,0.0011) (2.9000,0.0010) (2.9500,0.0009) (3.0000,0.0008) (3.0500,0.0007) (3.1000,0.0006) (3.1500,0.0006) (3.2000,0.0005) (3.2500,0.0005) (3.3000,0.0004) (3.3500,0.0004) (3.4000,0.0003) (3.4500,0.0003) (3.5000,0.0003) (3.5500,0.0002) (3.6000,0.0002) (3.6500,0.0002) (3.7000,0.0002) (3.7500,0.0002) (3.8000,0.0001) (3.8500,0.0001) (3.9000,0.0001) (3.9500,0.0001) (4.0000,0.0001)};
  \addplot[thick, BrickRed, dashed, forget plot] coordinates {(0.0020,4.1465) (0.0023,4.0357) (0.0027,3.9252) (0.0031,3.8149) (0.0035,3.7048) (0.0041,3.5951) (0.0047,3.4856) (0.0054,3.3765) (0.0062,3.2678) (0.0072,3.1596) (0.0082,3.0517) (0.0095,2.9444) (0.0109,2.8376) (0.0126,2.7314) (0.0145,2.6259) (0.0167,2.5210) (0.0193,2.4169) (0.0222,2.3136) (0.0256,2.2112) (0.0295,2.1096) (0.0339,2.0091) (0.0391,1.9096) (0.0451,1.8112) (0.0519,1.7141) (0.0598,1.6181) (0.0689,1.5235) (0.0794,1.4304) (0.0914,1.3387) (0.1053,1.2486) (0.1214,1.1602) (0.1398,1.0736) (0.1611,0.9890) (0.1856,0.9063) (0.2138,0.8259) (0.2463,0.7478) (0.2838,0.6723) (0.3270,0.5996) (0.3767,0.5299) (0.4340,0.4635) (0.5000,0.4008) (0.5500,0.3607) (0.6000,0.3258) (0.6500,0.2951) (0.7000,0.2680) (0.7500,0.2439) (0.8000,0.2224) (0.8500,0.2031) (0.9000,0.1858) (0.9500,0.1702) (1.0000,0.1561) (1.0500,0.1433) (1.1000,0.1317) (1.1500,0.1212) (1.2000,0.1115) (1.2500,0.1028) (1.3000,0.0948) (1.3500,0.0875) (1.4000,0.0807) (1.4500,0.0746) (1.5000,0.0689) (1.5500,0.0638) (1.6000,0.0590) (1.6500,0.0546) (1.7000,0.0506) (1.7500,0.0469) (1.8000,0.0434) (1.8500,0.0403) (1.9000,0.0373) (1.9500,0.0346) (2.0000,0.0321) (2.0500,0.0298) (2.1000,0.0277) (2.1500,0.0257) (2.2000,0.0239) (2.2500,0.0222) (2.3000,0.0206) (2.3500,0.0192) (2.4000,0.0178) (2.4500,0.0166) (2.5000,0.0154) (2.5500,0.0144) (2.6000,0.0134) (2.6500,0.0124) (2.7000,0.0116) (2.7500,0.0108) (2.8000,0.0100) (2.8500,0.0094) (2.9000,0.0087) (2.9500,0.0081) (3.0000,0.0076) (3.0500,0.0070) (3.1000,0.0066) (3.1500,0.0061) (3.2000,0.0057) (3.2500,0.0053) (3.3000,0.0050) (3.3500,0.0046) (3.4000,0.0043) (3.4500,0.0040) (3.5000,0.0038) (3.5500,0.0035) (3.6000,0.0033) (3.6500,0.0030) (3.7000,0.0028) (3.7500,0.0027) (3.8000,0.0025) (3.8500,0.0023) (3.9000,0.0022) (3.9500,0.0020) (4.0000,0.0019)};
\end{axis}
\end{tikzpicture}
\caption{The probability density function $f_Y(y)$ of the product $Y=X_1X_2$
of two Gaussian random variables, \eqref{L12:eq:fY}, for
$\sigma_1=1/\sqrt2=\sigma_2$. Solid: $\rho=0$, as in the notes. Dashed:
$\rho=0.6$ (added). At $y=0$ the PDF has an integrable logarithmic
singularity. When $\rho\neq0$ the curve is no longer symmetric around
$y=0$, and $\langle Y\rangle=\rho\,\sigma_1\sigma_2$.}
\label{L12:fig:fY}
\end{figure}
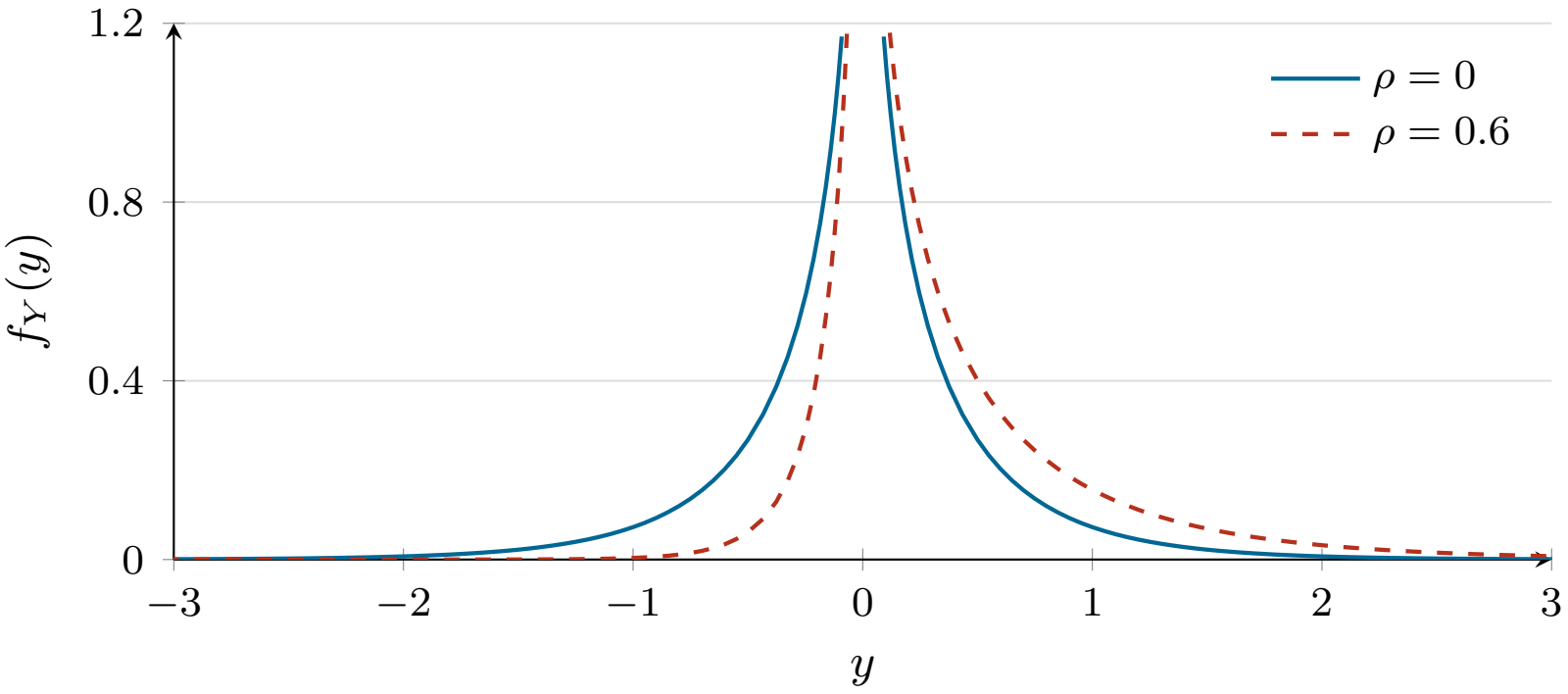

For clarity, let us take $\mu_1=0=\mu_2$ in \eqref{L12:eq:gauss2}, and
consider the \emph{product} of $X_1$ and $X_2$: $g(X_1,X_2)=X_1X_2$. From
\eqref{L12:eq:mean-N} it follows that
\begin{equation}\label{L12:eq:prod-mean}   
  \langle X_1X_2\rangle = \int_{\R^2}x_1x_2\,f_{X_1X_2}(x_1,x_2)\,\dd x_1
  \dd x_2 = \rho\,\sigma_1\sigma_2 .
\end{equation}
Now we can proceed exactly as in the previous example, taking $Y=X_1X_2$,
with $Y\sim f_Y(y)$, to eventually calculate
\begin{equation}\label{L12:eq:Y-mean}   
  \langle Y\rangle = \int_{\R}y\,f_Y(y)\,\dd y .
\end{equation}
The first method of integration of \eqref{L12:eq:rvt}, with $x_2$ as first
integration variable, gives
\begin{equation}\label{L12:eq:fY-int}   
  f_Y(y) = \bigl\langle\delta(y-X_1X_2)\bigr\rangle
  = \int_{\R}\frac{1}{|x_1|}\,f_{X_1X_2}\Bigl(x_1,\frac{y}{x_1}\Bigr)\,
    \dd x_1 .
\end{equation}
This integral can be calculated exactly by Mathematica
\citep{Mathematica2022}, which gives
\begin{equation}\label{L12:eq:fY}   
  f_Y(y) = \frac{1}{\pi D}\,\exp\Bigl(\frac{\rho\,y}{\sigma_1\sigma_2(1-
  \rho^2)}\Bigr)\,K_0\Bigl(\frac{|y|}{\sigma_1\sigma_2(1-\rho^2)}\Bigr) ,
\end{equation}
\origpage{19}
where $D:=\sqrt{\det V}=\sigma_1\sigma_2\sqrt{1-\rho^2}$, and $K_0(z)$ is the
modified Bessel function of the second kind \citep{WeissteinK0}. A plot of
this function is shown in \cref{L12:fig:fY}. Notice that $f_Y(y)$ has an
integrable logarithmic singularity at $y=0$, so that
\begin{equation}\label{L12:eq:fY-norm}   
  \int_{\R}f_Y(y)\,\dd y = 1 .
\end{equation}
Substituting \eqref{L12:eq:fY} into \eqref{L12:eq:Y-mean} we obtain
\begin{equation}\label{L12:eq:Y-mean2}   
  \langle Y\rangle = \rho\,\sigma_1\sigma_2 ,
\end{equation}
in agreement with \eqref{L12:eq:prod-mean}.

\origpage{20}
As in the previous example, the characteristic function of $Y$ can be
calculated using \eqref{L12:eq:phiY-def}. The result is
\begin{equation}\label{L12:eq:phiY}   
  \phi_Y(s) = \int_{\R^2}e^{isx_1x_2}\,f_{X_1X_2}(x_1,x_2)\,\dd x_1\dd x_2
  = \frac{1}{\sqrt{1+s^2(1-\rho^2)\,\sigma_1^2\sigma_2^2-2is\rho\,\sigma_1
    \sigma_2}} .
\end{equation}
It should be noticed that in this case the first method of integration of
\eqref{L12:eq:rvt} is more convenient because, if we substitute
\eqref{L12:eq:phiY} into \eqref{L12:eq:rvt-fourier}, Mathematica is not able
to perform the integral that would reproduce \eqref{L12:eq:fY}.
The integral can, however, be done by hand by completing the square under
the square root and shifting the integration contour
(\cref{L12:ex:product}); this route also provides an independent check of
\eqref{L12:eq:fY}.

Thus, we have found that both the joint PDF $f_{X_1X_2}(x_1,x_2)$ of the two
random variables $X_1$ and $X_2$, and the PDF $f_Y(y)$ of the single random
variable $Y=X_1X_2$, do exist and are well defined, and yield $\langle
X_1X_2\rangle=\langle Y\rangle$. We will show in Lecture~13 that in the
corresponding quantum case the product $\hat X_1\hat X_2$ is a Hermitian
operator corresponding to $Y=X_1X_2$ only if $\hat X_1\hat X_2-\hat X_2
\hat X_1=0$. When this condition fails, the quantum analogues of both PDFs
$f_Y(y)$ and $f_{X_1X_2}(x_1,x_2)$ do not exist.

\section{The spectral theorem}\label{L12:sec:spectral}
In both classical and quantum mechanics, physical systems are characterized
by some quantities, the so-called physical observables (observables, for
short), which can actually be measured, such as position, momentum, angular
momentum and energy. In classical mechanics an observable is represented by
a real number or a real vector, which provides the observed value of the
quantity when a measurement is made on the system. In quantum mechanics, on
the other hand, an observable is represented by a Hermitian
operator\footnote{Following Sakurai's book, we write ``Hermitian
operators'' to denote both Hermitian matrices and self-adjoint linear
operators.} that may or may not have a definite value, depending on the
manner in which the system is prepared. The ``manner in which a system is
prepared'' is called the quantum state of the system, and it is represented
by a vector in a complex vector space known as Hilbert space. When the
quantum state is an
\origpage{21}
eigenvector of the operator representing the observable, the latter has a
definite value, provided by the eigenvalue associated with that
eigenvector. Vice versa, if the quantum state is not an eigenvector of the
operator representing the observable, the latter does not have a definite
value. In this case, measurements of the observable made on a collection of
identically prepared systems will yield different values of the
observable, not all of them equal. As a result, the measured mean value of
the observable gives the so-called expectation value of the operator with
respect to the quantum state in which the system was prepared
\citep{Sakurai1994}.

In the light of what we have learned in the previous sections, it is
natural to wonder whether it would be possible, given a Hermitian operator
$\hat X$ representing some observable of a quantum system prepared in some
state, to find a corresponding real-valued random variable $X$ whose
expected value coincides with the expectation value of $\hat X$ in that
state. It turns out that the answer to this question is positive, and it is
provided by the \emph{spectral theorem} \citep{Jordan1997,Ballentine1998}.
The latter states that, given a Hermitian operator $\hat X$, there is a
unique family of projection operators $\hat E_X(\lambda)$ depending on the
real parameter $\lambda$, the so-called spectral family, such that, given
an arbitrary normalized vector $|\psi\rangle$, we have
\begin{equation}\label{L12:eq:spectral}   
  \langle\psi|\hat X|\psi\rangle = \int_{\R}\lambda\,f_X^\psi(\lambda)\,
  \dd\lambda ,
\end{equation}
where here and hereafter $\langle\psi|\psi\rangle=1$, and
\begin{equation}\label{L12:eq:fpsi-def}   
  f_X^\psi(\lambda)\,\dd\lambda := \dd\langle\psi|\hat E_X(\lambda)|\psi
  \rangle
\end{equation}
is the probability density function of the random variable $X\sim f_X^\psi
(\lambda)$ associated with the operator $\hat X$. In the last two equations
the subscript ``$X$'' and the superscript ``$\psi$'' remind us that
$f_X^\psi(\lambda)$ is determined by both the operator $\hat X$ and the
quantum state $|\psi\rangle$, because different quantum states produce
distinct expectation values of the same operator. A rigorous proof of this
theorem can be found in section~120 of \citep{RieszNagy1990}.

\origpage{22}
From \eqref{L12:eq:pdf} it follows that the cumulative distribution
function $F_X^\psi(\lambda)$ associated with $f_X^\psi(\lambda)$ is given by
$f_X^\psi(\lambda)\,\dd\lambda=\dd F_X^\psi(\lambda)$. Then
\eqref{L12:eq:fpsi-def} implies
\begin{equation}\label{L12:eq:Fpsi}   
  F_X^\psi(\lambda) = \langle\psi|\hat E_X(\lambda)|\psi\rangle .
\end{equation}
Since any CDF $F_X(x)$ is a monotonically increasing function that tends
to $0$ for $x\to-\infty$ and to $1$ for $x\to\infty$, we may infer that a
spectral family should obey the boundary conditions
\begin{equation}\label{L12:eq:E-limits}   
  \hat E_X(\lambda)\to\hat O \quad\text{for }\lambda\to-\infty , \qquad
  \hat E_X(\lambda)\to\Id \quad\text{for }\lambda\to\infty ,
\end{equation}
where $\hat O$ and $\Id$ are the zero and the identity operators,
respectively.

Our next goal is to find a simple expression for $\hat E_X(\lambda)$ using
only elementary mathematics and the elegant Dirac formulation of quantum
mechanics. For this purpose we will follow closely chapters~1 and~2 of
Ballentine's book \citep{Ballentine1998}, and we will consider the cases of
continuous and discrete spectra separately.

\section{Continuous spectrum}\label{L12:sec:continuous}
Let $\hat X$ be a Hermitian operator having a purely continuous
spectrum\footnote{See section~1.6 of \citep{Sakurai1994} for a quick
review. Following Sakurai's pedagogical spirit, we talk about
eigenvectors and eigenvalues of an operator with a purely continuous
spectrum even when, rigorously speaking, they do not exist. For a gentle
introduction to this topic, the interested reader can consult de la
Madrid's didactic article \citep{deLaMadrid2005}.}:
\begin{equation}\label{L12:eq:eigen-cont}   
  \hat X|\lambda_X\rangle = \lambda\,|\lambda_X\rangle , \qquad (\lambda\in
  \R) .
\end{equation}
The ket $|\lambda_X\rangle$ is an eigenvector of the operator $\hat X$ with
eigenvalue $\lambda$. These eigenvectors have the following properties:
\begin{equation}\label{L12:eq:ortho-cont}   
  \langle\lambda_X|\lambda'_X\rangle = \delta(\lambda-\lambda')
  \quad\text{(orthogonality)} , \qquad
  \int_{\R}|\lambda_X\rangle\langle\lambda_X|\,\dd\lambda = \Id
  \quad\text{(completeness)} ,
\end{equation}
\origpage{23}
where $\Id$ denotes the identity operator. Using \eqref{L12:eq:eigen-cont}
and \eqref{L12:eq:ortho-cont}, we can rewrite the left-hand side of
\eqref{L12:eq:spectral} as
\begin{equation}\label{L12:eq:spectral-cont}   
  \langle\psi|\hat X|\psi\rangle = \langle\psi|\hat X\,\Id|\psi\rangle
  = \int_{\R}\langle\psi|\hat X|\lambda_X\rangle\langle\lambda_X|\psi\rangle
    \,\dd\lambda
  = \int_{\R}\lambda\,|\langle\lambda_X|\psi\rangle|^2\,\dd\lambda .
\end{equation}
Comparison between \eqref{L12:eq:spectral} and \eqref{L12:eq:spectral-cont}
gives
\begin{equation}\label{L12:eq:born}   
  f_X^\psi(\lambda) = |\langle\lambda_X|\psi\rangle|^2 .
\end{equation}
The physical meaning of this formula should be clear: given a physical
system prepared in the state $|\psi\rangle$, the probability $f_X^\psi
(\lambda)\,\dd\lambda$ that a measurement of the observable represented by
$\hat X$ yields a value in the interval $(\lambda,\lambda+\dd\lambda]$ is
equal to the probability that the corresponding random variable $X$ takes
a value within the same interval.

The function $f_X^\psi(\lambda)$ is a proper PDF, because $|\langle
\lambda_X|\psi\rangle|^2\geq0$ and
\begin{equation}\label{L12:eq:born-norm}   
  \int_{\R}|\langle\lambda_X|\psi\rangle|^2\,\dd\lambda = \langle\psi|\psi
  \rangle = 1 ,
\end{equation}
where \eqref{L12:eq:ortho-cont} has been used. We are now able to rewrite
\eqref{L12:eq:fpsi-def} as
\begin{equation}\label{L12:eq:dE}   
  |\langle\lambda_X|\psi\rangle|^2\,\dd\lambda = \dd\langle\psi|\hat
  E_X(\lambda)|\psi\rangle .
\end{equation}
Integrating both sides of \eqref{L12:eq:dE} for $-\infty<\lambda\leq x$, and
using \eqref{L12:eq:E-limits}, we obtain
\begin{equation}\label{L12:eq:intE}   
  \int_{-\infty}^{x}|\langle\lambda_X|\psi\rangle|^2\,\dd\lambda
  = \int_{\langle\psi|\hat E_X(-\infty)|\psi\rangle}^{\langle\psi|\hat E_X(x)
    |\psi\rangle}\dd\langle\psi|\hat E_X(\lambda)|\psi\rangle
  = \langle\psi|\hat E_X(x)|\psi\rangle .
\end{equation}
\origpage{24}
This equation can be rearranged as
\begin{equation}\label{L12:eq:E-psi}   
  \langle\psi|\hat E_X(x)|\psi\rangle = \langle\psi|\Bigl(\int_{-\infty}^{x}
  |\lambda_X\rangle\langle\lambda_X|\,\dd\lambda\Bigr)|\psi\rangle .
\end{equation}
Since this must hold for arbitrary $|\psi\rangle$, we may infer that
(two operators $\hat A$ and $\hat B$ with $\langle\psi|\hat A|\psi\rangle=
\langle\psi|\hat B|\psi\rangle$ for every $|\psi\rangle$ coincide, by
polarization)
\begin{align}
  \hat E_X(x) &= \int_{-\infty}^{x}|\lambda_X\rangle\langle\lambda_X|\,
   \dd\lambda
   = \int_{-\infty}^{\infty}\Hv(x-\lambda)\,|\lambda_X\rangle\langle
     \lambda_X|\,\dd\lambda \notag\\
  &= \int_{-\infty}^{\infty}\Hv(x-\hat X)\,|\lambda_X\rangle\langle
     \lambda_X|\,\dd\lambda
   = \Hv(x-\hat X) , \label{L12:eq:E-H}   
\end{align}
where we have used \eqref{L12:eq:ortho-cont} and the trivial identity
\begin{equation}\label{L12:eq:h-eigen}   
  h(\hat X)|\lambda_X\rangle = h(\lambda)|\lambda_X\rangle ,
\end{equation}
valid for any function $h(x)$. We have thus determined the projection
operators $\hat E_X(x)$ forming the spectral family of the operator $\hat
X$.

The result \eqref{L12:eq:E-H} is important because it allows us to make a
direct connection between quantum operators and quantum states on the one
hand, and random variables on the other. To see this, we use
\eqref{L12:eq:E-H} to rewrite \eqref{L12:eq:Fpsi} as
\begin{equation}\label{L12:eq:F-quantum}   
  F_X^\psi(x) = \langle\psi|\Hv(x-\hat X)|\psi\rangle
  := \langle\Hv(x-\hat X)\rangle_\psi ,
\end{equation}
where the notation used in the second equality is commonplace in textbooks
on quantum mechanics (see, e.g., \citep{GalindoPascual1990}). This equation
should be compared with \eqref{L12:eq:F-H} to appreciate the similarity
between quantum and classical probability distributions:
\begin{equation*}
  F_X(x) = \langle\Hv(x-X)\rangle .   \tag{\ref{L12:eq:F-H}}
\end{equation*}
\origpage{25}
Next, taking the derivative of both sides of \eqref{L12:eq:F-quantum} with
respect to $x$, we find
\begin{equation}\label{L12:eq:f-quantum}   
  f_X^\psi(x) = \langle\psi|\delta(x-\hat X)|\psi\rangle
  := \langle\delta(x-\hat X)\rangle_\psi .
\end{equation}
Again, this equation should be compared with \eqref{L12:eq:f-delta}:
\begin{equation*}
  f_X(x) = \langle\delta(x-X)\rangle .   \tag{\ref{L12:eq:f-delta}}
\end{equation*}

Before discussing the implications of these results, let us notice that
from \eqref{L12:eq:spectral} and \eqref{L12:eq:f-quantum} it follows that,
given any real-valued function $g=g(x)$, $g:\R\to\R$, the expectation value
of the operator $g(\hat X)$ with respect to the vector $|\psi\rangle$ is
given by
\begin{equation}\label{L12:eq:g-quantum}   
  \langle\psi|g(\hat X)|\psi\rangle = \int_{\R}g(x)\,\langle\psi|\delta(x-
  \hat X)|\psi\rangle\,\dd x .
\end{equation}
Since this must hold for arbitrary $|\psi\rangle$, \eqref{L12:eq:g-quantum}
implies
\begin{equation}\label{L12:eq:g-spectral}   
  g(\hat X) = \int_{\R}g(x)\,\delta(x-\hat X)\,\dd x ,
\end{equation}
which is just another common way, not as trivial as it may seem at first
glance, to express the spectral theorem (see, for example, section~15 of
\citep{Jordan1997} for a formal proof). \Cref{L12:eq:g-spectral} is
frequently used in quantum field theory, but it is rarely found in
textbooks. An exception is the book presenting Sidney Coleman's wonderful
lectures on quantum field theory\footnote{See problem~4.3 in
\citep{Coleman2019}.}.

\begin{remark}
For the dimensionless position $\hat X=(\ah+\ad)/\sqrt2$ of a harmonic
oscillator in its ground state, \eqref{L12:eq:born} gives the Gaussian
$f_X^{0}(x)=|\langle x|0\rangle|^2=\pi^{-1/2}e^{-x^2}$. In Lecture~9 we
obtained the same result in a different way, from the normally ordered form
$\delta(x-\hat X)=\pi^{-1/2}\no{e^{-(x-\hat X)^2}}$, whose vacuum
expectation value is found by simply setting $\ah\to0$ and $\ad\to0$: this
is \eqref{L12:eq:f-quantum} at work.
\end{remark}

\subsection{Two technical remarks}\label{L12:sec:remarks}
\origpage{26}
The operator $\delta(\lambda-\hat X)$ is effectively a projector, as shown
in \citep{XuEtAl2021}. This can easily be seen using
\eqref{L12:eq:ortho-cont} and \eqref{L12:eq:h-eigen}:
\begin{align}
  \delta(\lambda-\hat X) &= \delta(\lambda-\hat X)\,\Id
   = \int_{\R}\delta(\lambda-\hat X)\,|\lambda'_X\rangle\langle\lambda'_X|\,
     \dd\lambda' \notag\\
  &= \int_{\R}\delta(\lambda-\lambda')\,|\lambda'_X\rangle\langle
     \lambda'_X|\,\dd\lambda'
   = |\lambda_X\rangle\langle\lambda_X| . \label{L12:eq:delta-proj}
\end{align}
Substituting this result in \eqref{L12:eq:f-quantum}, we obtain again
\eqref{L12:eq:born}. (This is the result proved for the position operator
in Lecture~9.)

For all practical purposes, $\delta(\lambda-\hat X)$ is conveniently
understood in terms of the integral representation \eqref{L12:eq:delta-int}
of the delta distribution, that is
\begin{equation}\label{L12:eq:delta-op}   
  \delta(\lambda-\hat X) = \frac{1}{2\pi}\int_{\R}e^{-is(\lambda-\hat X)}\,
  \dd s .
\end{equation}
By analogy with the classical case \eqref{L12:eq:f-delta2}, we can use this
representation to introduce the \emph{quantum characteristic function}
$\phi_X^\psi(s)$, defined via
\begin{equation}\label{L12:eq:phi-quantum}   
  f_X^\psi(x) = \langle\psi|\delta(x-\hat X)|\psi\rangle
  = \frac{1}{2\pi}\int_{\R}e^{-isx}\,\langle\psi|e^{is\hat X}|\psi\rangle\,
    \dd s
  := \frac{1}{2\pi}\int_{\R}e^{-isx}\,\phi_X^\psi(s)\,\dd s .
\end{equation}
This equation is the quantum counterpart of \eqref{L12:eq:inversion}.

\section{Discrete spectrum}\label{L12:sec:discrete}
When one goes from continuous spectra to discrete ones, things go very
smoothly. Let $\hat A$ be a Hermitian operator having a purely discrete
spectrum:
\origpage{27}
\begin{equation}\label{L12:eq:eigen-disc}   
  \hat A|a_n\rangle = a_n|a_n\rangle , \qquad (n\in\N) .
\end{equation}
The ket $|a_n\rangle$ is an eigenvector of the operator $\hat A$ with
eigenvalue $a_n$. These eigenvectors have the following properties:
\begin{equation}\label{L12:eq:ortho-disc}   
  \langle a_n|a_m\rangle = \delta_{nm} \quad\text{(orthogonality)} ,
  \qquad
  \sum_{n\in\N}|a_n\rangle\langle a_n| = \Id \quad\text{(completeness)} ,
\end{equation}
where $n,m\in\N$.
(For simplicity we assume the eigenvalues to be non-degenerate; for
degenerate eigenvalues $|a_n\rangle\langle a_n|$ is replaced by the projector
onto the corresponding eigenspace.)

Let $A$ be a random variable associated with the quantum operator $\hat A$
via the spectral theorem, with CDF $F_A^\psi(\lambda)$ and PDF $f_A^\psi
(\lambda)$. We leave it to the reader as a simple exercise to show that,
given the quantum state vector
\begin{equation}\label{L12:eq:psi-disc}   
  |\psi\rangle = \sum_{n\in\N}|a_n\rangle\langle a_n|\psi\rangle ,
\end{equation}
one can rewrite the projector $\hat E_A(\lambda)$ from \eqref{L12:eq:E-H} as
\begin{equation}\label{L12:eq:E-disc}   
  \hat E_A(\lambda) = \Hv(\lambda-\hat A)
  = \sum_{n\in\N}\Hv(\lambda-\hat A)\,|a_n\rangle\langle a_n|
  = \sum_{n\in\N}\Hv(\lambda-a_n)\,|a_n\rangle\langle a_n| ,
\end{equation}
where the completeness relation \eqref{L12:eq:ortho-disc} has been used.
From this equation and \eqref{L12:eq:F-quantum} it follows that
\begin{equation}\label{L12:eq:F-disc}   
  F_A^\psi(\lambda) = \langle\psi|\hat E_A(\lambda)|\psi\rangle
  = \sum_{n\in\N}p_A^\psi(a_n)\,\Hv(\lambda-a_n) ,
\end{equation}
where $p_A^\psi(\lambda)$ is the probability mass function of $A$, defined
by
\begin{equation}\label{L12:eq:pmf-quantum}   
  p_A^\psi(\lambda) = \Prob\{A=\lambda\} ,
\end{equation}
\origpage{28}
with
\begin{equation}\label{L12:eq:pmf-born}   
  p_A^\psi(a_n) = |\langle a_n|\psi\rangle|^2 .
\end{equation}
Taking the derivative of \eqref{L12:eq:F-disc} with respect to $\lambda$,
one obtains the PDF
\begin{equation}\label{L12:eq:f-disc}   
  f_A^\psi(\lambda) = \sum_{n\in\N}p_A^\psi(a_n)\,\delta(\lambda-a_n) .
\end{equation}
Finally, substituting \eqref{L12:eq:f-disc} into \eqref{L12:eq:spectral}, we
obtain
\begin{equation}\label{L12:eq:mean-disc}   
  \langle\psi|\hat A|\psi\rangle = \sum_{n\in\N}a_n\,p_A^\psi(a_n) .
\end{equation}
The similarity between the ``quantum'' expression \eqref{L12:eq:f-disc} and
the ``classical'' one \eqref{L12:eq:pdf-pmf}, reproduced below, should be
noticed:
\begin{equation*}
  f_X(x) = \sum_{m=1}^{M}p_X(x_m)\,\delta(x-x_m) .
  \tag{\ref{L12:eq:pdf-pmf}}
\end{equation*}
For example, for the number operator $\hat n=\ad\ah$, whose eigenvalues are
$n=0,1,2,\dots$, in a coherent state $|\alpha\rangle$, $p^\alpha_N(n)=
|\langle n|\alpha\rangle|^2=e^{-|\alpha|^2}|\alpha|^{2n}/n!$: the random
variable associated with $\hat n$ follows a Poisson distribution
(\cref{L12:ex:poisson}).

\begin{table}[t]
\centering
\small
\renewcommand{\arraystretch}{1.5}
\begin{tabular}{ll}
\hline
classical random variable $X$ & quantum observable $\hat X$, state
$|\psi\rangle$\\
\hline
$F_X(x)=\langle\Hv(x-X)\rangle$ & $F_X^\psi(x)=\langle\psi|\Hv(x-\hat X)
|\psi\rangle$\\
$f_X(x)=\langle\delta(x-X)\rangle$ & $f_X^\psi(x)=\langle\psi|\delta(x-\hat
X)|\psi\rangle$\\
$\phi_X(s)=\langle e^{isX}\rangle$ & $\phi_X^\psi(s)=\langle\psi|
e^{is\hat X}|\psi\rangle$\\
$\langle g(X)\rangle=\int g(x)f_X(x)\,\dd x$ & $\langle\psi|g(\hat X)|\psi
\rangle=\int g(x)f_X^\psi(x)\,\dd x$\\
$f_X(x)=\sum_mp_X(x_m)\,\delta(x-x_m)$ & $f_A^\psi(\lambda)=\sum_n|\langle
a_n|\psi\rangle|^2\,\delta(\lambda-a_n)$\\
\hline
\end{tabular}
\caption{Classical random variables and quantum observables: for a single
observable the spectral theorem gives formally identical expressions.}
\label{L12:tab:summary}
\end{table}

Summarizing (\cref{L12:tab:summary}): as long as we deal with a
\emph{single} observable, the spectral theorem provides a random variable
$X\sim f_X^\psi(x)=\langle\delta(x-\hat X)\rangle_\psi$ whose statistics
reproduce those of the measurements of $\hat X$ in the state $|\psi\rangle$,
and all the formulas of classical probability theory carry over. In
Lecture~13 we shall see that this pleasant correspondence breaks down for
two or more observables that do not commute.

\section{Exercises}\label{L12:sec:exercises}
\ifsolutions
Solutions are given in \cref{L12:sec:solutions}.
\fi

\begin{exercise}[Spectral decomposition of a $2\times2$ matrix]
\label{L12:ex:pauli}
Consider the matrices of \cref{L12:sec:prelude}.
\begin{enumerate}[label=(\alph*)]
\item Verify \eqref{L12:eq:A-pauli} and \eqref{L12:eq:sigmay-dec}, and
  check that the matrices $P_{1,2}=(I\pm A)/2$ satisfy $P_i^2=P_i$,
  $P_1P_2=O$ and $P_1+P_2=I$.
\item More generally, let $A=a_0I+\bm a\cdot\bm\sigma$, with $a_0\in\R$,
  $\bm a\in\R^3$, $\bm a\neq0$, and $\bm\sigma$ the vector of Pauli
  matrices. Show that the eigenvalues are $a_0\pm|\bm a|$ and that the
  spectral projectors are $P_\pm=\frac12(I\pm\hat{\bm a}\cdot\bm\sigma)$,
  where $\hat{\bm a}=\bm a/|\bm a|$.
\end{enumerate}
\end{exercise}

\begin{exercise}[Discrete random variables]\label{L12:ex:discrete}
Let $X$ take the values $x_m$ with probabilities $p_m$, $m=1,\dots,M$.
Calculate its characteristic function and show that the inversion formula
\eqref{L12:eq:inversion} reproduces \eqref{L12:eq:pdf-discrete}. Check the
moment formula \eqref{L12:eq:moments} for $n=1$.
\end{exercise}

\begin{exercise}[The product distribution by Fourier inversion]
\label{L12:ex:product}
Let $a=(1-\rho^2)\sigma_1^2\sigma_2^2$ and $b=\rho\,\sigma_1\sigma_2$, so
that $\phi_Y(s)=(1-2ibs+as^2)^{-1/2}$, with $|\rho|<1$.
\begin{enumerate}[label=(\alph*)]
\item Complete the square, $1-2ibs+as^2=a(s-ib/a)^2+c$, and find $c$.
\item Insert $\phi_Y$ in \eqref{L12:eq:rvt-fourier}, shift the integration
  variable to $t=s-ib/a$ (justify the shift of the contour) and use
  $\int_{\R}\cos(ty)\,(t^2+k^2)^{-1/2}\,\dd t=2K_0(k|y|)$ to derive
  \eqref{L12:eq:fY}.
\end{enumerate}
\end{exercise}

\begin{exercise}[Moments of the product]\label{L12:ex:moments}
From \eqref{L12:eq:phiY} and \eqref{L12:eq:moments} show that $\langle Y
\rangle=\rho\,\sigma_1\sigma_2$ and $\langle Y^2\rangle=\sigma_1^2\sigma_2^2
(1+2\rho^2)$. Check the second result directly from the Gaussian moment
$\langle X_1^2X_2^2\rangle$.
\end{exercise}

\begin{exercise}[Photon-number statistics of a coherent state]
\label{L12:ex:poisson}
Let
\begin{equation*}
  |\alpha\rangle = e^{-|\alpha|^2/2}\sum_{n=0}^{\infty}\frac{\alpha^n}
  {\sqrt{n!}}\,|n\rangle
\end{equation*}
be a coherent state and $\hat n=\ad\ah$ the number operator.
\begin{enumerate}[label=(\alph*)]
\item Write $F^\alpha_N(\lambda)=\langle\alpha|\Hv(\lambda-\hat n)|\alpha
  \rangle$ and $f^\alpha_N(\lambda)$ explicitly.
\item Show that the quantum characteristic function is $\phi^\alpha_N(s)=
  \langle\alpha|e^{is\hat n}|\alpha\rangle=\exp[|\alpha|^2(e^{is}-1)]$, and
  deduce $\langle\hat n\rangle=|\alpha|^2$ and $\langle\hat n^2\rangle-
  \langle\hat n\rangle^2=|\alpha|^2$.
\end{enumerate}
\end{exercise}

\ifsolutions
\section{Solutions to the exercises}\label{L12:sec:solutions}

\paragraph{Exercise~\ref*{L12:ex:pauli}.}
(a)~Summing the four matrices in \eqref{L12:eq:A-pauli} gives the diagonal
elements $\frac{a+d}{2}\pm\frac{a-d}{2}$, i.e.\ $a$ and $d$, and the
off-diagonal elements $\frac{b+c}{2}\pm\frac{b-c}{2}$, i.e.\ $b$ and $c$
(note that $i\cdot(-i)=1$ and $i\cdot i=-1$). For $A=\sigma_y$, $A^2=I$
gives $P_1^2=\frac14(I+2A+A^2)=\frac12(I+A)=P_1$, similarly $P_2^2=P_2$, and
$P_1P_2=\frac14(I-A^2)=O$; clearly $P_1+P_2=I$ and $P_1-P_2=A$, which is
\eqref{L12:eq:sigmay-dec}.
(b)~Since $(\bm a\cdot\bm\sigma)^2=|\bm a|^2I$, the matrix $\hat{\bm a}
\cdot\bm\sigma$ squares to $I$ and the same algebra as in (a) shows that
$P_\pm$ are complementary orthogonal projectors. Then $A=a_0(P_++P_-)+
|\bm a|(P_+-P_-)=(a_0+|\bm a|)P_++(a_0-|\bm a|)P_-$, which is the spectral
decomposition. The case \eqref{L12:eq:sigmay} is $a_0=0$, $\bm a=(0,1,0)$.

\paragraph{Exercise~\ref*{L12:ex:discrete}.}
From \eqref{L12:eq:charfun} and \eqref{L12:eq:pdf-discrete},
$\phi_X(s)=\sum_mp_m\,e^{isx_m}$. Then, by \eqref{L12:eq:inversion} and
\eqref{L12:eq:delta-int},
\begin{equation*}
  \frac{1}{2\pi}\int_{\R}e^{-isx}\phi_X(s)\,\dd s
  = \sum_{m}p_m\,\frac{1}{2\pi}\int_{\R}e^{-is(x-x_m)}\,\dd s
  = \sum_mp_m\,\delta(x-x_m) .
\end{equation*}
Finally $\phi_X'(0)/i=\sum_mp_mx_m=\langle X\rangle$.

\paragraph{Exercise~\ref*{L12:ex:product}.}
(a)~$a(s-ib/a)^2=as^2-2ibs-b^2/a$, so $c=1+b^2/a=(a+b^2)/a=\sigma_1^2
\sigma_2^2/a=1/(1-\rho^2)$.
(b)~With $s=t+ib/a$, $e^{-isy}=e^{-ity}e^{by/a}$, and
\begin{equation*}
  f_Y(y) = \frac{e^{by/a}}{2\pi\sqrt a}\int_{\R}\frac{e^{-ity}}{\sqrt{t^2+
  c/a}}\,\dd t = \frac{e^{by/a}}{\pi\sqrt a}\,K_0\Bigl(\sqrt{\frac ca}\,
  |y|\Bigr) .
\end{equation*}
The shift is allowed because the branch points of $(at^2+c)^{-1/2}$ in the
$s$ plane lie at $s=ib/a\pm i\sqrt{c/a}$, and the line $\operatorname{Im}s
=b/a$ can be moved back to the real axis without crossing them, since
$|b/a|<\sqrt{c/a}$ (i.e.\ $b^2<a+b^2$); the integrand decays at large
$|\operatorname{Re}s|$. Now $\sqrt a=\sigma_1\sigma_2\sqrt{1-\rho^2}=D$,
$b/a=\rho/[\sigma_1\sigma_2(1-\rho^2)]$ and $\sqrt{c/a}=1/[\sigma_1\sigma_2
(1-\rho^2)]$, which gives \eqref{L12:eq:fY}.

\paragraph{Exercise~\ref*{L12:ex:moments}.}
With $u(s)=1-2ibs+as^2$, $\phi_Y=u^{-1/2}$, $\phi_Y'=-\frac12u'u^{-3/2}$ and
$\phi_Y''=-\frac12u''u^{-3/2}+\frac34u'^2u^{-5/2}$. At $s=0$: $u=1$,
$u'=-2ib$, $u''=2a$, so $\phi_Y'(0)=ib$ and $\phi_Y''(0)=-a-3b^2$. Hence
$\langle Y\rangle=\phi'_Y(0)/i=b=\rho\,\sigma_1\sigma_2$ and $\langle Y^2
\rangle=-\phi_Y''(0)=a+3b^2=\sigma_1^2\sigma_2^2(1+2\rho^2)$. Directly, by
Isserlis' (Wick's) theorem for zero-mean Gaussian variables, $\langle
X_1^2X_2^2\rangle=\langle X_1^2\rangle\langle X_2^2\rangle+2\langle X_1X_2
\rangle^2=\sigma_1^2\sigma_2^2+2\rho^2\sigma_1^2\sigma_2^2$.

\paragraph{Exercise~\ref*{L12:ex:poisson}.}
(a)~By \eqref{L12:eq:F-disc} and \eqref{L12:eq:f-disc}, with $p_n=e^{-|
\alpha|^2}|\alpha|^{2n}/n!$,
\begin{equation*}
  F^\alpha_N(\lambda) = \sum_{n=0}^{\infty}p_n\,\Hv(\lambda-n) ,
  \qquad
  f^\alpha_N(\lambda) = \sum_{n=0}^{\infty}p_n\,\delta(\lambda-n) .
\end{equation*}
(b)~$\phi^\alpha_N(s)=\sum_np_n\,e^{isn}=e^{-|\alpha|^2}\sum_n(|\alpha|^2
e^{is})^n/n!=\exp[|\alpha|^2(e^{is}-1)]$, the characteristic function of a
Poisson distribution. Then $\phi'(0)/i=|\alpha|^2$ and $-\phi''(0)=|\alpha|^4
+|\alpha|^2$, so that the variance is $|\alpha|^2$, equal to the mean.
\fi

%
%
%
%
\lecture{13}{Quantum and Classical Random Variables II}
\renewcommand{\origprefix}{p.\,}   
\providecommand{\Hv}{\mathrm{H}}             
\providecommand{\Prob}{\operatorname{prob}}  
\providecommand{\N}{\mathbb{N}}               

\begin{lecturesummary}
In Lecture~12 we saw that the spectral theorem associates with every
Hermitian operator $\hat X$ and state $|\psi\rangle$ a random variable with
probability density $\langle\psi|\delta(x-\hat X)|\psi\rangle$, formally
identical to the classical $\langle\delta(x-X)\rangle$. Here we consider two
or more observables. For compatible observables a joint probability density
exists and is given by the same formula as in classical probability theory.
For incompatible observables it does not: a joint density would require a
basis of common eigenvectors, which exists only if the operators commute.
One can still construct quasi-probability distributions, with the correct
marginals but taking negative values. We illustrate these ideas with the sum
and the product of the position and momentum of a harmonic oscillator in
its ground state, and compare them with the classical results of
Lecture~12.
\end{lecturesummary}

\lecturetoc

\section{Results from Lecture 12}\label{L13:sec:recap}
We collect here the results of Lecture~12 that will be needed, with the
same notation: capital letters $X$ denote random variables and lowercase
letters $x$ their values; $\Hv(x)$ is the Heaviside step function and
$\delta(x)$ the Dirac delta distribution.

\paragraph{Classical random variables.}
A random variable $X$ with probability density function (PDF) $f_X(x)$ and
cumulative distribution function (CDF) $F_X(x)=\Prob\{X\leq x\}$ satisfies
\begin{equation}\label{L13:eq:cl-single}
  f_X(x) = \langle\delta(x-X)\rangle , \qquad
  F_X(x) = \langle\Hv(x-X)\rangle , \qquad
  \langle g(X)\rangle = \int_{\R}g(x)\,f_X(x)\,\dd x .
\end{equation}
For a discrete random variable, which takes the values $x_m$ with
probabilities $p_X(x_m)=\Prob\{X=x_m\}$,
\begin{equation}\label{L13:eq:cl-pmf}
  f_X(x) = \sum_{m}p_X(x_m)\,\delta(x-x_m) .
\end{equation}
For a random vector $\bm X=(X_1,\dots,X_N)$ the joint PDF and the RVT
theorem for $Y=g(\bm X)$ read
\begin{equation}\label{L13:eq:cl-joint}
  f_{X_1\cdots X_N}(\bm x) = \Bigl\langle\prod_{n=1}^{N}\delta(x_n-X_n)
  \Bigr\rangle , \qquad
  f_Y(y) = \bigl\langle\delta\bigl(y-g(\bm X)\bigr)\bigr\rangle .
\end{equation}
The characteristic function $\phi_X(s)=\langle e^{isX}\rangle$ determines
the PDF and the moments:
\begin{equation}\label{L13:eq:cl-phi}
  f_X(x) = \frac{1}{2\pi}\int_{\R}e^{-isx}\phi_X(s)\,\dd s , \qquad
  \langle X^n\rangle = \frac{1}{i^n}\,\frac{\dd^n\phi_X(s)}{\dd s^n}
  \Big|_{s=0} .
\end{equation}

\paragraph{Quantum observables.}
Given a Hermitian operator $\hat X$ with eigenvectors $\hat X|\lambda_X
\rangle=\lambda|\lambda_X\rangle$ and a normalized state $|\psi\rangle$, the
spectral theorem provides a random variable $X\sim f_X^\psi(x)$ with
\begin{equation}\label{L13:eq:q-single}
  f_X^\psi(x) = \langle\psi|\delta(x-\hat X)|\psi\rangle
  = |\langle x_X|\psi\rangle|^2 , \qquad
  \langle\psi|g(\hat X)|\psi\rangle = \int_{\R}g(x)\,f_X^\psi(x)\,\dd x ,
\end{equation}
and with the quantum characteristic function
\begin{equation}\label{L13:eq:q-phi}
  \phi_X^\psi(s) = \langle\psi|e^{is\hat X}|\psi\rangle , \qquad
  \delta(x-\hat X) = \frac{1}{2\pi}\int_{\R}e^{-is(x-\hat X)}\,\dd s .
\end{equation}
The operator $\delta(\lambda-\hat X)=|\lambda_X\rangle\langle\lambda_X|$ is a
projector, and the eigenvectors satisfy $\langle\lambda_X|\lambda'_X\rangle=
\delta(\lambda-\lambda')$ and $\int|\lambda_X\rangle\langle\lambda_X|\,
\dd\lambda=\Id$. For a discrete spectrum, $\hat A|a_n\rangle=a_n|a_n\rangle$,
$f_A^\psi(\lambda)=\sum_n|\langle a_n|\psi\rangle|^2\,\delta(\lambda-a_n)$.

\paragraph{Two Gaussian random variables.}
Let $\bm X=(X_1,X_2)$ be a Gaussian random vector with zero means,
variances $\sigma_1^2$, $\sigma_2^2$ and correlation coefficient $\rho$, so
that the marginals are
\begin{equation}\label{L13:eq:cl-marg}
  f_{X_n}(x_n) = \frac{1}{\sqrt{2\pi}\,\sigma_n}\,e^{-x_n^2/(2\sigma_n^2)} ,
  \qquad (n=1,2) .
\end{equation}
The sum $W=X_1+X_2$ is Gaussian, with variance $\sigma^2=\sigma_1^2+2\rho
\sigma_1\sigma_2+\sigma_2^2$:
\begin{equation}\label{L13:eq:cl-W}
  f_W(w) = \frac{1}{\sqrt{2\pi}\,\sigma}\,e^{-w^2/(2\sigma^2)} , \qquad
  \phi_W(s) = e^{-s^2\sigma^2/2} .
\end{equation}
The product $Y=X_1X_2$ has $\langle Y\rangle=\rho\,\sigma_1\sigma_2$ and
\begin{subequations}\label{L13:eq:cl-Y}
\begin{align}
  f_Y(y) &= \frac{1}{\pi D}\exp\Bigl(\frac{\rho\,y}{\sigma_1\sigma_2(1-
   \rho^2)}\Bigr)K_0\Bigl(\frac{|y|}{\sigma_1\sigma_2(1-\rho^2)}\Bigr) ,
   \label{L13:eq:cl-fY}\\
  \phi_Y(s) &= \frac{1}{\sqrt{1+s^2(1-\rho^2)\,\sigma_1^2\sigma_2^2-2is\rho\,
   \sigma_1\sigma_2}} , \label{L13:eq:cl-phiY}
\end{align}
\end{subequations}
where $D=\sigma_1\sigma_2\sqrt{1-\rho^2}$ and $K_0$ is the modified Bessel
function of the second kind.

\section{Random variables in classical and quantum mechanics}
\label{L13:sec:rv}
\origpage{28}
We have just seen how an informal use of generalized functions and of
Dirac's ket and bra notation makes it possible to obtain simple expressions
for quantum probability distributions that are formally identical to the
classical ones. In practice, as far as we are concerned with a single
observable of a physical system prepared in a specific manner described by
the quantum state vector $|\psi\rangle$, the spectral theorem gives us a
one-to-one correspondence between the Hermitian quantum operator $\hat X$
representing the observable, and the real-valued random variable $X\sim
f_X^\psi(x)=\langle\delta(x-\hat X)\rangle_\psi$. The importance of the
spectral theorem lies in the fact that it not only gives us the
correspondence between $\hat X$ and $X$, but also the explicit recipe for
building the PDF of $X$.

Unfortunately, things are not always so pleasant when we consider the case
of two or more observables of a quantum system. As we shall see, in this
case there is a striking difference between compatible and incompatible
observables.

\section{Compatible observables}\label{L13:sec:compatible}
\origpage{29}
In quantum mechanics, compatible observables are represented by Hermitian
operators that commute with each other \citep{Sakurai1994}. In this case
the generalization of the spectral theorem to two or more Hermitian
operators is straightforward (see, for example, sections~16 and~25 of
\citep{Jordan1997} for a technical discussion). Let $\{\hat X_1,\dots,\hat
X_N\}$ be a complete set of $N$ commuting operators, and let $|\psi\rangle$
be a normalized vector. Then, the joint PDF $f^\psi_{X_1\cdots X_N}(x_1,\dots,
x_N)=f^\psi_{X_1\cdots X_N}(\bm x)$ of the random vector $\bm X=(X_1,\dots,
X_N)$, such that
\begin{equation}\label{L13:eq:joint-mean}   
  \langle\psi|\hat X_n|\psi\rangle = \int_{\R^N}x_n\,f^\psi_{X_1\cdots X_N}
  (\bm x)\,\dd^Nx ,
\end{equation}
where $\dd^Nx:=\dd x_1\cdots\dd x_N$, can be found simply by rewriting the
classical formula \eqref{L13:eq:cl-joint} with the random variables
$(X_1,\dots,X_N)$ replaced by the corresponding operators $(\hat X_1,\dots,
\hat X_N)$:
\begin{equation}\label{L13:eq:joint-q}   
  f^\psi_{X_1\cdots X_N}(x_1,\dots,x_N) = \langle\psi|\prod_{n=1}^{N}
  \delta\bigl(x_n-\hat X_n\bigr)|\psi\rangle .
\end{equation}
It should be noticed that, since the operators $\{\hat X_1,\dots,\hat X_N\}$
commute with each other, the product above is perfectly well defined and
any choice of the order of the $N$ delta distributions is permitted.

The demonstration of this statement amounts to a straightforward
calculation. Let $g(x_1,\dots,x_N):=g(\bm x)$ be a function $g:\R^N\to\R$
such that $[g(\hat X_1,\dots,\hat X_N)]^\dagger=g(\hat X_1,\dots,\hat X_N):=
g(\hat{\bm X})$, and let $\{|x'_1,\dots,x'_N\rangle\}:=\{|\bm x'\rangle\}$ be
a complete orthonormal basis for the Hilbert space of the system, such that
$\hat X_n|\bm x'\rangle=x'_n|\bm x'\rangle$. Then, using the completeness
relation
\begin{equation}\label{L13:eq:joint-complete}   
  \int_{\R^N}|\bm x'\rangle\langle\bm x'|\,\dd^Nx' = \Id ,
\end{equation}
it is not difficult to show that
\begin{equation}\label{L13:eq:joint-g}   
  \langle\psi|g(\hat{\bm X})|\psi\rangle
  = \int_{\R^N}\langle\psi|g(\hat{\bm X})|\bm x'\rangle\langle\bm x'|\psi
    \rangle\,\dd^Nx'
  = \int_{\R^N}g(\bm x')\,|\langle\bm x'|\psi\rangle|^2\,\dd^Nx' .
\end{equation}
\origpage{30}
This equation implies
\begin{equation}\label{L13:eq:joint-born}   
  f^\psi_{X_1\cdots X_N}(\bm x) = |\langle\bm x|\psi\rangle|^2 ,
\end{equation}
which is just the $N$-dimensional generalization of
\eqref{L13:eq:q-single}. This result is clearly in agreement with
\eqref{L13:eq:joint-q}, because
\begin{align}
  f^\psi_{X_1\cdots X_N}(\bm x)
  &= \langle\psi|\prod_{n=1}^{N}\delta\bigl(x_n-\hat X_n\bigr)|\psi\rangle
   = \int_{\R^N}\langle\psi|\prod_{n=1}^{N}\delta\bigl(x_n-\hat X_n\bigr)
     |\bm x'\rangle\langle\bm x'|\psi\rangle\,\dd^Nx' \notag\\
  &= \int_{\R^N}\prod_{n=1}^{N}\delta\bigl(x_n-x'_n\bigr)\,|\langle\bm x'|
     \psi\rangle|^2\,\dd^Nx'
   = |\langle\bm x|\psi\rangle|^2 . \label{L13:eq:joint-check}
\end{align}

\paragraph{Examples.}
Consider the three orthogonal components of the vector position operator
$\hat{\bm Q}=(\hat Q_1,\hat Q_2,\hat Q_3)$. These operators commute with each
other, $[\hat Q_n,\hat Q_m]=0$, and have a continuous spectrum:
$\hat Q_n|q_1,q_2,q_3\rangle=q_n|q_1,q_2,q_3\rangle$, $q_n\in\R$,
$(n,m=1,2,3)$. In this case \eqref{L13:eq:joint-check} gives the joint PDF
\begin{equation}\label{L13:eq:joint-Q}   
  f^\psi_{Q_1Q_2Q_3}(q_1,q_2,q_3) = |\langle q_1,q_2,q_3|\psi\rangle|^2 ,
\end{equation}
the familiar probability density of finding the particle at the point
$(q_1,q_2,q_3)$.

For operators with discrete spectra, things go the same way. Let $\hat A$
and $\hat B$ be commuting operators with discrete eigenvalues $a_n$ and $b_m$
associated with the common eigenvectors $|a_n,b_m\rangle$. Born's rule tells
us that, given the quantum state vector $|\psi\rangle$, the probability that
the operator $\hat A$ takes the value $a_n$ and the operator $\hat B$ takes
the value $b_m$ is simply $|\langle a_n,b_m|\psi\rangle|^2$. This implies the
existence of the joint probability mass function
\begin{equation}\label{L13:eq:joint-pmf}   
  p^\psi_{AB}(a_n,b_m) = |\langle a_n,b_m|\psi\rangle|^2 ,
\end{equation}
\origpage{31}
and of the joint PDF
\begin{equation}\label{L13:eq:joint-pdf-disc}   
  f^\psi_{AB}(x,y) = \sum_{n,m\in\N}p^\psi_{AB}(a_n,b_m)\,\delta(x-a_n)\,
  \delta(y-b_m) .
\end{equation}

\section{Incompatible observables}\label{L13:sec:incompatible}
Things get more complicated when dealing with two or more incompatible
observables, which are represented by operators that do not commute with
each other \citep{Sakurai1994}. To show this, consider two observables
represented by the Hermitian operators $\hat X$ and $\hat Y$ such that
$[\hat X,\hat Y]=\hat C\neq\hat O$. From the spectral theorem we know that,
given a quantum state vector $|\psi\rangle$, there are two random variables
$X$ and $Y$ such that
\begin{equation}\label{L13:eq:XY-marg}   
  X\sim f_X^\psi(x) = \langle\psi|\delta(x-\hat X)|\psi\rangle , \qquad
  Y\sim f_Y^\psi(y) = \langle\psi|\delta(y-\hat Y)|\psi\rangle .
\end{equation}
Suppose the two observables are physically related to each other (think,
for example, of the position and momentum of a particle at a given instant
of time). Then it would seem reasonable to assume the existence of a joint
PDF, say $f^\psi_{XY}(x,y)$, such that $\bm X=(X,Y)\sim f^\psi_{XY}(x,y)$.
Such a PDF should have the standard properties of a probability density
function, namely $f^\psi_{XY}(x,y)\geq0$, and
\begin{equation}\label{L13:eq:joint-norm}   
  \int_{\R^2}f^\psi_{XY}(x,y)\,\dd x\,\dd y = 1 .
\end{equation}
Moreover, it should generate the correct marginal density functions
$f^\psi_X(x)$ and $f^\psi_Y(y)$, which are known from \eqref{L13:eq:XY-marg}:
\begin{subequations}\label{L13:eq:joint-marg}   
\begin{align}
  f_X^\psi(x) &= \int_{\R}f^\psi_{XY}(x,y)\,\dd y = \langle\psi|\delta(x-
   \hat X)|\psi\rangle ,\\
  f_Y^\psi(y) &= \int_{\R}f^\psi_{XY}(x,y)\,\dd x = \langle\psi|\delta(y-
   \hat Y)|\psi\rangle .
\end{align}
\end{subequations}
However, it is not difficult to show that such an $f^\psi_{XY}(x,y)$ cannot
exist.

\origpage{32}
For this purpose, let us suppose that the two random variables $X$ and $Y$
defined by \eqref{L13:eq:XY-marg} could be sampled simultaneously
\citep{PapoulisPillai2002}. This means that there would be an experiment
yielding a single outcome $\omega\in\Omega$ such that $X(\omega)=x$ and
$Y(\omega)=y$, where $\Omega$ denotes, as usual, the sample space of the
experiment. This is a key point for simultaneous sampling: a single outcome
of the experiment determines the value of both random variables. By
definition, the probability that in a single run of the experiment the
outcome $\omega$ occurs, so that $X$ takes a value in the interval
$(x,x+\dd x]$ and simultaneously $Y$ takes a value in the interval $(y,y+
\dd y]$, is given by the joint probability density function
$f^\psi_{XY}(x,y)$ \citep{PapoulisPillai2002}:
\begin{equation}\label{L13:eq:joint-prob}   
  f^\psi_{XY}(x,y)\,\dd x\,\dd y = \Prob\bigl\{x<X\leq x+\dd x,\ y<Y\leq y+
  \dd y\bigr\} ,
\end{equation}
for all $x,y\in\R$. However, if $X$ and $Y$ could be sampled
simultaneously, so that $X(\omega)=x$ and $Y(\omega)=y$, then the
corresponding operators $\hat X$ and $\hat Y$ could take the values $x$ and
$y$ simultaneously. This means that there would exist a hypothetical
orthonormal basis $\{|x_X,y_Y\rangle\}$ of simultaneous eigenvectors of
$\hat X$ and $\hat Y$, such that $\hat X|x_X,y_Y\rangle=x|x_X,y_Y\rangle$ and
$\hat Y|x_X,y_Y\rangle=y|x_X,y_Y\rangle$ for all $x,y\in\R$. However, it is
not difficult to show that if such a basis exists, then $\hat X$ and $\hat
Y$ must commute. To this end, suppose that the hypothetical basis vectors
$|x_X,y_Y\rangle$ above do exist. This would imply
\begin{equation}\label{L13:eq:comm-zero}   
  [\hat X,\hat Y]\,|x_X,y_Y\rangle = \hat X\hat Y|x_X,y_Y\rangle-\hat Y\hat
  X|x_X,y_Y\rangle = (yx-xy)\,|x_X,y_Y\rangle = 0 ,
\end{equation}
for all $x,y\in\R$. Next, consider a perfectly arbitrary vector
$|\psi\rangle$, $\langle\psi|\psi\rangle=1$, defined by
\begin{equation}\label{L13:eq:psi-expand}   
  |\psi\rangle = \int_{\R^2}\psi(x,y)\,|x_X,y_Y\rangle\,\dd x\,\dd y ,
\end{equation}
\origpage{33}
where $\psi(x,y)$ is any square-integrable complex-valued function, $\psi:
\R^2\to\C$. Then, using \eqref{L13:eq:comm-zero} we could calculate
straightforwardly
\begin{equation}\label{L13:eq:comm-psi}   
  [\hat X,\hat Y]\,|\psi\rangle = \int_{\R^2}\psi(x,y)\,[\hat X,\hat Y]\,
  |x_X,y_Y\rangle\,\dd x\,\dd y = 0 .
\end{equation}
Since this must hold for any vector $|\psi\rangle$, we may infer that $[\hat
X,\hat Y]=\hat O$. Therefore, such an orthonormal basis $\{|x_X,y_Y\rangle\}$
does not exist if $[\hat X,\hat Y]\neq\hat O$ (see also
\citep[Ch.~V, Sec.~14]{Messiah1961}).

So, we have learned that it is impossible to find a joint PDF for two
random variables corresponding to two noncommuting operators. However, we
will see that it is still possible to find the so-called
\emph{quasi-probability distributions} for such random variables, which are
functions satisfying \eqref{L13:eq:joint-norm} and \eqref{L13:eq:joint-marg}
but are not everywhere nonnegative. A very famous example of a
quasi-probability distribution is the Wigner function (see, for example,
\citep{Case2008} and references therein). In the next section we show how
quasi-probability distributions arise in the case of random variables
associated with the sum and the product of two noncommuting operators. The
corresponding classical cases were presented in Lecture~12 and are
summarized in \cref{L13:sec:recap}.

\section{A case study: sum and product of two noncommuting operators}
\label{L13:sec:case}
To clarify the problems occurring with incompatible observables, we now
consider the sum and the product of two noncommuting Hermitian operators.
In the analogous classical cases we found that, given the random vector
$\bm X=(X,Y)\sim f_{XY}(x,y)$ with $X\sim f_X(x)$ and
\origpage{34}
$Y\sim f_Y(y)$, one can calculate the expected values $\langle X+Y\rangle$
and $\langle XY\rangle$ as
\begin{subequations}\label{L13:eq:cl-sum-prod}   
\begin{align}
  \langle X+Y\rangle &= \int_{\R^2}(x+y)\,f_{XY}(x,y)\,\dd x\,\dd y
   = \int_{\R}x\,f_X(x)\,\dd x+\int_{\R}y\,f_Y(y)\,\dd y ,\\
  \langle XY\rangle &= \int_{\R^2}x\,y\,f_{XY}(x,y)\,\dd x\,\dd y ,
\end{align}
\end{subequations}
where $f_X(x)$ and $f_Y(y)$ are the marginal PDFs of $X$ and $Y$.

Now we will try to extend these results to the quantum realm, showing that,
given two Hermitian operators $\hat X$ and $\hat Y$ such that $[\hat X,\hat Y]
\neq\hat O$, and given a vector $|\psi\rangle$, the quantum analogue of
\eqref{L13:eq:cl-sum-prod} can be written in a similar manner as
\begin{subequations}\label{L13:eq:q-sum-prod}   
\begin{align}
  \langle\hat X+\hat Y\rangle_\psi &= \int_{\R^2}(\lambda+\mu)\,f(\lambda,
   \mu)\,\dd\lambda\,\dd\mu
   = \int_{\R}\lambda\,f_X^\psi(\lambda)\,\dd\lambda+\int_{\R}\mu\,
     f_Y^\psi(\mu)\,\dd\mu , \label{L13:eq:q-sum}\\
  \frac12\langle\hat X\hat Y+\hat Y\hat X\rangle_\psi &= \int_{\R^2}\lambda
   \,\mu\,f(\lambda,\mu)\,\dd\lambda\,\dd\mu , \label{L13:eq:q-prod}
\end{align}
\end{subequations}
where $f^\psi_X(\lambda)$ and $f^\psi_Y(\mu)$ are defined by
\eqref{L13:eq:XY-marg}. However, differently from
\eqref{L13:eq:cl-sum-prod}, we will find that $f(\lambda,\mu)\in\R$ is not
identifiable with a PDF, because it can take negative values.

Here and below we assume that $\hat X$ and $\hat Y$, with $[\hat X,\hat Y]=
\hat C\neq\hat O$, satisfy the eigenvalue equations
\begin{equation}\label{L13:eq:XY-eigen}   
  \hat X|\lambda_X\rangle = \lambda|\lambda_X\rangle , \qquad
  \hat Y|\mu_Y\rangle = \mu|\mu_Y\rangle , \qquad (\lambda,\mu\in\R) ,
\end{equation}
where the eigenvectors are orthogonal, $\langle\lambda_X|\lambda'_X\rangle=
\delta(\lambda-\lambda')$ and $\langle\mu_Y|\mu'_Y\rangle=\delta(\mu-\mu')$,
and form complete bases for the Hilbert space of the system: $\Id=\Id_X:=
\int_{\R}|\lambda_X\rangle\langle\lambda_X|\,\dd\lambda$ and $\Id=\Id_Y:=
\int_{\R}|\mu_Y\rangle\langle\mu_Y|\,\dd\mu$.

\subsection{Sum of two noncommuting operators}\label{L13:sec:sum}
\origpage{35}
Let us calculate
\begin{align}
  \langle\psi|\hat X+\hat Y|\psi\rangle
  &= \langle\psi|\hat X\,\Id_X+\hat Y\,\Id_Y|\psi\rangle \notag\\
  &= \int_{\R}\lambda\,\langle\psi|\lambda_X\rangle\langle\lambda_X|\psi
     \rangle\,\dd\lambda+\int_{\R}\mu\,\langle\psi|\mu_Y\rangle\langle\mu_Y|
     \psi\rangle\,\dd\mu \notag\\
  &= \int_{\R}\lambda\,f_X^\psi(\lambda)\,\dd\lambda+\int_{\R}\mu\,
     f_Y^\psi(\mu)\,\dd\mu . \label{L13:eq:sum-std}   
\end{align}
This proves the second equality in \eqref{L13:eq:q-sum}. This is a pretty
standard calculation, but not a very enlightening one. So now let us try to
rewrite this formula as a double integral, using the identity operator
again:
\begin{align}
  \langle\psi|\hat X+\hat Y|\psi\rangle
  &= \int_{\R}\lambda\,\langle\psi|\lambda_X\rangle\langle\lambda_X|\Id_Y
     |\psi\rangle\,\dd\lambda+\int_{\R}\mu\,\langle\psi|\Id_X|\mu_Y\rangle
     \langle\mu_Y|\psi\rangle\,\dd\mu \notag\\
  &= \int_{\R^2}(\lambda+\mu)\,z(\lambda,\mu)\,\dd\lambda\,\dd\mu ,
     \label{L13:eq:sum-z}   
\end{align}
where we have defined
\begin{equation}\label{L13:eq:z}   
  z(\lambda,\mu) := \langle\psi|\lambda_X\rangle\langle\lambda_X|\mu_Y\rangle
  \langle\mu_Y|\psi\rangle .
\end{equation}
In passing we note that this function can also be written as follows:
\begin{align}
  \langle\psi|\delta(\lambda-\hat X)\,\delta(\mu-\hat Y)|\psi\rangle
  &= \langle\psi|\delta(\lambda-\hat X)\,\Id_X\,\delta(\mu-\hat Y)\,\Id_Y|
     \psi\rangle \notag\\
  &= \int_{\R^2}\delta(\lambda-\lambda')\,\delta(\mu-\mu')\,\langle\psi|
     \lambda'_X\rangle\langle\lambda'_X|\mu'_Y\rangle\langle\mu'_Y|\psi
     \rangle\,\dd\lambda'\,\dd\mu' \notag\\
  &= z(\lambda,\mu) . \label{L13:eq:z-delta}   
\end{align}
\origpage{36}
This equation is reminiscent of the expression \eqref{L13:eq:joint-q} for
the joint PDF of compatible observables. However, the connection is only
formal, because in this case $\delta(\lambda-\hat X)\,\delta(\mu-\hat Y)$ is
not a Hermitian operator.

From $\langle\psi|\hat X+\hat Y|\psi\rangle=\langle\psi|\hat X+\hat Y|\psi
\rangle^*$ it follows that we are permitted to rewrite
\begin{equation}\label{L13:eq:sum-f}   
  \langle\psi|\hat X+\hat Y|\psi\rangle = \int_{\R^2}(\lambda+\mu)\,
  f(\lambda,\mu)\,\dd\lambda\,\dd\mu ,
\end{equation}
where
\begin{equation}\label{L13:eq:f}   
  f(\lambda,\mu) = \frac{z(\lambda,\mu)+z^*(\lambda,\mu)}{2}\in\R .
\end{equation}
This proves the first equality in \eqref{L13:eq:q-sum}. Via a simple direct
calculation we can verify that
\begin{equation}\label{L13:eq:f-norm}   
  \int_{\R^2}f(\lambda,\mu)\,\dd\lambda\,\dd\mu = 1 ,
\end{equation}
and that
\begin{equation}\label{L13:eq:f-marg}   
  f_X^\psi(\lambda) = \int_{\R}f(\lambda,\mu)\,\dd\mu = |\langle\lambda_X|
  \psi\rangle|^2 , \qquad
  f_Y^\psi(\mu) = \int_{\R}f(\lambda,\mu)\,\dd\lambda = |\langle\mu_Y|\psi
  \rangle|^2 .
\end{equation}
(Indeed, $\int z(\lambda,\mu)\,\dd\mu=\langle\psi|\lambda_X\rangle\langle
\lambda_X|\Id_Y|\psi\rangle=|\langle\lambda_X|\psi\rangle|^2$ is real, and
similarly for the $\lambda$ integral; a further integration gives
$\langle\psi|\psi\rangle=1$.) Despite these appealing properties,
$f(\lambda,\mu)$ cannot be regarded as a PDF, because it may take negative
values. Therefore, $f(\lambda,\mu)$ is an example of what is typically
called a \emph{quasi-probability distribution}.

\begin{histnote}
The complex function $z(\lambda,\mu)$ of \eqref{L13:eq:z} was introduced by
Kirkwood \citep{Kirkwood1933} and, independently, by Dirac
\citep{Dirac1945}, and is known today as the Kirkwood--Dirac
quasi-probability distribution. Its real part \eqref{L13:eq:f} is the
Margenau--Hill distribution \citep{MargenauHill1961}, which arose from an
attempt to define correlations between the results of measurements of
incompatible observables and led to negative ``joint probabilities''. The
Wigner function is a different quasi-probability distribution with the same
marginals.
\end{histnote}

Next, by analogy with the classical equation for $\langle W\rangle$ in
Lecture~12, we want to show an alternative way to calculate $\langle\psi|
\hat X+\hat Y|\psi\rangle$. This method is based on considering the
Hermitian operator $\hat W=\hat X+\hat Y$ as a whole and applying
\eqref{L13:eq:q-single}.
\origpage{37}
In this way we find
\begin{align}
  \langle\psi|\hat W|\psi\rangle
  &= \int_{\R}w\,\langle\psi|\delta(w-\hat W)|\psi\rangle\,\dd w
   = \int_{\R}w\,\Biggl[\frac{1}{2\pi}\int_{\R}e^{-isw}\,
     \underbrace{\langle\psi|e^{is(\hat X+\hat Y)}|\psi\rangle}_{=\,
     \phi_W^\psi(s)}\,\dd s\Biggr]\dd w \notag\\
  &= \int_{\R}w\,f_W^\psi(w)\,\dd w , \label{L13:eq:W-mean}   
\end{align}
where \eqref{L13:eq:q-phi} has been used and the term in square brackets is
$f_W^\psi(w)$. From \eqref{L13:eq:q-single} we know that if $\hat W$
satisfies the eigenvalue equation $\hat W|\lambda_W\rangle=\lambda|\lambda_W
\rangle$, with $\lambda\in\R$, then
\begin{equation}\label{L13:eq:fW-born}   
  f_W^\psi(\lambda) = |\langle\lambda_W|\psi\rangle|^2 .
\end{equation}

\subsection{Product of two noncommuting operators}\label{L13:sec:product}
Let us now consider the product $\hat X\hat Y$ and calculate
\begin{align}
  \langle\psi|\hat X\hat Y|\psi\rangle &= \langle\psi|\hat X\,\Id_X\,\hat Y\,
   \Id_Y|\psi\rangle
   = \int_{\R^2}\lambda\,\mu\,\langle\psi|\lambda_X\rangle\langle\lambda_X|
    \mu_Y\rangle\langle\mu_Y|\psi\rangle\,\dd\lambda\,\dd\mu \notag\\
  &:= \int_{\R^2}\lambda\,\mu\,z(\lambda,\mu)\,\dd\lambda\,\dd\mu ,
   \label{L13:eq:prod-z}   
\end{align}
where $z(\lambda,\mu)$ is still defined by \eqref{L13:eq:z}. This shows that
$z(\lambda,\mu)$ is in general complex-valued: from $\hat X\hat Y\neq\hat
Y\hat X=(\hat X\hat Y)^\dagger$ and $\langle\psi|\hat Y\hat X|\psi\rangle=
\langle\psi|\hat X\hat Y|\psi\rangle^*$ it follows that $z(\lambda,\mu)\neq
z^*(\lambda,\mu)$. Therefore, since the product $\hat X\hat Y$ is not a
Hermitian operator, it cannot itself correspond to any physical quantity.
However, it is always possible to write $\hat X\hat Y$ as
\begin{equation}\label{L13:eq:UV}   
  \hat X\hat Y = \frac{\hat X\hat Y+\hat Y\hat X}{2}+i\,\frac{\hat X\hat Y-
  \hat Y\hat X}{2i} := \hat U+i\,\hat V ,
\end{equation}
\origpage{38}
where $\hat U$ and $\hat V$ are both Hermitian operators. The operator $\hat
U$ is the quantity commonly used to define the so-called quantum covariance
$\operatorname{cov}(\hat X,\hat Y)_\psi$ of the operators $\hat X$ and $\hat
Y$, defined by \citep{LevyLeblond1986,Campos1998}
\begin{equation}\label{L13:eq:cov}   
  \operatorname{cov}(\hat X,\hat Y)_\psi := \frac12\langle\psi|\hat X\hat Y+
  \hat Y\hat X|\psi\rangle-\langle\psi|\hat X|\psi\rangle\langle\psi|\hat Y|
  \psi\rangle .
\end{equation}
Using \eqref{L13:eq:prod-z} and $\langle\psi|\hat Y\hat X|\psi\rangle=
\langle\psi|\hat X\hat Y|\psi\rangle^*$, one can easily show that
\begin{equation}\label{L13:eq:U-f}   
  \langle\hat U\rangle_\psi = \frac12\bigl(\langle\psi|\hat X\hat Y|\psi
  \rangle+\langle\psi|\hat X\hat Y|\psi\rangle^*\bigr)
  = \int_{\R^2}\lambda\,\mu\,f(\lambda,\mu)\,\dd\lambda\,\dd\mu .
\end{equation}
This proves \eqref{L13:eq:q-prod}. We remark that the function $f(\lambda,
\mu)$ in the equation above is the same as that appearing in
\eqref{L13:eq:sum-f}.

Using again \eqref{L13:eq:prod-z}, we can also calculate
\begin{equation}\label{L13:eq:V-g}   
  \langle\hat V\rangle_\psi = \frac{1}{2i}\bigl(\langle\psi|\hat X\hat Y|\psi
  \rangle-\langle\psi|\hat X\hat Y|\psi\rangle^*\bigr)
  = \int_{\R^2}\lambda\,\mu\,g(\lambda,\mu)\,\dd\lambda\,\dd\mu ,
\end{equation}
where
\begin{equation}\label{L13:eq:g}   
  g(\lambda,\mu) := \frac{z(\lambda,\mu)-z^*(\lambda,\mu)}{2i}\in\R .
\end{equation}
Note that, although \eqref{L13:eq:V-g} holds true, $g(\lambda,\mu)$ is not a
quasi-probability distribution. In fact, a direct calculation shows that
$g(\lambda,\mu)$ is not normalized:
\begin{equation}\label{L13:eq:g-norm}   
  \int_{\R^2}g(\lambda,\mu)\,\dd\lambda\,\dd\mu = 0 .
\end{equation}

As in the case of the sum of two operators, also $\hat U$ and $\hat V$ can
be seen as operators in their entirety, by analogy with the classical
treatment of $Y=X_1X_2$ in Lecture~12. From the spectral theorem it follows
that the
\origpage{39}
random variables $U$ and $V$ associated with the quantum operators $\hat U$
and $\hat V$ follow the probability density functions $f_U^\psi(u)$ and
$f_V^\psi(v)$, respectively, defined by
\begin{equation}\label{L13:eq:fU-fV}   
  U\sim f_U^\psi(u) = \langle\psi|\delta\Bigl(u-\frac{\hat X\hat Y+\hat Y
  \hat X}{2}\Bigr)|\psi\rangle , \qquad
  V\sim f_V^\psi(v) = \langle\psi|\delta\Bigl(v-\frac{\hat X\hat Y-\hat Y
  \hat X}{2i}\Bigr)|\psi\rangle ,
\end{equation}
with $u,v\in\R$. This allows us to calculate again $\langle\hat U\rangle_\psi$
and $\langle\hat V\rangle_\psi$, but this time as
\begin{equation}\label{L13:eq:UV-mean}   
  \langle\hat U\rangle_\psi = \int_{\R}u\,f_U^\psi(u)\,\dd u , \qquad
  \langle\hat V\rangle_\psi = \int_{\R}v\,f_V^\psi(v)\,\dd v .
\end{equation}

Our next task is to calculate explicitly the expectation value $\langle\hat
X+\hat Y\rangle_\psi$ using both \eqref{L13:eq:sum-f} and
\eqref{L13:eq:W-mean}, for a specific choice of the operators $\hat X$ and
$\hat Y$ and of the vector $|\psi\rangle$. Then, we will also calculate
concretely $\langle\hat U\rangle_\psi$ and $\langle\hat V\rangle_\psi$
applying both \eqref{L13:eq:U-f}--\eqref{L13:eq:V-g} and
\eqref{L13:eq:UV-mean}, for the same choice of $\hat X$, $\hat Y$ and
$|\psi\rangle$. These calculations will tangibly illustrate the concepts
presented in this section.

\section{Two examples again}\label{L13:sec:examples}
In this section we provide a practical application of the formulas given in
the previous section. Specifically, we take the position $\hat Q$ and
momentum $\hat P$ operators of a harmonic oscillator as an example of
noncommuting Hermitian operators with continuous spectrum (see, for
example, section~2.3 of \citep{Sakurai1994} for a detailed treatment of the
harmonic oscillator, and Lecture~1).

In quantum mechanics a harmonic oscillator with frequency $\omega$ and mass
\origpage{40}
$m$ is described by the Hamilton operator
\begin{equation}\label{L13:eq:H}   
  \hat H = \frac{1}{2m}\hat P^2+\frac{m\omega^2}{2}\hat Q^2 ,
\end{equation}
where $\hat Q$ and $\hat P$ are the position and momentum operators,
respectively. This Hamiltonian possesses a discrete spectrum,
\begin{equation}\label{L13:eq:H-eigen}   
  \hat H|n\rangle = E_n|n\rangle , \qquad (n=0,1,2,\dots) ,
\end{equation}
where $E_n=(n+1/2)\hbar\omega$. The eigenvectors $|n\rangle$ form an
orthonormal and complete basis of the Hilbert space of the harmonic
oscillator:
\begin{equation}\label{L13:eq:n-basis}   
  \langle n'|n\rangle = \delta_{n'n} \quad\text{(orthogonality)} , \qquad
  \sum_{n=0}^{\infty}|n\rangle\langle n| = \Id \quad\text{(completeness)} ,
\end{equation}
where $n,n'=0,1,2,\dots$. The position and momentum operators do not
commute,
\begin{equation}\label{L13:eq:QP}   
  [\hat Q,\hat P] = i\hbar ,
\end{equation}
and exhibit a continuous spectrum:
\begin{equation}\label{L13:eq:QP-eigen}   
  \hat Q|q_Q\rangle = q\,|q_Q\rangle , \qquad \hat P|p_P\rangle = p\,|p_P
  \rangle ,
\end{equation}
with $q,p\in\R$. Moreover, the eigenvectors $|q_Q\rangle$ and $|p_P\rangle$
are orthogonal and complete in the sense of \cref{L13:sec:recap}, but are
not orthogonal to each other:
\begin{equation}\label{L13:eq:qp}   
  \langle q_Q|p_P\rangle = \frac{1}{\sqrt{2\pi\hbar}}\exp\Bigl(i\,\frac{qp}
  {\hbar}\Bigr)
\end{equation}
(see Lecture~11). For many applications it is convenient to introduce the
annihilation and creation operators $\ah$ and $\ad$, defined by
\begin{equation}\label{L13:eq:a}   
  \ah := \frac{1}{\sqrt2}\Bigl(\frac{\hat Q}{q_0}+i\,\frac{\hat P}{p_0}\Bigr) ,
  \qquad
  \ad := \frac{1}{\sqrt2}\Bigl(\frac{\hat Q}{q_0}-i\,\frac{\hat P}{p_0}\Bigr) ,
\end{equation}
\origpage{41}
where
\begin{equation}\label{L13:eq:q0p0}   
  q_0 = \sqrt{\frac{\hbar}{m\omega}} , \qquad
  p_0 = \frac{\hbar}{q_0} = \sqrt{m\omega\hbar} .
\end{equation}
Inverting \eqref{L13:eq:a} we find
\begin{equation}\label{L13:eq:QP-a}   
  \frac{\hat Q}{q_0} = \frac{\ah+\ad}{\sqrt2} , \qquad
  \frac{\hat P}{p_0} = \frac{\ah-\ad}{\sqrt2\,i} .
\end{equation}
It is not difficult to verify the validity of the following relations:
\begin{gather}
  [\ah,\ad] = 1 , \qquad \ah|n\rangle = \sqrt n\,|n-1\rangle , \qquad
  \ad|n\rangle = \sqrt{n+1}\,|n+1\rangle , \label{L13:eq:a-n}
  \\
  \langle n'|\hat Q|n\rangle = \frac{q_0}{\sqrt2}\bigl(\sqrt n\,\delta_{n',
  n-1}+\sqrt{n+1}\,\delta_{n',n+1}\bigr) , \label{L13:eq:Q-mat}  
  \\
  \langle n'|\hat P|n\rangle = \frac{p_0}{\sqrt2\,i}\bigl(\sqrt n\,
  \delta_{n',n-1}-\sqrt{n+1}\,\delta_{n',n+1}\bigr) . \label{L13:eq:P-mat}
\end{gather}
The lowest energy eigenstate $|n=0\rangle$ can be written in coordinate and
momentum representations as $\psi_Q(q):=\langle q_Q|0\rangle$ and $\psi_P
(p):=\langle p_P|0\rangle$, respectively, where
\begin{equation}\label{L13:eq:psi0}   
  \psi_Q(q) = \frac{1}{\pi^{1/4}\sqrt{q_0}}\exp\Bigl(-\frac{q^2}{2q_0^2}\Bigr)
  , \qquad
  \psi_P(p) = \frac{1}{\pi^{1/4}\sqrt{p_0}}\exp\Bigl(-\frac{p^2}{2p_0^2}\Bigr)
  .
\end{equation}

From the spectral theorem it follows that, given the vector $|\psi\rangle=
|0\rangle$, there are two random variables, say $Q$ and $P$, associated
with the operators $\hat Q$ and $\hat P$, respectively, each following a
Gaussian distribution, i.e.,
\begin{equation}\label{L13:eq:QP-dist}   
  Q\sim f_Q^\psi(q) = |\psi_Q(q)|^2 = \mathcal N_1(0,q_0^2/2) , \qquad
  P\sim f_P^\psi(p) = |\psi_P(p)|^2 = \mathcal N_1(0,p_0^2/2) .
\end{equation}
\origpage{42}
In the following, we will take
\begin{equation}\label{L13:eq:XY}   
  \hat X = \hat Q/q_0 , \qquad \hat Y = \hat P/p_0 ,
\end{equation}
and $|\psi\rangle=|0\rangle$, so that
\begin{equation}\label{L13:eq:XY-comm}   
  [\hat X,\hat Y] = i\,\Id ,
\end{equation}
and
\begin{equation}\label{L13:eq:XY-dist}   
  X\sim f_X^\psi(x) = \mathcal N_1(0,1/2) , \qquad
  Y\sim f_Y^\psi(y) = \mathcal N_1(0,1/2) .
\end{equation}
(These are the dimensionless quadratures $\hat X$ and $\hat Y$ of
Lecture~1, and $|0\rangle$ is the vacuum.)

\subsection{Sum of two Hermitian operators}\label{L13:sec:ex-sum}
Here we calculate $\langle\hat X+\hat Y\rangle_\psi$ using both
\eqref{L13:eq:sum-f} and \eqref{L13:eq:W-mean}, for $\hat X$ and $\hat Y$
given by \eqref{L13:eq:XY} and $|\psi\rangle=|0\rangle$.

\begin{figure}[t]
\centering
\includegraphics{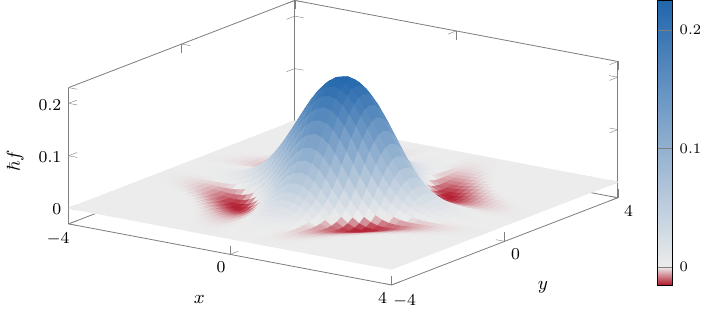}
\caption{The quasi-probability distribution $\hbar\,f(x\,q_0,y\,p_0)$ of
\eqref{L13:eq:f-osc} for the ground state of the harmonic oscillator. The
grey level of the colour scale is zero: red parts of the surface denote
negative values (the minimum, about $-0.015$, is reached at $x=\pm y$ with
$|xy|=3\pi/4$). Its
marginals are the Gaussian distributions \eqref{L13:eq:XY-dist} of
position and momentum.}
\label{L13:fig:f}
\end{figure}

\paragraph{Using the quasi-probability distribution $f(q,p)$.}
From \eqref{L13:eq:z}, \eqref{L13:eq:f}, \eqref{L13:eq:qp} and
\eqref{L13:eq:psi0} we have
\begin{align}
  \hbar\,z(x\,q_0,y\,p_0) &= \frac{1}{\sqrt2\,\pi}\exp\Bigl(-\frac{x^2+y^2}{2}
   +ixy\Bigr) , \label{L13:eq:z-osc}   
\end{align}
so that
\begin{align}
  \hbar\,f(x\,q_0,y\,p_0) &= \frac{1}{\sqrt2\,\pi}\exp\Bigl(-\frac{x^2+y^2}
   {2}\Bigr)\cos(xy) , \label{L13:eq:f-osc}   
   \\
  \hbar\,g(x\,q_0,y\,p_0) &= \frac{1}{\sqrt2\,\pi}\exp\Bigl(-\frac{x^2+y^2}
   {2}\Bigr)\sin(xy) , \label{L13:eq:g-osc}   
\end{align}
where $x$ and $y$ are dimensionless variables.
(The prefactor follows from
\begin{equation*}
  \frac{\psi_Q(0)\,\psi_P(0)}{\sqrt{2\pi\hbar}}
  = \frac{1}{\pi\sqrt{2\hbar\,q_0p_0}} = \frac{1}{\sqrt2\,\pi\hbar} ,
\end{equation*}
because $q_0p_0=\hbar$; with it, $\int f\,\dd q\,\dd p=\int\hbar f\,\dd x\,
\dd y=1$, as required by \eqref{L13:eq:f-norm}.)
Since $-1\leq\cos(xy)\leq1$, it is clear that $f(q,p)$ can take both
positive and negative values, so it is not a PDF but a quasi-probability
distribution. A plot of $f(q,p)$ is shown in \cref{L13:fig:f}. In this case
\eqref{L13:eq:sum-f} gives correctly $\langle0|\hat X+\hat Y|0\rangle=0$,
because \eqref{L13:eq:f-osc} implies $f(-q,-p)=f(q,p)$, and the integral of
an odd function over a symmetric domain, namely the whole plane $\R^2$, is
equal to zero.

\paragraph{Using the probability density function $f_W^\psi(w)$.}
\origpage{43}
From \eqref{L13:eq:W-mean} we determine the characteristic function
$\phi_W^\psi(s)$ as
\begin{equation}\label{L13:eq:phiW-q}   
  \phi_W^\psi(s) = \langle0|e^{is(\hat Q/q_0+\hat P/p_0)}|0\rangle .
\end{equation}
To calculate this quantity we use the Campbell--Baker--Hausdorff theorem
(see, for example, section~10.11.5 of \citep{MandelWolf1995}, and
Lecture~3), which states that
\begin{equation}\label{L13:eq:cbh}   
  \exp\bigl[\zeta(\hat A+\hat B)\bigr]
  = e^{\zeta\hat A}e^{\zeta\hat B}e^{-\zeta^2[\hat A,\hat B]/2}
  = e^{\zeta\hat B}e^{\zeta\hat A}e^{\zeta^2[\hat A,\hat B]/2} ,
\end{equation}
\origpage{44}
for any $\zeta\in\C$, if
\begin{equation}\label{L13:eq:cbh-cond}   
  \bigl[\hat A,[\hat A,\hat B]\bigr] = 0 = \bigl[\hat B,[\hat A,\hat B]
  \bigr] .
\end{equation}
We take $\zeta=is$, $\hat A=\hat Q/q_0$ and $\hat B=\hat P/p_0$, to find
\begin{equation}\label{L13:eq:phiW-cbh}   
  \phi_W^\psi(s) = e^{is^2/2}\,\langle0|e^{is\hat Q/q_0}\,e^{is\hat P/p_0}|0
  \rangle .
\end{equation}
We insert the identity $\Id=\int_{\R}|q_Q\rangle\langle q_Q|\,\dd q$ just
after the first exponential and the identity $\Id=\int_{\R}|p_P\rangle
\langle p_P|\,\dd p$ after the second exponential, and find
\begin{align}
  \phi_W^\psi(s) &= e^{is^2/2}\int_{\R^2}e^{is(q/q_0+p/p_0)}\,\langle0|q_Q
   \rangle\langle q_Q|p_P\rangle\langle p_P|0\rangle\,\dd q\,\dd p \notag\\
  &= e^{is^2/2}\int_{\R^2}e^{is(q/q_0+p/p_0)}\,z(q,p)\,\dd q\,\dd p ,
   \label{L13:eq:phiW-z}   
\end{align}
where \eqref{L13:eq:z} has been used to write the last line. Substituting
\eqref{L13:eq:z-osc} into \eqref{L13:eq:phiW-z} and performing the double
integration, we obtain
\begin{equation}\label{L13:eq:phiW-osc}   
  \phi_W^\psi(s) = \exp\bigl(-s^2/2\bigr) .
\end{equation}
Then, again from \eqref{L13:eq:W-mean}, we find
\begin{equation}\label{L13:eq:fW-osc}   
  f_W^\psi(w) = \frac{1}{2\pi}\int_{\R}e^{-isw}\,\phi_W^\psi(s)\,\dd s
  = \frac{1}{\sqrt{2\pi}}\exp\bigl(-w^2/2\bigr) = \mathcal N_1(0,1) .
\end{equation}
As the expected value of a random variable following the normal
distribution $\mathcal N_1(0,1)$ is zero, we find again $\langle0|\hat X+
\hat Y|0\rangle=0$.

\begin{remark}
The result \eqref{L13:eq:fW-osc} can be understood at once with the rotated
quadratures of Lecture~11: $\hat X+\hat Y=\sqrt2\,\hat X(\pi/4)$, where
$\hat X(\lambda)=\hat X\cos\lambda+\hat Y\sin\lambda$. Every quadrature of
the vacuum has the same Gaussian distribution $\mathcal N_1(0,1/2)$ (the
vacuum disk is round), so $\hat W$ is Gaussian with variance $2\times\frac12
=1$. For the same reason the Gaussian integral in \eqref{L13:eq:phiW-z}
must give $e^{-is^2/2}e^{-s^2/2}$.
\end{remark}

\paragraph{Discussion.}
It is instructive to compare the results above with the classical $f_W(w)$
and $\phi_W(s)$ of \eqref{L13:eq:cl-W}. To this end, we must first match
the marginals \eqref{L13:eq:cl-marg} with \eqref{L13:eq:XY-dist}
\origpage{45}
by choosing $\sigma_1^2=1/2=\sigma_2^2$. Next, if we also choose $\rho=0$
(i.e., absence of correlation), we find
\begin{equation}\label{L13:eq:sum-agree}   
  \phi_W^\psi(s) = \phi_W(s) , \qquad f_W^\psi(w) = f_W(w) .
\end{equation}
Given this pleasant result, one may be tempted to think that there could
be a one-to-one correspondence between quantum and classical PDFs.
However, the next example shows that this is not the case.

\subsection{Product of two Hermitian operators}\label{L13:sec:ex-prod}
Our task here is to calculate $\langle\hat U\rangle_\psi$ and $\langle\hat V
\rangle_\psi$ using both \eqref{L13:eq:U-f}--\eqref{L13:eq:V-g} and
\eqref{L13:eq:UV-mean}, again for $\hat X$ and $\hat Y$ given by
\eqref{L13:eq:XY} and $|\psi\rangle=|0\rangle$.

\paragraph{Using $f(q,p)$ and $g(q,p)$.}
From \eqref{L13:eq:UV} and \eqref{L13:eq:XY} we have
\begin{equation}\label{L13:eq:UV-osc}   
  \hat U = \frac{\hat Q\hat P+\hat P\hat Q}{2\hbar} , \qquad
  \hat V = \frac{\hat Q\hat P-\hat P\hat Q}{2i\hbar} = \frac{\Id}{2} ,
\end{equation}
because by definition $q_0p_0=\hbar$, and \eqref{L13:eq:QP} has been used.
We remark that $\hat U$ is proportional to the sum of two non-Hermitian
operators. However, it is easy to check that $\hat Q\hat P$ is a so-called
\emph{normal operator}, that is, an operator that commutes with its
Hermitian conjugate: $[\hat Q\hat P,(\hat Q\hat P)^\dagger]=[\hat Q\hat P,
\hat P\hat Q]=0$.
(Indeed $\hat Q\hat P=\hat P\hat Q+i\hbar$, so the two operators differ by a
constant; in the present units $\hat X\hat Y=\hat U+\frac i2\Id$.)

Using $f(q,p)$ from \eqref{L13:eq:f-osc} and $g(q,p)$ from
\eqref{L13:eq:g-osc}, after a straightforward integration
(\cref{L13:ex:direct}) we obtain
\begin{equation}\label{L13:eq:UV-values}   
  \langle\hat U\rangle_\psi = 0 , \qquad \langle\hat V\rangle_\psi =
  \frac12 .
\end{equation}
From $\langle\hat P\hat Q\rangle_\psi=\langle\hat Q\hat P\rangle_\psi^*$ and
\eqref{L13:eq:UV-values} it follows that $\langle[\hat Q,\hat P]\rangle_\psi
=i\hbar$, as it should be.

\paragraph{Using the probability density functions $f_U^\psi(u)$ and
$f_V^\psi(v)$.}
\origpage{46}
From \eqref{L13:eq:fU-fV} and \eqref{L13:eq:UV-osc} it follows that the
calculation of $f_V^\psi(v)$ is very easy, because
\begin{equation}\label{L13:eq:fV}   
  f_V^\psi(v) = \langle0|\delta\bigl(v-\Id/2\bigr)|0\rangle
  = \delta(v-1/2) .
\end{equation}
This is the PDF of a discrete random variable, which takes the single value
$1/2$.
Substituting this result into \eqref{L13:eq:UV-mean} we obtain immediately
$\langle\hat V\rangle_\psi=1/2$.

The calculation of $f_U^\psi(u)$ is more involved, because it requires the
use of the annihilation and creation operators defined by
\eqref{L13:eq:a}. From \eqref{L13:eq:UV-osc} and \eqref{L13:eq:QP-a} we have
\begin{equation}\label{L13:eq:U-a}   
  \hat U = \frac{\hat Q\hat P+\hat P\hat Q}{2\hbar}
  = \frac{1}{2i}\bigl(\ah^2-(\ad)^2\bigr) .
\end{equation}
Next we substitute \eqref{L13:eq:U-a} into \eqref{L13:eq:fU-fV} and use
\eqref{L13:eq:q-phi} to obtain
\begin{equation}\label{L13:eq:fU-int}   
  f_U^\psi(u) = \langle0|\frac{1}{2\pi}\int_{\R}e^{-is[u-\frac{1}{2i}(\ah^2-
  (\ad)^2)]}\,\dd s\,|0\rangle
  = \frac{1}{2\pi}\int_{\R}e^{-isu}\,\langle0|e^{\frac s2(\ah^2-(\ad)^2)}|0
  \rangle\,\dd s .
\end{equation}
The operator
\begin{equation}\label{L13:eq:S}   
  \hat S(\zeta) = \exp\Bigl(\frac{\zeta^*}{2}\,\ah^2-\frac{\zeta}{2}\,
  (\ad)^2\Bigr) ,
\end{equation}
where $\zeta=r\exp(i\varphi)\in\C$, $r\geq0$, $\varphi\in\R$, is known as
the \emph{squeeze operator} in quantum optics (Lectures~4 and~10), and the
state
\begin{equation}\label{L13:eq:sqz}   
  |\zeta\rangle = \hat S(\zeta)|0\rangle = \frac{1}{\sqrt{\cosh r}}
  \sum_{n=0}^{\infty}\frac{\sqrt{(2n)!}}{n!}\Bigl(-\frac{e^{i\varphi}}{2}
  \tanh r\Bigr)^n|2n\rangle
\end{equation}
is termed the \emph{squeezed vacuum} (see, for example, section~3.7 of
\citep{BarnettRadmore1997}).
\origpage{47}
Here $|2n\rangle$ is the eigenvector of the harmonic oscillator Hamiltonian
\eqref{L13:eq:H} associated with the eigenvalue $E_{2n}$. Using
\eqref{L13:eq:sqz} we can straightforwardly calculate from
\eqref{L13:eq:fU-int}
\begin{equation}\label{L13:eq:fU-cosh}   
  f_U^\psi(u) = \frac{1}{2\pi}\int_{\R}e^{-isu}\,\langle0|\hat S(s)|0\rangle
  \,\dd s
  = \frac{1}{2\pi}\int_{\R}e^{-isu}\,\frac{1}{\sqrt{\cosh s}}\,\dd s ,
\end{equation}
where we have used the orthogonality condition $\langle0|2n\rangle=
\delta_{0n}$.
(For $s<0$ the squeezing parameter is $\zeta=s=|s|\,e^{i\pi}$, so $r=|s|$
and $\cosh r=\cosh s$.) It is not difficult to show that $f_U^\psi(u)$ is
correctly normalized. To this end, we must evaluate
\begin{equation}\label{L13:eq:fU-norm1}   
  \int_{\R}f_U^\psi(u)\,\dd u = \frac{1}{2\pi}\int_{\R^2}e^{-isu}\,
  \frac{1}{\sqrt{\cosh s}}\,\dd s\,\dd u .
\end{equation}
We carry out first the $u$ integration, which gives $2\pi\,\delta(s)$. This
yields
\begin{equation}\label{L13:eq:fU-norm2}   
  \int_{\R}f_U^\psi(u)\,\dd u = \int_{\R}\frac{1}{\sqrt{\cosh s}}\,\delta(s)
  \,\dd s = 1 .
\end{equation}
Moreover, $\cosh(-s)=\cosh s$ implies both $f_U^\psi(u)\in\R$ and
$f_U^\psi(-u)=f_U^\psi(u)$.

To find $\langle\hat U\rangle_\psi$ we actually do not need to calculate
explicitly the integral in \eqref{L13:eq:fU-cosh}, because from the symmetry
$f_U^\psi(-u)=f_U^\psi(u)$ it follows automatically that all the odd moments
of $f_U^\psi(u)$ are zero, so that $\langle\hat U\rangle_\psi=0$. However, it
is more instructive to note that, from the definition of the quantum
characteristic function \eqref{L13:eq:q-phi}, we have
\begin{equation}\label{L13:eq:phiU}   
  \phi_U^\psi(s) = \frac{1}{\sqrt{\cosh s}} .
\end{equation}
Finally, from \eqref{L13:eq:cl-phi} we find
\begin{equation}\label{L13:eq:U-mean-phi}   
  \langle\hat U\rangle_\psi = \frac1i\,\frac{\dd\phi_U^\psi(s)}{\dd s}
  \Big|_{s=0} = \frac{i\tanh s}{2\sqrt{\cosh s}}\Big|_{s=0} = 0 .
\end{equation}

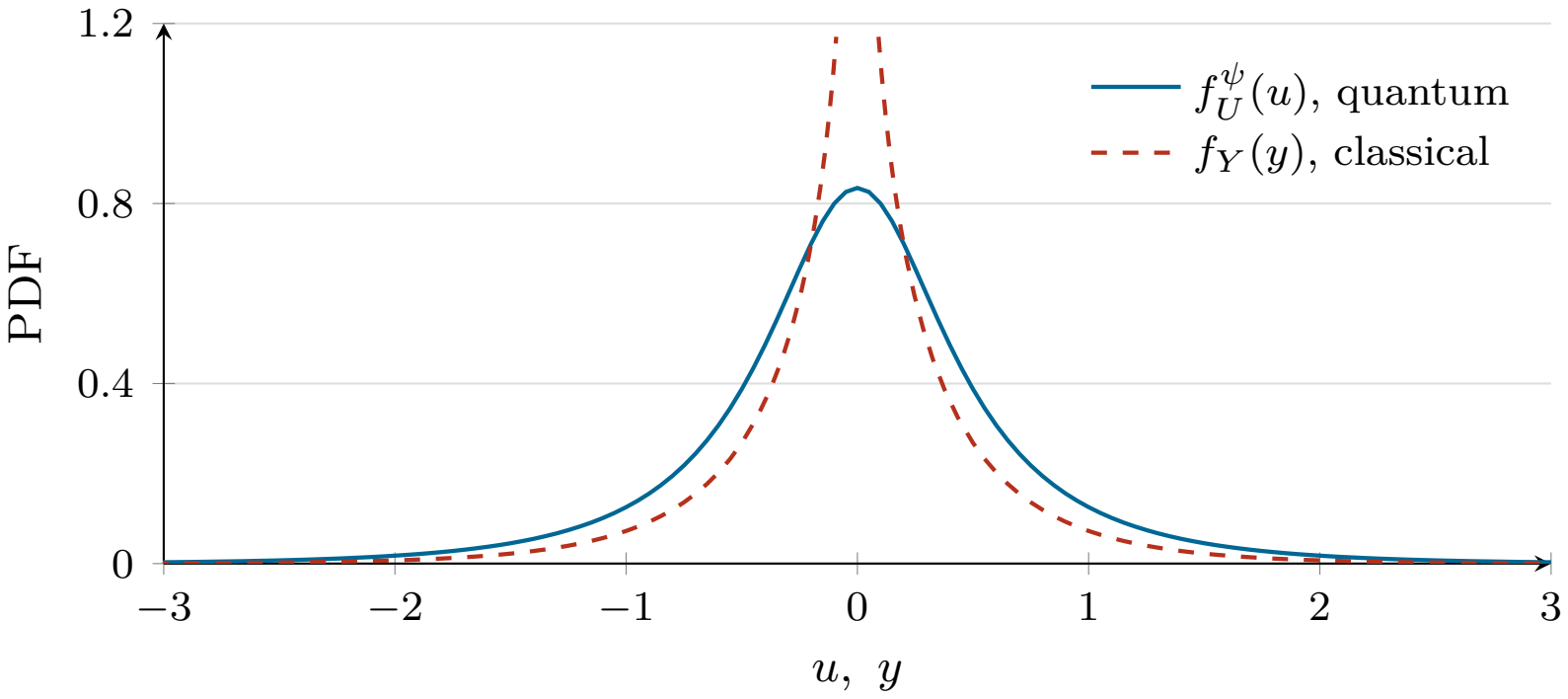
\begin{figure}[t]
\centering
\begin{tikzpicture}
\begin{axis}[
    width=0.86\linewidth, height=5.2cm,
    xmin=-3, xmax=3, ymin=0, ymax=1.2,
    xtick={-3,-2,-1,0,1,2,3}, ytick={0,0.4,0.8,1.2},
    xlabel={$u,\ y$}, ylabel={PDF},
    axis lines=left, tick style={gray},
    every axis label/.style={font=\small},
    ticklabel style={font=\footnotesize},
    ymajorgrids, grid style={gray!25},
    legend style={font=\footnotesize, draw=none, fill=none,
                  at={(0.99,0.97)}, anchor=north east},
    legend cell align=left, restrict y to domain=0:1.25]
  \addplot[thick, MidnightBlue] coordinates {(-4.0000,0.0005) (-3.9500,0.0006) (-3.9000,0.0006) (-3.8500,0.0007) (-3.8000,0.0007) (-3.7500,0.0008) (-3.7000,0.0009) (-3.6500,0.0010) (-3.6000,0.0010) (-3.5500,0.0011) (-3.5000,0.0012) (-3.4500,0.0014) (-3.4000,0.0015) (-3.3500,0.0016) (-3.3000,0.0018) (-3.2500,0.0019) (-3.2000,0.0021) (-3.1500,0.0023) (-3.1000,0.0025) (-3.0500,0.0027) (-3.0000,0.0029) (-2.9500,0.0032) (-2.9000,0.0035) (-2.8500,0.0038) (-2.8000,0.0042) (-2.7500,0.0046) (-2.7000,0.0050) (-2.6500,0.0054) (-2.6000,0.0060) (-2.5500,0.0065) (-2.5000,0.0071) (-2.4500,0.0078) (-2.4000,0.0085) (-2.3500,0.0093) (-2.3000,0.0102) (-2.2500,0.0111) (-2.2000,0.0122) (-2.1500,0.0134) (-2.1000,0.0146) (-2.0500,0.0160) (-2.0000,0.0176) (-1.9500,0.0193) (-1.9000,0.0211) (-1.8500,0.0232) (-1.8000,0.0255) (-1.7500,0.0280) (-1.7000,0.0308) (-1.6500,0.0339) (-1.6000,0.0373) (-1.5500,0.0410) (-1.5000,0.0452) (-1.4500,0.0499) (-1.4000,0.0550) (-1.3500,0.0608) (-1.3000,0.0672) (-1.2500,0.0744) (-1.2000,0.0824) (-1.1500,0.0913) (-1.1000,0.1014) (-1.0500,0.1127) (-1.0000,0.1254) (-0.9500,0.1397) (-0.9000,0.1558) (-0.8500,0.1741) (-0.8000,0.1947) (-0.7500,0.2180) (-0.7000,0.2443) (-0.6500,0.2741) (-0.6000,0.3077) (-0.5500,0.3454) (-0.5000,0.3876) (-0.4500,0.4343) (-0.4000,0.4853) (-0.3500,0.5401) (-0.3000,0.5975) (-0.2500,0.6554) (-0.2000,0.7110) (-0.1500,0.7606) (-0.1000,0.8001) (-0.0500,0.8257) (0.0000,0.8346) (0.0500,0.8257) (0.1000,0.8001) (0.1500,0.7606) (0.2000,0.7110) (0.2500,0.6554) (0.3000,0.5975) (0.3500,0.5401) (0.4000,0.4853) (0.4500,0.4343) (0.5000,0.3876) (0.5500,0.3454) (0.6000,0.3077) (0.6500,0.2741) (0.7000,0.2443) (0.7500,0.2180) (0.8000,0.1947) (0.8500,0.1741) (0.9000,0.1558) (0.9500,0.1397) (1.0000,0.1254) (1.0500,0.1127) (1.1000,0.1014) (1.1500,0.0913) (1.2000,0.0824) (1.2500,0.0744) (1.3000,0.0672) (1.3500,0.0608) (1.4000,0.0550) (1.4500,0.0499) (1.5000,0.0452) (1.5500,0.0410) (1.6000,0.0373) (1.6500,0.0339) (1.7000,0.0308) (1.7500,0.0280) (1.8000,0.0255) (1.8500,0.0232) (1.9000,0.0211) (1.9500,0.0193) (2.0000,0.0176) (2.0500,0.0160) (2.1000,0.0146) (2.1500,0.0134) (2.2000,0.0122) (2.2500,0.0111) (2.3000,0.0102) (2.3500,0.0093) (2.4000,0.0085) (2.4500,0.0078) (2.5000,0.0071) (2.5500,0.0065) (2.6000,0.0060) (2.6500,0.0054) (2.7000,0.0050) (2.7500,0.0046) (2.8000,0.0042) (2.8500,0.0038) (2.9000,0.0035) (2.9500,0.0032) (3.0000,0.0029) (3.0500,0.0027) (3.1000,0.0025) (3.1500,0.0023) (3.2000,0.0021) (3.2500,0.0019) (3.3000,0.0018) (3.3500,0.0016) (3.4000,0.0015) (3.4500,0.0014) (3.5000,0.0012) (3.5500,0.0011) (3.6000,0.0010) (3.6500,0.0010) (3.7000,0.0009) (3.7500,0.0008) (3.8000,0.0007) (3.8500,0.0007) (3.9000,0.0006) (3.9500,0.0006) (4.0000,0.0005)};
  \addlegendentry{$f_U^\psi(u)$, quantum}
  \addplot[thick, BrickRed, dashed] coordinates {(-4.0000,0.0001) (-3.9500,0.0001) (-3.9000,0.0001) (-3.8500,0.0001) (-3.8000,0.0001) (-3.7500,0.0002) (-3.7000,0.0002) (-3.6500,0.0002) (-3.6000,0.0002) (-3.5500,0.0002) (-3.5000,0.0003) (-3.4500,0.0003) (-3.4000,0.0003) (-3.3500,0.0004) (-3.3000,0.0004) (-3.2500,0.0005) (-3.2000,0.0005) (-3.1500,0.0006) (-3.1000,0.0006) (-3.0500,0.0007) (-3.0000,0.0008) (-2.9500,0.0009) (-2.9000,0.0010) (-2.8500,0.0011) (-2.8000,0.0012) (-2.7500,0.0014) (-2.7000,0.0015) (-2.6500,0.0017) (-2.6000,0.0019) (-2.5500,0.0021) (-2.5000,0.0023) (-2.4500,0.0026) (-2.4000,0.0029) (-2.3500,0.0033) (-2.3000,0.0036) (-2.2500,0.0041) (-2.2000,0.0046) (-2.1500,0.0051) (-2.1000,0.0057) (-2.0500,0.0064) (-2.0000,0.0071) (-1.9500,0.0079) (-1.9000,0.0089) (-1.8500,0.0100) (-1.8000,0.0111) (-1.7500,0.0125) (-1.7000,0.0140) (-1.6500,0.0157) (-1.6000,0.0176) (-1.5500,0.0197) (-1.5000,0.0221) (-1.4500,0.0248) (-1.4000,0.0279) (-1.3500,0.0314) (-1.3000,0.0353) (-1.2500,0.0397) (-1.2000,0.0447) (-1.1500,0.0504) (-1.1000,0.0568) (-1.0500,0.0642) (-1.0000,0.0725) (-0.9500,0.0820) (-0.9000,0.0929) (-0.8500,0.1054) (-0.8000,0.1197) (-0.7500,0.1361) (-0.7000,0.1551) (-0.6500,0.1771) (-0.6000,0.2028) (-0.5500,0.2327) (-0.5000,0.2680) (-0.4340,0.3249) (-0.3767,0.3867) (-0.3270,0.4528) (-0.2838,0.5229) (-0.2463,0.5963) (-0.2138,0.6726) (-0.1856,0.7514) (-0.1611,0.8323) (-0.1398,0.9149) (-0.1214,0.9990) (-0.1053,1.0842) (-0.0914,1.1704) (-0.0794,1.2574) (-0.0689,1.3450) (-0.0598,1.4331) (-0.0519,1.5217) (-0.0451,1.6106) (-0.0391,1.6997) (-0.0339,1.7891) (-0.0295,1.8786) (-0.0256,1.9682) (-0.0222,2.0580) (-0.0193,2.1478) (-0.0167,2.2377) (-0.0145,2.3277) (-0.0126,2.4177) (-0.0109,2.5077) (-0.0095,2.5977) (-0.0082,2.6878) (-0.0072,2.7779) (-0.0062,2.8680) (-0.0054,2.9581) (-0.0047,3.0482) (-0.0041,3.1383) (-0.0035,3.2284) (-0.0031,3.3185) (-0.0027,3.4086) (-0.0023,3.4988) (-0.0020,3.5889)};
  \addlegendentry{$f_Y(y)$, classical}
  \addplot[thick, BrickRed, dashed, forget plot] coordinates {(0.0020,3.5889) (0.0023,3.4988) (0.0027,3.4086) (0.0031,3.3185) (0.0035,3.2284) (0.0041,3.1383) (0.0047,3.0482) (0.0054,2.9581) (0.0062,2.8680) (0.0072,2.7779) (0.0082,2.6878) (0.0095,2.5977) (0.0109,2.5077) (0.0126,2.4177) (0.0145,2.3277) (0.0167,2.2377) (0.0193,2.1478) (0.0222,2.0580) (0.0256,1.9682) (0.0295,1.8786) (0.0339,1.7891) (0.0391,1.6997) (0.0451,1.6106) (0.0519,1.5217) (0.0598,1.4331) (0.0689,1.3450) (0.0794,1.2574) (0.0914,1.1704) (0.1053,1.0842) (0.1214,0.9990) (0.1398,0.9149) (0.1611,0.8323) (0.1856,0.7514) (0.2138,0.6726) (0.2463,0.5963) (0.2838,0.5229) (0.3270,0.4528) (0.3767,0.3867) (0.4340,0.3249) (0.5000,0.2680) (0.5500,0.2327) (0.6000,0.2028) (0.6500,0.1771) (0.7000,0.1551) (0.7500,0.1361) (0.8000,0.1197) (0.8500,0.1054) (0.9000,0.0929) (0.9500,0.0820) (1.0000,0.0725) (1.0500,0.0642) (1.1000,0.0568) (1.1500,0.0504) (1.2000,0.0447) (1.2500,0.0397) (1.3000,0.0353) (1.3500,0.0314) (1.4000,0.0279) (1.4500,0.0248) (1.5000,0.0221) (1.5500,0.0197) (1.6000,0.0176) (1.6500,0.0157) (1.7000,0.0140) (1.7500,0.0125) (1.8000,0.0111) (1.8500,0.0100) (1.9000,0.0089) (1.9500,0.0079) (2.0000,0.0071) (2.0500,0.0064) (2.1000,0.0057) (2.1500,0.0051) (2.2000,0.0046) (2.2500,0.0041) (2.3000,0.0036) (2.3500,0.0033) (2.4000,0.0029) (2.4500,0.0026) (2.5000,0.0023) (2.5500,0.0021) (2.6000,0.0019) (2.6500,0.0017) (2.7000,0.0015) (2.7500,0.0014) (2.8000,0.0012) (2.8500,0.0011) (2.9000,0.0010) (2.9500,0.0009) (3.0000,0.0008) (3.0500,0.0007) (3.1000,0.0006) (3.1500,0.0006) (3.2000,0.0005) (3.2500,0.0005) (3.3000,0.0004) (3.3500,0.0004) (3.4000,0.0003) (3.4500,0.0003) (3.5000,0.0003) (3.5500,0.0002) (3.6000,0.0002) (3.6500,0.0002) (3.7000,0.0002) (3.7500,0.0002) (3.8000,0.0001) (3.8500,0.0001) (3.9000,0.0001) (3.9500,0.0001) (4.0000,0.0001)};
\end{axis}
\end{tikzpicture}
\caption{Solid: the probability density function $f_U^\psi(u)$ of the
symmetrized product $\hat U=(\hat X\hat Y+\hat Y\hat X)/2$ in the ground
state, \eqref{L13:eq:fU}. Dashed (added for comparison): the PDF $f_Y(y)$
of the product $Y=X_1X_2$ of two independent classical Gaussian variables
with the same marginals, $\sigma_1^2=1/2=\sigma_2^2$, $\rho=0$, which has a
logarithmic singularity at $y=0$.}
\label{L13:fig:fU}
\end{figure}

\origpage{48}
For completeness, we remark that the integral in \eqref{L13:eq:fU-cosh} can
actually be calculated. Mathematica gives an expression in terms of the
incomplete beta function $B_z(a,b)$ evaluated at $z=-1$
\citep{WeissteinIncBeta}. A simpler, equivalent form follows from the
substitution $t=(1+e^{-2s})^{-1}$, which turns \eqref{L13:eq:fU-cosh} into
an Euler beta integral (\cref{L13:ex:fU}):
\begin{equation}\label{L13:eq:fU}   
  f_U^\psi(u) = \frac{\bigl|\Gamma\bigl(\frac14+\frac{iu}{2}\bigr)\bigr|^2}
  {(2\pi)^{3/2}} ,
\end{equation}
where $\Gamma$ is the gamma function \citep{DLMF}. A plot of this function is
shown in \cref{L13:fig:fU}; its maximum is $f_U^\psi(0)=\Gamma(1/4)^2/
(2\pi)^{3/2}\approx0.835$, and for large $|u|$ it decays exponentially, as
$|u|^{-1/2}e^{-\pi|u|/2}$.

\paragraph{Discussion.}
In this case, the comparison with the classical results of Lecture~12 is a
somewhat more subtle affair. Let us first give a brief summary of the
situation. Given
\origpage{49}
the operators $\hat X$ and $\hat Y$ defined by \eqref{L13:eq:XY}, there are
two real-valued random variables $X\sim\mathcal N_1(0,1/2)$ and $Y\sim
\mathcal N_1(0,1/2)$, defined by \eqref{L13:eq:XY-dist}, which
statistically reproduce the results of separate, as opposed to joint,
measurements of the observables represented by $\hat X$ and $\hat Y$, made
on a quantum harmonic oscillator prepared in the ground state $|0\rangle$.
In Lecture~12 we considered the two-dimensional random vector $\bm X=
(X_1,X_2)$, characterized by the joint normal distribution $\bm X\sim
\mathcal N_2(\bm\mu,V)$. Each of the two components $X_1$ and $X_2$ of $\bm
X$ follows a marginal normal distribution, $X_n\sim\mathcal N_1(\mu_n,
\sigma_n^2)$, $(n=1,2)$. Then we showed that the new random variable $Y=X_1
X_2$ is characterized by the PDF $f_Y(y)$ of \eqref{L13:eq:cl-fY}.

In quantum mechanics the operator $\hat X\hat Y$ is not Hermitian;
therefore, it does not describe any physical observable of the harmonic
oscillator, and the spectral theorem for Hermitian operators does not
apply. Thus, while classically $\langle X_1X_2\rangle=\rho\,\sigma_1\sigma_2
\in\R$, now from \eqref{L13:eq:n-basis} and
\eqref{L13:eq:Q-mat}--\eqref{L13:eq:P-mat} we have
\begin{align}
  \langle0|\hat X\hat Y|0\rangle &= \langle0|\hat X\,\Id\,\hat Y|0\rangle
   = \sum_{n=0}^{\infty}\langle0|\hat X|n\rangle\langle n|\hat Y|0\rangle
   = \frac{1}{q_0p_0}\sum_{n=0}^{\infty}\langle0|\hat Q|n\rangle\,
     \langle0|\hat P|n\rangle^* \notag\\
  &= \frac{1}{q_0p_0}\sum_{n=0}^{\infty}\Bigl(\frac{q_0}{\sqrt2}\sqrt n\,
     \delta_{0,n-1}\Bigr)\Bigl(\frac{p_0}{\sqrt2\,i}\sqrt n\,\delta_{0,n-1}
     \Bigr)^*
   = \frac i2\in\C . \label{L13:eq:XY-mean}   
\end{align}

\begin{figure}[t]
\centering
\begin{tikzpicture}
\begin{axis}[
    width=0.86\linewidth, height=5.0cm,
    xmin=-5, xmax=5, ymin=0, ymax=1.08,
    xtick={-4,-2,0,2,4}, ytick={0,0.2,0.4,0.6,0.8,1},
    xlabel={$s$},
    axis lines=left, tick style={gray},
    every axis label/.style={font=\small},
    ticklabel style={font=\footnotesize},
    legend style={font=\footnotesize, draw=none, fill=white,
                  at={(0.5,0.03)}, anchor=south},
    legend cell align=left]
  \addplot[fill=gray!30, draw=none, domain=-5:5, samples=161, forget plot]
     {1/sqrt(1+x^2/4)} \closedcycle;
  \addplot[fill=white, draw=none, domain=-5:5, samples=161, forget plot]
     {1/sqrt(cosh(x))} \closedcycle;
  \addplot[thick, MidnightBlue, domain=-5:5, samples=161]
     {1/sqrt(cosh(x))};
  \addlegendentry{$\phi_U^\psi(s)=(\cosh s)^{-1/2}$}
  \addplot[thick, BrickRed, dashed, domain=-5:5, samples=161]
     {1/sqrt(1+x^2/4)};
  \addlegendentry{$\phi_Y(s)=(1+s^2/4)^{-1/2}$}
\end{axis}
\end{tikzpicture}
\caption{Comparison between the quantum characteristic function
$\phi_U^\psi(s)=(\cosh s)^{-1/2}$ and the classical one $\phi_Y(s)=
(1+s^2/4)^{-1/2}$, the latter calculated from \eqref{L13:eq:cl-phiY} with
$\sigma_1^2=1/2=\sigma_2^2$ and $\rho=0$. The grey area highlights the
difference between the two curves. Near $s=0$ they agree to first order
(both means vanish) but not to second order.}
\label{L13:fig:phi}
\end{figure}
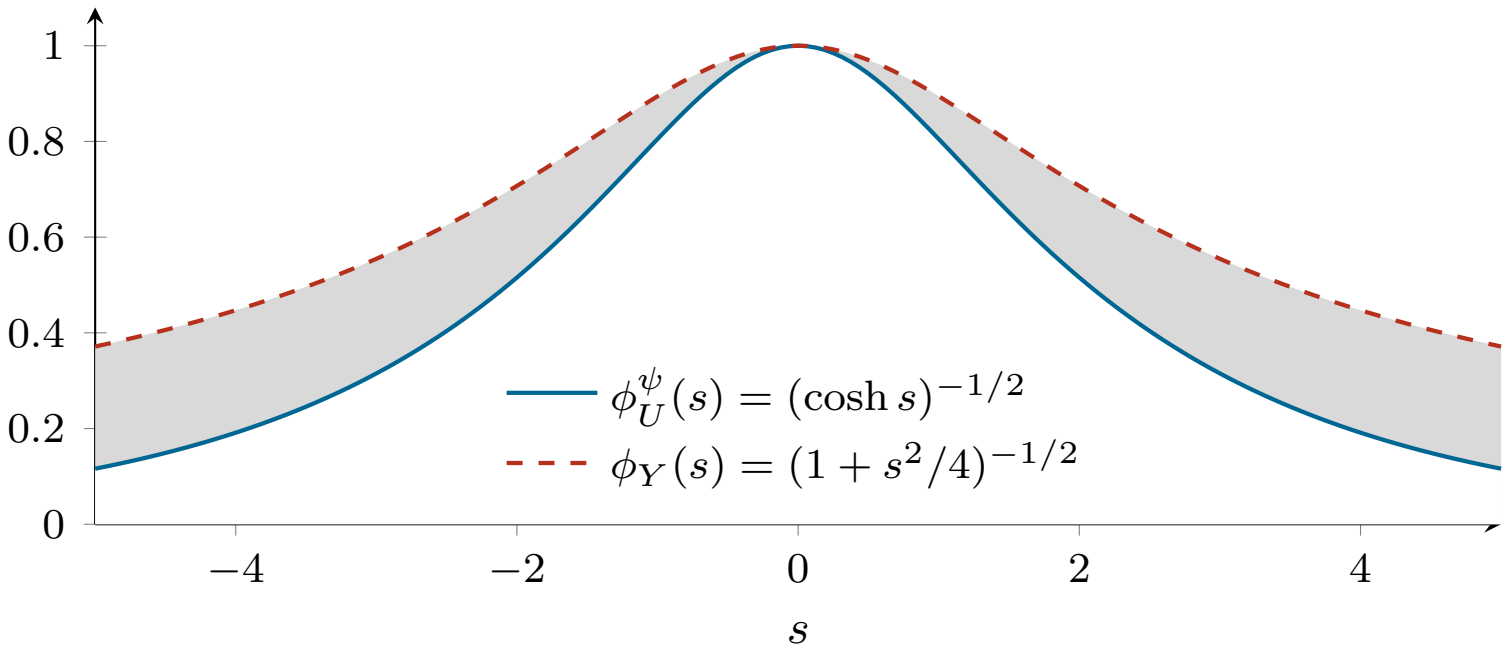

\origpage{50}
Therefore, we introduced the two Hermitian operators $\hat U$ and $\hat V$
defined by $\hat X\hat Y=\hat U+i\hat V$ and \eqref{L13:eq:UV-osc}. Next, we
applied the spectral theorem to $\hat U$ and $\hat V$ separately, and we
found two real-valued random variables $U$ and $V$ such that (see
\eqref{L13:eq:fV} and \eqref{L13:eq:fU-cosh})
\begin{equation}\label{L13:eq:UV-dist}   
  U\sim f_U^\psi(u) = \frac{1}{2\pi}\int_{\R}e^{-isu}\,\frac{1}{\sqrt{\cosh
  s}}\,\dd s , \qquad
  V\sim f_V^\psi(v) = \delta(v-1/2) .
\end{equation}
First, we note that $V$ is actually a discrete random variable. In fact,
from \eqref{L13:eq:UV-dist} and the definition of the probability mass
function it follows that
\begin{equation}\label{L13:eq:pV}   
  p_V(v) = \Prob\{V=v\} =
  \begin{cases} 1 , & v=1/2 ,\\ 0 , & v\neq1/2 .\end{cases}
\end{equation}
So, there is no connection whatsoever between $Y=X_1X_2$ and $V$. Actually,
the latter is not a random quantity at all, since its only value $V=1/2$
occurs with certainty. Second, the random variable $U$ is characterized by
the PDF $f_U^\psi(u)$ depicted in \cref{L13:fig:fU}, which bears little
resemblance to the classical $f_Y(y)$, plotted in the same figure, apart
from the same symmetry when $\rho=0$.
It may be more useful to compare visually the characteristic functions
$\phi_Y(s)$ of \eqref{L13:eq:cl-phiY} and $\phi_U^\psi(s)$ of
\eqref{L13:eq:phiU}, provided that the marginal PDFs \eqref{L13:eq:cl-marg}
and \eqref{L13:eq:XY-dist} coincide, which requires $\sigma_1^2=1/2=
\sigma_2^2$. Furthermore, since $\phi_Y(s)\in\C$ for $\rho\neq0$, we must
also choose $\rho=0$. Both functions are shown in \cref{L13:fig:phi} for
comparison. So, in the end, the connection between $Y=X_1X_2$ and $U$ is not
so clear.
A quantitative way to see the difference is the second moment: from
$\phi_U^\psi(s)=1-s^2/4+\cdots$ we get $\langle\hat U^2\rangle_\psi=\frac12$,
whereas the classical product has $\langle Y^2\rangle=\sigma_1^2\sigma_2^2=
\frac14$. The symmetrized product of the two incompatible quadratures
fluctuates more than the product of two independent classical variables with
the same marginals, although both have zero mean.

The results presented in this section show that little can be said with
certainty about the correspondence between Hermitian quantum operators and
real-valued random variables provided by the spectral theorem, when the
operators are functions of noncommuting operators describing incompatible
observables, because the latter cannot have definite values simultaneously.

\section{Exercises}\label{L13:sec:exercises}
\ifsolutions
Solutions are given in \cref{L13:sec:solutions}.
\fi

\begin{exercise}[A Kirkwood--Dirac distribution for spin one-half]
\label{L13:ex:spin}
Let $\hat X=\sigma_z$ and $\hat Y=\sigma_x$, with eigenvalues $\lambda,\mu=
\pm1$, and let $|\psi\rangle$ be a normalized spin state with $\bm s=
\langle\bm\sigma\rangle_\psi$ (the Bloch vector, $|\bm s|\leq1$). Replacing
the integrals by sums, define $z(\lambda,\mu)=\langle\psi|\lambda_z\rangle
\langle\lambda_z|\mu_x\rangle\langle\mu_x|\psi\rangle$, $f=\operatorname{Re}z$
and $g=\operatorname{Im}z$.
\begin{enumerate}[label=(\alph*)]
\item Show that $f(\lambda,\mu)=\frac14(1+\lambda s_z+\mu s_x)$ and
  $g(\lambda,\mu)=\frac14\lambda\mu\,s_y$. (Hint: write $|\langle\lambda_z|
  \mu_x\rangle|$ and the phases explicitly, or use $|\lambda_z\rangle\langle
  \lambda_z|=\frac12(1+\lambda\sigma_z)$.)
\item Check the marginals, $\sum_\mu f(\lambda,\mu)=|\langle\lambda_z|\psi
  \rangle|^2$, and that $\sum\lambda\mu f=\frac12\langle\sigma_z\sigma_x+
  \sigma_x\sigma_z\rangle_\psi$ and $\sum\lambda\mu g=\frac{1}{2i}\langle
  [\sigma_z,\sigma_x]\rangle_\psi$.
\item Find a state for which $f$ takes a negative value.
\end{enumerate}
\end{exercise}

\begin{exercise}[The sum of quadratures in a coherent state]
\label{L13:ex:coherent}
Using $\hat X+\hat Y=\sqrt2\,\hat X(\pi/4)$ and the quadrature distributions
of a coherent state found in Lecture~11, show that in the coherent state
$|\alpha\rangle$ the random variable $W$ associated with $\hat W=\hat X+\hat
Y$ is Gaussian with mean $\sqrt2\,(\operatorname{Re}\alpha+\operatorname{Im}
\alpha)$ and variance~1. Compare with the classical sum of two independent
Gaussian variables with variance $1/2$.
\end{exercise}

\begin{exercise}[The distribution of $\hat U$ in closed form]
\label{L13:ex:fU}
Let $\nu>0$ and $\omega\in\R$.
\begin{enumerate}[label=(\alph*)]
\item With the substitution $t=(1+e^{-2s})^{-1}$ show that
  \begin{equation*}
    \int_{\R}\frac{e^{i\omega s}}{(\cosh s)^\nu}\,\dd s
    = 2^{\nu-1}\,\frac{\Gamma\bigl(\frac{\nu+i\omega}{2}\bigr)\,
      \Gamma\bigl(\frac{\nu-i\omega}{2}\bigr)}{\Gamma(\nu)} ,
  \end{equation*}
  and deduce \eqref{L13:eq:fU}.
\item From \eqref{L13:eq:phiU} show that $\langle\hat U^2\rangle_\psi=
  \frac12$, and check this result directly from \eqref{L13:eq:U-a}.
\end{enumerate}
\end{exercise}

\begin{exercise}[Moments from the quasi-probability]\label{L13:ex:direct}
Using \eqref{L13:eq:f-osc} and \eqref{L13:eq:g-osc}, and $\dd q\,\dd p=
\hbar\,\dd x\,\dd y$, verify by direct integration the normalization
\eqref{L13:eq:f-norm}, the marginal $f_X^\psi(x)=\pi^{-1/2}e^{-x^2}$, the
normalization \eqref{L13:eq:g-norm} of $g$, and the values
\eqref{L13:eq:UV-values}.
\end{exercise}

\begin{exercise}[A normal operator]\label{L13:ex:normal}
\begin{enumerate}[label=(\alph*)]
\item Show that $\hat X\hat Y=\hat U+\frac i2\Id$ and that $\hat X\hat Y$
  commutes with $(\hat X\hat Y)^\dagger=\hat Y\hat X$.
\item Normal operators have a spectral decomposition, with complex
  eigenvalues. What are the eigenvalues of $\hat X\hat Y$, and what is the
  distribution of the corresponding complex ``random variable'' in the
  vacuum? Check that its mean reproduces \eqref{L13:eq:XY-mean}.
\end{enumerate}
\end{exercise}

\ifsolutions
\section{Solutions to the exercises}\label{L13:sec:solutions}

\paragraph{Exercise~\ref*{L13:ex:spin}.}
(a)~Insert $|\lambda_z\rangle\langle\lambda_z|=\frac12(1+\lambda\sigma_z)$
and $|\mu_x\rangle\langle\mu_x|=\frac12(1+\mu\sigma_x)$ into $z(\lambda,\mu)=
\langle\psi|\,|\lambda_z\rangle\langle\lambda_z|\,|\mu_x\rangle\langle\mu_x|
\,|\psi\rangle$:
\begin{equation*}
  z(\lambda,\mu) = \frac14\langle\psi|(1+\lambda\sigma_z)(1+\mu\sigma_x)|\psi
  \rangle = \frac14\bigl(1+\lambda s_z+\mu s_x+\lambda\mu\langle\sigma_z
  \sigma_x\rangle_\psi\bigr) .
\end{equation*}
Since $\sigma_z\sigma_x=i\sigma_y$, $\langle\sigma_z\sigma_x\rangle_\psi=
is_y$, which gives $f$ and $g$.
(b)~$\sum_\mu f=\frac12(1+\lambda s_z)=\langle\psi|\frac12(1+\lambda\sigma_z)
|\psi\rangle=|\langle\lambda_z|\psi\rangle|^2$, and similarly for the other
marginal. $\sum_{\lambda\mu}\lambda\mu f=0=\frac12\langle\sigma_z\sigma_x+
\sigma_x\sigma_z\rangle$, because Pauli matrices anticommute, and $\sum
\lambda\mu g=s_y=\frac{1}{2i}\langle[\sigma_z,\sigma_x]\rangle$, because
$[\sigma_z,\sigma_x]=2i\sigma_y$.
(c)~$f(+1,-1)=\frac14(1+s_z-s_x)<0$ for, e.g., the pure state with $s_z=
-s_x=-1/\sqrt2$, $s_y=0$: then $f(+1,-1)=\frac14(1-\sqrt2)\approx-0.10$.
In this state the probabilities of the separate measurements are perfectly
legitimate, but no joint probability reproduces them.

\paragraph{Exercise~\ref*{L13:ex:coherent}.}
From $\hat X(\lambda)=\hat X\cos\lambda+\hat Y\sin\lambda$,
$\hat X(\pi/4)=(\hat X+\hat Y)/\sqrt2$. In Lecture~11 we found that in
$|\alpha\rangle$ the quadrature $\hat X(\lambda)$ is Gaussian with mean
$\sqrt2\,|\alpha|\cos(\lambda-\arg\alpha)=\sqrt2\operatorname{Re}(\alpha
e^{-i\lambda})$ and variance $\frac12$. Hence $W=\sqrt2\,X(\pi/4)$ is
Gaussian, with mean $2\operatorname{Re}(\alpha e^{-i\pi/4})=\sqrt2\,
(\operatorname{Re}\alpha+\operatorname{Im}\alpha)$ (which is also
$\langle\hat X\rangle+\langle\hat Y\rangle$) and variance $2\times\frac12=
1$. This is the same as for the classical sum of two independent Gaussian
variables with variance $\frac12$ and the same means: for the sum, the
quantum and classical results agree in every coherent state.

\paragraph{Exercise~\ref*{L13:ex:fU}.}
(a)~Write $(\cosh s)^{-\nu}=2^\nu e^{-\nu s}(1+e^{-2s})^{-\nu}$. With
$t=(1+e^{-2s})^{-1}\in(0,1)$ we have $e^{-2s}=(1-t)/t$ and $\dd s=\dd t/
[2t(1-t)]$, so that
\begin{equation*}
  \int_{\R}\frac{e^{i\omega s}}{(\cosh s)^\nu}\,\dd s
  = 2^{\nu-1}\int_0^1t^{\frac{\nu+i\omega}{2}-1}(1-t)^{\frac{\nu-i\omega}{2}
    -1}\,\dd t ,
\end{equation*}
which is Euler's beta integral $B\bigl(\frac{\nu+i\omega}{2},\frac{\nu-i
\omega}{2}\bigr)=\Gamma\bigl(\frac{\nu+i\omega}{2}\bigr)\Gamma\bigl(\frac{\nu
-i\omega}{2}\bigr)/\Gamma(\nu)$. With $\nu=\frac12$, $\omega=-u$ and
$\Gamma(\frac12)=\sqrt\pi$, \eqref{L13:eq:fU-cosh} gives $f_U^\psi(u)=
\frac{1}{2\pi}\,2^{-1/2}\,|\Gamma(\frac14+\frac{iu}{2})|^2/\sqrt\pi$, i.e.\
\eqref{L13:eq:fU}, because $\Gamma(\bar z)=\overline{\Gamma(z)}$.
(b)~$(\cosh s)^{-1/2}=1-\frac{s^2}{4}+O(s^4)$, so $\langle\hat U^2\rangle=
-\phi''(0)=\frac12$. Directly, $\hat U^2=-\frac14(\ah^2-(\ad)^2)^2$ and
$\langle0|(\ah^2-(\ad)^2)^2|0\rangle=-\langle0|\ah^2(\ad)^2|0\rangle=-2$,
so $\langle0|\hat U^2|0\rangle=\frac12$.

\paragraph{Exercise~\ref*{L13:ex:direct}.}
Let $C=1/(\sqrt2\,\pi)$. The basic integral is $\int_{\R}e^{-y^2/2+ixy}\,
\dd y=\sqrt{2\pi}\,e^{-x^2/2}$. Hence $\int\hbar f\,\dd y=C\sqrt{2\pi}\,
e^{-x^2}=\pi^{-1/2}e^{-x^2}$, which is the marginal $f_X^\psi(x)$ (per unit
$x$), and a further integration gives~1. The function $g$ is odd in $y$, so
$\int g=0$. For the moments, $\int_{\R}y\,e^{-y^2/2}\sin(xy)\,\dd y=\sqrt{2
\pi}\,x\,e^{-x^2/2}$ and $\int_{\R}y\,e^{-y^2/2}\cos(xy)\,\dd y=0$. Therefore
$\langle\hat U\rangle=0$ and
\begin{equation*}
  \langle\hat V\rangle = C\sqrt{2\pi}\int_{\R}x^2e^{-x^2}\,\dd x
  = \frac{1}{\sqrt\pi}\cdot\frac{\sqrt\pi}{2} = \frac12 .
\end{equation*}

\paragraph{Exercise~\ref*{L13:ex:normal}.}
(a)~$\hat X\hat Y=\frac12(\hat X\hat Y+\hat Y\hat X)+\frac12[\hat X,\hat Y]=
\hat U+\frac i2\Id$. Since $\hat Y\hat X=\hat U-\frac i2\Id$, the two
operators are functions of $\hat U$ and commute.
(b)~If $\hat U|u_U\rangle=u|u_U\rangle$, then $\hat X\hat Y|u_U\rangle=
(u+\frac i2)|u_U\rangle$: the eigenvalues lie on the line
$\operatorname{Im}z=\frac12$ of the complex plane. The corresponding
``random variable'' is $U+\frac i2$, with $U\sim f_U^\psi(u)$ given by
\eqref{L13:eq:fU}; its mean is $\langle U\rangle+\frac i2=\frac i2$, in
agreement with \eqref{L13:eq:XY-mean}. A complex value, however, is not the
outcome of any measurement: $\hat X\hat Y$ is not an observable.
\fi

%
%
%
%
\lecture{14}{The Wigner Function~I}
\renewcommand{\origprefix}{W}    

\begin{lecturesummary}
The expectation value $\langle\hat A\rangle=\operatorname{Tr}\{\hat A\hat\rho\}$
can always be written as the scalar product of two real vectors, one
representing the observable and one representing the state, provided that
we expand operators in a suitable pair of dual bases. This is the Liouville
representation, which we first illustrate with the polarization of a
photon and the Stokes vector. The Wigner function is the Liouville
representation in which the basis is formed by the Weyl operators
$\hat W(\bm r,\bm p)$, labelled by the points of phase space. We define the
Weyl operator, compute its matrix elements in the position representation,
derive the familiar expression of the Wigner function in terms of the
density matrix, and show that its marginals are the true probability
distributions of position and momentum.
\end{lecturesummary}

\lecturetoc

\section{The Liouville representation}\label{L14:sec:liouville}
\origpage{1}
Let $\hat A=\hat A^\dagger$ be an operator representing the observable $A$ of
the quantum system $S$, which is prepared in the state $\hat\rho$ (density
matrix). Then
\begin{equation*}
  \langle\hat A\rangle = \operatorname{Tr}\{\hat A\hat\rho\} .
\end{equation*}
Let $\{|\varphi_n\rangle\}$, $(n=1,2,\dots)$, be a basis for the Hilbert space of
$S$. Then
\begin{equation}\label{L14:eq:trace}
  \langle\hat A\rangle = \operatorname{Tr}\{\hat A\hat\rho\}
  = \sum_n\langle\varphi_n|\hat A\hat\rho|\varphi_n\rangle
  = \sum_n\sum_m\underbrace{\langle\varphi_n|\hat A|\varphi_m\rangle}_{\equiv\,
    A_{nm}}\underbrace{\langle\varphi_m|\hat\rho|\varphi_n\rangle}_{\equiv\,
    \rho_{mn}}
  = \sum_{n,m}A_{nm}\,\rho_{mn} ,
\end{equation}
where $A_{nm}$ and $\rho_{mn}$ are, in general, complex numbers for $n\neq m$.
The result is real, but it is written as a sum of products of complex
numbers. Can we write it as a scalar product of real vectors, as in
classical statistics?

Now, suppose there exist two sets of observables $\{\hat X_k\}$,
$\{\hat Y_l\}$, $(k,l=1,2,\dots)$, such that
\begin{equation}\label{L14:eq:dual}   
  \operatorname{Tr}\{\hat X_k\hat Y_l\} = \delta_{kl} ,
\end{equation}
\origpage{2}
and
\begin{equation}\label{L14:eq:expand}   
  \hat A = \sum_kA_k\,\hat X_k , \qquad \hat\rho = \sum_l\rho_l\,\hat Y_l ,
\end{equation}
with $A_k$ and $\rho_l$ \emph{real}. From \eqref{L14:eq:dual} and
\eqref{L14:eq:expand} it follows that
\begin{equation}\label{L14:eq:coeff}   
  \operatorname{Tr}\{\hat A\hat Y_l\} = \sum_kA_k\operatorname{Tr}\{\hat X_k
  \hat Y_l\} = A_l , \qquad
  \operatorname{Tr}\{\hat\rho\hat X_k\} = \sum_l\rho_l\operatorname{Tr}\{\hat
  Y_l\hat X_k\} = \rho_k .
\end{equation}
Then
\begin{equation}\label{L14:eq:dot}   
  \langle\hat A\rangle = \operatorname{Tr}\{\hat A\hat\rho\}
  = \sum_k\sum_lA_k\,\rho_l\underbrace{\operatorname{Tr}\{\hat X_k\hat Y_l\}}
    _{=\,\delta_{kl}}
  = \sum_kA_k\,\rho_k \equiv \vec A\cdot\vec\rho ,
\end{equation}
where $\vec A$ and $\vec\rho$ are the \emph{real-valued} vectors of components
$\vec A=(A_1,A_2,\dots)$ and $\vec\rho=(\rho_1,\rho_2,\dots)$.

\origpage{3}
The representation \eqref{L14:eq:expand} of operators and states is called
the \textsc{Liouville representation}.
\begin{remark}
The Hermitian operators on an $N$-dimensional Hilbert space form a
\emph{real} vector space of dimension $N^2$, with the scalar product
$(\hat A,\hat B)=\operatorname{Tr}\{\hat A\hat B\}$. The sets $\{\hat X_k\}$ and
$\{\hat Y_l\}$ are two bases of this space that are \emph{dual} to each other
in the sense of \eqref{L14:eq:dual}; if they are made of Hermitian operators,
the coefficients \eqref{L14:eq:coeff} are automatically real, because the
trace of a product of two Hermitian operators is real. The simplest choice
is a single orthonormal basis, $\hat X_k=\hat Y_k$. In this language
\eqref{L14:eq:dot} is just the Euclidean scalar product of two vectors of
$\R^{N^2}$, and the analogy with a classical average $\sum_kA_k\,p_k$ is
evident. The systematic use of such operator bases goes back to Fano
\citep{Fano1957}. We shall see that the Wigner function is precisely such a
representation, with a \emph{continuous} basis labelled by the points of
phase space.
\end{remark}

\paragraph{Example: the polarization of a photon.}
Consider a photon prepared in the state
\begin{equation}\label{L14:eq:psi}
  |\psi\rangle = \psi_1|1\rangle+\psi_2|2\rangle , \qquad
  \langle i|j\rangle = \delta_{ij} \quad (i,j=1,2) ,
\end{equation}
with $|\psi_1|^2+|\psi_2|^2=1$, where $\{|1\rangle,|2\rangle\}$ are the states
of \emph{linear} polarization of the field along the axes $\{x,y\}$. The
\emph{helicity} of light is given by the difference of the intensities of the
left- and right-circular-polarization components of the field, and can be
represented by the operator
\begin{equation}\label{L14:eq:helicity}
  \hat A = |+\rangle\langle+|-|-\rangle\langle-| = \hat A^\dagger ,
  \qquad\text{where}\qquad
  |\pm\rangle = \frac{|1\rangle\pm i|2\rangle}{\sqrt2} .
\end{equation}
Then
\begin{align*}
  \hat A &= \frac12\bigl(|1\rangle+i|2\rangle\bigr)\bigl(\langle1|-i\langle2|
   \bigr)-\frac12\bigl(|1\rangle-i|2\rangle\bigr)\bigl(\langle1|+i\langle2|
   \bigr)\\
  &= \frac12\bigl\{|1\rangle\langle1|-i|1\rangle\langle2|+i|2\rangle\langle1|
   +|2\rangle\langle2|-|1\rangle\langle1|-i|1\rangle\langle2|+i|2\rangle
   \langle1|-|2\rangle\langle2|\bigr\}\\
  &= i\bigl(|2\rangle\langle1|-|1\rangle\langle2|\bigr) .
\end{align*}
\origpage{4}
Therefore, in the basis $\{|1\rangle,|2\rangle\}$ the observable $A$ is
represented by the Hermitian matrix
\begin{equation}\label{L14:eq:A-matrix}
  \hat A \doteq \begin{pmatrix}0&-i\\ i&0\end{pmatrix} = \sigma_2
  \qquad\text{(the second Pauli matrix)} .
\end{equation}
The density matrix $\hat\rho=|\psi\rangle\langle\psi|$ is given in the same
basis by
\begin{align}
  \hat\rho &= \bigl(\psi_1|1\rangle+\psi_2|2\rangle\bigr)\bigl(\bar\psi_1
   \langle1|+\bar\psi_2\langle2|\bigr) \notag\\
  &= |\psi_1|^2|1\rangle\langle1|+\psi_1\bar\psi_2|1\rangle\langle2|+\psi_2
   \bar\psi_1|2\rangle\langle1|+|\psi_2|^2|2\rangle\langle2|
   \doteq \begin{pmatrix}|\psi_1|^2 & \psi_1\bar\psi_2\\ \bar\psi_1\psi_2 &
   |\psi_2|^2\end{pmatrix} , \label{L14:eq:rho-matrix}
\end{align}
where the bar denotes complex conjugation. The Pauli matrices
\begin{equation}\label{L14:eq:pauli}
  \sigma_0 = \begin{pmatrix}1&0\\0&1\end{pmatrix} , \quad
  \sigma_1 = \begin{pmatrix}0&1\\1&0\end{pmatrix} , \quad
  \sigma_2 = \begin{pmatrix}0&-i\\ i&0\end{pmatrix} , \quad
  \sigma_3 = \begin{pmatrix}1&0\\0&-1\end{pmatrix}
\end{equation}
obey the relations
\begin{equation}\label{L14:eq:pauli-trace}
  \operatorname{Tr}(\sigma_\alpha) = 2\,\delta_{0\alpha} , \qquad
  \operatorname{Tr}(\sigma_\alpha\sigma_\beta) = 2\,\delta_{\alpha\beta} ,
  \qquad (\alpha,\beta=0,1,2,3) .
\end{equation}
\origpage{5}
Then, if we define
\begin{equation}\label{L14:eq:X-pauli}
  \hat X_\alpha = \hat Y_\alpha \doteq \frac{1}{\sqrt2}\,\sigma_\alpha ,
\end{equation}
we find $\operatorname{Tr}(\hat X_\alpha\hat Y_\beta)=\frac12\operatorname{Tr}
(\sigma_\alpha\sigma_\beta)=\delta_{\alpha\beta}$, and we can write
\begin{equation*}
  \hat A \doteq \begin{pmatrix}0&-i\\ i&0\end{pmatrix}
  = \sum_{\alpha=0}^{3}A_\alpha\hat X_\alpha = \sqrt2\,\hat X_2 \doteq
  \sigma_2 ,
\end{equation*}
that is, $\vec A=(0,0,\sqrt2,0)\in\R^4$. Moreover,
\begin{align*}
  \hat\rho &\doteq \begin{pmatrix}|\psi_1|^2 & \psi_1\bar\psi_2\\ \bar\psi_1
   \psi_2 & |\psi_2|^2\end{pmatrix}
  = |\psi_1|^2\,\frac{\sigma_0+\sigma_3}{2}+|\psi_2|^2\,\frac{\sigma_0-
   \sigma_3}{2}\\
  &\qquad+\psi_1\bar\psi_2\,\frac{\sigma_1+i\sigma_2}{2}+\bar\psi_1
   \psi_2\,\frac{\sigma_1-i\sigma_2}{2}\\
  &= \hat X_0\,\frac{|\psi_1|^2+|\psi_2|^2}{\sqrt2}+\hat X_1\,\frac{\psi_1
   \bar\psi_2+\bar\psi_1\psi_2}{\sqrt2}\\
  &\qquad+\hat X_2\,\frac{i\psi_1\bar\psi_2-
   i\bar\psi_1\psi_2}{\sqrt2}+\hat X_3\,\frac{|\psi_1|^2-|\psi_2|^2}{\sqrt2}
\end{align*}
\origpage{6}
\begin{equation*}
  = \sum_{\alpha=0}^{3}\rho_\alpha\hat X_\alpha ,
\end{equation*}
with
\begin{equation}\label{L14:eq:rho-alpha}
\begin{aligned}
  \rho_0 &= \frac{|\psi_1|^2+|\psi_2|^2}{\sqrt2} , &\quad
  \rho_1 &= \frac{\psi_1\bar\psi_2+\bar\psi_1\psi_2}{\sqrt2} ,\\
  \rho_2 &= -\frac{\psi_1\bar\psi_2-\bar\psi_1\psi_2}{i\sqrt2} , &\quad
  \rho_3 &= \frac{|\psi_1|^2-|\psi_2|^2}{\sqrt2} ,
\end{aligned}
\end{equation}
so that $\vec\rho\in\R^4$. So, the Pauli matrices provide a Liouville
representation of the state $|\psi\rangle$.

Then, we can calculate $\langle\hat A\rangle$ in different ways:
\begin{enumerate}[label=\arabic*)]
\item Directly,
\begin{equation*}
  \langle\hat A\rangle = \langle\psi|\hat A|\psi\rangle
  = \langle\psi|+\rangle\langle+|\psi\rangle-\langle\psi|-\rangle\langle-|
    \psi\rangle
  = |\langle\psi|+\rangle|^2-|\langle\psi|-\rangle|^2 ,
\end{equation*}
where
\begin{equation*}
  \langle\psi|\pm\rangle = \bigl(\bar\psi_1\langle1|+\bar\psi_2\langle2|
  \bigr)\frac{|1\rangle\pm i|2\rangle}{\sqrt2}
  = \frac{1}{\sqrt2}\bigl(\bar\psi_1\pm i\bar\psi_2\bigr) ,
\end{equation*}
so that
\origpage{7}
\begin{align*}
  |\langle\psi|\pm\rangle|^2 &= \frac12\bigl(\bar\psi_1\pm i\bar\psi_2\bigr)
   \bigl(\psi_1\mp i\psi_2\bigr)
   = \frac12\bigl(|\psi_1|^2\mp i\bar\psi_1\psi_2\pm i\bar\psi_2\psi_1+
     |\psi_2|^2\bigr)\\
  &= \frac12\bigl[|\psi_1|^2+|\psi_2|^2\pm i\bigl(\psi_1\bar\psi_2-\bar\psi_1
   \psi_2\bigr)\bigr] ,
\end{align*}
and therefore
\begin{equation}\label{L14:eq:A-direct}
  \langle\hat A\rangle = i\bigl(\psi_1\bar\psi_2-\bar\psi_1\psi_2\bigr)
  = -\frac{\psi_1\bar\psi_2-\bar\psi_1\psi_2}{i} .
\end{equation}
\item With the Liouville representation,
\begin{equation*}
  \langle\hat A\rangle = \vec A\cdot\vec\rho = \sqrt2\,\rho_2
  = -\frac{\psi_1\bar\psi_2-\bar\psi_1\psi_2}{i} . \qquad\qed
\end{equation*}
\end{enumerate}
(In words: $\langle\hat A\rangle=2\operatorname{Im}(\bar\psi_1\psi_2)$, which
vanishes for real amplitudes, i.e.\ for linear polarization, and equals $\pm1$
for circular polarization $|\pm\rangle$.)

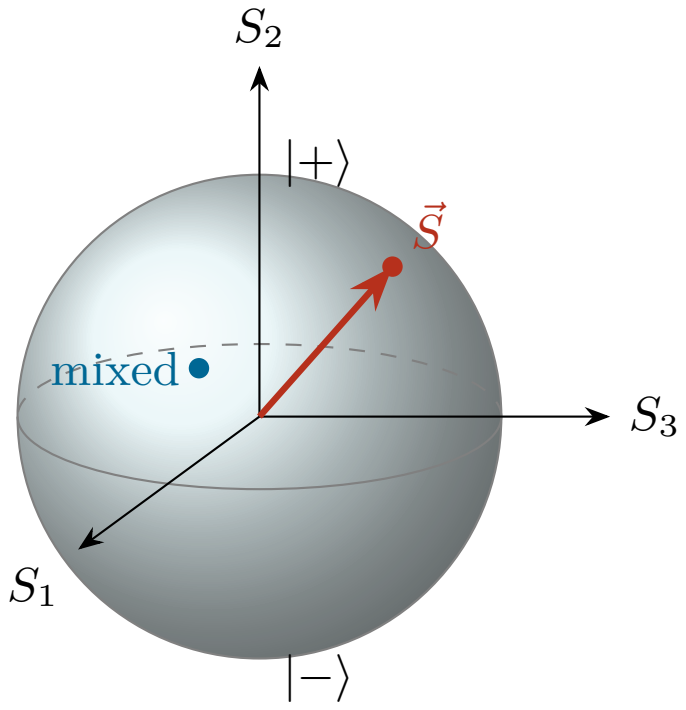
\begin{figure}[t]
\centering
\begin{tikzpicture}[>=Stealth, font=\small, scale=1.6]
  \shade[ball color=MidnightBlue!8, opacity=0.9] (0,0) circle (1);
  \draw[gray] (0,0) circle (1);
  \draw[gray] (-1,0) arc (180:360:1 and 0.3);
  \draw[gray, dashed] (1,0) arc (0:180:1 and 0.3);
  \draw[->] (0,0) -- (1.45,0) node[right] {$S_3$};
  \draw[->] (0,0) -- (0,1.45) node[above] {$S_2$};
  \draw[->] (0,0) -- (-0.75,-0.55) node[below left] {$S_1$};
  \draw[->, very thick, BrickRed] (0,0) -- (0.55,0.62);
  \fill[BrickRed] (0.55,0.62) circle (1.2pt) node[above right]
       {$\vec S$};
  \fill[MidnightBlue] (-0.25,0.2) circle (1.2pt) node[left] {mixed};
  \node[right] at (0.02,1.05) {$|+\rangle$};
  \node[right] at (0.02,-1.08) {$|-\rangle$};
\end{tikzpicture}
\caption{The Poincar\'e sphere. With $S_\alpha=\operatorname{Tr}(\hat\rho\,
\sigma_\alpha)$, the polarization state of a photon is represented by the
real vector $\vec S=(S_1,S_2,S_3)$: pure states lie on the unit sphere,
mixed states inside. The poles of the $S_2$ axis are the circular
polarizations $|\pm\rangle$ (helicity $\pm1$); the equator $S_2=0$ contains
the linear polarizations.}
\label{L14:fig:poincare}
\end{figure}

\paragraph{The Stokes vector.}
In classical optics the vector
\begin{equation}\label{L14:eq:stokes}
  \vec S = (\rho_1,\rho_2,\rho_3)
\end{equation}
is known as the \emph{Stokes vector}. For a pure state $|\psi\rangle$ it
satisfies
\begin{equation}\label{L14:eq:stokes-pure}
\begin{split}
  \rho_1^2+\rho_2^2+\rho_3^2
  &= \frac12\Bigl[\underbrace{\bigl(2\operatorname{Re}\psi_1\bar\psi_2\bigr)^2
    +\bigl(2\operatorname{Im}\psi_1\bar\psi_2\bigr)^2}_{=\,4|\psi_1|^2
    |\psi_2|^2}+|\psi_1|^4+|\psi_2|^4-2|\psi_1|^2|\psi_2|^2\Bigr]\\
  &= \frac{(|\psi_1|^2+|\psi_2|^2)^2}{2} = \rho_0^2 .
\end{split}
\end{equation}
With the more common normalization $S_\alpha=\operatorname{Tr}(\hat\rho\,
\sigma_\alpha)=\sqrt2\,\rho_\alpha$ the Stokes parameters of a normalized
state satisfy $S_0=1$ and $\hat\rho=\frac12(\sigma_0+S_1\sigma_1+S_2\sigma_2+
S_3\sigma_3)$. For pure states $S_1^2+S_2^2+S_3^2=1$: the state is a point on
the unit sphere, the \emph{Poincar\'e sphere} (the Bloch sphere of the
photon's polarization), while partially polarized (mixed) states lie inside
it (\cref{L14:fig:poincare,L14:ex:qubit}). The helicity is
$\langle\hat A\rangle=S_2$, one of the Cartesian coordinates of the point.
(With the labelling of the notes, $S_2$ is the circular component; it is
often called $S_3$ in optics textbooks.)

\section{The Weyl operator}\label{L14:sec:weyl}
\origpage{8}
The Wigner function is a special case of the Liouville representation,
where the role of the operators $\hat X_k$ and $\hat Y_l$ is played by the
\textsc{Weyl operator}
\citep{Weyl1927}, defined by
\begin{equation}\label{L14:eq:W}   
  \hat W(\bm r,\bm p) = \frac{1}{\hbar^3}\int_{\R^3}\frac{\dd^3k}{(2\pi)^3}
  \int_{\R^3}\frac{\dd^3\xi}{(2\pi)^3}\,\exp\Bigl\{i\Bigl[\bm k\cdot(\hat{\bm Q}
  -\bm r)+\bm\xi\cdot(\hat{\bm P}-\bm p)\frac1\hbar\Bigr]\Bigr\} ,
\end{equation}
where
\begin{equation*}
  \bm r = (x,y,z)\in\R^3 , \quad [r_i]=L ; \qquad
  \bm p = (p_x,p_y,p_z)\in\R^3 , \quad [p_i] = \frac{ML}{T} ;
\end{equation*}
\begin{equation*}
  \bm k\in\R^3 , \quad [k_i] = \frac1L ,
\end{equation*}
$\bm\xi\in\R^3$ with $[\xi_i]=L$, and
\begin{equation*}
  \hat{\bm Q} = (\hat Q_x,\hat Q_y,\hat Q_z) , \qquad
  \hat{\bm P} = (\hat P_x,\hat P_y,\hat P_z)
\end{equation*}
are the three-dimensional position and momentum operators.
The point $(\bm r,\bm p)$ labels a point of the classical phase space, and
$\hat W(\bm r,\bm p)$ is a continuous family of operators, one for each
point. Formally, \eqref{L14:eq:W} is the operator $\delta(\hat{\bm Q}-\bm r)
\,\delta(\hat{\bm P}-\bm p)$ written with the Fourier representation of the
two $\delta$ functions, but with a single, symmetrized exponential: the order
of the noncommuting operators $\hat{\bm Q}$ and $\hat{\bm P}$ is fixed by
putting them in the same exponent (Weyl ordering). Compare with Lecture~13,
where the product $\delta(\lambda-\hat X)\,\delta(\mu-\hat Y)$ gave the
Kirkwood--Dirac distribution.

\origpage{8bis}
By definition, since $\hat{\bm Q}=\hat{\bm Q}^\dagger$ and $\hat{\bm P}=
\hat{\bm P}^\dagger$,
\begin{equation*}
  \bigl[\hat W(\bm r,\bm p)\bigr]^\dagger = \frac{1}{\hbar^3}\int\frac{\dd^3k}
  {(2\pi)^3}\int\frac{\dd^3\xi}{(2\pi)^3}\,\exp\Bigl\{-i\Bigl[\bm k\cdot
  (\hat{\bm Q}-\bm r)+\bm\xi\cdot(\hat{\bm P}-\bm p)\frac1\hbar\Bigr]\Bigr\} .
\end{equation*}
Changing $\bm k\to-\bm k$ and $\bm\xi\to-\bm\xi$ in the integrals we obtain
again \eqref{L14:eq:W}, that is $[\hat W(\bm r,\bm p)]^\dagger=\hat W(\bm r,
\bm p)$. So $\hat W(\bm r,\bm p)$ is a Hermitian operator!

\section{The Wigner function and the Weyl symbol}
\label{L14:sec:wigner}
Then, for a system $S$ prepared in the state represented by the density
operator $\hat\rho(t)$, and the Hermitian operator $\hat A$ acting on the
Hilbert space of $S$, we can calculate the average value
\begin{equation}\label{L14:eq:A-mean}   
  \langle\hat A\rangle = \operatorname{Tr}\{\hat A\hat\rho(t)\}
\end{equation}
\origpage{9}
as
\begin{equation}\label{L14:eq:A-phase}   
  \langle\hat A\rangle = \int_{\R^3}\dd^3r\int_{\R^3}\dd^3p\;\rho_W(\bm r,
  \bm p;t)\,A_W(\bm r,\bm p) ,
\end{equation}
where the \emph{real-valued} functions $\rho_W(\bm r,\bm p;t)$ and $A_W(\bm r,
\bm p)$ are defined by
\begin{equation}\label{L14:eq:rhoW-AW}   
  \rho_W(\bm r,\bm p;t) = \operatorname{Tr}\bigl\{\hat\rho(t)\,\hat W(\bm r,
  \bm p)\bigr\}\in\R , \qquad
  A_W(\bm r,\bm p) = (2\pi\hbar)^3\operatorname{Tr}\bigl\{\hat A\,\hat W(\bm r,
  \bm p)\bigr\}\in\R .
\end{equation}
They are real-valued because $\hat\rho=\hat\rho^\dagger$, $\hat A=\hat A^\dagger$
and $\hat W=\hat W^\dagger$. The function $\rho_W$ is the \emph{Wigner function}
of the state \citep{Wigner1932}, and $A_W$ is the \emph{Weyl symbol} of the
observable. Note that \eqref{L14:eq:A-phase} is the continuous-variable
version of \eqref{L14:eq:dot}, and \eqref{L14:eq:rhoW-AW} are the
continuous-variable versions of \eqref{L14:eq:coeff}, with $\hat X_{(\bm r,
\bm p)}=\hat W(\bm r,\bm p)$ and $\hat Y_{(\bm r,\bm p)}=(2\pi\hbar)^3\hat W(
\bm r,\bm p)$.
(The factor $(2\pi\hbar)^3$ makes the two families dual to each other in the
sense of \eqref{L14:eq:dual}; this will be proved in Lecture~15. Here we
simply note that the classical-looking formula \eqref{L14:eq:A-phase} needs
it: if $\hat A=\Id$, then $A_W=1$, as we shall see, and
\eqref{L14:eq:A-phase} reduces to the normalization $\int\rho_W\,\dd^3r\,
\dd^3p=1$.)

Now we are going to demonstrate \eqref{L14:eq:A-phase} and
\eqref{L14:eq:rhoW-AW}. Before, we just notice that \eqref{L14:eq:rhoW-AW}
are usually written as
\begin{subequations}\label{L14:eq:usual}   
\begin{align}
  \rho_W(\bm r,\bm p;t) &= \frac{1}{(2\pi\hbar)^3}\int_{\R^3}\dd^3y\;e^{-i\bm p
   \cdot\bm y/\hbar}\,\Bigl\langle\bm r+\frac12\bm y\Bigr|\hat\rho(t)\Bigl|\bm r
   -\frac12\bm y\Bigr\rangle , \label{L14:eq:usual-rho}\\
  A_W(\bm r,\bm p) &= \int_{\R^3}\dd^3y\;e^{-i\bm p\cdot\bm y/\hbar}\,\Bigl
   \langle\bm r+\frac12\bm y\Bigr|\hat A\Bigl|\bm r-\frac12\bm y\Bigr\rangle .
   \label{L14:eq:usual-A}
\end{align}
\end{subequations}

\section{Matrix elements of the Weyl operator}\label{L14:sec:matrix}
\origpage{10}
First note that $\hat W(\bm r,\bm p)$ and $\rho_W(\bm r,\bm p;t)$ have the
dimensions of $\hbar^{-3}$, so that the product
\begin{equation*}
  \rho_W(\bm r,\bm p;t)\,\dd^3r\,\dd^3p
\end{equation*}
is dimensionless, as it should be for a probability. The demonstration is
straightforward, but it encompasses several steps.

\paragraph{Step 1.} We prove that
\begin{equation}\label{L14:eq:W-matrix}   
  \langle\bm r_1|\hat W(\bm r,\bm p)|\bm r_2\rangle = \frac{1}{(2\pi\hbar)^3}\,
  e^{-i\bm p\cdot(\bm r_2-\bm r_1)/\hbar}\;\delta\Bigl(\frac{\bm r_1+\bm r_2}{2}-
  \bm r\Bigr) .
\end{equation}
We use
\begin{equation*}
  e^{\hat A+\hat B} = e^{\hat A}\,e^{\hat B}\,e^{-\frac12[\hat A,\hat B]} ,
\end{equation*}
valid when $[\hat A,[\hat A,\hat B]]=0=[\hat B,[\hat A,\hat B]]$ (Lecture~3),
with
\begin{equation*}
  \hat A = i(\hat{\bm Q}-\bm r)\cdot\bm k \qquad\text{and}\qquad
  \hat B = i(\hat{\bm P}-\bm p)\cdot\bm\xi/\hbar ,
\end{equation*}
so that
\begin{equation}\label{L14:eq:AB}   
  [\hat A,\hat B] = -\frac1\hbar\sum_{j,l}k_j\,\xi_l\,[\hat Q_j,\hat P_l]
  = -i\,\bm k\cdot\bm\xi\;\Id
  \quad\Longrightarrow\quad
  [\hat A,[\hat A,\hat B]] = 0 = [\hat B,[\hat A,\hat B]] ,
\end{equation}
where $[\hat Q_j,\hat P_l]=i\hbar\,\delta_{jl}$, and
\begin{equation*}
  e^{i[\bm k\cdot(\hat{\bm Q}-\bm r)+\bm\xi\cdot(\hat{\bm P}-\bm p)/\hbar]}
  = e^{i\bm k\cdot\bm\xi/2}\,e^{i\bm k\cdot(\hat{\bm Q}-\bm r)}\,e^{i\bm\xi\cdot
    (\hat{\bm P}-\bm p)/\hbar} .
\end{equation*}
\origpage{11}
From \eqref{L14:eq:W} we get
\begin{align*}
  \langle\bm r_1|\hat W(\bm r,\bm p)|\bm r_2\rangle
  &= \frac{1}{\hbar^3}\int\frac{\dd^3k}{(2\pi)^3}\int\frac{\dd^3\xi}{(2\pi)^3}
   \,\langle\bm r_1|e^{i\bm k\cdot(\hat{\bm Q}-\bm r)+i\bm\xi\cdot(\hat{\bm P}
   -\bm p)/\hbar}|\bm r_2\rangle\\
  &= \frac{1}{\hbar^3}\int\frac{\dd^3k}{(2\pi)^3}\int\frac{\dd^3\xi}{(2\pi)^3}
   \,e^{i\bm k\cdot\bm\xi/2}\,\underbrace{\langle\bm r_1|e^{i\bm k\cdot(\hat{\bm
   Q}-\bm r)}}_{=\,e^{i\bm k\cdot(\bm r_1-\bm r)}\langle\bm r_1|}\\
  &\qquad\times e^{i\bm\xi
   \cdot(\hat{\bm P}-\bm p)/\hbar}|\bm r_2\rangle ,
\end{align*}
and, inserting a complete set of momentum eigenstates, with
\begin{equation*}
  \langle\bm p'|\bm r_2\rangle=(2\pi\hbar)^{-3/2}e^{-i\bm p'\cdot\bm r_2/\hbar} ,
\end{equation*}
we get
\begin{align*}
  e^{i\bm\xi\cdot(\hat{\bm P}-\bm p)/\hbar}|\bm r_2\rangle
  &= \int\dd^3p'\,e^{i\bm\xi\cdot(\bm p'-\bm p)/\hbar}\,|\bm p'\rangle\langle\bm
   p'|\bm r_2\rangle\\
  &= \frac{1}{(2\pi\hbar)^{3/2}}\int\dd^3p'\,e^{i[\bm\xi\cdot(\bm p'-\bm p)-
     \bm p'\cdot\bm r_2]/\hbar}\,|\bm p'\rangle\\
  &= \frac{e^{-i\bm\xi\cdot\bm p/\hbar}}{(2\pi\hbar)^{3/2}}\int\dd^3p'\,e^{i
   \bm p'\cdot(\bm\xi-\bm r_2)/\hbar}\,|\bm p'\rangle .
\end{align*}
Therefore, with $\langle\bm r_1|\bm p'\rangle=(2\pi\hbar)^{-3/2}e^{i\bm p'\cdot
\bm r_1/\hbar}$,
\begin{align*}
  \langle\bm r_1|e^{i\bm k\cdot(\hat{\bm Q}-\bm r)}e^{i\bm\xi\cdot(\hat{\bm P}-
   \bm p)/\hbar}|\bm r_2\rangle
  &= e^{i\bm k\cdot(\bm r_1-\bm r)}\,e^{-i\bm\xi\cdot\bm p/\hbar}\underbrace{
   \int\frac{\dd^3p'}{(2\pi\hbar)^3}\,e^{i\bm p'\cdot(\bm\xi-\bm r_2+\bm r_1)/
   \hbar}}_{=\,\delta(\bm\xi-\bm r_2+\bm r_1)} .
\end{align*}
\origpage{12}
Since
\begin{equation*}
  e^{i\bm k\cdot(\bm r_1-\bm r)}\,\delta(\bm r_1-\bm r_2+\bm\xi)\,e^{-i\bm p
  \cdot\bm\xi/\hbar}
  = e^{i\bm k\cdot(\bm r_2-\bm\xi-\bm r)}\,\delta(\bm r_1-\bm r_2+\bm\xi)\,
    e^{-i\bm p\cdot(\bm r_2-\bm r_1)/\hbar} ,
\end{equation*}
we can rewrite
\begin{align*}
  \langle\bm r_1|\hat W(\bm r,\bm p)|\bm r_2\rangle
  &= \frac{e^{-i\bm p\cdot(\bm r_2-\bm r_1)/\hbar}}{(2\pi\hbar)^3}\int\frac{
   \dd^3k}{(2\pi)^3}\,e^{i\bm k\cdot(\bm r_2-\bm r)}\underbrace{\int\dd^3\xi\,
   e^{-i\bm k\cdot\bm\xi/2}\,\delta(\bm\xi-\bm r_2+\bm r_1)}_{=\,e^{-i\bm k
   \cdot(\bm r_2-\bm r_1)/2}}\\
  &= \frac{e^{-i\bm p\cdot(\bm r_2-\bm r_1)/\hbar}}{(2\pi\hbar)^3}
   \underbrace{\int\frac{\dd^3k}{(2\pi)^3}\,e^{i\bm k\cdot(\frac{\bm r_1+\bm
   r_2}{2}-\bm r)}}_{=\,\delta(\bm r-\frac{\bm r_1+\bm r_2}{2})} ,
\end{align*}
where we used $\bm r_2-\bm r-\frac12(\bm r_2-\bm r_1)=\frac12(\bm r_1+\bm r_2)-
\bm r$. Then \eqref{L14:eq:W-matrix} follows. \qed

The matrix element \eqref{L14:eq:W-matrix} is concentrated on the pairs of
points $\bm r_1$, $\bm r_2$ whose midpoint is $\bm r$; the momentum $\bm p$
enters only through the phase that depends on their separation $\bm r_2-\bm
r_1$. This is the origin of the ``midpoint'' structure of the Wigner
function.

\section{The Wigner function in the position representation}
\label{L14:sec:position}
\origpage{13}
Using \eqref{L14:eq:W-matrix} we can easily calculate, for example,
\eqref{L14:eq:usual-rho}:
\begin{align}
  \rho_W(\bm r,\bm p;t) &= \operatorname{Tr}\bigl\{\hat\rho(t)\,\hat W(\bm r,
   \bm p)\bigr\}
   = \int\dd^3r_2\,\langle\bm r_2|\hat\rho(t)\,\Id\,\hat W(\bm r,\bm p)|\bm r_2
   \rangle \notag\\
  &= \int\dd^3r_2\int\dd^3r_1\,\langle\bm r_2|\hat\rho(t)|\bm r_1\rangle
   \langle\bm r_1|\hat W(\bm r,\bm p)|\bm r_2\rangle , \label{L14:eq:rhoW-int}
\end{align}
where we inserted $\Id=\int\dd^3r_1\,|\bm r_1\rangle\langle\bm r_1|$. We
introduce the new variables $\bm R$ and $\bm y$ defined by
\begin{equation*}
  \bm r_1 = \bm R-\frac12\bm y , \quad \bm r_2 = \bm R+\frac12\bm y
  \qquad\Longleftrightarrow\qquad
  \bm R = \frac12(\bm r_1+\bm r_2) , \quad \bm y = \bm r_2-\bm r_1 .
\end{equation*}
The Jacobian of this transformation is a block matrix:
\origpage{14}
\begin{equation*}
  \begin{pmatrix}\bm r_1\\ \bm r_2\end{pmatrix} =
  \underbrace{\begin{pmatrix} I_3 & -\frac12I_3\\ I_3 & \frac12I_3
  \end{pmatrix}}_{J}\begin{pmatrix}\bm R\\ \bm y\end{pmatrix} ,
\end{equation*}
where $I_3$ is the $3\times3$ identity matrix, and since
\begin{equation*}
  \det\begin{pmatrix}A&B\\C&D\end{pmatrix} = \det(AD-BC)
  \qquad\text{when }[C,D]=0 ,
\end{equation*}
we have $\det J=\det(\frac12I_3+\frac12I_3)=\det(I_3)=1$. Therefore,
\eqref{L14:eq:rhoW-int} becomes
\begin{align}
  \rho_W(\bm r,\bm p;t)
  &= \int\dd^3R\int\dd^3y\,\Bigl\langle\bm R+\frac12\bm y\Bigr|\hat\rho(t)
   \Bigl|\bm R-\frac12\bm y\Bigr\rangle\Bigl\langle\bm R-\frac12\bm y\Bigr|
   \hat W(\bm r,\bm p)\Bigl|\bm R+\frac12\bm y\Bigr\rangle \notag\\
  &= \int\dd^3R\int\dd^3y\,\Bigl\langle\bm R+\frac12\bm y\Bigr|\hat\rho(t)
   \Bigl|\bm R-\frac12\bm y\Bigr\rangle\,\frac{e^{-i\bm p\cdot\bm y/\hbar}}
   {(2\pi\hbar)^3}\,\delta(\bm R-\bm r) \notag\\
  &= \frac{1}{(2\pi\hbar)^3}\int\dd^3y\,e^{-i\bm p\cdot\bm y/\hbar}\,\Bigl
   \langle\bm r+\frac12\bm y\Bigr|\hat\rho(t)\Bigl|\bm r-\frac12\bm y\Bigr
   \rangle , \qquad\qed \label{L14:eq:rhoW-final}   
\end{align}
where \eqref{L14:eq:W-matrix} was used in the second line. Note that this is
a \emph{Fourier transform}, with respect to the separation $\bm y$, of the
density matrix in the position representation.

\section{Marginals}\label{L14:sec:marginals}
\origpage{15}
Notice that
\begin{align}
  \int\dd^3p\,\rho_W(\bm r,\bm p;t)
  &= \frac{1}{(2\pi\hbar)^3}\int\dd^3y\,\Bigl\langle\bm r+\frac{\bm y}{2}
   \Bigr|\hat\rho(t)\Bigl|\bm r-\frac{\bm y}{2}\Bigr\rangle\underbrace{\int
   \dd^3p\,e^{-i\bm p\cdot\bm y/\hbar}}_{=\,(2\pi\hbar)^3\delta(\bm y)}
   \notag\\
  &= \langle\bm r|\hat\rho(t)|\bm r\rangle , \label{L14:eq:marg-r}
\end{align}
which is the \emph{true} probability distribution of the coordinates.
In the same way, the integral over $\bm r$ gives the true probability
distribution of the momenta (\cref{L14:ex:momentum}), and a further
integration gives $\int\rho_W\,\dd^3r\,\dd^3p=\operatorname{Tr}\hat\rho=1$.
The Wigner function thus has the correct marginals and is normalized, like
the quasi-probability distributions of Lecture~13; and like them it can take
negative values (Lecture~15). It is not a joint probability density of
position and momentum, which cannot exist; it is the most symmetric of the
quasi-probability distributions with the correct marginals
\citep{HilleryEtAl1984,Schleich2001,Case2008}.

\begin{quote}
\textsc{Assignment.} Show that
\begin{equation*}
  \int\dd^3r\,\rho_W(\bm r,\bm p;t) = \langle\bm p|\hat\rho(t)|\bm p\rangle
\end{equation*}
(the true probability distribution in the momentum representation),
using the fact that
\begin{equation}\label{L14:eq:rhoW-momentum}
  \rho_W(\bm r,\bm p;t) = \frac{1}{(2\pi\hbar)^3}\int\dd^3q\;e^{i\bm q\cdot\bm r
  /\hbar}\,\Bigl\langle\bm p+\frac{\bm q}{2}\Bigr|\hat\rho(t)\Bigl|\bm p-
  \frac{\bm q}{2}\Bigr\rangle .
\end{equation}
\end{quote}
The solution, together with a derivation of \eqref{L14:eq:rhoW-momentum},
is given in \cref{L14:ex:momentum}.

\section{Exercises}\label{L14:sec:exercises}
\ifsolutions
Solutions are given in \cref{L14:sec:solutions}.
\fi

\begin{exercise}[The assignment: momentum marginal]\label{L14:ex:momentum}
Insert two resolutions of the identity in momentum eigenstates into
\eqref{L14:eq:rhoW-final} and derive \eqref{L14:eq:rhoW-momentum}. Then show
that $\int\dd^3r\,\rho_W(\bm r,\bm p;t)=\langle\bm p|\hat\rho(t)|\bm p\rangle$.
\end{exercise}

\begin{exercise}[Qubits and the Poincar\'e sphere]\label{L14:ex:qubit}
Let $\hat\rho$ be any $2\times2$ density matrix and $S_\alpha=\operatorname{Tr}
(\hat\rho\,\sigma_\alpha)$.
\begin{enumerate}[label=(\alph*)]
\item Show that $S_\alpha\in\R$, $S_0=1$, and $\hat\rho=\frac12(\sigma_0+
  \vec S\cdot\vec\sigma)$.
\item Show that the eigenvalues of $\hat\rho$ are $\frac12(1\pm|\vec S|)$, so
  that $\hat\rho\geq0$ if and only if $|\vec S|\leq1$, and that
  $\operatorname{Tr}\hat\rho^2=\frac12(1+|\vec S|^2)$. Deduce that pure states
  lie on the Poincar\'e sphere and mixed states inside it.
\end{enumerate}
\end{exercise}

\begin{exercise}[The ground state of the harmonic oscillator]
\label{L14:ex:ground}
Using the one-dimensional version of \eqref{L14:eq:rhoW-final} and the
ground-state wave function of Lecture~1,
\begin{equation*}
  \psi_0(q)=(\pi q_0^2)^{-1/4}e^{-q^2/(2q_0^2)} ,
\end{equation*}
show that
\begin{equation*}
  \rho_W(q,P) = \frac{1}{\pi\hbar}\exp\Bigl(-\frac{q^2}{q_0^2}-\frac{P^2}
  {p_0^2}\Bigr) ,
\end{equation*}
where $q_0p_0=\hbar$, and check the two marginals. (In one dimension we call
$q$ and $P$ the position and momentum variables, as in Lecture~11.)
\end{exercise}

\begin{exercise}[Weyl symbols of the identity, of position and of
momentum]\label{L14:ex:symbols}
Using \eqref{L14:eq:usual-A}, show that the Weyl symbols of $\Id$,
$\hat{\bm Q}$ and $\hat{\bm P}$ are $1$, $\bm r$ and $\bm p$, respectively.
Deduce from \eqref{L14:eq:A-phase} that $\int\rho_W\,\dd^3r\,\dd^3p=1$ and
$\langle\hat{\bm Q}\rangle=\int\bm r\,\rho_W\,\dd^3r\,\dd^3p$.
\end{exercise}

\ifsolutions
\section{Solutions to the exercises}\label{L14:sec:solutions}

\paragraph{Exercise~\ref*{L14:ex:momentum}.}
With $\langle\bm r|\bm p\rangle=(2\pi\hbar)^{-3/2}e^{i\bm p\cdot\bm r/\hbar}$,
\begin{equation*}
  \Bigl\langle\bm r+\frac{\bm y}{2}\Bigr|\hat\rho\Bigl|\bm r-\frac{\bm y}{2}
  \Bigr\rangle = \int\!\!\int\frac{\dd^3p_1\,\dd^3p_2}{(2\pi\hbar)^3}\,
  e^{i[\bm p_1\cdot(\bm r+\bm y/2)-\bm p_2\cdot(\bm r-\bm y/2)]/\hbar}\,
  \langle\bm p_1|\hat\rho|\bm p_2\rangle .
\end{equation*}
Inserting this in \eqref{L14:eq:rhoW-final}, the $\bm y$ integral gives
$(2\pi\hbar)^3\delta\bigl(\bm p-\frac{\bm p_1+\bm p_2}{2}\bigr)$, so that
\begin{equation*}
  \rho_W(\bm r,\bm p) = \frac{1}{(2\pi\hbar)^3}\int\!\!\int\dd^3p_1\,\dd^3p_2\,
  e^{i\bm r\cdot(\bm p_1-\bm p_2)/\hbar}\,\delta\Bigl(\bm p-\frac{\bm p_1+
  \bm p_2}{2}\Bigr)\langle\bm p_1|\hat\rho|\bm p_2\rangle .
\end{equation*}
With $\bm p_1=\bm P+\bm q/2$, $\bm p_2=\bm P-\bm q/2$ (unit Jacobian, as in
\cref{L14:sec:position}) the $\delta$ function sets $\bm P=\bm p$, which gives
\eqref{L14:eq:rhoW-momentum}. Then $\int\dd^3r\,e^{i\bm q\cdot\bm r/\hbar}=
(2\pi\hbar)^3\delta(\bm q)$, and $\int\dd^3r\,\rho_W(\bm r,\bm p)=\langle\bm p
|\hat\rho|\bm p\rangle$, exactly as in \eqref{L14:eq:marg-r}.

\paragraph{Exercise~\ref*{L14:ex:qubit}.}
(a)~$S_\alpha=\operatorname{Tr}(\hat\rho\sigma_\alpha)$ is real because both
matrices are Hermitian; $S_0=\operatorname{Tr}\hat\rho=1$. Since the
$\sigma_\alpha/\sqrt2$ are an orthonormal basis, \eqref{L14:eq:coeff} gives
$\hat\rho=\sum_\alpha\operatorname{Tr}(\hat\rho\,\sigma_\alpha/\sqrt2)\,\sigma_
\alpha/\sqrt2=\frac12\sum_\alpha S_\alpha\sigma_\alpha$.
(b)~The matrix $\vec S\cdot\vec\sigma$ has eigenvalues $\pm|\vec S|$, because
$(\vec S\cdot\vec\sigma)^2=|\vec S|^2\sigma_0$; hence the eigenvalues of
$\hat\rho$ are $\frac12(1\pm|\vec S|)$. Moreover $\operatorname{Tr}\hat\rho^2=
\frac14\operatorname{Tr}(\sigma_0+\vec S\cdot\vec\sigma)^2=\frac14(2+2|\vec
S|^2)$. A state is pure if and only if $\operatorname{Tr}\hat\rho^2=1$, i.e.\
$|\vec S|=1$. For the state \eqref{L14:eq:psi}, $S_\alpha=\sqrt2\,\rho_\alpha$,
and \eqref{L14:eq:stokes-pure} is the statement $|\vec S|=1$.

\paragraph{Exercise~\ref*{L14:ex:ground}.}
In one dimension,
\begin{equation*}
  \rho_W(q,P)=\frac{1}{2\pi\hbar}\int\dd y\,e^{-iPy/\hbar}\,\psi_0(q+y/2)\,
  \psi_0^*(q-y/2) .
\end{equation*}
Since $(q+y/2)^2+(q-y/2)^2=2q^2+y^2/2$,
\begin{equation*}
  \psi_0\Bigl(q+\frac y2\Bigr)\psi_0\Bigl(q-\frac y2\Bigr)
  = \frac{1}{\sqrt\pi\,q_0}\,e^{-q^2/q_0^2}\,e^{-y^2/(4q_0^2)} ,
\end{equation*}
and the Gaussian integral $\int\dd y\,e^{-iPy/\hbar}e^{-y^2/(4q_0^2)}=2\sqrt\pi
\,q_0\,e^{-P^2q_0^2/\hbar^2}$ gives the result, because $q_0/\hbar=1/p_0$.
The marginals are $\int\rho_W\,\dd P=(\sqrt\pi\,q_0)^{-1}e^{-q^2/q_0^2}=
|\psi_0(q)|^2$ and $\int\rho_W\,\dd q=(\sqrt\pi\,p_0)^{-1}e^{-P^2/p_0^2}$, the
momentum distribution of the ground state. This Wigner function is positive
everywhere.

\paragraph{Exercise~\ref*{L14:ex:symbols}.}
For $\hat A=\Id$, $\langle\bm r+\bm y/2|\bm r-\bm y/2\rangle=\delta(\bm y)$ and
$A_W=1$. For $\hat A=\hat{\bm Q}$, $\langle\bm r+\bm y/2|\hat{\bm Q}|\bm r-\bm
y/2\rangle=(\bm r-\bm y/2)\,\delta(\bm y)$, so $A_W=\bm r$. For $\hat A=
\hat{\bm P}$, use momentum eigenstates: $\langle\bm r+\bm y/2|\hat{\bm P}|\bm
r-\bm y/2\rangle=\int\dd^3p'\,\bm p'\,(2\pi\hbar)^{-3}e^{i\bm p'\cdot\bm y/
\hbar}$, and then $\int\dd^3y\,e^{-i(\bm p-\bm p')\cdot\bm y/\hbar}=(2\pi
\hbar)^3\delta(\bm p-\bm p')$ gives $A_W=\bm p$. With $A_W=1$,
\eqref{L14:eq:A-phase} reads $1=\operatorname{Tr}\hat\rho=\int\rho_W$; with
$A_W=\bm r$ it gives the mean position. Note that without the factor
$(2\pi\hbar)^3$ in \eqref{L14:eq:rhoW-AW} the symbol of $\Id$ would be
$(2\pi\hbar)^{-3}$, and \eqref{L14:eq:A-phase} would fail.
\fi

%
%
%
%
\lecture{15}{The Wigner Function~II}
\renewcommand{\origprefix}{W}    

\begin{lecturesummary}
We complete the construction of the Wigner representation. We show how to
reconstruct the density operator from its Wigner function, define the Weyl
symbol of an observable, and prove that every expectation value is a
phase-space average, $\langle\hat A\rangle=\int\rho_W\,A_W\,\dd^3r\,\dd^3p$. The
orthogonality of the Weyl operators shows that this is exactly the
Liouville representation of Lecture~14. Finally we compute the Wigner
function of a Schr\"odinger cat state, a superposition of two coherent
states: besides the two Gaussian ``bells'' of the coherent states it
contains an oscillating interference term that takes negative values, a
signature of the quantum nature of the state.
\end{lecturesummary}

\lecturetoc

\section{Results from Lecture 14}\label{L15:sec:recap}
The Weyl operator is
\begin{equation}\label{L15:eq:W}
  \hat W(\bm r,\bm p) = \frac{1}{\hbar^3}\int_{\R^3}\frac{\dd^3k}{(2\pi)^3}
  \int_{\R^3}\frac{\dd^3\xi}{(2\pi)^3}\,\exp\Bigl\{i\Bigl[\bm k\cdot(\hat{\bm Q}
  -\bm r)+\bm\xi\cdot(\hat{\bm P}-\bm p)\frac1\hbar\Bigr]\Bigr\} ,
\end{equation}
a Hermitian operator with matrix elements
\begin{equation}\label{L15:eq:W-matrix}   
  \langle\bm r_1|\hat W(\bm r,\bm p)|\bm r_2\rangle = \frac{1}{(2\pi\hbar)^3}\,
  e^{-i\bm p\cdot(\bm r_2-\bm r_1)/\hbar}\;\delta\Bigl(\bm r-\frac{\bm r_1+\bm r_2}
  {2}\Bigr) .
\end{equation}
The Wigner function of the state $\hat\rho(t)$ and the Weyl symbol of the
observable $\hat A$ are
\begin{equation}\label{L15:eq:defs}
  \rho_W(\bm r,\bm p;t) = \operatorname{Tr}\bigl\{\hat\rho(t)\,\hat W(\bm r,
  \bm p)\bigr\} , \qquad
  A_W(\bm r,\bm p) = (2\pi\hbar)^3\operatorname{Tr}\bigl\{\hat A\,\hat W(\bm r,
  \bm p)\bigr\} ,
\end{equation}
and in the position representation
\begin{equation}\label{L15:eq:rhoW}   
  \rho_W(\bm r,\bm p;t) = \frac{1}{(2\pi\hbar)^3}\int_{\R^3}\dd^3y\;e^{-i\bm p
  \cdot\bm y/\hbar}\,\Bigl\langle\bm r+\frac12\bm y\Bigr|\hat\rho(t)\Bigl|\bm r
  -\frac12\bm y\Bigr\rangle .
\end{equation}
Its marginals are the true probability distributions of position and
momentum, $\int\rho_W\,\dd^3p=\langle\bm r|\hat\rho|\bm r\rangle$ and $\int
\rho_W\,\dd^3r=\langle\bm p|\hat\rho|\bm p\rangle$.

\section{From the Wigner function back to the density operator}
\label{L15:sec:inverse}
\origpage{16}
We have seen how to pass from $\hat\rho(t)$ to $\rho_W(\bm r,\bm p;t)$, that
is, how to pass from an operator to a function: $\hat\rho(t)\to\rho_W(\bm r,
\bm p;t)$. The next step is to invert this relation: $\rho_W(\bm r,\bm p;t)
\to\hat\rho(t)$. To this end, we take the inverse Fourier transform of
\eqref{L15:eq:rhoW}:
\begin{equation*}
  \int\dd^3p\;e^{i\bm p\cdot\bm z/\hbar}\rho_W(\bm r,\bm p;t)
  = \frac{1}{(2\pi\hbar)^3}\int\dd^3p\int\dd^3y\;e^{i\bm p\cdot(\bm z-\bm y)/
    \hbar}\,\Bigl\langle\bm r+\frac{\bm y}{2}\Bigr|\hat\rho(t)\Bigl|\bm r-
    \frac{\bm y}{2}\Bigr\rangle .
\end{equation*}
The integral in $\dd^3p$ yields $(2\pi\hbar)^3\delta(\bm z-\bm y)$, so that
\begin{equation*}
  \int\dd^3p\;e^{i\bm p\cdot\bm z/\hbar}\rho_W(\bm r,\bm p;t)
  = \int\dd^3y\;\delta(\bm z-\bm y)\,\Bigl\langle\bm r+\frac{\bm y}{2}\Bigr|
    \hat\rho(t)\Bigl|\bm r-\frac{\bm y}{2}\Bigr\rangle
  = \Bigl\langle\bm r+\frac{\bm z}{2}\Bigr|\hat\rho(t)\Bigl|\bm r-\frac{\bm z}
    {2}\Bigr\rangle .
\end{equation*}
Setting
\begin{equation*}
  \bm r_1 = \bm r+\frac{\bm z}{2} , \quad \bm r_2 = \bm r-\frac{\bm z}{2}
  \qquad\Longleftrightarrow\qquad
  \bm z = \bm r_1-\bm r_2 , \quad \bm r = \frac{\bm r_1+\bm r_2}{2} ,
\end{equation*}
\origpage{17}
we find
\begin{equation}\label{L15:eq:inverse-matrix}   
  \langle\bm r_1|\hat\rho(t)|\bm r_2\rangle = \int\dd^3p\;e^{i\bm p\cdot(\bm r_1
  -\bm r_2)/\hbar}\,\rho_W\Bigl(\frac{\bm r_1+\bm r_2}{2},\bm p;t\Bigr) .
\end{equation}
Now, we \emph{claim} that
\begin{equation}\label{L15:eq:inverse}   
  \hat\rho(t) = (2\pi\hbar)^3\int\dd^3r\int\dd^3p\;\rho_W(\bm r,\bm p;t)\,
  \hat W(\bm r,\bm p) .
\end{equation}
To prove \eqref{L15:eq:inverse} we simply calculate $\langle\bm r_1|\hat\rho(t)
|\bm r_2\rangle$ and show that it coincides with
\eqref{L15:eq:inverse-matrix}. Using \eqref{L15:eq:W-matrix},
\begin{align*}
  \langle\bm r_1|\hat\rho(t)|\bm r_2\rangle
  &= (2\pi\hbar)^3\int\dd^3r\int\dd^3p\;\rho_W(\bm r,\bm p;t)\,\langle\bm r_1|
   \hat W(\bm r,\bm p)|\bm r_2\rangle\\
  &= \int\dd^3r\int\dd^3p\;\rho_W(\bm r,\bm p;t)\,e^{-i\bm p\cdot(\bm r_2-\bm
   r_1)/\hbar}\,\delta\Bigl(\bm r-\frac{\bm r_1+\bm r_2}{2}\Bigr)\\
  &= \int\dd^3p\;e^{-i\bm p\cdot(\bm r_2-\bm r_1)/\hbar}\,\rho_W\Bigl(\frac{\bm
   r_1+\bm r_2}{2},\bm p;t\Bigr) , \qquad\qed
\end{align*}
where we integrated over $\bm r$ in the last step.
The density operator is thus a continuous superposition of Weyl operators,
with real coefficients $(2\pi\hbar)^3\rho_W(\bm r,\bm p;t)$: the Wigner
function \emph{is} the state, written in another basis.

\section{Weyl symbols of observables}\label{L15:sec:symbols}
\origpage{18}
In all the calculations we made up to now, we did not use any property of
the density operator $\hat\rho(t)$. Therefore, if we replace $\hat\rho(t)$
with the generic operator
\begin{equation*}
  \hat\rho(t)\to(2\pi\hbar)^3\hat A
\end{equation*}
in those formulas, so that $\rho_W\to A_W$ by \eqref{L15:eq:defs}, we obtain
\begin{equation}\label{L15:eq:AW}   
  A_W(\bm r,\bm p) = \int\dd^3y\;e^{-i\bm p\cdot\bm y/\hbar}\,\Bigl\langle\bm r
  +\frac{\bm y}{2}\Bigr|\hat A\Bigl|\bm r-\frac{\bm y}{2}\Bigr\rangle
\end{equation}
and
\begin{equation}\label{L15:eq:A-inverse}   
  \hat A = \int\dd^3r\int\dd^3p\;A_W(\bm r,\bm p)\,\hat W(\bm r,\bm p) .
\end{equation}
The map $\hat A\to A_W$ is the \emph{Weyl correspondence} between operators
and phase-space functions \citep{Weyl1927,HilleryEtAl1984}; read from right to
left, \eqref{L15:eq:A-inverse} is Weyl's rule for associating an operator
with a classical function. For example, the Weyl symbols of $f(\hat{\bm Q})$
and $g(\hat{\bm P})$ are just $f(\bm r)$ and $g(\bm p)$
(Lecture~14 and \cref{L15:ex:symbols}), while for products of noncommuting
operators the symbol contains corrections of order $\hbar$.

So, now the last step is to show that
\begin{equation}\label{L15:eq:mean}
  \langle\hat A\rangle = \operatorname{Tr}\{\hat\rho(t)\hat A\}
  = \int\dd^3r\int\dd^3p\;\rho_W(\bm r,\bm p;t)\,A_W(\bm r,\bm p) .
\end{equation}

\section{Expectation values as phase-space averages}
\label{L15:sec:mean}
\origpage{19}
\paragraph{Proof.}
We write
\begin{equation*}
  \langle\hat A\rangle = \operatorname{Tr}\{\hat\rho(t)\hat A\}
  = \int\dd^3r_1\int\dd^3r_2\;\langle\bm r_1|\hat\rho(t)|\bm r_2\rangle\langle
    \bm r_2|\hat A|\bm r_1\rangle ,
\end{equation*}
and use \eqref{L15:eq:inverse-matrix} for both $\hat\rho(t)$ and $\hat A$. For
$\hat A$, the replacement $\hat\rho\to(2\pi\hbar)^3\hat A$ gives
\begin{equation*}
  \langle\bm r_2|\hat A|\bm r_1\rangle = \frac{1}{(2\pi\hbar)^3}\int\dd^3p'\;
  e^{-i\bm p'\cdot(\bm r_1-\bm r_2)/\hbar}\,A_W\Bigl(\frac{\bm r_1+\bm r_2}{2},
  \bm p'\Bigr) ,
\end{equation*}
so that
\begin{align*}
  \langle\hat A\rangle &= \frac{1}{(2\pi\hbar)^3}\int\dd^3r_1\int\dd^3r_2\int
   \dd^3p\;e^{i\bm p\cdot(\bm r_1-\bm r_2)/\hbar}\int\dd^3p'\;e^{-i\bm p'\cdot(
   \bm r_1-\bm r_2)/\hbar}\\
  &\qquad\times\rho_W\Bigl(\frac{\bm r_1+\bm r_2}{2},\bm p;t\Bigr)\,A_W\Bigl(
   \frac{\bm r_1+\bm r_2}{2},\bm p'\Bigr) .
\end{align*}
Now we define the new variables
\begin{equation*}
  \bm r = \frac{\bm r_1+\bm r_2}{2} , \quad \bm r' = \bm r_1-\bm r_2
  \qquad\Longrightarrow\qquad
  \bm r_1 = \bm r+\frac{\bm r'}{2} , \quad \bm r_2 = \bm r-\frac{\bm r'}{2} .
\end{equation*}
The Jacobian of the transformation is
\begin{equation*}
  \begin{pmatrix}\bm r_1\\ \bm r_2\end{pmatrix} =
  \begin{pmatrix} I_3 & \frac12I_3\\ I_3 & -\frac12I_3\end{pmatrix}
  \begin{pmatrix}\bm r\\ \bm r'\end{pmatrix} ,
\end{equation*}
the same as in Lecture~14 apart from the sign of the second column, so that
$|\det J|=1$.
\origpage{20}
So,
\begin{equation*}
  \langle\hat A\rangle = \frac{1}{(2\pi\hbar)^3}\int\dd^3r\int\dd^3r'\int\dd^3p
  \int\dd^3p'\;e^{i\bm p\cdot\bm r'/\hbar}\,e^{-i\bm p'\cdot\bm r'/\hbar}\,
  \rho_W(\bm r,\bm p;t)\,A_W(\bm r,\bm p') .
\end{equation*}
The integration in $\dd^3r'$ yields $(2\pi)^3\delta\bigl((\bm p-\bm p')/\hbar
\bigr)=(2\pi\hbar)^3\delta(\bm p-\bm p')$, which cancels the prefactor:
\begin{equation*}
  \langle\hat A\rangle = \int\dd^3r\int\dd^3p\int\dd^3p'\;\delta(\bm p-\bm p')\,
  \rho_W(\bm r,\bm p;t)\,A_W(\bm r,\bm p') .
\end{equation*}
Integrating in $\dd^3p'$,
\begin{equation*}
  \langle\hat A\rangle = \int\dd^3r\int\dd^3p\;\rho_W(\bm r,\bm p;t)\,A_W(\bm r,
  \bm p) . \qquad\qed
\end{equation*}

The quantum expectation value has become a classical-looking phase-space
average: the Wigner function plays the role of the probability density, the
Weyl symbol that of the classical observable. The price is that $\rho_W$ is
not a true probability density, as we shall see.

\section{Orthogonality of the Weyl operators}\label{L15:sec:orthogonality}
\renewcommand{\origprefix}{WA}   
\origpage{1}
The following calculation was given as an addendum. Let us calculate
\begin{align*}
  \operatorname{Tr}\bigl\{\hat W(\bm r,\bm p)\,\hat W(\bm r',\bm p')\bigr\}
  &= \int\dd^3r_1\int\dd^3r_2\;\langle\bm r_1|\hat W(\bm r,\bm p)|\bm r_2\rangle
   \langle\bm r_2|\hat W(\bm r',\bm p')|\bm r_1\rangle\\
  &= \int\dd^3r_1\int\dd^3r_2\;\frac{e^{-i\bm p\cdot(\bm r_2-\bm r_1)/\hbar}}
   {(2\pi\hbar)^3}\,\delta\Bigl(\bm r-\frac{\bm r_1+\bm r_2}{2}\Bigr)
\end{align*}
\origpage{2}
\begin{align*}
  &\qquad\times\frac{e^{-i\bm p'\cdot(\bm r_1-\bm r_2)/\hbar}}{(2\pi\hbar)^3}
   \,\delta\Bigl(\bm r'-\frac{\bm r_1+\bm r_2}{2}\Bigr)\\
  &= \frac{1}{(2\pi\hbar)^6}\int\dd^3r_1\int\dd^3r_2\;e^{i(\bm p-\bm p')\cdot
   (\bm r_1-\bm r_2)/\hbar}\,\delta\Bigl(\bm r-\frac{\bm r_1+\bm r_2}{2}\Bigr)
   \,\delta\Bigl(\bm r'-\frac{\bm r_1+\bm r_2}{2}\Bigr) .
\end{align*}
Since $\delta\bigl(\bm r-\frac{\bm r_1+\bm r_2}{2}\bigr)=2^3\,\delta(2\bm r-\bm
r_1-\bm r_2)$, the integral over $\bm r_1$ sets $\bm r_1=2\bm r-\bm r_2$, and
the second $\delta$ function becomes $\delta(\bm r'-\bm r)$:
\begin{align*}
  \operatorname{Tr}\bigl\{\hat W(\bm r,\bm p)\,\hat W(\bm r',\bm p')\bigr\}
  &= \frac{2^3}{(2\pi\hbar)^6}\,\delta(\bm r'-\bm r)\int\dd^3r_2\;e^{i(\bm p-
   \bm p')\cdot(2\bm r-2\bm r_2)/\hbar}\\
  &= \frac{2^3(2\pi)^3}{(2\pi\hbar)^6}\,\delta(\bm r'-\bm r)\,e^{2i(\bm p-\bm
   p')\cdot\bm r/\hbar}\!\underbrace{\int\frac{\dd^3r_2}{(2\pi)^3}\,e^{-2i\bm r_2
   \cdot(\bm p-\bm p')/\hbar}}_{=\,(\hbar/2)^3\delta(\bm p-\bm p')} ,
\end{align*}
because $\delta\bigl(2(\bm p-\bm p')/\hbar\bigr)=(\hbar/2)^3\delta(\bm p-\bm
p')$.
\origpage{3}
Therefore, since the phase factor equals one when $\bm p=\bm p'$,
\begin{equation}\label{L15:eq:ortho}
  \operatorname{Tr}\bigl\{\hat W(\bm r,\bm p)\,\hat W(\bm r',\bm p')\bigr\}
  = \frac{1}{(2\pi\hbar)^3}\,\delta(\bm r-\bm r')\,\delta(\bm p-\bm p') .
\end{equation}

This is the continuous version of the duality relation of Lecture~14,
$\operatorname{Tr}\{\hat X_k\hat Y_l\}=\delta_{kl}$, with $k\to(\bm r,\bm p)$,
$l\to(\bm r',\bm p')$ and
\begin{equation}\label{L15:eq:XY}
  \hat X_{(\bm r,\bm p)} = \hat W(\bm r,\bm p) , \qquad
  \hat Y_{(\bm r',\bm p')} = (2\pi\hbar)^3\,\hat W(\bm r',\bm p') .
\end{equation}
Hence the Wigner representation is indeed a Liouville representation, and
\eqref{L15:eq:ortho} fixes the factor $(2\pi\hbar)^3$ in the definition
\eqref{L15:eq:defs} of the Weyl symbol: the coefficient of $\hat A$ along
$\hat X$ is $\operatorname{Tr}\{\hat A\hat Y\}$. With \eqref{L15:eq:ortho},
\eqref{L15:eq:mean} follows in one line from \eqref{L15:eq:inverse} and
\eqref{L15:eq:A-inverse}. An important consequence is the overlap formula
\begin{equation}\label{L15:eq:overlap}
  \operatorname{Tr}\{\hat\rho_1\hat\rho_2\} = (2\pi\hbar)^3\int\dd^3r\int\dd^3p
  \;\rho_{W,1}(\bm r,\bm p)\,\rho_{W,2}(\bm r,\bm p) ,
\end{equation}
which shows that Wigner functions cannot all be nonnegative: if
$\hat\rho_1$ and $\hat\rho_2$ are orthogonal pure states, the left-hand side
vanishes, and the product $\rho_{W,1}\rho_{W,2}$ must be negative somewhere
(\cref{L15:ex:overlap}).

\section{Application: the Schr\"odinger cat}\label{L15:sec:cat}
\renewcommand{\origprefix}{W}
\origpage{21}
Consider the superposition of two coherent states (Lectures~3 and~9)
\begin{equation}\label{L15:eq:cat}
  |\psi\rangle = \frac{1}{Z^{1/2}}\bigl(|\alpha\rangle+|\bar\alpha\rangle\bigr) ,
\end{equation}
where $\alpha=|\alpha|e^{i\varphi}$, $\bar\alpha=|\alpha|e^{-i\varphi}$, and $Z>0$
is fixed by $\langle\psi|\psi\rangle=1$.
For $|\alpha|$ large the two coherent states are macroscopically distinct
(two ``classical'' oscillations with opposite phases), and $|\psi\rangle$ is a
\emph{Schr\"odinger cat state} of the field mode. We have
\begin{align*}
  \langle\psi|\psi\rangle &= \frac1Z\bigl(\langle\alpha|+\langle\bar\alpha|
  \bigr)\bigl(|\alpha\rangle+|\bar\alpha\rangle\bigr)\\
  &= \frac1Z\bigl(\langle\alpha|\alpha\rangle+\langle\alpha|\bar\alpha\rangle+
    \langle\bar\alpha|\alpha\rangle+\langle\bar\alpha|\bar\alpha\rangle\bigr)
  = \frac2Z\bigl(1+\operatorname{Re}\langle\alpha|\bar\alpha\rangle\bigr) ,
\end{align*}
where, with $\langle\beta|\alpha\rangle=\exp(-\frac12|\beta|^2-\frac12|\alpha|^2
+\beta^*\alpha)$,
\begin{equation*}
  \langle\alpha|\bar\alpha\rangle = \exp\Bigl(-\frac{|\alpha|^2}{2}-\frac{|
  \bar\alpha|^2}{2}+\bar\alpha^2\Bigr) ,
\end{equation*}
and the exponent is
\begin{equation*}
  -|\alpha|^2+\bigl(|\alpha|e^{-i\varphi}\bigr)^2 = -|\alpha|^2\bigl(1-e^{-2i
  \varphi}\bigr) = -|\alpha|^2\bigl\{[1-\cos(2\varphi)]+i\sin(2\varphi)\bigr\} .
\end{equation*}
\origpage{22}
So
\begin{align*}
  \langle\psi|\psi\rangle &= \frac2Z\Bigl\{1+\operatorname{Re}\Bigl[e^{-|\alpha|^2
  [1-\cos(2\varphi)]}\,e^{-i|\alpha|^2\sin(2\varphi)}\Bigr]\Bigr\}\\
  &= \frac2Z\Bigl\{1+e^{-|\alpha|^2[1-\cos(2\varphi)]}\cos\bigl[|\alpha|^2\sin
    (2\varphi)\bigr]\Bigr\} = 1 ,
\end{align*}
and, since $1-\cos(2\varphi)=2\sin^2\varphi$,
\begin{subequations}\label{L15:eq:Z-all}   
\begin{align}
  Z &= 2\Bigl\{1+\cos\bigl[|\alpha|^2\sin(2\varphi)\bigr]\,e^{-2|\alpha|^2\sin^2
  \varphi}\Bigr\} , \label{L15:eq:Z}\\
  \frac{1}{Z^{1/2}} &= \frac{1}{\sqrt2}\,\frac{1}{\bigl\{1+\cos[|\alpha|^2\sin
  (2\varphi)]\,e^{-2|\alpha|^2\sin^2\varphi}\bigr\}^{1/2}} .
  \label{L15:eq:Zinv}
\end{align}
\end{subequations}
As a check, for $\varphi=0$ the two states coincide, $|\psi\rangle=2|\alpha
\rangle/Z^{1/2}$, and indeed $Z=4$. For well-separated states, $|\alpha|\sin
\varphi\gg1$, the overlap is negligible and $Z\simeq2$.

\paragraph{The Wigner function in one dimension.}
For a pure state, time independent, we have $\hat\rho=|\psi\rangle\langle\psi|$.
\origpage{23}
In the one-dimensional case, \eqref{L15:eq:rhoW} gives
\begin{equation*}
  \rho_W^{\psi}(q,P) = \frac{1}{2\pi\hbar}\int\dd y\;e^{-iPy/\hbar}\Bigl\langle q
  +\frac y2\Bigr|\psi\Bigr\rangle\Bigl\langle\psi\Bigr|q-\frac y2\Bigr\rangle .
\end{equation*}
As our state $|\psi\rangle$ is dimensionless, we also work with
dimensionless positions and momenta:
\begin{equation*}
  y \equiv q_0\,z , \qquad q \equiv q_0\,x , \qquad P = p_0\,p , \qquad
  p_0q_0 = \hbar \quad\Longrightarrow\quad [z]=[x]=[p]=1 .
\end{equation*}
With the dimensionless position eigenstates $|x\rangle=\sqrt{q_0}\,|q\rangle$ of
Lecture~11,
\begin{align*}
  \rho_W^{\psi}(q_0x,p_0p) &= \frac{1}{2\pi\hbar}\int q_0\,\dd z\;e^{-i\frac{
   q_0p_0}{\hbar}zp}\;\underbrace{\sqrt{q_0}\Bigl\langle q+\frac y2\Bigr|}_{=\,
   \langle x+\frac z2|}\psi\Bigr\rangle\frac{1}{\sqrt{q_0}}\;\frac{1}{\sqrt{
   q_0}}\Bigl\langle\psi\Bigr|\underbrace{q-\frac y2\Bigr\rangle\sqrt{q_0}}_{=\,
   |x-\frac z2\rangle}\\
  &= \frac{1}{2\pi\hbar}\int\dd z\;e^{-izp}\Bigl\langle x+\frac z2\Bigr|\psi
   \Bigr\rangle\Bigl\langle\psi\Bigr|x-\frac z2\Bigr\rangle ,
\end{align*}
so that the \emph{dimensionless Wigner function} is
\begin{equation}\label{L15:eq:W1D}   
  W_\psi(x,p) \equiv \hbar\,\rho_W^{\psi}(q_0x,p_0p)
  = \frac{1}{2\pi}\int\dd z\;e^{-izp}\Bigl\langle x+\frac z2\Bigr|\psi\Bigr
  \rangle\Bigl\langle\psi\Bigr|x-\frac z2\Bigr\rangle .
\end{equation}
\origpage{24}
This is correct because, when defining the Wigner function, we have
required that $[\rho_W\,\dd q\,\dd P]=[\text{probability}]=1$; since $[\dd q\,
\dd P]=[\hbar]$, we have $[\rho_W]=1/[\hbar]$, as in our case. Correspondingly,
$\int W_\psi(x,p)\,\dd x\,\dd p=1$.

So we need
\begin{equation}\label{L15:eq:psi-x}   
  \Bigl\langle x\pm\frac z2\Bigr|\psi\Bigr\rangle = \frac{1}{Z^{1/2}}\Bigl(\Bigl
  \langle x\pm\frac z2\Bigr|\alpha\Bigr\rangle+\Bigl\langle x\pm\frac z2\Bigr|
  \bar\alpha\Bigr\rangle\Bigr) .
\end{equation}
So, let $|u\rangle$ be the dimensionless position eigenstate (Lectures~9
and~11)
\begin{equation*}
  |u\rangle = \frac{e^{-u^2/2}}{\pi^{1/4}}\,e^{-\frac12(\ad)^2+\sqrt2\,u\,\ad}
  |0\rangle ,
\end{equation*}
and calculate, with $\ah|\alpha\rangle=\alpha|\alpha\rangle$,
\begin{equation*}
  \langle u|\alpha\rangle = \frac{e^{-u^2/2}}{\pi^{1/4}}\,\langle0|e^{-\frac12
  \ah^2+\sqrt2\,u\,\ah}|\alpha\rangle
  = \frac{e^{-u^2/2}}{\pi^{1/4}}\,e^{-\frac12\alpha^2+\sqrt2\,u\,\alpha}\,
    \underbrace{\langle0|\alpha\rangle}_{=\,e^{-|\alpha|^2/2}} .
\end{equation*}
\origpage{25}
So
\begin{equation}\label{L15:eq:u-alpha}   
  \langle u|\alpha\rangle = \frac{1}{\pi^{1/4}}\exp\Bigl\{-\frac{u^2}{2}-\frac{
  |\alpha|^2}{2}-\frac{\alpha^2}{2}+\sqrt2\,u\,\alpha\Bigr\} .
\end{equation}
Since
\begin{equation*}
  -\frac{(u-\sqrt2\alpha)^2}{2} = -\frac12\bigl\{u^2+2\alpha^2-2\sqrt2\,u\,
  \alpha\bigr\} = \Bigl(-\frac{u^2}{2}-\frac{\alpha^2}{2}+\sqrt2\,u\,\alpha\Bigr)
  -\frac{\alpha^2}{2} ,
\end{equation*}
we can rewrite
\begin{equation}\label{L15:eq:u-alpha2}   
  \langle u|\alpha\rangle = \frac{1}{\pi^{1/4}}\exp\Bigl\{-\frac12\Bigl[|
  \alpha|^2-\alpha^2+\bigl(u-\sqrt2\,\alpha\bigr)^2\Bigr]\Bigr\} .
\end{equation}
For real $\alpha$ this is the ground-state Gaussian displaced to $u=\sqrt2
\,\alpha$; the imaginary part of $\alpha$ produces a phase $e^{i\sqrt2 u
\operatorname{Im}\alpha}$, i.e.\ a mean momentum $\sqrt2\operatorname{Im}\alpha$.

Substituting \eqref{L15:eq:psi-x} into \eqref{L15:eq:W1D} we find
\begin{equation*}
  W_\psi(x,p) = \frac{1}{2\pi Z}\int\dd z\;e^{-izp}\Bigl(\Bigl\langle x+\frac z2
  \Bigr|\alpha\Bigr\rangle+\Bigl\langle x+\frac z2\Bigr|\bar\alpha\Bigr\rangle
  \Bigr)\Bigl(\Bigl\langle\alpha\Bigr|x-\frac z2\Bigr\rangle+\Bigl\langle\bar
  \alpha\Bigr|x-\frac z2\Bigr\rangle\Bigr) ,
\end{equation*}
\origpage{26}
that is
\begin{multline*}
  W_\psi(x,p) = \frac{1}{2\pi Z}\int\dd z\;e^{-izp}\Bigl\{\Bigl\langle x+\frac z2
  \Bigr|\alpha\Bigr\rangle\Bigl\langle\alpha\Bigr|x-\frac z2\Bigr\rangle+\Bigl
  \langle x+\frac z2\Bigr|\bar\alpha\Bigr\rangle\Bigl\langle\bar\alpha\Bigr|x-
  \frac z2\Bigr\rangle\\
  +\Bigl\langle x+\frac z2\Bigr|\alpha\Bigr\rangle\Bigl\langle\bar\alpha\Bigr|x
  -\frac z2\Bigr\rangle+\Bigl\langle x+\frac z2\Bigr|\bar\alpha\Bigr\rangle\Bigl
  \langle\alpha\Bigr|x-\frac z2\Bigr\rangle\Bigr\} ,
\end{multline*}
which we write as
\begin{equation}\label{L15:eq:W-split}
  W_\psi(x,p) = \frac1Z\Bigl[W_\alpha(x,p)+W_{\bar\alpha}(x,p)+W_{\text{int}}
  (x,p)\Bigr] .
\end{equation}
Here $W_\alpha$ and $W_{\bar\alpha}$ are the (normalized) Wigner functions of
the coherent states $|\alpha\rangle$ and $|\bar\alpha\rangle$, and $W_{\text{int}}$
is the ``interference'' term, which contains the two cross terms. From here
the calculations are straightforward Gaussian integrals but not very
enlightening, so we report only the final results (a compact derivation is
given in \cref{L15:ex:cross}):
\origpage{27}
\begin{align}
  W_{|\alpha|e^{\pm i\varphi}}(x,p) &= \frac1\pi\exp\bigl\{-x^2-p^2-2|\alpha|^2+
   2\sqrt2\,|\alpha|\,(x\cos\varphi\pm p\sin\varphi)\bigr\} ,
   \label{L15:eq:W-coh}\\
  W_{\text{int}}(x,p) &= \frac2\pi\exp\bigl\{-x^2-p^2+2|\alpha|\cos\varphi\,
   \bigl(\sqrt2\,x-|\alpha|\cos\varphi\bigr)\bigr\} \notag\\
  &\qquad\times\cos\bigl[2|\alpha|\sin\varphi\,\bigl(\sqrt2\,x-|\alpha|\cos
   \varphi\bigr)\bigr] . \label{L15:eq:W-int}
\end{align}
Completing the squares, the two results take the more transparent form
\begin{align*}
  W_{|\alpha|e^{\pm i\varphi}}(x,p) &= \frac1\pi\exp\bigl[-(x-\sqrt2|\alpha|
   \cos\varphi)^2-(p\mp\sqrt2|\alpha|\sin\varphi)^2\bigr] ,\\
  W_{\text{int}}(x,p) &= \frac2\pi\exp\bigl[-(x-\sqrt2|\alpha|\cos\varphi)^2-
   p^2\bigr]\cos\bigl(2\sqrt2|\alpha|\sin\varphi\,x-|\alpha|^2\sin2\varphi
   \bigr) .
\end{align*}

\begin{figure}[p]
\centering
\includegraphics[page=1]{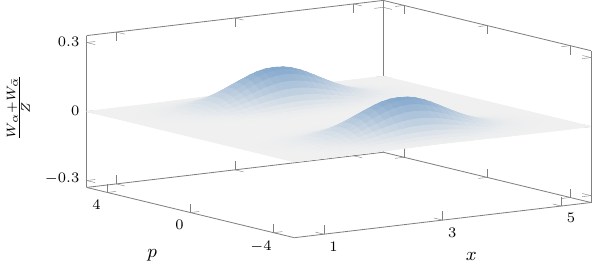}

\includegraphics[page=2]{figures/L15-fig-cat}

\includegraphics[page=3]{figures/L15-fig-cat}
\caption{Wigner function of the Schr\"odinger cat state \eqref{L15:eq:cat}
for $|\alpha|=3$ and $\varphi=\pi/4$ (so that $Z\simeq2$). Top: the two
coherent-state ``bells'' at $(x,p)=(3,\pm3)$. Middle: the interference term
\eqref{L15:eq:W-int}, which oscillates as $\cos(6x-9)$ around $(3,0)$.
Bottom: the total Wigner function $W_\psi$. Red regions are negative. (The
plots of the notes use the same three panels; here they are drawn with the
normalization factor $1/Z$.)}
\label{L15:fig:cat}
\end{figure}

This last term gives rise to the ``interference'' fringes shown in
\cref{L15:fig:cat}. They are a signature of the ``quantumness'' of the state.
The two Gaussian ``bells'' are located at
\begin{equation*}
  x = \sqrt2\,|\alpha|\cos\varphi , \qquad p = \pm\sqrt2\,|\alpha|\sin\varphi .
\end{equation*}
The interference term is centred halfway between the two bells, at $p=0$, and
oscillates along $x$, that is, in the direction perpendicular to the
separation of the bells, with wave number $2\sqrt2|\alpha|\sin\varphi$: the
``frequency'' of the oscillations grows with $|\alpha|$, i.e.\ with the
distance between the two components. Its amplitude, $2/(\pi Z)\simeq1/\pi$,
does not decrease with the separation, and it takes large negative values,
which have no classical counterpart. The value $1/\pi$ is the largest
possible, since $|W_\psi(x,p)|\leq1/\pi$ for every state
(\cref{L15:ex:parity}). Interactions with an environment rapidly wash out
these fringes, leaving a mixture of the two bells: this is decoherence
\citep{Schleich2001}.

\section{Exercises}\label{L15:sec:exercises}
\ifsolutions
Solutions are given in \cref{L15:sec:solutions}.
\fi

\begin{exercise}[Weyl symbols]\label{L15:ex:symbols}
In one dimension, with $[\hat Q,\hat P]=i\hbar$, show from \eqref{L15:eq:AW}
that the Weyl symbols of $f(\hat Q)$ and $g(\hat P)$ are $f(q)$ and $g(P)$,
and that the Weyl symbol of $\hat Q\hat P$ is $qP+\frac{i\hbar}{2}$. Compare
with the discussion of $\hat X\hat Y$ in Lecture~13.
\end{exercise}

\begin{exercise}[Overlaps and negativity]\label{L15:ex:overlap}
\begin{enumerate}[label=(\alph*)]
\item Prove \eqref{L15:eq:overlap} from \eqref{L15:eq:inverse} and
  \eqref{L15:eq:ortho}.
\item Deduce that $(2\pi\hbar)^3\int\rho_W^2\,\dd^3r\,\dd^3p=\operatorname{Tr}
  \hat\rho^2\leq1$, with equality for pure states.
\item In one dimension, the Wigner function of the ground state of the
  harmonic oscillator is positive (Lecture~14). Use \eqref{L15:eq:overlap}
  to show that the Wigner function of the first excited state $|1\rangle$
  must be negative somewhere.
\end{enumerate}
\end{exercise}

\begin{exercise}[The Wigner function as a displaced parity]
\label{L15:ex:parity}
Let $\hat\Pi$ be the parity operator, $\langle u|\hat\Pi|\psi\rangle=\langle-u|
\psi\rangle$.
\begin{enumerate}[label=(\alph*)]
\item From \eqref{L15:eq:W1D} show that $W_\psi(0,0)=\pi^{-1}\langle\psi|\hat
  \Pi|\psi\rangle$, and deduce $|W_\psi(0,0)|\leq1/\pi$.
\item Using the displacement operator $\hat D(\beta)$ with $\beta=(x+ip)/
  \sqrt2$, which shifts the Wigner function rigidly, deduce that
  $W_\psi(x,p)=\pi^{-1}\langle\psi|\hat D(\beta)\hat\Pi\hat D^\dagger(\beta)|
  \psi\rangle$ \citep{Royer1977}, so that $|W_\psi(x,p)|\leq1/\pi$ everywhere.
\end{enumerate}
\end{exercise}

\begin{exercise}[Cross Wigner functions of coherent states]
\label{L15:ex:cross}
For two coherent states define $W_{\alpha\beta}(x,p)=\frac{1}{2\pi}\int\dd z\,
e^{-izp}\langle x+\frac z2|\alpha\rangle\langle\beta|x-\frac z2\rangle$.
\begin{enumerate}[label=(\alph*)]
\item Using \eqref{L15:eq:u-alpha}, show that
  \begin{equation*}
    W_{\alpha\beta}(x,p) = \frac1\pi\,\langle\beta|\alpha\rangle\,
    \exp\bigl[-2(\gamma-\alpha)(\gamma^*-\beta^*)\bigr] , \qquad
    \gamma = \frac{x+ip}{\sqrt2} .
  \end{equation*}
\item Deduce \eqref{L15:eq:W-coh} (case $\beta=\alpha$) and
  \eqref{L15:eq:W-int}, noting that $W_{\text{int}}=W_{\alpha\bar\alpha}+
  W_{\bar\alpha\alpha}=2\operatorname{Re}W_{\alpha\bar\alpha}$.
\end{enumerate}
\end{exercise}

\begin{exercise}[Normalization of the cat]\label{L15:ex:Z}
Check \eqref{L15:eq:Z} by integrating \eqref{L15:eq:W-split} over the whole
phase space, and discuss the limits $\varphi\to0$ and $|\alpha|\sin\varphi
\to\infty$.
\end{exercise}

\ifsolutions
\section{Solutions to the exercises}\label{L15:sec:solutions}

\paragraph{Exercise~\ref*{L15:ex:symbols}.}
For $\hat A=f(\hat Q)$, $\langle q+\frac y2|f(\hat Q)|q-\frac y2\rangle=f(q-
\frac y2)\,\delta(y)$, so $A_W=f(q)$. For $g(\hat P)$, insert momentum
eigenstates:
\begin{equation*}
  \Bigl\langle q+\frac y2\Bigr|g(\hat P)\Bigl|q-\frac y2\Bigr\rangle=\frac{1}
  {2\pi\hbar}\int\dd P'\,g(P')\,e^{iP'y/\hbar} ,
\end{equation*}
and the $y$ integral gives $2\pi\hbar\,\delta(P-P')$, i.e.\ $A_W=g(P)$. For $\hat Q\hat P$, $\langle q_1|\hat Q\hat P|q_2\rangle=
q_1\langle q_1|\hat P|q_2\rangle$, so the symbol is that of $\hat P$ multiplied
by $q_1=q+\frac y2$ inside the integral:
\begin{equation*}
  (\hat Q\hat P)_W = qP+\frac12\int\dd y\;y\,e^{-iPy/\hbar}\Bigl\langle q+
  \frac y2\Bigr|\hat P\Bigl|q-\frac y2\Bigr\rangle = qP+\frac12\,i\hbar\,
  \frac{\partial}{\partial P}\,P = qP+\frac{i\hbar}{2} ,
\end{equation*}
because $y\,e^{-iPy/\hbar}=i\hbar\,\partial_Pe^{-iPy/\hbar}$. Equivalently,
$\hat Q\hat P=\frac12(\hat Q\hat P+\hat P\hat Q)+\frac12[\hat Q,\hat P]$ and the
symmetrized product has symbol $qP$. The complex symbol reflects the fact,
discussed in Lecture~13, that $\hat Q\hat P$ is not Hermitian; its
expectation value in the vacuum, $i\hbar/2$, is exactly the constant term.

\paragraph{Exercise~\ref*{L15:ex:overlap}.}
(a)~By \eqref{L15:eq:inverse},
\begin{equation*}
  \operatorname{Tr}\{\hat\rho_1\hat\rho_2\}=(2\pi\hbar)^6\int\!\!\int\rho_{W,1}
  (\bm r,\bm p)\,\rho_{W,2}(\bm r',\bm p')\operatorname{Tr}\{\hat W(\bm r,\bm p)
  \hat W(\bm r',\bm p')\} ,
\end{equation*}
and
\eqref{L15:eq:ortho} reduces the double integral to a single one with the
factor $(2\pi\hbar)^3$.
(b)~Take $\hat\rho_1=\hat\rho_2=\hat\rho$; $\operatorname{Tr}\hat\rho^2\leq1$,
with equality if and only if $\hat\rho$ is pure.
(c)~$\langle0|1\rangle=0$, so $\int\rho_{W,0}\,\rho_{W,1}=0$. Since $\rho_{W,0}
>0$ everywhere, $\rho_{W,1}$ must take negative values. (Indeed, in
dimensionless units, $W_1(x,p)=\pi^{-1}(2x^2+2p^2-1)e^{-x^2-p^2}$, which is
$-1/\pi$ at the origin.)

\paragraph{Exercise~\ref*{L15:ex:parity}.}
(a)~At $x=p=0$, \eqref{L15:eq:W1D} gives $W_\psi(0,0)=\frac{1}{2\pi}\int\dd z\,
\psi(z/2)\,\psi^*(-z/2)=\frac1\pi\int\dd u\,\psi^*(-u)\,\psi(u)$, with $u=z/2$.
Since $\langle\psi|\hat\Pi|\psi\rangle=\int\dd u\,\psi^*(u)\psi(-u)$, which is
real because $\hat\Pi$ is Hermitian, $W_\psi(0,0)=\pi^{-1}\langle\psi|\hat\Pi|
\psi\rangle$. As $\hat\Pi$ has eigenvalues $\pm1$, $|\langle\psi|\hat\Pi|\psi
\rangle|\leq1$.
(b)~$\hat D^\dagger(\beta)|\psi\rangle$ has the Wigner function $W_\psi$ shifted
by $(-x,-p)$, so its value at the origin is $W_\psi(x,p)$. Applying (a) to
this state gives the result, and the bound follows as before. For the cat,
the interference term reaches values close to $\pm1/\pi$ at the centre of the
fringes, where the state is nearly an eigenstate of the displaced parity.

\paragraph{Exercise~\ref*{L15:ex:cross}.}
(a)~With \eqref{L15:eq:u-alpha}, the integrand is a Gaussian in $z$:
\begin{equation*}
  \Bigl\langle x+\frac z2\Bigr|\alpha\Bigr\rangle\Bigl\langle\beta\Bigr|x-
  \frac z2\Bigr\rangle = \frac{1}{\sqrt\pi}\,e^{-x^2-\frac{z^2}{4}-\frac{|
  \alpha|^2+|\beta|^2}{2}-\frac{\alpha^2+\beta^{*2}}{2}+\sqrt2\,x(\alpha+
  \beta^*)+\frac{z}{\sqrt2}(\alpha-\beta^*)} .
\end{equation*}
The integral $\int\dd z\,e^{-z^2/4+bz}=2\sqrt\pi\,e^{b^2}$ with $b=-ip+(\alpha
-\beta^*)/\sqrt2$, followed by some algebra, gives the stated formula; at
$\beta=\alpha$ the prefactor is $\langle\alpha|\alpha\rangle=1$.
(b)~For $\beta=\alpha$, $2|\gamma-\alpha|^2=(x-\sqrt2\operatorname{Re}\alpha)^2+
(p-\sqrt2\operatorname{Im}\alpha)^2$, which is \eqref{L15:eq:W-coh}. For
$\beta=\bar\alpha$, $\beta^*=\alpha$ and $\langle\bar\alpha|\alpha\rangle=e^{-|
\alpha|^2+\alpha^2}$, so that
\begin{equation*}
  \pi W_{\alpha\bar\alpha}=\exp\bigl[-x^2-p^2-|\alpha|^2-\alpha^2+2\sqrt2\,
  \alpha x\bigr] .
\end{equation*}
With $\alpha=|\alpha|e^{i\varphi}$ the
real part of the exponent is $-x^2-p^2+2|\alpha|\cos\varphi(\sqrt2x-|\alpha|
\cos\varphi)$ and the imaginary part is $2|\alpha|\sin\varphi(\sqrt2x-|\alpha|
\cos\varphi)$; taking $2\operatorname{Re}$ gives \eqref{L15:eq:W-int}.

\paragraph{Exercise~\ref*{L15:ex:Z}.}
The coherent-state terms integrate to~1 each. For the interference term,
$\int\dd p\,e^{-p^2}=\sqrt\pi$ and
\begin{equation*}
  \int\dd x\,e^{-(x-a)^2}\cos(kx-c)=\sqrt\pi\,e^{-k^2/4}\cos(ka-c) ,
\end{equation*}
with $a=\sqrt2|\alpha|\cos\varphi$, $k=2\sqrt2|\alpha|
\sin\varphi$ and $c=|\alpha|^2\sin2\varphi$. Since
\begin{equation*}
  ka-c=4|\alpha|^2\sin\varphi\cos\varphi-|\alpha|^2\sin2\varphi=|\alpha|^2\sin
  2\varphi , \qquad \frac{k^2}{4}=2|\alpha|^2\sin^2\varphi ,
\end{equation*}
we get $\int W_{\text{int}}\,\dd x\,\dd p=2e^{-2|\alpha|^2\sin^2\varphi}\cos(|
\alpha|^2\sin2\varphi)$. Hence $\int W_\psi=1$ if and only if
\begin{equation*}
  Z=2+2e^{-2|\alpha|^2\sin^2\varphi}\cos(|\alpha|^2\sin2\varphi) ,
\end{equation*}
which is
\eqref{L15:eq:Z}. For $\varphi\to0$, $Z\to4$; for $|\alpha|\sin\varphi\to
\infty$, $Z\to2$: the interference term then has zero integral, although its
amplitude stays finite.
\fi

%
%
%
%
\lecture{16}{Coherent States~I}
\renewcommand{\origprefix}{CO}    

\begin{lecturesummary}
Coherent states are the eigenstates of the annihilation operator. We
construct them in the number basis, find that their photon-number
distribution is Poissonian, and write them as displaced vacuum states,
$|\alpha\rangle=\hat D(\alpha)|0\rangle$. We prove the basic properties of
the displacement operator and the resolution of the identity $\pi^{-1}\int
\dd^2\alpha\,|\alpha\rangle\langle\alpha|=\Id$, which makes the coherent
states an overcomplete set. We then ask what they mean physically:
$|\alpha\rangle$ is the ground state of a displaced (or driven) harmonic
oscillator, while the creation operator has no eigenstates at all. Finally
we show that $|\alpha\rangle$ depends continuously on $\alpha$, and that every
state $|\psi\rangle$ is represented by an entire function of $\alpha^*$.
\end{lecturesummary}

\lecturetoc

\section{Eigenstates of the annihilation operator}\label{L16:sec:definition}
\origpage{1}
Coherent states are perhaps the single most important topic in quantum
optics. They are defined as the eigenvectors (eigenstates) of the
annihilation operator $\ah$:
\begin{equation}\label{L16:eq:def}   
  \ah|\alpha\rangle = \alpha|\alpha\rangle ,
\end{equation}
where $\alpha\in\C$ can be \emph{any} complex number.
Since $\ah$ is not Hermitian, nothing forces its eigenvalues to be real, nor
its eigenvectors to be orthogonal; we shall see that both freedoms are
used. From \eqref{L16:eq:def} it follows that
\begin{equation*}
  \langle\alpha|\ad = \alpha^*\langle\alpha| .
\end{equation*}
In the Fock (number) states basis $|n\rangle$, defined by
\begin{equation*}
  \ad\ah|n\rangle = n|n\rangle , \qquad n=0,1,2,\dots,
\end{equation*}
we can write
\begin{equation}\label{L16:eq:expansion}   
  |\alpha\rangle = \sum_{n=0}^{\infty}\alpha_n|n\rangle ,
\end{equation}
where the coefficients $\alpha_n$ are to be determined. We put
\eqref{L16:eq:expansion} in \eqref{L16:eq:def}:
\begin{equation*}   
  \ah\sum_{n=0}^{\infty}\alpha_n|n\rangle = \alpha\sum_{n=0}^{\infty}\alpha_n
  |n\rangle .
\end{equation*}
But $\ah|n\rangle=\sqrt n\,|n-1\rangle$, so that
\origpage{2}
\begin{equation*}
  \sum_{n=0}^{\infty}\alpha_n\sqrt n\,|n-1\rangle
  = \sum_{n=1}^{\infty}\alpha_n\sqrt n\,|n-1\rangle
  = \sum_{m=0}^{\infty}\alpha_{m+1}\sqrt{m+1}\,|m\rangle
  = \alpha\sum_{n=0}^{\infty}\alpha_n|n\rangle ,
\end{equation*}
where we put $n-1=m$. Multiplying both sides by $\langle k|$ and using
$\langle k|n\rangle=\delta_{kn}$, we get
\begin{equation}\label{L16:eq:recursion}   
  \alpha_{k+1}\sqrt{k+1} = \alpha\,\alpha_k .
\end{equation}
This is a recursion formula that we can rewrite as $\alpha_k=(\alpha/\sqrt
k)\,\alpha_{k-1}$ and iterate:
\begin{align*}
  \alpha_k &= \frac{\alpha}{\sqrt k}\,\alpha_{k-1}
   = \frac{\alpha}{\sqrt k}\,\frac{\alpha}{\sqrt{k-1}}\,\alpha_{k-2}
   = \frac{\alpha}{\sqrt k}\,\frac{\alpha}{\sqrt{k-1}}\,\frac{\alpha}{\sqrt{
     k-2}}\,\alpha_{k-3} = \cdots\\
  &= \underbrace{\frac{\alpha}{\sqrt k}\,\frac{\alpha}{\sqrt{k-1}}\cdots
     \frac{\alpha}{\sqrt{k-p+1}}}_{p\text{ terms}}\,\alpha_{k-p}
   = \frac{\alpha^p}{\sqrt{k(k-1)\cdots(k-p+1)}}\,\alpha_{k-p} .
\end{align*}
\origpage{3}
This iteration stops at $k-p=0$, yielding
\begin{equation}\label{L16:eq:alphak}   
  \alpha_k = \frac{\alpha^k}{\sqrt{k!}}\,\alpha_0 .
\end{equation}
Therefore
\begin{equation}\label{L16:eq:alpha0}   
  |\alpha\rangle = \alpha_0\sum_{n=0}^{\infty}\frac{\alpha^n}{\sqrt{n!}}\,
  |n\rangle ,
\end{equation}
with $\alpha_0$ yet to be determined. We would like the states $|\alpha
\rangle$ to be normalized according to $\langle\alpha|\alpha\rangle=1$. This
fixes $\alpha_0$:
\begin{equation*}
  \langle\alpha|\alpha\rangle = 1 = |\alpha_0|^2\sum_{n=0}^{\infty}\sum_{m=0}^{
  \infty}\frac{(\alpha^*)^n\alpha^m}{\sqrt{n!}\sqrt{m!}}\underbrace{\langle n
  |m\rangle}_{=\,\delta_{nm}}
  = |\alpha_0|^2\underbrace{\sum_{n=0}^{\infty}\frac{|\alpha|^{2n}}{n!}}_{=\,
    \exp(|\alpha|^2)}
  = |\alpha_0|^2e^{|\alpha|^2} ,
\end{equation*}
so that
\begin{equation}\label{L16:eq:norm}   
  |\alpha_0|^2 = e^{-|\alpha|^2} .
\end{equation}
\origpage{4}
Since an overall phase is irrelevant, we choose $\alpha_0=|\alpha_0|=e^{-|
\alpha|^2/2}$, so that
\begin{equation}\label{L16:eq:coherent}   
  |\alpha\rangle = e^{-|\alpha|^2/2}\sum_{n=0}^{\infty}\frac{\alpha^n}{
  \sqrt{n!}}\,|n\rangle .
\end{equation}
The series converges for every $\alpha\in\C$, so that every complex number is
an eigenvalue of $\ah$: the spectrum of $\ah$ is the whole complex plane.

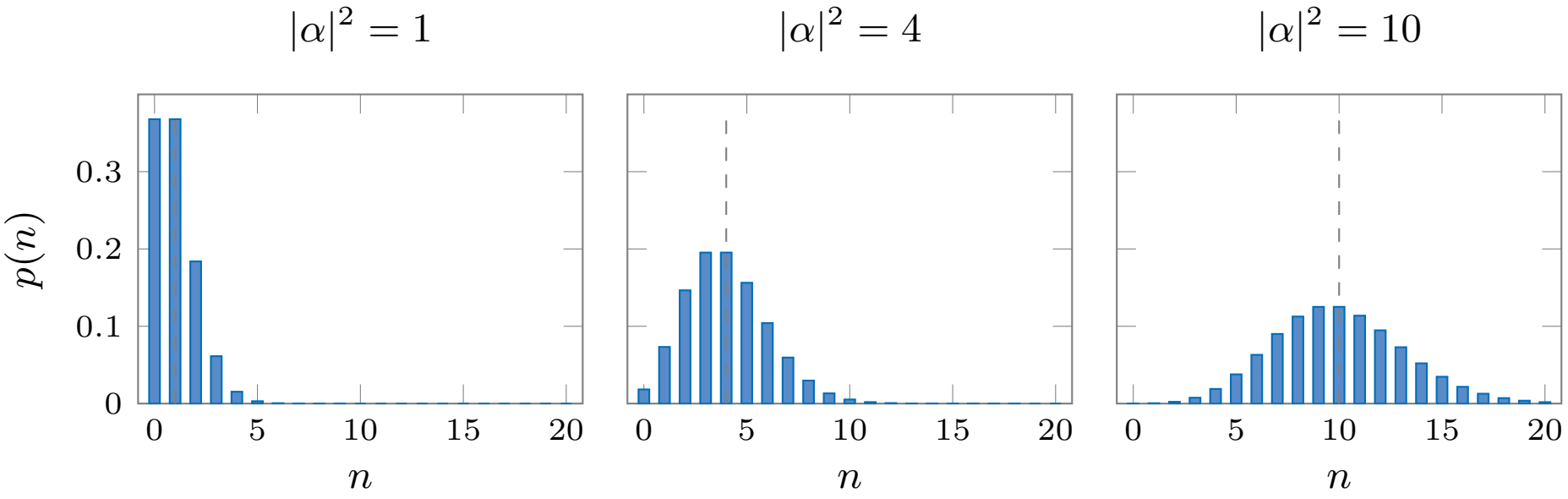
\begin{figure}[t]
\centering
\begin{tikzpicture}
\begin{groupplot}[
    group style={group size=3 by 1, horizontal sep=0.35cm,
                 yticklabels at=edge left},
    width=0.40\linewidth, height=4.0cm,
    xmin=-0.8, xmax=20.8, ymin=0, ymax=0.40,
    xtick={0,5,10,15,20}, ytick={0,0.1,0.2,0.3},
    yticklabel style={/pgf/number format/fixed},
    ticklabel style={font=\scriptsize}, title style={font=\small},
    xlabel={$n$}, every axis label/.style={font=\small},
    axis line style={gray}, tick style={gray},
    every axis plot/.append style={ybar, bar width=2.4pt}]
  \nextgroupplot[title={$|\alpha|^2=1$}, ylabel={$p(n)$}]
    \addplot[fill=NavyBlue!70, draw=NavyBlue]
      expression[samples at={0,...,20}] {exp(-1)/factorial(x)};
    \draw[gray, dashed, thin] (axis cs:1,0) -- (axis cs:1,0.38);
  \nextgroupplot[title={$|\alpha|^2=4$}]
    \addplot[fill=NavyBlue!70, draw=NavyBlue]
      expression[samples at={0,...,20}] {4^x*exp(-4)/factorial(x)};
    \draw[gray, dashed, thin] (axis cs:4,0) -- (axis cs:4,0.38);
  \nextgroupplot[title={$|\alpha|^2=10$}]
    \addplot[fill=NavyBlue!70, draw=NavyBlue]
      expression[samples at={0,...,20}] {10^x*exp(-10)/factorial(x)};
    \draw[gray, dashed, thin] (axis cs:10,0) -- (axis cs:10,0.38);
\end{groupplot}
\end{tikzpicture}
\caption{Photon-number distribution \eqref{L16:eq:poisson} of a coherent
state for three values of the mean photon number $\bar n=|\alpha|^2$
(dashed lines). The width of the distribution is $\Delta n=|\alpha|$.}
\label{L16:fig:poisson}
\end{figure}

\paragraph{Photon statistics.}
From \eqref{L16:eq:coherent} it follows that the probability to find exactly
$n$ photons in a coherent state $|\alpha\rangle$ is
\begin{equation}\label{L16:eq:poisson}   
  p(n) = |\langle n|\alpha\rangle|^2 = \frac{(|\alpha|^2)^n}{n!}\,e^{-|\alpha
  |^2} .
\end{equation}
This is a Poisson distribution with parameter $|\alpha|^2$
(\cref{L16:fig:poisson}). The average number of photons in a coherent state
is
\begin{equation}\label{L16:eq:mean}   
  \langle\alpha|\ad\ah|\alpha\rangle = \sum_{n=0}^{\infty}n\,p(n)
  = \sum_{n=1}^{\infty}\frac{(|\alpha|^2)^n}{(n-1)!}\,e^{-|\alpha|^2}
  = |\alpha|^2e^{-|\alpha|^2}\sum_{n=0}^{\infty}\frac{(|\alpha|^2)^n}{n!}
  = |\alpha|^2 ,
\end{equation}
as also follows at once from \eqref{L16:eq:def}: $\langle\alpha|\ad\ah|\alpha
\rangle=\alpha^*\alpha$. The variance is also $|\alpha|^2$
(\cref{L16:ex:moments}), so that the relative fluctuation of the photon
number, $\Delta n/\bar n=1/|\alpha|$, vanishes for large $|\alpha|$: an
intense coherent state has a well-defined number of photons \emph{in
relative terms}.

\begin{histnote}
States of this form were first written down by Schr\"odinger in 1926, as
wave packets of the harmonic oscillator whose centre follows the classical
motion without spreading \citep{Schrodinger1926}. Their central role in
quantum optics was recognized in 1963 by Glauber, who gave them the name
\emph{coherent states}, and by Sudarshan
\citep{Glauber1963,Sudarshan1963}. Comprehensive accounts are in
\citet{KlauderSudarshan1968}, \citet{KlauderSkagerstam1985},
\citet{Perelomov1986} and \citet{ZhangFengGilmore1990}.
\end{histnote}

\section{The displacement operator}\label{L16:sec:displacement}
\origpage{5}
From \eqref{L16:eq:coherent}, remembering that
\begin{equation*}
  |n\rangle = \frac{(\ad)^n}{\sqrt{n!}}\,|0\rangle ,
\end{equation*}
we get
\begin{equation*}
  |\alpha\rangle = e^{-|\alpha|^2/2}\underbrace{\sum_{n=0}^{\infty}\frac{
  \alpha^n}{n!}\,(\ad)^n}_{=\,\exp(\alpha\ad)}|0\rangle ,
\end{equation*}
that is
\begin{equation}\label{L16:eq:exp-form}   
  |\alpha\rangle = e^{-|\alpha|^2/2}\,e^{\alpha\ad}|0\rangle
  \qquad\text{and}\qquad
  \langle\alpha| = e^{-|\alpha|^2/2}\,\langle0|e^{\alpha^*\ah} .
\end{equation}
Since
\begin{equation*}
  e^{-\alpha^*\ah}|0\rangle = \Bigl[1-\alpha^*\ah+\frac{(\alpha^*)^2}{2!}\,
  \ah^2-\cdots\Bigr]|0\rangle = |0\rangle ,
\end{equation*}
we can rewrite \eqref{L16:eq:exp-form} as
\begin{equation*}
  |\alpha\rangle = e^{-|\alpha|^2/2}\,e^{\alpha\ad}\,e^{-\alpha^*\ah}|0\rangle .
\end{equation*}
We now use the Baker--Campbell--Hausdorff formula (Lecture~3)
\begin{equation*}
  \exp(\hat A+\hat B) = e^{\hat A}e^{\hat B}e^{-[\hat A,\hat B]/2}
  = e^{\hat B}e^{\hat A}e^{[\hat A,\hat B]/2} ,
\end{equation*}
valid when $[\hat A,[\hat A,\hat B]]=0=[\hat B,[\hat A,\hat B]]$.
\origpage{6}
We can choose
\begin{equation*}
  \hat A = \alpha\ad , \quad \hat B = -\alpha^*\ah
  \qquad\Longrightarrow\qquad
  [\hat A,\hat B] = -|\alpha|^2[\ad,\ah] = |\alpha|^2 ,
\end{equation*}
to get $e^{\alpha\ad}e^{-\alpha^*\ah}=e^{\alpha\ad-\alpha^*\ah}e^{|\alpha|^2/2}$,
and therefore
\begin{equation}\label{L16:eq:displaced}   
  |\alpha\rangle = \exp\bigl(\alpha\ad-\alpha^*\ah\bigr)|0\rangle
  \equiv \hat D(\alpha)|0\rangle ,
\end{equation}
where
\begin{equation}\label{L16:eq:D}   
  \hat D(\alpha) \equiv \exp\bigl(\alpha\ad-\alpha^*\ah\bigr)
\end{equation}
is the \emph{displacement operator}. $\hat D(\alpha)$ is unitary:
\begin{equation}\label{L16:eq:unitary}   
  \bigl[\hat D(\alpha)\bigr]^\dagger = \exp\bigl(\alpha^*\ah-\alpha\ad\bigr)
  = \hat D(-\alpha) ,
\end{equation}
and $\hat D(-\alpha)\hat D(\alpha)=\Id=\hat D(\alpha)\hat D(-\alpha)$, because
the exponents commute. From $|\alpha\rangle=\hat D(\alpha)|0\rangle$ we
recover the bra of \eqref{L16:eq:exp-form}:
\begin{equation*}
  \langle\alpha| = \langle0|\hat D^\dagger(\alpha) = \langle0|e^{-\alpha\ad+
  \alpha^*\ah} = \underbrace{\langle0|e^{-\alpha\ad}}_{=\,\langle0|}\,e^{\alpha^*
  \ah}\,e^{-|\alpha|^2/2} = \langle0|e^{\alpha^*\ah}\,e^{-|\alpha|^2/2} ,
\end{equation*}
where we used the BCH formula with $\hat A=-\alpha\ad$, $\hat B=\alpha^*\ah$,
$[\hat A,\hat B]=|\alpha|^2$.

\section{Properties of the displacement operator}\label{L16:sec:properties}
\origpage{7}
\begin{quote}
\textsc{Assignment.} Using the operator expansion theorem (Lecture~3)
\begin{equation*}
  e^{\hat A}\hat Be^{-\hat A} = \hat B+[\hat A,\hat B]+\frac{1}{2!}\,[\hat A,
  [\hat A,\hat B]]+\frac{1}{3!}\,[\hat A,[\hat A,[\hat A,\hat B]]]+\cdots,
\end{equation*}
prove that:
\begin{enumerate}[label=\arabic*)]
\item $\hat D^\dagger(\alpha)\,\ah\,\hat D(\alpha)=\ah+\alpha$ and $\hat
  D^\dagger(\alpha)\,\ad\,\hat D(\alpha)=\ad+\alpha^*$;
\item $\hat D^\dagger(\alpha)\,f(\ah,\ad)\,\hat D(\alpha)=f(\ah+\alpha,\ad+
  \alpha^*)$, for any regular function $f$ that admits a power-series
  expansion;
\item calculate $\hat D(\alpha)\hat D(\beta)$;
\origpage{8}
\item show that
  \begin{equation}\label{L16:eq:trace}
    \operatorname{Tr}\bigl\{\hat D(\alpha)\hat D^\dagger(\beta)\bigr\}
    = \pi\,\delta^{(2)}(\alpha-\beta) ,
  \end{equation}
  where $\delta^{(2)}(\alpha)=\delta(\operatorname{Re}\alpha)\,\delta(
  \operatorname{Im}\alpha)$.
\end{enumerate}
\end{quote}
Items~1, 2 and~4 are worked out in \cref{L16:ex:displace,L16:ex:trace}.
For item~3 we write $\hat D(\alpha)\hat D(\beta)=e^{\hat A}e^{\hat B}=e^{\hat A
+\hat B}e^{[\hat A,\hat B]/2}$, with $\hat A=\alpha\ad-\alpha^*\ah$ and $\hat
B=\beta\ad-\beta^*\ah$. Since
\begin{equation*}
  [\hat A,\hat B] = \bigl[\alpha\ad-\alpha^*\ah,\beta\ad-\beta^*\ah\bigr]
  = \alpha\beta^*-\alpha^*\beta
\end{equation*}
is a number, the BCH formula applies, and
\begin{equation}\label{L16:eq:compose}
  \hat D(\alpha)\hat D(\beta) = e^{(\alpha+\beta)\ad-(\alpha^*+\beta^*)\ah}\,
  e^{\frac{\alpha\beta^*-\alpha^*\beta}{2}}
  = e^{\frac{\alpha\beta^*-\alpha^*\beta}{2}}\,\hat D(\alpha+\beta) .
\end{equation}
Displacements compose like translations, $\alpha+\beta$, up to a phase
factor $e^{i\operatorname{Im}(\alpha\beta^*)}$: the displacement operators
form a projective (ray) representation of the translations of the complex
plane, the Weyl--Heisenberg group.

There are three ways to prove item~4:
\begin{enumerate}[label=\alph*)]
\item working in the $\hat Q$, $\hat P$ representation, with $\hat Q|q
  \rangle=q|q\rangle$, $\hat P|p\rangle=p|p\rangle$ and $\langle q|p\rangle=
  e^{iqp/\hbar}/\sqrt{2\pi\hbar}$;
\item using the completeness relation of the Fock states, $\sum_{n=0}^\infty
  |n\rangle\langle n|=\Id$, and the completeness of the Hermite functions
  (Lecture~11),
  \begin{equation*}
    \frac{1}{\sqrt\pi}\sum_{n=0}^{\infty}\frac{1}{2^nn!}\,H_n(x)\,e^{-x^2/2}
    H_n(y)\,e^{-y^2/2} = \delta(x-y) ;
  \end{equation*}
\item using the (over)completeness of the coherent states,
  \begin{equation}\label{L16:eq:complete}   
    \frac1\pi\int_{\R^2}\dd^2\alpha\;|\alpha\rangle\langle\alpha| = \Id ,
    \qquad \dd^2\alpha=\dd x\,\dd y \quad\text{if}\quad \alpha=x+iy ,
    \ x,y\in\R .
  \end{equation}
\end{enumerate}
\Cref{L16:ex:trace} follows the third route.

\section{The resolution of the identity}\label{L16:sec:complete}
\origpage{9}
We will discuss the meaning of \eqref{L16:eq:complete} later
(Lecture~17). Now we prove it as follows:
\begin{equation*}
  |\alpha\rangle\langle\alpha| = \hat D(\alpha)\,|0\rangle\langle0|\,\hat
  D^\dagger(\alpha) ,
\end{equation*}
but
\begin{equation}\label{L16:eq:vacuum}
  |0\rangle\langle0| = \no{e^{-\ad\ah}} ,
\end{equation}
a result that we already proved in Lectures~5--6.
Here is a second, direct proof. It is enough to show that
\begin{equation*}
  \langle n|0\rangle\langle0|m\rangle = \langle n|\no{e^{-\ad\ah}}|m\rangle ,
  \qquad \forall\, n,m=0,1,2,\dots
\end{equation*}
Since
\begin{equation*}
  \no{e^{-\ad\ah}} = \sum_{n=0}^{\infty}\frac{\no{(-\ad\ah)^n}}{n!}
  = \sum_{n=0}^{\infty}\frac{(-\ad)^n\ah^n}{n!} ,
\end{equation*}
we have, with $[\ah^n,\ad]=n\,\ah^{n-1}$,
\begin{equation*}
  \bigl[\no{e^{-\ad\ah}},\ad\bigr] = \sum_{n=0}^{\infty}\frac{(-\ad)^n}{n!}
  \underbrace{[\ah^n,\ad]}_{=\,n\ah^{n-1}}
  = -\ad\sum_{n=1}^{\infty}\frac{(-\ad)^{n-1}\ah^{n-1}}{(n-1)!}
  = -\ad\,\no{e^{-\ad\ah}} ,
\end{equation*}
that is, $\no{e^{-\ad\ah}}\,\ad-\ad\,\no{e^{-\ad\ah}}=-\ad\,\no{e^{-\ad\ah}}$,
or
\begin{equation*}
  \no{e^{-\ad\ah}}\,\ad = 0 .
\end{equation*}
\origpage{10}
Therefore
\begin{equation*}
  \no{e^{-\ad\ah}}\,|m\rangle = \frac{1}{\sqrt{m!}}\underbrace{\no{e^{-\ad
  \ah}}\,(\ad)^m}_{=\,0\text{ if }m\neq0}|0\rangle
  = \delta_{m0}\underbrace{\no{e^{-\ad\ah}}\,|0\rangle}_{=\,|0\rangle}
  = \delta_{m0}\,|m\rangle ,
\end{equation*}
where $\no{e^{-\ad\ah}}|0\rangle=|0\rangle$ because only the $n=0$ term of the
series survives. Hence
\begin{equation*}
  \langle n|\no{e^{-\ad\ah}}|m\rangle = \delta_{m0}\langle n|m\rangle =
  \delta_{m0}\delta_{nm} = \delta_{m0}\delta_{n0} = \langle n|0\rangle\langle0|
  m\rangle . \qquad\qed
\end{equation*}
Then, from \eqref{L16:eq:exp-form},
\begin{align*}
  \hat D(\alpha)|0\rangle\langle0|\hat D^\dagger(\alpha) &= e^{-|\alpha|^2}\,
  e^{\alpha\ad}|0\rangle\langle0|e^{\alpha^*\ah}
  = e^{-|\alpha|^2}\,e^{\alpha\ad}\,\no{e^{-\ad\ah}}\,e^{\alpha^*\ah}\\
  &= e^{-|\alpha|^2}\,\no{e^{\alpha\ad}e^{-\ad\ah}e^{\alpha^*\ah}} ,
\end{align*}
because the three factors are already in normal order. So:
\origpage{11}
\begin{equation}\label{L16:eq:projector}   
  |\alpha\rangle\langle\alpha| = e^{-|\alpha|^2}\,\no{e^{\alpha\ad}\,e^{-\ad\ah}
  \,e^{\alpha^*\ah}} = \no{e^{-(\ad-\alpha^*)(\ah-\alpha)}} .
\end{equation}
Let $\alpha=x+iy$, $\alpha^*=x-iy$, so that $|\alpha|^2=x^2+y^2$. Inside the
normal-ordering symbol the operators commute and can be treated as numbers
(this is the IWOP technique of Lecture~10):
\begin{align*}
  \frac1\pi\int\dd^2\alpha\;|\alpha\rangle\langle\alpha|
  &= \frac1\pi\int_{\R^2}\dd x\,\dd y\;e^{-x^2-y^2}\,\no{e^{(x+iy)\ad}\,e^{-\ad
   \ah}\,e^{(x-iy)\ah}}\\
  &= \frac1\pi\,\no{e^{-\ad\ah}\int_{\R^2}\dd x\,\dd y\;e^{-x^2-y^2}\,e^{x(\ad+
   \ah)}\,e^{iy(\ad-\ah)}}\\
  &= \frac1\pi\,\no{e^{-\ad\ah}\int_{\R}\dd x\;e^{-x^2+x(\ad+\ah)}\int_{\R}\dd y
   \;e^{-y^2+iy(\ad-\ah)}} .
\end{align*}
Since
\begin{equation}\label{L16:eq:gauss}
  \int_{\R}e^{-ay^2+by}\,\dd y = \sqrt{\frac\pi a}\;e^{b^2/(4a)} ,
  \qquad \operatorname{Re}a>0 ,
\end{equation}
we find
\begin{align*}
  \frac1\pi\int\dd^2\alpha\;|\alpha\rangle\langle\alpha|
  &= \frac1\pi\,\no{e^{-\ad\ah}\,\sqrt\pi\,e^{(\ad+\ah)^2/4}\,\sqrt\pi\,
   e^{-(\ad-\ah)^2/4}}\\
  &= \no{e^{-\ad\ah}\exp\Bigl\{\frac14\bigl[(\ad)^2+\ah^2+2\ad\ah-(\ad)^2-
   \ah^2+2\ad\ah\bigr]\Bigr\}} ,
\end{align*}
\origpage{12}
that is
\begin{equation*}
  \frac1\pi\int\dd^2\alpha\;|\alpha\rangle\langle\alpha|
  = \no{\underbrace{e^{-\ad\ah}\,e^{\ad\ah}}_{=\,1}} = \Id . \qquad\qed
\end{equation*}
A different proof, in polar coordinates, is given in Lecture~9. The
coherent states are normalized but not orthogonal (\cref{L16:sec:continuity}),
and there are ``too many'' of them: a continuum labelled by two real
parameters, while a single real parameter suffices for the position
eigenstates. They form an \emph{overcomplete} set, a fact whose
consequences are explored in Lecture~17.

\section{Physical meaning of coherent states}\label{L16:sec:meaning}
We have defined $|\alpha\rangle$ by $\ah|\alpha\rangle=\alpha|\alpha\rangle$.
Since $\ah\neq\ad$, $\ah$ is \emph{not} an observable. Is there an observable
$\hat O$ such that
\begin{equation*}
  \hat O|\alpha\rangle = f(\alpha)\,|\alpha\rangle \quad\text{with}\quad
  f(\alpha)\in\R\, ?
\end{equation*}
For the harmonic oscillator (HO)
\begin{equation*}
  \hat H = \frac{\hat P^2}{2m}+\frac{m\omega^2}{2}\,\hat Q^2
  = \frac{\hbar\omega}{2}\bigl(\ah\ad+\ad\ah\bigr)
  = \frac{\hbar\omega}{2}\bigl(\underbrace{\ah\ad-\ad\ah}_{=\,1}+2\ad\ah\bigr) ,
\end{equation*}
that is
\begin{equation}\label{L16:eq:H}
  \hat H = \hbar\omega\,\ad\ah+\frac{\hbar\omega}{2} .
\end{equation}
\origpage{13}
We know that
\begin{equation}\label{L16:eq:H0}   
  \hat H|0\rangle = \hbar\omega\,\underbrace{\ad\ah|0\rangle}_{=\,0}+\frac{
  \hbar\omega}{2}\,|0\rangle = \frac{\hbar\omega}{2}\,|0\rangle .
\end{equation}
So $|0\rangle$ is an eigenstate of $\hat H$ with eigenvalue $\hbar\omega/2$.
Multiplying \eqref{L16:eq:H0} by $\hat D(\alpha)$ and inserting $\hat
D^\dagger(\alpha)\hat D(\alpha)=\Id$, we get
\begin{equation*}
  \hat D(\alpha)\hat H|0\rangle = \bigl[\hat D(\alpha)\hat H\hat
  D^\dagger(\alpha)\bigr]\underbrace{\hat D(\alpha)|0\rangle}_{=\,|\alpha
  \rangle} = \frac{\hbar\omega}{2}\,\underbrace{\hat D(\alpha)|0\rangle}_{=\,
  |\alpha\rangle} ,
\end{equation*}
that is
\begin{equation}\label{L16:eq:Halpha-eig}
  \hat{\mathcal H}(\alpha)|\alpha\rangle = \frac{\hbar\omega}{2}\,|\alpha
  \rangle , \qquad
  \hat{\mathcal H}(\alpha) \equiv \hat D(\alpha)\hat H\hat D^\dagger(\alpha) .
\end{equation}
So $|\alpha\rangle$ is an eigenstate of the operator $\hat{\mathcal H}(\alpha)$,
which is Hermitian, because $\hat{\mathcal H}^\dagger(\alpha)=\bigl(\hat
D^\dagger\bigr)^\dagger\hat H^\dagger\hat D^\dagger=\hat D\hat H\hat
D^\dagger$. What is the physical meaning of this operator?
\origpage{14}
From \eqref{L16:eq:H},
\begin{equation*}
  \hat D(\alpha)\hat H\hat D^\dagger(\alpha) = \hbar\omega\,\hat D(\alpha)\ad
  \ah\hat D^\dagger(\alpha)+\frac{\hbar\omega}{2} ,
\end{equation*}
and, since $\hat D^\dagger(\alpha)=\hat D(-\alpha)$, item~1 of the assignment
gives
\begin{align*}
  \hat D(\alpha)\ad\ah\hat D^\dagger(\alpha)
  &= \bigl[\hat D(\alpha)\ad\hat D^\dagger(\alpha)\bigr]\bigl[\hat D(\alpha)
   \ah\hat D^\dagger(\alpha)\bigr]\\
  &= \bigl[\hat D^\dagger(-\alpha)\ad\hat D(-\alpha)\bigr]\bigl[\hat
   D^\dagger(-\alpha)\ah\hat D(-\alpha)\bigr]
   = (\ad-\alpha^*)(\ah-\alpha) .
\end{align*}
So
\begin{equation}\label{L16:eq:Halpha}
  \hat{\mathcal H}(\alpha) = \hbar\omega\,(\ad-\alpha^*)(\ah-\alpha)+\frac{
  \hbar\omega}{2} .
\end{equation}
This is a \emph{displaced} harmonic oscillator. The physical meaning of
$\alpha$ becomes manifest if we write
\begin{equation*}
  \ah = \frac{\hat X+i\hat Y}{\sqrt2} = \frac{1}{\sqrt2}\Bigl(\frac{\hat Q}{q_0}
  +i\frac{\hat P}{p_0}\Bigr) , \qquad q_0p_0 = \hbar ,
\end{equation*}
so that
\begin{align*}
  \frac{\hat{\mathcal H}(\alpha)}{\hbar\omega}
  &= \frac12\Bigl(\frac{\hat Q}{q_0}-i\frac{\hat P}{p_0}-\sqrt2\,\alpha^*\Bigr)
   \Bigl(\frac{\hat Q}{q_0}+i\frac{\hat P}{p_0}-\sqrt2\,\alpha\Bigr)+\frac12\\
  &= \frac12\Bigl\{\frac{\hat Q^2}{q_0^2}+\frac{\hat P^2}{p_0^2}+i\,\frac{\hat Q
   \hat P-\hat P\hat Q}{\hbar}\\
  &\qquad-\sqrt2\,(\alpha+\alpha^*)\frac{\hat Q}{q_0}+i
   \sqrt2\,(\alpha-\alpha^*)\frac{\hat P}{p_0}+2|\alpha|^2\Bigr\}+\frac12 .
\end{align*}
\origpage{15}
Since $i(\hat Q\hat P-\hat P\hat Q)/(2\hbar)=i\cdot i\hbar/(2\hbar)=-\frac12$
cancels the last $+\frac12$, we obtain
\begin{equation*}
  \frac{\hat{\mathcal H}(\alpha)}{\hbar\omega}
  = \underbrace{\frac12\Bigl(\frac{\hat Q^2}{q_0^2}+\frac{\hat P^2}{p_0^2}
    \Bigr)}_{\text{ordinary HO}}-\sqrt2\,\operatorname{Re}\alpha\,\frac{\hat
    Q}{q_0}-\sqrt2\,\operatorname{Im}\alpha\,\frac{\hat P}{p_0}+|\alpha|^2 .
\end{equation*}
If we write $\alpha=x_0+iy_0$ and remember that $q_0=\sqrt{\hbar/(m\omega)}$
and $p_0=\sqrt{m\omega\hbar}$, we find
\begin{equation*}
  \hat{\mathcal H}(\alpha) = \frac{\hbar\omega}{2}\,\frac{m\omega}{\hbar}\,
  \hat Q^2+\frac{\hbar\omega}{2}\,\frac{1}{m\omega\hbar}\,\hat P^2-\sqrt2\,
  \frac{\hbar\omega\,x_0}{q_0}\,\hat Q-\sqrt2\,\frac{\hbar\omega\,y_0}{p_0}\,
  \hat P+\hbar\omega\bigl(x_0^2+y_0^2\bigr) ,
\end{equation*}
\origpage{16}
that is
\begin{equation}\label{L16:eq:driven}
  \hat{\mathcal H}(\alpha) = \frac{\hat P^2}{2m}+\frac12\,m\omega^2\hat Q^2+
  J_q\hat Q+J_p\hat P+\hbar\omega\bigl(x_0^2+y_0^2\bigr) ,
\end{equation}
which is a \emph{driven} oscillator, where we have introduced the
``currents''
\begin{equation}\label{L16:eq:currents}
  J_q \equiv -\sqrt2\,\frac{\hbar\omega}{q_0}\,x_0 , \qquad
  J_p \equiv -\sqrt2\,\frac{\hbar\omega}{p_0}\,y_0 ,
\end{equation}
so that $x_0=-q_0J_q/(\sqrt2\,\hbar\omega)$ and $y_0=-p_0J_p/(\sqrt2\,\hbar
\omega)$.
Completing the squares makes the meaning of $\alpha$ transparent. With
\begin{equation}\label{L16:eq:QPbar}
  \bar Q \equiv \sqrt2\,q_0\operatorname{Re}\alpha = \langle\alpha|\hat Q|
  \alpha\rangle , \qquad
  \bar P \equiv \sqrt2\,p_0\operatorname{Im}\alpha = \langle\alpha|\hat P|
  \alpha\rangle ,
\end{equation}
we have $J_q=-m\omega^2\bar Q$, $J_p=-\bar P/m$, $\hbar\omega(x_0^2+y_0^2)=
\bar P^2/(2m)+m\omega^2\bar Q^2/2$, and \eqref{L16:eq:driven} becomes
\begin{equation}\label{L16:eq:shifted}
  \hat{\mathcal H}(\alpha) = \frac{(\hat P-\bar P)^2}{2m}+\frac12\,m\omega^2
  (\hat Q-\bar Q)^2 .
\end{equation}
The coherent state $|\alpha\rangle$ is the ground state of a harmonic
oscillator whose equilibrium position and momentum have been shifted to
$\bar Q$ and $\bar P$: it is the vacuum, rigidly translated in phase space.
This answers our question: $\hat O=\hat{\mathcal H}(\alpha)$, with
$f(\alpha)=\hbar\omega/2$.

\section{The creation operator has no eigenstates}\label{L16:sec:creation}
We know that $\ah|\alpha\rangle=\alpha|\alpha\rangle$. Does there exist a
state $|\lambda\rangle$ such that
\begin{equation*}
  \ad|\lambda\rangle = f(\lambda)\,|\lambda\rangle ,
\end{equation*}
with $f(\lambda)$ an arbitrary function? Let $|\lambda\rangle=\sum_{n=0}^{
\infty}\lambda_n|n\rangle$ and calculate
\begin{equation*}
  \langle m|\ad|\lambda\rangle = f(\lambda)\sum_{n=0}^{\infty}\lambda_n
  \underbrace{\langle m|n\rangle}_{=\,\delta_{mn}} = \lambda_mf(\lambda) .
\end{equation*}
\origpage{17}
But
\begin{equation*}
  \langle m|\ad = \bigl(\ah|m\rangle\bigr)^\dagger = \bigl(\sqrt m\,|m-1\rangle
  \bigr)^\dagger = \sqrt m\,\langle m-1| ,
\end{equation*}
so that
\begin{equation*}
  \langle m|\ad|\lambda\rangle = \sqrt m\,\langle m-1|\lambda\rangle =
  \sqrt m\,\lambda_{m-1} .
\end{equation*}
Therefore
\begin{equation}\label{L16:eq:adrec}   
  \sqrt m\,\lambda_{m-1} = \lambda_m\,f(\lambda) .
\end{equation}
If $m=0$ we have simply
\begin{equation*}
  \underbrace{\langle0|\ad|\lambda\rangle}_{=\,0} = f(\lambda)\langle0|\lambda
  \rangle ,
\end{equation*}
so that, if $f(\lambda)\neq0$, then $\langle0|\lambda\rangle=\lambda_0=0$. Let
now $m\neq0$. Iterating \eqref{L16:eq:adrec}, which we can do because we
suppose $f(\lambda)\neq0$, we find
\begin{equation*}
  \lambda_m = \frac{\sqrt m}{f(\lambda)}\,\lambda_{m-1}
  = \frac{\sqrt{m(m-1)}}{f^2(\lambda)}\,\lambda_{m-2} = \cdots
  = \frac{\sqrt{m(m-1)\cdots(m-p)}}{f^{p+1}(\lambda)}\,\lambda_{m-p-1} .
\end{equation*}
\origpage{18}
For $p=m-1$ we get
\begin{equation*}
  \lambda_m = \frac{\sqrt{m!}}{f^m(\lambda)}\,\lambda_0 .
\end{equation*}
But for $f(\lambda)\neq0$ we have $\lambda_0=0$, hence $\lambda_m=0$ for all
$m$. The only other possibility is $f(\lambda)=0$. In this case
\eqref{L16:eq:adrec} gives, for $m\geq1$, $\sqrt m\,\lambda_{m-1}=0$, so that
$\lambda_0=\lambda_1=\lambda_2=\cdots=0$. So, such a state does not exist.
The reason is simple: $\ad$ raises the photon number, and the component of
lowest photon number of $\ad|\lambda\rangle$ is always higher than that of
$|\lambda\rangle$. (The formal series $\sum_n\sqrt{n!}\,f^{-n}|n\rangle$
solves the recursion but is not normalizable for any $f$.)

\begin{remark}[What happens in a finite truncation?]
\label{L16:rem:truncation}
Every finite matrix has at least one eigenvector, so it is instructive to
truncate the oscillator to the states $|0\rangle,\dots,|N\rangle$. In this basis
the matrix $\ad_N$ of $\ad$ has $\sqrt1,\dots,\sqrt N$ just below the diagonal
and zeros elsewhere. It is strictly lower triangular, so that $(\ad_N)^{N+1}=
0$ and all its eigenvalues vanish, for every $N$. It has a single right
eigenvector, $|N\rangle$, because the truncation removes $|N+1\rangle$, and a
single left eigenvector, $\langle0|$: the matrix is one Jordan block and
cannot be diagonalized. The eigenvector $|N\rangle$ is an artifact of the
truncation; it sits at the edge of the truncated space and moves away as
$N\to\infty$, in agreement with the result above. Likewise, the truncated
$\ah$ has only the eigenvalue $0$, with the eigenvector $|0\rangle$: the
coherent states are exact eigenvectors only in the limit $N\to\infty$.

The eigenvalue $0$ is extremely fragile. Adding $\delta$ to the top-right
element of $\ad_N$ changes its characteristic polynomial into $\lambda^{N+1}=
\delta\sqrt{N!}$, and the eigenvalues jump onto a circle of radius $(\delta
\sqrt{N!})^{1/(N+1)}$: for $\delta=10^{-6}$ the radius is $0.011$ for $N=2$ and
$0.57$ for $N=10$. Correspondingly, every $z$ inside a disk that grows with
$N$ is an approximate eigenvalue: the minimum of $\|(\ad_N-z)v\|$ over unit
vectors $v$ at $|z|=1$ is $0.37$ for $N=2$, but $3\times10^{-4}$ for $N=10$.
In the limit $N\to\infty$, $\ad$ has no eigenkets, yet every complex $z$
belongs to its spectrum, because the range of $\ad-z$ is orthogonal to the
coherent state $|z^*\rangle$; and every bra $\langle\alpha|$ is a left eigenvector,
$\langle\alpha|\ad=\alpha^*\langle\alpha|$.
\end{remark}

\paragraph{The displacement operator as a translation in phase space.}
Note that, with $\alpha=x_0+iy_0$,
\begin{align*}
  \alpha\ad-\alpha^*\ah &= \frac{x_0+iy_0}{\sqrt2}\Bigl(\frac{\hat Q}{q_0}-i
   \frac{\hat P}{p_0}\Bigr)-\frac{x_0-iy_0}{\sqrt2}\Bigl(\frac{\hat Q}{q_0}+i
   \frac{\hat P}{p_0}\Bigr)\\
  &= \frac{1}{\sqrt2}\Bigl\{x_0\frac{\hat Q}{q_0}+y_0\frac{\hat P}{p_0}-ix_0
   \frac{\hat P}{p_0}+iy_0\frac{\hat Q}{q_0}-x_0\frac{\hat Q}{q_0}-y_0\frac{\hat
   P}{p_0}-ix_0\frac{\hat P}{p_0}+iy_0\frac{\hat Q}{q_0}\Bigr\}\\
  &= i\sqrt2\Bigl(y_0\frac{\hat Q}{q_0}-x_0\frac{\hat P}{p_0}\Bigr) .
\end{align*}
With \eqref{L16:eq:QPbar} and $q_0p_0=\hbar$ this reads
\begin{equation}\label{L16:eq:D-QP}
  \hat D(\alpha) = \exp\Bigl[\frac i\hbar\bigl(\bar P\hat Q-\bar Q\hat P\bigr)
  \Bigr] ,
\end{equation}
and by the operator expansion theorem $\hat D^\dagger\hat Q\hat D=\hat Q+\bar
Q$, $\hat D^\dagger\hat P\hat D=\hat P+\bar P$: $\hat D(\alpha)$ translates
the position by $\bar Q$ (the generator is $\hat P$) and the momentum by $\bar
P$ (the generator is $\hat Q$). This is the origin of its name.

\section{Continuity}\label{L16:sec:continuity}
\begin{figure}[t]
\centering
\begin{tikzpicture}
\begin{semilogyaxis}[
    width=0.80\linewidth, height=5.0cm,
    xmin=0, xmax=5, ymin=1e-5, ymax=2,
    xlabel={$|\alpha-\beta|$}, ylabel={$|\langle\beta|\alpha\rangle|$},
    every axis label/.style={font=\small}, ticklabel style={font=\scriptsize},
    axis line style={gray}, tick style={gray},
    grid=major, grid style={gray!20}]
  \addplot[NavyBlue, thick, domain=0:5, samples=101] {exp(-x^2/2)};
  \addplot[only marks, mark=*, mark size=2pt, BrickRed]
    coordinates {(3.6056,1.5034e-3)};
  \node[font=\scriptsize, anchor=north east, BrickRed]
    at (axis cs:3.55,1.2e-3) {example in the text};
\end{semilogyaxis}
\end{tikzpicture}
\caption{Modulus of the overlap \eqref{L16:eq:overlap} of two coherent
states as a function of their distance in the complex plane. The dot is the
example $\alpha=21+23i$, $\beta=23+20i$, for which $|\alpha-\beta|=\sqrt{13}$.}
\label{L16:fig:overlap}
\end{figure}
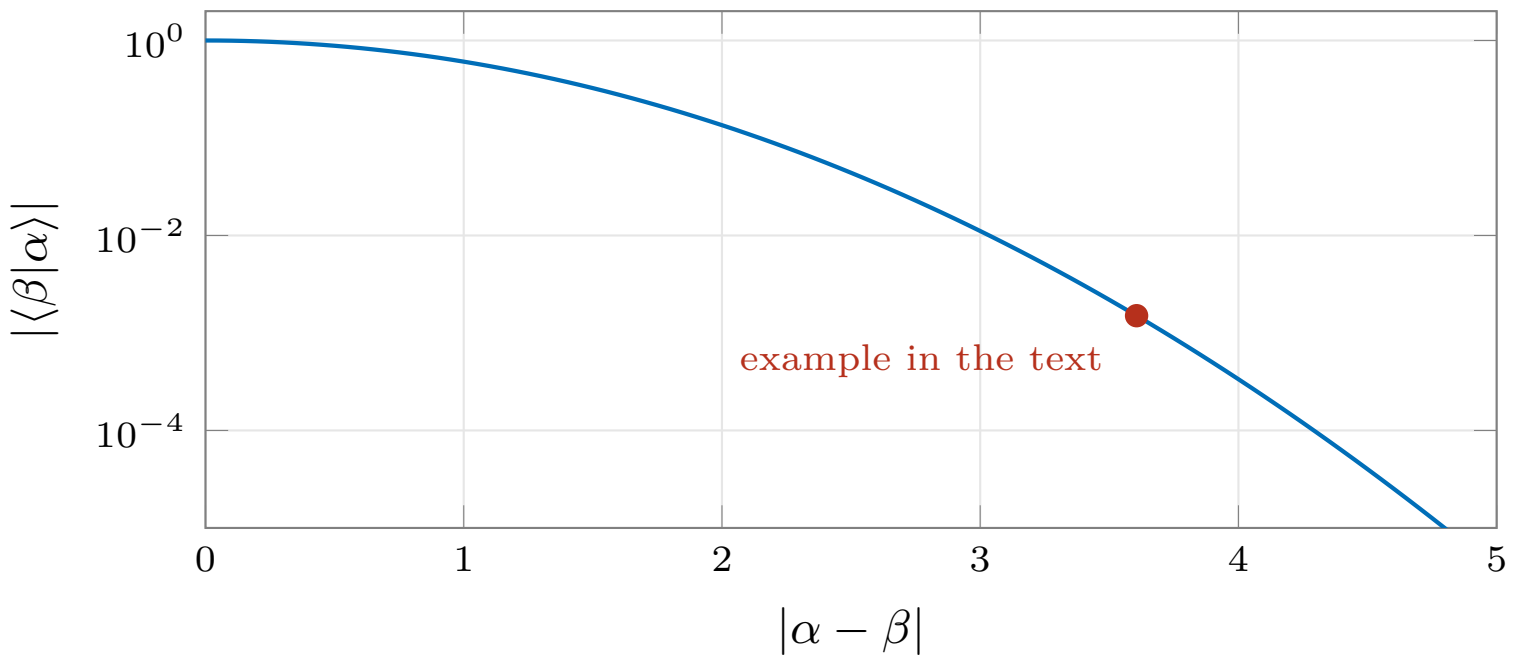

\origpage{19}
How close are the coherent states $|\alpha\rangle$ and $|\beta\rangle$? We
have
\begin{equation*}
  \langle\beta|\alpha\rangle = \sum_{n=0}^{\infty}\langle\beta|n\rangle\langle
  n|\alpha\rangle ,
  \qquad\text{where}\qquad
  \langle n|\alpha\rangle = e^{-|\alpha|^2/2}\,\frac{\alpha^n}{\sqrt{n!}} ,
\end{equation*}
so that
\begin{align*}
  \langle\beta|\alpha\rangle &= \sum_{n=0}^{\infty}e^{-|\beta|^2/2}\,\frac{(
  \beta^*)^n}{\sqrt{n!}}\,e^{-|\alpha|^2/2}\,\frac{\alpha^n}{\sqrt{n!}}
  = e^{-(|\alpha|^2+|\beta|^2)/2}\underbrace{\sum_{n=0}^{\infty}\frac{(\alpha
    \beta^*)^n}{n!}}_{=\,e^{\alpha\beta^*}}\\
  &= \exp\Bigl(-\frac{|\alpha|^2}{2}-\frac{|\beta|^2}{2}+\alpha\beta^*\Bigr) .
\end{align*}
However,
\begin{equation*}
  |\alpha-\beta|^2 = (\alpha^*-\beta^*)(\alpha-\beta) = |\alpha|^2-\alpha^*
  \beta-\beta^*\alpha+|\beta|^2 ,
\end{equation*}
so that
\begin{equation*}
  -\frac12\bigl(|\alpha|^2+|\beta|^2\bigr) = -\frac12\,|\alpha-\beta|^2-
  \frac12\bigl(\alpha^*\beta+\beta^*\alpha\bigr) ,
\end{equation*}
and therefore
\begin{equation*}
  \langle\beta|\alpha\rangle = \exp\Bigl(-\frac{|\alpha-\beta|^2}{2}\Bigr)\exp
  \Bigl(\underbrace{\frac{\alpha\beta^*-\alpha^*\beta}{2}}_{=\,i\operatorname{
  Im}(\alpha\beta^*)}\Bigr) .
\end{equation*}
\origpage{20}
So:
\begin{equation}\label{L16:eq:overlap}   
  \langle\beta|\alpha\rangle = \exp\Bigl(-\frac{|\alpha-\beta|^2}{2}\Bigr)\exp
  \Bigl(\frac{\alpha\beta^*-\alpha^*\beta}{2}\Bigr) ,
  \qquad |\langle\beta|\alpha\rangle| = e^{-|\alpha-\beta|^2/2} .
\end{equation}
If $\alpha$ is far from $\beta$ in the complex plane, $|\alpha-\beta|\gg1$,
then $|\langle\beta|\alpha\rangle|\simeq0$.
For example,
\begin{equation*}
  \alpha = 21+23i , \quad \beta = 23+20i
  \qquad\Longrightarrow\qquad
  |\langle\beta|\alpha\rangle| = e^{-13/2} \simeq 1.5\times10^{-3} ,
\end{equation*}
although $\alpha$ and $\beta$ differ by only about $10\%$
(\cref{L16:fig:overlap}).

We can be more precise, remembering the definition of the norm of a vector,
$\||\psi\rangle\|\equiv\sqrt{\langle\psi|\psi\rangle}\geq0$, and show that
\begin{equation}\label{L16:eq:bound}   
  \bigl\||\alpha\rangle-|\beta\rangle\bigr\|^2 = 2\bigl[1-\operatorname{Re}
  \langle\alpha|\beta\rangle\bigr] \leq 3\bigl(|\alpha|+|\beta|\bigr)\,|\alpha-
  \beta| .
\end{equation}
The goal here is to relate the distance $\||\alpha\rangle-|\beta\rangle\|^2$
between the states to the distance $|\alpha-\beta|$ between the complex
numbers.

\paragraph{Proof.}
The equality is immediate: $\||\alpha\rangle-|\beta\rangle\|^2=\langle\alpha|
\alpha\rangle+\langle\beta|\beta\rangle-\langle\alpha|\beta\rangle-\langle\beta|
\alpha\rangle$, and
\begin{equation*}
  2\bigl[1-\operatorname{Re}\langle\alpha|\beta\rangle\bigr] = 2-\langle\alpha|
  \beta\rangle-\langle\beta|\alpha\rangle = 2-\langle\alpha|\beta\rangle-
  \langle\alpha|\beta\rangle^* .
\end{equation*}
Define $A\in\C$ by $\langle\alpha|\beta\rangle=e^{-A}$,
\origpage{21}
so that, by \eqref{L16:eq:overlap},
\begin{equation*}
  A = -\ln\langle\alpha|\beta\rangle = \frac{|\alpha-\beta|^2}{2}-i\operatorname{
  Im}(\alpha^*\beta) \equiv u-iv , \qquad u\geq0 .
\end{equation*}
Then
\begin{equation*}
  2-\langle\alpha|\beta\rangle-\langle\alpha|\beta\rangle^* = 2-e^{-A}-e^{-A^*}
  = \int_0^Ae^{-x}\,\dd x+\int_0^{A^*}e^{-x}\,\dd x .
\end{equation*}
With $x=Ay$ in the first integral and $x=A^*y$ in the second,
\begin{align*}
  2-\langle\alpha|\beta\rangle-\langle\alpha|\beta\rangle^*
  &= \int_0^1\bigl(A\,e^{-Ay}+A^*e^{-A^*y}\bigr)\,\dd y
   = 2\int_0^1\operatorname{Re}\bigl(A\,e^{-Ay}\bigr)\,\dd y\\
  &\leq 2\int_0^1\bigl|\operatorname{Re}\bigl(A\,e^{-Ay}\bigr)\bigr|\,\dd y
   \leq 2\int_0^1\bigl|A\,e^{-Ay}\bigr|\,\dd y .
\end{align*}
But $|e^{-Ay}|=|e^{-uy}e^{ivy}|=e^{-uy}\leq1$ for $y\in[0,1]$, so that
\begin{equation*}
  2-\langle\alpha|\beta\rangle-\langle\alpha|\beta\rangle^* \leq 2\int_0^1|A|\,
  \dd y = 2|A| .
\end{equation*}
\origpage{22}
Using the inequalities
\begin{equation}\label{L16:eq:triangle}   
  |z_1+z_2| \leq |z_1|+|z_2| , \qquad |z_1-z_2| \geq \bigl||z_1|-|z_2|\bigr| ,
\end{equation}
we find that
\begin{equation*}
  2|A| = 2|\operatorname{Re}A+i\operatorname{Im}A| \leq 2\bigl(|\operatorname{
  Re}A|+|\operatorname{Im}A|\bigr) ,
\end{equation*}
where
\begin{equation*}
  2\bigl(|\operatorname{Re}A|+|\operatorname{Im}A|\bigr) = |\alpha-\beta|^2+
  \underbrace{|2\operatorname{Im}(\alpha^*\beta)|}_{=\,|\alpha^*\beta-\alpha
  \beta^*|} = |\alpha-\beta|^2+|\alpha^*\beta-\alpha\beta^*| .
\end{equation*}
So we have found that
\begin{equation}\label{L16:eq:bound1}   
  \bigl\||\alpha\rangle-|\beta\rangle\bigr\|^2 \leq |\alpha-\beta|^2+|\alpha^*
  \beta-\alpha\beta^*| .
\end{equation}
For the last step, we have to notice that
\begin{equation*}
  (\alpha+\beta)(\alpha^*-\beta^*) = |\alpha|^2-\alpha\beta^*+\beta\alpha^*-|
  \beta|^2 = \bigl(|\alpha|-|\beta|\bigr)\bigl(|\alpha|+|\beta|\bigr)+(\alpha^*
  \beta-\alpha\beta^*) ,
\end{equation*}
\origpage{23}
so that
\begin{align*}
  |\alpha^*\beta-\alpha\beta^*|
  &= \bigl|(\alpha+\beta)(\alpha^*-\beta^*)-\bigl(|\alpha|-|\beta|\bigr)\bigl(
   |\alpha|+|\beta|\bigr)\bigr|\\
  &\leq \underbrace{|\alpha+\beta|}_{\leq\,|\alpha|+|\beta|}|\alpha-\beta|+
   \underbrace{\bigl||\alpha|-|\beta|\bigr|}_{\leq\,|\alpha-\beta|}\bigl(|
   \alpha|+|\beta|\bigr)
   \leq 2\bigl(|\alpha|+|\beta|\bigr)\,|\alpha-\beta| .
\end{align*}
Then, from \eqref{L16:eq:bound1},
\begin{align*}
  \bigl\||\alpha\rangle-|\beta\rangle\bigr\|^2
  &\leq |\alpha-\beta|^2+2\bigl(|\alpha|+|\beta|\bigr)|\alpha-\beta|
   = \bigl[\underbrace{|\alpha-\beta|}_{\leq\,|\alpha|+|\beta|}+2\bigl(|\alpha|+
   |\beta|\bigr)\bigr]\,|\alpha-\beta|\\
  &\leq 3\bigl(|\alpha|+|\beta|\bigr)\,|\alpha-\beta| . \qquad\qed
\end{align*}
This implies that as $\alpha$ goes to $\beta$ in the complex plane, the
associated coherent state $|\alpha\rangle$ converges to the coherent state
$|\beta\rangle$ ``in norm'' or, as it is also said, ``strongly''.

\section{Analyticity}\label{L16:sec:analyticity}
\origpage{24}
Let $|\psi\rangle$ be an arbitrary normalizable state,
\begin{equation}\label{L16:eq:normalizable}   
  \langle\psi|\psi\rangle < \infty ,
\end{equation}
and $|z\rangle$ a coherent state: $\ah|z\rangle=z|z\rangle$, $z\in\C$. Then
\begin{equation}\label{L16:eq:psiz}   
  \psi(z) = \langle z|\psi\rangle
\end{equation}
is \emph{bounded} and \emph{continuous}:
\begin{enumerate}[label=\arabic*)]
\item Schwarz's inequality, $|\langle\phi|\psi\rangle|^2\leq\langle\phi|\phi
  \rangle\langle\psi|\psi\rangle$ for all $|\phi\rangle$, $|\psi\rangle$
  (proved in Lecture~17), implies that
  \begin{equation*}
    |\psi(z)| = |\langle z|\psi\rangle| \leq \underbrace{\sqrt{\langle z|z
    \rangle}}_{=\,1}\,\underbrace{\sqrt{\langle\psi|\psi\rangle}}_{=\,\||\psi
    \rangle\|} < \infty :
  \end{equation*}
  $\psi(z)$ is bounded.
\item By Schwarz's inequality and \eqref{L16:eq:bound},
  \begin{align*}
    |\psi(z_1)-\psi(z_2)| &= \bigl|\bigl(\langle z_1|-\langle z_2|\bigr)|\psi
    \rangle\bigr| \leq \bigl\||z_1\rangle-|z_2\rangle\bigr\|\,\||\psi\rangle\|\\
    &\leq \bigl\{3(|z_1|+|z_2|)\,|z_1-z_2|\bigr\}^{1/2}\,\||\psi\rangle\| ,
  \end{align*}
  so that $|\psi(z_1)-\psi(z_2)|\to0$ when $|z_1-z_2|\to0$: $\psi(z)$ is
  continuous.
\end{enumerate}
\origpage{25}
More than this, $e^{|z|^2/2}\psi(z)$ is an \emph{entire} function (that is,
holomorphic on the whole complex plane) of the variable $z^*$. Indeed, since
\begin{equation*}
  |z\rangle = e^{-|z|^2/2}\sum_{n=0}^{\infty}\frac{z^n}{\sqrt{n!}}\,|n\rangle
  \qquad\Longrightarrow\qquad
  \psi(z) = e^{-|z|^2/2}\sum_{n=0}^{\infty}\frac{(z^*)^n}{\sqrt{n!}}\,\langle n
  |\psi\rangle ,
\end{equation*}
we have
\begin{equation*}
  |\psi(z)| \leq e^{-|z|^2/2}\sum_{n=0}^{\infty}\frac{|z|^n}{\sqrt{n!}}\,
  \underbrace{|\langle n|\psi\rangle|}_{\leq\,\||\psi\rangle\|}
  \leq e^{-|z|^2/2}\,\||\psi\rangle\|\sum_{n=0}^{\infty}\frac{|z|^n}{\sqrt{
  n!}} .
\end{equation*}
The series $\sum_n|z|^n/\sqrt{n!}$ is absolutely convergent, because the
ratio of the $n$th term to the $(n-1)$th term goes to zero as $|z|/\sqrt n$:
\begin{equation*}
  \frac{|z|^n}{\sqrt{n!}}\,\frac{\sqrt{(n-1)!}}{|z|^{n-1}} = \frac{|z|}{\sqrt
  n} \xrightarrow[n\to\infty]{} 0 .
\end{equation*}
\origpage{26}
This implies that the function defined by
\begin{equation}\label{L16:eq:F}   
  F_\psi(z^*) \equiv e^{|z|^2/2}\,\psi(z) = \sum_{n=0}^{\infty}\frac{(z^*)^n}{
  \sqrt{n!}}\,\langle n|\psi\rangle
\end{equation}
is an entire function of $z^*$ for each normed state vector $|\psi\rangle$:
it is a power series in $z^*$ that converges in the whole complex plane. So:
\begin{equation}\label{L16:eq:psiF}
  \psi(z) = e^{-|z|^2/2}\,F_\psi(z^*) .
\end{equation}
For example, for the number state $|n\rangle$ and for the coherent state
$|\beta\rangle$,
\begin{equation*}
  F_n(z^*) = \frac{(z^*)^n}{\sqrt{n!}} , \qquad
  F_\beta(z^*) = e^{-|\beta|^2/2}\,e^{\beta z^*} .
\end{equation*}
The functions $F_\psi$ form a Hilbert space of entire
functions, introduced by Bargmann \citep{Bargmann1961}, in which $\ad$ acts
as multiplication by $z^*$ and $\ah$ as $\partial/\partial z^*$
(\cref{L16:ex:bargmann}).

\begin{quote}
\textsc{Assignment.} Is the function $g(z,z^*)=e^{-|z|^2/2}$ analytic?
\emph{No!} Let $z=x+iy$, so that $|z|^2=x^2+y^2$. Then $g=e^{-(x^2+y^2)/2}$,
and the Cauchy--Riemann conditions fail.
\end{quote}
The details are in \cref{L16:ex:bargmann}. The prefactor $e^{-|z|^2/2}$ in
\eqref{L16:eq:psiF} is therefore the only non-analytic part of $\psi(z)$:
all the information on $|\psi\rangle$ is in the entire function
$F_\psi(z^*)$.

\section{Exercises}\label{L16:sec:exercises}
\ifsolutions
Solutions are given in \cref{L16:sec:solutions}.
\fi

\begin{exercise}[The displacement operator]\label{L16:ex:displace}
\begin{enumerate}[label=(\alph*)]
\item Prove items~1 and~2 of the assignment of
  \cref{L16:sec:properties}.
\item Deduce from \eqref{L16:eq:compose} that $\hat D(\alpha)|\beta\rangle=
  e^{(\alpha\beta^*-\alpha^*\beta)/2}\,|\alpha+\beta\rangle$.
\end{enumerate}
\end{exercise}

\begin{exercise}[Trace orthogonality of the displacement operators]
\label{L16:ex:trace}
Prove \eqref{L16:eq:trace} by the third method: show first that
$\hat D(\alpha)\hat D^\dagger(\beta)=e^{(\alpha^*\beta-\alpha\beta^*)/2}\,\hat
D(\alpha-\beta)$, then compute $\operatorname{Tr}\hat D(\gamma)$ with the
resolution of the identity \eqref{L16:eq:complete} and the overlap
\eqref{L16:eq:overlap}.
\end{exercise}

\begin{exercise}[Moments]\label{L16:ex:moments}
\begin{enumerate}[label=(\alph*)]
\item Show that the variance of the photon number in $|\alpha\rangle$ is
  $\langle\hat n^2\rangle-\langle\hat n\rangle^2=|\alpha|^2$.
\item Show that $\langle\hat Q\rangle=\bar Q$ and $\langle\hat P\rangle=
  \bar P$, with $\bar Q$, $\bar P$ given by \eqref{L16:eq:QPbar}, and that
  $\Delta Q\,\Delta P=\hbar/2$: coherent states are minimum-uncertainty
  states, with the same uncertainties as the vacuum.
\end{enumerate}
\end{exercise}

\begin{exercise}[Time evolution]\label{L16:ex:time}
Show that, under the Hamiltonian \eqref{L16:eq:H},
\begin{equation*}
  e^{-i\hat Ht/\hbar}|\alpha\rangle = e^{-i\omega t/2}\,|\alpha e^{-i\omega t}
  \rangle :
\end{equation*}
a coherent state remains coherent. Deduce that $\langle\hat Q\rangle(t)$ and $\langle\hat P
\rangle(t)$ follow the classical trajectory of the oscillator.
\end{exercise}

\begin{exercise}[Bargmann functions]\label{L16:ex:bargmann}
\begin{enumerate}[label=(\alph*)]
\item Show that $g(z,z^*)=e^{-|z|^2/2}$ violates the Cauchy--Riemann
  conditions at every $z\neq0$, and that $\partial g/\partial z^*\neq0$.
\item Verify the expressions of $F_n(z^*)$ and $F_\beta(z^*)$ given after
  \eqref{L16:eq:psiF}.
\item Show that $\langle\psi|\psi\rangle=\pi^{-1}\int\dd^2z\,e^{-|z|^2}\,
  |F_\psi(z^*)|^2$.
\item Show that $F_{\ad\psi}(z^*)=z^*F_\psi(z^*)$ and $F_{\ah\psi}(z^*)=
  \partial F_\psi/\partial z^*$.
\end{enumerate}
\end{exercise}

\ifsolutions
\section{Solutions to the exercises}\label{L16:sec:solutions}

\paragraph{Exercise~\ref*{L16:ex:displace}.}
(a)~Let $\hat X=-(\alpha\ad-\alpha^*\ah)$, so that $\hat D^\dagger(\alpha)=
e^{\hat X}$ and $\hat D(\alpha)=e^{-\hat X}$. Then $[\hat X,\ah]=\alpha[\ah,
\ad]=\alpha$, a number, so all higher commutators vanish and the operator
expansion theorem gives $\hat D^\dagger\ah\hat D=\ah+\alpha$. Taking the
adjoint, $\hat D^\dagger\ad\hat D=\ad+\alpha^*$. For a product of powers,
insert $\hat D\hat D^\dagger=\Id$ between the factors:
\begin{align*}
  \hat D^\dagger\,\ah^{k_1}(\ad)^{l_1}\ah^{k_2}\cdots\hat D
  &= (\hat D^\dagger\ah\hat D)^{k_1}(\hat D^\dagger\ad\hat D)^{l_1}(\hat
    D^\dagger\ah\hat D)^{k_2}\cdots\\
  &= (\ah+\alpha)^{k_1}(\ad+\alpha^*)^{l_1}(\ah+\alpha)^{k_2}\cdots,
\end{align*}
and by linearity the result extends to any power series $f(\ah,\ad)$.
(b)~$\hat D(\alpha)|\beta\rangle=\hat D(\alpha)\hat D(\beta)|0\rangle=e^{(\alpha
\beta^*-\alpha^*\beta)/2}\hat D(\alpha+\beta)|0\rangle$.

\paragraph{Exercise~\ref*{L16:ex:trace}.}
By \eqref{L16:eq:unitary} and \eqref{L16:eq:compose} with $\beta\to-\beta$,
$\hat D(\alpha)\hat D^\dagger(\beta)=\hat D(\alpha)\hat D(-\beta)=e^{(\alpha^*
\beta-\alpha\beta^*)/2}\hat D(\alpha-\beta)$. Next, with
\eqref{L16:eq:complete} and \cref{L16:ex:displace}(b),
\begin{align*}
  \operatorname{Tr}\hat D(\gamma) &= \frac1\pi\int\dd^2\xi\;\langle\xi|\hat
  D(\gamma)|\xi\rangle
  = \frac1\pi\int\dd^2\xi\;e^{(\gamma\xi^*-\gamma^*\xi)/2}\,\langle\xi|\gamma+
    \xi\rangle\\
  &= \frac{e^{-|\gamma|^2/2}}{\pi}\int\dd^2\xi\;e^{\gamma\xi^*-\gamma^*\xi} ,
\end{align*}
where \eqref{L16:eq:overlap} gave $\langle\xi|\gamma+\xi\rangle=e^{-|\gamma|^2/2}
e^{(\gamma\xi^*-\gamma^*\xi)/2}$. With $\xi=x+iy$ and $\gamma=a+ib$,
$\gamma\xi^*-\gamma^*\xi=2i(bx-ay)$, and
\begin{equation*}
  \int\dd x\,\dd y\;e^{2i(bx-ay)} = (2\pi)^2\,\delta(2b)\,\delta(2a) = \pi^2
  \delta(a)\,\delta(b) .
\end{equation*}
Hence $\operatorname{Tr}\hat D(\gamma)=\pi\,\delta^{(2)}(\gamma)$ (the factor
$e^{-|\gamma|^2/2}$ equals~1 on the support of the $\delta$ function), and
$\operatorname{Tr}\{\hat D(\alpha)\hat D^\dagger(\beta)\}=e^{(\alpha^*\beta-
\alpha\beta^*)/2}\pi\,\delta^{(2)}(\alpha-\beta)=\pi\,\delta^{(2)}(\alpha-
\beta)$, because the phase factor equals~1 at $\alpha=\beta$. This is the
analogue of the orthogonality of the Weyl operators of Lecture~15.

\paragraph{Exercise~\ref*{L16:ex:moments}.}
(a)~$\hat n^2=\ad\ah\ad\ah=(\ad)^2\ah^2+\ad\ah$, so $\langle\hat n^2\rangle=|
\alpha|^4+|\alpha|^2$ and the variance is $|\alpha|^2$.
(b)~$\hat Q=q_0(\ah+\ad)/\sqrt2$ and $\hat P=p_0(\ah-\ad)/(i\sqrt2)$ give
$\langle\hat Q\rangle=\sqrt2\,q_0\operatorname{Re}\alpha$ and $\langle\hat P
\rangle=\sqrt2\,p_0\operatorname{Im}\alpha$. Moreover $\langle(\ah+\ad)^2
\rangle=\alpha^2+\alpha^{*2}+2|\alpha|^2+1=(2\operatorname{Re}\alpha)^2+1$, so
that $(\Delta Q)^2=q_0^2/2$; similarly $(\Delta P)^2=p_0^2/2$, and $\Delta Q
\,\Delta P=q_0p_0/2=\hbar/2$.

\paragraph{Exercise~\ref*{L16:ex:time}.}
From \eqref{L16:eq:coherent} and $\hat H|n\rangle=\hbar\omega(n+\frac12)|n
\rangle$,
\begin{equation*}
  e^{-i\hat Ht/\hbar}|\alpha\rangle = e^{-i\omega t/2}\,e^{-|\alpha|^2/2}\sum_n
  \frac{(\alpha e^{-i\omega t})^n}{\sqrt{n!}}\,|n\rangle = e^{-i\omega t/2}\,
  |\alpha e^{-i\omega t}\rangle ,
\end{equation*}
since $|\alpha e^{-i\omega t}|=|\alpha|$. With $\alpha=|\alpha|e^{i\varphi}$,
\cref{L16:ex:moments} gives $\langle\hat Q\rangle(t)=\sqrt2\,q_0|\alpha|\cos(
\omega t-\varphi)$ and $\langle\hat P\rangle(t)=-\sqrt2\,p_0|\alpha|\sin(\omega
t-\varphi)=m\,\dd\langle\hat Q\rangle/\dd t$: the classical motion, with
amplitude $\sqrt2\,q_0|\alpha|$. This is the property that led
Schr\"odinger to these states \citep{Schrodinger1926}.

\paragraph{Exercise~\ref*{L16:ex:bargmann}.}
(a)~$g=u+iv$ with $u=e^{-(x^2+y^2)/2}$ and $v=0$. The Cauchy--Riemann
conditions $\partial_xu=\partial_yv$, $\partial_yu=-\partial_xv$ would require
$xu=0$ and $yu=0$, which fail for $z\neq0$. Equivalently, with $|z|^2=zz^*$,
$\partial g/\partial z^*=-\frac z2\,g\neq0$: $g$ depends on $z^*$ and is not
holomorphic.
(b)~$\langle n|n'\rangle=\delta_{nn'}$ in \eqref{L16:eq:F} gives $F_n$. For
$|\beta\rangle$, $\langle n|\beta\rangle=e^{-|\beta|^2/2}\beta^n/\sqrt{n!}$, and
the series sums to $e^{-|\beta|^2/2}e^{\beta z^*}$.
(c)~Insert \eqref{L16:eq:complete}: $\langle\psi|\psi\rangle=\pi^{-1}\int\dd^2z
\,|\langle z|\psi\rangle|^2$, and use \eqref{L16:eq:psiF}.
(d)~$\langle n|\ad\psi\rangle=\sqrt n\,\langle n-1|\psi\rangle$, so
$F_{\ad\psi}=\sum_n(z^*)^n\sqrt n\,\langle n-1|\psi\rangle/\sqrt{n!}=z^*\sum_m
(z^*)^m\langle m|\psi\rangle/\sqrt{m!}$. Similarly $\langle n|\ah\psi\rangle=
\sqrt{n+1}\,\langle n+1|\psi\rangle$ gives $F_{\ah\psi}=\partial F_\psi/
\partial z^*$. Note that $[\partial/\partial z^*,z^*]=1$, as it must be.
\fi

%
%
%
%
\lecture{17}{Coherent States~II}
\renewcommand{\origprefix}{CO}    

\begin{lecturesummary}
The coherent states are overcomplete: although any finite set of them is
linearly independent, the zero vector can be written in infinitely many
ways as a continuous superposition of coherent states. We show that, nevertheless, the representation of a
state by the entire function $F_\psi(z^*)$ of Lecture~16 is unique, and we
find the integral transform that reproduces it. We then turn to operators:
the coherent-state matrix elements $\langle\alpha|\hat A|\beta\rangle$ define an
entire function of two variables, so that the diagonal elements $\langle
\alpha|\hat A|\alpha\rangle$ alone determine $\hat A$ completely. We give an
explicit reconstruction formula, which shows that $\langle\alpha|\hat A|\alpha
\rangle$ is the normally ordered symbol of $\hat A$. Along the way we prove
the Schwarz inequality and, in an addendum, the product rule for the
exponential of a derivation.
\end{lecturesummary}

\lecturetoc

\section{Results from Lecture 16}\label{L17:sec:recap}
The coherent states $|\alpha\rangle$, $\alpha\in\C$, are the normalized
eigenstates of $\ah$,
\begin{equation}\label{L17:eq:coherent}
  |\alpha\rangle = e^{-|\alpha|^2/2}\sum_{n=0}^{\infty}\frac{\alpha^n}{\sqrt{
  n!}}\,|n\rangle = e^{-|\alpha|^2/2}\,e^{\alpha\ad}|0\rangle ,
\end{equation}
with overlaps
\begin{equation}\label{L17:eq:overlap}   
  \langle\beta|\alpha\rangle = \exp\Bigl(-\frac{|\alpha-\beta|^2}{2}\Bigr)\exp
  \Bigl(\frac{\alpha\beta^*-\alpha^*\beta}{2}\Bigr)
  = \exp\Bigl(-\frac{|\alpha|^2}{2}-\frac{|\beta|^2}{2}+\beta^*\alpha\Bigr) ,
\end{equation}
and they resolve the identity,
\begin{equation}\label{L17:eq:complete}   
  \frac1\pi\int_{\R^2}\dd^2\alpha\;|\alpha\rangle\langle\alpha| = \Id ,
  \qquad \dd^2\alpha = \dd x\,\dd y , \quad \alpha = x+iy .
\end{equation}
Every state $|\psi\rangle$ is represented by the function $\psi(z)=\langle z|
\psi\rangle=e^{-|z|^2/2}F_\psi(z^*)$, where
\begin{equation}\label{L17:eq:F}   
  F_\psi(z^*) = \sum_{n=0}^{\infty}\frac{(z^*)^n}{\sqrt{n!}}\,\langle n|\psi
  \rangle
\end{equation}
is an entire function of $z^*$. Finally, $|0\rangle\langle0|=\no{e^{-\ad\ah}}$.

\section{Coherent states are not linearly independent}
\label{L17:sec:dependence}
\origpage{27}
From \eqref{L17:eq:overlap} and \eqref{L17:eq:complete} it follows that
\begin{equation*}
  |\alpha\rangle = \Id\,|\alpha\rangle = \frac1\pi\int_{\R^2}\dd^2\beta\;|\beta
  \rangle\langle\beta|\alpha\rangle
  = \frac1\pi\int_{\R^2}|\beta\rangle\,e^{-|\alpha-\beta|^2/2}\,e^{(\alpha
    \beta^*-\alpha^*\beta)/2}\,\dd^2\beta .
\end{equation*}
This expression is \emph{not} unique, because also
\begin{equation*}
  |\alpha\rangle = \int_{\R^2}|\beta\rangle\,\delta^{(2)}(\alpha-\beta)\,\dd^2
  \beta .
\end{equation*}
Therefore
\begin{equation*}
  0 = |\alpha\rangle-|\alpha\rangle = \int_{\R^2}|\beta\rangle\Bigl\{\frac{e^{-|
  \alpha-\beta|^2/2}}{\pi}\,e^{(\alpha\beta^*-\alpha^*\beta)/2}-\delta^{(2)}(
  \alpha-\beta)\Bigr\}\,\dd^2\beta ,
\end{equation*}
and we have found infinitely many (depending on $\alpha$) representations of
$0$.
\origpage{28}
In other words,
\begin{equation}\label{L17:eq:null}   
  \int_{\R^2}|\beta\rangle\,f(\alpha,\beta)\,\dd^2\beta = 0
  \qquad\text{for}\qquad
  f(\alpha,\beta) = \frac{e^{-|\alpha-\beta|^2/2}}{\pi}\,e^{(\alpha\beta^*-
  \alpha^*\beta)/2}-\delta^{(2)}(\alpha-\beta) .
\end{equation}
That is, the coherent states are \emph{not} linearly independent.

This is not true for orthogonal bases. For example, for the eigenstates
$|q\rangle$ of the position operator $\hat Q$,
\begin{equation*}
  \hat Q|q\rangle = q|q\rangle , \qquad q\in\R , \qquad \langle q|q'\rangle =
  \delta(q-q') ,
\end{equation*}
there does not exist a function $f(q)\neq0$ such that
\begin{equation*}
  \int_{\R}|q\rangle f(q)\,\dd q = 0 .
\end{equation*}
\paragraph{Proof.}
Multiplying from the left by $\langle q'|$,
\begin{equation*}
  \int_{\R}\underbrace{\langle q'|q\rangle}_{=\,\delta(q'-q)}f(q)\,\dd q = 0
  \qquad\Longleftrightarrow\qquad f(q') = 0 . \qquad\qed
\end{equation*}
\subsection{Finite versus infinite superpositions}\label{L17:sec:finite}
Equation \eqref{L17:eq:null} seems to contradict a property that we prove
below: any \emph{finite} set of distinct coherent states is linearly
independent. There is no contradiction, because in an infinite-dimensional
space \enquote{linearly independent} can mean two different things:
\begin{enumerate}[label=(\roman*)]
\item no \emph{finite} nontrivial linear combination of the vectors
  vanishes;
\item no \emph{infinite} nontrivial linear combination vanishes either,
  whether an infinite series or an integral such as \eqref{L17:eq:null}.
\end{enumerate}
Property (ii) is stronger than (i). Orthonormal sets, like the states $|q
\rangle$ above or the number states $|n\rangle$, have both properties.
Coherent states have (i) but not (ii).

\paragraph{Finite sets of coherent states are linearly independent.}
Let $\beta_1,\dots,\beta_N$ be distinct complex numbers. Then
\begin{equation}\label{L17:eq:finite}
  \sum_{j=1}^{N}c_j|\beta_j\rangle = 0
  \qquad\Longrightarrow\qquad
  c_1 = c_2 = \cdots = c_N = 0 ,
\end{equation}
that is, no coherent state is a finite linear combination of other
coherent states. To prove it, we represent both sides of
\eqref{L17:eq:finite} by their entire functions \eqref{L17:eq:F}. The map
$|\psi\rangle\mapsto F_\psi$ is linear, and for a coherent state $F_\beta(z^*)=
e^{-|\beta|^2/2}e^{\beta z^*}$ (Lecture~16). Writing $w=z^*$ and $d_j=c_j\,e^{-|
\beta_j|^2/2}$, the left-hand side of \eqref{L17:eq:finite} becomes
\begin{equation*}
  \sum_{j=1}^{N}d_j\,e^{\beta_jw} = 0 \qquad\text{for every } w\in\C .
\end{equation*}
Differentiating $k$ times with respect to $w$ and setting $w=0$, we obtain
the $N$ linear equations
\begin{equation*}
  \sum_{j=1}^{N}\beta_j^k\,d_j = 0 , \qquad k = 0,1,\dots,N-1 .
\end{equation*}
Their coefficient matrix $(\beta_j^k)$ is a Vandermonde matrix, whose
determinant
\begin{equation*}
  \det\bigl(\beta_j^k\bigr) = \prod_{1\leq i<j\leq N}(\beta_j-\beta_i)
\end{equation*}
is different from zero, because the $\beta_j$ are distinct. Hence all
$d_j=0$, and therefore all $c_j=0$. The argument works because there are as
many equations as unknowns; with infinitely many unknown coefficients it
breaks down.

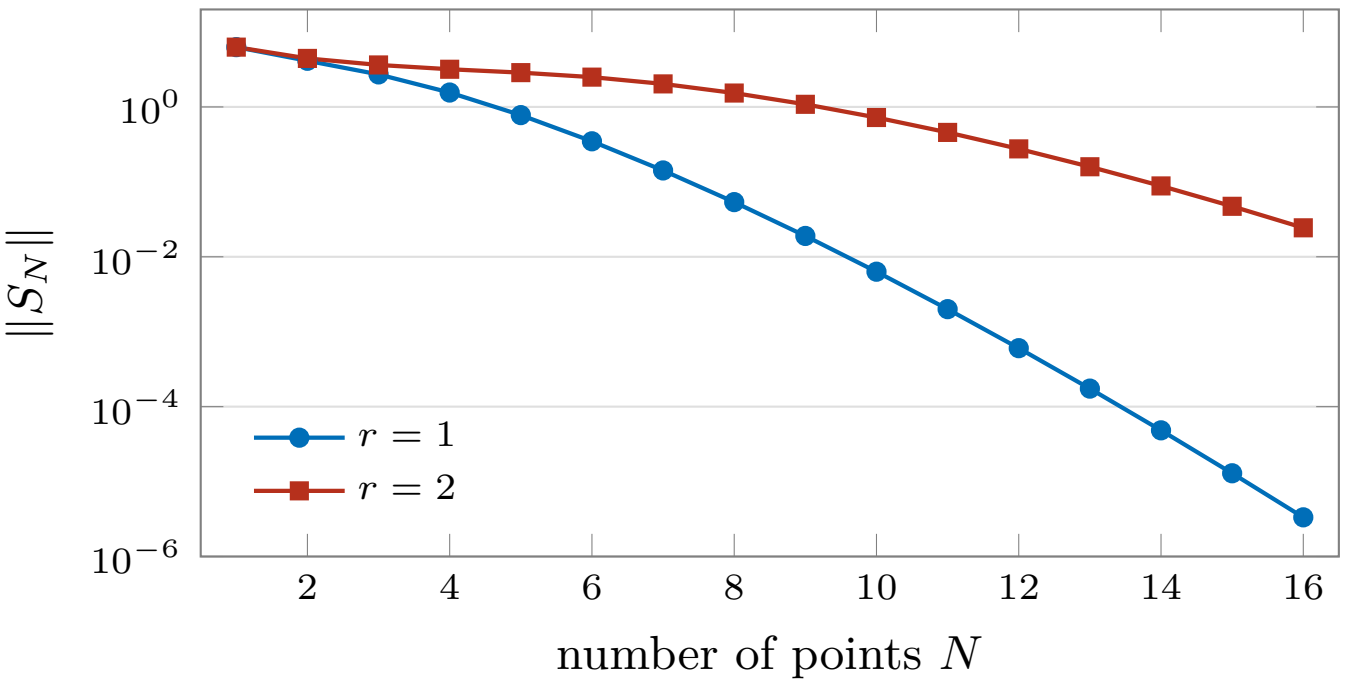
\begin{figure}[t]
\centering
\begin{tikzpicture}
\begin{semilogyaxis}[
    width=0.72\linewidth, height=5.2cm,
    xlabel={number of points $N$}, ylabel={$\|S_N\|$},
    xmin=0.5, xmax=16.5, ymin=1e-6, ymax=20,
    xtick={2,4,...,16}, ytick={1e-6,1e-4,1e-2,1},
    every axis label/.style={font=\small}, ticklabel style={font=\scriptsize},
    axis line style={gray}, tick style={gray},
    ymajorgrids, grid style={gray!25},
    legend style={font=\scriptsize, draw=none, fill=none,
      at={(0.03,0.05)}, anchor=south west}]
  \addplot[NavyBlue, thick, mark=*, mark size=1.5pt] coordinates {
    (1,6.283) (2,4.131) (3,2.717) (4,1.557) (5,0.7779) (6,0.3479) (7,0.142)
    (8,0.05368) (9,0.01898) (10,0.006326) (11,0.002001) (12,0.0006032)
    (13,0.0001741) (14,4.829e-05) (15,1.291e-05) (16,3.333e-06)};
  \addlegendentry{$r=1$}
  \addplot[BrickRed, thick, mark=square*, mark size=1.4pt] coordinates {
    (1,6.283) (2,4.442) (3,3.634) (4,3.184) (5,2.87) (6,2.499) (7,2.03)
    (8,1.533) (9,1.084) (10,0.7227) (11,0.4571) (12,0.2756) (13,0.1591)
    (14,0.08828) (15,0.04719) (16,0.02437)};
  \addlegendentry{$r=2$}
\end{semilogyaxis}
\end{tikzpicture}
\caption{Norm of the Riemann sum \eqref{L17:eq:SN} of $N$ coherent states on a
circle of radius $r$. It is never zero, because finitely many coherent
states are linearly independent, but it tends to zero faster than
exponentially, because the integral \eqref{L17:eq:circle} vanishes. On a
larger circle more points are needed before the decay sets in, since the
relevant number states are those with $n\approx r^2$.}
\label{L17:fig:SN}
\end{figure}

\paragraph{Why an integral can vanish nevertheless.}
An integral is a limit of finite sums, and a sequence of nonzero vectors
can converge to the zero vector, just as $1/N\neq0$ for every $N$ while $1/N
\to0$. A simple example uses the coherent states on a circle of radius $r>0$
in the complex plane. For every $r$,
\begin{equation}\label{L17:eq:circle}
  \int_0^{2\pi}e^{i\theta}\,|re^{i\theta}\rangle\,\dd\theta
  = e^{-r^2/2}\sum_{n=0}^{\infty}\frac{r^n}{\sqrt{n!}}\,|n\rangle\int_0^{2\pi}
  e^{i(n+1)\theta}\,\dd\theta = 0 ,
\end{equation}
because $n+1\geq1$; this is the case $n=1$ of \eqref{L17:eq:zero} below,
restricted to a single circle. Now replace the integral by a Riemann sum
over $N$ equally spaced points $\theta_k=2\pi k/N$. Since $\frac1N\sum_ke^{i(n+1)
\theta_k}$ equals $1$ if $n+1$ is a multiple of $N$, and $0$ otherwise,
\begin{equation}\label{L17:eq:SN}
  S_N \equiv \frac{2\pi}{N}\sum_{k=0}^{N-1}e^{i\theta_k}\,|re^{i\theta_k}\rangle
  = 2\pi\,e^{-r^2/2}\sum_{m=1}^{\infty}\frac{r^{mN-1}}{\sqrt{(mN-1)!}}\,|mN-1
  \rangle .
\end{equation}
In agreement with \eqref{L17:eq:finite}, $S_N\neq0$ for every $N$: its
component along $|N-1\rangle$ does not vanish. But its norm,
\begin{equation}\label{L17:eq:SNnorm}
  \|S_N\| \simeq 2\pi\,e^{-r^2/2}\,\frac{r^{N-1}}{\sqrt{(N-1)!}}
  \qquad (N\to\infty) ,
\end{equation}
goes to zero faster than exponentially (\cref{L17:fig:SN}). Every finite
superposition is different from zero, and their limit, the integral
\eqref{L17:eq:circle}, is the zero vector. Finite sets of coherent states
come close to being dependent: for $N$ coherent states equally spaced on the
unit circle, the smallest eigenvalue of the overlap matrix $\langle\beta_i|\beta_j
\rangle$ is $0.56$ for $N=3$, $0.018$ for $N=6$ and $10^{-5}$ for $N=10$.

\paragraph{Why orthonormal bases behave differently.}
For the states $|q\rangle$, the scalar product with $\langle q'|$ picks out a
single coefficient, because $\langle q'|q\rangle=\delta(q'-q)$. For coherent states
the overlap \eqref{L17:eq:overlap} is not a delta function but a smooth
Gaussian, $|\langle\beta'|\beta\rangle|=e^{-|\beta-\beta'|^2/2}$. The scalar product of
\eqref{L17:eq:null} with $\langle\beta'|$ therefore mixes all the coefficients
$f(\alpha,\beta)$, and nothing forces them to vanish.

\paragraph{Too many states: overcompleteness.}
The space has a countable basis $\{|n\rangle\}$, while the coherent states form
a two-parameter continuum. In fact, far fewer of them are already
complete. Let $\alpha_1,\alpha_2,\dots$ be infinitely many distinct points of a
bounded region of the complex plane, for instance of a circle; they have
an accumulation point. If $\langle\alpha_j|\psi\rangle=e^{-|\alpha_j|^2/2}F_\psi(\alpha_j^*)=
0$ for all $j$, the entire function $F_\psi$ vanishes on a set with an
accumulation point, hence everywhere, by the identity theorem for analytic
functions; then all $\langle n|\psi\rangle=0$, and $|\psi\rangle=0$. Since no
nonzero state is orthogonal to all the $|\alpha_j\rangle$, these countably many
coherent states already span a dense subspace. The whole family is
\emph{overcomplete}: it contains many more vectors than are needed, and the
excess shows up as the linear relations \eqref{L17:eq:null}.

In finite dimension the same phenomenon appears already for finite sets.
The three \enquote{trine} unit vectors of the plane at $120^\circ$ from each
other (Lecture~21) are pairwise independent, satisfy $|e_1\rangle+|e_2\rangle+|e_3
\rangle=0$, and still resolve the identity, $\frac23\sum_j|e_j\rangle\langle e_j|=\Id$,
just as the coherent states do in \eqref{L17:eq:complete}. In infinite
dimension the excess can never show up in a finite set of coherent states,
only in infinite superpositions.

\section{More representations of zero}\label{L17:sec:zero}
\origpage{29}
\begin{quote}
\textsc{Assignment.} Show that, for any regular function $g(|\alpha|)$,
\begin{equation}\label{L17:eq:zero}   
  \int_{\R^2}g(|\alpha|)\,\alpha^n\,|\alpha\rangle\,\dd^2\alpha = 0 ,
  \qquad n=1,2,3,\dots
\end{equation}
\end{quote}
First calculate, with $g=1$,
\begin{equation*}
  \int_{\R^2}\alpha^n|\alpha\rangle\,\dd^2\alpha = \sum_{k=0}^{\infty}\frac{|k
  \rangle}{\sqrt{k!}}\int_{\R^2}e^{-|\alpha|^2/2}\,\alpha^{n+k}\,\dd^2\alpha .
\end{equation*}
We change to polar coordinates: $\alpha\to r\,e^{i\theta}$, $\dd^2\alpha\to r\,
\dd r\,\dd\theta$, with $0\leq r<\infty$ and $0\leq\theta<2\pi$. Then
\begin{align*}
  \int_{\R^2}e^{-|\alpha|^2/2}\,\alpha^{n+k}\,\dd^2\alpha
  &= \int_0^\infty\dd r\,r\int_0^{2\pi}\dd\theta\;e^{-r^2/2}\,r^{n+k}\,e^{i(n+
    k)\theta}\\
  &= \int_0^\infty\dd r\;r^{n+k+1}e^{-r^2/2}\underbrace{\int_0^{2\pi}e^{i(n+k)
    \theta}\,\dd\theta}_{=\,0\;\forall k,\text{ because }n\geq1} = 0 .
\end{align*}
The radial integral is finite \citep[3.461]{GradshteynRyzhik2007}:
\begin{equation*}
  \int_0^\infty\dd r\;r^{n+k+1}e^{-r^2/2} =
  \begin{cases}
    \sqrt{\pi/2}\;(n+k)!! & \text{if } n+k+1 \text{ is even},\\[2pt]
    \bigl(\frac{n+k}{2}\bigr)!\;2^{(n+k)/2} & \text{if } n+k+1 \text{ is
    odd}.
  \end{cases}
\end{equation*}
\origpage{30}
From this it follows that \eqref{L17:eq:zero} holds for any function $g(r)$
such that
\begin{equation*}
  \int_0^\infty\dd r\;r^{n+k+1}\,|g(r)|\,e^{-r^2/2} < \infty ,
\end{equation*}
because the angular integral vanishes regardless of the radial factor.

What about $\int_{\R^2}(\alpha^*)^n|\alpha\rangle\,\dd^2\alpha$? We proceed as
before:
\begin{equation*}
  \int_{\R^2}(\alpha^*)^n|\alpha\rangle\,\dd^2\alpha = \sum_{k=0}^{\infty}\frac{
  |k\rangle}{\sqrt{k!}}\int_{\R^2}e^{-|\alpha|^2/2}\,(\alpha^*)^n\alpha^k\,\dd^2
  \alpha .
\end{equation*}
With $\alpha=r\,e^{i\theta}$, $\alpha^*=r\,e^{-i\theta}$ and $\dd^2\alpha\to r\,
\dd r\,\dd\theta$,
\begin{align*}
  \int_{\R^2}e^{-|\alpha|^2/2}(\alpha^*)^n\alpha^k\,\dd^2\alpha
  &= \int_0^\infty\dd r\;r^{n+k+1}e^{-r^2/2}\underbrace{\int_0^{2\pi}\dd\theta
    \;e^{i(k-n)\theta}}_{=\,2\pi\delta_{kn}}\\
  &= 2\pi\,\delta_{kn}\underbrace{\int_0^\infty\dd r\;r^{2n+1}e^{-r^2/2}}_{=\,
    2^n\,n!} .
\end{align*}
\origpage{31}
Hence
\begin{equation}\label{L17:eq:nonzero}
  \int_{\R^2}(\alpha^*)^n|\alpha\rangle\,\dd^2\alpha = \sum_{k=0}^{\infty}
  \frac{|k\rangle}{\sqrt{k!}}\,2\pi\,2^n n!\,\delta_{kn}
  = 2\pi\,2^n\sqrt{n!}\;|n\rangle \neq 0 .
\end{equation}
Therefore we \emph{cannot} add this function to our result
\eqref{L17:eq:zero}: powers of $\alpha$ integrate to zero, powers of
$\alpha^*$ do not.

Note that $\alpha$ and $\alpha^*$ are linearly independent functions of $(x,
y)$: with $\alpha=x+iy=\alpha(x,y)$ and $\alpha^*=x-iy=\alpha^*(x,y)$, the
Jacobian is
\begin{equation*}
  \begin{vmatrix}\dfrac{\partial\alpha}{\partial x} & \dfrac{\partial\alpha}{
  \partial y}\\[8pt] \dfrac{\partial\alpha^*}{\partial x} & \dfrac{\partial
  \alpha^*}{\partial y}\end{vmatrix}
  = \begin{vmatrix}1 & i\\ 1 & -i\end{vmatrix} = -2i \neq 0 .
\end{equation*}
This implies that the representation of the state vector $|\psi\rangle$ given
by the entire function $F_\psi(z^*)$ of \eqref{L17:eq:F} is actually unique as
a function of $z^*$ only. If instead we consider functions of \emph{both} $z$
and $z^*$, the representation is no longer unique: by \eqref{L17:eq:zero},
terms $g(|z|)\,z^n$ can be added at will.

\section{Uniqueness of the representation}\label{L17:sec:unique}
\origpage{32}
Another way to see the uniqueness of the representation $F_\psi(z^*)$ is the
following. With $\psi(z)=\langle z|\psi\rangle=e^{-|z|^2/2}F_\psi(z^*)$,
\begin{equation*}
  |\psi\rangle = \Id\,|\psi\rangle = \frac1\pi\int_{\R^2}|z\rangle\langle z|\psi
  \rangle\,\dd^2z ,
  \qquad \dd^2z = \dd x\,\dd y \quad\text{if}\quad z=x+iy ,
\end{equation*}
that is
\begin{equation}\label{L17:eq:psi-int}   
  |\psi\rangle = \frac1\pi\int_{\R^2}|z\rangle\,e^{-|z|^2/2}\,F_\psi(z^*)\,
  \dd^2z .
\end{equation}
If $F_\psi(z^*)$ can be found by \emph{inverting} \eqref{L17:eq:psi-int}, then
it must be unique. Multiplying \eqref{L17:eq:psi-int} from the left by
$\langle\alpha|$ and using $\langle\alpha|z\rangle=\exp(\alpha^*z-|\alpha|^2/2-
|z|^2/2)$,
\begin{equation*}
  \langle\alpha|\psi\rangle = \frac1\pi\int_{\R^2}\langle\alpha|z\rangle\,e^{-|
  z|^2/2}F_\psi(z^*)\,\dd^2z
  = \frac{e^{-|\alpha|^2/2}}{\pi}\int_{\R^2}e^{-|z|^2}\,e^{\alpha^*z}\,F_\psi(
    z^*)\,\dd^2z .
\end{equation*}
\origpage{33}
Since $F_\psi(z^*)$ is an entire function of $z^*$, that is, analytic over the
whole complex plane, it admits a convergent power-series expansion of the
form
\begin{equation}\label{L17:eq:series}   
  F_\psi(z^*) = \sum_{k=0}^{\infty}c_k\,(z^*)^k
\end{equation}
(by \eqref{L17:eq:F}, $c_k=\langle k|\psi\rangle/\sqrt{k!}$). This implies that
\begin{equation}\label{L17:eq:alpha-psi}   
\begin{split}
  \langle\alpha|\psi\rangle &= \frac{e^{-|\alpha|^2/2}}{\pi}\int_{\R^2}e^{-|z|^2}
  e^{\alpha^*z}\,F_\psi(z^*)\,\dd^2z\\
  &= \frac{e^{-|\alpha|^2/2}}{\pi}\sum_{k=0}^{\infty}c_k\int_{\R^2}e^{-|z|^2}
    e^{\alpha^*z}\,(z^*)^k\,\dd^2z .
\end{split}
\end{equation}
It is easy to calculate, with a real parameter $u$,
\begin{equation*}
  \int_{\R^2}e^{-|z|^2}e^{\alpha^*z}(z^*)^k\,\dd^2z = \frac{\partial^k}{
  \partial u^k}\int_{\R^2}e^{-|z|^2}e^{\alpha^*z}e^{uz^*}\,\dd^2z\,\Big|_{u=0}
  \qquad (u\in\R) .
\end{equation*}
\origpage{34}
With $z=x+iy$,
\begin{align*}
  \int_{\R^2}e^{-|z|^2}e^{\alpha^*z}e^{uz^*}\,\dd^2z
  &= \iint_{-\infty}^{\infty}e^{-x^2}e^{-y^2}e^{\alpha^*x}e^{i\alpha^*y}e^{ux}
   e^{-iuy}\,\dd x\,\dd y\\
  &= \int_{-\infty}^{\infty}e^{-x^2}e^{x(\alpha^*+u)}\,\dd x\int_{-\infty}^{
   \infty}e^{-y^2}e^{iy(\alpha^*-u)}\,\dd y .
\end{align*}
Using
\begin{equation*}
  \int_{-\infty}^{\infty}e^{-as^2}e^{bs}\,\dd s = \sqrt{\frac\pi a}\exp\Bigl(
  \frac{b^2}{4a}\Bigr) , \qquad \operatorname{Re}a>0 ,
\end{equation*}
we find
\begin{align*}
  &\frac{\partial^k}{\partial u^k}\Bigl\{\sqrt\pi\exp\Bigl[\frac{(\alpha^*+u)^2}
  {4}\Bigr]\sqrt\pi\exp\Bigl[-\frac{(\alpha^*-u)^2}{4}\Bigr]\Bigr\}_{u=0}\\
  &\qquad= \frac{\partial^k}{\partial u^k}\Bigl\{\pi\exp\Bigl[\frac{(\alpha^*)^2
   +u^2+2\alpha^*u-(\alpha^*)^2-u^2+2\alpha^*u}{4}\Bigr]\Bigr\}_{u=0}\\
  &\qquad= \frac{\partial^k}{\partial u^k}\bigl\{\pi\,e^{\alpha^*u}\bigr\}_{u=0}
   = \pi\,(\alpha^*)^k .
\end{align*}
Therefore
\begin{equation}\label{L17:eq:moment}   
  \frac1\pi\int_{\R^2}e^{-|z|^2}e^{\alpha^*z}(z^*)^k\,\dd^2z = (\alpha^*)^k .
\end{equation}
\origpage{35}
Substituting \eqref{L17:eq:moment} into \eqref{L17:eq:alpha-psi} we find
\begin{equation*}
  \langle\alpha|\psi\rangle = e^{-|\alpha|^2/2}\underbrace{\sum_{k=0}^{\infty}
  c_k(\alpha^*)^k}_{=\,F_\psi(\alpha^*)}
  \qquad\Longrightarrow\qquad
  F_\psi(\alpha^*) = e^{|\alpha|^2/2}\langle\alpha|\psi\rangle .
\end{equation*}
That is,
\begin{equation}\label{L17:eq:F-inverse}   
  F_\psi(\alpha^*) = e^{|\alpha|^2/2}\langle\alpha|\psi\rangle ,
\end{equation}
which coincides with \eqref{L17:eq:F}: $F_\psi$ is uniquely determined by
$|\psi\rangle$. It is interesting to note that, since
\begin{equation*}
  \langle\alpha|\psi\rangle = \frac{e^{-|\alpha|^2/2}}{\pi}\int_{\R^2}e^{-|z|^2}
  e^{\alpha^*z}F_\psi(z^*)\,\dd^2z ,
\end{equation*}
Eq.~\eqref{L17:eq:F-inverse} effectively establishes the transformation rule
\begin{equation}\label{L17:eq:kernel}   
  \frac1\pi\int_{\R^2}e^{-|z|^2+\alpha^*z}\,F_\psi(z^*)\,\dd^2z = F_\psi(
  \alpha^*) .
\end{equation}
In other words, \eqref{L17:eq:moment} implies that any entire function
$f(z^*)=\sum_kf_k(z^*)^k$ (for which the integral converges and can be done
term by term, as for every $F_\psi$) is an eigenfunction of the transform:
\begin{equation}\label{L17:eq:kernel2}   
  \frac1\pi\int_{\R^2}e^{-|z|^2}e^{\alpha^*z}f(z^*)\,\dd^2z = f(\alpha^*) .
\end{equation}
The function $e^{\alpha^*z}$ is the \emph{reproducing kernel} of Bargmann's
space of entire functions \citep{Bargmann1961}: it plays the role that
$\delta(q-q')$ plays for wave functions, with the difference that it is an
ordinary, smooth function. The transform kills instead every function of $z$
alone except its constant term (\cref{L17:ex:kernel}), in agreement with
\eqref{L17:eq:zero}.

\section{Representation of operators}\label{L17:sec:operators}
\origpage{36}
In principle, given an operator $\hat A$, we can always write
\begin{equation*}
  \hat A = \Id\,\hat A\,\Id = \frac{1}{\pi^2}\iint_{\R^2\times\R^2}\langle
  \alpha|\hat A|\beta\rangle\,|\alpha\rangle\langle\beta|\,\dd^2\alpha\,\dd^2
  \beta .
\end{equation*}
Again, this representation is not unique, because we can add, by
\eqref{L17:eq:zero} and its adjoint,
\begin{equation*}
  \iint_{\R^4}f(|\alpha|)\,g(|\beta|)\,\alpha^n(\beta^*)^m\,|\alpha\rangle
  \langle\beta|\,\dd^2\alpha\,\dd^2\beta = 0 ,
\end{equation*}
which holds as soon as $n\geq1$ or $m\geq1$.
For an operator of the form
\begin{equation*}
  \hat A = f(\ah,\ad) = f^{(N)}(\ah,\ad) ,
\end{equation*}
where $f^{(N)}$ is the \emph{normal-ordered} form (all $\ad$ to the left of
all $\ah$), it is clear that
\begin{equation*}
  \langle\alpha|f^{(N)}(\ah,\ad)|\alpha\rangle = f^{(N)}(\alpha,\alpha^*)
\end{equation*}
and
\begin{equation*}
  \langle\beta|f^{(N)}(\ah,\ad)|\alpha\rangle = f^{(N)}(\alpha,\beta^*)\,e^{-|
  \alpha-\beta|^2/2}\,e^{(\beta^*\alpha-\beta\alpha^*)/2} ,
\end{equation*}
because $\ah$ acts to the right on $|\alpha\rangle$ and $\ad$ to the left on
$\langle\beta|$.
\origpage{37}

Now we want to show that, in analogy with what we have seen for the states
$|\psi\rangle$, also an operator $\hat A$ can be represented in a
\emph{unique} way by an \emph{entire} function. We have
\begin{equation}\label{L17:eq:FA}   
\begin{aligned}
  \langle\alpha|\hat A|\beta\rangle &= \sum_{n,m}\langle\alpha|n\rangle\langle
   n|\hat A|m\rangle\langle m|\beta\rangle
   = e^{-|\alpha|^2/2}e^{-|\beta|^2/2}\underbrace{\sum_{n=0}^{\infty}\sum_{m=
   0}^{\infty}\frac{(\alpha^*)^n}{\sqrt{n!}}\,\frac{\beta^m}{\sqrt{m!}}\,\langle
   n|\hat A|m\rangle}_{\equiv\,F_A(\alpha^*,\beta)}\\
  &\equiv e^{-(|\alpha|^2+|\beta|^2)/2}\,F_A(\alpha^*,\beta) .
\end{aligned}
\end{equation}
$F_A(\alpha^*,\beta)$ is an entire function for any operator $\hat A$ such
that:
\begin{enumerate}[label=\arabic*)]
\item $\hat A$ is Hermitian, $\hat A=\hat A^\dagger$;
\item $\hat A$ is trace class, $\operatorname{Tr}\hat A<\infty$;
\item $\hat A$ is positive semidefinite: $\hat A|\lambda_i\rangle=\lambda_i|
  \lambda_i\rangle$ with $\lambda_i\geq0$.
\end{enumerate}
\paragraph{Proof.}
$\hat A=\sum_i\lambda_i|\lambda_i\rangle\langle\lambda_i|$, with $\langle
\lambda_i|\lambda_j\rangle=\delta_{ij}$, so that
\begin{equation*}
  \langle n|\hat A|m\rangle = \sum_i\lambda_i\langle n|\lambda_i\rangle\langle
  \lambda_i|m\rangle ,
\end{equation*}
so that
\begin{equation*}
  |\langle n|\hat A|m\rangle| \leq \sum_i\lambda_i\underbrace{|\langle n|
  \lambda_i\rangle|}_{\leq\,1}\underbrace{|\langle\lambda_i|m\rangle|}_{\leq\,
  1} \leq \sum_i\lambda_i = \operatorname{Tr}\hat A < \infty .
\end{equation*}
So the series $F_A(\alpha^*,\beta)$ is absolutely convergent for all $\alpha^*$,
$\beta$, because it is dominated by $\operatorname{Tr}\hat A\,\sum_n|\alpha|^n/
\sqrt{n!}\,\sum_m|\beta|^m/\sqrt{m!}$.
\begin{remark}
These three conditions, which characterize density operators up to
normalization, are sufficient but far from necessary. For any
\emph{bounded} operator $|\langle n|\hat A|m\rangle|\leq\|\hat A\|$, and the same
argument applies. Even unbounded operators such as $\ad\ah$ have entire
$F_A$: for any normally ordered $\hat A=f^{(N)}(\ah,\ad)$, the formulas above
give $F_A(\alpha^*,\beta)=f^{(N)}(\beta,\alpha^*)\,e^{\alpha^*\beta}$
(\cref{L17:ex:symbols}).
\end{remark}

\section{The Schwarz inequality}\label{L17:sec:schwarz}
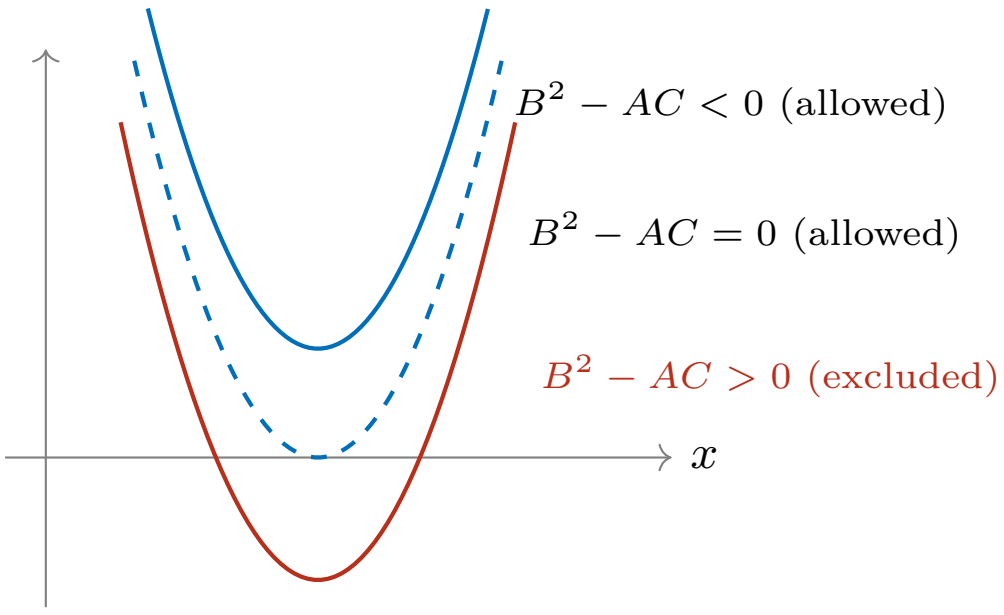
\begin{figure}[t]
\centering
\begin{tikzpicture}[scale=0.9]
  \draw[->, gray] (-0.3,0) -- (4.6,0) node[right, black] {\small $x$};
  \draw[->, gray] (0,-1.1) -- (0,3.0);
  \draw[NavyBlue, thick, domain=0.75:3.25, samples=60]
    plot (\x, {1.6*(\x-2)^2+0.8});
  \draw[NavyBlue, thick, dashed, domain=0.65:3.35, samples=60]
    plot (\x, {1.6*(\x-2)^2});
  \draw[BrickRed, thick, domain=0.55:3.45, samples=60]
    plot (\x, {1.6*(\x-2)^2-0.9});
  \node[font=\scriptsize, anchor=west] at (3.3,2.6)
    {$B^2-AC<0$ (allowed)};
  \node[font=\scriptsize, anchor=west] at (3.4,1.65)
    {$B^2-AC=0$ (allowed)};
  \node[font=\scriptsize, anchor=west, BrickRed] at (3.5,0.6)
    {$B^2-AC>0$ (excluded)};
\end{tikzpicture}
\caption{The three possible positions of the parabola $A-2xB+x^2C$ (after
the sketch in the notes). Since $\||u\rangle-xz|v\rangle\|^2\geq0$, only the
first two are allowed.}
\label{L17:fig:parabola}
\end{figure}

\origpage{38}
When writing $|\langle n|\lambda_i\rangle|\leq1$ we have used the
\emph{Schwarz inequality}
\begin{equation}\label{L17:eq:schwarz}   
  |\langle u|v\rangle| \leq \|u\|\,\|v\| , \qquad\text{where}\quad \|u\|^2 =
  \langle u|u\rangle .
\end{equation}
\paragraph{Proof.}
Let
\begin{equation*}
  A = \|u\|^2 , \qquad B = |\langle u|v\rangle| \neq 0 , \qquad C = \|v\|^2
\end{equation*}
(if $\langle u|v\rangle=0$ there is nothing to prove), and let $x\in\R$. We
can always write
\begin{equation*}
  \langle u|v\rangle = |\langle u|v\rangle|\,\frac{1}{|\langle u|v\rangle|/
  \langle u|v\rangle} \equiv B\,\frac1z ,
  \qquad\text{with}\quad |z| = 1 ,
\end{equation*}
so that
\begin{equation*}
  B = z\langle u|v\rangle \geq 0 \qquad\Longrightarrow\qquad B^* = z^*\langle
  v|u\rangle = B .
\end{equation*}
Next, calculate the non-negative quantity
\begin{align*}
  \bigl\||u\rangle-xz|v\rangle\bigr\|^2 &= \bigl(\langle u|-xz^*\langle v|
   \bigr)\bigl(|u\rangle-xz|v\rangle\bigr)\\
  &= \underbrace{\langle u|u\rangle}_{=\,A}-x\underbrace{z\langle u|v\rangle}_{
   =\,B}-x\underbrace{z^*\langle v|u\rangle}_{=\,B}+x^2\underbrace{|z|^2}_{=\,
   1}\underbrace{\langle v|v\rangle}_{=\,C}\\
  &= A-2xB+x^2C \geq 0 \qquad \forall x\in\R .
\end{align*}
\origpage{39}
The solutions of the quadratic equation $A-2xB+x^2C=0$ are
\begin{equation*}
  x_\pm = \frac1C\Bigl\{B\pm\sqrt{B^2-AC}\Bigr\} .
\end{equation*}
The parabola $A-2xB+x^2C$ never goes below zero if and only if the equation
has \emph{no} real \emph{distinct} solutions (\cref{L17:fig:parabola}), that
is, if
\begin{equation*}
  B^2-AC \leq 0
  \quad\Longleftrightarrow\quad
  B^2 \leq AC
  \quad\Longleftrightarrow\quad
  |\langle u|v\rangle|^2 \leq \|u\|^2\,\|v\|^2 . \qquad\qed
\end{equation*}

\section{An operator is determined by its diagonal elements}
\label{L17:sec:diagonal}
Since $F_A(\alpha^*,\beta)$ is entire, it is sufficient to know this
function over some arbitrarily small range of $\alpha^*$ and $\beta$ for it to
be known everywhere. In particular, it is sufficient to know the
\emph{diagonal} matrix elements $\langle\alpha|\hat A|\alpha\rangle$ for some
values $\alpha^*$, $\alpha$ to determine completely the operator $\hat A$.
This is remarkable: in an orthonormal basis the diagonal elements alone
are far from enough; for instance, $\langle n|\hat A|n\rangle$ cannot distinguish
$\hat A$ from $\hat A+|0\rangle\langle1|$.
To see this, let us write
\begin{equation*}
  \hat A = \Id\,\hat A\,\Id = \sum_{n,m=0}^{\infty}|m\rangle\langle m|\hat A|n
  \rangle\langle n| = \sum_{n,m=0}^{\infty}|m\rangle\langle n|\;\langle m|\hat
  A|n\rangle .
\end{equation*}
\origpage{40}
However, $|n\rangle=(\ad)^n|0\rangle/\sqrt{n!}$, so that
\begin{equation*}
  |m\rangle\langle n| = \frac{(\ad)^m}{\sqrt{m!}}\,|0\rangle\langle0|\,\frac{
  \ah^n}{\sqrt{n!}} = \frac{(\ad)^m}{\sqrt{m!}}\,\no{e^{-\ad\ah}}\,\frac{\ah^n}{
  \sqrt{n!}} = \frac{1}{\sqrt{m!}\sqrt{n!}}\,\no{(\ad)^me^{-\ad\ah}\ah^n} ,
\end{equation*}
and
\begin{equation*}
  \langle m|\hat A|n\rangle = \frac{1}{\sqrt{m!}\sqrt{n!}}\,\langle0|\ah^m\hat
  A(\ad)^n|0\rangle
  = \frac{1}{\sqrt{m!}\sqrt{n!}}\,\frac{\partial^m}{\partial\bar\alpha^m}\,
    \frac{\partial^n}{\partial\alpha^n}\,\langle0|e^{\bar\alpha\ah}\hat A\,
    e^{\alpha\ad}|0\rangle\,\Big|_{\alpha=0=\bar\alpha} ,
\end{equation*}
where $\alpha$ and $\bar\alpha$ are treated as \emph{independent} complex
variables. Moreover, with $\bar\alpha=\alpha^*$,
\begin{equation*}
  |\alpha\rangle = e^{\alpha\ad-\bar\alpha\ah}|0\rangle = e^{-\alpha\bar\alpha/
  2}e^{\alpha\ad}|0\rangle ,
  \qquad
  \langle\alpha| = \langle0|e^{-\alpha\ad+\bar\alpha\ah} = e^{-\alpha\bar
  \alpha/2}\langle0|e^{\bar\alpha\ah} ,
\end{equation*}
so that $\langle0|e^{\bar\alpha\ah}\hat Ae^{\alpha\ad}|0\rangle=e^{\alpha\bar
\alpha}\langle\alpha|\hat A|\alpha\rangle$ and
\begin{equation*}
  \langle m|\hat A|n\rangle = \frac{1}{\sqrt{m!}\sqrt{n!}}\,\frac{\partial^m}{
  \partial\bar\alpha^m}\,\frac{\partial^n}{\partial\alpha^n}\Bigl[e^{\alpha\bar
  \alpha}\langle\alpha|\hat A|\alpha\rangle\Bigr]_{\alpha=0=\bar\alpha} .
\end{equation*}
\origpage{41}
Therefore
\begin{align*}
  \hat A &= \sum_{n,m=0}^{\infty}\frac{1}{m!\,n!}\,\no{(\ad)^me^{-\ad\ah}\ah^n}
   \;\frac{\partial^m}{\partial\bar\alpha^m}\,\frac{\partial^n}{\partial
   \alpha^n}\Bigl[e^{\alpha\bar\alpha}\langle\alpha|\hat A|\alpha\rangle\Bigr]_{
   \alpha=0=\bar\alpha}\\
  &= \no{\sum_{m=0}^{\infty}\frac{1}{m!}\Bigl(\ad\frac{\partial}{\partial\bar
   \alpha}\Bigr)^m\sum_{n=0}^{\infty}\frac{1}{n!}\Bigl(\ah\frac{\partial}{
   \partial\alpha}\Bigr)^ne^{-\ad\ah}\Bigl[e^{\alpha\bar\alpha}\langle\alpha|
   \hat A|\alpha\rangle\Bigr]_{\alpha=0=\bar\alpha}} ,
\end{align*}
that is
\begin{equation}\label{L17:eq:reconstruct}   
  \hat A = \no{\exp\Bigl\{\ad\frac{\partial}{\partial\bar\alpha}+\ah\frac{
  \partial}{\partial\alpha}-\ad\ah\Bigr\}}\Bigl[e^{\alpha\bar\alpha}\langle
  \alpha|\hat A|\alpha\rangle\Bigr]_{\alpha=0=\bar\alpha} .
\end{equation}
This equation makes sense only if we consider $\alpha$ and $\bar\alpha$ as
independent variables: the function $\langle\alpha|\hat A|\alpha\rangle=e^{-
\alpha\bar\alpha}F_A(\bar\alpha,\alpha)$ is known for $\bar\alpha=\alpha^*$,
and \eqref{L17:eq:reconstruct} uses its unique continuation to independent
values of $\alpha$ and $\bar\alpha$.

\paragraph{A second derivation.}
An alternative way to see that $\hat A$ is completely determined by the
knowledge of $\langle\alpha|\hat A|\alpha\rangle$ is by using
\eqref{L17:eq:FA} with $\alpha=\beta$:
\begin{equation*}
  \langle\alpha|\hat A|\alpha\rangle = e^{-\alpha\bar\alpha}\sum_{n,m=0}^{\infty}
  \frac{\bar\alpha^n\alpha^m}{\sqrt{n!}\sqrt{m!}}\,\langle n|\hat A|m\rangle ,
\end{equation*}
that is
\begin{equation}\label{L17:eq:QA-series}   
  \langle\alpha|\hat A|\alpha\rangle\,e^{\alpha\bar\alpha} = \sum_{n,m=0}^{\infty}
  \frac{\bar\alpha^n\alpha^m}{\sqrt{n!}\sqrt{m!}}\,\langle n|\hat A|m\rangle .
\end{equation}
We want to extract $\langle n|\hat A|m\rangle$ from the right-hand side of
\eqref{L17:eq:QA-series}.
\origpage{42}
Clearly
\begin{equation*}
  \frac{\partial^{k+l}}{\partial\bar\alpha^k\partial\alpha^l}\,\bar\alpha^n
  \alpha^m = \Bigl(\frac{\partial^k}{\partial\bar\alpha^k}\,\bar\alpha^n\Bigr)
  \Bigl(\frac{\partial^l}{\partial\alpha^l}\,\alpha^m\Bigr) ,
\end{equation*}
with
\begin{align*}
  \frac{\partial^l}{\partial\alpha^l}\,\alpha^m
  &= \frac{\partial^{l-1}}{\partial\alpha^{l-1}}\underbrace{\Bigl(\frac{
   \partial}{\partial\alpha}\,\alpha^m\Bigr)}_{=\,m\alpha^{m-1}}
   = m\,\frac{\partial^{l-2}}{\partial\alpha^{l-2}}\underbrace{\frac{\partial
   }{\partial\alpha}\,\alpha^{m-1}}_{=\,(m-1)\alpha^{m-2}}
   = m(m-1)\,\frac{\partial^{l-2}}{\partial\alpha^{l-2}}\,\alpha^{m-2}\\
  &= \cdots = m(m-1)\cdots(m-p+1)\,\frac{\partial^{l-p}}{\partial\alpha^{l-p}}
   \,\alpha^{m-p} .
\end{align*}
We stop at $l=p$: for $l\leq m$,
\begin{equation*}
  \frac{\partial^l}{\partial\alpha^l}\,\alpha^m = m(m-1)\cdots(m-l+1)\,
  \alpha^{m-l} = \frac{m!}{(m-l)!}\,\alpha^{m-l} ,
\end{equation*}
while the derivative vanishes for $l>m$. Then
\begin{equation}\label{L17:eq:derivs}   
  \frac{\partial^{k+l}}{\partial\bar\alpha^k\partial\alpha^l}\,\bar\alpha^n
  \alpha^m = \frac{n!}{(n-k)!}\,\frac{m!}{(m-l)!}\,\bar\alpha^{n-k}\alpha^{m-l} .
\end{equation}
\origpage{43}
The quantity \eqref{L17:eq:derivs}, when evaluated at $\alpha=0=\bar\alpha$, is
always equal to zero, unless $n=k$ and $m=l$. That is,
\begin{equation}\label{L17:eq:derivs0}   
  \frac{\partial^{k+l}}{\partial\bar\alpha^k\partial\alpha^l}\,\bar\alpha^n
  \alpha^m\Big|_{\alpha=0=\bar\alpha} = \delta_{kn}\delta_{lm}\,\frac{n!}{(n-k)
  !}\,\frac{m!}{(m-l)!} = \delta_{kn}\delta_{lm}\,n!\,m! .
\end{equation}
Using this result in \eqref{L17:eq:QA-series} we find
\begin{equation*}
  \frac{\partial^{k+l}}{\partial\bar\alpha^k\partial\alpha^l}\Bigl[\langle
  \alpha|\hat A|\alpha\rangle e^{\alpha\bar\alpha}\Bigr]_{\alpha=0=\bar\alpha}
  = \sum_{n,m=0}^{\infty}\frac{\langle n|\hat A|m\rangle}{\sqrt{n!}\sqrt{m!}}\,
  \delta_{kn}\delta_{lm}\,n!\,m! = \sqrt{k!}\sqrt{l!}\,\langle k|\hat A|l\rangle ,
\end{equation*}
that is
\begin{equation}\label{L17:eq:me}   
  \langle k|\hat A|l\rangle = \frac{1}{\sqrt{k!}\sqrt{l!}}\,\frac{\partial^{k+
  l}}{\partial\bar\alpha^k\partial\alpha^l}\Bigl[\langle\alpha|\hat A|\alpha
  \rangle e^{\alpha\bar\alpha}\Bigr]_{\alpha=0=\bar\alpha} .
\end{equation}
\origpage{44}
This implies
\begin{align*}
  \hat A &= \sum_{n,m=0}^{\infty}|m\rangle\langle n|\;\langle m|\hat A|n\rangle\\
  &= \sum_{m,n=0}^{\infty}\frac{(\ad)^m}{\sqrt{m!}}\underbrace{|0\rangle\langle
   0|}_{=\,\no{e^{-\ad\ah}}}\frac{\ah^n}{\sqrt{n!}}\,\frac{1}{\sqrt{m!}\sqrt{n!}}
   \,\frac{\partial^{n+m}}{\partial\bar\alpha^m\partial\alpha^n}\Bigl[e^{\alpha
   \bar\alpha}\langle\alpha|\hat A|\alpha\rangle\Bigr]_{\alpha=0=\bar\alpha}\\
  &= \no{\exp\Bigl[\ad\frac{\partial}{\partial\bar\alpha}+\ah\frac{\partial}{
   \partial\alpha}-\ad\ah\Bigr]}\\
  &\qquad\times\Bigl(e^{\alpha\bar\alpha}\langle\alpha|\hat A|
   \alpha\rangle\Bigr)\Big|_{\alpha=0=\bar\alpha} ,
\end{align*}
which coincides with \eqref{L17:eq:reconstruct}. \qed
\par We checked \eqref{L17:eq:me} on $\hat A=(\ad)^2\ah+3\ah\ad$, whose
diagonal element is $\langle\alpha|\hat A|\alpha\rangle=\bar\alpha^2\alpha+3
\alpha\bar\alpha+3$: the formula returns all matrix elements $\langle k|\hat A
|l\rangle$ exactly.

\section{A simpler reconstruction formula}\label{L17:sec:simpler}
\origpage{45}
\begin{quote}
\textsc{Assignment.} Show that you can rewrite \eqref{L17:eq:reconstruct} as
\begin{equation}\label{L17:eq:simple}   
  \hat A = \no{\exp\Bigl\{\ad\frac{\partial}{\partial\bar\alpha}+\ah\frac{
  \partial}{\partial\alpha}\Bigr\}}\langle\alpha|\hat A|\alpha\rangle\,\Big|_{
  \alpha=0=\bar\alpha} .
\end{equation}
\end{quote}
\paragraph{Proof.}
The proof is a simple calculation. We sandwich both sides of
\eqref{L17:eq:simple} between $\langle m|$ and $|n\rangle$ and compare the
results. The right-hand side gives
\begin{equation*}
  \langle m|\no{e^{\ad\partial_{\bar\alpha}+\ah\partial_\alpha}}|n\rangle\,
  \langle\alpha|\hat A|\alpha\rangle\,\Big|_{\alpha=0=\bar\alpha} ,
\end{equation*}
where the operators $\partial_{\bar\alpha}\equiv\partial/\partial\bar\alpha$
and $\partial_\alpha\equiv\partial/\partial\alpha$ act on $\langle\alpha|\hat
A|\alpha\rangle$. Inserting two resolutions of the identity,
\begin{align*}
  \langle m|\no{e^{\ad\partial_{\bar\alpha}+\ah\partial_\alpha}}|n\rangle
  &= \langle m|e^{\ad\partial_{\bar\alpha}}\,e^{\ah\partial_\alpha}|n\rangle\\
  &= \frac{1}{\pi^2}\iint\dd^2u\,\dd^2v\;\langle m|u\rangle\underbrace{\langle
   u|e^{\ad\partial_{\bar\alpha}}}_{=\,\langle u|e^{\bar u\partial_{\bar
   \alpha}}}\underbrace{e^{\ah\partial_\alpha}|v\rangle}_{=\,e^{v\partial_\alpha}
   |v\rangle}\langle v|n\rangle\\
  &= \frac{1}{\pi^2}\iint\dd^2u\,\dd^2v\;\langle m|u\rangle\langle v|n\rangle
   \,\langle u|v\rangle\,e^{\bar u\partial_{\bar\alpha}}e^{v\partial_\alpha} ,
\end{align*}
with $\bar u=u^*$ and $\langle u|v\rangle=e^{-(|u|^2+|v|^2)/2}e^{\bar uv}$. So
\begin{equation}\label{L17:eq:mAn}
  \langle m|\text{RHS}|n\rangle = \frac{1}{\pi^2}\iint\dd^2u\,\dd^2v\;\langle
  m|u\rangle\langle v|n\rangle\,e^{-\frac{|u|^2+|v|^2}{2}}\,e^{\bar uv}\;
  \Bigl[e^{\bar u\partial_{\bar\alpha}}e^{v\partial_\alpha}\langle\alpha|\hat
  A|\alpha\rangle\Bigr]_{\alpha=0=\bar\alpha} .
\end{equation}
\origpage{46}
Now we calculate
\begin{equation*}
  (\circ) \equiv e^{\bar u\partial_{\bar\alpha}}e^{v\partial_\alpha}\langle\alpha|
  \hat A|\alpha\rangle ,
\end{equation*}
where $|\alpha\rangle=e^{-\alpha\bar\alpha/2}e^{\alpha\ad}|0\rangle$ and $\langle
\alpha|=e^{-\alpha\bar\alpha/2}\langle0|e^{\bar\alpha\ah}$, so that
\begin{equation*}
  (\circ) = e^{\bar u\partial_{\bar\alpha}}e^{v\partial_\alpha}\Bigl\{e^{-\alpha
  \bar\alpha}\langle0|e^{\bar\alpha\ah}\hat A\,e^{\alpha\ad}|0\rangle\Bigr\} .
\end{equation*}
Now, notice that
\begin{equation*}
  e^{v\partial_\alpha}\,e^{-\alpha\bar\alpha}e^{\alpha\ad}
  = e^{v\partial_\alpha}\,e^{\alpha(-\bar\alpha+\ad)}
  = \sum_{k=0}^{\infty}\frac{v^k}{k!}\,\frac{\partial^k}{\partial\alpha^k}\,
    e^{\alpha\hat C} ,
  \qquad \hat C \equiv -\bar\alpha+\ad .
\end{equation*}
Since $\partial^k_\alpha e^{\alpha\hat C}=\partial^{k-1}_\alpha\hat Ce^{\alpha\hat
C}=\partial^{k-2}_\alpha\hat C^2e^{\alpha\hat C}=\cdots=\hat C^ke^{\alpha\hat C}$,
\begin{equation*}
  e^{v\partial_\alpha}\,e^{-\alpha\bar\alpha}e^{\alpha\ad}
  = \sum_{k=0}^{\infty}\frac{v^k(-\bar\alpha+\ad)^k}{k!}\,e^{\alpha(-\bar\alpha
    +\ad)} = e^{(v+\alpha)\hat C} = e^{-(v+\alpha)\bar\alpha}\,e^{(v+\alpha)\ad} ,
\end{equation*}
that is, $\alpha\to\alpha+v$.
\origpage{47}
Next, we calculate the second derivative:
\begin{align*}
  (\circ) &= e^{\bar u\partial_{\bar\alpha}}\Bigl\{\langle0|e^{\bar\alpha\ah}\,
   e^{-(v+\alpha)\bar\alpha}\,\hat A\,e^{(v+\alpha)\ad}|0\rangle\Bigr\}\\
  &= \langle0|\Bigl\{e^{\bar u\partial_{\bar\alpha}}\Bigl[e^{\bar\alpha\ah}\,
   e^{-(v+\alpha)\bar\alpha}\Bigr]\Bigr\}\hat A\,e^{(v+\alpha)\ad}|0\rangle ,
\end{align*}
and, with $\hat d\equiv\ah-v-\alpha$,
\begin{align*}
  e^{\bar u\partial_{\bar\alpha}}\,e^{\bar\alpha(\ah-v-\alpha)} &= e^{\bar u
  \partial_{\bar\alpha}}\,e^{\bar\alpha\hat d} = \sum_{k=0}^{\infty}\frac{\bar
  u^k}{k!}\,\frac{\partial^k}{\partial\bar\alpha^k}\,e^{\bar\alpha\hat d} =
  \sum_{k=0}^{\infty}\frac{\bar u^k\hat d^k}{k!}\,e^{\bar\alpha\hat d}\\
  &= e^{(\bar u+\bar\alpha)\hat d} = e^{(\bar u+\bar\alpha)[\ah-(v+\alpha)]} ,
\end{align*}
by the same calculation as before. Gathering all together:
\begin{equation*}
  (\circ) = \langle0|e^{(\bar u+\bar\alpha)[\ah-(v+\alpha)]}\,\hat A\,e^{(v+
  \alpha)\ad}|0\rangle .
\end{equation*}
Therefore
\begin{equation*}
  (\circ)\big|_{\alpha=0=\bar\alpha} = e^{-\bar uv}\,\langle0|e^{\bar u\ah}\hat
  A\,e^{v\ad}|0\rangle = e^{-\bar uv}\,e^{\frac{|u|^2+|v|^2}{2}}\,\langle u|\hat
  A|v\rangle .
\end{equation*}
\origpage{48}
So, from \eqref{L17:eq:mAn},
\begin{align*}
  \langle m|\text{RHS}|n\rangle &= \frac{1}{\pi^2}\iint\dd^2u\,\dd^2v\;\langle
   m|u\rangle\langle v|n\rangle\,e^{-\frac{|u|^2+|v|^2}{2}}e^{\bar uv}\;e^{-\bar
   uv}\,e^{\frac{|u|^2+|v|^2}{2}}\,\langle u|\hat A|v\rangle\\
  &= \frac{1}{\pi^2}\iint\dd^2u\,\dd^2v\;\langle m|u\rangle\langle u|\hat A|v
   \rangle\langle v|n\rangle = \langle m|\Id\,\hat A\,\Id|n\rangle\\
  &= \langle m|\hat A|n\rangle . \qquad\qed
\end{align*}

\begin{figure}[t]
\centering
\includegraphics{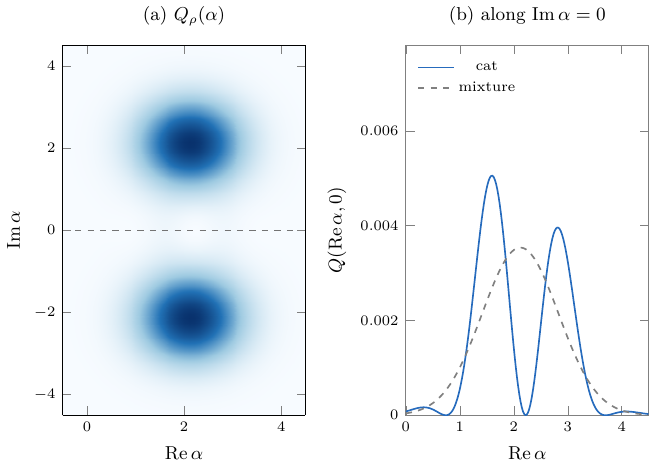}
\caption{Husimi function \eqref{L17:eq:husimi} of the Schr\"odinger cat state
$(|\beta_1\rangle+|\beta_2\rangle)/Z^{1/2}$ of Lecture~15, with $\beta_{1,2}=3e^{
\pm i\pi/4}$ ($Z\simeq2$). (a)~$Q_\rho$ shows only the two coherent-state
peaks, of height $\simeq1/(2\pi)\simeq0.16$ (darkest blue). (b)~Along the dashed line between the
peaks, the cat (solid) differs from the incoherent mixture $(|\beta_1\rangle
\langle\beta_1|+|\beta_2\rangle\langle\beta_2|)/2$ (dashed) by fringes of
relative size $e^{-|\beta_1-\beta_2|^2/4}=e^{-4.5}$: note the vertical scale.}
\label{L17:fig:husimi}
\end{figure}

\paragraph{Meaning of \eqref{L17:eq:simple}.}
Since $\no{\cdots}$ lets us treat $\ah$ and $\ad$ as numbers,
\eqref{L17:eq:simple} is nothing but Taylor's theorem: if $\langle\alpha|\hat
A|\alpha\rangle=\sum_{k,l}c_{kl}\,\bar\alpha^k\alpha^l$, then
\begin{equation}\label{L17:eq:normal-symbol}
  \hat A = \sum_{k,l}c_{kl}\,(\ad)^k\ah^l
  = \no{\langle\alpha|\hat A|\alpha\rangle\big|_{\alpha\to\ah,\;\bar\alpha\to
    \ad}} .
\end{equation}
The diagonal coherent-state element is the \emph{normally ordered symbol} of
$\hat A$, just as the Weyl symbol of Lecture~15 is its symmetrically ordered
symbol \citep{CahillGlauber1969}. For instance, $\langle\alpha|\ah\ad|\alpha
\rangle=|\alpha|^2+1$ gives back $\ah\ad=\ad\ah+1$, and $\langle\alpha|\beta
\rangle\langle\beta|\alpha\rangle=e^{-|\alpha-\beta|^2}$ gives back $|\beta
\rangle\langle\beta|=\no{e^{-(\ad-\beta^*)(\ah-\beta)}}$, as in Lecture~16.
Applied to a density operator, the function
\begin{equation}\label{L17:eq:husimi}
  Q_\rho(\alpha) \equiv \frac1\pi\,\langle\alpha|\hat\rho|\alpha\rangle ,
\end{equation}
known as the Husimi or $Q$ function \citep{Husimi1940}, is non-negative,
bounded by $1/\pi$ and normalized (\cref{L17:ex:husimi}), and, by
\eqref{L17:eq:simple}, it determines $\hat\rho$ completely. However, it may
hide the quantum features of the state very well. \Cref{L17:fig:husimi}
shows $Q_\rho$ for the Schr\"odinger cat state of Lecture~15: the
interference fringes, which in the Wigner function are even higher than the
two coherent-state peaks, are here suppressed by the factor $e^{-|\beta_1-\beta_2|^2
/4}\simeq10^{-2}$. They are invisible in the plot, yet \eqref{L17:eq:simple}
tells us that the information is all there.

\section{Addendum: derivations and their exponentials}
\label{L17:sec:derivations}
\origpage{49}
Let $\hat L$ be a linear operator acting on functions that obeys the
Leibniz rule
\begin{equation*}
  \hat L(fg) = (\hat Lf)\,g+f\,(\hat Lg) .
\end{equation*}
Such operators are called \emph{derivations}; examples are $\partial/\partial
\alpha$ and $\alpha\,\partial/\partial\alpha$. Then
\begin{align*}
  \hat L^2(fg) &= (\hat L^2f)\,g+(\hat Lf)(\hat Lg)+(\hat Lf)(\hat Lg)+f\,(\hat
   L^2g)\\
  &= (\hat L^2f)\,g+2(\hat Lf)(\hat Lg)+f\,(\hat L^2g) ,\\
  \hat L^3(fg) &= (\hat L^3f)\,g+(\hat L^2f)(\hat Lg)+2(\hat L^2f)(\hat Lg)\\
  &\qquad+2(\hat Lf)(\hat L^2g)+(\hat Lf)(\hat L^2g)+f\,(\hat L^3g)\\
  &= (\hat L^3f)\,g+3(\hat L^2f)(\hat Lg)+3(\hat Lf)(\hat L^2g)+f\,(\hat L^3g) ,
\end{align*}
and, by induction,
\begin{equation}\label{L17:eq:leibniz}   
  \hat L^n(fg) = \sum_{k=0}^{n}\binom nk\,(\hat L^{n-k}f)(\hat L^kg) .
\end{equation}
Next,
\begin{align*}
  e^{x\hat L}(fg) &= \sum_{n=0}^{\infty}\frac{x^n}{n!}\,\hat L^n(fg)
   = \sum_{n=0}^{\infty}\frac{x^n}{n!}\sum_{k=0}^{n}(\hat L^{n-k}f)(\hat L^kg)
   \frac{n!}{k!\,(n-k)!}\\
  &= \sum_{n=0}^{\infty}x^n\sum_{k=0}^{n}\frac{(\hat L^kg)}{k!}\,\frac{(\hat
   L^{n-k}f)}{(n-k)!} .
\end{align*}
\origpage{50}
The rule for the multiplication of power series
\citep[0.316]{GradshteynRyzhik2007},
\begin{equation*}
  \sum_{r=0}^{\infty}a_rx^r\sum_{s=0}^{\infty}b_sx^s = \sum_{n=0}^{\infty}c_nx^n ,
  \qquad c_n = \sum_{k=0}^{n}a_kb_{n-k} ,
\end{equation*}
with $a_k=(\hat L^kg)/k!$ and $b_{n-k}=(\hat L^{n-k}f)/(n-k)!$, then gives
\begin{equation}\label{L17:eq:exp-derivation}
  e^{x\hat L}(fg) = \sum_{r=0}^{\infty}\frac{(\hat L^rg)}{r!}\,x^r\sum_{s=0}^{
  \infty}\frac{(\hat L^sf)}{s!}\,x^s = \bigl(e^{x\hat L}f\bigr)\bigl(e^{x\hat L}
  g\bigr) . \qquad\qed
\end{equation}
For $\hat L=\partial/\partial\alpha$, $e^{v\hat L}f(\alpha)=f(\alpha+v)$ by
Taylor's theorem, and \eqref{L17:eq:exp-derivation} says that the shift of a
product is the product of the shifts. This is the rule used, in the
exponential form, in the proof of \eqref{L17:eq:simple}.

\begin{remark}[When does \eqref{L17:eq:exp-derivation} hold?]
\label{L17:rem:validity}
\begin{enumerate}[label=(\roman*), wide, labelindent=0pt]
\item \emph{The Leibniz rule is necessary.} Differentiating
  \eqref{L17:eq:exp-derivation} with respect to $x$ at $x=0$ gives back $\hat
  L(fg)=(\hat Lf)\,g+f\,(\hat Lg)$. For a linear operator that is not a
  derivation the formula fails already at first order in $x$: for $\hat L=
  \Id$ the left-hand side is $e^xfg$ and the right-hand side is $e^{2x}fg$.
\item \emph{The series must converge.} The proof rearranges a double sum
  into the product of two series. This is legitimate when the series
  converge absolutely. For a \emph{bounded} derivation this holds for every
  $x$: for instance, $\hat L=[\hat A,\,\cdot\,]$ acting on bounded operators,
  with $\|\hat L\|\leq2\|\hat A\|$, for which \eqref{L17:eq:exp-derivation}
  reads $e^{x\hat A}\hat B\hat C\,e^{-x\hat A}=(e^{x\hat A}\hat B\,e^{-x\hat A})(e^{x\hat
  A}\hat C\,e^{-x\hat A})$. For an \emph{unbounded} derivation such as $\dd/\dd t$
  it may fail: the series $\sum_nx^nf^{(n)}(t)/n!$ diverges for $f(t)=1/(1+
  t^2)$ when $|x|>\sqrt{1+t^2}$, the distance from $t$ to the poles $\pm i$;
  and for $f(t)=e^{-1/t^2}$, $f(0)=0$, all the derivatives vanish at $t=0$, so
  that the series converges to $0$ instead of $f(x)$. Formula
  \eqref{L17:eq:exp-derivation} then holds for functions whose Taylor series
  converge to them, and for every complex $x$ when $f$ and $g$ are entire
  functions. This is the situation of this lecture, where $\hat L=\partial/
  \partial\alpha$ or $\alpha\,\partial/\partial\alpha$ acts on entire functions;
  for the second, $e^{x\alpha\partial/\partial\alpha}f(\alpha)=f(e^x\alpha)$.
\item \emph{Without series.} Alternatively, $e^{x\hat L}$ can be defined as the
  one-parameter group generated by $\hat L$; for $\dd/\dd t$ these are the
  translations $f(t)\mapsto f(t+x)$. Then both sides of
  \eqref{L17:eq:exp-derivation}, as functions of $x$, solve $\dd w/\dd x=\hat
  Lw$ with $w(0)=fg$, the right-hand side by the Leibniz rule, and they
  coincide by the uniqueness of this solution. The argument requires that
  all the functions involved remain in the domain of $\hat L$; for example,
  the product of two square-integrable functions need not be square
  integrable.
\end{enumerate}
\end{remark}

\section{Exercises}\label{L17:sec:exercises}
\ifsolutions
Solutions are given in \cref{L17:sec:solutions}.
\fi

\begin{exercise}[Two representations of a number state]\label{L17:ex:number}
\begin{enumerate}[label=(\alph*)]
\item Write the number state $|n\rangle$ in two different ways as an
  integral over coherent states, using \eqref{L17:eq:complete} and
  \eqref{L17:eq:nonzero}.
\item Show that, more generally,
  \begin{equation*}
    \int h(|\alpha|)\,(\alpha^*)^n|\alpha\rangle\,\dd^2\alpha=0
    \quad\Longleftrightarrow\quad
    \int_0^\infty h(r)\,r^{2n+1}e^{-r^2/2}\,\dd r=0 ,
  \end{equation*}
  and check that the difference of the two representations of (a)
  satisfies this condition.
\end{enumerate}
\end{exercise}

\begin{exercise}[The reproducing kernel]\label{L17:ex:kernel}
\begin{enumerate}[label=(\alph*)]
\item Verify \eqref{L17:eq:kernel2} directly for $f(z^*)=e^{\beta z^*}$.
\item Show that for an entire function of $z$ alone, $g(z)=\sum_kg_kz^k$,
  \begin{equation*}
    \frac1\pi\int\dd^2z\;e^{-|z|^2}e^{\alpha^*z}g(z) = g_0 .
  \end{equation*}
\end{enumerate}
\end{exercise}

\begin{exercise}[Normally ordered symbols]\label{L17:ex:symbols}
\begin{enumerate}[label=(\alph*)]
\item Compute $\langle\alpha|\hat A|\alpha\rangle$ for $\hat A=\ad\ah$,
  $\ah\ad$ and $(\ad\ah)^2$, and recover $\hat A$ from
  \eqref{L17:eq:normal-symbol}.
\item Show that for $\hat A=f^{(N)}(\ah,\ad)$ the function of
  \eqref{L17:eq:FA} is
  \begin{equation*}
    F_A(\alpha^*,\beta)=f^{(N)}(\beta,\alpha^*)\,e^{\alpha^*\beta} ,
  \end{equation*}
  an entire function even when $\hat A$ is unbounded.
\end{enumerate}
\end{exercise}

\begin{exercise}[The Husimi function]\label{L17:ex:husimi}
\begin{enumerate}[label=(\alph*)]
\item Show that $Q_\rho(\alpha)\geq0$, $Q_\rho(\alpha)\leq1/\pi$ and $\int
  Q_\rho\,\dd^2\alpha=1$.
\item Compute $Q_\rho$ for the number state $|n\rangle$ and show that it is
  maximal on the circle $|\alpha|=\sqrt n$.
\item For the cat state $(|\beta_1\rangle+|\beta_2\rangle)/Z^{1/2}$, show that
  the interference term of $Q_\rho$ is bounded in modulus by $2e^{-|\beta_1-
  \beta_2|^2/4}/(\pi Z)$.
\end{enumerate}
\end{exercise}

\begin{exercise}[Exponentials of derivations]\label{L17:ex:derivation}
\begin{enumerate}[label=(\alph*)]
\item Show that $\hat L=\alpha\,\partial/\partial\alpha$ is a derivation and
  that $e^{x\hat L}f(\alpha)=f(e^x\alpha)$ for any power series $f$.
\item Check \eqref{L17:eq:exp-derivation} for this $\hat L$ with $f=\alpha^p$
  and $g=\alpha^q$.
\end{enumerate}
\end{exercise}

\ifsolutions
\section{Solutions to the exercises}\label{L17:sec:solutions}

\paragraph{Exercise~\ref*{L17:ex:number}.}
(a)~From \eqref{L17:eq:complete} and from \eqref{L17:eq:nonzero},
\begin{equation*}
  |n\rangle = \frac{1}{\pi\sqrt{n!}}\int\dd^2\alpha\;e^{-|\alpha|^2/2}(
  \alpha^*)^n|\alpha\rangle , \qquad
  |n\rangle = \frac{1}{2\pi\,2^n\sqrt{n!}}\int\dd^2\alpha\;(\alpha^*)^n|\alpha
  \rangle .
\end{equation*}
(b)~As in the derivation of \eqref{L17:eq:nonzero}, only $k=n$ survives the
angular integration, and
\begin{equation*}
  \int h(|\alpha|)(\alpha^*)^n|\alpha\rangle\,\dd^2\alpha = \frac{2\pi}{\sqrt{
  n!}}\,|n\rangle\int_0^\infty h(r)\,r^{2n+1}e^{-r^2/2}\,\dd r .
\end{equation*}
The difference of the two representations has $h(r)=[e^{-r^2/2}/\pi-1/(2\pi
\,2^n)]/\sqrt{n!}$. With $\int_0^\infty r^{2n+1}e^{-r^2}\dd r=n!/2$ and
$\int_0^\infty r^{2n+1}e^{-r^2/2}\dd r=2^nn!$ the radial integral is
\begin{equation*}
  \frac{1}{\pi\sqrt{n!}}\Bigl[\frac{n!}{2}-\frac{2^nn!}{2\cdot2^n}\Bigr] = 0 .
\end{equation*} The functions of $z^*$ alone are
unique; multiplied by functions of $|z|$ they are not.

\paragraph{Exercise~\ref*{L17:ex:kernel}.}
(a)~With $f=e^{\beta z^*}=\sum_k\beta^k(z^*)^k/k!$, \eqref{L17:eq:moment} gives
$\sum_k\beta^k(\alpha^*)^k/k!=e^{\beta\alpha^*}$. Directly: the Gaussian
integral computed before \eqref{L17:eq:moment}, with $u\to\beta$, equals
$\pi e^{\alpha^*\beta}$.
(b)~Expand $e^{\alpha^*z}=\sum_j(\alpha^*)^jz^j/j!$. In polar coordinates
$\int\dd^2z\,e^{-|z|^2}z^{j+k}=0$ unless $j+k=0$, and $\int\dd^2z\,e^{-|z|^2}=
\pi$. Hence only $j=k=0$ contributes, giving $g_0$.

\paragraph{Exercise~\ref*{L17:ex:symbols}.}
(a)~$\langle\alpha|\ad\ah|\alpha\rangle=\bar\alpha\alpha$, giving back $\ad\ah$.
$\ah\ad=\ad\ah+1$, so $\langle\alpha|\ah\ad|\alpha\rangle=\bar\alpha\alpha+1$,
which gives back $\ad\ah+1=\ah\ad$. $(\ad\ah)^2=(\ad)^2\ah^2+\ad\ah$, so
$\langle\alpha|(\ad\ah)^2|\alpha\rangle=\bar\alpha^2\alpha^2+\bar\alpha\alpha$,
which gives back $(\ad)^2\ah^2+\ad\ah$. In each case the normally ordered form
is recovered, not the original ordering: the symbol knows the operator, not
the way it was written.
(b)~From \cref{L17:sec:operators}, $\langle\alpha|f^{(N)}|\beta\rangle=f^{(N)}(
\beta,\alpha^*)\langle\alpha|\beta\rangle$, and $\langle\alpha|\beta\rangle=e^{-(|
\alpha|^2+|\beta|^2)/2}e^{\alpha^*\beta}$. Comparing with \eqref{L17:eq:FA}
gives $F_A=f^{(N)}(\beta,\alpha^*)e^{\alpha^*\beta}$, which is entire whenever
$f^{(N)}$ is (for instance a polynomial).

\paragraph{Exercise~\ref*{L17:ex:husimi}.}
(a)~$\langle\alpha|\hat\rho|\alpha\rangle\geq0$ because $\hat\rho\geq0$;
$\langle\alpha|\hat\rho|\alpha\rangle\leq\|\hat\rho\|\leq\operatorname{Tr}\hat\rho
=1$; and $\int\dd^2\alpha\,\langle\alpha|\hat\rho|\alpha\rangle=\pi\operatorname{
Tr}\hat\rho=\pi$ by \eqref{L17:eq:complete}.
(b)~$Q_n(\alpha)=|\langle\alpha|n\rangle|^2/\pi=e^{-|\alpha|^2}|\alpha|^{2n}/(\pi
\,n!)$. As a function of $r=|\alpha|$, $r^{2n}e^{-r^2}$ is maximal at $r^2=n$:
the $Q$ function of $|n\rangle$ is a ring.
(c)~The interference term is $2\operatorname{Re}[\langle\alpha|\beta_1\rangle
\langle\beta_2|\alpha\rangle]/(\pi Z)$, and by \eqref{L17:eq:overlap} its
modulus is at most $2e^{-|\alpha-\beta_1|^2/2-|\alpha-\beta_2|^2/2}/(\pi Z)$.
The sum $|\alpha-\beta_1|^2+|\alpha-\beta_2|^2$ is minimal at the midpoint,
where it equals $|\beta_1-\beta_2|^2/2$. For $\beta_{1,2}=3e^{\pm i\pi/4}$,
$|\beta_1-\beta_2|^2/4=4.5$, as in \cref{L17:fig:husimi}.

\paragraph{Exercise~\ref*{L17:ex:derivation}.}
(a)~$\alpha\partial_\alpha(fg)=(\alpha\partial_\alpha f)g+f(\alpha\partial_\alpha
g)$. Since $\hat L\alpha^p=p\,\alpha^p$, $e^{x\hat L}\alpha^p=e^{px}\alpha^p=(e^x
\alpha)^p$, and by linearity $e^{x\hat L}f(\alpha)=f(e^x\alpha)$.
(b)~$e^{x\hat L}(\alpha^{p+q})=e^{(p+q)x}\alpha^{p+q}=(e^{px}\alpha^p)(e^{qx}
\alpha^q)$.
\fi

%
%
%
%
\lecture{18}{The Glauber--Sudarshan P-Representation}
\renewcommand{\origprefix}{P}    

\begin{lecturesummary}
In Lecture~17 we saw that an operator is completely determined by its
diagonal coherent-state matrix elements. Here we look at the dual question:
can a density operator be written as a mixture of coherent-state
projectors, $\hat\rho=\int\phi(\alpha)\,|\alpha\rangle\langle\alpha|\,\dd^2\alpha$?
The weight $\phi(\alpha)$ is the Glauber--Sudarshan $P$ function. When it is a
probability density, the state of light is called \emph{classical}. We derive
two ways to compute $\phi(\alpha)$, from the antinormally ordered form of
$\hat\rho$ and from Mehta's Fourier-transform formula, and work out the
examples of coherent, number and superposition states, for which $\phi$
becomes increasingly singular. Finally we show why $\phi$ matters: it turns
the normally ordered moments measured by photodetectors into classical
averages, and it yields simple tests of nonclassicality.
\end{lecturesummary}

\lecturetoc

\section{The diagonal representation}\label{L18:sec:diagonal}
\origpage{1}
We have found (Lecture~17) that an operator $\hat A$ is completely determined
by its diagonal elements
\begin{equation*}
  \langle\alpha|\hat A|\alpha\rangle = \operatorname{Tr}\bigl\{\hat A\,|\alpha
  \rangle\langle\alpha|\bigr\}
\end{equation*}
in the coherent-state basis $|\alpha\rangle$: $\ah|\alpha\rangle=\alpha|\alpha
\rangle$, $\alpha\in\C$. Therefore we expect that, for a Hermitian operator
$\hat A=\hat A^\dagger$, there should exist some real function (or
generalized function) $\phi_A(\alpha)$ such that
\begin{equation*}
  \hat A = \int_{\R^2}\phi_A(\alpha)\,|\alpha\rangle\langle\alpha|\,\dd^2\alpha .
\end{equation*}
(This is the ``dual'' statement: the trace of $\hat A$ against all
projectors $|\alpha\rangle\langle\alpha|$ determines $\hat A$, so we may hope to
build $\hat A$ out of these projectors. Whether $\phi_A$ exists, and how
singular it is, must be checked case by case.) In particular, if $\hat A=
\hat\rho$ is a density matrix, we simply rename $\phi_{\hat\rho}(\alpha)=\phi(
\alpha)$ and we write
\begin{equation}\label{L18:eq:P}   
  \hat\rho = \int_{\R^2}\phi(\alpha)\,|\alpha\rangle\langle\alpha|\,\dd^2\alpha .
\end{equation}
Equation~\eqref{L18:eq:P} is called the $P$-representation of the state
$\hat\rho$, and $\phi(\alpha)$, often denoted $P(\alpha)$, its $P$ function.
From the normalization of $\hat\rho$ it follows that
\begin{equation}\label{L18:eq:norm}
  1 = \operatorname{Tr}\hat\rho = \operatorname{Tr}\Bigl\{\int_{\R^2}\phi(\alpha)
  \,|\alpha\rangle\langle\alpha|\,\dd^2\alpha\Bigr\} = \int_{\R^2}\phi(\alpha)\,
  \dd^2\alpha ,
\end{equation}
because $\operatorname{Tr}|\alpha\rangle\langle\alpha|=\langle\alpha|\alpha
\rangle=1$.

\begin{histnote}
The diagonal representation \eqref{L18:eq:P} was introduced in 1963 by
Sudarshan, who showed that it allows any state of light to be described in
the language of classical statistical optics, and, independently, by Glauber,
who called it the $P$ representation \citep{Sudarshan1963,Glauber1963}.
\citet{Cahill1965} showed that the weight functions needed to represent all
density operators may be so singular as to lie outside the class of
tempered distributions.
\end{histnote}

\section{Classical and nonclassical states}\label{L18:sec:classical}
\origpage{2}
A \textsc{classical} state of light is defined by a $P$ function $\phi(\alpha)$
which is a \emph{probability density function}: $\phi(\alpha)\geq0$ and $\int
\phi\,\dd^2\alpha=1$. Such a state is a statistical mixture of coherent states,
that is, of the states produced by classical currents
(Lecture~16).

Since $\phi(\alpha)$ is non-negative for a classical state, if $f(\alpha)$ is
some real function that is strictly positive for all $\alpha$, then the
integral
\begin{equation*}
  \int_{\R^2}\phi(\alpha)\,f(\alpha)\,\dd^2\alpha
\end{equation*}
is strictly positive for a classical state. It can be zero only if $\phi(
\alpha)$ represents a nonclassical state.

From \eqref{L18:eq:P} it also follows that the probability $p(n)$ to find
$n$ photons in the state $\hat\rho$ is given by
\begin{equation}\label{L18:eq:pn}   
  p(n) = \operatorname{Tr}\bigl\{\hat\rho\,|n\rangle\langle n|\bigr\}
  = \int_{\R^2}\phi(\alpha)\,|\langle n|\alpha\rangle|^2\,\dd^2\alpha
  = \int_{\R^2}\phi(\alpha)\,\underbrace{e^{-|\alpha|^2}\,\frac{|\alpha|^{2n}}{
    n!}}_{\text{Poisson}}\,\dd^2\alpha ,
\end{equation}
where the underbraced factor is the Poisson distribution with $\langle n
\rangle=|\alpha|^2$ (Lecture~16): the photon statistics of a classical state is
a weighted average of Poisson distributions.

Therefore, if for some state $\hat\rho$ one finds $p(0)=0$, then necessarily
this state is nonclassical, because the weight $e^{-|\alpha|^2}$ is strictly
positive and the integral \eqref{L18:eq:pn} must be nonzero for $\phi(\alpha)
\geq0$. For $n\geq1$ the argument needs some care: the weight $e^{-|\alpha|^2}|
\alpha|^{2n}/n!$ vanishes at the single point $\alpha=0$. If $\phi\geq0$ and
$p(n)=0$ for some $n\geq1$, then $\phi$ must be concentrated at $\alpha=0$,
that is, $\phi(\alpha)=\delta^{(2)}(\alpha)$ and $\hat\rho=|0\rangle\langle0|$.
Hence a state with $p(n)=0$ for some $n\geq1$ is either the vacuum, which is
classical, or nonclassical.
For example, the number state $|N\rangle$ with $N\geq1$ has $p(0)=0$, and is
therefore nonclassical.

\section{The P function from the antinormal form}\label{L18:sec:antinormal}
\origpage{3}
How do we calculate $\phi(\alpha)$? If it is easy to write $\hat\rho$ in
\emph{antinormal} form, with all annihilation operators to the left of all
creation operators,
\begin{equation*}
  \hat\rho = \rho^{(A)}(\ah,\ad) = \sum_{n,m}c_{nm}\,\ah^n(\ad)^m ,
\end{equation*}
then we can calculate, inserting the resolution of the identity of
Lecture~16 between $\ah^n$ and $(\ad)^m$,
\begin{align*}
  \hat\rho &= \sum_{n,m}c_{nm}\,\ah^n\Bigl[\frac1\pi\int_{\R^2}|\alpha\rangle
   \langle\alpha|\,\dd^2\alpha\Bigr](\ad)^m
   = \sum_{n,m}c_{nm}\,\frac1\pi\int_{\R^2}\underbrace{\ah^n|\alpha\rangle}_{
   =\,\alpha^n|\alpha\rangle}\underbrace{\langle\alpha|(\ad)^m}_{=\,(\alpha^*)^m
   \langle\alpha|}\,\dd^2\alpha\\
  &= \int_{\R^2}\Bigl\{\underbrace{\frac1\pi\sum_{n,m}c_{nm}\,\alpha^n(\alpha^*
   )^m}_{=\,\rho^{(A)}(\alpha,\alpha^*)/\pi}\Bigr\}\,|\alpha\rangle\langle\alpha|
   \,\dd^2\alpha .
\end{align*}
Therefore
\begin{equation}\label{L18:eq:antinormal}   
  \phi(\alpha) = \frac1\pi\,\rho^{(A)}(\alpha,\alpha^*) .
\end{equation}
Compare with Lecture~17, where we found that $\langle\alpha|\hat\rho|\alpha
\rangle$ is the \emph{normally} ordered symbol of $\hat\rho$: the $Q$ function
and the $P$ function are the normally and antinormally ordered symbols of
$\hat\rho$, respectively (up to the factor $1/\pi$). For instance,
$\Id=\frac1\pi\int|\alpha\rangle\langle\alpha|\,\dd^2\alpha$ has $\phi=1/\pi$
(\cref{L18:ex:antinormal}).

However, the antinormal form of $\hat\rho$ is not always easy to obtain, so
we need to find another way.

\section{Mehta's formula}\label{L18:sec:mehta}
\origpage{4}
We start from
\begin{equation*}
  \hat\rho = \int_{\R^2}\phi(\alpha)\,|\alpha\rangle\langle\alpha|\,\dd^2\alpha
\end{equation*}
and calculate the matrix element between the coherent states $\langle-\beta|$
and $|\beta\rangle$:
\begin{equation*}
  \langle-\beta|\hat\rho|\beta\rangle = \int_{\R^2}\phi(\alpha)\,\langle-\beta|
  \alpha\rangle\langle\alpha|\beta\rangle\,\dd^2\alpha .
\end{equation*}
With $\langle\gamma|\alpha\rangle=\exp(-\frac12|\gamma|^2-\frac12|\alpha|^2+
\gamma^*\alpha)$ (Lecture~16),
\begin{equation*}
  \langle-\beta|\alpha\rangle\langle\alpha|\beta\rangle = e^{-|\alpha|^2-|\beta
  |^2}\,e^{-\beta^*\alpha+\alpha^*\beta} ,
\end{equation*}
so that
\begin{equation}\label{L18:eq:mehta-direct}
  \langle-\beta|\hat\rho|\beta\rangle = e^{-|\beta|^2}\int_{\R^2}\phi(\alpha)\,
  e^{-|\alpha|^2}\,e^{\beta\alpha^*-\beta^*\alpha}\,\dd^2\alpha .
\end{equation}
But $\beta\alpha^*-\beta^*\alpha$ is just a Fourier-transform term in the two
variables $\alpha_1=\operatorname{Re}\alpha$ and $\alpha_2=\operatorname{Im}
\alpha$: with $\beta=\beta_1+i\beta_2$,
\begin{align*}
  \beta\alpha^*-\beta^*\alpha &= (\beta_1+i\beta_2)(\alpha_1-i\alpha_2)-
   \text{c.c.}\\
  &= \beta_1\alpha_1-i\beta_1\alpha_2+i\beta_2\alpha_1+\beta_2\alpha_2-\beta_1
   \alpha_1-i\beta_1\alpha_2+i\beta_2\alpha_1-\beta_2\alpha_2\\
  &= -2i\,(\beta_1\alpha_2-\beta_2\alpha_1) .
\end{align*}
So, \eqref{L18:eq:mehta-direct} says that $e^{|\beta|^2}\langle-\beta|\hat\rho|
\beta\rangle$ is the two-dimensional Fourier transform of $\phi(\alpha)e^{-|
\alpha|^2}$. Using
\begin{equation}\label{L18:eq:delta}
  \frac{1}{\pi^2}\int_{\R^2}e^{\beta^*\alpha-\beta\alpha^*}\,\dd^2\beta =
  \delta^{(2)}(\alpha) ,
\end{equation}
which follows from $\int\dd\beta_1\,\dd\beta_2\,e^{2i(\beta_1\alpha_2-\beta_2
\alpha_1)}=(2\pi)^2\delta(2\alpha_2)\,\delta(2\alpha_1)=\pi^2\delta^{(2)}(
\alpha)$, we can calculate the inverse two-dimensional Fourier transform
(neglecting for the moment the problem of convergence) to obtain
\begin{equation}\label{L18:eq:mehta}   
  \phi(\alpha)\,e^{-|\alpha|^2} = \frac{1}{\pi^2}\int_{\R^2}e^{|\beta|^2}\,
  \langle-\beta|\hat\rho|\beta\rangle\,e^{-\beta\alpha^*+\beta^*\alpha}\,\dd^2
  \beta .
\end{equation}
This expression is due to \citet{Mehta1967}.

\origpage{5}
\paragraph{Convergence.}
Clearly, if the integral \eqref{L18:eq:mehta} is to converge as an ordinary
integral, the term
\begin{equation*}
  e^{|\beta|^2}\langle-\beta|\hat\rho|\beta\rangle
\end{equation*}
must go to zero fast enough when $|\beta|\to\infty$. However, notice that
$\langle-\beta|\hat\rho|\beta\rangle$ is always bounded by~1.
\paragraph{Proof.}
We can always write, in the eigenstate basis $\{|\psi_k\rangle\}$ of $\hat\rho$,
\begin{equation*}
  \hat\rho = \sum_kp_k\,|\psi_k\rangle\langle\psi_k| , \qquad\text{with}\qquad
  \sum_kp_k = 1 , \quad p_k \geq 0 .
\end{equation*}
Therefore
\begin{equation*}
  \bigl|\langle-\beta|\hat\rho|\beta\rangle\bigr| = \Bigl|\sum_kp_k\langle-\beta
  |\psi_k\rangle\langle\psi_k|\beta\rangle\Bigr|
  \leq \sum_kp_k\underbrace{|\langle-\beta|\psi_k\rangle|}_{\leq\,1}\,
    \underbrace{|\langle\psi_k|\beta\rangle|}_{\leq\,1}
  \leq \sum_kp_k = 1 ,
\end{equation*}
by the Cauchy--Schwarz inequality (Lecture~17). \qed

So the factor $e^{|\beta|^2}$ can make the integrand grow very fast, and the
integral converges only if $\langle-\beta|\hat\rho|\beta\rangle$ decays faster
than $e^{-|\beta|^2}$. If instead $e^{|\beta|^2}\langle-\beta|\hat\rho|\beta
\rangle$ stays bounded or grows at most polynomially, \eqref{L18:eq:mehta}
still makes sense as the Fourier transform of a tempered distribution, and
$\phi$ is a generalized function (a $\delta$ function and its derivatives).
If it grows exponentially, $\phi$ is not even a tempered distribution. The
examples below show all three cases.

\section{Examples}\label{L18:sec:examples}
\origpage{6}
\paragraph{1) Coherent states.}
Let $\hat\rho=|\gamma\rangle\langle\gamma|$. Then
\begin{equation*}
  \langle-\beta|\hat\rho|\beta\rangle = \langle-\beta|\gamma\rangle\langle\gamma|
  \beta\rangle = e^{-|\beta|^2-|\gamma|^2}\,e^{\beta\gamma^*-\beta^*\gamma} .
\end{equation*}
This implies, with \eqref{L18:eq:mehta} and \eqref{L18:eq:delta},
\begin{align*}
  \phi(\alpha)\,e^{-|\alpha|^2} &= \frac{1}{\pi^2}\int_{\R^2}e^{-|\gamma|^2}\,e^{
  \beta(\gamma^*-\alpha^*)-\beta^*(\gamma-\alpha)}\,\dd^2\beta\\
  &= e^{-|\gamma|^2}\,\delta^{(2)}(\alpha-\gamma) = e^{-|\alpha|^2}\,\delta^{(2)}(
    \alpha-\gamma) ,
\end{align*}
that is, $\phi(\alpha)=\delta^{(2)}(\alpha-\gamma)$. Here $e^{|\beta|^2}\langle-
\beta|\hat\rho|\beta\rangle$ is bounded but does not decay, and $\phi$ is a
$\delta$ function. This was directly and trivially true from
\eqref{L18:eq:P}, because
\begin{equation*}
  |\gamma\rangle\langle\gamma| = \int_{\R^2}\phi(\alpha)\,|\alpha\rangle\langle
  \alpha|\,\dd^2\alpha
  \qquad\Longrightarrow\qquad
  \phi(\alpha) = \delta^{(2)}(\alpha-\gamma) .
\end{equation*}
A coherent state is classical: its $P$ function is a (degenerate)
probability density.

\origpage{7}
\paragraph{2) Fock states.}
Let $\hat\rho=|n\rangle\langle n|$. Then
\begin{equation*}
  \langle-\beta|\hat\rho|\beta\rangle = \langle-\beta|n\rangle\langle n|\beta
  \rangle = \frac{e^{-|\beta|^2}\bigl(-|\beta|^2\bigr)^n}{n!} ,
\end{equation*}
and
\begin{equation*}
  \phi(\alpha)\,e^{-|\alpha|^2} = \frac{1}{n!}\,\frac{1}{\pi^2}\int_{\R^2}\bigl(
  -|\beta|^2\bigr)^n\,e^{-\beta\alpha^*+\beta^*\alpha}\,\dd^2\beta .
\end{equation*}
This integral is divergent as an ordinary integral. However, if we ignore
this, we can formally write, since $\partial_\alpha\,e^{-\beta\alpha^*+\beta^*
\alpha}=\beta^*e^{-\beta\alpha^*+\beta^*\alpha}$ and $\partial_{\alpha^*}\,e^{-
\beta\alpha^*+\beta^*\alpha}=-\beta\,e^{-\beta\alpha^*+\beta^*\alpha}$
(Wirtinger derivatives, $\alpha$ and $\alpha^*$ treated as independent),
\begin{equation*}
  \phi(\alpha) = \frac{e^{|\alpha|^2}}{n!}\,\frac{\partial^{2n}}{\partial
  \alpha^{*n}\partial\alpha^n}\,\frac{1}{\pi^2}\int_{\R^2}e^{-\beta\alpha^*+
  \beta^*\alpha}\,\dd^2\beta ,
\end{equation*}
that is
\begin{equation}\label{L18:eq:Pfock}
  \phi_n(\alpha) = \frac{e^{|\alpha|^2}}{n!}\,\frac{\partial^{2n}}{\partial
  \alpha^{*n}\partial\alpha^n}\,\delta^{(2)}(\alpha) .
\end{equation}
This is a highly singular function. This occurs because the Fock state $|n
\rangle$ is a quantum state which has no classical counterpart.
Nevertheless, \eqref{L18:eq:Pfock} is a well-defined generalized function,
a finite combination of derivatives of $\delta^{(2)}(\alpha)$: here $e^{|\beta|^2}
\langle-\beta|\hat\rho|\beta\rangle$ grows only polynomially. Used in
\eqref{L18:eq:P} it gives back $|n\rangle\langle n|$ exactly
(\cref{L18:ex:fock}), and it is not a probability density, in agreement with
$p(0)=0$.

\origpage{8}
\paragraph{3) Superposition of coherent states.}
An even more singular distribution is obtained from the state
\begin{equation*}
  |\psi\rangle = a|\alpha\rangle+b|\beta\rangle ,
\end{equation*}
with $a,b\in\C$ such that $\langle\psi|\psi\rangle=1$. The function $\phi$ for
this state is ``infinitely'' singular. The expression is given by
Eq.~(11.8-21) of the book \emph{Optical Coherence and Quantum Optics} by
L.~Mandel and E.~Wolf \citep[Sec.~11.8]{MandelWolf1995}.

Its origin is easy to see with \eqref{L18:eq:mehta}. The diagonal terms
$|a|^2|\alpha\rangle\langle\alpha|$ and $|b|^2|\beta\rangle\langle\beta|$ give
$\delta$ functions. For the cross term $|\alpha\rangle\langle\beta|$ (with
$z$ as the variable of $\phi$, to avoid confusion),
\begin{equation*}
  e^{|u|^2}\langle-u|\alpha\rangle\langle\beta|u\rangle = e^{-(|\alpha|^2+|\beta|^2)/2}
  \,e^{\beta^*u-\alpha u^*} ,
\end{equation*}
whose modulus is $e^{-(|\alpha|^2+|\beta|^2)/2}\,e^{\operatorname{Re}[(\beta-\alpha
)^*u]}$: for $\alpha\neq\beta$ it grows \emph{exponentially} in some
directions of the $u$ plane. Writing $e^{\beta^*u}$ and $e^{-\alpha u^*}$ as
derivatives of the Fourier kernel, as for the Fock states, gives the formal
result
\begin{equation}\label{L18:eq:Pcross}
\begin{split}
  \phi_{|\alpha\rangle\langle\beta|}(z) &= e^{-\frac{|\alpha|^2+|\beta|^2}{2}}\,
  e^{|z|^2}\exp\Bigl(-\alpha\frac{\partial}{\partial z}-\beta^*\frac{\partial}{
  \partial z^*}\Bigr)\delta^{(2)}(z)\\
  &= e^{-\frac{|\alpha|^2+|\beta|^2}{2}}\,e^{|z|^2}\sum_{k,l=0}^{\infty}\frac{(-
    \alpha)^k(-\beta^*)^l}{k!\,l!}\,\frac{\partial^{k+l}\delta^{(2)}(z)}{
    \partial z^k\partial z^{*l}} ,
\end{split}
\end{equation}
an infinite series of derivatives of the $\delta$ function of all orders,
which is not a tempered distribution. For $\beta=\alpha$ the exponential
operator is a translation, $\exp(-\alpha\partial_z-\alpha^*\partial_{z^*})
\delta^{(2)}(z)=\delta^{(2)}(z-\alpha)$, and \eqref{L18:eq:Pcross} reduces to
$\delta^{(2)}(z-\alpha)$, as it must. Then
\begin{equation*}
  \phi_\psi(z) = |a|^2\delta^{(2)}(z-\alpha)+|b|^2\delta^{(2)}(z-\beta)+ab^*\,
  \phi_{|\alpha\rangle\langle\beta|}(z)+a^*b\,\phi_{|\beta\rangle\langle\alpha|}(z) .
\end{equation*}
More generally, among all pure states, only the coherent states have a
non-negative $P$ function \citep{Cahill1965}.

\section{The optical equivalence theorem}\label{L18:sec:equivalence}
Why is the $P$ function so important, given that it can be so singular?
Photodetectors absorb photons, and the quantities they measure, intensities
and intensity correlations, are expectation values of \emph{normally ordered}
operators \citep{Glauber1963coherence}. For a normally ordered operator $f^{(N)}(\ah,
\ad)$, \eqref{L18:eq:P} gives at once
\begin{equation}\label{L18:eq:oet}
  \operatorname{Tr}\bigl\{\hat\rho\,f^{(N)}(\ah,\ad)\bigr\} = \int_{\R^2}\phi(
  \alpha)\,\langle\alpha|f^{(N)}(\ah,\ad)|\alpha\rangle\,\dd^2\alpha
  = \int_{\R^2}\phi(\alpha)\,f^{(N)}(\alpha,\alpha^*)\,\dd^2\alpha ,
\end{equation}
because $\ah$ acts on $|\alpha\rangle$ and $\ad$ on $\langle\alpha|$. This is the
\emph{optical equivalence theorem} of Sudarshan: normally ordered quantum
expectation values are computed as averages of the corresponding classical
functions, with $\phi$ in the role of the probability density. For a
classical state this is literally a classical average; for a nonclassical
state the ``average'' is taken with a quasiprobability.

\paragraph{Sub-Poissonian light.}
The variance of the photon number is $\langle\hat n^2\rangle-\langle\hat n
\rangle^2$, with $\hat n^2=(\ad)^2\ah^2+\ad\ah$. Applying \eqref{L18:eq:oet} to
$(\ad)^2\ah^2$ and $\ad\ah$, and using $\int\phi=1$,
\begin{equation}\label{L18:eq:mandelQ}
  Q_{\mathrm M} \equiv \frac{\langle(\Delta\hat n)^2\rangle-\langle\hat n\rangle}{
  \langle\hat n\rangle} = \frac{\langle(\ad)^2\ah^2\rangle-\langle\ad\ah\rangle^2}{
  \langle\hat n\rangle} = \frac{1}{\langle\hat n\rangle}\int_{\R^2}\phi(\alpha)
  \bigl(|\alpha|^2-\langle\hat n\rangle\bigr)^2\,\dd^2\alpha .
\end{equation}
For a classical state the right-hand side is non-negative. Hence light with
$Q_{\mathrm M}<0$, called \emph{sub-Poissonian}, is necessarily nonclassical
\citep{Mandel1979}. The parameter vanishes for coherent states (Poisson
statistics) and equals $-1$ for number states, the most sub-Poissonian
states of all (\cref{L18:ex:mandel}). This criterion, and the factorization
properties of the correlation functions of classical fields studied by
\citet{TitulaerGlauber1965}, turn the abstract definition of
\cref{L18:sec:classical} into experimental tests.

\section{P, W and Q compared}\label{L18:sec:compare}
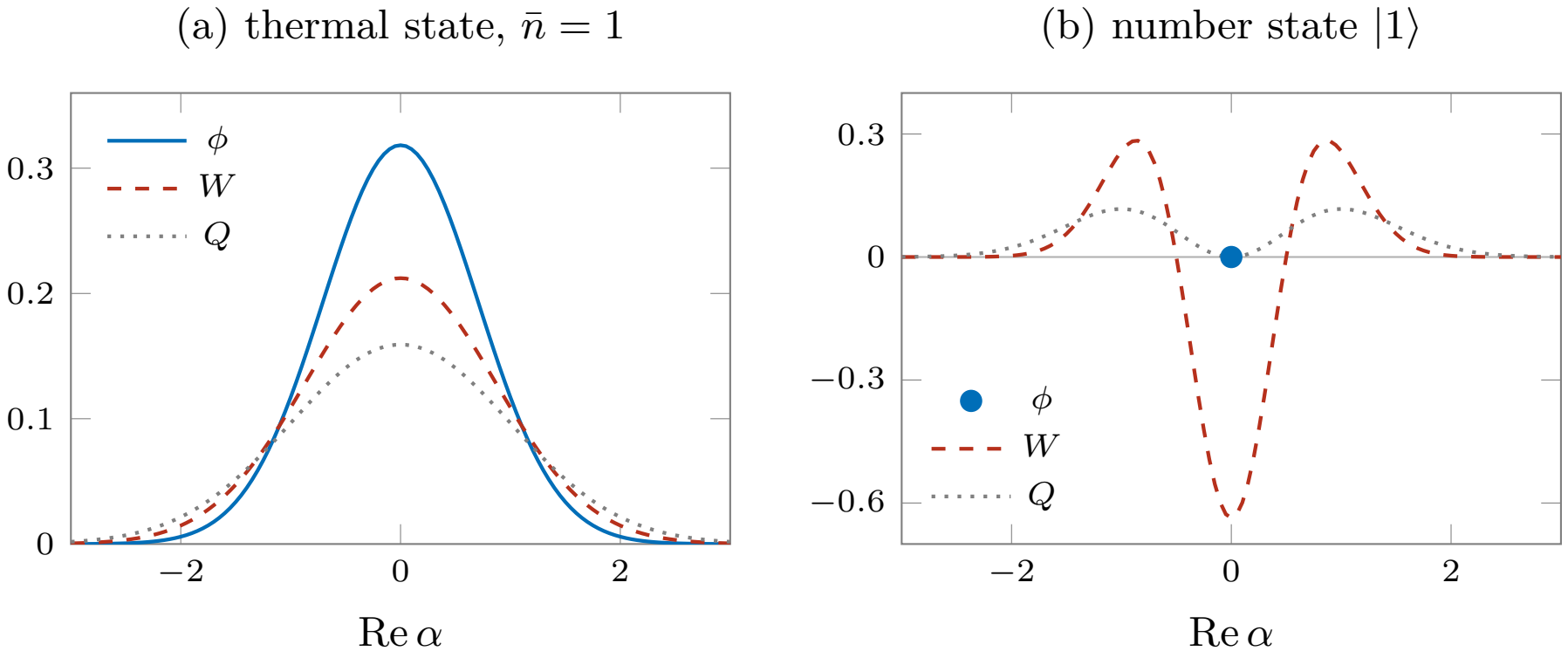
\begin{figure}[t]
\centering
\begin{tikzpicture}
\begin{groupplot}[
    group style={group size=2 by 1, horizontal sep=1.3cm},
    width=0.52\linewidth, height=5.0cm,
    xmin=-3, xmax=3, xtick={-2,0,2},
    xlabel={$\operatorname{Re}\alpha$},
    every axis label/.style={font=\small}, ticklabel style={font=\scriptsize},
    title style={font=\small},
    yticklabel style={/pgf/number format/fixed},
    axis line style={gray}, tick style={gray},
    legend style={font=\scriptsize, draw=none, fill=none},
    every axis plot/.append style={thick, samples=121}]
  \nextgroupplot[title={(a) thermal state, $\bar n=1$},
                 ymin=0, ymax=0.36, ytick={0,0.1,0.2,0.3},
                 legend style={at={(0.03,0.97)}, anchor=north west}]
    \addplot[NavyBlue, domain=-3:3] {exp(-x^2)/pi};
    \addlegendentry{$\phi$}
    \addplot[BrickRed, dashed, domain=-3:3] {exp(-x^2/1.5)/(1.5*pi)};
    \addlegendentry{$W$}
    \addplot[gray, dotted, domain=-3:3] {exp(-x^2/2)/(2*pi)};
    \addlegendentry{$Q$}
  \nextgroupplot[title={(b) number state $|1\rangle$},
                 ymin=-0.7, ymax=0.4, ytick={-0.6,-0.3,0,0.3},
                 legend style={at={(0.02,0.03)}, anchor=south west}]
    \draw[gray!60, thin] (axis cs:-3,0) -- (axis cs:3,0);
    \addplot[NavyBlue, only marks, mark=*, mark size=2pt] coordinates {(0,0)};
    \addlegendentry{$\phi$}
    \addplot[BrickRed, dashed, domain=-3:3] {2*(4*x^2-1)*exp(-2*x^2)/pi};
    \addlegendentry{$W$}
    \addplot[gray, dotted, domain=-3:3] {x^2*exp(-x^2)/pi};
    \addlegendentry{$Q$}
\end{groupplot}
\end{tikzpicture}
\caption{The three phase-space functions along the real axis
($\operatorname{Im}\alpha=0$), normalized in the $\alpha$ plane. (a)~Thermal
state with $\bar n=1$: $\phi$, $W$ and $Q$ are Gaussians $e^{-|\alpha|^2/\sigma}/(
\pi\sigma)$ with $\sigma=\bar n$, $\bar n+\frac12$ and $\bar n+1$. (b)~Number
state $|1\rangle$: $W$ is negative around the origin, where it reaches $-2/\pi$,
$Q$ is a non-negative ring, and $\phi$ is the singular distribution
\eqref{L18:eq:Pfock} concentrated at $\alpha=0$ (dot).}
\label{L18:fig:PWQ}
\end{figure}

We now have three phase-space functions for the same state: the $P$
function, the Wigner function (Lecture~15) and the Husimi function $Q(\alpha)=
\langle\alpha|\hat\rho|\alpha\rangle/\pi$ (Lecture~17). In the complex
$\alpha$ plane we normalize all three to $\int\dots\dd^2\alpha=1$; the Wigner
function of Lecture~15 becomes $W(\alpha)=2\,W_\psi(x,p)$ with $x=\sqrt2
\operatorname{Re}\alpha$, $p=\sqrt2\operatorname{Im}\alpha$, because $\dd x\,
\dd p=2\,\dd^2\alpha$. Inserting \eqref{L18:eq:P} in their definitions gives
\begin{equation}\label{L18:eq:smooth}
  Q(\alpha) = \frac1\pi\int_{\R^2}\phi(\beta)\,e^{-|\alpha-\beta|^2}\,\dd^2\beta ,
  \qquad
  W(\alpha) = \frac2\pi\int_{\R^2}\phi(\beta)\,e^{-2|\alpha-\beta|^2}\,\dd^2\beta ,
\end{equation}
because $|\langle\alpha|\beta\rangle|^2=e^{-|\alpha-\beta|^2}$ and the Wigner
function of $|\beta\rangle$ is $(2/\pi)e^{-2|\alpha-\beta|^2}$. $W$ and $Q$ are
the $P$ function smoothed by Gaussians, the wider one for $Q$. Smoothing
cures the singularities: $Q$ is always a smooth non-negative function, $W$ is
smooth but may be negative, and $\phi$ may be singular. It also implies that
a classical state, $\phi\geq0$, has $W\geq0$ and $Q\geq0$. The converse is
false: a squeezed vacuum has a positive Gaussian Wigner function but is
nonclassical. \Cref{L18:fig:PWQ} compares the three functions for a thermal
state, for which all of them are Gaussians (\cref{L18:ex:thermal}), and for
the number state $|1\rangle$.

\section{Exercises}\label{L18:sec:exercises}
\ifsolutions
Solutions are given in \cref{L18:sec:solutions}.
\fi

\begin{exercise}[Thermal light]\label{L18:ex:thermal}
The thermal state with mean photon number $\bar n$ is $\hat\rho_{\text{th}}=
\sum_np_n|n\rangle\langle n|$, with $p_n=\bar n^n/(\bar n+1)^{n+1}$.
\begin{enumerate}[label=(\alph*)]
\item Show that $e^{|\beta|^2}\langle-\beta|\hat\rho_{\text{th}}|\beta\rangle=e^{-s|
  \beta|^2}/(\bar n+1)$, with $s=\bar n/(\bar n+1)$, so that
  \eqref{L18:eq:mehta} converges.
\item Deduce that $\phi_{\text{th}}(\alpha)=e^{-|\alpha|^2/\bar n}/(\pi\bar n)$:
  thermal light is classical.
\item Check that \eqref{L18:eq:pn} gives back $p_n$, and compute $W$ and $Q$
  from \eqref{L18:eq:smooth}.
\end{enumerate}
\end{exercise}

\begin{exercise}[The P function of a number state]\label{L18:ex:fock}
Show that \eqref{L18:eq:Pfock}, inserted in \eqref{L18:eq:P}, gives back
$|n\rangle\langle n|$, by computing the matrix elements $\langle k|\hat\rho|l
\rangle$. (Integrate by parts, with $\int(\partial_\alpha f)\,g\,\dd^2\alpha=
-\int f\,\partial_\alpha g\,\dd^2\alpha$.)
\end{exercise}

\begin{exercise}[Mandel's parameter]\label{L18:ex:mandel}
\begin{enumerate}[label=(\alph*)]
\item Derive \eqref{L18:eq:mandelQ}.
\item Compute $Q_{\mathrm M}$ for a coherent state, a thermal state and a
  number state $|n\rangle$, $n\geq1$.
\end{enumerate}
\end{exercise}

\begin{exercise}[Antinormal symbols and a duality]\label{L18:ex:antinormal}
\begin{enumerate}[label=(\alph*)]
\item Use \eqref{L18:eq:antinormal}, extended to any operator, to find the
  functions $\phi_A$ of $\Id$, $\ah\ad$ and $\ad\ah$.
\item Show that $\operatorname{Tr}\{\hat A\hat B\}=\int\phi_A(\alpha)\,\langle
  \alpha|\hat B|\alpha\rangle\,\dd^2\alpha$, and deduce that antinormally ordered
  expectation values are averages over the $Q$ function.
\end{enumerate}
\end{exercise}

\begin{exercise}[The cross term]\label{L18:ex:cross}
Show that \eqref{L18:eq:Pcross}, inserted in \eqref{L18:eq:P}, gives back
$|\alpha\rangle\langle\beta|$, by computing its matrix elements $\langle k|\cdot|
l\rangle$.
\end{exercise}

\ifsolutions
\section{Solutions to the exercises}\label{L18:sec:solutions}

\paragraph{Exercise~\ref*{L18:ex:thermal}.}
(a)~With $\langle-\beta|n\rangle\langle n|\beta\rangle=e^{-|\beta|^2}(-|\beta|^2)^n/
n!$,
\begin{equation*}
  e^{|\beta|^2}\langle-\beta|\hat\rho_{\text{th}}|\beta\rangle = \frac{1}{\bar n+1}
  \sum_n\frac{1}{n!}\Bigl(-\frac{\bar n|\beta|^2}{\bar n+1}\Bigr)^n = \frac{e^{-s|
  \beta|^2}}{\bar n+1} ,
\end{equation*}
a Gaussian, so the integral converges.
(b)~With $\beta=\beta_1+i\beta_2$ and $\beta^*\alpha-\beta\alpha^*=2i(\beta_1
\alpha_2-\beta_2\alpha_1)$, the Gaussian integrals
$\int\dd\beta_j\,e^{-s\beta_j^2+2ik\beta_j}=\sqrt{\pi/s}\,e^{-k^2/s}$ give
\begin{equation*}
  \phi\,e^{-|\alpha|^2} = \frac{1}{\pi^2(\bar n+1)}\,\frac\pi s\,e^{-|\alpha|^2/s}
  = \frac{1}{\pi\bar n}\,e^{-|\alpha|^2(\bar n+1)/\bar n} ,
\end{equation*}
that is, $\phi_{\text{th}}=e^{-|\alpha|^2/\bar n}/(\pi\bar n)$, a Gaussian
probability density.
(c)~With $t=|\alpha|^2$ and $\dd^2\alpha\to\pi\,\dd t$,
\begin{equation*}
  p(n) = \frac{1}{\bar n\,n!}\int_0^\infty t^n\,e^{-t(1+1/\bar n)}\,\dd t =
  \frac{1}{\bar n}\Bigl(\frac{\bar n}{\bar n+1}\Bigr)^{n+1} = \frac{\bar n^n}{(
  \bar n+1)^{n+1}} .
\end{equation*}
The convolution of two Gaussians $e^{-|\alpha|^2/\sigma_1}/(\pi\sigma_1)$ and
$e^{-|\alpha|^2/\sigma_2}/(\pi\sigma_2)$ is the Gaussian with $\sigma=\sigma_1+
\sigma_2$. Hence \eqref{L18:eq:smooth} gives $\sigma=\bar n+\frac12$ for $W$ and
$\sigma=\bar n+1$ for $Q$, as in \cref{L18:fig:PWQ}(a).

\paragraph{Exercise~\ref*{L18:ex:fock}.}
With $\langle k|\alpha\rangle\langle\alpha|l\rangle=e^{-|\alpha|^2}\alpha^k(\alpha^*
)^l/\sqrt{k!\,l!}$, the factor $e^{|\alpha|^2}$ of \eqref{L18:eq:Pfock} cancels, and
$2n$ integrations by parts (each giving a sign $-1$, so that the total sign is
$+1$) give
\begin{equation*}
  \langle k|\hat\rho|l\rangle = \frac{1}{n!\sqrt{k!\,l!}}\,\Bigl[\frac{\partial^{2n}
  }{\partial\alpha^{*n}\partial\alpha^n}\,\alpha^k(\alpha^*)^l\Bigr]_{\alpha=0} =
  \frac{(n!)^2\,\delta_{kn}\delta_{ln}}{n!\;n!} = \delta_{kn}\delta_{ln} .
\end{equation*}
In particular \eqref{L18:eq:pn} gives $p(k)=\delta_{kn}$.

\paragraph{Exercise~\ref*{L18:ex:mandel}.}
(a)~$\hat n^2=\ad\ah\ad\ah=(\ad)^2\ah^2+\ad\ah$, so $\langle(\Delta\hat n)^2\rangle-
\langle\hat n\rangle=\langle(\ad)^2\ah^2\rangle-\langle\ad\ah\rangle^2$. By
\eqref{L18:eq:oet} this is $\int\phi|\alpha|^4-(\int\phi|\alpha|^2)^2=\int\phi\,(|
\alpha|^2-\langle\hat n\rangle)^2$, where we used $\int\phi=1$ and $\int\phi|\alpha|^2
=\langle\hat n\rangle$.
(b)~Coherent state: $\phi=\delta^{(2)}(\alpha-\gamma)$ and $|\alpha|^2=\langle
\hat n\rangle$ on its support, so $Q_{\mathrm M}=0$. Thermal state: $|\alpha|^2$
is exponentially distributed with mean $\bar n$ and variance $\bar n^2$, so
$Q_{\mathrm M}=\bar n$ (super-Poissonian). Number state: $\langle(\ad)^2\ah^2
\rangle=n(n-1)$, so $Q_{\mathrm M}=[n(n-1)-n^2]/n=-1$.

\paragraph{Exercise~\ref*{L18:ex:antinormal}.}
(a)~$\Id$ is already antinormally ordered with symbol~1, so $\phi_I=1/\pi$,
which is the resolution of the identity. $\ah\ad$ gives $\phi=|\alpha|^2/\pi$.
Since $\ad\ah=\ah\ad-1$, its function is $(|\alpha|^2-1)/\pi$, negative near the
origin (no contradiction: $\ad\ah$ is not a density operator).
(b)~$\operatorname{Tr}\{\hat A\hat B\}=\int\phi_A(\alpha)\operatorname{Tr}\{|\alpha
\rangle\langle\alpha|\hat B\}\,\dd^2\alpha$. With $\hat B=\hat\rho$ and $\hat A=
g^{(A)}(\ah,\ad)$ antinormally ordered, $\phi_A=g^{(A)}(\alpha,\alpha^*)/\pi$ and
$\langle g^{(A)}\rangle=\int g^{(A)}(\alpha,\alpha^*)\,Q(\alpha)\,\dd^2\alpha$. The
roles of $P$ and $Q$ are exchanged with respect to \eqref{L18:eq:oet}.

\paragraph{Exercise~\ref*{L18:ex:cross}.}
With $\langle k|z\rangle\langle z|l\rangle=e^{-|z|^2}z^k(z^*)^l/\sqrt{k!\,l!}$, the
factor $e^{|z|^2}$ cancels. Moving the exponential differential operator onto
the test function by integration by parts changes its sign:
\begin{align*}
  \int\phi_{|\alpha\rangle\langle\beta|}(z)\,\langle k|z\rangle\langle z|l\rangle\,
  \dd^2z &= \frac{e^{-\frac{|\alpha|^2+|\beta|^2}{2}}}{\sqrt{k!\,l!}}\,\Bigl[e^{\alpha
  \partial_z+\beta^*\partial_{z^*}}\,z^k(z^*)^l\Bigr]_{z=0}\\
  &= e^{-\frac{|\alpha|^2+|\beta|^2}{2}}\,\frac{\alpha^k(\beta^*)^l}{\sqrt{k!\,l!}} ,
\end{align*}
because $e^{\alpha\partial_z+\beta^*\partial_{z^*}}$ shifts $z\to z+\alpha$ and
$z^*\to z^*+\beta^*$ independently. The right-hand side is $\langle k|\alpha
\rangle\langle\beta|l\rangle$.
\fi

% ...
%
%
\lecture{19}{Functions and Functionals}
\renewcommand{\origprefix}{FF}   

\begin{lecturesummary}
A \emph{functional} assigns a number to a whole function, in the same way as a
function assigns a number to a number. In this lecture we make this idea
precise, introduce the \emph{functional derivative} by approximating a function
by its values on a finite grid, and show that this definition leads to the
\emph{Gateaux derivative}, which is the formula used in practice. We then work
out the basic rules of functional calculus on several examples, including the
length of a curve, and point out the role of boundary terms when the functional
contains derivatives of the function.
\end{lecturesummary}

\lecturetoc

\section{Why functionals?}\label{L19:sec:intro}

In elementary mechanics the unknown is a number, or a finite set of numbers.
In most of theoretical physics, the unknown is a whole \emph{function}: a
trajectory $q(t)$, a field configuration $\bm{A}(\bm{r},t)$, the electron
density $n(\bm{r})$ of an atom, or the path followed by a light ray.
Quantities that depend on such a function as a whole are functionals, and the
equations that determine the function are obtained by differentiating these
functionals. A few examples, all of which will appear in this course, are:

\begin{itemize}
  \item \textbf{Variational principles.} The action
        $S[q]=\int L(q,\dot q,t)\,\dd t$ is a functional of the trajectory.
        Hamilton's principle states that the physical trajectory makes $S$
        stationary, $\delta S/\delta q(t)=0$, which is the Euler--Lagrange
        equation \citep{GelfandFomin1963} (see \cref{L19:sec:EL}). Fermat's
        principle of geometrical optics has the same structure, with the
        optical path length in place of the action.
  \item \textbf{Field theory.} The Maxwell equations follow from the action of
        the electromagnetic field, which is a functional of the potentials.
        This Lagrangian formulation is the starting point for the canonical
        quantisation of the radiation field \citep{GreinerReinhardt1996}.
  \item \textbf{Generating functionals.} The correlation functions of a
        quantum field can be collected into a single generating functional,
        from which they are recovered by functional differentiation with
        respect to an external source. This is the language of the
        path-integral approach to quantum fields
        \citep{GreinerReinhardt1996}.
  \item \textbf{Density-functional theory.} The ground-state energy of a
        many-electron system is a functional of the electron density
        \citep{ParrYang1989,EngelDreizler2011,Capelle2006}.
\end{itemize}

In what follows we first recall what a function is (\cref{L19:sec:functions}),
define functionals and give examples (\cref{L19:sec:functionals}), construct the
functional derivative (\cref{L19:sec:fd}), derive from it the Gateaux derivative
(\cref{L19:sec:gateaux}), and finally learn how to compute with it
(\cref{L19:sec:rules}).

\paragraph{A warning about notation.}
The symbol $\delta$ will be used in four different ways, as is customary in
physics: $\delta f$ (or $\delta x$) is a small change of $f$ (or $x$);
$\delta(x)$ is the Dirac delta function; $\delta_{kl}$ is the Kronecker
delta; and $\delta F/\delta f(x)$ is the functional derivative. The meaning is
always clear from the context, but it is worth keeping the four apart.

\section{Functions}\label{L19:sec:functions}
\origpage{1}
We start from the definition given by Spivak in his \emph{Calculus}
\citep[Ch.~3]{Spivak2008}:

\begin{quote}
\enquote{A \textsc{function} is a rule which assigns, to each of certain real
numbers, some other real number.}
\end{quote}

\noindent
In physics we shall allow the numbers to be real \emph{or complex}. If we call
the function $f$, we write
\begin{equation}\label{L19:eq:function}
  f\colon x \mapsto y = f(x),
\end{equation}
where $f(x)$ denotes the \emph{value of $f$ at $x$}. It is important to
distinguish the function $f$ (the rule) from its value $f(x)$ (a number).

The definition above relies on the intuitive word \enquote{rule}. A more modern
definition, which avoids it, is the following \citep[Ch.~3]{Spivak2008}:

\begin{quote}
\enquote{A function is a collection of pairs of numbers with the following
property: if $(a,b)$ and $(a,c)$ are both in the collection, then $b=c$; in
other words, the collection must not contain two different pairs with the same
first element.}
\end{quote}

\noindent
In this language a function \emph{is} its graph: the set of all pairs
$\bigl(x,f(x)\bigr)$. The only requirement is that each first element appears
only once, so that the value $f(x)$ is unambiguous.

\begin{figure}[t]
\centering
\begin{subfigure}[b]{0.48\textwidth}
\centering
\begin{tikzpicture}[>=Stealth, scale=0.9, dot/.style={circle,fill,inner sep=1.1pt}]
  \draw[thick] (0,0) ellipse (1.15 and 1.35);
  \draw[thick] (3.9,0) ellipse (1.15 and 1.35);
  \node at (0,1.65) {$A$};
  \node at (3.9,1.65) {$B$};
  \node[dot,label=left:{$a_1$}] (a1) at ( 0.05, 0.70) {};
  \node[dot,label=left:{$a_2$}] (a2) at ( 0.45, 0.18) {};
  \node[dot,label=left:{$a_3$}] (a3) at ( 0.05,-0.35) {};
  \node[dot,label=left:{$a_n$}] (an) at ( 0.45,-0.85) {};
  \node[dot,label=right:{$b_1$}] (b1) at (3.40, 0.75) {};
  \node[dot,label=right:{$b_2$}] (b2) at (3.45,-0.05) {};
  \node[dot,label=right:{$b_3$}] (b3) at (4.20, 0.35) {};
  \node[dot,label=right:{$b_n$}] (bn) at (3.70,-0.85) {};
  \draw[->,shorten <=2pt,shorten >=2pt] (a1) to[bend left=12] (b1);
  \draw[->,shorten <=2pt,shorten >=2pt] (a2) to (b2);
  \draw[->,shorten <=2pt,shorten >=2pt] (a3) to[bend right=8] (b2);
  \draw[->,shorten <=2pt,shorten >=2pt] (an) to (bn);
  \node at (1.95,1.25) {$f$};
\end{tikzpicture}
\caption{A function $f\colon A\to B$.}
\end{subfigure}\hfill
\begin{subfigure}[b]{0.48\textwidth}
\centering
\begin{tikzpicture}[>=Stealth, scale=0.9, dot/.style={circle,fill,inner sep=1.1pt}]
  \draw[thick] (0,0) ellipse (1.15 and 1.35);
  \draw[thick] (3.9,0) ellipse (1.15 and 1.35);
  \node at (0,1.65) {$A$};
  \node at (3.9,1.65) {$B$};
  \node[dot,label=left:{$a_1$}] (a1) at ( 0.05, 0.70) {};
  \node[dot,label=left:{$a_2$}] (a2) at ( 0.45, 0.18) {};
  \node[dot,label=left:{$a_3$}] (a3) at ( 0.05,-0.35) {};
  \node[dot,label=left:{$a_n$}] (an) at ( 0.45,-0.85) {};
  \node[dot,label=right:{$b_1$}] (b1) at (3.40, 0.75) {};
  \node[dot,label=right:{$b_2$}] (b2) at (3.45,-0.05) {};
  \node[dot,label=right:{$b_3$}] (b3) at (4.20, 0.35) {};
  \node[dot,label=right:{$b_n$}] (bn) at (3.70,-0.85) {};
  \draw[->,shorten <=2pt,shorten >=2pt] (a1) to[bend left=12] (b1);
  \draw[->,shorten <=2pt,shorten >=2pt,BrickRed,thick] (a2) to (b2);
  \draw[->,shorten <=2pt,shorten >=2pt,BrickRed,thick] (a2) to[bend left=10] (b3);
  \draw[->,shorten <=2pt,shorten >=2pt] (a3) to[bend right=8] (b2);
  \draw[->,shorten <=2pt,shorten >=2pt] (an) to (bn);
\end{tikzpicture}
\caption{Not a function: $a_2$ has two values.}
\end{subfigure}
\caption{(a) A function assigns to each element of the domain $A$ exactly
one element of the codomain $B$. Two elements may share the same value
($a_2$ and $a_3$), and some elements of $B$ may not be reached at all
($b_3$). (b) A rule that assigns two values to the same element $a_2$
violates the definition: the pairs $(a_2,b_2)$ and $(a_2,b_3)$ have the same
first element.}
\label{L19:fig:mapping}
\end{figure}
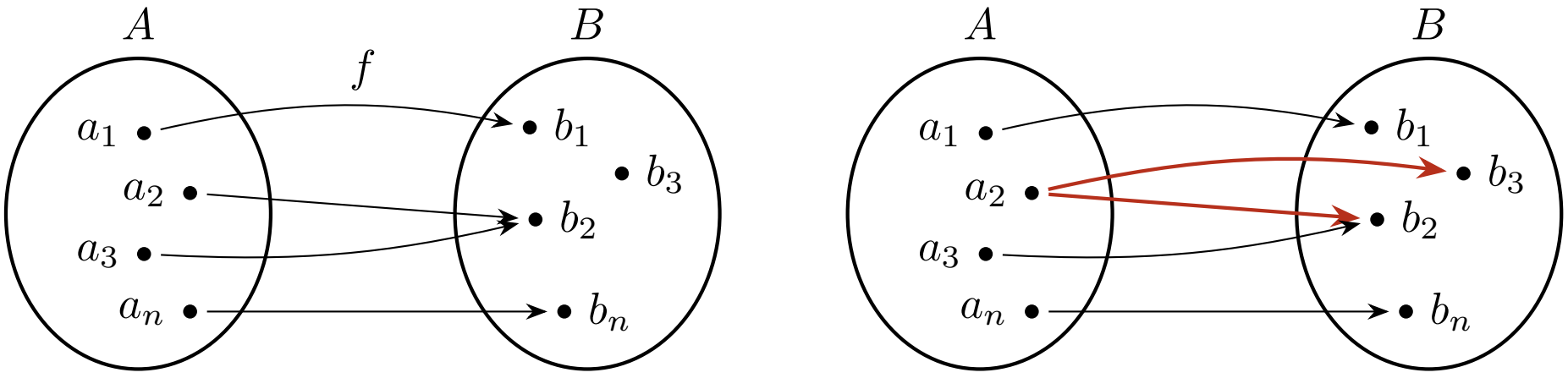

If $a\in A$ and $b\in B$ for every pair $(a,b)$ of the function, then $A$ is
called the \textsc{domain} of $f$ and $B$ the \textsc{codomain} of $f$, and one
writes $f\colon A\to B$. The situation is sketched in \cref{L19:fig:mapping}: two
different elements of the domain may have the same value, but one element of
the domain can never have two different values. Moreover, not every element
of the codomain needs to be reached; the set of values actually taken,
$f(A)\subseteq B$, is called the \emph{image} (or range) of $f$.

\section{Functionals}\label{L19:sec:functionals}
\subsection{Definition and a first example}
\origpage{2}
Replacing in Spivak's first definition the word \enquote{numbers} by
\enquote{functions} gives the definition of a functional:

\begin{definition}[Functional]
A \textsc{functional} is a rule which assigns, to each of certain functions,
some real or complex number.
\end{definition}

\begin{figure}[t]
\centering
\begin{tikzpicture}[>=Stealth, scale=1.05,
                    dot/.style={circle,fill,inner sep=1.2pt}]
  \draw[->] (-0.2,0) -- (6.4,0) node[below] {$x$};
  \draw[->] (0,-0.2) -- (0,4.3) node[left] {$y$};
  \draw[gray!70, densely dotted, thick] (1.2,1.0) -- (5.2,3.0);
  \draw[thick] plot[smooth,tension=0.7] coordinates
       {(1.2,1.0) (2.5,1.55) (3.6,1.75) (4.5,2.2) (5.2,3.0)};
  \draw[thick,dashed,MidnightBlue] plot[smooth,tension=0.7] coordinates
       {(1.2,1.0) (1.9,2.35) (3.1,3.55) (4.4,3.75) (5.2,3.0)};
  \node[dot] at (1.2,1.0) {};
  \node[dot] at (5.2,3.0) {};
  \draw[densely dotted] (1.2,0) -- (1.2,1.0) -- (0,1.0);
  \draw[densely dotted] (5.2,0) -- (5.2,3.0) -- (0,3.0);
  \draw[densely dotted] (3.6,0) -- (3.6,1.75) -- (0,1.75);
  \node[dot,inner sep=0.9pt] at (3.6,1.75) {};
  \node[below] at (1.2,0) {$x_0$};
  \node[below] at (3.6,0) {$x$};
  \node[below] at (5.2,0) {$x_1$};
  \node[left]  at (0,1.0) {$y_0$};
  \node[left]  at (0,1.75) {$f(x)$};
  \node[left]  at (0,3.0) {$y_1$};
  \node at (2.55,1.2) {$f(x)$};
  \node[MidnightBlue] at (3.3,4.0) {$g(x)$};
\end{tikzpicture}
\caption{Two curves $y=f(x)$ (solid) and $y=g(x)$ (dashed) connecting the
same end points $(x_0,y_0)$ and $(x_1,y_1)$. The length functional
\eqref{L19:eq:length} assigns a different number to each of them. The dotted
straight segment is the shortest curve between the two points; in
\cref{L19:sec:length} we shall recover this fact from the functional derivative
of $L$.}
\label{L19:fig:length}
\end{figure}
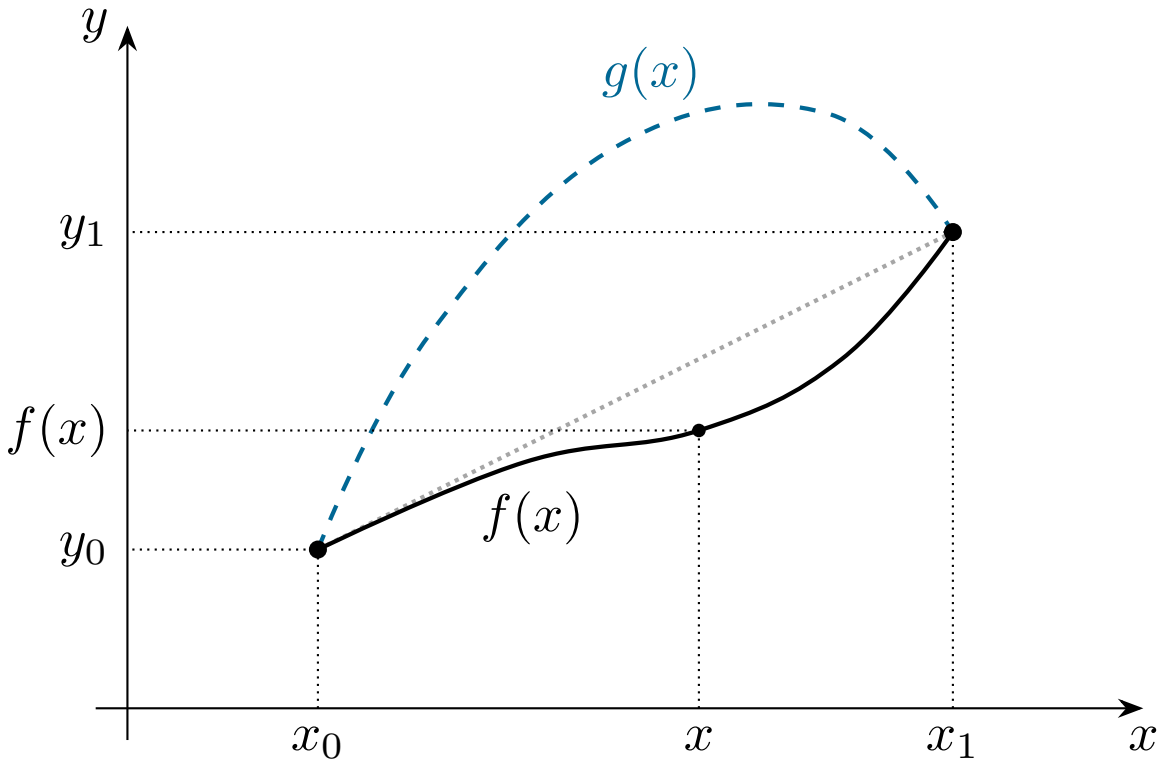

A simple example comes from geometry. Consider a curve in the plane, given by
the equation $y=f(x)$, which connects the two points
$\bigl(x_0, y_0=f(x_0)\bigr)$ and $\bigl(x_1, y_1=f(x_1)\bigr)$.
The length $L$ of the curve is a functional of $f$:
\begin{equation}\label{L19:eq:length}
  L[f] = \int_{x_0}^{x_1} \sqrt{1+\left(\frac{\dd f}{\dd x}\right)^{2}}\;\dd x .
\end{equation}
The integrand follows from Pythagoras' theorem: an infinitesimal piece of the
curve has length
$\dd s=\sqrt{\dd x^2+\dd y^2}=\sqrt{1+(\dd y/\dd x)^2}\,\dd x$, and
$L$ is the sum of all these pieces.
If we take a different function $g(x)$ through the same two end points
(\cref{L19:fig:length}), the length of the curve will be different, and given by
\begin{equation}\label{L19:eq:length-g}
  L[g] = \int_{x_0}^{x_1} \sqrt{1+\left(\frac{\dd g}{\dd x}\right)^{2}}\;\dd x .
\end{equation}
The functional $L$ is the same rule in both cases; only its argument has
changed. Note that the value $L[f]$ depends on the values of $f$ (more
precisely, of its derivative) at \emph{all} points of the interval
$[x_0,x_1]$, and not on a single value $f(x)$.

\origpage{3}
So (\emph{repetita juvant}) a functional is a mapping between a function
$f(x)$, defined over some interval $x\in[a,b]$, and a number
\begin{equation}\label{L19:eq:F-of-f}
  F = F[f],
\end{equation}
which depends on the values of the function $f$ over \emph{all} points of the
interval. The square brackets are the usual notation for this dependence: in
$F[f]$ the function $f$ as a whole is the argument, whereas in an ordinary
function $F(y)$ the argument is a single number $y$.

\subsection{More examples}\label{L19:sec:examples}
The following functionals of a function $f$ defined on $[a,b]$ will be used
throughout the lecture.

\begin{itemize}[leftmargin=1.2em]
\item \textbf{A linear functional.} With a given function $K$, called the
  \emph{kernel},
  \begin{equation}\label{L19:eq:F1}
    F_1[f] = \int_a^b K(x_0,x)\,f(x)\,\dd x ,
  \end{equation}
  where $x_0$ is a fixed parameter. The functional is linear because
  $F_1[\lambda f+\mu g]=\lambda F_1[f]+\mu F_1[g]$ for all numbers
  $\lambda,\mu$ and all functions $f,g$.

\item \textbf{A non-linear (local) functional.}
  \begin{equation}\label{L19:eq:F2}
    F_2[f] = \int_a^b [f(x)]^{2}\,\dd x .
  \end{equation}
  The integrand depends only on the value of $f$ at the integration point $x$;
  such functionals are called \emph{local}.

\item \textbf{A functional containing derivatives (semi-local).}%
  \footnote{In the handwritten notes this example was listed as
  \enquote{non-local functional (1)}, because it depends on $f$ through its
  derivative, like $L[f]$. In the current literature, and in particular in
  density-functional theory, a functional that depends on $f$ and on a finite
  number of its derivatives at the \emph{same} point is usually called
  \emph{semi-local}: the derivative only probes an infinitesimal neighbourhood
  of $x$. The name \emph{non-local} is then reserved for functionals like
  $F_4$, which couple the values of $f$ at different points.}
  \begin{equation}\label{L19:eq:F3}
    F_3[f] = \int_a^b \left\{ -[f(x)]^{2} + [f(x)]^{4}
             + \left[\frac{\dd f(x)}{\dd x}\right]^{2} \right\} \dd x .
  \end{equation}
  The length $L[f]$ of \cref{L19:eq:length} is also of this type.

\item \textbf{A non-local functional.}
  \begin{equation}\label{L19:eq:F4}
    F_4[f] = \int_a^b \dd x \int_a^b \dd x'\; f(x)\,K(x,x')\,f(x') ,
  \end{equation}
  where the kernel $K(x,x')$ connects the values of $f$ at the two points $x$
  and $x'$. A physical example of this type is the electrostatic (Hartree)
  energy of a charge distribution $n(\bm r)$, in which
  $K(\bm r,\bm r')\propto 1/|\bm r-\bm r'|$ \citep{ParrYang1989}.
\end{itemize}

\origpage{4}
Functionals can of course also depend on functions of several variables,
$f(\bm r)=f(x,y,z)$. An example is the three-dimensional version of $F_3$,
\begin{equation}\label{L19:eq:F5}
  F_5[f] = \int_D \Bigl\{ -[f(\bm r)]^{2} + [f(\bm r)]^{4}
           + \nabla f\cdot\nabla f \Bigr\}\,\dd x\,\dd y\,\dd z ,
\end{equation}
where $D\subset\R^3$ is the integration domain.
Functionals of exactly this form, with a quadratic and a quartic term and a
gradient term that penalises rapid spatial variations, appear in the
Ginzburg--Landau theory of phase transitions and in scalar ($\phi^4$) field
theory.

\section{The functional derivative}\label{L19:sec:fd}
\subsection{Reminder: the derivative of a function}

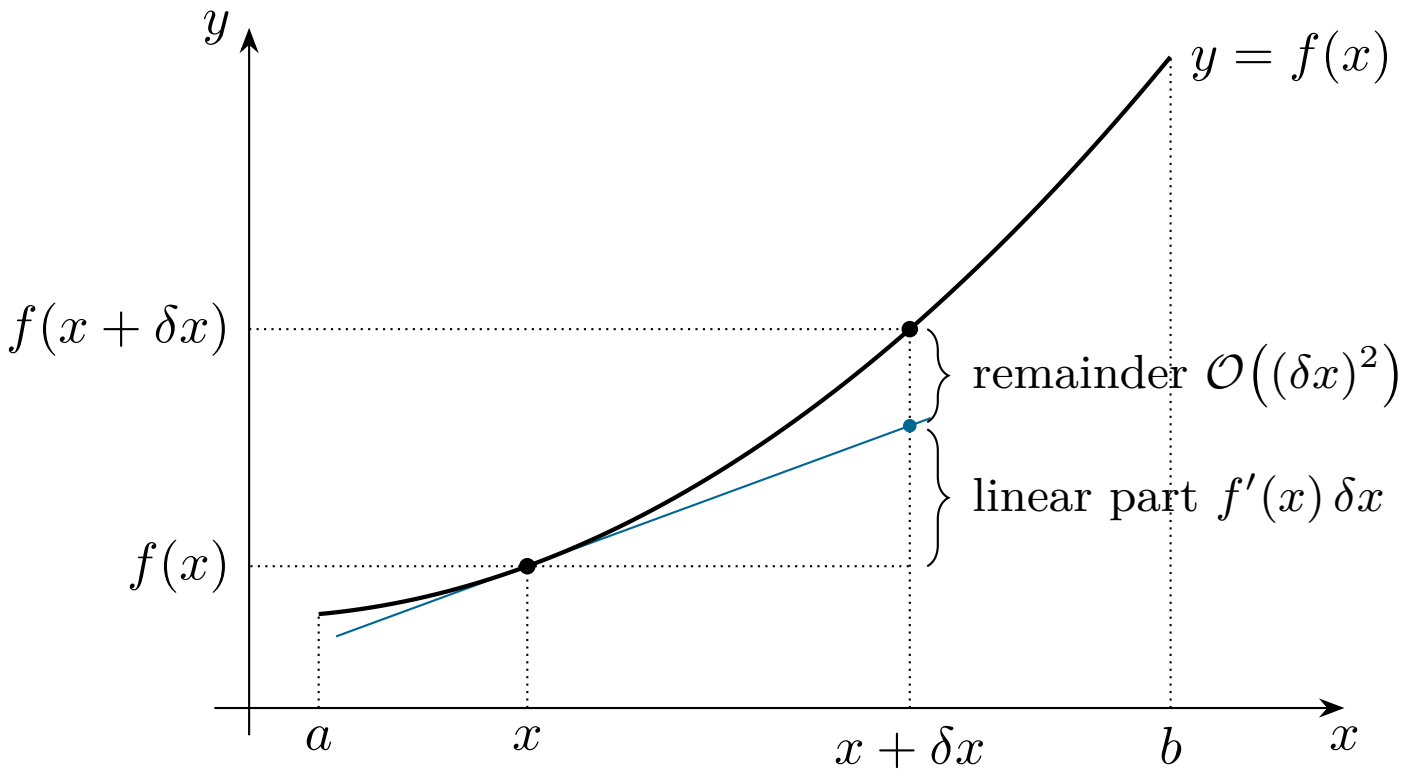
\begin{figure}[t]
\centering
\begin{tikzpicture}[>=Stealth, xscale=1.15, yscale=1.2,
    declare function={ff(\x)=0.5+0.11*\x*\x; fp(\x)=0.22*\x;},
    dot/.style={circle,fill,inner sep=1.1pt}]
  \def\xa{0.4}\def\xb{5.3}\def\xo{1.6}\def\dx{2.2}
  \pgfmathsetmacro{\yo}{ff(\xo)}
  \pgfmathsetmacro{\yl}{ff(\xo)+fp(\xo)*\dx}
  \pgfmathsetmacro{\xd}{\xo+\dx}
  \pgfmathsetmacro{\yt}{ff(\xd)}
  \draw[->] (-0.2,0) -- (6.3,0) node[below] {$x$};
  \draw[->] (0,-0.15) -- (0,3.75) node[left] {$y$};
  \draw[MidnightBlue] ({\xo-1.1},{\yo-1.1*fp(\xo)}) -- ({\xd+0.12},{\yo+(\dx+0.12)*fp(\xo)});
  \draw[thick,domain=\xa:\xb,samples=80] plot (\x,{ff(\x)})
       node[right] {$y=f(x)$};
  \draw[densely dotted] (\xa,0) -- (\xa,{ff(\xa)});
  \draw[densely dotted] (\xb,0) -- (\xb,{ff(\xb)});
  \node[below] at (\xa,0) {$a$};
  \node[below] at (\xb,0) {$b$};
  \draw[densely dotted] (\xo,0) -- (\xo,\yo) -- (0,\yo);
  \draw[densely dotted] (\xd,0) -- (\xd,\yt);
  \draw[densely dotted] (0,\yt) -- (\xd,\yt);
  \draw[densely dotted] (\xo,\yo) -- (\xd,\yo);
  \node[dot] at (\xo,\yo) {};
  \node[dot] at (\xd,\yt) {};
  \node[dot,fill=MidnightBlue,inner sep=0.9pt] at (\xd,\yl) {};
  \node[below] at (\xo,0) {$x$};
  \node[below] at (\xd,0) {$x+\delta x$};
  \node[left] at (0,\yo) {$f(x)$};
  \node[left] at (0,\yt) {$f(x+\delta x)$};
  \draw[decorate,decoration={brace,amplitude=4pt,mirror}]
       ({\xd+0.1},\yo) -- ({\xd+0.1},{\yl-0.02})
       node[midway,right=5pt] {\small linear part $f'(x)\,\delta x$};
  \draw[decorate,decoration={brace,amplitude=4pt,mirror}]
       ({\xd+0.1},{\yl+0.02}) -- ({\xd+0.1},\yt)
       node[midway,right=5pt] {\small remainder $\mathcal O\bigl((\delta x)^2\bigr)$};
\end{tikzpicture}
\caption{The increment $f(x+\delta x)-f(x)$ of a function. Its linear part
$f'(x)\,\delta x$ is the increment along the tangent at $x$ (straight line);
the remainder, which measures how much the curve departs from its tangent, is
of order $(\delta x)^2$. ($\delta x$ is drawn large for clarity.)}
\label{L19:fig:increment}
\end{figure}

Before defining the derivative of a functional, let us recall how the
derivative of an ordinary function arises (\cref{L19:fig:increment}). If we move
from the point $x$ to the point $x+\delta x$, the function changes from $f(x)$
to $f(x+\delta x)$. The Taylor expansion gives
\begin{equation}\label{L19:eq:taylor1}
  f(x+\delta x) = f(x) + \frac{\dd f}{\dd x}\,\delta x
  + \frac{1}{2!}\,\frac{\dd^2 f}{\dd x^2}\,(\delta x)^2 + \cdots ,
\end{equation}
so that the \emph{increment} of $f$ at $x$ is
\begin{equation}\label{L19:eq:increment}
  f(x+\delta x) - f(x) = \frac{\dd f}{\dd x}\,\delta x
  + \frac{1}{2!}\,\frac{\dd^2 f}{\dd x^2}\,(\delta x)^2 + \cdots .
\end{equation}
The \emph{linear} part of the increment, i.e.\ the part proportional to
$\delta x$, is the differential $\dd f=f'(x)\,\delta x$, and its coefficient
is the derivative of $f$:
\begin{equation}\label{L19:eq:derivative}
  \frac{\dd f}{\dd x}
  = \lim_{\delta x\to 0}\frac{f(x+\delta x)-f(x)}{\delta x} .
\end{equation}
Geometrically, the linear part is the increment measured along the tangent to
the curve at $x$; the remaining terms of order $(\delta x)^2$ and higher
measure how much the curve departs from its tangent.

\origpage{5}
Can we define, in the same way, the linear part of the increment of a
functional as the \textsc{functional derivative}? In other words, how can we
give a meaning to, and calculate, the quantity
\begin{equation}\label{L19:eq:question}
  F[f+\delta f] - F[f] = \;?
\end{equation}
Here $\delta f$ is a small change of the \emph{whole} function, and it is not
obvious what \enquote{the part proportional to $\delta f$} should mean. The
answer is obtained by reducing the functional to an ordinary function of many
variables, for which we know how to proceed.

\subsection{Intuitive definition: discretisation}\label{L19:sec:discretisation}

\begin{figure}[t]
\centering
\begin{tikzpicture}[>=Stealth, xscale=1.5, yscale=1.25,
    declare function={g(\x)=0.7+1.7*(1-exp(-0.33*\x));},
    dot/.style={circle,fill,inner sep=1.1pt}]
  \def\T{{0.4,1.3,2.5,3.3,4.5,5.3,6.4}}   
  \def\X{{0,0.85,1.95,2.9,3.85,4.95,5.85}} 
  \foreach \k in {1,...,6}{
    \pgfmathsetmacro{\ta}{\T[\k-1]}
    \pgfmathsetmacro{\tb}{\T[\k]}
    \pgfmathsetmacro{\xk}{\X[\k]}
    \pgfmathsetmacro{\yk}{g(\xk)}
    \fill[MidnightBlue!10] (\ta,0) rectangle (\tb,\yk);
    \draw[MidnightBlue!45] (\ta,0) rectangle (\tb,\yk);
  }
  \draw[->] (-0.15,0) -- (7.0,0) node[below] {$x$};
  \draw[->] (0,-0.15) -- (0,3.0) node[left] {$y$};
  \draw[thick,domain=0.15:6.6,samples=80] plot (\x,{g(\x)})
       node[right] {$y=f(x)$};
  \foreach \k in {0,...,6}{
    \pgfmathsetmacro{\tk}{\T[\k]}
    \draw (\tk,0.05) -- (\tk,-0.05);
  }
  \node[below] at (0.4,-0.05) {$a=t_0$};
  \foreach \k in {1,...,5}{
    \pgfmathsetmacro{\tk}{\T[\k]}
    \node[below] at (\tk,-0.05) {$t_{\k}$};
  }
  \node[below] at (6.4,-0.05) {$t_6=b$};
  \foreach \k in {1,...,6}{
    \pgfmathsetmacro{\xk}{\X[\k]}
    \pgfmathsetmacro{\yk}{g(\xk)}
    \draw[densely dotted] (\xk,0) -- (\xk,\yk);
    \node[dot] at (\xk,\yk) {};
    \node[above=1pt] at (\xk,\yk) {\small $y_{\k}$};
    \node[above,fill=MidnightBlue!10,inner sep=1pt] at (\xk,0.03) {\scriptsize $x_{\k}$};
  }
  \draw[decorate,decoration={brace,amplitude=4pt,mirror}]
       (2.5,-0.55) -- (3.3,-0.55) node[midway,below=4pt] {$\Delta_3$};
\end{tikzpicture}
\caption{A partition of $[a,b]$ with $N=6$ sub-intervals of widths
$\Delta_k=t_k-t_{k-1}$, sample points $x_k\in(t_{k-1},t_k)$ and sampled
values $y_k=f(x_k)$. The total area of the shaded rectangles,
$\sum_k y_k\Delta_k$, is the Riemann sum that approximates
$\int_a^b f(x)\,\dd x$.}
\label{L19:fig:partition}
\end{figure}
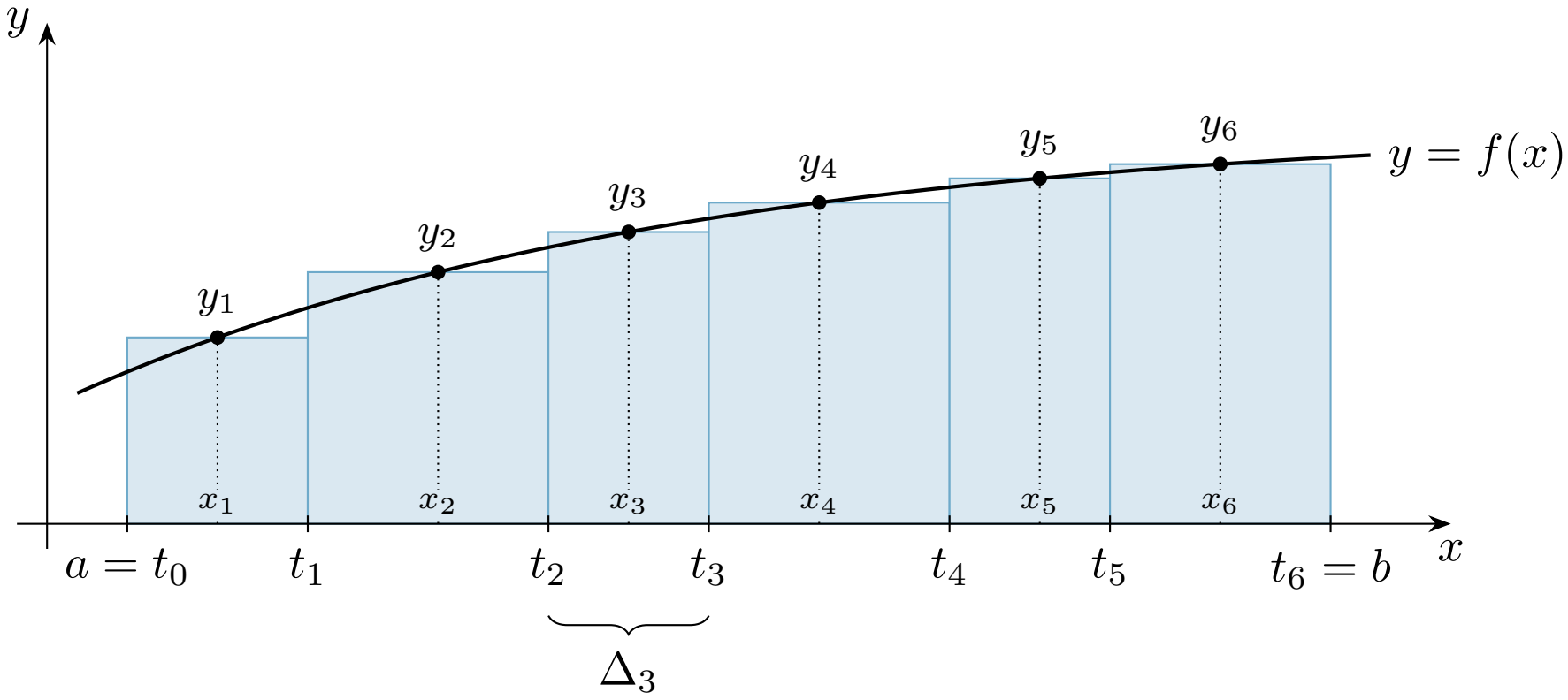

Let $a<b$. Following Spivak \citep[Ch.~13]{Spivak2008}, a \emph{partition} of
the interval $[a,b]$ is a finite collection of points in $[a,b]$, one of which
is $a$ and one of which is $b$. The points of the partition can be numbered so
that
\begin{equation}\label{L19:eq:partition}
  a = t_0 < t_1 < t_2 < \cdots < t_N = b .
\end{equation}
In each sub-interval we pick a point $x_k$ such that
\begin{equation}\label{L19:eq:sample}
  t_{k-1} < x_k < t_k , \qquad k = 1,\dots,N ,
\end{equation}
and we call
\begin{equation}\label{L19:eq:Delta}
  \Delta_k = t_k - t_{k-1} , \qquad k = 1,\dots,N ,
\end{equation}
the width of the $k$-th sub-interval (\cref{L19:fig:partition}). We now map the
function $f(x)$ to the $N$-component vector
\begin{equation}\label{L19:eq:vector}
  \vy = (y_1, y_2, \dots, y_N), \qquad y_k = f(x_k)\quad (k=1,\dots,N).
\end{equation}
The vector $\vy$ is a \enquote{sampled} version of $f$: it contains the
values of the function at the $N$ points $x_k$ and nothing else.

\origpage{6}
The functional $F[f]$ can now be approximated by an ordinary function of
$N$ variables,
\begin{equation}\label{L19:eq:F-N}
  F(y_1, y_2, \dots, y_N) = F(\vy) .
\end{equation}
For example, the linear functional
\begin{equation}\label{L19:eq:F-int}
  F[f] = \int_a^b f(x)\,\dd x
\end{equation}
can be approximated by the function
\begin{equation}\label{L19:eq:riemann}
  F(y_1, y_2, \dots, y_N) = \sum_{k=1}^{N} y_k\,(t_k - t_{k-1})
  = \sum_{k=1}^{N} f(x_k)\,\Delta_k ,
\end{equation}
which is just the Riemann sum that defines the integral in the limit
$N\to\infty$ (\cref{L19:fig:partition}). Here and in the following, the limit
$N\to\infty$ is understood to be taken in such a way that the widths of
\emph{all} sub-intervals shrink to zero, $\max_k\Delta_k\to 0$.

Suppose now that we modify $f(x)$ to $f(x)+\delta f(x)$. This implies
\begin{equation}\label{L19:eq:Fshift}
  F(\vy) \;\to\; F(\vy+\dvy)
  = F(y_1+\delta y_1,\, y_2+\delta y_2,\, \dots,\, y_N+\delta y_N),
  \qquad \delta y_k = \delta f(x_k) .
\end{equation}

\origpage{7}
$F(\vy)$ is an ordinary function of $N$ variables, so we can Taylor-expand it
around $\dvy=\vec 0$:
\begin{equation}\label{L19:eq:taylorN}
  F(\vy+\dvy) = F(\vy) + \sum_{k=1}^{N}\frac{\partial F(\vy)}{\partial y_k}\,
  \delta y_k + \frac{1}{2!}\sum_{k,l=1}^{N}
  \frac{\partial^2 F(\vy)}{\partial y_k\,\partial y_l}\,\delta y_k\,\delta y_l
  + \cdots .
\end{equation}
Therefore
\begin{equation}\label{L19:eq:incrementN}
  F(\vy+\dvy) - F(\vy) =
  \underbrace{\sum_{k=1}^{N}\frac{\partial F(\vy)}{\partial y_k}\,\delta y_k}_%
  {\text{linear part}}
  \;+\;
  \underbrace{\frac{1}{2!}\sum_{k,l=1}^{N}
  \frac{\partial^2 F(\vy)}{\partial y_k\,\partial y_l}\,\delta y_k\,\delta y_l}_%
  {\text{quadratic part}}
  \;+\cdots ,
\end{equation}
and the linear part of the increment is simply
\begin{equation}\label{L19:eq:linearN}
  \sum_{k=1}^{N}\frac{\partial F(\vy)}{\partial y_k}\,\delta y_k .
\end{equation}

When $N\to\infty$ we expect this sum to become an integral. However, to
obtain a Riemann integral we need the discrete version of the differential
$\dd x$, that is, the width $\Delta_k=t_k-t_{k-1}$. We therefore multiply and
divide by $\Delta_k$ and rewrite \eqref{L19:eq:linearN} as
\begin{equation}\label{L19:eq:gk}
  \sum_{k=1}^{N}\underbrace{\left[\frac{1}{\Delta_k}\,
  \frac{\partial F(\vy)}{\partial y_k}\right]}_{\equiv\, g_k(\vy)}
  \delta y_k\,\Delta_k
  \;\equiv\; \sum_{k=1}^{N} g_k(\vy)\,\delta y_k\,\Delta_k .
\end{equation}
This has exactly the form of a Riemann sum: a quantity evaluated in the $k$-th
sub-interval, $g_k\,\delta y_k$, multiplied by the width $\Delta_k$.

\begin{remark}
The factor $1/\Delta_k$ is not a mere trick. In the continuum limit each
single variable $y_k$ carries a weight proportional to $\Delta_k$, so the
partial derivatives $\partial F/\partial y_k$ themselves vanish when
$N\to\infty$. For the example \eqref{L19:eq:riemann}, $\partial F/\partial y_k=
\Delta_k\to 0$, whereas the ratio $(1/\Delta_k)\,\partial F/\partial y_k = 1$
stays finite. It is this ratio that has a well-defined limit.
\end{remark}

\origpage{8}
When $N\to\infty$ we expect that
$F(\vy+\dvy)-F(\vy)\to F[f+\delta f]-F[f]$, and that
\begin{equation}\label{L19:eq:sum-to-int}
  \sum_{k=1}^{N}\left[\frac{1}{\Delta_k}\,
  \frac{\partial F(\vy)}{\partial y_k}\right]\delta y_k\,\Delta_k
  \;\longrightarrow\;
  \int_a^b \fd{F[f]}{f(x)}\,\delta f(x)\,\dd x ,
\end{equation}
where we have \emph{defined} the functional derivative of $F[f]$ at $f(x)$
as the limit (when it exists)
\begin{equation}\label{L19:eq:fd-def}
  \fd{F[f]}{f(x)} = \lim_{N\to\infty}\frac{1}{\Delta_k}\,
  \frac{\partial F(\vy)}{\partial y_k} .
\end{equation}
In this limit the index $k$ is chosen, for each $N$, such that the sample
point $x_k$ tends to $x$; then $y_k=f(x_k)\to f(x)$. The notation
$\delta F/\delta f(x)$ reminds us that we differentiate with respect to the
value of $f$ at the specific point $x$: the functional derivative is itself a
\emph{function} of $x$.

\begin{definition}[Functional derivative]
In summary, the functional derivative is defined by the correspondence
\begin{subequations}\label{L19:eq:summary}
\begin{align}
  F(\vy+\dvy)-F(\vy) &= \sum_{k=1}^{N}\left[\frac{1}{\Delta_k}\,
     \frac{\partial F(\vy)}{\partial y_k}\right]\delta y_k\,\Delta_k
     + (\text{higher orders}),
     \label{L19:eq:summary-a}\\[0.3em]
  \Big\downarrow\hspace{3.2em} &\hspace{5.2em}\Big\downarrow
     \qquad {\scriptstyle N\to\infty} \notag\\[0.1em]
  F[f+\delta f]-F[f] &= \int_a^b \fd{F[f]}{f(x)}\,\delta f(x)\,\dd x
     + (\text{higher orders}).
     \label{L19:eq:summary-b}
\end{align}
\end{subequations}
\end{definition}

\noindent
\Cref{L19:eq:summary-b} is the answer to the question \eqref{L19:eq:question}: the
linear part of the increment of a functional is an integral, and the
functional derivative plays the role of a \enquote{derivative density}: it
tells us how much $F$ changes when $f$ is changed in a small neighbourhood of
the point $x$.

\begin{remark}
The quadratic part in \eqref{L19:eq:incrementN} becomes, in the same way,
\begin{equation*}
  \frac{1}{2!}\int_a^b\!\dd x\int_a^b\!\dd x'\,
  \frac{\delta^2 F[f]}{\delta f(x)\,\delta f(x')}\,\delta f(x)\,\delta f(x'),
\end{equation*}
where
\begin{equation*}
  \frac{\delta^2 F[f]}{\delta f(x)\,\delta f(x')} = \lim_{N\to\infty}
  \frac{1}{\Delta_k\Delta_l}\frac{\partial^2 F(\vy)}{\partial y_k\,\partial y_l},
\end{equation*}
with $x_k\to x$ and $x_l\to x'$. This defines the second functional
derivative, and higher ones follow in the same way. Together they give the
functional analogue of the Taylor series \eqref{L19:eq:taylorN}.
\end{remark}

\begin{histnote}
The idea of treating a functional as a function of infinitely many variables,
obtained as the limit of a function of $N$ variables, goes back to Vito
Volterra, who developed the calculus of \enquote{functions of lines} in the
late 1880s \citep{Volterra1930}.
\end{histnote}

Let us apply these formulas to some simple examples.

\subsection{Example: a linear functional}\label{L19:sec:ex-linear}
\begin{example}\label{L19:ex:linear}\origpage{9}
Consider
\begin{equation}\label{L19:eq:ex-lin}
  F[f] = \int_a^b K(x',x)\,f(x)\,\dd x ,
\end{equation}
where $K(x',x)$ is a given kernel function, independent of $f(x)$, and
$x'\in(a,b)$ is a fixed point inside the interval $[a,b]$. We want to
calculate the functional derivative $\delta F[f]/\delta f(x)$ in two
different ways: first we use the continuum formula \eqref{L19:eq:summary-b}, then
we discretise $F[f]$ and use \eqref{L19:eq:summary-a}.
\end{example}

\paragraph{Method 1: continuum.}
From \eqref{L19:eq:ex-lin},
\begin{align}
  F[f+\delta f] &= \int_a^b K(x',x)\,[f(x)+\delta f(x)]\,\dd x \notag\\
  &= \int_a^b K(x',x)\,f(x)\,\dd x + \int_a^b K(x',x)\,\delta f(x)\,\dd x
  \notag\\
  &= F[f] + \int_a^b K(x',x)\,\delta f(x)\,\dd x . \label{L19:eq:lin-shift}
\end{align}
\origpage{10}
Then, using \eqref{L19:eq:summary-b},
\begin{equation}\label{L19:eq:lin-compare}
  F[f+\delta f]-F[f] = \int_a^b K(x',x)\,\delta f(x)\,\dd x
  = \int_a^b \fd{F[f]}{f(x)}\,\delta f(x)\,\dd x .
\end{equation}
Since the linear functional has no higher-order terms, the two integrals must
agree for \emph{every} choice of $\delta f$. This is possible only if the two
integrands coincide,%
\footnote{This is the \enquote{fundamental lemma of the calculus of
variations}: if $\int_a^b h(x)\,\eta(x)\,\dd x=0$ for every smooth function
$\eta$ that vanishes at the end points, and $h$ is continuous, then $h\equiv0$
on $[a,b]$; see e.g.\ \citep[Ch.~1]{GelfandFomin1963}.}
hence
\begin{equation}\label{L19:eq:lin-result}
  \fd{F[f]}{f(x)} = K(x',x) .
\end{equation}

\paragraph{Method 2: discretisation.}
On the partition of \cref{L19:sec:discretisation},
\begin{equation}\label{L19:eq:lin-disc}
  F[f] \;\to\; \sum_{l=1}^{N} K(x',x_l)\,f(x_l)\,\Delta_l
  = \sum_{l=1}^{N} K(x',x_l)\,y_l\,\Delta_l = F(\vy) .
\end{equation}
Then
\begin{equation}\label{L19:eq:lin-disc-der}
  \frac{1}{\Delta_k}\frac{\partial F(\vy)}{\partial y_k}
  = \frac{1}{\Delta_k}\sum_{l=1}^{N} K(x',x_l)\,
    \underbrace{\frac{\partial y_l}{\partial y_k}}_{=\,\delta_{lk}}\,\Delta_l
  = \frac{1}{\Delta_k}\,K(x',x_k)\,\Delta_k = K(x',x_k),
\end{equation}
where $\partial y_l/\partial y_k=\delta_{lk}$ because, by hypothesis, the
variables $y_1,\dots,y_N$ are independent. When $N\to\infty$, $x_k\to x$
because in \eqref{L19:eq:fd-def} we have defined
\[
  \lim_{N\to\infty}\frac{1}{\Delta_k}\frac{\partial F(\vy)}{\partial y_k}
  = \fd{F[f]}{f(x)}
  \qquad\text{with}\qquad y_k=f(x_k)\to f(x),\ \text{i.e.}\ x_k\to x .
\]
\origpage{11}
Therefore
\begin{equation}\label{L19:eq:lin-result2}
  \fd{F[f]}{f(x)} = K(x',x) ,
\end{equation}
in agreement with \eqref{L19:eq:lin-result}.

\subsection{Example: the value of a function at a point}\label{L19:sec:ex-point}
A particularly important functional of $f(x)$ is the function $f$ itself at a
given point $x'\in(a,b)$:
\begin{equation}\label{L19:eq:point}
  F[f] = f(x') .
\end{equation}
This is indeed a functional: it is a rule that assigns to each function $f$ a
number, namely its value at $x'$. In this case we want to calculate
\begin{equation}\label{L19:eq:point-q}
  \fd{F[f]}{f(x)} = \fd{f(x')}{f(x)} ,
\end{equation}
which measures how the value of $f$ at the point $x'$ responds to a change of
$f$ at the point $x$. As before, we calculate \eqref{L19:eq:point-q} in two
different ways.

\paragraph{Method 1: continuum.}
From \eqref{L19:eq:point},
\begin{equation*}
  F[f+\delta f] = f(x') + \delta f(x') = F[f] + \delta f(x'),
\end{equation*}
so that
\begin{equation}\label{L19:eq:point-delta}
  F[f+\delta f]-F[f] = \delta f(x') = \int_a^b \delta(x-x')\,\delta f(x)\,\dd x ,
\end{equation}
where we have used the fact that $x'\in(a,b)$, so that the peak of the delta
function lies inside the integration interval. Comparison of
\eqref{L19:eq:point-delta} with \eqref{L19:eq:summary-b} gives
\begin{equation*}
  \int_a^b \delta(x-x')\,\delta f(x)\,\dd x
  = \int_a^b \fd{f(x')}{f(x)}\,\delta f(x)\,\dd x
\end{equation*}
\origpage{12}
and, since $\delta f$ is arbitrary,
\begin{equation}\label{L19:eq:ff-delta}
  \fd{f(x')}{f(x)} = \delta(x'-x) .
\end{equation}
(The delta function is even, $\delta(x-x')=\delta(x'-x)$.) We will see later
that this formula is \emph{very} useful: it is the continuous analogue of
$\partial y_l/\partial y_k=\delta_{lk}$, and it expresses the fact that the
values of $f$ at different points are independent variables.

\paragraph{Method 2: discretisation.}
From \eqref{L19:eq:summary-a} we have
\begin{equation*}
  F[f] = f(x') \;\to\; f(x_s) \equiv y_s = F(\vy),
\end{equation*}
where, without loss of generality, we have chosen the index $s$ such that
$x_s\to x'$ when $N\to\infty$. Then
\begin{equation*}
  F(\vy+\dvy) = y_s + \delta y_s = F(\vy) + \delta y_s ,
\end{equation*}
so that, using \eqref{L19:eq:summary-a},
\begin{equation*}
  F(\vy+\dvy)-F(\vy) = \delta y_s
  = \sum_{k=1}^{N}\left[\frac{1}{\Delta_k}\,
    \frac{\partial F(\vy)}{\partial y_k}\right]\delta y_k\,\Delta_k .
\end{equation*}
But $\partial F(\vy)/\partial y_k=\partial y_s/\partial y_k=\delta_{sk}$, and
therefore
\begin{equation}\label{L19:eq:point-disc}
  F(\vy+\dvy)-F(\vy) = \delta y_s
  = \sum_{k=1}^{N}\left(\frac{\delta_{sk}}{\Delta_k}\right)\delta y_k\,\Delta_k .
\end{equation}
We take the limit $N\to\infty$ of both sides of this equation, with
\origpage{13}
\begin{equation*}
  \delta y_s \to \delta f(x'), \qquad
  \delta y_k\,\Delta_k \to \delta f(x)\,\dd x .
\end{equation*}
Therefore
\begin{equation*}
  \delta f(x') = \int_a^b\left[\lim_{N\to\infty}
  \frac{\delta_{sk}}{\Delta_k}\right]\delta f(x)\,\dd x ,
\end{equation*}
and comparing with $\delta f(x') = \int_a^b \delta(x-x')\,\delta f(x)\,\dd x$
we find
\begin{equation}\label{L19:eq:kronecker-dirac}
  \lim_{N\to\infty}\frac{\delta_{sk}}{\Delta_k} = \delta(x-x')
  \qquad\text{for}\quad x_s\to x',\ \ x_k\to x .
\end{equation}
Therefore everything is consistent: \eqref{L19:eq:point-disc} reproduces
\eqref{L19:eq:ff-delta}.

\begin{remark}
The meaning of \eqref{L19:eq:kronecker-dirac} is easy to visualise. As a function
of $k$, the quantity $\delta_{sk}/\Delta_k$ vanishes everywhere except in the
$s$-th sub-interval, where it is equal to $1/\Delta_s$. It is therefore a
rectangle of width $\Delta_s$, height $1/\Delta_s$ and unit area,
$\sum_k(\delta_{sk}/\Delta_k)\Delta_k=1$. When the width shrinks to zero the
rectangle becomes infinitely high and narrow while keeping unit area: this is
precisely the box representation of the Dirac delta function that we shall
meet again in \cref{L19:fig:nascent}(b).
\end{remark}

\Cref{L19:eq:kronecker-dirac} is of great importance, because it allows us to
establish the formula for the so-called \textsc{Gateaux derivative}, which is
just a practical way to calculate functional derivatives.

\section{The Gateaux derivative}\label{L19:sec:gateaux}
\subsection{Derivation}
\origpage{14}
Let us start from \eqref{L19:eq:summary-a}:
\begin{equation*}
  F(\vy+\dvy)-F(\vy) = \sum_{k=1}^{N}\left[\frac{1}{\Delta_k}\,
  \frac{\partial F(\vy)}{\partial y_k}\right]\delta y_k\,\Delta_k + \cdots .
\end{equation*}
The variation $\dvy$ is arbitrary, so let us choose
\begin{equation}\label{L19:eq:special-var}
  \delta y_k = \alpha\,\frac{\delta_{ks}}{\Delta_k},
\end{equation}
where $\alpha\in\R$, the index $s$ is such that $x_s\to x'$ when $N\to\infty$,
and the summation index $k$ is such that $x_k\to x$ when $N\to\infty$.
In words: we change only the $s$-th component of $\vy$, by the amount
$\alpha/\Delta_s$. Next we note that
\begin{align}
  &\frac{\dd}{\dd\alpha}\,F\!\left(y_1+\alpha\frac{\delta_{1s}}{\Delta_1},\,
     y_2+\alpha\frac{\delta_{2s}}{\Delta_2},\,\dots,\,
     y_N+\alpha\frac{\delta_{Ns}}{\Delta_N}\right)\at{\alpha=0}\notag\\
  &\qquad= \sum_{k=1}^{N}\frac{\partial F(\vy)}{\partial y_k}\,
     \frac{\delta_{ks}}{\Delta_k} \notag\\
  &\qquad= \sum_{k=1}^{N}\left[\frac{1}{\Delta_k}\,
     \frac{\partial F(\vy)}{\partial y_k}\right]
     \left(\frac{\delta_{ks}}{\Delta_k}\right)\Delta_k ,
  \label{L19:eq:gateaux-disc}
\end{align}
by the chain rule for functions of $N$ variables. Note that this result is
\emph{exact}: differentiating with respect to $\alpha$ at $\alpha=0$ selects
the linear part of the increment and discards all higher orders.

\begin{figure}[t]
\centering
\begin{tikzpicture}
\begin{axis}[
    width=0.78\textwidth, height=5.2cm,
    axis lines=left, xmin=0, xmax=6.3, ymin=0, ymax=3.1,
    xtick={3.4}, xticklabels={$x'$}, ytick=\empty,
    xlabel={$y$}, xlabel style={at={(1,0)},anchor=north west},
    every axis plot/.append style={line width=0.9pt},
    legend style={draw=none,fill=none,font=\small,at={(0.99,0.99)},
                  anchor=north east,cells={anchor=west}},
    clip=false]
  \addplot[black,domain=0.2:6,samples=120]
      {1.1+0.45*sin(deg(0.9*x))+0.08*x};
  \addlegendentry{$f(y)$}
  \addplot[MidnightBlue,dashed,domain=0.2:6,samples=500]
      {1.1+0.45*sin(deg(0.9*x))+0.08*x + 0.25/(sqrt(pi)*0.13)*exp(-((x-3.4)/0.13)^2)};
  \addlegendentry{$f(y)+\alpha\,\delta(a,y-x')$}
  \draw[densely dotted] (axis cs:3.4,0) -- (axis cs:3.4,1.41);
\end{axis}
\end{tikzpicture}
\caption{The variation used in the Gateaux derivative \eqref{L19:eq:gateaux}:
the function $f$ is changed only in a small neighbourhood of the point $x'$.
For the drawing, the Dirac delta has been replaced by the narrow Gaussian
$\delta(a,y-x')$ of \cref{L19:eq:nascent-gauss}, with $a=0.13$ and $\alpha=0.25$.}
\label{L19:fig:poke}
\end{figure}
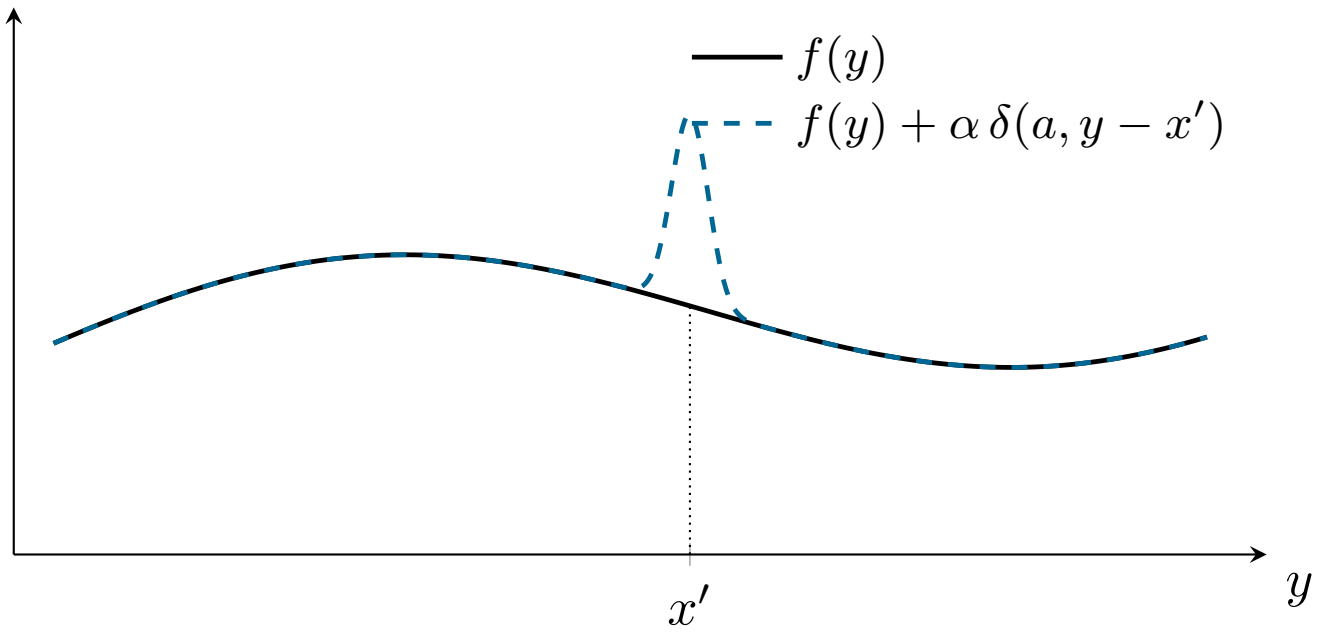

When $N\to\infty$ we have
\begin{equation*}
  \sum_{k=1}^{N}\Delta_k\,(\dots) \;\to\; \int_a^b \dd x\,(\dots), \qquad
  \frac{\delta_{ks}}{\Delta_k} \;\to\; \delta(x-x'), \qquad
\end{equation*}
\origpage{15}
and
\begin{equation*}
  \frac{1}{\Delta_k}\,\frac{\partial F(\vy)}{\partial y_k}
  \;\to\; \fd{F[f]}{f(x)} .
\end{equation*}
Therefore
\begin{align*}
  \lim_{N\to\infty}\frac{\dd}{\dd\alpha}\,F\!\left(
  y_1+\alpha\frac{\delta_{1s}}{\Delta_1},\,\dots,\,
  y_N+\alpha\frac{\delta_{Ns}}{\Delta_N}\right)\at{\alpha=0}
  &= \int_a^b \fd{F[f]}{f(x)}\,\delta(x-x')\,\dd x\\
  &= \fd{F[f]}{f(x')} .
\end{align*}
On the other hand, the argument of $F$ becomes a function:
\begin{equation*}
  y_k + \alpha\,\frac{\delta_{ks}}{\Delta_k}
  \;\xrightarrow[N\to\infty]{}\; f(x) + \alpha\,\delta(x-x') .
\end{equation*}
We have thus established that
\begin{equation}\label{L19:eq:gateaux}
  \fd{F[f]}{f(x')} = \frac{\dd}{\dd\alpha}\,
  F\bigl[f(y)+\alpha\,\delta(y-x')\bigr]\at{\alpha=0} .
\end{equation}
This is the \textbf{Gateaux derivative},%
\footnote{After the French mathematician Ren\'e Gateaux (1889--1914), who
introduced this notion in 1913 \citep{Gateaux1913,Gateaux1919}. His name is
written without a circumflex, although the spelling \enquote{G\^ateaux} is
frequently found in the literature.}
which is the formula used in practice. The variable $y$ inside the square
bracket is a dummy integration variable: the recipe is to replace, inside the
functional, the function $f(y)$ by $f(y)+\alpha\,\delta(y-x')$, i.e.\ to
\enquote{poke} the function at the single point $x'$, and then to
differentiate with respect to the strength $\alpha$ of the poke
(\cref{L19:fig:poke}).

\subsection{Regularised delta functions}\label{L19:sec:regularised}
\begin{figure}[t]
\centering
\begin{tikzpicture}
\begin{groupplot}[
    group style={group size=3 by 1, horizontal sep=0.9cm},
    width=0.355\textwidth, height=4.6cm,
    axis lines=left, xmin=-2.6, xmax=2.6,
    xtick={-2,0,2}, ymin=-0.35,
    tick label style={font=\scriptsize},
    title style={font=\small},
    every axis plot/.append style={line width=0.8pt},
    xlabel={$x$}, xlabel style={font=\small},
    clip=true]
  \nextgroupplot[title={(a) Gaussian}, ymax=2.5, ytick={0,1,2}]
    \addplot[MidnightBlue!35,domain=-2.6:2.6,samples=200]
        {exp(-x^2/1)/(sqrt(pi)*1)};
    \addplot[MidnightBlue!65,dashed,domain=-2.6:2.6,samples=200]
        {exp(-x^2/0.25)/(sqrt(pi)*0.5)};
    \addplot[MidnightBlue,domain=-2.6:2.6,samples=300]
        {exp(-x^2/0.0625)/(sqrt(pi)*0.25)};
  \nextgroupplot[title={(b) box}, ymax=4.4, ytick={0,1,2,3,4}]
    \addplot[MidnightBlue!35,sharp plot] coordinates
        {(-2.6,0) (-0.5,0) (-0.5,1) (0.5,1) (0.5,0) (2.6,0)};
    \addplot[MidnightBlue!65,dashed,sharp plot] coordinates
        {(-2.6,0) (-0.25,0) (-0.25,2) (0.25,2) (0.25,0) (2.6,0)};
    \addplot[MidnightBlue,sharp plot] coordinates
        {(-2.6,0) (-0.125,0) (-0.125,4) (0.125,4) (0.125,0) (2.6,0)};
  \nextgroupplot[title={(c) sinc}, ymax=1.45, ymin=-0.4, ytick={0,0.5,1},
                 legend style={draw=none,fill=white,fill opacity=0.85,
                 text opacity=1,font=\scriptsize,
                 at={(0.99,0.99)},anchor=north east,cells={anchor=west}}]
    \addplot[MidnightBlue!35,domain=-2.6:2.6,samples=400]
        {sin(deg(x/1))/(pi*x)};
    \addlegendentry{$a=1$}
    \addplot[MidnightBlue!65,dashed,domain=-2.6:2.6,samples=400]
        {sin(deg(x/0.5))/(pi*x)};
    \addlegendentry{$a=1/2$}
    \addplot[MidnightBlue,domain=-2.6:2.6,samples=600]
        {sin(deg(x/0.25))/(pi*x)};
    \addlegendentry{$a=1/4$}
\end{groupplot}
\end{tikzpicture}
\caption{Three families of regularised delta functions $\delta(a,x)$,
\cref{L19:eq:nascent-gauss,L19:eq:nascent-box,L19:eq:nascent-sinc}, for $a=1,\,1/2,\,1/4$
(light to dark). All curves have unit area. As $a\to0$ the Gaussian and the
box become narrow spikes, whereas the sinc keeps oscillating with amplitude
$\sim1/(\pi|x|)$ away from the origin; its oscillations become faster and
average out under an integral.}
\label{L19:fig:nascent}
\end{figure}
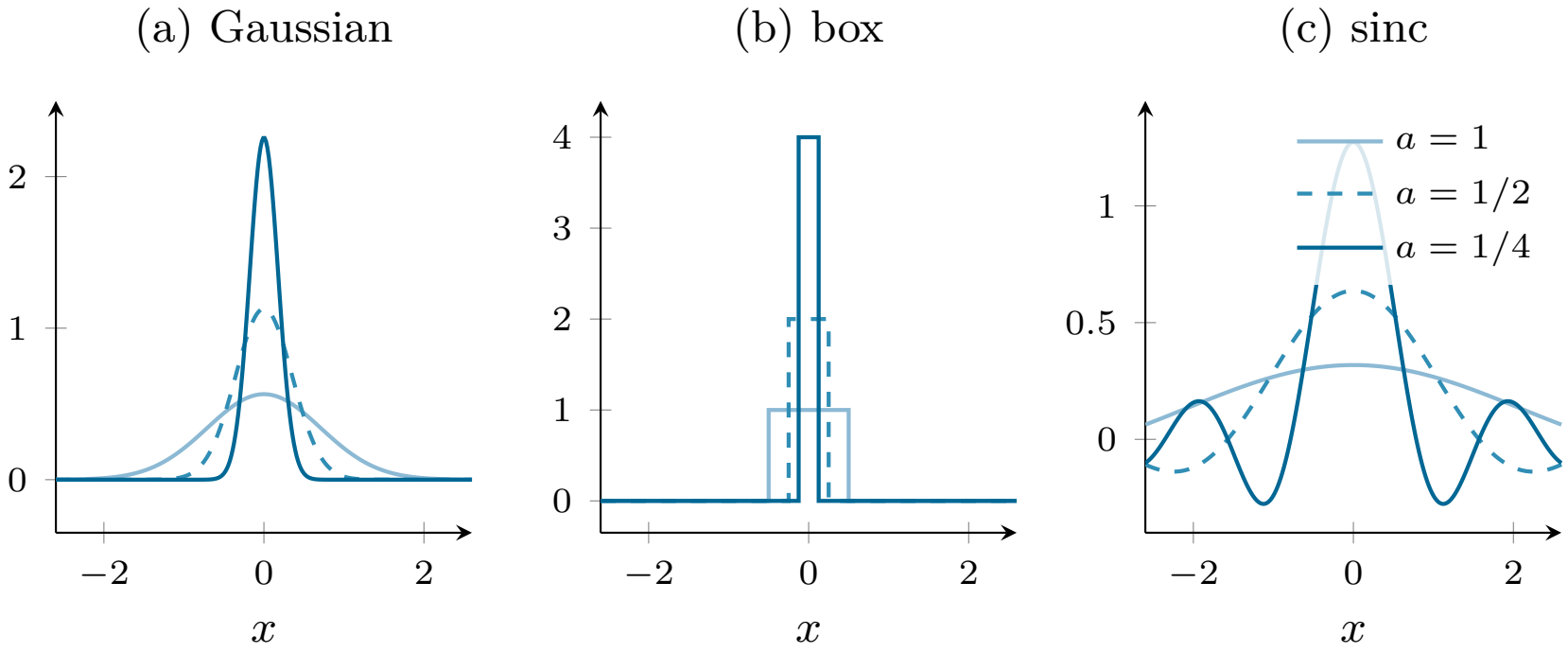

\origpage{16}
Since the Dirac delta function $\delta(x-x')$ is not really a function but a
distribution \citep{Schwartz1950,Lighthill1958}, people more serious than
physicists write, instead of \eqref{L19:eq:gateaux}, the relation
\begin{equation}\label{L19:eq:gateaux-reg}
  \fd{F[f]}{f(x)} = \lim_{a\to0}\,\lim_{\alpha\to0}\,
  \frac{F\bigl[f(y)+\alpha\,\delta(a,y-x)\bigr]-F\bigl[f(y)\bigr]}{\alpha},
\end{equation}
where the limits are taken in the order indicated: first $\alpha\to0$, then
$a\to0$. Here $\delta(a,x)$ is a \textsc{regularised} Dirac delta function
(also called a \emph{nascent} delta function): an ordinary, well-behaved
function of $x$ with unit area, $\int_{-\infty}^{\infty}\delta(a,x)\,\dd x=1$,
which becomes more and more concentrated around $x=0$ as $a\to0$, so that
\begin{equation}\label{L19:eq:delta-limit}
  \delta(x) = \lim_{a\to0}\delta(a,x) .
\end{equation}
\Cref{L19:eq:delta-limit} is a non-rigorous shorthand for a convergent sequence:
its precise meaning is that
$\lim_{a\to0}\int\delta(a,x)\,\varphi(x)\,\dd x=\varphi(0)$ for every smooth
test function $\varphi$.
Common examples, shown in \cref{L19:fig:nascent}, are
\begin{align}
  \delta(a,x) &= \frac{1}{\sqrt{\pi a^{2}}}\,\exp\!\left(-\frac{x^{2}}{a^{2}}\right)
     \qquad\text{(Gaussian)},\label{L19:eq:nascent-gauss}\\
  \delta(a,x) &= \frac{1}{a}\bigl[H(x+a/2)-H(x-a/2)\bigr]
     \qquad\text{(box)},\label{L19:eq:nascent-box}\\
  \delta(a,x) &= \frac{\sin(x/a)}{\pi x}
     \qquad\text{(sinc)},\label{L19:eq:nascent-sinc}
\end{align}
where $H(x)$ is the Heaviside step function ($H=1$ for $x>0$, $H=0$ for
$x<0$). The box \eqref{L19:eq:nascent-box} is the continuum version of the
discrete delta $\delta_{sk}/\Delta_k$ of \eqref{L19:eq:kronecker-dirac}. The sinc
function \eqref{L19:eq:nascent-sinc} is familiar from optics and signal analysis:
it is the Fourier transform of a flat spectrum of bandwidth $2/a$,
$\frac{1}{2\pi}\int_{-1/a}^{1/a}e^{ikx}\,\dd k=\sin(x/a)/(\pi x)$, and it
shows that $\delta(a,x)$ need not vanish pointwise for $x\neq0$: the sinc
oscillates faster and faster as $a\to0$, and its integral against a smooth
function nevertheless tends to $\varphi(0)$.

The order of the limits in \eqref{L19:eq:gateaux-reg} matters. For fixed $a$ the
perturbation $\alpha\,\delta(a,y-x)$ is an ordinary function, so that
$F[f+\alpha\,\delta(a,\cdot-x)]$ is well defined and the limit $\alpha\to0$
is an ordinary derivative. Only after the linearisation do we let the width
$a$ go to zero. Taking $a\to0$ first would require inserting a true delta
function into a non-linear functional, which produces meaningless expressions
such as $[\delta(y-x)]^2$.

\subsection{Relation to the directional derivative}
In the mathematical literature \citep{Gateaux1913,GelfandFomin1963} the
Gateaux differential of $F$ at $f$ in the \enquote{direction} $\eta$ is
defined for a well-behaved function $\eta(x)$ as
\begin{equation}\label{L19:eq:gateaux-dir}
  \dd F[f;\eta] = \lim_{\alpha\to0}\frac{F[f+\alpha\eta]-F[f]}{\alpha}
  = \frac{\dd}{\dd\alpha}\,F[f+\alpha\eta]\at{\alpha=0} ,
\end{equation}
which is the infinite-dimensional analogue of the directional derivative
$\nabla F\cdot\bm{n}$ of a function of several variables. Whenever
$\dd F[f;\eta]$ can be written as
\begin{equation}\label{L19:eq:gateaux-kernel}
  \dd F[f;\eta] = \int_a^b \fd{F[f]}{f(x)}\,\eta(x)\,\dd x ,
\end{equation}
the kernel of this integral is the functional derivative, in agreement with
\eqref{L19:eq:summary-b}. \Cref{L19:eq:gateaux} corresponds to the formal choice
$\eta(y)=\delta(y-x')$, which picks out the value of the kernel at $x'$.

This suggests a practical alternative which avoids delta functions
altogether: compute $\frac{\dd}{\dd\alpha}F[f+\alpha\eta]$ at $\alpha=0$ for
an arbitrary $\eta$, bring the result into the form \eqref{L19:eq:gateaux-kernel}
(usually by integrating by parts), and read off the functional derivative as
the factor multiplying $\eta(x)$. Both procedures give the same result.

\section{Calculus with functional derivatives}\label{L19:sec:rules}
\subsection{Functional derivatives follow the rules of ordinary derivatives}
\origpage{17}
In practice, functional derivatives obey the same rules as ordinary
derivatives. Let us check this on an example.

\begin{example}\label{L19:ex:power}
Consider
\begin{equation}\label{L19:eq:ex-power}
  F[f] = \int_a^b K(x',y)\,[f(y)]^{n}\,\dd y , \qquad (n=1,2,3,\dots).
\end{equation}
\end{example}

\paragraph{With the Gateaux derivative.}
From \eqref{L19:eq:gateaux} we have
\begin{align*}
  \fd{F[f]}{f(x)}
  &= \frac{\dd}{\dd\alpha}\int_a^b K(x',y)\,\bigl[f(y)+\alpha\,\delta(y-x)\bigr]^{n}
     \,\dd y\,\at{\alpha=0}\\
  &= \int_a^b K(x',y)\,\frac{\dd}{\dd\alpha}
     \bigl[f(y)+\alpha\,\delta(y-x)\bigr]^{n}\at{\alpha=0}\dd y .
\end{align*}
The derivative inside the integral is an ordinary one,
\begin{align*}
  \frac{\dd}{\dd\alpha}\bigl[f(y)+\alpha\,\delta(y-x)\bigr]^{n}\at{\alpha=0}
  &= n\,\bigl[f(y)+\alpha\,\delta(y-x)\bigr]^{n-1}\,\delta(y-x)\at{\alpha=0}\\
  &= n\,[f(y)]^{n-1}\,\delta(y-x),
\end{align*}
and therefore
\begin{equation}\label{L19:eq:power-result}
  \fd{F[f]}{f(x)}
  = n\int_a^b K(x',y)\,[f(y)]^{n-1}\,\delta(y-x)\,\dd y
  = n\,K(x',x)\,[f(x)]^{n-1} .
\end{equation}
In the second step we exchanged the derivative with respect to $\alpha$ and
the integral over $y$. Notice that the expansion of
$[f+\alpha\,\delta]^n$ contains powers $\delta^m$ with $m\geq2$, which are
meaningless for a true delta function; they are, however, multiplied by
$\alpha^m$ and disappear after differentiating at $\alpha=0$. With the
regularised form \eqref{L19:eq:gateaux-reg} this step is fully legitimate.

\paragraph{With the rules of ordinary differentiation.}\origpage{18}
Following the rules of ordinary differentiation, and using
\eqref{L19:eq:ff-delta}, we would have
\begin{align}
  \fd{F[f]}{f(x)}
  &= \fd{}{f(x)}\int_a^b K(x',y)\,[f(y)]^{n}\,\dd y
   = \int_a^b K(x',y)\,\fd{[f(y)]^{n}}{f(x)}\,\dd y \notag\\
  &= \int_a^b K(x',y)\,n\,[f(y)]^{n-1}\,
     \underbrace{\fd{f(y)}{f(x)}}_{=\,\delta(y-x)}\,\dd y
   = n\,K(x',x)\,[f(x)]^{n-1} , \label{L19:eq:power-result2}
\end{align}
which is the same result as \eqref{L19:eq:power-result}.

Two special cases are worth noting: for $n=1$ we recover
\eqref{L19:eq:lin-result}, and for $K\equiv1$, $n=2$ we obtain the functional
derivative of $F_2$ of \cref{L19:eq:F2}, $\delta F_2/\delta f(x)=2f(x)$, exactly
as $\dd(y^2)/\dd y=2y$.

\subsection{Summary of the rules}
More generally, if $F$ and $G$ are functionals of $f$ and $\lambda,\mu$ are
constants, the following rules hold, with the same structure as for
ordinary derivatives:
\begin{align}
  \fd{}{f(x)}\bigl(\lambda F+\mu G\bigr)
  &= \lambda\fd{F}{f(x)}+\mu\fd{G}{f(x)}
  && \text{(linearity)},\\
  \fd{}{f(x)}\bigl(F\,G\bigr)
  &= \fd{F}{f(x)}\,G+F\,\fd{G}{f(x)}
  && \text{(product rule)},\\
  \fd{}{f(x)}\int_a^b \Phi\bigl(f(y)\bigr)\,\dd y
  &= \Phi'\bigl(f(x)\bigr)
  && \text{(local functional)},\\
  \fd{F[g]}{f(x)}
  &= \int \dd y\;\fd{F[g]}{g(y)}\,\fd{g(y)}{f(x)}
  && \text{(chain rule)},\label{L19:eq:chain}
\end{align}
where, in the chain rule, $g$ is a function that itself depends on $f$ (for
instance, its Fourier transform, see \cref{L19:ex:fourier}). Each of these rules
can be proven with the Gateaux derivative \eqref{L19:eq:gateaux}.

\subsection{Functionals containing derivatives: boundary terms}\label{L19:sec:boundary}
\origpage{19}
When dealing with functional derivatives of functionals that contain
ordinary derivatives of functions, we must pay attention to the boundary
conditions.

\begin{example}\label{L19:ex:deriv}
Consider
\begin{equation}\label{L19:eq:ex-deriv}
  F[f] = \int_a^b K(x',y)\,\frac{\dd f(y)}{\dd y}\,\dd y ,
\end{equation}
with $K$ differentiable with respect to its second argument, and the point
$x$ at which we differentiate lying inside the interval, $x\in(a,b)$.
\end{example}

\paragraph{Method 1: integrate by parts first.}
By using integration by parts,
\begin{equation}\label{L19:eq:parts}
  \int u\,\dd v = u\,v - \int v\,\dd u ,
\end{equation}
with $u=K(x',y)$ and $\dd v = (\dd f/\dd y)\,\dd y$, we have
\begin{equation*}
  F[f] = K(x',y)\,f(y)\Big|_{y=a}^{y=b}
       - \int_a^b f(y)\,\frac{\partial K(x',y)}{\partial y}\,\dd y .
\end{equation*}
Then
\begin{align*}
  \fd{F[f]}{f(x)} &= \frac{\dd}{\dd\alpha}\biggl\{
     K(x',y)\,\bigl[f(y)+\alpha\,\delta(y-x)\bigr]\Big|_{y=a}^{y=b}\\
  &\qquad\qquad - \int_a^b \bigl[f(y)+\alpha\,\delta(y-x)\bigr]\,
       \frac{\partial K(x',y)}{\partial y}\,\dd y\biggr\}\at{\alpha=0}\\
  &= \underbrace{K(x',y)\,\delta(y-x)\Big|_{y=a}^{y=b}}_%
    {=\,0 \text{ because, by hypothesis, } x\in(a,b)}
  \;-\; \frac{\partial K(x',x)}{\partial x} .
\end{align*}
\origpage{20}
So
\begin{equation}\label{L19:eq:deriv-result}
  \fd{F[f]}{f(x)} = -\,\frac{\partial K(x',x)}{\partial x} .
\end{equation}
The boundary term is $K(x',b)\,\delta(b-x)-K(x',a)\,\delta(a-x)$, and it
vanishes because the delta functions are centred at $x$, which is not an end
point. If $x$ coincided with $a$ or $b$, the boundary term would survive.
In variational problems this is avoided by fixing the values of $f$ at the
end points, so that all admissible variations satisfy
$\delta f(a)=\delta f(b)=0$, as for the curves of \cref{L19:fig:length}.

\paragraph{A special case: derivative and functional derivative commute.}
If $K(x',y)=\delta(x'-y)$ with $x'\in(a,b)$, then
\begin{equation}\label{L19:eq:F-deriv-point}
  F[f] = \frac{\dd f(x')}{\dd x'} ,
\end{equation}
and \eqref{L19:eq:deriv-result} gives
\begin{equation}\label{L19:eq:commute}
  \fd{F[f]}{f(x)} = \fd{}{f(x)}\,\frac{\dd f(x')}{\dd x'}
  = -\frac{\partial}{\partial x}\,\delta(x'-x)
  = +\frac{\partial}{\partial x'}\,\delta(x'-x)
  = \frac{\partial}{\partial x'}\,\fd{f(x')}{f(x)} .
\end{equation}
Why does the sign change in the third step? Because $\delta(x'-x)$ depends
on $x$ and $x'$ only through the difference $u=x'-x$, so by the chain rule
$\partial_x\delta(u)=-\delta'(u)$ and $\partial_{x'}\delta(u)=+\delta'(u)$.
\Cref{L19:eq:commute} means that \emph{the functional derivative and ordinary
derivatives commute}.

\paragraph{Method 2: Gateaux derivative directly.}\origpage{21}
We can also apply \eqref{L19:eq:gateaux} directly to \eqref{L19:eq:ex-deriv},
without integrating by parts first:
\begin{align*}
  \fd{F[f]}{f(x)}
  &= \frac{\dd}{\dd\alpha}\int_a^b K(x',y)\,\frac{\dd}{\dd y}
     \bigl[f(y)+\alpha\,\delta(y-x)\bigr]\,\dd y\,\at{\alpha=0} \\
  &= \int_a^b K(x',y)\,\frac{\dd}{\dd y}\,
     \underbrace{\frac{\dd}{\dd\alpha}\bigl[f(y)+\alpha\,\delta(y-x)\bigr]
     \at{\alpha=0}}_{=\,\delta(y-x)}\,\dd y
\end{align*}
since ordinary derivatives with respect to independent variables commute.
Thus
\begin{equation*}
  \fd{F[f]}{f(x)} = \int_a^b K(x',y)\,\frac{\partial}{\partial y}\,
  \delta(y-x)\,\dd y
  = -\,\frac{\partial K(x',x)}{\partial x},
\end{equation*}
where we have integrated by parts once more, the boundary term vanishing
because $x\in(a,b)$. The result agrees with \eqref{L19:eq:deriv-result}.

\paragraph{Method 3: the special case directly.}\origpage{22}
For the special case \eqref{L19:eq:F-deriv-point}, now written with the
point called $y$,
\begin{equation*}
  F[f] = \frac{\dd f(y)}{\dd y} ,
\end{equation*}
the Gateaux derivative gives immediately
\begin{align}
  \fd{F[f]}{f(x)}
  &= \frac{\dd}{\dd\alpha}\left\{\frac{\dd}{\dd y}
    \bigl[f(y)+\alpha\,\delta(y-x)\bigr]\right\}_{\alpha=0}\notag\\
  &= \frac{\dd}{\dd y}\Bigl\{\underbrace{\frac{\dd}{\dd\alpha}
    \bigl[f(y)+\alpha\,\delta(y-x)\bigr]\at{\alpha=0}}_{=\,\delta(y-x)}\Bigr\}
  \notag\\
  &= \frac{\partial}{\partial y}\,\delta(y-x) , \label{L19:eq:method3}
\end{align}
in agreement with \eqref{L19:eq:commute} (with $x'$ renamed $y$).

\subsection{Example: the length of a curve}\label{L19:sec:length}
Let us now return to the first functional we met, the length
\eqref{L19:eq:length} of a curve, written with the integration variable $y$:
\begin{equation}\label{L19:eq:length-y}
  F[f] = \int_a^b \sqrt{1+\left[\frac{\dd f(y)}{\dd y}\right]^{2}}\;\dd y .
\end{equation}
The Gateaux derivative reads
\begin{align*}
  \fd{F[f]}{f(x)} &= \frac{\dd}{\dd\alpha}\,F\bigl[f(y)+\alpha\,\delta(y-x)\bigr]
  \at{\alpha=0}\\
  &= \frac{\dd}{\dd\alpha}\int_a^b
  \underbrace{\sqrt{1+\left\{\frac{\dd}{\dd y}\bigl[f(y)+\alpha\,\delta(y-x)\bigr]
  \right\}^{2}}}_{\equiv\,\sqrt{u(\alpha)}}\;\dd y\;\at{\alpha=0} .
\end{align*}
Since
\begin{equation*}
  \frac{\dd}{\dd\alpha}\sqrt{u(\alpha)}
  = \frac{1}{2}\,\frac{1}{\sqrt{u(\alpha)}}\,\frac{\dd u(\alpha)}{\dd\alpha},
\end{equation*}
\origpage{23}
and
\begin{align*}
  \frac{\dd u(\alpha)}{\dd\alpha}
  &= \frac{\dd}{\dd\alpha}\left(1+\left\{\frac{\dd}{\dd y}
    \bigl[f(y)+\alpha\,\delta(y-x)\bigr]\right\}^{2}\right)\\
  &= 2\,\frac{\dd}{\dd y}\bigl[f(y)+\alpha\,\delta(y-x)\bigr]\,
    \frac{\partial\,\delta(y-x)}{\partial y} ,
\end{align*}
we obtain, setting $\alpha=0$,
\begin{align}
  \fd{F[f]}{f(x)}
  &= \int_a^b \frac{\dd f(y)/\dd y}{\sqrt{1+\bigl(\dd f/\dd y\bigr)^{2}}}\,
     \frac{\partial}{\partial y}\,\delta(y-x)\,\dd y \notag\\
  &= -\frac{\dd}{\dd x}\left\{\frac{\dd f(x)}{\dd x}\,
     \frac{1}{\sqrt{1+\bigl[\dd f(x)/\dd x\bigr]^{2}}}\right\}
     \qquad\text{(integration by parts)} \notag\\
  &= -\,\frac{f''(x)}{\bigl\{1+[f'(x)]^{2}\bigr\}^{3/2}} .
  \label{L19:eq:length-result}
\end{align}
In the last step we used
$\frac{\dd}{\dd x}\bigl[f'(1+f'^2)^{-1/2}\bigr]
=f''(1+f'^2)^{-1/2}-f'^2f''(1+f'^2)^{-3/2}=f''(1+f'^2)^{-3/2}$.

The result has a simple geometric meaning: the quantity
\begin{equation*}
  \kappa(x)=\frac{f''(x)}{\{1+[f'(x)]^2\}^{3/2}}
\end{equation*}
is the (signed) \emph{curvature} of the curve $y=f(x)$ at the point $x$, so
that
\begin{equation}\label{L19:eq:curvature}
  \fd{L[f]}{f(x)} = -\kappa(x) .
\end{equation}
Pushing the curve slightly upwards in a region where it curves upwards
($\kappa>0$, a \enquote{valley}) straightens it and reduces its length, and
vice versa. If the curve with fixed end points is to have minimal length, its
length must not change to first order under any variation, i.e.\
$\delta L/\delta f(x)=0$ for every $x\in(a,b)$. This requires $f''=0$: the
shortest curve between two points is the straight line, the dotted segment in
\cref{L19:fig:length}. The same calculation, with the geometrical length replaced
by the optical path length, gives Fermat's principle of geometrical optics
(\cref{L19:ex:fermat}).

\subsection{Generalisation: the Euler--Lagrange expression}\label{L19:sec:EL}
All the examples with a single integral are special cases of
\begin{equation}\label{L19:eq:F-L}
  F[f] = \int_a^b \mathcal{L}\bigl(f(y),f'(y),y\bigr)\,\dd y ,
\end{equation}
where $\mathcal{L}(f,f',y)$ is an ordinary function of three variables.
Using the Gateaux derivative and the chain rule,
\begin{equation*}
  \fd{F[f]}{f(x)} = \int_a^b\left[\frac{\partial\mathcal L}{\partial f}\,
  \delta(y-x) + \frac{\partial\mathcal L}{\partial f'}\,
  \frac{\partial}{\partial y}\delta(y-x)\right]\dd y ,
\end{equation*}
and, after integrating the second term by parts (with $x\in(a,b)$),
\begin{equation}\label{L19:eq:EL}
  \fd{F[f]}{f(x)} = \frac{\partial\mathcal L}{\partial f}
  - \frac{\dd}{\dd x}\,\frac{\partial\mathcal L}{\partial f'} ,
\end{equation}
where the right-hand side is evaluated at $\bigl(f(x),f'(x),x\bigr)$.
Setting \eqref{L19:eq:EL} equal to zero gives the \emph{Euler--Lagrange equation}
of the calculus of variations \citep{GelfandFomin1963}. With $y\to t$,
$f\to q$ and $\mathcal L$ the Lagrangian, $F$ is the action and
$\delta S/\delta q(t)=0$ is Hamilton's principle. For the length,
$\mathcal L=\sqrt{1+f'^2}$, and \eqref{L19:eq:EL} reproduces
\eqref{L19:eq:length-result}.

\section{Exercises}\label{L19:sec:exercises}
\ifsolutions
Solutions are given in \cref{L19:app:solutions}.
\fi

\begin{exercise}\label{L19:ex:delta-identity}
\origpage{20}
Show that
\begin{equation}\label{L19:eq:delta-identity}
  \frac{\delta(y-x)}{y-x} = \frac{\partial}{\partial x}\,\delta(y-x)
  = -\frac{\partial}{\partial y}\,\delta(y-x) .
\end{equation}
\emph{Hint:} the second equality follows as in \eqref{L19:eq:commute}. For the
first one, recall that identities between distributions are to be understood
under an integral: multiply both sides by a smooth test function
$\varphi(y)$ and integrate over $y$. The left-hand side must be understood as
a principal value.%
\footnote{Dividing a distribution by $y-x$ is defined only up to a multiple of
$\delta(y-x)$, because $(y-x)\,\delta(y-x)=0$. The identity
\eqref{L19:eq:delta-identity} holds with the principal-value prescription, and is
equivalent to Dirac's formal rule $u\,\delta'(u)=-\delta(u)$
\citep{Dirac1958}.}
\end{exercise}

\begin{exercise}\label{L19:ex:fourier}
\origpage{24}
Let $f(x)$ be a regular function and $\tilde f(k)$ its Fourier transform,
defined by
\begin{equation}\label{L19:eq:FT}
  f(x) = \frac{1}{(2\pi)^{a}}\int_{-\infty}^{\infty}\dd k\;e^{ikx}\,\tilde f(k),
  \qquad
  \tilde f(k) = \frac{1}{(2\pi)^{1-a}}\int_{-\infty}^{\infty}\dd x\;
  e^{-ikx}\,f(x),
\end{equation}
where $a\in\R$. Common choices are $a=1/2$ (symmetric Fourier transform) and
$a=1$ (the convention of quantum field theory). If
\begin{equation*}
  \fd{f(x)}{f(y)} = \delta(x-y),
\end{equation*}
what is the value of
\begin{equation*}
  \fd{\tilde f(k)}{\tilde f(q)} = \;?
\end{equation*}
Does the result depend on the convention $a$? \emph{Hint:} use the chain
rule \eqref{L19:eq:chain}.
\end{exercise}

\begin{exercise}\label{L19:ex:examples}
Compute the functional derivatives of the functionals $F_1,\dots,F_5$ of
\cref{L19:sec:examples}. For $F_4$, distinguish the cases of a general and of a
symmetric kernel, $K(x,x')=K(x',x)$. For $F_5$, use the three-dimensional
version of the Gateaux derivative,
\begin{equation*}
  \fd{F[f]}{f(\bm r)} = \frac{\dd}{\dd\alpha}\,
  F\bigl[f(\bm r')+\alpha\,\delta^{(3)}(\bm r'-\bm r)\bigr]\at{\alpha=0},
\end{equation*}
with $\bm r$ in the interior of $D$.
\end{exercise}

\begin{exercise}[Fermat's principle]\label{L19:ex:fermat}
In a medium with refractive index $n(x,y)$, the optical path length of a ray
$y=f(x)$ between $x=a$ and $x=b$ is
\begin{equation*}
  \mathcal{O}[f] = \int_a^b n\bigl(x,f(x)\bigr)\,
  \sqrt{1+[f'(x)]^{2}}\;\dd x .
\end{equation*}
Compute $\delta\mathcal O/\delta f(x)$. Fermat's principle states that light
rays make $\mathcal O$ stationary; write down the resulting ray equation and
check that for a homogeneous medium ($n=$ const) the rays are straight lines.
\end{exercise}

\ifsolutions
\section{Solutions to the exercises}\label{L19:app:solutions}

\paragraph{Exercise~\ref*{L19:ex:delta-identity}.}
Write $\delta(y-x)=D(u)$ with $u=y-x$. By the chain rule
$\partial_x D(u)=-D'(u)$ and $\partial_y D(u)=+D'(u)$, which proves the
second equality. For the first one, integrate against a test function. On
the right,
\begin{equation*}
  \int \varphi(y)\,\frac{\partial}{\partial x}\delta(y-x)\,\dd y
  = \frac{\dd}{\dd x}\int\varphi(y)\,\delta(y-x)\,\dd y = \varphi'(x).
\end{equation*}
On the left, use a regularised, even delta function such as the Gaussian
\eqref{L19:eq:nascent-gauss}, set $y=x+u$ and expand
$\varphi(x+u)=\varphi(x)+u\,\varphi'(x)+\mathcal O(u^2)$:
\begin{align*}
  \mathrm{P}\!\!\int \varphi(x+u)\,\frac{\delta(a,u)}{u}\,\dd u
  &= \varphi(x)\,\underbrace{\mathrm{P}\!\!\int\frac{\delta(a,u)}{u}\,\dd u}_{=\,0
    \ \text{(odd integrand)}}
  + \varphi'(x)\underbrace{\int\delta(a,u)\,\dd u}_{=\,1}
  + \mathcal O(a)\\
  &\xrightarrow[a\to0]{}\;\varphi'(x).
\end{align*}
Both sides give $\varphi'(x)$ for every $\varphi$, which proves
\eqref{L19:eq:delta-identity}.

\paragraph{Exercise~\ref*{L19:ex:fourier}.}
The hypothesis $\delta f(x)/\delta f(y)=\delta(x-y)$ fixes the measure $\dd x$
in real space, but says nothing about the measure in reciprocal space, which
is needed to define $\delta/\delta\tilde f(k)$. The answer therefore depends on
a convention, as discussed in detail in \cref{L19:app:fourier}. Here we use
the definition of \cref{L19:sec:discretisation} applied verbatim to the
variable $k$, that is, with the plain measure $\dd k$.
Both relations in \eqref{L19:eq:FT} are linear functionals with an exponential
kernel, so by \eqref{L19:eq:lin-result}
\begin{equation*}
  \fd{\tilde f(k)}{f(x)} = \frac{e^{-ikx}}{(2\pi)^{1-a}}, \qquad
  \fd{f(x)}{\tilde f(q)} = \frac{e^{iqx}}{(2\pi)^{a}} .
\end{equation*}
The chain rule \eqref{L19:eq:chain} then gives
\begin{equation*}
  \fd{\tilde f(k)}{\tilde f(q)}
  = \int_{-\infty}^{\infty}\dd x\,\fd{\tilde f(k)}{f(x)}\,\fd{f(x)}{\tilde f(q)}
  = \frac{1}{2\pi}\int_{-\infty}^{\infty}\dd x\,e^{-i(k-q)x}
  = \delta(k-q),
\end{equation*}
for every $a$: the two normalisation factors always multiply to $1/(2\pi)$.
If instead $\delta/\delta\tilde f(k)$ is defined with respect to the measure
$\dd k/\lambda$, $\lambda>0$, all derivatives with respect to $\tilde f$ are
multiplied by $\lambda$, and $\delta\tilde f(k)/\delta\tilde f(q)=\lambda\,\delta(
k-q)$. With the measure $\dd k/(2\pi)^{2a-1}$ that makes the Fourier transform
unitary (Parseval's theorem), $\lambda=(2\pi)^{2a-1}$ and the result
\emph{does} depend on $a$: for $a=1$ it is $2\pi\,\delta(k-q)$, the convention
of quantum field theory \citep{Hatfield1992}. The two choices agree for the
symmetric transform, $a=1/2$. The \enquote{mixed} derivatives $\delta\tilde
f(k)/\delta f(x)$ and $\delta f(x)/\delta\tilde f(q)$ depend on $a$ in any
case.

\paragraph{Exercise~\ref*{L19:ex:examples}.}
For $x\in(a,b)$ and, for $F_5$, $\bm r$ in the interior of $D$:
\begin{align*}
  \fd{F_1}{f(x)} &= K(x_0,x), \qquad
  \fd{F_2}{f(x)} = 2f(x),\\
  \fd{F_3}{f(x)} &= -2f(x)+4[f(x)]^{3}-2f''(x),\\
  \fd{F_4}{f(x)} &= \int_a^b\bigl[K(x,x')+K(x',x)\bigr]f(x')\,\dd x' ,\\
  \fd{F_5}{f(\bm r)} &= -2f(\bm r)+4[f(\bm r)]^{3}-2\nabla^{2}f(\bm r).
\end{align*}
(for a symmetric kernel, $\delta F_4/\delta f(x)=2\int_a^bK(x,x')f(x')\,\dd x'$).
$F_3$ follows from \eqref{L19:eq:EL} with $\mathcal L=-f^2+f^4+f'^2$. For $F_4$,
the Gateaux derivative acts on both factors $f(x)$ and $f(x')$ (product
rule). For $F_5$, the gradient term is treated with Gauss' theorem in place of
the one-dimensional integration by parts, and the surface term vanishes
because $\bm r$ is an interior point.

\paragraph{Exercise~\ref*{L19:ex:fermat}.}
With $\mathcal L=n(x,f)\sqrt{1+f'^2}$ and \eqref{L19:eq:EL},
\begin{equation*}
  \fd{\mathcal O}{f(x)}
  = \frac{\partial n}{\partial y}\bigl(x,f(x)\bigr)\sqrt{1+f'^2}
  - \frac{\dd}{\dd x}\!\left[\frac{n\bigl(x,f(x)\bigr)\,f'(x)}{\sqrt{1+f'^2}}\right].
\end{equation*}
Fermat's principle, $\delta\mathcal O/\delta f(x)=0$, gives the ray equation
\begin{equation*}
  \frac{\dd}{\dd x}\!\left[\frac{n\,f'}{\sqrt{1+f'^2}}\right]
  = \frac{\partial n}{\partial y}\,\sqrt{1+f'^2} .
\end{equation*}
For $n=$ const the right-hand side vanishes and, as in
\eqref{L19:eq:curvature}, $\delta\mathcal O/\delta f(x)=-n\,\kappa(x)=0$, i.e.\
$f''=0$: in a homogeneous medium light travels along straight lines.
\fi

\section{Appendix: functional derivatives and the Fourier transform}
\label{L19:app:fourier}
\renewcommand{\origprefix}{FT}
\origpage{1}
This appendix discusses in detail the question of \cref{L19:ex:fourier}.

\subsection{The question}
In this note we seek an answer to the question: let $f(x)$ be a regular
function defined in the real space with coordinate $x$, and $\tilde f(k)$ its
Fourier transform (FT) defined in the reciprocal space with coordinate $k$.
If we assume that
\begin{equation}\label{L19:eq:A-ff}   
  \fd{f(x)}{f(y)} = \delta(x-y) ,
\end{equation}
then, what is the value of
\begin{equation}\label{L19:eq:A-question}   
  \fd{\tilde f(k)}{\tilde f(q)} = \;?
\end{equation}
As we will see, this question admits multiple answers.

\subsection{The Fourier transform formalism}
First, we write $f(x)$ and $\tilde f(k)$ as
\begin{equation}\label{L19:eq:A-FT}   
  f(x) = \frac{1}{(2\pi)^{a}}\int_{-\infty}^{\infty}\dd k\;e^{ikx}\tilde f(k) ,
  \qquad
  \tilde f(k) = \frac{1}{(2\pi)^{1-a}}\int_{-\infty}^{\infty}\dd x\;e^{-ikx}
  f(x) ,
\end{equation}
\origpage{2}
respectively, where $a$ is a real number. Typical choices for $a$ are
$a=1/2$ (symmetric FT) and $a=1$ (quantum field theory FT). The value of $a$
determines the \enquote{metric} in the reciprocal space. Indeed, a
straightforward calculation shows that
\begin{equation}\label{L19:eq:A-parseval}   
  \int_{-\infty}^{\infty}\dd x\,|f(x)|^2 = \int_{-\infty}^{\infty}\frac{\dd k}{(
  2\pi)^{2a-1}}\,|\tilde f(k)|^2 \equiv \int_{-\infty}^{\infty}\dd\tilde k\,|
  \tilde f(k)|^2 ,
\end{equation}
where we have defined
\begin{equation}\label{L19:eq:A-dk}   
  \dd\tilde k \equiv \frac{\dd k}{(2\pi)^{2a-1}} .
\end{equation}

\subsection{Functional derivatives in real and reciprocal spaces}
To begin with, let us notice that from \eqref{L19:eq:A-FT} it directly
follows that
\begin{equation*}   
  \fd{\tilde f(k)}{f(x)} = \fd{}{f(x)}\Bigl[\frac{1}{(2\pi)^{1-a}}\int_{-\infty}^{
  \infty}\dd y\;e^{-iky}f(y)\Bigr]
  = \frac{1}{(2\pi)^{1-a}}\int_{-\infty}^{\infty}\dd y\;e^{-iky}\,\fd{f(y)}{f(x)} .
\end{equation*}
Substituting \eqref{L19:eq:A-ff} into the right-hand side of this expression,
we obtain
\begin{equation}\label{L19:eq:A-ftf}   
  \fd{\tilde f(k)}{f(x)} = \frac{1}{(2\pi)^{1-a}}\int_{-\infty}^{\infty}\dd y\;
  e^{-iky}\,\delta(y-x) = \frac{e^{-ikx}}{(2\pi)^{1-a}} .
\end{equation}
\origpage{3}
We can also differentiate \eqref{L19:eq:A-FT} with respect to $\tilde f(q)$, to
obtain
\begin{equation}\label{L19:eq:A-chainx}   
  \fd{\tilde f(k)}{\tilde f(q)} = \frac{1}{(2\pi)^{1-a}}\int_{-\infty}^{\infty}
  \dd x\;e^{-ikx}\,\fd{f(x)}{\tilde f(q)}
  = \int_{-\infty}^{\infty}\dd x\;\fd{\tilde f(k)}{f(x)}\,\fd{f(x)}{\tilde f(q)} ,
\end{equation}
where \eqref{L19:eq:A-ftf} has been used. In this way we have obtained the
chain rule with respect to the real-space coordinate $x$ for the functional
derivatives. Now, let us suppose that
\begin{equation}\label{L19:eq:A-lambda}   
  \fd{\tilde f(k)}{\tilde f(q)} = \lambda\,\delta(k-q) = \frac{\lambda}{2\pi}
  \int_{-\infty}^{\infty}\dd x\;e^{-ix(k-q)} ,
\end{equation}
where $\lambda$ is a real-valued constant to be determined.
Notice that here and hereafter we follow the quantum-mechanics convention for
the Dirac delta (with $\hbar=1$), that is, we write
\begin{equation}\label{L19:eq:A-deltax}   
  \langle x'|x''\rangle = \delta(x'-x'') = \int_{-\infty}^{\infty}\dd p\;\langle
  x'|p\rangle\langle p|x''\rangle = \int_{-\infty}^{\infty}\frac{\dd p}{2\pi}\,
  e^{ip(x'-x'')}
\end{equation}
in the position (real) space with coordinate $x$, and
\begin{equation}\label{L19:eq:A-deltap}   
  \langle p'|p''\rangle = \delta(p'-p'') = \int_{-\infty}^{\infty}\dd x\;\langle
  p'|x\rangle\langle x|p''\rangle = \int_{-\infty}^{\infty}\frac{\dd x}{2\pi}\,
  e^{-ix(p'-p'')}
\end{equation}
\origpage{4}
in the momentum (reciprocal) space with coordinate $p$ (notice the opposite
sign in the exponentials of \eqref{L19:eq:A-deltax} and
\eqref{L19:eq:A-deltap}).

Substituting \eqref{L19:eq:A-lambda} into the left-hand side of
\eqref{L19:eq:A-chainx}, we obtain
\begin{equation*}   
  \frac{\lambda}{2\pi}\int_{-\infty}^{\infty}\dd x\;e^{-ix(k-q)} = \frac{1}{(2\pi
  )^{1-a}}\int_{-\infty}^{\infty}\dd x\;e^{-ikx}\,\fd{f(x)}{\tilde f(q)} ,
\end{equation*}
which, since it holds for every $k$, implies
\begin{equation*}   
  \frac{\lambda}{2\pi}\,e^{ixq} = \frac{1}{(2\pi)^{1-a}}\,\fd{f(x)}{\tilde f(q)} ,
\end{equation*}
namely, switching from $q$ to $k$,
\begin{equation}\label{L19:eq:A-fft}   
  \fd{f(x)}{\tilde f(k)} = \frac{\lambda}{(2\pi)^a}\,e^{ixk} .
\end{equation}
Let us write together \eqref{L19:eq:A-ftf} and \eqref{L19:eq:A-fft} for
comparison:
\begin{equation*}
  \fd{\tilde f(k)}{f(x)} = \frac{e^{-ikx}}{(2\pi)^{1-a}} , \qquad
  \fd{f(x)}{\tilde f(k)} = \frac{\lambda}{(2\pi)^a}\,e^{ixk} .
\end{equation*}

\subsection{Developments}
At this point the constant $\lambda$ is still undetermined, so that to fix it
we would need to impose a further constraint. From \eqref{L19:eq:A-ftf} and
\eqref{L19:eq:A-fft} it follows that
\begin{equation}\label{L19:eq:A-sym}   
  \fd{f(x)}{\tilde f(k)} = \frac{\lambda}{(2\pi)^{2a-1}}\Bigl[\fd{\tilde f(k)}{
  f(x)}\Bigr]^* .
\end{equation}
This equation suggests that it may be convenient (and aesthetically
satisfying) to fix $\lambda$ according to
\begin{equation}\label{L19:eq:A-lambda-choice}   
  \lambda = (2\pi)^{2a-1} .
\end{equation}
Then, choosing $a=1/2$ we get $\lambda=1$, and a suggestive analogy with the
quantum-mechanics formalism, that is
\begin{equation}\label{L19:eq:A-qm}   
  \fd{\tilde f(k)}{f(x)} = \frac{e^{-ikx}}{\sqrt{2\pi}} = \langle k|x\rangle ,
  \qquad
  \fd{f(x)}{\tilde f(k)} = \frac{e^{ikx}}{\sqrt{2\pi}} = \langle x|k\rangle .
\end{equation}
From this analogy it follows that the chain rule \eqref{L19:eq:A-chainx}
mirrors the resolution of the identity in the position space with coordinate
$x$:
\origpage{5}
\eqref{L19:eq:A-chainx} is analogous to
\begin{equation*}   
  \langle k|q\rangle = \int_{-\infty}^{\infty}\dd x\;\langle k|x\rangle\langle x|
  q\rangle .
\end{equation*}
Therefore, we expect to have also a chain rule in the reciprocal space, of
the form
\begin{equation}\label{L19:eq:A-chaink}   
  \delta(x-y) = \fd{f(x)}{f(y)} = \int_{-\infty}^{\infty}\frac{\dd k}{\mu}\;\fd{
  f(x)}{\tilde f(k)}\,\fd{\tilde f(k)}{f(y)} ,
\end{equation}
where $\mu$ is a real-valued parameter to be determined, which resembles the
quantum-mechanics resolution of the identity in the momentum space with
coordinate $k$,
\begin{equation*}   
  \delta(x-y) = \langle x|y\rangle = \int_{-\infty}^{\infty}\dd k\;\langle x|k
  \rangle\langle k|y\rangle .
\end{equation*}
To find $\mu$ we substitute \eqref{L19:eq:A-ftf} and \eqref{L19:eq:A-fft}
into the right-hand side of \eqref{L19:eq:A-chaink}, thus obtaining
\begin{equation*}   
  \delta(x-y) = \int_{-\infty}^{\infty}\frac{\dd k}{\mu}\,\frac{\lambda}{(2\pi)^a}
  \,e^{ixk}\,\frac{e^{-iky}}{(2\pi)^{1-a}}
  = \frac\lambda\mu\int_{-\infty}^{\infty}\frac{\dd k}{2\pi}\,e^{ik(x-y)}
  = \frac\lambda\mu\,\delta(x-y) .
\end{equation*}
This clearly implies
\begin{equation}\label{L19:eq:A-mu}   
  \mu = \lambda .
\end{equation}
In summary, we can rewrite together \eqref{L19:eq:A-chainx} and
\eqref{L19:eq:A-chaink} as
\begin{subequations}\label{L19:eq:A-summary}
\begin{align}
  \fd{\tilde f(k)}{\tilde f(q)} &= \int_{-\infty}^{\infty}\dd x\;\fd{\tilde f(k)}{
  f(x)}\,\fd{f(x)}{\tilde f(q)} = \lambda\,\delta(k-q) ,\\
  \fd{f(x)}{f(y)} &= \int_{-\infty}^{\infty}\frac{\dd k}{\lambda}\;\fd{f(x)}{
  \tilde f(k)}\,\fd{\tilde f(k)}{f(y)} = \delta(x-y) ,
\end{align}
\end{subequations}
which are valid for any value of $\lambda>0$.

\subsection{Consequences}
\origpage{6}
Let $F[f]$ be a generic functional of $f(x)$. From \eqref{L19:eq:A-FT} it
follows that $f$ itself may be thought of as a functional of $\tilde f$.
Therefore, replacing $f(x)$ with \eqref{L19:eq:A-FT} everywhere in the
expression of $F[f]$, we obtain a new functional, denoted with $G[\tilde f]$
and defined by
\begin{equation}\label{L19:eq:A-G}   
  G[\tilde f] = F\bigl[f[\tilde f]\bigr] .
\end{equation}
For example, suppose that
\begin{equation*}   
  F[f] = \int_{-\infty}^{\infty}\dd x\;f^2(x) .
\end{equation*}
Then, substituting \eqref{L19:eq:A-FT} we obtain
\begin{equation*}   
  F\bigl[f[\tilde f]\bigr] = \int_{-\infty}^{\infty}\dd x\;f^2(x) = \int_{-\infty
  }^{\infty}\dd\tilde k\;\tilde f(k)\,\tilde f(-k) \equiv G[\tilde f] ,
\end{equation*}
where the definition \eqref{L19:eq:A-dk} has been used. From
\eqref{L19:eq:A-chaink} with $\mu=\lambda$ it follows that
\begin{equation}\label{L19:eq:A-28}   
  \fd{F[f]}{f(x)} = \int_{-\infty}^{\infty}\frac{\dd k}{\lambda}\;\fd{F[f]}{
  \tilde f(k)}\,\fd{\tilde f(k)}{f(x)} = \int_{-\infty}^{\infty}\frac{\dd k}{
  \lambda\,(2\pi)^{1-a}}\;\fd{F[f]}{\tilde f(k)}\,e^{-ikx} ,
\end{equation}
where \eqref{L19:eq:A-ftf} has been used. If we choose $\lambda=(2\pi)^{2a-1}$
as in \eqref{L19:eq:A-lambda-choice}, then \eqref{L19:eq:A-28} becomes
\begin{equation*}   
  \fd{F[f]}{f(x)} = \int_{-\infty}^{\infty}\frac{\dd k}{(2\pi)^a}\;\fd{F[f]}{
  \tilde f(k)}\,e^{-ikx} .
\end{equation*}
Because of the arbitrariness of $F[f]$, we can rewrite this as
\begin{equation}\label{L19:eq:A-30}   
  \fd{}{f(x)} = \int_{-\infty}^{\infty}\frac{\dd k}{(2\pi)^a}\;e^{-ikx}\,\fd{}{
  \tilde f(k)} ,
\end{equation}
\origpage{7}
which becomes equivalent to Eq.~(10.68) of \citet{Hatfield1992} when choosing
$a=1$, which implies $\lambda=2\pi$. Then \eqref{L19:eq:A-lambda} becomes
\begin{equation*}   
  \fd{\tilde f(k)}{\tilde f(q)} = 2\pi\,\delta(k-q) ,
\end{equation*}
which is consistent with the equation between (10.69) and (10.70) on p.~214
of \citet{Hatfield1992}.

\subsection{What fixes \texorpdfstring{$\lambda$}{lambda}: the measure in
reciprocal space}\label{L19:app:measure}
The constant $\lambda$ cannot be determined from \eqref{L19:eq:A-ff} and the
Fourier transform alone, because it is a \emph{convention}: it fixes the
measure with respect to which the functional derivative in reciprocal space
is defined. Recall from \cref{L19:sec:discretisation} that $\delta F/\delta f(x)$
was defined as $\partial F/\partial y_k$ divided by the width $\Delta_k$ of the
$k$-th cell, i.e.\ by the weight of the cell in the measure $\dd x$ that
appears in \eqref{L19:eq:summary-b}. The hypothesis \eqref{L19:eq:A-ff} is
precisely the statement that this measure is $\dd x$. In reciprocal space we
are free to choose the measure $\dd k/\lambda$, $\lambda>0$, and define
$\delta G/\delta\tilde f(k)$ by
\begin{equation}\label{L19:eq:A-def}
  G[\tilde f+\delta\tilde f]-G[\tilde f] = \int_{-\infty}^{\infty}\frac{\dd k}{
  \lambda}\;\fd{G[\tilde f]}{\tilde f(k)}\,\delta\tilde f(k)+(\text{higher
  orders}) ,
\end{equation}
that is, on a grid with spacing $\Delta k$, $\delta G/\delta\tilde f(k)=\lim(\lambda/
\Delta k)\,\partial G/\partial\tilde f_m$. Since the Jacobian $\partial\tilde f_m/
\partial\tilde f_n=\delta_{mn}$ is always the identity, the factor $\lambda$
enters only through the weight of the cell:
\begin{equation*}
  \fd{\tilde f(k)}{\tilde f(q)} = \lim\frac{\lambda}{\Delta k}\,\delta_{mn} =
  \lambda\,\delta(k-q) ,
\end{equation*}
which is the Dirac delta \emph{of the measure} $\dd k/\lambda$. In the language
of the Gateaux derivative \eqref{L19:eq:gateaux}, the \enquote{poke} in
reciprocal space is $\alpha\lambda\,\delta(k-q)$ instead of $\alpha\,\delta(k-q)$.
All the relations of this appendix hold for every $\lambda>0$, and quantities
that do not involve derivatives with respect to $\tilde f$, such as
$\delta F/\delta f(x)$ in \eqref{L19:eq:A-28}, do not depend on $\lambda$ at
all. For the example above, $\delta G/\delta\tilde f(k)=2\lambda\,\tilde f(-k)/(2\pi
)^{2a-1}$, and \eqref{L19:eq:A-28} gives $\delta F/\delta f(x)=2f(x)$ for every
$\lambda$, as it must.

Two choices are natural:
\begin{enumerate}[label=(\roman*)]
\item $\lambda=1$, the plain measure $\dd k$: the definition of
  \cref{L19:sec:discretisation} applied verbatim to the variable $k$. Then
  $\delta\tilde f(k)/\delta\tilde f(q)=\delta(k-q)$ for every $a$, which is the
  answer given in the solution of \cref{L19:ex:fourier}.
\item $\lambda=(2\pi)^{2a-1}$, the measure $\dd\tilde k$ of
  \eqref{L19:eq:A-dk}, for which the Fourier transform preserves the norm
  \eqref{L19:eq:A-parseval} and the mixed derivatives satisfy the symmetry
  \eqref{L19:eq:A-sym}. Then $\delta\tilde f(k)/\delta\tilde f(q)=(2\pi)^{2a-1}
  \delta(k-q)$ depends on $a$; for $a=1$ it is the $2\pi\,\delta(k-q)$ of
  quantum field theory.
\end{enumerate}
The two choices coincide for the symmetric transform $a=1/2$. There is thus
no contradiction between this appendix and \cref{L19:ex:fourier}: the two
results answer the question \eqref{L19:eq:A-question} for two different
definitions of $\delta/\delta\tilde f(k)$. We checked all the relations of this
appendix, for $\lambda=1$ and $\lambda=2\pi$, on a finite grid, where they
hold exactly.

%
%
%
%
\lecture{20}{The Beam Splitter}
\renewcommand{\origprefix}{BS}    

\begin{lecturesummary}
The beam splitter is the simplest optical device that mixes two modes of the
field, and the building block of every interferometer. We first describe it
classically, by a $2\times2$ scattering matrix that energy conservation
forces to be unitary, and work out the constraints on its reflection and
transmission amplitudes. We then quantize it: the mode operators transform
with the same matrix, and the beam splitter acts on the states of light as a
unitary operator $\hat U$ that leaves the vacuum and the total number of
photons unchanged. Applied to one photon, $\hat U$ produces a superposition of
the two outputs; applied to two photons entering the two ports of a 50/50
beam splitter, it makes them leave together (Hong--Ou--Mandel effect);
applied to a coherent state, it simply splits it into two coherent states.
\end{lecturesummary}

\lecturetoc

\section{The classical beam splitter}\label{L20:sec:classical}
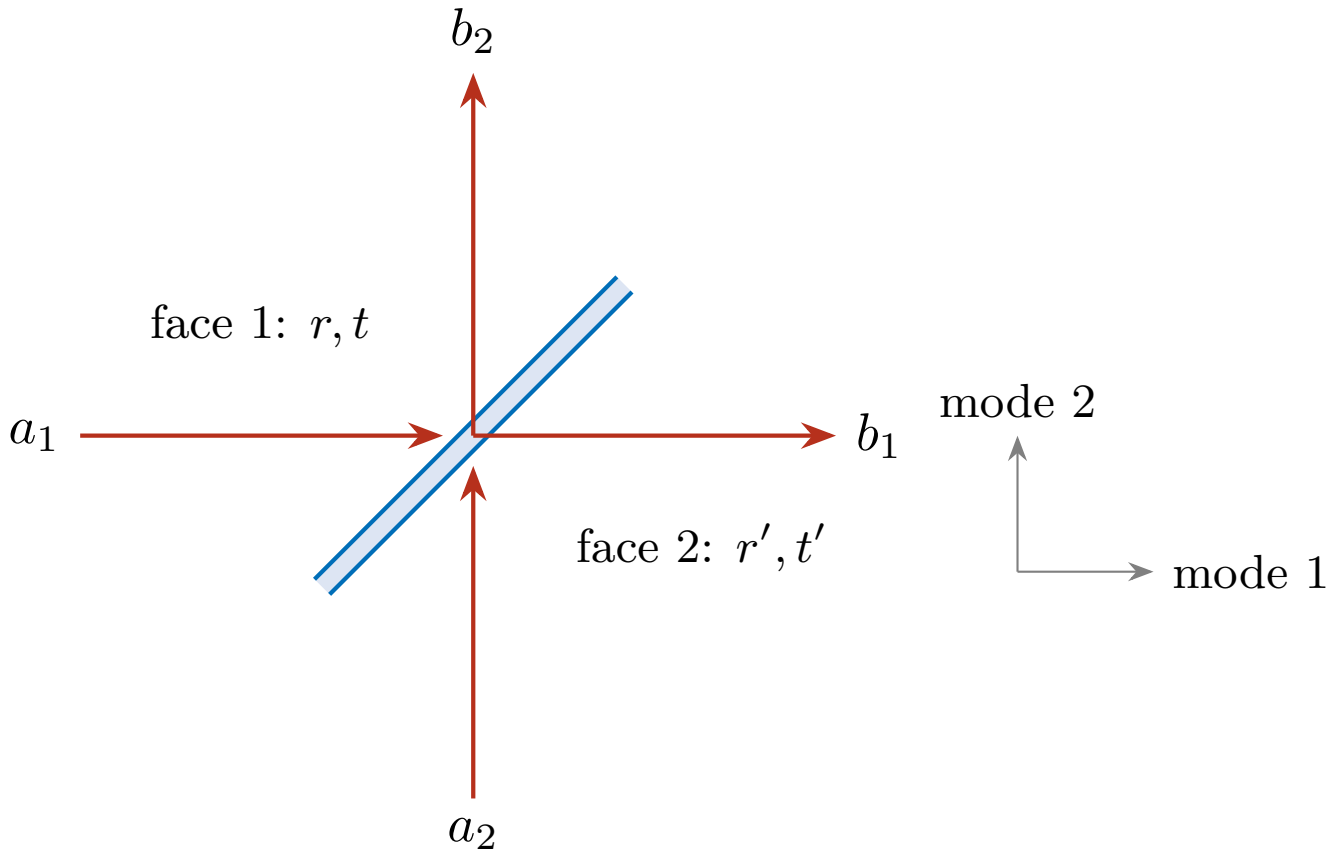
\begin{figure}[t]
\centering
\begin{tikzpicture}[>=Stealth, thick]
  \fill[NavyBlue!12] (-0.95,-1.05) -- (1.05,0.95) -- (0.95,1.05) --
    (-1.05,-0.95) -- cycle;
  \draw[NavyBlue] (-1.05,-0.95) -- (0.95,1.05);
  \draw[NavyBlue] (-0.95,-1.05) -- (1.05,0.95);
  \draw[->, BrickRed] (-2.6,0) -- (-0.2,0) node[pos=0, left, black] {$a_1$};
  \draw[->, BrickRed] (0,0) -- (2.4,0) node[right, black] {$b_1$};
  \draw[->, BrickRed] (0,-2.4) -- (0,-0.2) node[pos=0, below, black] {$a_2$};
  \draw[->, BrickRed] (0,0) -- (0,2.4) node[above, black] {$b_2$};
  \node[font=\small, anchor=south east] at (-0.55,0.45) {face 1: $r,t$};
  \node[font=\small, anchor=north west] at (0.55,-0.45) {face 2: $r',t'$};
  \draw[->, gray, thin] (3.6,-0.9) -- (4.5,-0.9) node[right, black,
    font=\small] {mode 1};
  \draw[->, gray, thin] (3.6,-0.9) -- (3.6,0) node[above, black,
    font=\small] {mode 2};
\end{tikzpicture}
\caption{Ideal beam splitter. The input amplitudes $a_1$, $a_2$ are
transformed into the output amplitudes $b_1$, $b_2$. The wave $a_1$ is
transmitted into $b_1$ with amplitude $t$ and reflected into $b_2$ with
amplitude $r$ by face~1; $a_2$ is reflected into $b_1$ with amplitude $r'$
and transmitted into $b_2$ with amplitude $t'$ by face~2.}
\label{L20:fig:bs}
\end{figure}

\origpage{1}
The beam splitter (BS) is a four-port optical device (two input ports and
two output ports), which transforms two input waves of complex amplitudes
$a_1$ and $a_2$ into two output waves of amplitudes $b_1$ and $b_2$,
respectively (\cref{L20:fig:bs}). Waves travelling horizontally belong to
mode~1, waves travelling vertically to mode~2. We consider an idealized
model with the following characteristics:
\begin{enumerate}[label=\alph*)]
\item the BS is lossless, that is,
  \begin{equation}\label{L20:eq:lossless}   
    |a_1|^2+|a_2|^2 = |b_1|^2+|b_2|^2 ;
  \end{equation}
\item the BS does not couple different polarizations of the light;
\item the BS does not modify the shape of the input waves; only their
  amplitudes change.
\end{enumerate}

\origpage{2}
The simplest real-world realization of a BS is a piece of coated glass.
Since the coatings on the two faces of the glass can be different, these
faces will be characterized by the reflection and transmission amplitudes
$r$ and $t$ (face~1), and $r'$ and $t'$ (face~2). From \cref{L20:fig:bs} we
can see that
\begin{equation}\label{L20:eq:bt}   
  b_1 = t\,a_1+r'a_2 , \qquad b_2 = r\,a_1+t'a_2 ,
\end{equation}
that is,
\begin{equation}\label{L20:eq:S}   
  \underbrace{\begin{pmatrix}b_1\\ b_2\end{pmatrix}}_{\equiv\,\vec b} =
  \underbrace{\begin{pmatrix}t & r'\\ r & t'\end{pmatrix}}_{\equiv\,S}
  \underbrace{\begin{pmatrix}a_1\\ a_2\end{pmatrix}}_{\equiv\,\vec a} .
\end{equation}
\origpage{3}
$S$ is called the \emph{scattering matrix} of the BS. Using the notation
$\vec b=S\vec a$, we can rewrite the condition \eqref{L20:eq:lossless} as
\begin{equation*}
  (\vec b,\vec b) = (S\vec a,S\vec a) = (\vec a,S^\dagger S\,\vec a) = (\vec a,
  \vec a)
  \quad\text{for every }\vec a ,
  \qquad\text{that is,}\qquad
  S^\dagger S = I ,
\end{equation*}
where we remember our convention for the scalar product: if $\vec u=(u_1,
\dots,u_N)$ and $\vec v=(v_1,\dots,v_N)$, then
\begin{equation*}
  (\vec u,\vec v) = \sum_{n=1}^{N}\bar u_n\,v_n .
\end{equation*}
(A Hermitian matrix $H$ with $(\vec a,H\vec a)=0$ for every $\vec a$ is zero;
applied to $H=S^\dagger S-I$, this gives $S^\dagger S=I$.)

\section{Properties of the scattering matrix}\label{L20:sec:properties}
\origpage{4}
Since
\begin{equation*}
  S^\dagger = \begin{pmatrix}\bar t & \bar r\\ \bar r' & \bar t'\end{pmatrix} ,
\end{equation*}
then
\begin{equation}\label{L20:eq:unitary}   
  S^\dagger S = \begin{pmatrix}\bar t & \bar r\\ \bar r' & \bar t'\end{pmatrix}
  \begin{pmatrix}t & r'\\ r & t'\end{pmatrix}
  = \begin{pmatrix}\bar tt+\bar rr & \bar tr'+\bar rt'\\ \bar r't+\bar t'r &
    \bar r'r'+\bar t't'\end{pmatrix}
  = \begin{pmatrix}1 & 0\\ 0 & 1\end{pmatrix} .
\end{equation}
This equality gives three independent conditions:
\begin{subequations}\label{L20:eq:cond}
\begin{align}
  |t|^2+|r|^2 &= 1 , \label{L20:eq:cond1}\\   
  |t'|^2+|r'|^2 &= 1 , \label{L20:eq:cond2}\\   
  \bar tr'+\bar rt' &= 0 \label{L20:eq:cond3}   
\end{align}
\end{subequations}
(the lower-left element is the complex conjugate of \eqref{L20:eq:cond3}).
From $S^\dagger S=I$ it also follows that
\begin{equation*}
  \det(S^\dagger S) = (\det S^\dagger)\det S = |\det S|^2 = \det I = 1 ,
\end{equation*}
\origpage{5}
where $\det S=tt'-rr'$, so that
\begin{equation}\label{L20:eq:det}   
  \det S = tt'-rr' = e^{i\gamma} .
\end{equation}
By convention, we choose $\gamma=0$, so that
\begin{equation}\label{L20:eq:det1}   
  tt'-rr' = 1 .
\end{equation}
Now we rewrite \eqref{L20:eq:cond3} as $\bar tr'=-\bar rt'$. Taking the
absolute value of both sides yields $|t||r'|=|r||t'|$, so that
\begin{equation}\label{L20:eq:ratio}   
  \frac{|t|}{|r|} = \frac{|t'|}{|r'|} \qquad\text{if } |r|\neq0 \text{ and }
  |r'|\neq0 .
\end{equation}
\eqref{L20:eq:ratio} has the solution $|t'|=c\,|t|$, $|r'|=c\,|r|$ with $c>0$.
But $|r'|^2+|t'|^2=1$ and $|r|^2+|t|^2=1$, so that $c^2=1$, and $c=1$: the two
faces have the same reflectivity and transmissivity, $|t'|=|t|$ and $|r'|=|r|$.

This is consistent with the fact that $S$ is invertible, because $|\det S|=1$.
Multiplying $S^\dagger S=I$ from the right by $S^{-1}$ we obtain
$S^\dagger SS^{-1}=S^{-1}$, that is,
\begin{equation}\label{L20:eq:inverse}   
  S^\dagger = S^{-1} .
\end{equation}
For a square matrix, a left inverse is also a right inverse, so that $SS^\dagger
=I$ as well: the rows of $S$, like its columns, are orthonormal.
\origpage{6}
Since
\begin{equation}\label{L20:eq:Sinv}   
  S^{-1} = \frac{1}{tt'-rr'}\begin{pmatrix}t' & -r'\\ -r & t\end{pmatrix} ,
\end{equation}
then
\begin{equation}\label{L20:eq:Sinv2}   
  S^{-1} = S^\dagger
  \qquad\Longleftrightarrow\qquad
  \frac{1}{\det S}\begin{pmatrix}t' & -r'\\ -r & t\end{pmatrix} =
  \begin{pmatrix}\bar t & \bar r\\ \bar r' & \bar t'\end{pmatrix} .
\end{equation}
As we agreed to take $\det S=1$, \eqref{L20:eq:Sinv2} implies
\begin{equation}\label{L20:eq:tprime}   
  \bar t' = t , \quad \bar r' = -r
  \qquad\Longrightarrow\qquad
  |t'| = |t| , \quad |r'| = |r| ,
\end{equation}
which is consistent with \eqref{L20:eq:ratio}.
Hence, with the convention $\det S=1$, the scattering matrix has the form
\begin{equation}\label{L20:eq:SU2}
  S = \begin{pmatrix}t & -\bar r\\ r & \bar t\end{pmatrix} , \qquad |t|^2+|r|^2
  = 1 ,
\end{equation}
which is the general element of the group $SU(2)$, with three real
parameters \citep{Campos1989}.

Next, dividing the two sides of \eqref{L20:eq:tprime} by each other we get
\begin{equation*}
  \frac{\bar t'}{\bar r'} = -\frac tr .
\end{equation*}
If $t=|t|e^{i\varphi_t}$, $r=|r|e^{i\varphi_r}$, $t'=|t'|e^{i\varphi_{t'}}$ and
$r'=|r'|e^{i\varphi_{r'}}$, with $|t'|=|t|$ and $|r'|=|r|$, we obtain
\begin{equation*}
  \frac{|t|e^{-i\varphi_{t'}}}{|r|e^{-i\varphi_{r'}}} = -\frac{|t|e^{i\varphi_t}}{
  |r|e^{i\varphi_r}} ,
\end{equation*}
\origpage{7}
or
\begin{equation*}
  \frac{e^{-i(\varphi_{t'}-\varphi_{r'})}}{e^{i(\varphi_t-\varphi_r)}} = -1 =
  e^{-i\pi}
  \qquad\Longleftrightarrow\qquad
  \exp\bigl[-i(\varphi_{t'}-\varphi_{r'}+\varphi_t-\varphi_r)\bigr] = \exp(-i
  \pi) ,
\end{equation*}
that is,
\begin{equation}\label{L20:eq:phases}
  \varphi_t-\varphi_r+\varphi_{t'}-\varphi_{r'} = \pi \pmod{2\pi} .
\end{equation}
This relation does not depend on the convention $\det S=1$: it follows
directly from \eqref{L20:eq:cond3}, $\bar tr'=-\bar rt'$, by comparing the
phases of the two sides (\cref{L20:ex:su2}). For a symmetric BS, $r=r'$ and
$t=t'$, so that
\begin{equation}\label{L20:eq:symmetric-phase}
  \varphi_t-\varphi_r = \frac\pi2 \pmod\pi :
\end{equation}
the reflected and transmitted waves are in quadrature.

\paragraph{Why can we take $\det S=1$?}
Because the overall (common) phase of $a_1$ and $a_2$ is arbitrary. So, if
we change the input amplitudes from $\vec a$ to $\vec a\,e^{-i\gamma/2}$,
nothing physical changes. Therefore
\begin{equation*}
  \vec b = e^{-i\gamma/2}S\vec a \equiv S'\vec a ,
\end{equation*}
\origpage{8}
where
\begin{equation*}
  \det S' = e^{-i\gamma}\det S = e^{-i\gamma}e^{i\gamma} = 1 ,
\end{equation*}
and \eqref{L20:eq:det} has been used (for a $2\times2$ matrix, $\det(cS)=c^2
\det S$).

For a symmetric BS, a typical choice is
\begin{equation}\label{L20:eq:typical}
  t = \sqrt T\in\R , \qquad r = i\sqrt R\in\C , \qquad\text{with}\quad T+R = 1 ,
\end{equation}
where $T=|t|^2$ and $R=|r|^2$ are the transmissivity and the reflectivity.
(With $\det S=1$, \eqref{L20:eq:tprime} and $t'=t$, $r'=r$ force $t$ to be real
and $r$ to be purely imaginary, so this choice is in fact the only one, up
to the signs of $t$ and $r$.) If, in addition, the BS is 50/50, then
\begin{equation}\label{L20:eq:5050}
  t = \frac{1}{\sqrt2} , \qquad r = \frac{i}{\sqrt2} .
\end{equation}

\section{Multiport devices}\label{L20:sec:multiport}
The generalization to a multiport device is straightforward:
\begin{equation*}
  \begin{pmatrix}a_1\\ a_2\end{pmatrix}\to\begin{pmatrix}a_1\\ a_2\\ \vdots\\
  a_N\end{pmatrix} , \qquad
  \begin{pmatrix}b_1\\ b_2\end{pmatrix}\to\begin{pmatrix}b_1\\ b_2\\ \vdots\\
  b_N\end{pmatrix} ,
\end{equation*}
and
\begin{equation}\label{L20:eq:multiport}   
  \vec b = S\vec a
  \qquad\Longleftrightarrow\qquad
  b_i = \sum_{j=1}^{N}S_{ij}\,a_j .
\end{equation}
\origpage{9}
Next, $(\vec a,\vec a)=(\vec b,\vec b)$ remains identical, so that $S$ is an
$N\times N$ unitary matrix.
Conversely, every $N\times N$ unitary matrix can be realized with a network
of beam splitters and phase shifters \citep{Reck1994}.

\section{From classical to quantum}\label{L20:sec:quantum}
We associate each amplitude $a_i$ ($i=1,\dots,N$) with a single mode of the
electromagnetic field, that is, with a single harmonic oscillator of energy
\begin{equation*}
  \hat H_i = \hbar\omega_i\Bigl(\ad_i\ah_i+\frac12\Bigr) , \qquad i=1,\dots,N ,
\end{equation*}
with, as usual,
\begin{equation*}
  [\ah_i,\ad_j] = \delta_{ij} , \qquad [\ah_i,\ah_j] = 0 .
\end{equation*}
Then the relation $b_i=\sum_jS_{ij}a_j$ becomes
\begin{equation}\label{L20:eq:bop}
  \hat b_i = \sum_{j=1}^{N}S_{ij}\,\ah_j ,
\end{equation}
where $S_{ij}$ is the \emph{same} scattering matrix as in
\eqref{L20:eq:multiport}. We require that the output modes are again
independent harmonic oscillators,
\begin{equation*}
  [\hat b_i,\hat b_j^\dagger] = \delta_{ij} .
\end{equation*}
\origpage{10}
That is,
\begin{align*}
  &\Bigl[\sum_{k=1}^{N}S_{ik}\ah_k,\sum_{l=1}^{N}S^*_{jl}\ad_l\Bigr] = \delta_{ij}
  \qquad\Longleftrightarrow\qquad
  \sum_{k,l=1}^{N}S_{ik}S^*_{jl}\underbrace{[\ah_k,\ad_l]}_{=\,\delta_{kl}} =
  \delta_{ij}\\
  &\qquad\Longleftrightarrow\qquad
  \sum_{k=1}^{N}S_{ik}\,S^\dagger_{kj} = \delta_{ij} ,
\end{align*}
that is, $SS^\dagger=I$, as we already calculated classically. (The other
commutators, $[\hat b_i,\hat b_j]=0$, are automatically satisfied.)

Let $|\psi_a\rangle$ be the state of the light entering the BS and $|\psi_b
\rangle$ the state of the light leaving the BS. For example, if $n$ photons
enter port~1 and the vacuum enters port~2, then
\begin{equation*}
  |\psi_a\rangle = |n\rangle_1\otimes|0\rangle_2 = |n,0\rangle = \frac{(\ad_1)^n}{
  \sqrt{n!}}\,|0\rangle ,
\end{equation*}
where $|0\rangle=|0,0\rangle$ is the two-mode vacuum. In the Schr\"odinger
representation,
\begin{equation*}
  |\psi_b\rangle = \hat U|\psi_a\rangle ,
\end{equation*}
where $\hat U$ is a unitary operator.
(In this picture the same operators $\ah_i$ describe the modes before and after
the BS: after the BS, mode~$i$ is the one that leaves through port $b_i$.)
Let us find the connection between $\hat U$ and $S$.
\origpage{11}
To this end, we must understand how $\hat U$ acts on $\ah_i$. For a generic
operator $\hat A$, we have
\begin{equation*}
  \langle\psi_b|\hat A|\psi_b\rangle = \langle\psi_a|\hat U^\dagger\hat A\,\hat U|
  \psi_a\rangle ,
\end{equation*}
that is, $\hat A\to\hat U^\dagger\hat A\,\hat U$ in the Heisenberg picture.
Therefore, it must be $\ah_i\to\hat b_i=\hat U^\dagger\ah_i\hat U$, but $\hat b_i=
\sum_jS_{ij}\ah_j$. So we have found that
\begin{equation}\label{L20:eq:heis}   
  \hat U^\dagger\ah_i\hat U = \sum_{j=1}^{N}S_{ij}\,\ah_j .
\end{equation}
Taking the Hermitian conjugate of both sides we get
\begin{equation}\label{L20:eq:heis-dag}   
  \hat U^\dagger\ad_i\hat U = \sum_{j=1}^{N}S^*_{ij}\,\ad_j .
\end{equation}
\origpage{12}
To complete the calculation, we must find the \emph{inverse} relation of
\eqref{L20:eq:heis}, that is, $\hat U\ah_i\hat U^\dagger=\;?$ Let us multiply both
sides of \eqref{L20:eq:heis} by $\hat U$ from the left and by $\hat U^\dagger$
from the right:
\begin{equation*}
  \underbrace{\hat U\hat U^\dagger}_{=\,\Id}\ah_i\underbrace{\hat U\hat U^\dagger}_{
  =\,\Id} = \sum_{j=1}^{N}S_{ij}\,\hat U\ah_j\hat U^\dagger ,
\end{equation*}
that is,
\begin{equation}\label{L20:eq:inv1}   
  \ah_i = \sum_{j=1}^{N}S_{ij}\,\hat U\ah_j\hat U^\dagger .
\end{equation}
Let $A$ be a generic $N\times N$ matrix. From \eqref{L20:eq:inv1} it follows
that
\begin{equation}\label{L20:eq:inv2}   
  \sum_{i=1}^{N}A_{ki}\,\ah_i = \sum_{i,j=1}^{N}A_{ki}S_{ij}\bigl(\hat U\ah_j\hat
  U^\dagger\bigr) = \sum_{j=1}^{N}\underbrace{\Bigl(\sum_{i=1}^{N}A_{ki}S_{ij}
  \Bigr)}_{=\,(AS)_{kj}}\bigl(\hat U\ah_j\hat U^\dagger\bigr) .
\end{equation}
If we choose $A=S^\dagger$, then $AS=S^\dagger S=I$,
\origpage{13}
so that \eqref{L20:eq:inv2} becomes
\begin{equation*}
  \sum_{i=1}^{N}S^\dagger_{ki}\,\ah_i = \sum_{j=1}^{N}\delta_{kj}\bigl(\hat U\ah_j
  \hat U^\dagger\bigr) = \hat U\ah_k\hat U^\dagger ,
\end{equation*}
or
\begin{equation*}
  \hat U\ah_k\hat U^\dagger = \sum_{j=1}^{N}S^\dagger_{kj}\,\ah_j = \sum_{j=1}^{N}
  S^*_{jk}\,\ah_j .
\end{equation*}
Renaming $k\to i$,
\begin{equation}\label{L20:eq:schr}   
  \hat U\ah_i\hat U^\dagger = \sum_{j=1}^{N}S^*_{ji}\,\ah_j ,
\end{equation}
and
\begin{equation}\label{L20:eq:schr-dag}   
  \hat U\ad_i\hat U^\dagger = \sum_{j=1}^{N}S_{ji}\,\ad_j .
\end{equation}
\Cref{L20:eq:schr-dag} is the key formula: a photon created in input
mode~$i$ is redistributed over the output modes $j$ with the amplitudes of
the $i$th \emph{column} of $S$.

\paragraph{Vacuum and photon number.}
Two properties of $\hat U$ will be used repeatedly. First, the vacuum is
invariant: from \eqref{L20:eq:heis}, $\ah_i\hat U|0\rangle=\hat U(\hat U^\dagger\ah_i
\hat U)|0\rangle=\hat U\sum_jS_{ij}\ah_j|0\rangle=0$ for every $i$, so that $\hat U|0
\rangle$ is annihilated by all the $\ah_i$ and is therefore the vacuum,
\begin{equation}\label{L20:eq:vacuum}
  \hat U|0\rangle = |0\rangle ,
\end{equation}
up to a phase factor, which we set equal to one. Second, the total number of
photons is conserved: with $\hat N=\sum_i\ad_i\ah_i$,
\begin{equation}\label{L20:eq:number}
  \hat U^\dagger\hat N\hat U = \sum_i\sum_{j,k}S^*_{ij}S_{ik}\,\ad_j\ah_k =
  \sum_{j,k}(S^\dagger S)_{jk}\,\ad_j\ah_k = \hat N ,
\end{equation}
that is, $[\hat U,\hat N]=0$: a lossless BS neither creates nor destroys
photons. For a two-port BS, $\hat U$ can be written explicitly; for
instance, $\hat U=\exp[i\theta(\ad_1\ah_2+\ad_2\ah_1)]$ realizes the symmetric BS
with $t=\cos\theta$, $r=i\sin\theta$ (\cref{L20:ex:generator}).

\section{Transformation of states by a beam splitter}\label{L20:sec:states}
\origpage{14}
\paragraph{1) One input photon in port 1.}
Let
\begin{equation*}
  |\psi_a\rangle = \ad_1|0\rangle = |1\rangle_1\otimes|0\rangle_2 = |1,0\rangle .
\end{equation*}
Then, using \eqref{L20:eq:vacuum} and \eqref{L20:eq:schr-dag},
\begin{equation}\label{L20:eq:one}
\begin{split}
  |\psi_b\rangle &= \hat U|\psi_a\rangle = \hat U\ad_1|0\rangle = \bigl(\hat U\ad_1
   \hat U^\dagger\bigr)\hat U|0\rangle = \sum_{j=1}^{2}S_{j1}\,\ad_j|0\rangle\\
  &= S_{11}\,\ad_1|0\rangle+S_{21}\,\ad_2|0\rangle = t\,|1,0\rangle+r\,|0,1\rangle .
\end{split}
\end{equation}
So the photon is either transmitted in channel~1 with probability amplitude
$t$, or reflected into channel~2 with probability amplitude $r$.
\origpage{15}
The average number of photons does not change:
\begin{equation*}
  \langle\psi_b|\hat N|\psi_b\rangle = |t|^2+|r|^2 = 1 = \langle\psi_a|\ad_1\ah_1|
  \psi_a\rangle ,
\end{equation*}
in agreement with \eqref{L20:eq:number}.
Note that the output state \eqref{L20:eq:one} is entangled: a single photon
shared between two modes (\cref{L20:ex:entangle}).

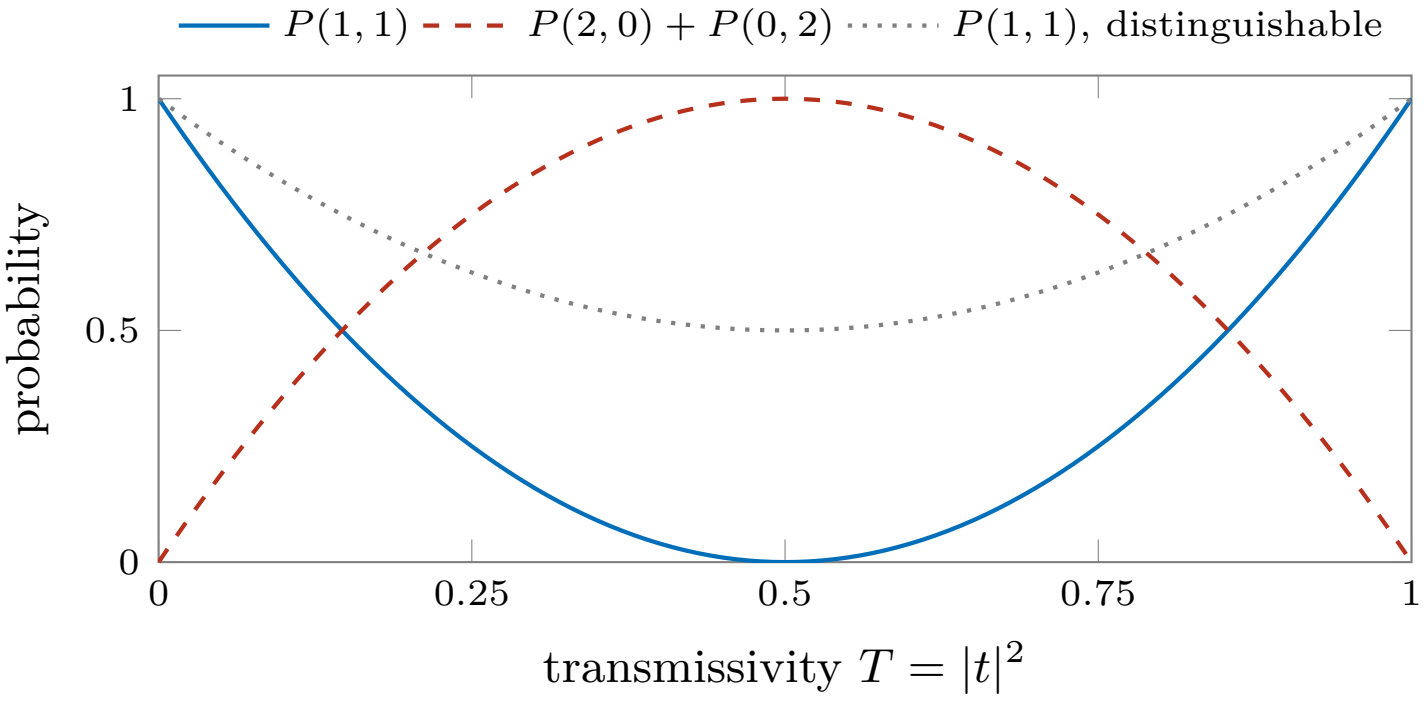
\begin{figure}[t]
\centering
\begin{tikzpicture}
\begin{axis}[
    width=0.78\linewidth, height=4.8cm,
    xmin=0, xmax=1, ymin=0, ymax=1.05,
    xlabel={transmissivity $T=|t|^2$}, ylabel={probability},
    xtick={0,0.25,0.5,0.75,1}, ytick={0,0.5,1},
    every axis label/.style={font=\small}, ticklabel style={font=\scriptsize},
    axis line style={gray}, tick style={gray},
    legend style={font=\scriptsize, draw=none, fill=none,
                  at={(0.5,1.02)}, anchor=south, legend columns=3},
    every axis plot/.append style={thick, samples=101, domain=0:1}]
  \addplot[NavyBlue] {(1-2*x)^2};
  \addlegendentry{$P(1,1)$}
  \addplot[BrickRed, dashed] {4*x*(1-x)};
  \addlegendentry{$P(2,0)+P(0,2)$}
  \addplot[gray, dotted] {x^2+(1-x)^2};
  \addlegendentry{$P(1,1)$, distinguishable}
\end{axis}
\end{tikzpicture}
\caption{Two photons entering the two ports of a beam splitter. For
indistinguishable photons the coincidence probability is $P(1,1)=(T-R)^2$,
which vanishes for a 50/50 beam splitter (coalescence), and $P(2,0)=P(0,2)=
2TR$. For distinguishable photons $P(1,1)=T^2+R^2\geq\frac12$.}
\label{L20:fig:hom}
\end{figure}

\paragraph{2) Two photons in the two ports.}
Let
\begin{equation*}
  |\psi_a\rangle = \ad_1\ad_2|0\rangle = |1,1\rangle .
\end{equation*}
Then
\begin{align*}
  |\psi_b\rangle &= \hat U|\psi_a\rangle = \bigl(\hat U\ad_1\hat U^\dagger\bigr)
   \bigl(\hat U\ad_2\hat U^\dagger\bigr)\hat U|0\rangle = \sum_{j=1}^{2}S_{j1}\,\ad_j
   \sum_{k=1}^{2}S_{k2}\,\ad_k|0\rangle\\
  &= \sum_{j,k=1}^{2}S_{j1}S_{k2}\,\ad_j\ad_k|0\rangle = \sum_{j=1}^{2}\bigl\{S_{j1}
   S_{12}\,\ad_j\ad_1+S_{j1}S_{22}\,\ad_j\ad_2\bigr\}|0\rangle\\
  &= \bigl\{S_{11}S_{12}\,(\ad_1)^2+S_{21}S_{12}\,\ad_2\ad_1+S_{11}S_{22}\,\ad_1
   \ad_2+S_{21}S_{22}\,(\ad_2)^2\bigr\}|0\rangle ,
\end{align*}
\origpage{16}
with, from \eqref{L20:eq:SU2},
\begin{equation*}
  S = \begin{pmatrix}S_{11} & S_{12}\\ S_{21} & S_{22}\end{pmatrix} =
  \begin{pmatrix}t & -r^*\\ r & t^*\end{pmatrix} .
\end{equation*}
Since $(\ad_1)^2|0\rangle=\sqrt2\,|2,0\rangle$, we obtain
\begin{equation}\label{L20:eq:two}
\begin{split}
  |\psi_b\rangle &= -tr^*\sqrt2\,|2,0\rangle-|r|^2\,|1,1\rangle+|t|^2\,|1,1\rangle+
   rt^*\sqrt2\,|0,2\rangle\\
  &= -\sqrt2\,\bigl(tr^*\,|2,0\rangle-t^*r\,|0,2\rangle\bigr)+\bigl(|t|^2-|r|^2
   \bigr)\,|1,1\rangle .
\end{split}
\end{equation}
For a 50/50 BS, $t=1/\sqrt2$, $r=i/\sqrt2$, so that $|t|^2-|r|^2=0$, $tr^*=-i/2$
and $t^*r=i/2$, and
\begin{equation}\label{L20:eq:hom}   
  |\psi_b\rangle = \frac{i}{\sqrt2}\,\bigl(|2,0\rangle+|0,2\rangle\bigr) .
\end{equation}
This phenomenon is called \textsc{coalescence}. In this case the probability
of coincidences is zero: the two photons go together, either both into
port~1 or both into port~2.
The amplitude of $|1,1\rangle$ is the sum of two amplitudes, \enquote{both
transmitted} ($|t|^2$) and \enquote{both reflected} ($-|r|^2$, the minus sign
coming from the phase relation \eqref{L20:eq:phases}), which cancel exactly
for a 50/50 BS. This two-photon interference was observed by
\citet{HongOuMandel1987} and is known as the Hong--Ou--Mandel effect. It
requires the two photons to be indistinguishable: for photons in orthogonal
polarizations the coincidence probability is $T^2+R^2=\frac12$
(\cref{L20:ex:hom}). \Cref{L20:fig:hom} shows the output probabilities as
functions of the transmissivity.

\origpage{17}
\paragraph{3) Coherent states.}
Let a coherent state enter port~1, and the vacuum port~2:
\begin{equation*}
  |\psi_a\rangle = \exp\bigl(\alpha\ad_1-\bar\alpha\ah_1\bigr)|0\rangle = \hat D_1(
  \alpha)|0\rangle .
\end{equation*}
Then, inserting $\hat U^\dagger\hat U=\Id$ and using \eqref{L20:eq:vacuum} in the
form $\hat U^\dagger|0\rangle=|0\rangle$,
\begin{align*}
  |\psi_b\rangle &= \hat U\exp\bigl(\alpha\ad_1-\bar\alpha\ah_1\bigr)|0\rangle =
   \hat U\exp\bigl(\alpha\ad_1-\bar\alpha\ah_1\bigr)\hat U^\dagger|0\rangle\\
  &= \exp\bigl(\alpha\,\hat U\ad_1\hat U^\dagger-\bar\alpha\,\hat U\ah_1\hat U^\dagger
   \bigr)|0\rangle
   = \exp\Bigl[\alpha\sum_{j=1}^{2}S_{j1}\ad_j-\bar\alpha\sum_{k=1}^{2}S^*_{k1}
   \ah_k\Bigr]|0\rangle\\
  &= \exp\bigl[\alpha\bigl(S_{11}\ad_1+S_{21}\ad_2\bigr)-\bar\alpha\bigl(S^*_{11}\ah_1
   +S^*_{21}\ah_2\bigr)\bigr]|0\rangle\\
  &= \exp\bigl[\alpha\bigl(t\,\ad_1+r\,\ad_2\bigr)-\bar\alpha\bigl(t^*\ah_1+r^*\ah_2
   \bigr)\bigr]|0\rangle\\
  &= \exp\bigl\{\bigl[(\alpha t)\ad_1-(\alpha t)^*\ah_1\bigr]+\bigl[(\alpha r)\ad_2-
   (\alpha r)^*\ah_2\bigr]\bigr\}|0\rangle\\
  &= \hat D_1(\alpha t)\,\hat D_2(\alpha r)\,|0\rangle ,
\end{align*}
because the operators of mode~1 commute with those of mode~2, where we used
$\hat Ue^{\hat X}\hat U^\dagger=e^{\hat U\hat X\hat U^\dagger}$. So
\origpage{18}
\begin{equation}\label{L20:eq:coherent}
  |\psi_b\rangle = |\alpha t\rangle_1\otimes|\alpha r\rangle_2 :
\end{equation}
a coherent state remains a coherent state.
The output is a \emph{product} state, with no entanglement and no
correlations between the two output ports: the BS acts on the amplitude
$\alpha$ exactly as on a classical wave, $b_1=t\alpha$, $b_2=r\alpha$. The
photon-number distributions in the two outputs are Poissonian with means
$T|\alpha|^2$ and $R|\alpha|^2$. Compare with the single photon
\eqref{L20:eq:one}, which produces an entangled state.

\section{Exercises}\label{L20:sec:exercises}
\ifsolutions
Solutions are given in \cref{L20:sec:solutions}.
\fi

\begin{exercise}[The scattering matrix]\label{L20:ex:su2}
\begin{enumerate}[label=(\alph*)]
\item Show that every $2\times2$ unitary matrix with $\det S=1$ has the form
  \eqref{L20:eq:SU2}, and count its real parameters.
\item Derive the phase relation \eqref{L20:eq:phases} directly from
  \eqref{L20:eq:cond3}, without assuming $\det S=1$.
\end{enumerate}
\end{exercise}

\begin{exercise}[An explicit beam-splitter operator]\label{L20:ex:generator}
Let $\hat U=\exp(i\theta\hat G)$, with $\hat G=\ad_1\ah_2+\ad_2\ah_1$ and $\theta\in
\R$.
\begin{enumerate}[label=(\alph*)]
\item Using the operator expansion theorem (Lecture~3), show that $\hat U^\dagger
  \ah_1\hat U=\cos\theta\,\ah_1+i\sin\theta\,\ah_2$ and $\hat U^\dagger\ah_2\hat U=i\sin
  \theta\,\ah_1+\cos\theta\,\ah_2$. Which $S$ is this?
\item Show directly that $\hat U|0\rangle=|0\rangle$ and $[\hat U,\hat N]=0$.
\end{enumerate}
\end{exercise}

\begin{exercise}[Partition noise]\label{L20:ex:binomial}
Let $n$ photons enter port~1 and the vacuum port~2. Show that
\begin{equation*}
  |\psi_b\rangle = \sum_{k=0}^{n}\binom nk^{1/2}t^kr^{n-k}\,|k,n-k\rangle ,
\end{equation*}
so that the number of photons in output~1 has a binomial distribution, with
mean $nT$ and variance $nTR$.
\end{exercise}

\begin{exercise}[Distinguishable photons]\label{L20:ex:hom}
\begin{enumerate}[label=(\alph*)]
\item Using \eqref{L20:eq:two}, compute the probabilities $P(2,0)$, $P(1,1)$
  and $P(0,2)$ for a BS of transmissivity $T$.
\item Let the photon in port~1 be horizontally polarized and the photon in
  port~2 vertically polarized. Using property~b) of the BS, show that the
  coincidence probability becomes $T^2+R^2$.
\end{enumerate}
\end{exercise}

\begin{exercise}[Entanglement]\label{L20:ex:entangle}
\begin{enumerate}[label=(\alph*)]
\item For the output state \eqref{L20:eq:one}, compute the reduced density
  matrix of mode~1 and its purity. When is the state entangled?
\item Show that the output \eqref{L20:eq:coherent} is never entangled.
\end{enumerate}
\end{exercise}

\ifsolutions
\section{Solutions to the exercises}\label{L20:sec:solutions}

\paragraph{Exercise~\ref*{L20:ex:su2}.}
(a)~With $\det S=1$, $S^{-1}=S^\dagger$ reads \eqref{L20:eq:Sinv2} with $\det S=1$,
which gives $t'=\bar t$ and $r'=-\bar r$; the first column is a unit vector,
$|t|^2+|r|^2=1$. Two complex numbers constrained by one real condition leave
three real parameters, for instance $|t|$, $\varphi_t$ and $\varphi_r$. A
general unitary matrix has a fourth parameter, the phase $\gamma$ of the
determinant.
(b)~$\bar tr'=-\bar rt'$ with the polar forms gives $|t||r'|e^{i(\varphi_{r'}-
\varphi_t)}=|r||t'|e^{i(\pi+\varphi_{t'}-\varphi_r)}$. The moduli are equal by
\eqref{L20:eq:ratio}, and equating the phases gives $\varphi_{r'}-\varphi_t=\pi+
\varphi_{t'}-\varphi_r\pmod{2\pi}$, which is \eqref{L20:eq:phases} (with
$-\pi\equiv\pi$).

\paragraph{Exercise~\ref*{L20:ex:generator}.}
(a)~$[\hat G,\ah_1]=-\ah_2$ and $[\hat G,\ah_2]=-\ah_1$. With $\hat X=-i\theta\hat G$,
the operator expansion theorem gives
\begin{equation*}
  \hat U^\dagger\ah_1\hat U = \ah_1+i\theta\,\ah_2+\frac{(i\theta)^2}{2!}\,\ah_1+
  \frac{(i\theta)^3}{3!}\,\ah_2+\cdots = \cos\theta\,\ah_1+i\sin\theta\,\ah_2 ,
\end{equation*}
and similarly for $\ah_2$. Comparing with \eqref{L20:eq:heis}, $S=\bigl(
\begin{smallmatrix}\cos\theta & i\sin\theta\\ i\sin\theta & \cos\theta
\end{smallmatrix}\bigr)$, a symmetric BS with $t=\cos\theta$, $r=i\sin\theta$,
$T=\cos^2\theta$, and $\det S=1$, of the form \eqref{L20:eq:SU2}. The 50/50
BS is $\theta=\pi/4$.
(b)~$\hat G|0\rangle=0$, so every term of the exponential series beyond the
first annihilates the vacuum. $\hat G$ commutes with $\hat N$, because it moves
one photon from one mode to the other; hence so does $\hat U$.

\paragraph{Exercise~\ref*{L20:ex:binomial}.}
By \eqref{L20:eq:vacuum} and \eqref{L20:eq:schr-dag},
\begin{equation*}
  \hat U\frac{(\ad_1)^n}{\sqrt{n!}}|0\rangle = \frac{(t\,\ad_1+r\,\ad_2)^n}{\sqrt{
  n!}}|0\rangle = \sum_{k=0}^{n}\binom nk\frac{t^kr^{n-k}}{\sqrt{n!}}\,(\ad_1)^k(
  \ad_2)^{n-k}|0\rangle ,
\end{equation*}
and $(\ad_1)^k(\ad_2)^{n-k}|0\rangle=\sqrt{k!\,(n-k)!}\,|k,n-k\rangle$. The
coefficient becomes $\binom nk^{1/2}t^kr^{n-k}$, so that $P(k)=\binom nk T^kR^{n-k}$:
each photon is transmitted independently with probability $T$. The mean is
$nT$ and the variance $nTR$.

\paragraph{Exercise~\ref*{L20:ex:hom}.}
(a)~From \eqref{L20:eq:two}, $P(2,0)=P(0,2)=2|t|^2|r|^2=2TR$ and $P(1,1)=(|t|^2-|
r|^2)^2=(T-R)^2$. The sum is $(T+R)^2=1$.
(b)~The BS acts in the same way on each polarization and does not mix them,
so the creation operators $\ad_{1H}$ and $\ad_{2V}$ are transformed
independently: $\ad_{1H}\to t\,\ad_{1H}+r\,\ad_{2H}$ and $\ad_{2V}\to-r^*\ad_{1V}+t^*
\ad_{2V}$. The output is
\begin{equation*}
  \bigl(t\,\ad_{1H}+r\,\ad_{2H}\bigr)\bigl(-r^*\ad_{1V}+t^*\ad_{2V}\bigr)|0\rangle ,
\end{equation*}
whose four terms are orthogonal, because they differ in the
polarization-resolved occupation numbers. One photon in each output port
corresponds to the terms $tt^*\,\ad_{1H}\ad_{2V}$ and $-rr^*\,\ad_{2H}\ad_{1V}$, with
probability $|t|^4+|r|^4=T^2+R^2$. The two amplitudes no longer interfere,
because they lead to different final states.

\paragraph{Exercise~\ref*{L20:ex:entangle}.}
(a)~Tracing $|\psi_b\rangle\langle\psi_b|$ over mode~2 gives $\hat\rho_1=T\,|1\rangle
\langle1|+R\,|0\rangle\langle0|$, with purity $\operatorname{Tr}\hat\rho_1^2=T^2+R^2$. This is
smaller than~1, and the state is entangled, whenever $0<T<1$; it is maximally
entangled for $T=R=\frac12$.
(b)~$|\alpha t\rangle_1\otimes|\alpha r\rangle_2$ is a product state, so its
reduced states are pure, for every $\alpha$ and $T$. Entanglement at the
output of a BS requires nonclassical light at the input.
\fi

%
%
%
%
\lecture{21}{Positive Operator-Valued Measures}
\renewcommand{\origprefix}{PV}    

\begin{lecturesummary}
Not every measurement is a projective measurement of an observable. When
a quantity is read out through an imperfect pointer, for instance the spin
of an atom through its position after a Stern--Gerlach magnet, the outcome
probabilities are given by expectation values of positive operators that
add up to the identity but are not projectors. Such a family of operators
is a \emph{positive operator-valued measure} (POVM). We derive a POVM from
a projective measurement on a larger system, work it out for Gaussian
wave packets, and generalize the construction to $N$-dimensional systems,
where it describes a noisy measurement of an observable. We close with
Naimark's theorem, which states that every POVM arises in this way.
\end{lecturesummary}

\lecturetoc

\section{A spin measured through its position}\label{L21:sec:spin}
Consider a spin-$\frac12$ particle in the spin state
\begin{equation}\label{L21:eq:spin}
  |\varphi\rangle = c_+|\varphi_+\rangle+c_-|\varphi_-\rangle \in\mathcal H_{\text{spin}} ,
  \qquad |c_+|^2+|c_-|^2 = 1 ,
\end{equation}
where $|\varphi_\pm\rangle$ are the spin-up and spin-down states, $\langle
\varphi_+|\varphi_-\rangle=0$. In a Stern--Gerlach apparatus
\citep{GerlachStern1922} the inhomogeneous magnetic field deflects the
particle upwards or downwards depending on its spin, so that the spin
becomes correlated with the spatial wave packet:
\begin{equation}\label{L21:eq:joint}
  |\psi\rangle = c_+|\Phi_+\rangle\otimes|\varphi_+\rangle+c_-|\Phi_-\rangle\otimes|
  \varphi_-\rangle \in\mathcal H_{\text{spa}}\otimes\mathcal H_{\text{spin}} ,
\end{equation}
where $|\Phi_+\rangle$ and $|\Phi_-\rangle$ are normalized wave packets moving
up and down, respectively. We do not observe the spin directly: a detector
tells us only whether the particle is found in the upper ($y>0$) or in the
lower ($y<0$) half of the screen. This measurement is described by two
projectors $\hat P_\pm$ acting on $\mathcal H_{\text{spa}}$, with $\hat P_++\hat
P_-=\Id$ (\cref{L21:sec:detector}).

\origpage{1}
The probability of the outcome \enquote{$\pm$} is
\begin{equation}\label{L21:eq:prob}
  \langle\psi|\hat P_\pm\otimes\Id|\psi\rangle = |c_+|^2\underbrace{\langle\Phi_+|
  \hat P_\pm|\Phi_+\rangle}_{\equiv\,\alpha_\pm}+|c_-|^2\underbrace{\langle\Phi_-|
  \hat P_\pm|\Phi_-\rangle}_{\equiv\,\beta_\pm} ,
\end{equation}
because the cross terms contain the factor $\langle\varphi_+|\varphi_-\rangle=0$.
(The spatial overlaps $\langle\Phi_+|\hat P_\pm|\Phi_-\rangle$ need not vanish;
it is the orthogonality of the spin states that removes the cross terms.)

We want to find an operator $\hat F_\pm$ acting on $\mathcal H_{\text{spin}}$ only,
such that
\begin{equation}\label{L21:eq:Fdef}
  \langle\psi|\hat P_\pm\otimes\Id|\psi\rangle = \langle\varphi|\hat F_\pm|\varphi\rangle
  \qquad\text{for every } c_\pm .
\end{equation}
Using \eqref{L21:eq:spin}, \eqref{L21:eq:Fdef} reads
\begin{align*}
  |c_+|^2\alpha_\pm+|c_-|^2\beta_\pm &= \bigl(\langle\varphi_+|c_+^*+\langle
   \varphi_-|c_-^*\bigr)\hat F_\pm\bigl(c_+|\varphi_+\rangle+c_-|\varphi_-\rangle\bigr)\\
  &= |c_+|^2\langle\varphi_+|\hat F_\pm|\varphi_+\rangle+c_+^*c_-\langle\varphi_+|
   \hat F_\pm|\varphi_-\rangle\\
  &\qquad+c_-^*c_+\langle\varphi_-|\hat F_\pm|\varphi_+\rangle+|c_-|^2\langle\varphi_-|
   \hat F_\pm|\varphi_-\rangle .
\end{align*}
Since this must hold for every $c_\pm$, the diagonal elements of $\hat F_\pm$
are $\alpha_\pm$ and $\beta_\pm$, and the off-diagonal elements vanish. So, in
the basis $\{|\varphi_+\rangle,|\varphi_-\rangle\}$, the operator $\hat F_\pm$ is
represented by the matrix
\begin{equation*}
  \hat F_\pm \doteq \begin{pmatrix}\alpha_\pm & 0\\ 0 & \beta_\pm\end{pmatrix} ,
\end{equation*}
that is,
\begin{equation}\label{L21:eq:F}
  \hat F_\pm = \alpha_\pm|\varphi_+\rangle\langle\varphi_+|+\beta_\pm|\varphi_-\rangle
  \langle\varphi_-| = \langle\Phi_+|\hat P_\pm|\Phi_+\rangle\,|\varphi_+\rangle\langle
  \varphi_+|+\langle\Phi_-|\hat P_\pm|\Phi_-\rangle\,|\varphi_-\rangle\langle\varphi_-| .
\end{equation}

\origpage{2}
Clearly, $\hat F_\pm$ is \emph{not} a projector:
\begin{align*}
  \hat F_\pm\hat F_\pm &= \bigl(\alpha_\pm|\varphi_+\rangle\langle\varphi_+|+\beta_\pm|
   \varphi_-\rangle\langle\varphi_-|\bigr)\bigl(\alpha_\pm|\varphi_+\rangle\langle\varphi_+|
   +\beta_\pm|\varphi_-\rangle\langle\varphi_-|\bigr)\\
  &= \alpha_\pm^2|\varphi_+\rangle\langle\varphi_+|+\beta_\pm^2|\varphi_-\rangle\langle
   \varphi_-| \neq \hat F_\pm ,
\end{align*}
unless $\alpha_\pm$ and $\beta_\pm$ are $0$ or $1$. Moreover,
\begin{equation*}
  \hat F_++\hat F_- = (\alpha_++\alpha_-)\,|\varphi_+\rangle\langle\varphi_+|+(\beta_++
  \beta_-)\,|\varphi_-\rangle\langle\varphi_-| ,
\end{equation*}
where
\begin{align*}
  \alpha_++\alpha_- &= \langle\Phi_+|\underbrace{\hat P_++\hat P_-}_{=\,\Id}|\Phi_+
  \rangle = \langle\Phi_+|\Phi_+\rangle = 1 ,\\
  \beta_++\beta_- &= \langle\Phi_-|\hat P_++\hat P_-|\Phi_-\rangle = \langle\Phi_-|
  \Phi_-\rangle = 1 .
\end{align*}
Therefore
\begin{equation}\label{L21:eq:sum}
  \hat F_++\hat F_- = \Id .
\end{equation}
Moreover, $0\leq\alpha_\pm,\beta_\pm\leq1$, because they are probabilities, so
that $\hat F_\pm$ are positive operators: $\langle\chi|\hat F_\pm|\chi\rangle\geq0$
for every $|\chi\rangle$. A family of operators with these two properties is
called a POVM.

\begin{definition}[POVM]
A \emph{positive operator-valued measure} on a Hilbert space $\mathcal H$ is a
family of operators $\{\hat F_n\}$ such that
\begin{equation}\label{L21:eq:povm}
  \hat F_n \geq 0 \quad\text{for every } n , \qquad \sum_n\hat F_n = \Id .
\end{equation}
For a system in the state $\hat\rho$, the probability of the outcome $n$ is
$p(n)=\operatorname{Tr}\{\hat\rho\,\hat F_n\}$. The operators $\hat F_n$ are often
called \emph{effects}. When all the $\hat F_n$ are projectors, $\hat F_n\hat F_m=
\delta_{nm}\hat F_n$, the POVM is a projective measurement of an observable, as
in the standard formulation of quantum mechanics.
\end{definition}
\noindent The two conditions \eqref{L21:eq:povm} are exactly what is needed for
$p(n)$ to be a probability distribution for every state
(\cref{L21:ex:born}). The concept was formalized by \citet{DaviesLewis1970};
see \citet{Peres1993} and \citet{NielsenChuang2000} for textbook accounts.

\section{An explicit detector}\label{L21:sec:detector}
An explicit form for $\hat P_\pm$ is the following: $\hat P_+$ projects onto the
upper half-plane $y>0$, and $\hat P_-$ onto the lower half-plane $y<0$.
\origpage{3}
Writing the identity in the spatial Hilbert space as
\begin{align*}
  \Id_{\text{spa}} &= \int_{-\infty}^{\infty}\dd x\int_{-\infty}^{\infty}\dd y\;|x,y
   \rangle\langle x,y|\\
  &= \int_{-\infty}^{\infty}\dd x\,|x\rangle\langle x|\otimes\Bigl\{\int_{-\infty}^{0}
   |y\rangle\langle y|\,\dd y+\int_{0}^{\infty}|y\rangle\langle y|\,\dd y\Bigr\}\\
  &= \int_{-\infty}^{\infty}\dd x\int_{0}^{\infty}\dd y\;|x,y\rangle\langle x,y|+
   \int_{-\infty}^{\infty}\dd x\int_{-\infty}^{0}\dd y\;|x,y\rangle\langle x,y|\\
  &\equiv \hat P_++\hat P_- ,
\end{align*}
we have, for example,
\begin{align*}
  \alpha_+ = \langle\Phi_+|\hat P_+|\Phi_+\rangle
  &= \int_{-\infty}^{\infty}\dd x\int_{0}^{\infty}\dd y\;\langle\Phi_+|x,y\rangle\langle
   x,y|\Phi_+\rangle\\
  &= \int_{-\infty}^{\infty}\dd x\int_{0}^{\infty}\dd y\;|\langle
   x,y|\Phi_+\rangle|^2\\
  &= \int_{-\infty}^{\infty}\dd x\int_{-\infty}^{\infty}\dd y\;H(y)\,|\langle x,y|
   \Phi_+\rangle|^2 ,
\end{align*}
where $H(y)$ is the Heaviside step function.
\origpage{4}
Since $H(\hat y)|y\rangle=H(y)|y\rangle$ and $H^2(y)=H(y)$,
\begin{align*}
  H(y)\,|\langle x,y|\Phi_+\rangle|^2 &= H(y)\langle x,y|\Phi_+\rangle\langle\Phi_+|x,y
  \rangle H(y) = \langle x,y|H(\hat y)|\Phi_+\rangle\langle\Phi_+|H(\hat y)|x,y\rangle\\
  &= |\langle x,y|H(\hat y)|\Phi_+\rangle|^2 .
\end{align*}
Then, in the same way for both signs,
\begin{align*}
  \alpha_\pm &= \int_{\R^2}\dd x\,\dd y\;|\langle x,y|H(\pm\hat y)|\Phi_+\rangle|^2 =
  \int_{\R^2}\dd x\,\dd y\;\langle\Phi_+|H(\pm\hat y)|x,y\rangle\langle x,y|H(\pm\hat
  y)|\Phi_+\rangle\\
  &= \langle\Phi_+|H(\pm\hat y)|\Phi_+\rangle ,
\end{align*}
where we used $H^2=H$ once more. Similarly,
\begin{equation*}
  \beta_\pm = \langle\Phi_-|H(\pm\hat y)|\Phi_-\rangle .
\end{equation*}
\origpage{5}
By definition,
\begin{equation*}
  H(\hat y)+H(-\hat y) = \int_{\R}\dd y\;|y\rangle\langle y| = \Id ,
\end{equation*}
so that $\alpha_++\alpha_-=1=\beta_++\beta_-$. In other words,
\begin{equation}\label{L21:eq:Ppm}
  \hat P_\pm = H(\pm\hat y)
\end{equation}
(times the identity on the $x$ coordinate).

If the states $|\Phi_\pm\rangle$ were eigenvectors of $\hat P_\pm$, i.e.\ if the
two wave packets lay entirely in the upper and in the lower half-plane,
respectively, then $\alpha_+=\beta_-=1$, $\alpha_-=\beta_+=0$, and
\begin{equation*}
  \hat F_+ = |\varphi_+\rangle\langle\varphi_+| , \qquad \hat F_- = |\varphi_-\rangle\langle
  \varphi_-| :
\end{equation*}
these \emph{are} projectors, and we recover the ideal measurement of the spin.
So, the only property of $|\Phi_\pm\rangle$ that we require for a genuine
POVM is that they are \emph{not} eigenstates of $\hat P_\pm$: the two wave
packets must overlap.

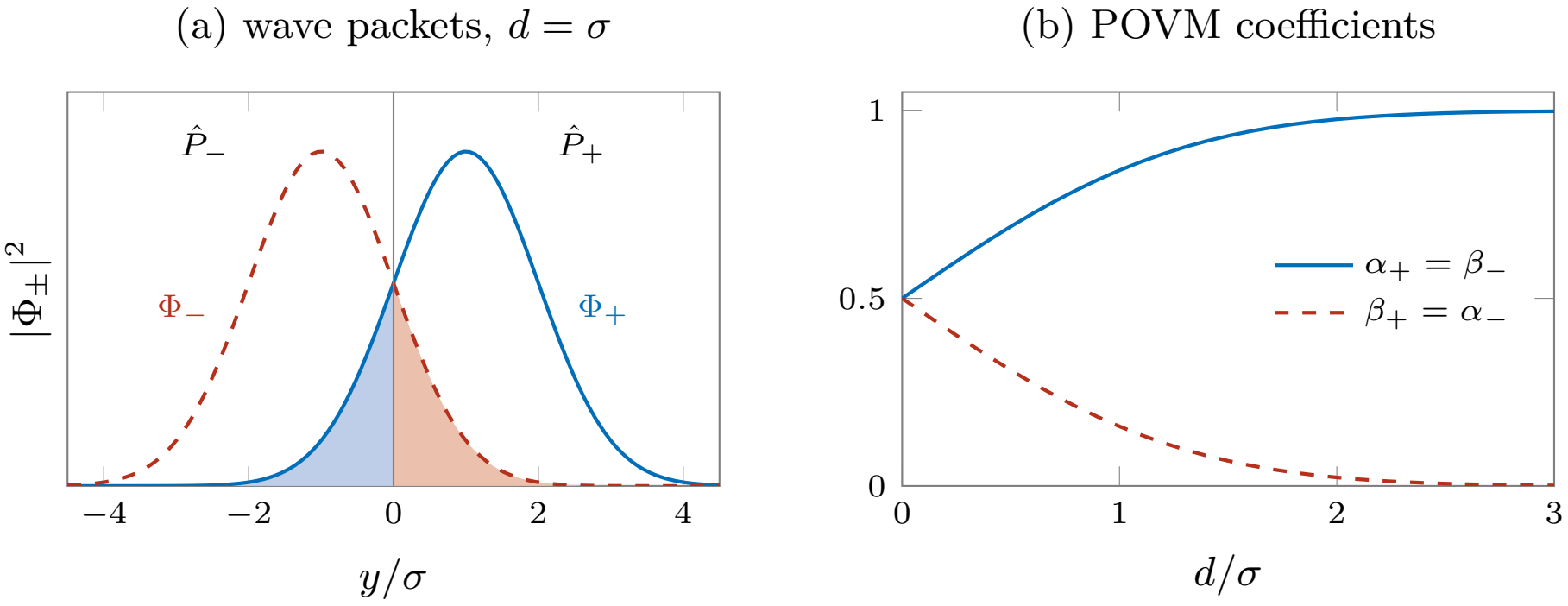
\begin{figure}[t]
\centering
\begin{tikzpicture}
\begin{groupplot}[
    group style={group size=2 by 1, horizontal sep=1.4cm},
    width=0.52\linewidth, height=4.6cm,
    every axis label/.style={font=\small}, ticklabel style={font=\scriptsize},
    title style={font=\small},
    axis line style={gray}, tick style={gray},
    legend style={font=\scriptsize, draw=none, fill=none}]
  \nextgroupplot[title={(a) wave packets, $d=\sigma$},
      xmin=-4.5, xmax=4.5, ymin=0, ymax=0.47, xlabel={$y/\sigma$},
      ylabel={$|\Phi_\pm|^2$}, ytick=\empty, xtick={-4,-2,0,2,4}]
    \addplot[fill=NavyBlue!25, draw=none, domain=-4.5:0, samples=60]
      {exp(-(x-1)^2/2)/sqrt(2*pi)} \closedcycle;
    \addplot[fill=BrickRed!25, draw=none, domain=0:4.5, samples=60]
      {exp(-(x+1)^2/2)/sqrt(2*pi)} \closedcycle;
    \addplot[NavyBlue, thick, domain=-4.5:4.5, samples=121]
      {exp(-(x-1)^2/2)/sqrt(2*pi)};
    \addplot[BrickRed, thick, dashed, domain=-4.5:4.5, samples=121]
      {exp(-(x+1)^2/2)/sqrt(2*pi)};
    \draw[gray, thin] (axis cs:0,0) -- (axis cs:0,0.47);
    \node[font=\scriptsize, anchor=north] at (axis cs:2.6,0.45) {$\hat P_+$};
    \node[font=\scriptsize, anchor=north] at (axis cs:-2.6,0.45) {$\hat P_-$};
    \node[font=\scriptsize, NavyBlue] at (axis cs:2.9,0.21) {$\Phi_+$};
    \node[font=\scriptsize, BrickRed] at (axis cs:-2.9,0.21) {$\Phi_-$};
  \nextgroupplot[title={(b) POVM coefficients},
      xmin=0, xmax=3, ymin=0, ymax=1.05, xlabel={$d/\sigma$},
      xtick={0,1,2,3}, ytick={0,0.5,1},
      legend style={at={(0.97,0.5)}, anchor=east}]
    \addplot[NavyBlue, thick] coordinates {(0.00,0.50000) (0.10,0.53983)
      (0.20,0.57926) (0.30,0.61791) (0.40,0.65542) (0.50,0.69146)
      (0.60,0.72575) (0.70,0.75804) (0.80,0.78814) (0.90,0.81594)
      (1.00,0.84134) (1.10,0.86433) (1.20,0.88493) (1.30,0.90320)
      (1.40,0.91924) (1.50,0.93319) (1.60,0.94520) (1.70,0.95543)
      (1.80,0.96407) (1.90,0.97128) (2.00,0.97725) (2.10,0.98214)
      (2.20,0.98610) (2.30,0.98928) (2.40,0.99180) (2.50,0.99379)
      (2.60,0.99534) (2.70,0.99653) (2.80,0.99744) (2.90,0.99813)
      (3.00,0.99865)};
    \addlegendentry{$\alpha_+=\beta_-$}
    \addplot[BrickRed, thick, dashed] coordinates {(0.00,0.50000)
      (0.10,0.46017) (0.20,0.42074) (0.30,0.38209) (0.40,0.34458)
      (0.50,0.30854) (0.60,0.27425) (0.70,0.24196) (0.80,0.21186)
      (0.90,0.18406) (1.00,0.15866) (1.10,0.13567) (1.20,0.11507)
      (1.30,0.09680) (1.40,0.08076) (1.50,0.06681) (1.60,0.05480)
      (1.70,0.04457) (1.80,0.03593) (1.90,0.02872) (2.00,0.02275)
      (2.10,0.01786) (2.20,0.01390) (2.30,0.01072) (2.40,0.00820)
      (2.50,0.00621) (2.60,0.00466) (2.70,0.00347) (2.80,0.00256)
      (2.90,0.00187) (3.00,0.00135)};
    \addlegendentry{$\beta_+=\alpha_-$}
\end{groupplot}
\end{tikzpicture}
\caption{Unsharp spin measurement. (a)~Probability densities of the
spin-up ($\Phi_+$, solid) and spin-down ($\Phi_-$, dashed) wave packets along
$y$ for $d=\sigma$; the shaded areas are the probabilities $\alpha_-=\beta_+$ of
a wrong outcome. (b)~The coefficients \eqref{L21:eq:gauss} of the POVM as
functions of the separation: the measurement is projective only for $d\gg
\sigma$, and carries no information for $d=0$.}
\label{L21:fig:sg}
\end{figure}

\paragraph{Gaussian wave packets.}
Let $|\Phi_\pm(x,y)|^2$ be Gaussian in $y$, with centre $\pm d$ and standard
deviation $\sigma$ (\cref{L21:fig:sg}). Then
\begin{equation}\label{L21:eq:gauss}
  \alpha_+ = \beta_- = \frac12\Bigl[1+\operatorname{erf}\Bigl(\frac{d}{\sqrt2\,
  \sigma}\Bigr)\Bigr] , \qquad
  \beta_+ = \alpha_- = \frac12\Bigl[1-\operatorname{erf}\Bigl(\frac{d}{\sqrt2\,
  \sigma}\Bigr)\Bigr] ,
\end{equation}
so that $\hat F_+=\alpha_+|\varphi_+\rangle\langle\varphi_+|+(1-\alpha_+)|\varphi_-
\rangle\langle\varphi_-|$. For $d\gg\sigma$ the packets are well separated, $\alpha_+
\to1$, and the measurement becomes projective. For $d=0$ the packets coincide,
$\alpha_\pm=\beta_\pm=\frac12$, and $\hat F_\pm=\frac12\Id$: the outcome is a coin toss
that carries no information on the spin. In between, the POVM describes an
\emph{unsharp} spin measurement.

\section{Generalization}\label{L21:sec:general}
\origpage{6}
Let $\hat A$ be an observable with non-degenerate spectrum,
\begin{equation*}
  \hat A|a_n\rangle = a_n|a_n\rangle , \qquad \langle a_n|a_m\rangle = \delta_{nm} ,
  \qquad \sum_{n=1}^{N}|a_n\rangle\langle a_n| = \Id , \qquad n=1,\dots,N ,
\end{equation*}
and define the projectors
\begin{equation*}
  \hat P_n \equiv |a_n\rangle\langle a_n| , \qquad \hat P_n\hat P_m = \delta_{nm}\hat P_n .
\end{equation*}
Consider $N$ real vectors $\vec u_n=(u_n^1,u_n^2,\dots,u_n^N)$, $n=1,\dots,N$, and
build the $N$ operators
\begin{equation}\label{L21:eq:En}
  \hat E_n = u_n^1|a_1\rangle\langle a_1|+u_n^2|a_2\rangle\langle a_2|+\cdots+u_n^N|a_N
  \rangle\langle a_N| = \sum_{k=1}^{N}u_n^k\,\hat P_k .
\end{equation}
Then
\begin{equation*}
  \hat E_n\hat E_n = \sum_{k=1}^{N}\bigl(u_n^k\bigr)^2\,|a_k\rangle\langle a_k| \neq
  \hat E_n
\end{equation*}
in general, and
\begin{equation*}
  \sum_{n=1}^{N}\hat E_n = \sum_{n=1}^{N}\sum_{k=1}^{N}u_n^k\,|a_k\rangle\langle a_k|
  = \sum_{k=1}^{N}\Bigl\{|a_k\rangle\langle a_k|\sum_{n=1}^{N}u_n^k\Bigr\} .
\end{equation*}
If
\begin{equation}\label{L21:eq:stochastic}
  u_n^k \geq 0 \qquad\text{and}\qquad \sum_{n=1}^{N}u_n^k = 1 \qquad\text{for every }
  k ,
\end{equation}
then the $\hat E_n$ form a POVM.
The numbers $u_n^k$ have a simple meaning: $u_n^k=\langle a_k|\hat E_n|a_k\rangle$ is
the probability of the outcome $n$ when the system is in the state $|a_k
\rangle$. Condition \eqref{L21:eq:stochastic} says that, for each $k$, the
$u_n^k$ form a probability distribution over $n$. The POVM \eqref{L21:eq:En}
thus describes a measurement of $\hat A$ followed by a random relabelling of
the result, a \emph{noisy} measurement of $\hat A$. The spin POVM of
\cref{L21:sec:spin} is the case $N=2$, with $\vec u_+=(\alpha_+,\beta_+)$ and
$\vec u_-=(\alpha_-,\beta_-)$.

\origpage{7}
How to build the vectors $\vec u_n$? Let $\hat B$ be another observable that does
not commute with $\hat A$,
\begin{equation*}
  [\hat A,\hat B] = \hat C \neq 0 , \qquad \hat B|b_m\rangle = b_m|b_m\rangle , \qquad
  m=1,\dots,N .
\end{equation*}
Then
\begin{equation*}
  \langle b_m|\hat P_n|b_m\rangle = \langle b_m|a_n\rangle\langle a_n|b_m\rangle = |\langle
  b_m|a_n\rangle|^2 ,
\end{equation*}
with
\begin{equation*}
  \sum_{n=1}^{N}|\langle b_m|a_n\rangle|^2 = 1 = \sum_{m=1}^{N}|\langle b_m|a_n\rangle|^2 .
\end{equation*}
Then, if I define
\begin{equation}\label{L21:eq:u}
  u_n^k = \langle b_k|\hat P_n|b_k\rangle = |\langle b_k|a_n\rangle|^2 ,
\end{equation}
I get a proper POVM: $u_n^k\geq0$, and $\sum_nu_n^k=1$ by the completeness of the
$|a_n\rangle$.
(The other sum, $\sum_ku_n^k=1$, also holds but is not needed. A matrix
whose rows and columns both sum to one is called \emph{doubly stochastic}.)
If $\hat A$ and $\hat B$ commuted, the two bases would coincide up to
relabelling, $u_n^k$ would be $0$ or $1$, and the $\hat E_n$ would be projectors
again. At the opposite extreme, if the two bases are mutually unbiased,
$|\langle b_k|a_n\rangle|^2=1/N$, then $\hat E_n=\Id/N$ and the measurement carries no
information (\cref{L21:ex:qubit}).

\section{Naimark's theorem}\label{L21:sec:naimark}
The POVMs of \cref{L21:sec:general} are special: their elements commute with
each other, and their number equals the dimension $N$. A general POVM may
have more outcomes than the dimension of the Hilbert space, and its elements
need not commute (\cref{L21:ex:trine}). Nevertheless, the mechanism of
\cref{L21:sec:spin} is completely general. By Naimark's theorem, every POVM
on a system can be realized by coupling the system to an auxiliary system
(the \enquote{ancilla}, here the spatial degree of freedom), letting them
interact (here, in the Stern--Gerlach magnet), and performing a projective
measurement on the ancilla (here, $\hat P_\pm$)
\citep[Ch.~9]{Peres1993}. POVMs are thus not a modification of quantum
mechanics: they are what projective measurements look like when we observe
only a part of a larger system.

\section{Exercises}\label{L21:sec:exercises}
\ifsolutions
Solutions are given in \cref{L21:sec:solutions}.
\fi

\begin{exercise}[Why positivity and completeness]\label{L21:ex:born}
Show that $p(n)=\operatorname{Tr}\{\hat\rho\hat F_n\}$ is a probability distribution
for every density operator $\hat\rho$ if and only if the $\hat F_n$ satisfy
\eqref{L21:eq:povm}.
\end{exercise}

\begin{exercise}[Gaussian wave packets]\label{L21:ex:gauss}
\begin{enumerate}[label=(\alph*)]
\item Derive \eqref{L21:eq:gauss}.
\item For the spin state $|\varphi\rangle=(|\varphi_+\rangle+|\varphi_-\rangle)/\sqrt2$,
  compute the probabilities of the two outcomes. What do you conclude?
\item For $|\varphi\rangle=|\varphi_+\rangle$, compute the probability of a
  wrong outcome as a function of $d/\sigma$.
\end{enumerate}
\end{exercise}

\begin{exercise}[A qubit example]\label{L21:ex:qubit}
Let $\hat A=\hat\sigma_z$ and $\hat B=\cos\theta\,\hat\sigma_z+\sin\theta\,\hat\sigma_x$.
Use \eqref{L21:eq:u} to construct the POVM $\{\hat E_+,\hat E_-\}$, and compare it
with the spin POVM \eqref{L21:eq:F}. What happens for $\theta=0$ and for $\theta=
\pi/2$?
\end{exercise}

\begin{exercise}[The trine POVM]\label{L21:ex:trine}
On a qubit, let
\begin{equation*}
  |\chi_k\rangle=\cos(\theta_k/2)\,|0\rangle+\sin(\theta_k/2)\,|1\rangle , \qquad
  \theta_k=2\pi k/3 , \quad k=0,1,2 ,
\end{equation*}
and $\hat F_k=\frac23|\chi_k\rangle\langle\chi_k|$.
\begin{enumerate}[label=(\alph*)]
\item Show that $\{\hat F_0,\hat F_1,\hat F_2\}$ is a POVM.
\item Show that its elements do not commute, so that it is not of the form
  \eqref{L21:eq:En}, and that a projective measurement on a qubit can have at
  most two outcomes.
\end{enumerate}
\end{exercise}

\ifsolutions
\section{Solutions to the exercises}\label{L21:sec:solutions}

\paragraph{Exercise~\ref*{L21:ex:born}.}
If \eqref{L21:eq:povm} holds, $p(n)=\operatorname{Tr}\{\hat\rho\hat F_n\}=\sum_jp_j
\langle\psi_j|\hat F_n|\psi_j\rangle\geq0$ (spectral decomposition of $\hat\rho$),
and $\sum_np(n)=\operatorname{Tr}\hat\rho=1$. Conversely, taking $\hat\rho=|\chi
\rangle\langle\chi|$ for an arbitrary unit vector gives $\langle\chi|\hat F_n|\chi
\rangle\geq0$, i.e.\ $\hat F_n\geq0$. Moreover $\langle\chi|(\sum_n\hat F_n-\Id)|\chi
\rangle=0$ for every $|\chi\rangle$, and a Hermitian operator with vanishing
expectation values in every state is zero.

\paragraph{Exercise~\ref*{L21:ex:gauss}.}
(a)~$\alpha_+=\int_0^\infty\dd y\,e^{-(y-d)^2/(2\sigma^2)}/(\sqrt{2\pi}\,\sigma)$; with
$s=(y-d)/(\sqrt2\,\sigma)$ this is $\frac{1}{\sqrt\pi}\int_{-d/(\sqrt2\sigma)}^{\infty}
e^{-s^2}\dd s=\frac12[1+\operatorname{erf}(d/(\sqrt2\,\sigma))]$. The other
coefficients follow from $\alpha_++\alpha_-=1$ and from the symmetry $y\to-y$,
which exchanges $\Phi_+$ and $\Phi_-$.
(b)~$p(\pm)=\langle\varphi|\hat F_\pm|\varphi\rangle=\frac12(\alpha_\pm+\beta_\pm)=\frac12$,
for every $d$: the two outcomes are equally likely, as for an ideal
measurement, so this statistics alone does not reveal the imperfection.
(c)~$p(-)=\alpha_-=\frac12[1-\operatorname{erf}(d/(\sqrt2\,\sigma))]$, that is, $0.16$
for $d=\sigma$ and $0.023$ for $d=2\sigma$ (\cref{L21:fig:sg}).

\paragraph{Exercise~\ref*{L21:ex:qubit}.}
The eigenvectors of $\hat B$ are $|b_+\rangle=\cos\frac\theta2|0\rangle+\sin\frac\theta2|1
\rangle$ and $|b_-\rangle=-\sin\frac\theta2|0\rangle+\cos\frac\theta2|1\rangle$, with
$|0\rangle\equiv|a_+\rangle$ and $|1\rangle\equiv|a_-\rangle$. Then $u_+^+=u_-^-=\cos^2
\frac\theta2$ and $u_+^-=u_-^+=\sin^2\frac\theta2$, so that
\begin{equation*}
  \hat E_\pm = \cos^2\tfrac\theta2\,|a_\pm\rangle\langle a_\pm|+\sin^2\tfrac\theta2\,
  |a_\mp\rangle\langle a_\mp| ,
\end{equation*}
which is the spin POVM \eqref{L21:eq:F} with $\alpha_+=\cos^2\frac\theta2$. For
$\theta=0$, $\hat B=\hat A$ and the $\hat E_\pm$ are projectors; for $\theta=\pi/2$,
$\hat B=\hat\sigma_x$, the bases are mutually unbiased, and $\hat E_\pm=\frac12\Id$.

\paragraph{Exercise~\ref*{L21:ex:trine}.}
(a)~$|\chi_k\rangle\langle\chi_k|=\frac12(\Id+\bm n_k\cdot\hat{\bm\sigma})$, where $\bm n_k=
(\sin\theta_k,0,\cos\theta_k)$ is a unit vector on the Bloch sphere. The three
vectors $\bm n_k$ are at $120^\circ$ from each other, so $\sum_k\bm n_k=0$, and
$\sum_k\hat F_k=\frac23\cdot\frac32\,\Id=\Id$. Each $\hat F_k$ is positive.
(b)~With $\hat F_k=\frac13(\Id+\bm n_k\cdot\hat{\bm\sigma})$, $[\hat F_j,\hat F_k]=\frac19\,[\bm
n_j\cdot\hat{\bm\sigma},\bm n_k\cdot\hat{\bm\sigma}]=\frac{2i}{9}\,(\bm n_j\times\bm n_k)\cdot
\hat{\bm\sigma}\neq0$ for $j\neq k$. The
operators \eqref{L21:eq:En} are all diagonal in the same basis and therefore
commute. A projective measurement has mutually orthogonal, nonzero
projectors, and a two-dimensional space contains at most two of them.
\fi

% ...

%
%
%
%
\appendixchapter{1}{Linear Spaces}\label{AppA:chap}
\renewcommand{\origprefix}{LS}    

\origpage{1.1}
\begin{flushright}
\small\itshape Anyone who is not shocked by quantum theory has not
understood it.\\[0.3ex]
\normalfont\small --- attributed to Niels Bohr\footnote{%
Popular form of a remark of Bohr's recorded by Heisenberg
\citep[p.~206]{Heisenberg1971}; the notes ascribe it to \emph{The
Philosophical Writings of Niels Bohr}. On the history see
\citep{Gamow1966}.}
\end{flushright}

\begin{lecturesummary}
The states of a quantum system are vectors, and its observables are
linear operators acting on them. This appendix collects the linear
algebra used in the lectures: the axioms of a linear space; linear
independence, dimension and bases; the scalar product, Dirac's bras and
kets, adjoints, and the Schwarz and triangle inequalities; linear
operators and their matrices, with rotations as an example of operators
that do not commute; projectors and completeness; the Kronecker (tensor)
product; and a glimpse of infinite dimensions.
\end{lecturesummary}

\lecturetoc

\section{Linear spaces}\label{AppA:sec:spaces}
Arrows in the plane can be added with the parallelogram rule and
stretched by a number. So can $n$-tuples of numbers, functions, matrices,
and the wave functions of quantum mechanics. A \emph{linear space}
captures what all these objects have in common: we forget what the
elements are and keep only the rules for adding them and for multiplying
them by numbers. Whatever we prove from these rules then holds for all the
examples at once. We follow \citep{Shilov1977} for the axioms and
\citep[Ch.~1]{Shankar1994} for Dirac's notation.

\origpage{1.2}
\begin{definition}[Linear space]\label{AppA:def:space}
A set $L$ is called a \emph{linear space}, or \emph{vector space}, over a
field $\mathbb K$ if:
\begin{enumerate}[label=(\alph*)]
\item given any two elements $x,y\in L$, there is a rule (the
  \emph{addition rule}) leading to a unique element $x+y\in L$, called the
  \emph{sum} of $x$ and $y$ (closure);
\item given any element $x\in L$ and any number $\lambda\in\mathbb K$,
  there is a rule (the rule for \emph{multiplication by a number}) leading
  to a unique element $\lambda x\in L$, called the \emph{product} of the
  element $x$ and the number $\lambda$;
\item these two rules obey the following axioms, for all $x,y,z\in L$
  and all $\alpha,\beta\in\mathbb K$:
\end{enumerate}
\emph{Addition rules:}
\begin{enumerate}[label=\arabic*), leftmargin=2.2em]
\item addition is commutative: $x+y=y+x$;
\item addition is associative: $(x+y)+z=x+(y+z)$;
\origpage{1.3}
\item there exists an element $0\in L$, the \emph{zero} or \emph{null
  vector}, such that $x+0=x$ for every $x\in L$;
\item for every $x\in L$ there exists an element $y\in L$, the
  \emph{negative} of $x$, such that $x+y=0$.
\end{enumerate}
\emph{Multiplication by a number:}
\begin{enumerate}[label=\arabic*), leftmargin=2.2em, start=5]
\item $1\cdot x=x$;
\item multiplication is associative: $\alpha(\beta x)=(\alpha\beta)x$;
\item multiplication is distributive in the numbers:
  $(\alpha+\beta)x=\alpha x+\beta x$;
\item multiplication is distributive in the elements of $L$:
  $\alpha(x+y)=\alpha x+\alpha y$.
\end{enumerate}
The elements of $L$ are called \emph{vectors}, the elements of $\mathbb K$
\emph{scalars}. The symbol $\forall$ reads \enquote{for all} or
\enquote{for every}.
\end{definition}

\begin{remark}
For $\mathbb K=\R$ we speak of a \emph{real} linear space, for $\mathbb
K=\C$ of a \emph{complex} one. Quantum mechanics needs complex spaces.
Axioms 1)--4) involve only the addition: they say that $L$ is a
commutative group under addition. Axioms 5)--8) connect the addition with
the multiplication by numbers. Nothing in the axioms refers to lengths or
angles: these come with the scalar product of \cref{AppA:sec:scalar}.
\end{remark}

\begin{remark}[Linear versus affine]
An \emph{affine} space is not the same thing as a linear space. It is a set
of \emph{points}, like the points of physical space, on which the vectors
of a linear space act as translations: two points can be subtracted,
which gives the vector joining them, but they cannot be added, and no point
plays the role of the zero vector. Choosing an origin turns an affine
space into a linear one; this is what we do, often tacitly, when we
describe positions by vectors $\bm r$.
\end{remark}

\subsection{First consequences of the axioms}
\origpage{1.4}
\begin{proposition}\label{AppA:prop:conseq}
In every linear space:
\begin{enumerate}[label=(\alph*)]
\item the zero vector is unique;
\item every vector $x\in L$ has a unique negative;
\item $0\cdot x=0$ for every $x\in L$;
\item the negative of $x$ is $(-1)\cdot x$.
\end{enumerate}
\end{proposition}
In (c) the zero on the left is the number $0\in\mathbb K$ and the zero on the
right is the zero vector. In the proof we write $0_{\mathbb K}$ and $0_L$
to keep them apart.

\begin{proof}
(a)~Suppose that there are two vectors $0_1$ and $0_2$ such that $x+0_1=x$
and $x+0_2=x$ for every $x$. Let $x=0_2$ in the first equation and $x=0_1$ in
the second: $0_2+0_1=0_2$ and $0_1+0_2=0_1$. By axiom~1) the two left-hand sides
are equal, hence $0_1=0_2$.

(b)~Suppose that $x+y_1=0$ and $x+y_2=0$. Then
\begin{equation*}
  y_2 \overset{3)}{=} y_2+0 = y_2+(x+y_1) \overset{2)}{=} (y_2+x)+y_1
  \overset{1)}{=} (x+y_2)+y_1 = 0+y_1 \overset{1),3)}{=} y_1 .
\end{equation*}

\origpage{1.5}
(c)~By axioms 5) and 7), $x=1\cdot x=(0_{\mathbb K}+1)\cdot x=0_{\mathbb K}\cdot x+
1\cdot x=0_{\mathbb K}\cdot x+x$. Let $y$ be the negative of $x$, $x+y=0_L$. Then
\begin{equation*}
  0_L = x+y = (0_{\mathbb K}\cdot x+x)+y \overset{2)}{=} 0_{\mathbb K}\cdot x+
  (x+y) = 0_{\mathbb K}\cdot x+0_L \overset{3)}{=} 0_{\mathbb K}\cdot x .
\end{equation*}

\origpage{1.6}
(d)~Let $y=(-1)\cdot x$. Then
\begin{equation*}
  x+y \overset{5)}{=} 1\cdot x+(-1)\cdot x \overset{7)}{=} (1-1)\cdot x =
  0_{\mathbb K}\cdot x \overset{\text{(c)}}{=} 0_L ,
\end{equation*}
and by (b) this $y$ is \emph{the} negative of $x$.
\end{proof}
From now on we denote the negative of $x$ by $-x$, and write $x-y$ for
$x+(-y)$.
These proofs may look pedantic, but they show that the familiar
manipulations, such as cancelling a term or moving it to the other side of
an equation, follow from the axioms alone. They are therefore valid in
every linear space, whatever its elements are.

\section{Examples and Dirac's notation}\label{AppA:sec:examples}
\begin{example}[The real $n$-dimensional Cartesian space]
\label{AppA:ex:Rn}
$\R^n$ is the set of all \emph{ordered} $n$-tuples of real numbers,
$\bm x=(x_1,x_2,\dots,x_n)$ with $x_i\in\R$ (in handwriting such vectors are
often underlined, $\underline x$). Sum and product are defined component
by component:
\begin{equation}\label{AppA:eq:Rn}
  \bm x+\bm y = (x_1+y_1,\dots,x_n+y_n) , \qquad
  \alpha\bm x = (\alpha x_1,\dots,\alpha x_n) .
\end{equation}
The zero vector is $(0,\dots,0)$ and the negative of $\bm x$ is $(-x_1,\dots,
-x_n)$. Each axiom holds because it holds for real numbers, component by
component. In the same way $\C^n$, the set of $n$-tuples of complex numbers,
is a complex linear space.
\end{example}

\begin{example}[Configuration space]
The real three-dimensional Cartesian space contains the position $\vec
r=(r_1,r_2,r_3)=(r_x,r_y,r_z)=(x,y,z)$ and the velocity $\vec v=(v_x,v_y,v_z)$ of a
particle (in print we use bold letters, $\bm r$ and $\bm v$, for the arrow).
\end{example}

\begin{example}[Functions]\label{AppA:ex:functions}
All real functions $f(x)$ defined in the interval $a\leq x\leq b$ form a
real linear space, denoted by $\R(a,b)$, with the pointwise operations
\begin{equation}\label{AppA:eq:pointwise}
  h(x)=f(x)+g(x) , \qquad g(x)=\alpha f(x) , \qquad \alpha\in\R .
\end{equation}
\origpage{1.7}
Every axiom holds because it holds for the numbers $f(x)$, $g(x)$, $h(x)$ at
each point $x$. For instance, axiom 8) reads $\alpha[f(x)+g(x)]=\alpha f(x)+
\alpha g(x)$.
The zero vector is the function that vanishes identically, and the
negative of $f$ is the function $-f$.
\end{example}

\begin{example}[Matrices]\label{AppA:ex:M2}
The set $M_2(\R)$ of all real $2\times2$ (square) matrices, with
\begin{equation}\label{AppA:eq:M2}
  A=\begin{bmatrix}a_{11}&a_{12}\\a_{21}&a_{22}\end{bmatrix}, \quad
  A+B=\begin{bmatrix}a_{11}+b_{11}&a_{12}+b_{12}\\a_{21}+b_{21}&a_{22}+b_{22}
  \end{bmatrix}, \quad
  \alpha A=\begin{bmatrix}\alpha a_{11}&\alpha a_{12}\\\alpha a_{21}&\alpha a_{22}
  \end{bmatrix} .
\end{equation}
More generally, the $m\times n$ matrices with entries in $\mathbb K$ form a
linear space $M_{m,n}(\mathbb K)$; we write $M_n=M_{n,n}$.
\end{example}

\paragraph{Subspaces.}
A subset of $L$ that is closed under the two rules is itself a linear
space, a \emph{subspace} of $L$. The continuous functions on $[a,b]$, or the
polynomials of degree at most $n$, are subspaces of $\R(a,b)$. Not every
natural set of vectors is a linear space, though. The unit vectors of
$\R^3$ are not: the sum of two unit vectors is not, in general, a unit
vector, and the zero vector is missing. For the same reason the
\emph{normalized} states of quantum mechanics do not form a linear space,
and a superposition of two normalized states must be normalized again.
Conversely, the solutions of a \emph{linear homogeneous} equation, such as
the wave equation or the Schr\"odinger equation, always form a linear
space: any linear combination of solutions is a solution. This is the
superposition principle.

\paragraph{Dirac's kets.}
Too many symbols: $\bm x$, $\vec v$, $f(x)$, $A$, \dots\ From now on we
use the single symbol
\begin{equation}\label{AppA:eq:ket}
  |v\rangle
\end{equation}
to denote a generic vector in a linear space $L$. The symbol $|v\rangle$ is
read \enquote{ket $v$}; the jargon is due to Dirac \citep{Dirac1939}. The
label inside the ket is only a name. For example, $|{-v}\rangle\equiv(-1)|v
\rangle$ denotes the negative of $|v\rangle$:
\begin{equation}\label{AppA:eq:negket}
  |v\rangle+|{-v}\rangle = 1\cdot|v\rangle+(-1)|v\rangle = (1-1)|v\rangle = 0 .
\end{equation}

\begin{remark}
We write the zero vector simply as $0$, never as $|0\rangle$. In the
lectures $|0\rangle$ denotes the vacuum, the ground state of the
oscillator, which is a vector of length one and not the zero vector.
\end{remark}

\section{Linear independence, dimension and bases}\label{AppA:sec:basis}
\origpage{1.8}
\begin{definition}[Linear independence]\label{AppA:def:indep}
A set of vectors $\{|v_1\rangle,|v_2\rangle,\dots,|v_n\rangle\}$ is said to be
\emph{linearly dependent} if there exist coefficients $a_1,\dots,a_n\in
\mathbb K$, not all zero, such that
\begin{equation}\label{AppA:eq:dep}
  a_1|v_1\rangle+a_2|v_2\rangle+\dots+a_n|v_n\rangle = 0 .
\end{equation}
Otherwise the set is \emph{linearly independent}: $\sum_ia_i|v_i\rangle=0$
implies $a_1=a_2=\dots=a_n=0$.
\end{definition}
If the set is dependent and, say, $a_k\neq0$, we can solve
\eqref{AppA:eq:dep} for $|v_k\rangle$:
\begin{equation}\label{AppA:eq:superfluous}
  |v_k\rangle = -\sum_{j\neq k}\frac{a_j}{a_k}\,|v_j\rangle .
\end{equation}
So a set is linearly dependent if and only if at least one of its vectors
is a linear combination of the others, and therefore superfluous.

\begin{figure}[t]
\centering
\begin{tikzpicture}[x={(0.342cm,-0.397cm)}, y={(0.940cm,0.145cm)},
    z={(0cm,0.906cm)}, >=Stealth, scale=0.95]
  \fill[NavyBlue!10] (-0.75,-0.5,-0.25) -- (0.75,2.5,4.25) -- (2.75,2.5,2.25)
    -- (1.25,-0.5,-2.25) -- cycle;
  \draw[->,gray] (0,0,0) -- (3.0,0,0) node[anchor=north, font=\scriptsize]{$x_1$};
  \draw[->,gray] (0,0,0) -- (0,3.4,0) node[anchor=west, font=\scriptsize]{$x_2$};
  \draw[->,gray] (0,0,0) -- (0,0,3.8) node[anchor=south, font=\scriptsize]{$x_3$};
  \draw[dashed,gray] (1,2,3) -- (2,2,2) -- (1,0,-1);
  \draw[->,thick,NavyBlue] (0,0,0) -- (1,2,3)
    node[anchor=south east, font=\small]{$|v_1\rangle$};
  \draw[->,thick,BrickRed] (0,0,0) -- (1,0,-1)
    node[anchor=north east, font=\small]{$|v_2\rangle$};
  \draw[->,thick] (0,0,0) -- (2,2,2)
    node[anchor=west, font=\small]{$|v_3\rangle$};
\end{tikzpicture}
\caption{The vectors of \cref{AppA:ex:dep}(i). They lie in the plane
(shaded) through the origin with normal $(1,-2,1)$, and $|v_3\rangle$ is the
diagonal of the parallelogram spanned by $|v_1\rangle$ and $|v_2\rangle$:
$|v_3\rangle=|v_1\rangle+|v_2\rangle$. Three vectors of $\R^3$ are linearly
independent if and only if they do not lie in a common plane through the
origin.}
\label{AppA:fig:dep}
\end{figure}
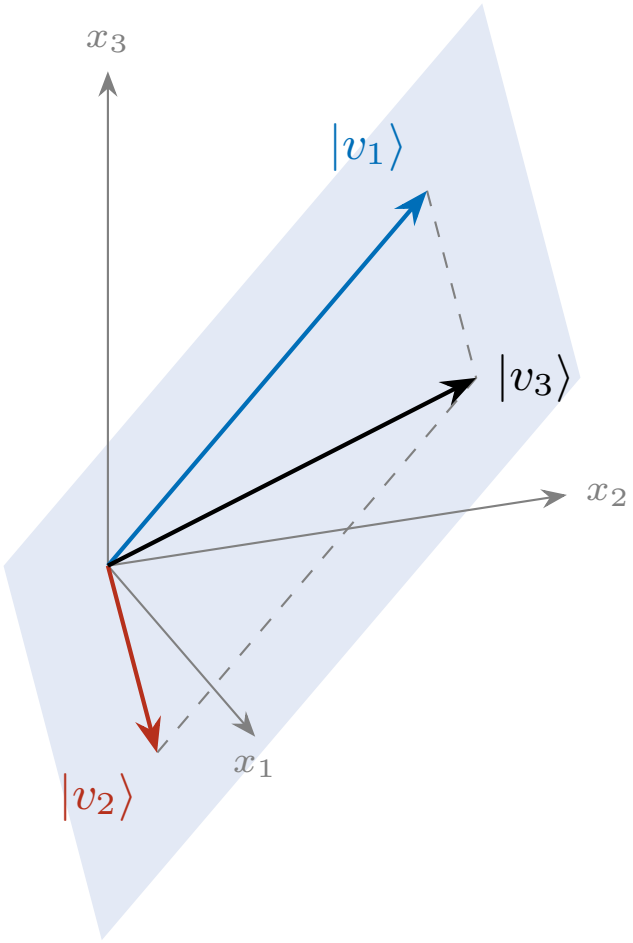

\begin{example}\label{AppA:ex:dep}
\begin{enumerate}[label=(\roman*)]
\item In $L=\R^3$ the set
\begin{equation*}
  |v_1\rangle=(1,2,3) , \qquad |v_2\rangle=(1,0,-1) , \qquad |v_3\rangle=(2,2,2)
\end{equation*}
is linearly dependent, because $|v_1\rangle+|v_2\rangle-|v_3\rangle=0$.
Geometrically, the three vectors lie in one plane (\cref{AppA:fig:dep}).
\item In $L=M_2(\R)$ the set
\begin{equation*}
  |v_1\rangle=\begin{bmatrix}0&1\\0&0\end{bmatrix} , \qquad
  |v_2\rangle=\begin{bmatrix}1&1\\0&1\end{bmatrix} , \qquad
  |v_3\rangle=\begin{bmatrix}-2&-1\\0&-2\end{bmatrix}
\end{equation*}
is linearly dependent, because
\begin{equation*}
  |v_1\rangle-2|v_2\rangle = \begin{bmatrix}0&1\\0&0\end{bmatrix}+
  \begin{bmatrix}-2&-2\\0&-2\end{bmatrix} = \begin{bmatrix}-2&-1\\0&-2\end{bmatrix}
  = |v_3\rangle ,
\end{equation*}
that is, $|v_1\rangle-2|v_2\rangle-|v_3\rangle=0$.
\origpage{1.9}
\item In the space $\R(0,\pi)$ of real functions on $0\leq x\leq\pi$ the set
\begin{equation*}
  |v_1\rangle=\sin^2x , \qquad |v_2\rangle=-\tfrac13\cos^2x , \qquad |v_3\rangle=1
\end{equation*}
is linearly dependent, because $|v_1\rangle-3|v_2\rangle=\sin^2x+\cos^2x=1=|v_3
\rangle$, that is, $|v_1\rangle-3|v_2\rangle-|v_3\rangle=0$. For functions, a linear
relation must hold for \emph{every} $x$ in the interval.
\end{enumerate}
\end{example}

\subsection{Dimension}
\begin{definition}[Dimension]\label{AppA:def:dim}
A linear space has \emph{dimension} $n$ if it can accommodate a maximum of
$n$ linearly independent vectors: there are $n$ linearly independent
vectors, but any $n+1$ vectors are linearly dependent. If there is no
such maximum, the space is \emph{infinite-dimensional}.
\end{definition}

\begin{example}[$\dim M_2(\R)=4$]\label{AppA:ex:dimM2}
Consider
\begin{equation*}
  |v_1\rangle=\begin{bmatrix}1&0\\0&0\end{bmatrix} , \quad
  |v_2\rangle=\begin{bmatrix}0&1\\0&0\end{bmatrix} , \quad
  |v_3\rangle=\begin{bmatrix}0&0\\1&0\end{bmatrix} , \quad
  |v_4\rangle=\begin{bmatrix}0&0\\0&1\end{bmatrix} .
\end{equation*}
They are linearly independent, since $\sum_ka_k|v_k\rangle=\left[\begin{smallmatrix}
a_1&a_2\\a_3&a_4\end{smallmatrix}\right]$ vanishes only if all $a_k=0$:
it is impossible to write one of them as $|v_k\rangle=\sum_{j\neq k}a_j|v_j\rangle$.
Therefore $\dim M_2(\R)\geq4$.

\origpage{1.10}
Can the dimension be bigger than 4? If so, we could add a fifth vector
$|v_5\rangle$ such that the five vectors are linearly independent.
But the most general $|v_5\rangle$ has the form
\begin{equation*}
  |v_5\rangle=\begin{bmatrix}\alpha&\beta\\\gamma&\delta\end{bmatrix} =
  \alpha|v_1\rangle+\beta|v_2\rangle+\gamma|v_3\rangle+\delta|v_4\rangle ,
\end{equation*}
that is, $\alpha|v_1\rangle+\beta|v_2\rangle+\gamma|v_3\rangle+\delta|v_4\rangle-|v_5
\rangle=0$ for all $\alpha,\beta,\gamma,\delta\in\R$: a nontrivial linear relation,
because the coefficient of $|v_5\rangle$ is $-1\neq0$. So the set cannot be
enlarged.
To conclude that \emph{any} five matrices $|w_1\rangle,\dots,|w_5\rangle$ are
linearly dependent, note that $\sum_{j=1}^5c_j|w_j\rangle=0$ is a homogeneous
system of four linear equations (one for each entry) for five unknowns
$c_j$, which always has a nonzero solution. Therefore $4\leq\dim M_2(\R)<5$,
and $\dim M_2(\R)=4$. The same counting gives $\dim\mathbb K^n=n$ and
$\dim M_{m,n}(\mathbb K)=mn$.
\end{example}

\begin{remark}
The dimension depends on the field. $\C^n$ has dimension $n$ as a complex
space, but dimension $2n$ as a real space, in which only real multiples are
allowed: then $|e_k\rangle$ and $i|e_k\rangle$ are linearly independent. For
instance, $\C$ itself is the one-dimensional complex space and the
two-dimensional real plane of complex numbers. The space $\R(a,b)$ is
infinite-dimensional: it contains the linearly independent functions $1,t,
t^2,\dots,t^n$ for every $n$ (\cref{AppA:ex:poly}).
\end{remark}

\subsection{Bases and components}
\origpage{1.11}
\begin{theorem}\label{AppA:thm:expansion}
In an $n$-dimensional space, any vector $|v\rangle$ can be written as a
linear combination of any $n$ linearly independent vectors $|e_1\rangle,\dots,
|e_n\rangle$:
\begin{equation}\label{AppA:eq:expansion}
  |v\rangle = \sum_{i=1}^nv_i|e_i\rangle .
\end{equation}
\end{theorem}
\begin{proof}
The $n+1$ vectors $|v\rangle,|e_1\rangle,\dots,|e_n\rangle$ are linearly dependent,
because the space is $n$-dimensional. So there are numbers $a_0,a_1,\dots,
a_n$, not all zero, such that $a_0|v\rangle+\sum_ia_i|e_i\rangle=0$. If $a_0$ were
zero, we would have $\sum_ia_i|e_i\rangle=0$ with some $a_i\neq0$, contradicting
the independence of the $|e_i\rangle$. Hence $a_0\neq0$ and $|v\rangle=\sum_iv_i|e_i
\rangle$ with $v_i=-a_i/a_0$.
\end{proof}

\begin{definition}[Basis]
A set of $n$ linearly independent vectors in an $n$-dimensional space is
called a \emph{basis}. The numbers $v_i$ in \eqref{AppA:eq:expansion} are the
\emph{components} of the vector $|v\rangle$ in that basis.
\end{definition}

\begin{proposition}\label{AppA:prop:unique}
The expansion \eqref{AppA:eq:expansion} is unique.
\end{proposition}
\begin{proof}
Suppose it is not: then there are components $v_i'$, not all equal to the
$v_i$, such that $|v\rangle=\sum_iv_i'|e_i\rangle$. Subtracting the two expansions
\origpage{1.12}
we get
\begin{equation*}
  0 = |v\rangle-|v\rangle = \sum_{i=1}^n(v_i-v_i')|e_i\rangle .
\end{equation*}
Since the $|e_i\rangle$ are linearly independent, $v_i-v_i'=0$, that is,
$v_i=v_i'$ for every $i$.
\end{proof}

\origpage{1.13}
From the axioms, if $|v\rangle=\sum_iv_i|e_i\rangle$ and $|w\rangle=\sum_iw_i|e_i\rangle$,
then
\begin{align}
  |v\rangle+|w\rangle &= (v_1|e_1\rangle+w_1|e_1\rangle)+\dots+(v_n|e_n\rangle+w_n|e_n\rangle)
  = \sum_{i=1}^n(v_i+w_i)|e_i\rangle , \label{AppA:eq:compsum}\\
  \lambda|v\rangle &= \lambda v_1|e_1\rangle+\dots+\lambda v_n|e_n\rangle =
  \sum_{i=1}^n(\lambda v_i)|e_i\rangle . \label{AppA:eq:compmult}
\end{align}
To add vectors we add their components, and to multiply a vector by a
number we multiply its components by that number.

\paragraph{Every space looks like $\mathbb{C}^n$.}
Given a basis in an $n$-dimensional complex space $L$, every vector $|v\rangle=
\sum_iv_i|e_i\rangle$ is in one-to-one correspondence with the $n$-tuple of
its components,
\begin{equation}\label{AppA:eq:iso}
  |v\rangle\in L \quad\longleftrightarrow\quad (v_1,v_2,\dots,v_n)\in\C^n ,
\end{equation}
and by \eqref{AppA:eq:compsum}--\eqref{AppA:eq:compmult} the correspondence
respects sums and multiples: $L$ and $\C^n$ are \emph{isomorphic}. In $\C^n$
itself,
\begin{equation*}
  (v_1,v_2,\dots,v_n) = v_1(1,0,\dots,0)+v_2(0,1,\dots,0)+\dots+v_n(0,0,\dots,1) ,
\end{equation*}
so that
\begin{equation}\label{AppA:eq:standard}
  |e_1\rangle=(1,0,\dots,0) , \quad |e_2\rangle=(0,1,\dots,0) , \quad\dots,\quad
  |e_n\rangle=(0,0,\dots,1)
\end{equation}
is a basis of $\C^n$, called the \emph{standard basis}.
The components, however, depend on the basis. In $\R^2$ the vector
$(2,1)$ has components $(2,1)$ in the standard basis, and components
$(3/\sqrt2,1/\sqrt2)$ in the basis $|f_1\rangle=(1,1)/\sqrt2$, $|f_2\rangle=
(1,-1)/\sqrt2$, because $\frac{3}{\sqrt2}|f_1\rangle+\frac{1}{\sqrt2}|f_2\rangle=(2,1)$.
A vector is a geometric object; its components are the numbers that
describe it once a basis has been chosen.

\section{The scalar product}\label{AppA:sec:scalar}
\origpage{1.14}
Lengths and angles enter through the scalar (inner) product. In $\R^3$ we
know the \emph{dot product}
\begin{equation}\label{AppA:eq:dot}
  (\vec u,\vec v) = \vec u\cdot\vec v = |\vec u|\,|\vec v|\cos\theta ,
\end{equation}
where $\theta$ is the angle between the two vectors
(\cref{AppA:fig:ineq}a), or, in Cartesian coordinates,
\begin{equation}\label{AppA:eq:dotcart}
  \vec u\cdot\vec v = u_xv_x+u_yv_y+u_zv_z .
\end{equation}
It has the properties
\begin{align*}
  &\vec u\cdot\vec v = \vec v\cdot\vec u && \text{(symmetry)},\\
  &\vec u\cdot\vec u\geq0 , \quad \vec u\cdot\vec u=0 \iff \vec u=0
    && \text{(positive definiteness)},\\
  &\vec u\cdot(\alpha\vec v+\beta\vec w) = \alpha\,\vec u\cdot\vec v+\beta\,
    \vec u\cdot\vec w && \text{(linearity)}.
\end{align*}
The length of $\vec u$ is $|\vec u|=\sqrt{\vec u\cdot\vec u}$, and the angle
follows from $\cos\theta=\vec u\cdot\vec v/(|\vec u|\,|\vec v|)$. Let us generalize
this to complex spaces.

\begin{definition}[Unitary space]\label{AppA:def:unitary}
A complex linear space $L$ is called a \emph{unitary space} if to every
ordered pair of vectors $|u\rangle,|v\rangle$ there corresponds a complex number
$(|u\rangle,|v\rangle)$, the \emph{scalar product} of $|u\rangle$ and $|v\rangle$, such
that for all $|u\rangle,|v\rangle,|w\rangle\in L$ and $\alpha,\beta\in\C$:
\begin{subequations}\label{AppA:eq:sp}
\begin{align}
  &(|u\rangle,|v\rangle) = (|v\rangle,|u\rangle)^* , \label{AppA:eq:spa}\\
  &(|u\rangle,|v\rangle+|w\rangle) = (|u\rangle,|v\rangle)+(|u\rangle,|w\rangle) ,
    \label{AppA:eq:spb}\\
  &(|u\rangle,\alpha|v\rangle+\beta|w\rangle) = \alpha(|u\rangle,|v\rangle)+\beta(|u\rangle,
    |w\rangle) , \label{AppA:eq:spc}\\
  &(|u\rangle,|u\rangle)\geq0 , \quad\text{and}\quad (|u\rangle,|u\rangle)=0 \iff
    |u\rangle=0 . \label{AppA:eq:spd}
\end{align}
\end{subequations}
A real linear space with a real scalar product obeying the same rules
(where the complex conjugation does nothing) is called a \emph{Euclidean
space}.
\end{definition}
A unitary space is also called a complex inner-product space; the name
follows \citep{Shilov1977}. Rule \eqref{AppA:eq:spa} is \emph{Hermitian
symmetry}, rules \eqref{AppA:eq:spb}--\eqref{AppA:eq:spc} are \emph{linearity
in the second argument}, and \eqref{AppA:eq:spd} is \emph{positive
definiteness}. The scalar product is \emph{not} bilinear, as we see next.

\begin{remark}[Why the complex conjugate]
Without the conjugation, positivity would be impossible. If we used
$\sum_iu_iv_i$ on $\C^2$, the nonzero vector $(1,i)$ would have
\enquote{squared length} $1+i^2=0$, and $(i,0)$ would have $-1$. By
\eqref{AppA:eq:spa}, $(|u\rangle,|u\rangle)$ equals its own complex conjugate, so it
is real and can be required to be positive. Note also that physicists take
the scalar product linear in the second argument, as here; many
mathematics texts take it linear in the first.
\end{remark}

\origpage{1.15}
From \eqref{AppA:eq:spa} and \eqref{AppA:eq:spc} it follows that
\begin{equation}\label{AppA:eq:antilin}
\begin{split}
  (\alpha|v\rangle+\beta|w\rangle,|u\rangle) &= \bigl(|u\rangle,\alpha|v\rangle+\beta|w\rangle
  \bigr)^* = \alpha^*(|u\rangle,|v\rangle)^*+\beta^*(|u\rangle,|w\rangle)^* \\
  &= \alpha^*(|v\rangle,|u\rangle)+\beta^*(|w\rangle,|u\rangle) :
\end{split}
\end{equation}
the scalar product is \emph{antilinear} in the first argument. Numbers
come out of the first slot complex-conjugated.

\begin{definition}
Two vectors $|u\rangle$ and $|v\rangle$ are \emph{orthogonal} if $(|u\rangle,|v\rangle)=0$.
The number
\begin{equation}\label{AppA:eq:norm}
  \bigl\||u\rangle\bigr\| = \sqrt{(|u\rangle,|u\rangle)}
\end{equation}
is the \emph{norm} or length of $|u\rangle$; a vector of norm one is
\emph{normalized}. A basis of vectors of unit norm that are pairwise
orthogonal is called an \emph{orthonormal basis}:
\begin{equation}\label{AppA:eq:ON}
  (|e_i\rangle,|e_j\rangle)=\delta_{ij} .
\end{equation}
\end{definition}

Let $|u\rangle=\sum_iu_i|e_i\rangle$ and $|v\rangle=\sum_iv_i|e_i\rangle$, with $\{|e_i\rangle\}$
an orthonormal basis. Then, by \eqref{AppA:eq:spc} and \eqref{AppA:eq:antilin},
\begin{equation}\label{AppA:eq:spcomp}
  (|u\rangle,|v\rangle) = \Bigl(\sum_{i=1}^nu_i|e_i\rangle,\sum_{j=1}^nv_j|e_j\rangle\Bigr)
  = \sum_{i,j=1}^nu_i^*v_j(|e_i\rangle,|e_j\rangle) = \sum_{i=1}^nu_i^*v_i .
\end{equation}
In particular, the components are the projections $v_i=(|e_i\rangle,|v\rangle)$, and
$\||v\rangle\|^2=\sum_i|v_i|^2$ (Pythagoras' theorem). In a basis that is not
orthonormal, instead, $(|u\rangle,|v\rangle)=\sum_{ij}u_i^*g_{ij}v_j$ with the
\emph{Gram matrix} $g_{ij}=(|e_i\rangle,|e_j\rangle)$; orthonormal bases are the
ones in which $g_{ij}=\delta_{ij}$, and they make all formulas simple.

\subsection{Orthonormal bases always exist}\label{AppA:sec:GS}
Mutually orthogonal nonzero vectors are linearly independent: if $\sum_i
a_i|e_i\rangle=0$, the scalar product with $|e_k\rangle$ gives $a_k(|e_k\rangle,|e_k\rangle)
=0$, so $a_k=0$. Conversely, from any basis $|g_1\rangle,\dots,|g_n\rangle$ we can
build an orthonormal one by the \emph{Gram--Schmidt procedure}:
\begin{equation}\label{AppA:eq:GS}
  |e_1\rangle = \frac{|g_1\rangle}{\||g_1\rangle\|} , \qquad
  |w_k\rangle = |g_k\rangle-\sum_{j=1}^{k-1}|e_j\rangle\,(|e_j\rangle,|g_k\rangle) , \qquad
  |e_k\rangle = \frac{|w_k\rangle}{\||w_k\rangle\|} ,
\end{equation}
for $k=2,\dots,n$. From $|g_k\rangle$ we subtract its components along the
directions already constructed, and normalize what is left. Indeed, for
$i<k$, $(|e_i\rangle,|w_k\rangle)=(|e_i\rangle,|g_k\rangle)-\sum_j\delta_{ij}(|e_j\rangle,|g_k\rangle)
=0$, and $|w_k\rangle\neq0$ because $|g_k\rangle$ is not a combination of
$|g_1\rangle,\dots,|g_{k-1}\rangle$. Hence every finite-dimensional unitary space has
an orthonormal basis.

\begin{histnote}
The procedure bears the names of J.~P.~Gram and E.~Schmidt; Schmidt used it
in 1907 to orthonormalize sets of functions in his work on integral
equations \citep{Schmidt1907}. The idea is older and can be found in
Laplace. \Cref{AppA:ex:GS} applies it to the functions $1,t,t^2$ and finds
the Legendre polynomials.
\end{histnote}

\section{Bras, kets and adjoints}\label{AppA:sec:bras}
\origpage{1.16}
\paragraph{Columns and rows.}
A better notation comes from the matrices. In $M_{n,1}(\C)$, the space of
\enquote{column} matrices, and in $M_{1,n}(\C)$, the space of \enquote{row}
matrices, we write
\begin{equation}\label{AppA:eq:colrow}
  |v\rangle = \begin{bmatrix}v_1\\v_2\\\vdots\\v_n\end{bmatrix}\in M_{n,1}(\C) ,
  \qquad
  \begin{bmatrix}u_1&u_2&\cdots&u_n\end{bmatrix}\in M_{1,n}(\C) .
\end{equation}
The standard \emph{matrix product} of $A=[a_{ij}]\in M_{m,n}(\C)$ and $B=[b_{ij}]
\in M_{n,p}(\C)$ is the matrix $C=A\cdot B=[c_{ij}]\in M_{m,p}(\C)$ with
\begin{equation}\label{AppA:eq:matprod}
  c_{ij} = \sum_{k=1}^na_{ik}b_{kj} , \qquad i=1,\dots,m , \quad j=1,\dots,p .
\end{equation}
Since $M_{1,n}\times M_{n,1}=M_{1,1}=\C$, a row times a column is a number.
If the row contains the complex conjugates of the components of $|u\rangle$,
\begin{equation}\label{AppA:eq:rowcol}
  \begin{bmatrix}u_1^*&u_2^*&\cdots&u_n^*\end{bmatrix}
  \begin{bmatrix}v_1\\v_2\\\vdots\\v_n\end{bmatrix}
  = u_1^*v_1+u_2^*v_2+\dots+u_n^*v_n = \sum_{i=1}^nu_i^*v_i = (|u\rangle,|v\rangle) ,
\end{equation}
the product is the scalar product \eqref{AppA:eq:spcomp}. The row of conjugated
components (the notes write it $|u^*\rangle$) is the transpose and complex
conjugate of the column $|u\rangle$. This suggests treating it as an object in
its own right.

\origpage{1.17}
\paragraph{Bras.}
Given a vector $|u\rangle\in L$, the quantity $(|u\rangle,\,\cdot\,)$ is a
\emph{linear} map from $L$ to $\C$: it acts on another vector $|v\rangle$ and
gives the complex number
\begin{equation}\label{AppA:eq:functional}
  (|u\rangle,\,\cdot\,)\,|v\rangle = (|u\rangle,|v\rangle) = \sum_{i=1}^nu_i^*v_i\in\C ,
\end{equation}
and it is linear by \eqref{AppA:eq:spc}. A linear map from $L$ to the numbers
is called a \emph{linear functional}. The functional $(|u\rangle,\,\cdot\,)$ is
denoted
\begin{equation}\label{AppA:eq:bra}
  \langle u| \doteq (|u\rangle,\,\cdot\,)
\end{equation}
and is called a \emph{bra}. Putting a bra and a ket together we get a
\enquote{bra(c)ket}, the number
\begin{equation}\label{AppA:eq:braket}
  \langle u|v\rangle \equiv (|u\rangle,\,\cdot\,)\,|v\rangle = (|u\rangle,|v\rangle) .
\end{equation}
From the properties of the scalar product,
\begin{equation}\label{AppA:eq:conj}
  \langle u|v\rangle = (|u\rangle,|v\rangle) = (|v\rangle,|u\rangle)^* = \langle v|u\rangle^* ,
\end{equation}
and, \origpage{1.18} by \eqref{AppA:eq:spc}, every bra is linear:
\begin{equation}\label{AppA:eq:bralin}
  \langle u|\bigl(\alpha|v\rangle+\beta|w\rangle\bigr) = \alpha\langle u|v\rangle+\beta\langle u|w
  \rangle .
\end{equation}

\paragraph{The dual space.}
Linear functionals can be added and multiplied by numbers, $(f+g)(|v\rangle)
=f(|v\rangle)+g(|v\rangle)$ and $(\lambda f)(|v\rangle)=\lambda f(|v\rangle)$, so they
form a linear space: the \emph{dual space} $L^\dagger$ of $L$ (in mathematics
it is usually written $L^*$). The bras belong to it. The \emph{dual
correspondence} $|u\rangle\mapsto\langle u|$ between kets and bras respects sums,
because $(|u\rangle+|v\rangle,|w\rangle)=\langle u|w\rangle+\langle v|w\rangle$, that is,
\begin{equation}\label{AppA:eq:DCsum}
  \bigl(|u\rangle+|v\rangle,\,\cdot\,\bigr) = \langle u|+\langle v| ,
\end{equation}
but it conjugates numbers, because $(\lambda|u\rangle,|v\rangle)=\lambda^*(|u\rangle,|v\rangle)=
\lambda^*\langle u|v\rangle$ by \eqref{AppA:eq:antilin}, that is,
\begin{equation}\label{AppA:eq:DCmult}
  \bigl(\lambda|u\rangle,\,\cdot\,\bigr) = \lambda^*\langle u| .
\end{equation}
A map $f$ with $f(\alpha x+\beta y)=\alpha^*f(x)+\beta^*f(y)$ is called
\emph{antilinear}. So each bra is a linear functional, and the
correspondence $|u\rangle\mapsto\langle u|$ is antilinear.

Are there linear functionals that are not bras? In finite dimension, no.
\begin{proposition}[Riesz representation]\label{AppA:prop:riesz}
Let $L$ be an $n$-dimensional unitary space with orthonormal basis
$\{|e_i\rangle\}$. Every linear functional $f$ on $L$ is a bra, $f=\langle u_f|$,
with the unique vector
\begin{equation}\label{AppA:eq:riesz}
  |u_f\rangle = \sum_{i=1}^nf\bigl(|e_i\rangle\bigr)^*\,|e_i\rangle .
\end{equation}
\end{proposition}
\begin{proof}
For $|v\rangle=\sum_iv_i|e_i\rangle$, linearity gives $f(|v\rangle)=\sum_iv_i\,f(|e_i
\rangle)=\langle u_f|v\rangle$ by \eqref{AppA:eq:spcomp}. If two vectors $|u\rangle$, $|u'\rangle$
give the same functional, then $\langle u-u'|v\rangle=0$ for every $|v\rangle$; choosing
$|v\rangle=|u\rangle-|u'\rangle$ gives $\||u\rangle-|u'\rangle\|=0$, so $|u\rangle=|u'\rangle$.
\end{proof}
Thus, in finite dimension, the dual space $L^\dagger$ is the set of all bras
$\langle u|=(|u\rangle,\,\cdot\,)$. In infinite dimension the same holds for the
\emph{continuous} linear functionals of a Hilbert space (Riesz's theorem
\citep{RieszNagy1990}); see \cref{AppA:sec:infinite}.

\paragraph{Dual basis.}
Given an orthonormal basis $\{|e_i\rangle\}$ of $L$, the bras $\langle e_i|\in
L^\dagger$ satisfy
\begin{equation}\label{AppA:eq:dualbasis}
  (|e_i\rangle,|e_j\rangle) = \langle e_i|e_j\rangle = \delta_{ij} ,
\end{equation}
and form the \emph{dual basis} of $L^\dagger$. By \eqref{AppA:eq:DCsum} and
\eqref{AppA:eq:DCmult},
\begin{equation}\label{AppA:eq:braexp}
  |u\rangle = \sum_{i=1}^nu_i|e_i\rangle \quad\Longrightarrow\quad
  \langle u| = \sum_{i=1}^nu_i^*\langle e_i| .
\end{equation}
In components: kets are columns, and bras are rows of complex-conjugated
components.

\subsection{Examples of scalar products}\label{AppA:sec:spexamples}
\origpage{1.19}
\begin{enumerate}[label=(\roman*), wide, labelindent=0pt]
\item In $\C^n$, with $|u\rangle=\sum_iu_i|e_i\rangle$ and $|v\rangle=\sum_iv_i|e_i\rangle$,
  \begin{equation}\label{AppA:eq:spCn}
    \langle u|v\rangle = \sum_{i=1}^nu_i^*v_i .
  \end{equation}
\item In $M_2(\C)$, every matrix is a combination of four basis matrices,
  \begin{equation*}
    A=\begin{bmatrix}a_{11}&a_{12}\\a_{21}&a_{22}\end{bmatrix}
    = a_{11}\begin{bmatrix}1&0\\0&0\end{bmatrix}
    +a_{12}\begin{bmatrix}0&1\\0&0\end{bmatrix}
    +a_{21}\begin{bmatrix}0&0\\1&0\end{bmatrix}
    +a_{22}\begin{bmatrix}0&0\\0&1\end{bmatrix} ,
  \end{equation*}
  so that $M_2(\C)$ is isomorphic to $\C^4$. Try
  \begin{equation}\label{AppA:eq:HS}
    \langle A|B\rangle = \operatorname{Tr}\bigl[A^\dagger B\bigr] ,
  \end{equation}
  where $A^\dagger=(A^*)^T$ is the adjoint matrix defined in \eqref{AppA:eq:Adag}
  below. Explicitly,
  \begin{align*}
    \langle A|B\rangle &= \operatorname{Tr}\left\{\begin{bmatrix}a_{11}^*&a_{21}^*\\
      a_{12}^*&a_{22}^*\end{bmatrix}\begin{bmatrix}b_{11}&b_{12}\\b_{21}&b_{22}
      \end{bmatrix}\right\}\\
    &= \operatorname{Tr}\begin{bmatrix}a_{11}^*b_{11}+a_{21}^*b_{21} &
      a_{11}^*b_{12}+a_{21}^*b_{22}\\ a_{12}^*b_{11}+a_{22}^*b_{21} &
      a_{12}^*b_{12}+a_{22}^*b_{22}\end{bmatrix}\\
    &= a_{11}^*b_{11}+a_{12}^*b_{12}+a_{21}^*b_{21}+a_{22}^*b_{22}
     = \sum_{i,j=1}^2a_{ij}^*b_{ij} .
  \end{align*}
  This is the scalar product \eqref{AppA:eq:spCn} of $\C^4$, applied to the
  four entries; it is called the Hilbert--Schmidt (or Frobenius) scalar
  product. \Cref{AppA:ex:HS} verifies that it satisfies
  \eqref{AppA:eq:spa}--\eqref{AppA:eq:spd}.
\item For functions on $[a,b]$,
  \begin{equation}\label{AppA:eq:spfun}
    \langle f|g\rangle = \int_a^bf^*(x)\,g(x)\,\dd x .
  \end{equation}
  For real functions the complex conjugation does nothing; it is needed for
  complex functions such as wave functions.
  On the whole space $\R(a,b)$ of \cref{AppA:ex:functions}, however,
  \eqref{AppA:eq:spfun} is not a scalar product: the integral need not exist,
  and positivity \eqref{AppA:eq:spd} fails, since a function that vanishes
  everywhere except at one point is not the zero vector but has $\langle f|f
  \rangle=0$. The formula defines a scalar product on the continuous
  functions on $[a,b]$. Quantum mechanics uses the space $L^2(a,b)$ of
  square-integrable functions, in which two functions that differ only on a
  set of measure zero are regarded as the same vector
  (\cref{AppA:sec:infinite}).
\end{enumerate}

\subsection{The adjoint operation}\label{AppA:sec:adjoint}
\origpage{1.20}
We have defined the bra $\langle u|$ in dual correspondence (DC) to the ket
$|u\rangle$ as $\langle u|=(|u\rangle,\,\cdot\,)$, because $\langle u|v\rangle\equiv(|u\rangle,|v
\rangle)$. We also write
\begin{equation}\label{AppA:eq:ketdag}
  \langle u| = \bigl(|u\rangle\bigr)^\dagger ,
\end{equation}
and call $\langle u|$ the \emph{adjoint} of $|u\rangle$. What is the DC of $\alpha|u
\rangle$? By definition of the scalar product, $(\alpha|u\rangle,|v\rangle)=\alpha^*(|u
\rangle,|v\rangle)$, hence
\begin{equation}\label{AppA:eq:alphadag}
  \bigl(\alpha|u\rangle\bigr)^\dagger = \bigl(\alpha|u\rangle,\,\cdot\,\bigr) =
  \alpha^*\langle u| .
\end{equation}

Next, consider a vector $|u\rangle=(u_1,\dots,u_n)$ of $\C^n$ and a matrix $A=
[a_{ij}]\in M_n(\C)$. The vector $|v\rangle$ given by ordinary matrix
multiplication,
\begin{equation}\label{AppA:eq:Au}
  |v\rangle = A|u\rangle = \Bigl(\sum_{i=1}^na_{1i}u_i,\sum_{i=1}^na_{2i}u_i,\dots,
  \sum_{i=1}^na_{ni}u_i\Bigr) , \qquad v_k = \sum_{i=1}^na_{ki}u_i ,
\end{equation}
has, as usual, the DC $\langle v|=(|v\rangle,\,\cdot\,)$. What is it in terms of
$\langle u|$ and $A$? For an arbitrary $|w\rangle$,
\origpage{1.21}
\begin{align}
  \langle v|w\rangle &= \sum_{i=1}^nv_i^*w_i = \sum_{i=1}^n\Bigl(\sum_{j=1}^na_{ij}
  u_j\Bigr)^*w_i = \sum_{i,j=1}^nu_j^*\,a_{ij}^*\,w_i \notag\\
  &= \sum_{j=1}^nu_j^*\Bigl(\sum_{i=1}^na^\dagger_{ji}w_i\Bigr)
  = \langle u|\bigl(A^\dagger|w\rangle\bigr) , \label{AppA:eq:vw}
\end{align}
where we have introduced the \emph{adjoint matrix}
\begin{equation}\label{AppA:eq:Adag}
  A^\dagger = [a^\dagger_{ij}] \equiv [a_{ji}^*] = (A^*)^T ,
\end{equation}
the transpose of the complex conjugate (or Hermitian conjugate) of $A$: the
bracket in \eqref{AppA:eq:vw} is the $j$-th component of $A^\dagger|w\rangle$. Since
\eqref{AppA:eq:vw} holds for every $|w\rangle$,
\begin{equation}\label{AppA:eq:Audag}
  \bigl(A|u\rangle\bigr)^\dagger = \langle u|A^\dagger .
\end{equation}
For example,
\begin{equation}\label{AppA:eq:Adag2}
  A=\begin{bmatrix}a&b\\c&d\end{bmatrix} , \qquad
  A^\dagger=(A^*)^T=\begin{bmatrix}a^*&c^*\\b^*&d^*\end{bmatrix} .
\end{equation}
Clearly $A=A^\dagger$ if $a,d\in\R$ and $c^*=b$. In this case the matrix is
called \emph{Hermitian}.
As a rule of thumb, the adjoint of an expression is obtained by reversing
the order of all factors, turning kets into bras (and vice versa),
numbers into their complex conjugates, and matrices into their adjoints.

\section{The Schwarz and triangle inequalities}\label{AppA:sec:ineq}
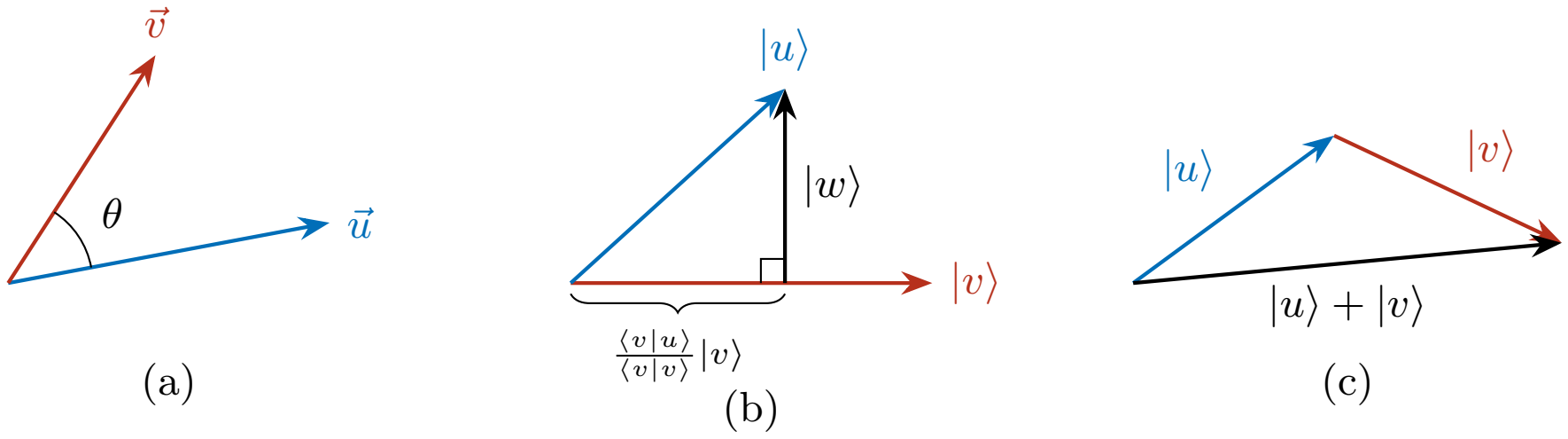
\begin{figure}[t]
\centering
\begin{tikzpicture}[>=Stealth, font=\small]
  \begin{scope}
    \draw[->,thick,NavyBlue] (0,0) -- (2.4,0.45) node[anchor=west]{$\vec u$};
    \draw[->,thick,BrickRed] (0,0) -- (1.1,1.7) node[anchor=south]{$\vec v$};
    \draw (0.62,0.116) arc[start angle=10.6, end angle=57.1, radius=0.63];
    \node at (0.78,0.52) {$\theta$};
    \node at (1.2,-0.75) {(a)};
  \end{scope}
  \begin{scope}[xshift=4.2cm]
    \draw[->,thick,BrickRed] (0,0) -- (2.7,0) node[anchor=west]{$|v\rangle$};
    \draw[->,thick,NavyBlue] (0,0) -- (1.6,1.45) node[anchor=south]{$|u\rangle$};
    \draw[->,thick] (1.6,0) -- (1.6,1.45) node[midway,anchor=west]{$|w\rangle$};
    \draw (1.6,0.18) -- (1.42,0.18) -- (1.42,0);
    \draw[decorate,decoration={brace,mirror,amplitude=4pt}] (0,-0.08) --
      (1.6,-0.08) node[midway,below=4pt,font=\scriptsize]
      {$\frac{\langle v|u\rangle}{\langle v|v\rangle}|v\rangle$};
    \node at (1.35,-0.95) {(b)};
  \end{scope}
  \begin{scope}[xshift=8.4cm]
    \draw[->,thick,NavyBlue] (0,0) -- (1.5,1.1) node[midway,anchor=south east]{$|u\rangle$};
    \draw[->,thick,BrickRed] (1.5,1.1) -- (3.2,0.3)
      node[midway,anchor=south west]{$|v\rangle$};
    \draw[->,thick] (0,0) -- (3.2,0.3)
      node[midway,anchor=north,yshift=-1pt]{$|u\rangle+|v\rangle$};
    \node at (1.6,-0.75) {(c)};
  \end{scope}
\end{tikzpicture}
\caption{(a)~The dot product $\vec u\cdot\vec v=|\vec u|\,|\vec v|\cos\theta$.
(b)~The construction used in the proof of the Schwarz inequality: $|w\rangle$
is the part of $|u\rangle$ orthogonal to $|v\rangle$, and the Schwarz inequality
states that the projection of $|u\rangle$ on $|v\rangle$ is not longer than $|u
\rangle$ itself. (c)~The triangle inequality: one side of a triangle is not
longer than the sum of the other two.}
\label{AppA:fig:ineq}
\end{figure}

\origpage{1.22}
\begin{theorem}[Schwarz inequality]\label{AppA:thm:schwarz}
For any two vectors of a unitary space,
\begin{equation}\label{AppA:eq:schwarz}
  |\langle u|v\rangle| \leq \bigl\||u\rangle\bigr\|\,\bigl\||v\rangle\bigr\| ,
\end{equation}
with equality if and only if $|u\rangle$ and $|v\rangle$ are linearly dependent.
\end{theorem}
\begin{proof}
If $|v\rangle=0$ both sides vanish. Otherwise let
\begin{equation}\label{AppA:eq:wschwarz}
  |w\rangle = |u\rangle-\frac{\langle v|u\rangle}{\langle v|v\rangle}\,|v\rangle .
\end{equation}
Since $\langle v|w\rangle=\langle v|u\rangle-\langle v|u\rangle=0$, the vector $|w\rangle$ is the
part of $|u\rangle$ orthogonal to $|v\rangle$, while $(\langle v|u\rangle/\langle v|v\rangle)
|v\rangle$ is the projection of $|u\rangle$ on the direction of $|v\rangle$
(\cref{AppA:fig:ineq}b). By \eqref{AppA:eq:spd}, $\langle w|w\rangle\geq0$. With $\langle
w|=\langle u|-(\langle v|u\rangle^*/\langle v|v\rangle)\langle v|$ and $\langle v|u\rangle^*=\langle u|v
\rangle$,
\begin{align}
  \langle w|w\rangle &= \Bigl(\langle u|-\frac{\langle u|v\rangle}{\langle v|v\rangle}\langle v|\Bigr)
  \Bigl(|u\rangle-\frac{\langle v|u\rangle}{\langle v|v\rangle}|v\rangle\Bigr) \notag\\
  &= \langle u|u\rangle-\frac{\langle u|v\rangle\langle v|u\rangle}{\langle v|v\rangle}-\frac{\langle u|
  v\rangle\langle v|u\rangle}{\langle v|v\rangle}+\frac{|\langle v|u\rangle|^2}{\langle v|v\rangle^2}\,
  \langle v|v\rangle \notag\\
  &= \langle u|u\rangle-2\,\frac{|\langle u|v\rangle|^2}{\langle v|v\rangle}+\frac{|\langle u|v
  \rangle|^2}{\langle v|v\rangle} = \langle u|u\rangle-\frac{|\langle u|v\rangle|^2}{\langle v|v\rangle}
  \geq0 . \label{AppA:eq:ww}
\end{align}
Multiplying by $\langle v|v\rangle>0$ gives $|\langle u|v\rangle|^2\leq\langle u|u\rangle\langle v|v
\rangle$, and taking the square root gives \eqref{AppA:eq:schwarz}. Equality holds
if and only if $\langle w|w\rangle=0$, that is, $|w\rangle=0$, that is, $|u\rangle$ is a
multiple of $|v\rangle$.
\end{proof}

\begin{remark}
In a Euclidean space the Schwarz inequality guarantees that
\begin{equation*}
  -1 \leq \frac{\langle u|v\rangle}{\||u\rangle\|\,\||v\rangle\|} \leq 1 ,
\end{equation*}
so the angle between two vectors can be defined as in \eqref{AppA:eq:dot},
even between two functions. In quantum mechanics,
for normalized states it gives $0\leq|\langle\varphi|\psi\rangle|^2\leq1$, as
required for the probability of finding the system in the state
$|\varphi\rangle$ when it is in the state $|\psi\rangle$; the value $1$ is reached
only if the two states differ by a phase factor.
\end{remark}

\begin{histnote}
The inequality for finite sums was given by Cauchy in 1821, the version
for integrals by Bunyakovsky in 1859, and it was found again by
H.~A.~Schwarz later in the century; hence the names Cauchy--Schwarz and
Cauchy--Bunyakovsky--Schwarz inequality.
\end{histnote}

\origpage{1.23}
\begin{theorem}[Triangle inequality]\label{AppA:thm:triangle}
For any two vectors of a unitary space,
\begin{equation}\label{AppA:eq:triangle}
  \bigl\||u\rangle+|v\rangle\bigr\| \leq \bigl\||u\rangle\bigr\|+\bigl\||v\rangle\bigr\| .
\end{equation}
\end{theorem}
\begin{proof}
We have
\begin{align*}
  \bigl\||u\rangle+|v\rangle\bigr\|^2 &= \bigl(\langle u|+\langle v|\bigr)\bigl(|u\rangle+|v
  \rangle\bigr) = \langle u|u\rangle+\langle u|v\rangle+\langle v|u\rangle+\langle v|v\rangle \\
  &= \langle u|u\rangle+\langle v|v\rangle+2\operatorname{Re}\langle u|v\rangle .
\end{align*}
For every $z\in\C$ we have $\operatorname{Re}z\leq|z|$. Hence, using the
Schwarz inequality in the second step,
\begin{align*}
  \bigl\||u\rangle+|v\rangle\bigr\|^2 &\leq \langle u|u\rangle+\langle v|v\rangle+2|\langle u|v
  \rangle| \leq \langle u|u\rangle+\langle v|v\rangle+2\sqrt{\langle u|u\rangle}\sqrt{\langle v|v
  \rangle}\\
  &= \Bigl(\sqrt{\langle u|u\rangle}+\sqrt{\langle v|v\rangle}\Bigr)^2 =
  \Bigl(\bigl\||u\rangle\bigr\|+\bigl\||v\rangle\bigr\|\Bigr)^2 .
\end{align*}
Both $\||u\rangle+|v\rangle\|$ and $\||u\rangle\|+\||v\rangle\|$ are nonnegative, so we may
take the square root.
\end{proof}
The norm thus has the three properties of a length: $\||u\rangle\|\geq0$ with
equality only for $|u\rangle=0$, $\|\lambda|u\rangle\|=|\lambda|\,\||u\rangle\|$, and the
triangle inequality. The number $\||u\rangle-|v\rangle\|$ is the \emph{distance}
between two vectors, which tells us when vectors are close to each other.
In infinite dimension this is what gives a meaning to the convergence of
infinite sums of vectors (\cref{AppA:sec:infinite}).

\section{Linear operators}\label{AppA:sec:operators}
\origpage{1.24}
\begin{definition}[Linear operator]
A \emph{linear operator} $\hat A$ on $L$ is a map that sends every vector $|u
\rangle\in L$ into a vector $\hat A|u\rangle\in L$ with the linearity properties
\begin{equation}\label{AppA:eq:linop}
  \text{(L1)}\quad \hat A\bigl(|u\rangle+|v\rangle\bigr)=\hat A|u\rangle+\hat A|v\rangle ,
  \qquad
  \text{(L2)}\quad \hat A\bigl(\lambda|u\rangle\bigr)=\lambda\hat A|u\rangle .
\end{equation}
The \enquote{hat} denotes an operator.
\end{definition}

\paragraph{To every operator is associated a matrix.}
Let $\{|e_i\rangle\}$ be an orthonormal basis, and let $|u\rangle=\sum_iu_i|e_i\rangle$ and
$|v\rangle=\hat A|u\rangle=\sum_iv_i|e_i\rangle$. By linearity,
\begin{equation*}
  \hat A|u\rangle=|v\rangle \iff \sum_{i=1}^nu_i\,\hat A|e_i\rangle=\sum_{i=1}^nv_i|e_i\rangle .
\end{equation*}
Taking the scalar product of both sides with $|e_k\rangle$ (\enquote{multiplying
from the left by $\langle e_k|$}),
\begin{equation*}
  \langle e_k|\hat A|u\rangle=\langle e_k|v\rangle \iff \sum_{i=1}^nu_i\,\underbrace{\langle e_k|
  \hat A|e_i\rangle}_{\equiv\,a_{ki}} = \sum_{i=1}^nv_i\underbrace{\langle e_k|e_i
  \rangle}_{\delta_{ki}} = v_k ,
\end{equation*}
where $\langle e_k|\hat A|e_i\rangle$ denotes the scalar product of $|e_k\rangle$ with
$\hat A|e_i\rangle$. So
\begin{equation}\label{AppA:eq:matrixop}
  v_k = \sum_{i=1}^na_{ki}u_i , \qquad a_{ki} = \langle e_k|\hat A|e_i\rangle :
\end{equation}
the action of $\hat A$ on $|u\rangle$ becomes the multiplication of the column of
components of $|u\rangle$ by the $n\times n$ matrix $[a_{ki}]$, the \emph{matrix
associated to the operator $\hat A$ in the basis $\{|e_i\rangle\}$}. We write
$\hat A\doteq[a_{ki}]$. Equivalently,
\begin{equation}\label{AppA:eq:columns}
  \hat A|e_i\rangle = \sum_{k=1}^na_{ki}|e_k\rangle :
\end{equation}
the $i$-th column of the matrix contains the components of $\hat A|e_i\rangle$.
This is the quickest way to write down the matrix of a given operator (see
the rotations of \cref{AppA:sec:rotations}). The matrix depends on the basis,
the operator does not. Orthonormality was used to extract $v_k$; in a basis
that is not orthonormal, \eqref{AppA:eq:columns} serves as the definition of
the matrix.

\subsection{Elementary properties}
\origpage{1.25}
\begin{itemize}
\item Two operators are \emph{equal}, $\hat A=\hat B$, if $\hat A|u\rangle=\hat B|u
  \rangle$ for every $|u\rangle\in L$.
\item The operator $\hat A$ is \emph{null} if $\hat A|u\rangle=0$ for every $|u\rangle
  \in L$.
\item The \emph{identity operator} $\Id$ leaves every vector
  unchanged: $\Id|v\rangle=|v\rangle$ for all $|v\rangle$ (and $\langle v|\Id=\langle v|$ for
  all $\langle v|$). Its matrix is $[\delta_{ki}]$ in every orthonormal basis.
\item Sums and multiples, $(\hat A+\hat B)|u\rangle=\hat A|u\rangle+\hat B|u\rangle$ and
  $(\lambda\hat A)|u\rangle=\lambda(\hat A|u\rangle)$, are again linear operators: the
  operators on an $n$-dimensional space form a linear space of dimension
  $n^2$, isomorphic to $M_n$.
\end{itemize}

\paragraph{Operators acting on bras.}
For a bra $\langle u|$ and an operator $\hat A$, the map $|v\rangle\mapsto\langle u|\bigl(
\hat A|v\rangle\bigr)$ is a linear functional, hence a bra, which we denote by $\langle u|
\hat A$:
\begin{equation}\label{AppA:eq:braop}
  \bigl(\langle u|\hat A\bigr)|v\rangle \equiv \langle u|\bigl(\hat A|v\rangle\bigr)
  \equiv \langle u|\hat A|v\rangle .
\end{equation}
An operator acting to the left on a bra gives a bra; in components, a row
times a matrix gives a row. The \enquote{sandwich} $\langle u|\hat A|v\rangle$ is
unambiguous: it does not matter whether $\hat A$ acts first on the ket or on
the bra. However, in general $\langle u|\hat A$ is \emph{not} the dual of $\hat A|u
\rangle$. We use the symbol $\hat A^\dagger$ for the operator that produces the
dual of $\hat A|u\rangle$:
\begin{equation}\label{AppA:eq:Adagdef}
  \text{if}\quad \langle u|=\bigl(|u\rangle,\,\cdot\,\bigr) , \quad\text{then}\quad
  \langle u|\hat A^\dagger = \bigl(\hat A|u\rangle,\,\cdot\,\bigr) ,
  \quad\text{that is,}\quad \bigl(\hat A|u\rangle\bigr)^\dagger = \langle u|\hat A^\dagger .
\end{equation}
The operator $\hat A^\dagger$ is the \emph{adjoint} of $\hat A$. Applying
\eqref{AppA:eq:Adagdef} to a vector $|v\rangle$ and using \eqref{AppA:eq:spa},
\begin{equation}\label{AppA:eq:Adagelem}
  \langle u|\hat A^\dagger|v\rangle = \bigl(\hat A|u\rangle,|v\rangle\bigr) =
  \langle v|\hat A|u\rangle^* \quad\text{for all }|u\rangle,|v\rangle .
\end{equation}

\origpage{1.26}
\paragraph{The matrix of $\hat A^\dagger$.}
By definition,
\begin{equation}\tag{A}\label{AppA:eq:dagA}
  \bigl(\hat A|e_i\rangle,|e_j\rangle\bigr) = \langle e_i|\hat A^\dagger|e_j\rangle \equiv
  a^\dagger_{ij} .
\end{equation}
But $\hat A|e_i\rangle=\sum_ka_{ki}|e_k\rangle$ by \eqref{AppA:eq:columns}, with $a_{ki}=
\langle e_k|\hat A|e_i\rangle$. Therefore, by \eqref{AppA:eq:antilin},
\begin{equation}\tag{B}\label{AppA:eq:dagB}
  \bigl(\hat A|e_i\rangle,|e_j\rangle\bigr) = \sum_{k=1}^na_{ki}^*\underbrace{(|e_k
  \rangle,|e_j\rangle)}_{\delta_{kj}} = a_{ji}^* .
\end{equation}
Equating \eqref{AppA:eq:dagA} and \eqref{AppA:eq:dagB},
\begin{equation}\label{AppA:eq:adjmatrix}
  a^\dagger_{ij} = a_{ji}^* :
\end{equation}
the matrix of $\hat A^\dagger$ is the adjoint \eqref{AppA:eq:Adag} of the matrix of
$\hat A$. An operator with $\hat A^\dagger=\hat A$ is called \emph{Hermitian} (or
self-adjoint); its matrix in an orthonormal basis is Hermitian. Observables
are represented by Hermitian operators.

\paragraph{Multiplication.}
The product of two operators is defined by $(\hat A\hat B)|u\rangle=\hat A\bigl(\hat
B|u\rangle\bigr)$: first $\hat B$ acts, then $\hat A$. Multiplication is
\emph{associative}, $(\hat A\hat B)\hat C=\hat A(\hat B\hat C)$, but in general
\emph{not commutative}, $\hat A\hat B\neq\hat B\hat A$. The difference is measured
by the \emph{commutator}
\begin{equation}\label{AppA:eq:comm}
  [\hat A,\hat B] = \hat A\hat B-\hat B\hat A .
\end{equation}
The matrix of $\hat A\hat B$ is the product of the matrices of $\hat A$ and $\hat
B$ (\cref{AppA:sec:projectors}). Note that, since
\begin{equation*}
  \hat B\hat A|u\rangle = \hat B\bigl(\hat A|u\rangle\bigr) \equiv \hat B|v\rangle ,
  \qquad |v\rangle=\hat A|u\rangle \;\Rightarrow\; \langle v|=\langle u|\hat A^\dagger ,
\end{equation*}
we have $(\hat B|v\rangle)^\dagger=\langle v|\hat B^\dagger=\langle u|\hat A^\dagger\hat
B^\dagger$, and therefore
\begin{equation}\label{AppA:eq:BAdag}
  \bigl(\hat B\hat A\bigr)^\dagger = \hat A^\dagger\hat B^\dagger :
\end{equation}
the adjoint of a product is the product of the adjoints in reverse order.

\paragraph{Unitary operators.}
An operator $\hat U$ with $\hat U^\dagger\hat U=\hat U\hat U^\dagger=\Id$ is called
\emph{unitary}. It preserves scalar products: if $|u'\rangle=\hat U|u\rangle$ and
$|v'\rangle=\hat U|v\rangle$, then $\langle u'|v'\rangle=\langle u|\hat U^\dagger\hat U|v\rangle=
\langle u|v\rangle$. Unitary operators map orthonormal bases into orthonormal
bases; in a real space they are the orthogonal transformations, such as the
rotations of \cref{AppA:sec:rotations}.

\subsection{Two commutator identities}
\origpage{1.29}
For any three operators,
\begin{align}
  [\hat A,\hat B\hat C] &= \hat B[\hat A,\hat C]+[\hat A,\hat B]\hat C ,
  \label{AppA:eq:commBC}\\
  [\hat A\hat B,\hat C] &= \hat A[\hat B,\hat C]+[\hat A,\hat C]\hat B .
  \label{AppA:eq:commAB}
\end{align}
To check the first, expand the right-hand side:
\begin{equation*}
  \hat B(\hat A\hat C-\hat C\hat A)+(\hat A\hat B-\hat B\hat A)\hat C =
  \hat B\hat A\hat C-\hat B\hat C\hat A+\hat A\hat B\hat C-\hat B\hat A\hat C =
  \hat A\hat B\hat C-\hat B\hat C\hat A ,
\end{equation*}
which is $[\hat A,\hat B\hat C]$. The second is checked in the same way
(\cref{AppA:ex:comm}).
The identities state that taking the commutator with a fixed operator
obeys the product rule of differentiation, the operator that is not
differentiated staying in its place. They are used throughout the lectures,
for instance to compute $[\ah,(\ad)^n]$.

\section{Rotations: operators that do not commute}\label{AppA:sec:rotations}
\origpage{1.27}
In $\R^3$ let $|1\rangle\equiv\hat{\bm e}_1$, $|2\rangle\equiv\hat{\bm e}_2$, $|3\rangle\equiv
\hat{\bm e}_3$ be the orthonormal Cartesian basis, oriented so that
\begin{equation}\label{AppA:eq:cross}
  |1\rangle\times|2\rangle=|3\rangle , \qquad |2\rangle\times|3\rangle=|1\rangle , \qquad
  |3\rangle\times|1\rangle=|2\rangle .
\end{equation}
A rotation is a linear operator: it maps the parallelogram spanned by two
vectors into the parallelogram spanned by the rotated vectors. Let $\hat
R_1(\pi/2)$ be the rotation by $+90^\circ$ about $|1\rangle$, counterclockwise
when seen from the tip of $|1\rangle$ (\cref{AppA:fig:rot}a):
\begin{equation}\label{AppA:eq:R1action}
  \hat R_1(\pi/2)|1\rangle=|1\rangle , \qquad \hat R_1(\pi/2)|2\rangle=|3\rangle , \qquad
  \hat R_1(\pi/2)|3\rangle=-|2\rangle .
\end{equation}
Its matrix has the elements $\langle i|\hat R_1|j\rangle$, and by
\eqref{AppA:eq:columns} its columns are the images of the basis vectors:
\begin{equation}\label{AppA:eq:R1}
  \hat R_1(\pi/2) \doteq
  \begin{bmatrix}\langle1|\hat R_1|1\rangle&\langle1|\hat R_1|2\rangle&\langle1|\hat R_1|3\rangle\\
  \langle2|\hat R_1|1\rangle&\langle2|\hat R_1|2\rangle&\langle2|\hat R_1|3\rangle\\
  \langle3|\hat R_1|1\rangle&\langle3|\hat R_1|2\rangle&\langle3|\hat R_1|3\rangle\end{bmatrix}
  = \begin{bmatrix}1&0&0\\0&0&-1\\0&1&0\end{bmatrix} .
\end{equation}
\origpage{1.28}
In the same way, the rotation by $+90^\circ$ about $|2\rangle$ acts as $\hat
R_2(\pi/2)|1\rangle=-|3\rangle$, $\hat R_2(\pi/2)|2\rangle=|2\rangle$, $\hat R_2(\pi/2)|3\rangle=
|1\rangle$, so that
\begin{equation}\label{AppA:eq:R2}
  \hat R_2(\pi/2) \doteq \begin{bmatrix}0&0&1\\0&1&0\\-1&0&0\end{bmatrix} .
\end{equation}
The two products are
\begin{align}
  \hat R_2\hat R_1 &\doteq \begin{bmatrix}0&0&1\\0&1&0\\-1&0&0\end{bmatrix}
  \begin{bmatrix}1&0&0\\0&0&-1\\0&1&0\end{bmatrix}
  = \begin{bmatrix}0&1&0\\0&0&-1\\-1&0&0\end{bmatrix} , \label{AppA:eq:R2R1}\\
  \hat R_1\hat R_2 &\doteq \begin{bmatrix}1&0&0\\0&0&-1\\0&1&0\end{bmatrix}
  \begin{bmatrix}0&0&1\\0&1&0\\-1&0&0\end{bmatrix}
  = \begin{bmatrix}0&0&1\\1&0&0\\0&1&0\end{bmatrix} , \label{AppA:eq:R1R2}
\end{align}
and their commutator does not vanish:
\begin{equation}\label{AppA:eq:Rcomm}
  [\hat R_1,\hat R_2] = \hat R_1\hat R_2-\hat R_2\hat R_1 \doteq
  \begin{bmatrix}0&-1&1\\1&0&1\\1&1&0\end{bmatrix} .
\end{equation}
Rotations about different axes do not commute. Recall that $\hat R_1\hat R_2$
means \enquote{first $\hat R_2$, then $\hat R_1$}. By \eqref{AppA:eq:R1R2}, $\hat
R_1\hat R_2$ sends $|1\rangle\to|2\rangle\to|3\rangle\to|1\rangle$: it is the rotation by
$120^\circ$ about the axis $(|1\rangle+|2\rangle+|3\rangle)/\sqrt3$. Instead, $\hat R_2
\hat R_1$ is the rotation by $120^\circ$ about $(|1\rangle+|2\rangle-|3\rangle)/\sqrt3$
(\cref{AppA:ex:rot}). You can check this with a book: turn it by $90^\circ$
about two perpendicular axes, in the two possible orders. The commutator
\eqref{AppA:eq:Rcomm} is not itself a rotation (its determinant vanishes):
the operators of a linear space can be added, but sums and differences of
rotations are not rotations. The rotation matrices are real and satisfy
$R^TR=I$: they are orthogonal, that is, unitary, and they preserve lengths
and angles.

\subsection{Rotation about an arbitrary axis}
\begin{figure}[t]
\centering
\begin{tikzpicture}[x={(-0.407cm,-0.342cm)}, y={(0.914cm,-0.152cm)},
    z={(0cm,0.927cm)}, >=Stealth, font=\small]
  \begin{scope}
    \draw[->,thick] (0,0,0) -- (2.4,0,0) node[anchor=north east]{$|1\rangle$};
    \draw[->,thick] (0,0,0) -- (0,2.3,0) node[anchor=west]{$|2\rangle$};
    \draw[->,thick] (0,0,0) -- (0,0,2.3) node[anchor=south]{$|3\rangle$};
    \draw[->,BrickRed,thick,domain=12:78,samples=30] plot
      ({0},{1.55*cos(\x)},{1.55*sin(\x)});
    \node[BrickRed, anchor=south west] at (0,1.25,1.25) {$|2\rangle\to|3\rangle$};
    \draw[->,NavyBlue,domain=-70:230,samples=40] plot
      ({1.7},{0.28*cos(\x)},{0.28*sin(\x)});
    \node[NavyBlue, anchor=east] at (1.7,-0.35,0) {$\hat R_1(\pi/2)$};
    \node at (0,1.2,-1.6) {(a)};
  \end{scope}
  \begin{scope}[xshift=5.6cm]
    \pgfmathsetmacro{\th}{45}\pgfmathsetmacro{\ph}{110}
    \pgfmathsetmacro{\stc}{sin(\th)*cos(\ph)}
    \pgfmathsetmacro{\sts}{sin(\th)*sin(\ph)}
    \pgfmathsetmacro{\ct}{cos(\th)}
    \pgfmathsetmacro{\stt}{sin(\th)}
    \pgfmathsetmacro{\cp}{cos(\ph)}
    \pgfmathsetmacro{\sp}{sin(\ph)}
    \draw[->,thick] (0,0,0) -- (2.4,0,0) node[anchor=north east]{$|1\rangle$};
    \draw[->,thick] (0,0,0) -- (0,2.3,0) node[anchor=west]{$|2\rangle$};
    \draw[->,thick] (0,0,0) -- (0,0,2.3) node[anchor=south]{$|3\rangle$};
    \draw[dashed,gray] ({2.4*\stc},{2.4*\sts},{2.4*\ct}) --
      ({2.4*\stc},{2.4*\sts},0) -- (0,0,0);
    \draw[->,very thick,BrickRed] (0,0,0) -- ({2.4*\stc},{2.4*\sts},{2.4*\ct})
      node[anchor=south west]{$|f_3\rangle$};
    \draw[gray,domain=0:\th,samples=20] plot
      ({0.9*sin(\x)*\cp},{0.9*sin(\x)*\sp},{0.9*cos(\x)});
    \node at ({1.15*sin(\th/2)*\cp},{1.15*sin(\th/2)*\sp},{1.15*cos(\th/2)}) {$\theta$};
    \draw[gray,domain=0:\ph,samples=30] plot ({0.6*cos(\x)},{0.6*sin(\x)},{0});
    \node at ({0.95*cos(\ph/2)},{0.95*sin(\ph/2)},{0}) {$\phi$};
    \draw[->,NavyBlue,domain=-60:240,samples=40] plot
      ({1.8*\stc+0.3*(cos(\x)*\ct*\cp-sin(\x)*\sp)},
       {1.8*\sts+0.3*(cos(\x)*\ct*\sp+sin(\x)*\cp)},
       {1.8*\ct-0.3*cos(\x)*\stt});
    \node[NavyBlue, anchor=west] at ({1.8*\stc},{1.8*\sts+0.35},{1.8*\ct}) {$\alpha$};
    \node at (0,1.2,-1.6) {(b)};
  \end{scope}
\end{tikzpicture}
\caption{(a)~The rotation $\hat R_1(\pi/2)$ by $+90^\circ$ about $|1\rangle$ (right-hand
rule) takes $|2\rangle$ into $|3\rangle$. (b)~The axis $|f_3\rangle$ of the rotation
$\hat R_{f_3}(\alpha)$, with polar angle $\theta$ and azimuth $\phi$; the
positive sense of $\alpha$ follows the right-hand rule about $|f_3\rangle$.}
\label{AppA:fig:rot}
\end{figure}
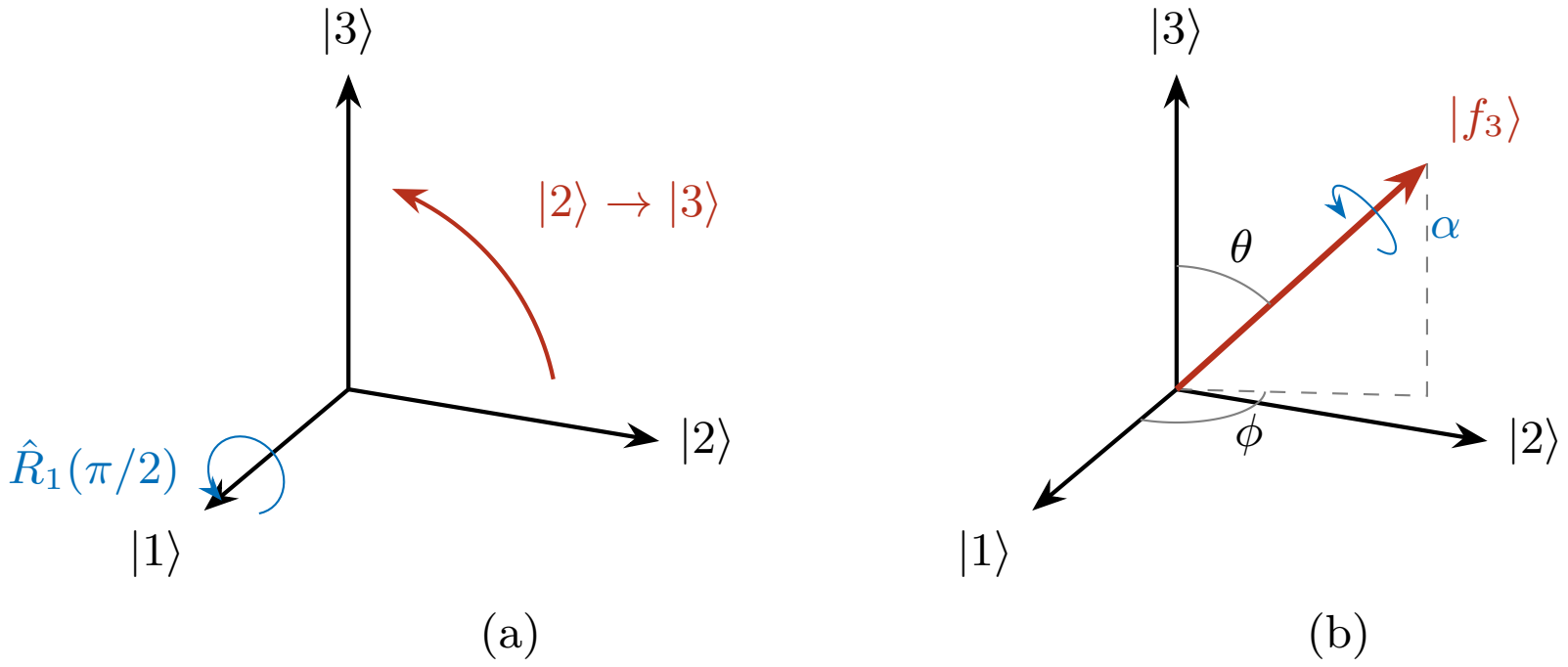

Let $\hat R_{f_3}(\alpha)$ be the rotation by the angle $\alpha$ about the unit
vector (\cref{AppA:fig:rot}b)
\begin{equation}\label{AppA:eq:f3}
  |f_3\rangle = \sin\theta\cos\phi\,|1\rangle+\sin\theta\sin\phi\,|2\rangle+\cos\theta\,
  |3\rangle ,
\end{equation}
with polar angle $\theta$ and azimuth $\phi$. Together with
\begin{equation}\label{AppA:eq:f12}
  \begin{split}
  |f_1\rangle &= \cos\theta\cos\phi\,|1\rangle+\cos\theta\sin\phi\,|2\rangle-\sin\theta\,
  |3\rangle , \\
  |f_2\rangle &= -\sin\phi\,|1\rangle+\cos\phi\,|2\rangle ,
  \end{split}
\end{equation}
it forms an orthonormal basis with the same orientation as $|1\rangle,|2\rangle,|3
\rangle$, that is, $|f_1\rangle\times|f_2\rangle=|f_3\rangle$ (these are the unit vectors
$\hat{\bm e}_\theta$, $\hat{\bm e}_\phi$, $\hat{\bm e}_r$ of spherical
coordinates). To find $\hat R_{f_3}(\alpha)|u\rangle$:
\begin{enumerate}[label=(\alph*)]
\item write $\hat R_{f_3}(\alpha)$ in the frame $|f_1\rangle,|f_2\rangle,|f_3\rangle$,
  where it is a rotation about the third axis, with matrix
  \begin{equation*}
    \begin{bmatrix}\cos\alpha&-\sin\alpha&0\\\sin\alpha&\cos\alpha&0\\0&0&1
    \end{bmatrix} ;
  \end{equation*}
\item express $|u\rangle$ in the same frame, with the components $\langle f_i|u
  \rangle$;
\item transform back to $|1\rangle,|2\rangle,|3\rangle$.
\end{enumerate}
Alternatively, use the \emph{Rodrigues rotation formula}
\citep{Rodrigues1840}
\begin{equation}\label{AppA:eq:rodrigues}
  \hat R_{f_3}(\alpha)|u\rangle = |u\rangle\cos\alpha+\bigl(|f_3\rangle\times|u\rangle\bigr)
  \sin\alpha+|f_3\rangle\langle f_3|u\rangle\,(1-\cos\alpha) .
\end{equation}
To derive it, split $|u\rangle$ into the part parallel to the axis, $|u_\parallel
\rangle=|f_3\rangle\langle f_3|u\rangle$, which the rotation does not change, and the
perpendicular part $|u_\perp\rangle=|u\rangle-|u_\parallel\rangle$, which turns in the
plane orthogonal to $|f_3\rangle$. In that plane, $|f_3\rangle\times|u\rangle=|f_3\rangle
\times|u_\perp\rangle$ is $|u_\perp\rangle$ turned by $+90^\circ$, with the same length.
Hence $\hat R_{f_3}(\alpha)|u_\perp\rangle=\cos\alpha\,|u_\perp\rangle+\sin\alpha\,|f_3
\rangle\times|u\rangle$, and adding $|u_\parallel\rangle$ gives \eqref{AppA:eq:rodrigues}.
We checked numerically that (a)--(c) and \eqref{AppA:eq:rodrigues} give the
same result.

\section{Projectors and the completeness relation}
\label{AppA:sec:projectors}
\origpage{1.29}
Let $\{|i\rangle\}$, $i=1,\dots,n$, be an orthonormal basis ($|i\rangle\equiv|e_i\rangle$).
Since the components of a generic vector $|v\rangle$ are $v_i=\langle i|v\rangle$,
\begin{equation}\label{AppA:eq:vexp}
  |v\rangle = \sum_{i=1}^n|i\rangle\langle i|v\rangle
  = |1\rangle\langle1|v\rangle+|2\rangle\langle2|v\rangle+\dots+|n\rangle\langle n|v\rangle .
\end{equation}
The quantity $|i\rangle\langle i|v\rangle$ is parallel to the vector $|i\rangle$, and can be
thought of as the action of the operator
\begin{equation}\label{AppA:eq:Pi}
  \hat P_i \equiv |i\rangle\langle i|
\end{equation}
upon the vector $|v\rangle$: $\hat P_i|v\rangle=|i\rangle\langle i|v\rangle$. A ket followed
by a bra is an operator: acting on a ket, it gives the ket times a number.
\origpage{1.30}
Since $\langle i|j\rangle=\delta_{ij}$,
\begin{equation}\label{AppA:eq:Pprop}
  \hat P_i^2 = |i\rangle\langle i|i\rangle\langle i| = \hat P_i , \qquad
  \hat P_i\hat P_j = \hat P_j\hat P_i = \delta_{ij}\hat P_i ,
\end{equation}
and, by the rule of thumb of \cref{AppA:sec:adjoint}, $\hat P_i^\dagger=\hat P_i$.
An operator with $\hat P^2=\hat P=\hat P^\dagger$ is called a \emph{projector}:
$\hat P_i$ projects every vector on the line spanned by $|i\rangle$, and projecting
twice is the same as projecting once.

What kind of product is $|i\rangle\langle i|$? In $\C^n$ it is called the
\emph{dyadic} (or outer) product. With $|i\rangle\in M_{n,1}(\C)$ and $\langle i|\in
M_{1,n}(\C)$, and $M_{n,1}\times M_{1,n}=M_{n,n}$,
\begin{equation}\label{AppA:eq:dyad}
  |i\rangle\langle i| = \begin{bmatrix}0\\\vdots\\1\\\vdots\\0\end{bmatrix}
  \begin{bmatrix}0&\cdots&1&\cdots&0\end{bmatrix}
  = \begin{bmatrix}0&&&&\\&\ddots&&&\\&&1&&\\&&&\ddots&\\&&&&0\end{bmatrix} ,
\end{equation}
where the $1$ sits in the $i$-th row of the column, in the $i$-th column of
the row, and at the position $(i,i)$ of the matrix.
More generally, $|u\rangle\langle v|$ is the matrix with elements $u_kv_l^*$. A row
times a column, $\langle u|v\rangle$, is a number; a column times a row, $|u\rangle\langle
v|$, is a matrix.

\paragraph{Completeness.}
Since \eqref{AppA:eq:vexp} can be written $|v\rangle=\bigl(\sum_i\hat P_i\bigr)|v
\rangle$ for every $|v\rangle$,
\begin{equation}\label{AppA:eq:closure}
  \sum_{i=1}^n|i\rangle\langle i| = \Id .
\end{equation}
This is the \emph{completeness} (or closure) relation of the basis. For bras
it works in the same way: $\langle u|i\rangle\langle i|=u_i^*\langle i|$, and $\langle u|=\sum_i
\langle u|i\rangle\langle i|$.

\origpage{1.31}
The completeness relation is useful to calculate matrix elements of
products of operators. Inserting $\Id$ between the two operators,
\begin{equation}\label{AppA:eq:matprodop}
  \langle i|\hat A\hat B|j\rangle = \langle i|\hat A\,\Id\,\hat B|j\rangle =
  \sum_{k=1}^n\langle i|\hat A|k\rangle\langle k|\hat B|j\rangle = \sum_{k=1}^na_{ik}b_{kj} ,
\end{equation}
which is the ordinary matrix product \eqref{AppA:eq:matprod}.
In the same way $\langle u|v\rangle=\sum_i\langle u|i\rangle\langle i|v\rangle=\sum_iu_i^*v_i$,
which is \eqref{AppA:eq:spcomp}, and
\begin{equation}\label{AppA:eq:Aexp}
  \hat A = \Id\,\hat A\,\Id = \sum_{i,j=1}^n|i\rangle\,a_{ij}\,\langle j| :
\end{equation}
an operator is reconstructed from its matrix. If the basis vectors are
eigenvectors of a Hermitian operator, $\hat A|i\rangle=\lambda_i|i\rangle$, then $a_{ij}=
\lambda_i\delta_{ij}$ and $\hat A=\sum_i\lambda_i|i\rangle\langle i|$. Every Hermitian
operator on a finite-dimensional unitary space has an orthonormal basis of
eigenvectors, with real eigenvalues (the spectral theorem, see e.g.\
\citep{Halmos1974}), so every Hermitian operator is a real combination of
mutually orthogonal projectors. Sums of the $\hat P_i$ over a subset of the
basis are again projectors, onto the subspace spanned by that subset.

\section{The Kronecker product}\label{AppA:sec:kronecker}
Another kind of product of matrices combines two matrices of arbitrary
sizes into a larger one. Let $A\in M_{m,n}(\C)$ and $B\in M_{p,q}(\C)$. Their
\emph{Kronecker product} is the matrix $C=A\otimes B\in M_{mp,nq}(\C)$ with
elements
\begin{equation}\label{AppA:eq:kron}
  c_{\alpha\beta} = a_{ij}\,b_{kl} , \qquad
  \begin{cases}\alpha=p(i-1)+k , & i=1,\dots,m , \quad k=1,\dots,p ,\\
  \beta=q(j-1)+l , & j=1,\dots,n , \quad l=1,\dots,q .\end{cases}
\end{equation}
In block form, $A\otimes B$ is obtained by replacing each element $a_{ij}$ of $A$
by the block $a_{ij}B$. For example, for $2\times2$ matrices ($m=n=p=q=2$),
\begin{equation}\label{AppA:eq:kron22}
  A\otimes B = \begin{bmatrix}a_{11}B&a_{12}B\\a_{21}B&a_{22}B\end{bmatrix}
  = \left[\begin{array}{cc|cc}
  a_{11}b_{11}&a_{11}b_{12}&a_{12}b_{11}&a_{12}b_{12}\\
  a_{11}b_{21}&a_{11}b_{22}&a_{12}b_{21}&a_{12}b_{22}\\\hline
  a_{21}b_{11}&a_{21}b_{12}&a_{22}b_{11}&a_{22}b_{12}\\
  a_{21}b_{21}&a_{21}b_{22}&a_{22}b_{21}&a_{22}b_{22}\end{array}\right] .
\end{equation}
For instance, $c_{23}=a_{12}b_{21}$: indeed $\alpha=2=2(1-1)+2$ gives $i=1$,
$k=2$, and $\beta=3=2(2-1)+1$ gives $j=2$, $l=1$.

\origpage{1.32}
\paragraph{Tensor product of vectors.}
Column vectors are matrices too. For $|u\rangle,|v\rangle\in M_{2,1}(\C)$,
\begin{equation}\label{AppA:eq:kronvec}
  |w\rangle = |u\rangle\otimes|v\rangle = \begin{bmatrix}u_1|v\rangle\\u_2|v\rangle
  \end{bmatrix} = \begin{bmatrix}u_1v_1\\u_1v_2\\u_2v_1\\u_2v_2\end{bmatrix}
  \in M_{2,1}\otimes M_{2,1} = M_{2\cdot2,1\cdot1} = M_{4,1} .
\end{equation}
If $|u\rangle\in\R^2$ and $|v\rangle\in\R^2$, then $|w\rangle\in\R^2\otimes\R^2$, the
\emph{tensor product} of the two spaces.
In general, the tensor product $L_1\otimes L_2$ of two spaces is the linear
space spanned by all products $|u\rangle\otimes|v\rangle$. If $\{|e_i\rangle\}$ and
$\{|f_k\rangle\}$ are bases of $L_1$ and $L_2$, the products $|e_i\rangle\otimes|f_k
\rangle$ form a basis of $L_1\otimes L_2$, and
\begin{equation}\label{AppA:eq:dimtensor}
  \dim(L_1\otimes L_2) = \dim L_1\cdot\dim L_2 .
\end{equation}
The tensor product describes composite quantum systems, such as two modes
of the field or the spin and the position of a particle.

\paragraph{Properties.}
The Kronecker product is linear in each factor, and
\begin{align}
  (A\otimes B)\cdot(C\otimes D) &= (A\cdot C)\otimes(B\cdot D) ,
  \label{AppA:eq:mixed}\\
  \bigl(\hat A\otimes\hat B\bigr)\bigl(|u\rangle\otimes|v\rangle\bigr) &=
  \bigl(\hat A|u\rangle\bigr)\otimes\bigl(\hat B|v\rangle\bigr) , \label{AppA:eq:kronact}
\end{align}
whenever the products on the right are defined: each operator acts on its
own factor \citep[Ch.~4]{HornJohnson1991}.
Moreover, $(A\otimes B)^\dagger=A^\dagger\otimes B^\dagger$, $\operatorname{Tr}(A\otimes B)=
\operatorname{Tr}A\,\operatorname{Tr}B$, and the scalar product of two product
vectors factorizes, $\bigl(|u\rangle\otimes|v\rangle,|u'\rangle\otimes|v'\rangle\bigr)=\langle u|
u'\rangle\langle v|v'\rangle$ (\cref{AppA:ex:tensor}). In general $A\otimes B\neq
B\otimes A$.

\begin{remark}[Not every vector is a product]
The vector
\begin{equation}\label{AppA:eq:entangled}
  |1\rangle\otimes|1\rangle+|2\rangle\otimes|2\rangle \doteq
  \begin{bmatrix}1\\0\\0\\1\end{bmatrix} \in \C^2\otimes\C^2
\end{equation}
is not of the form \eqref{AppA:eq:kronvec}: that would require $u_1v_1=1$,
$u_1v_2=0$, $u_2v_1=0$, $u_2v_2=1$, and the first and last conditions make
all four numbers nonzero, against the middle ones. In general, $|w\rangle=\sum_{
ik}w_{ik}|e_i\rangle\otimes|f_k\rangle$ is a product if and only if the matrix
$[w_{ik}]$ has rank one, because the matrix of $|u\rangle\otimes|v\rangle$ is the
dyad $[u_iv_k]$; for $2\times2$ this means $w_{11}w_{22}-w_{12}w_{21}=0$.
States of a composite quantum system that are not products are called
\emph{entangled}. They appear, for instance, at the output of a beam
splitter (Lecture~20) and in the joint state of spin and position used to
introduce POVMs (Lecture~21).
\end{remark}

\section{Beyond finite dimensions}\label{AppA:sec:infinite}
Most spaces of the lectures are infinite-dimensional. The number states
$|n\rangle$, $n=0,1,2,\dots$, of the oscillator are infinitely many orthonormal
vectors, and wave functions $\psi(x)$ live in a space of functions. Most of
what we have seen carries over, with three new features.

\paragraph{Convergence.}
Expansions such as $|\psi\rangle=\sum_{n=0}^\infty c_n|n\rangle$ are infinite series of
vectors. They are understood in the sense of the norm: $\||\psi\rangle-\sum_{n=0}
^Nc_n|n\rangle\|\to0$ as $N\to\infty$. For this to make sense the space must be
\emph{complete}: every sequence of vectors whose elements get arbitrarily
close to each other must converge to a vector of the space. A complete
unitary space is a \emph{Hilbert space}. Examples are the space $\ell^2$ of
sequences $(c_0,c_1,\dots)$ with $\sum_n|c_n|^2<\infty$, and the space $L^2(\R)$ of
square-integrable functions with the scalar product \eqref{AppA:eq:spfun}
(functions that differ only on a set of measure zero being identified).
Every finite-dimensional unitary space is automatically complete.

\paragraph{Unbounded operators.}
Operators such as $\hat x$, $\hat p$, $\ah$ and $\ad$ cannot be represented by
finite matrices: no pair of $n\times n$ matrices satisfies $[\hat x,\hat p]=
i\hbar\Id$ (\cref{AppA:ex:comm}). They are unbounded, $\|\ah|n\rangle\|=\sqrt n$, and
can be applied only to a subset (a domain) of the Hilbert space.

\paragraph{Continuous bases.}
The eigenvectors of $\hat x$ are not normalizable. They are normalized to
the Dirac delta, $\langle x|x'\rangle=\delta(x-x')$, the completeness relation becomes
$\int|x\rangle\langle x|\,\dd x=\Id$, and sums over the basis are replaced by
integrals. These \enquote{improper} vectors do not belong to the Hilbert
space; their rigorous framework is the rigged Hilbert space
\citep{Ballentine1998,deLaMadrid2005}.

\begin{remark}[Further reading]
The notes follow the first chapter of \citep{Shankar1994}. More
mathematical treatments of finite-dimensional spaces are given in
\citep{Halmos1974,Shilov1977}.
\end{remark}

\section{Exercises}\label{AppA:sec:exercises}
\ifsolutions
Solutions are given in \cref{AppA:sec:solutions}.
\fi

\begin{exercise}[Powers are independent]\label{AppA:ex:poly}
\origpage{1.13}Show that the functions $1,t,t^2,\dots,t^n$ are linearly independent in
$\R(a,b)$, $a<b$, for every $n$. Conclude that $\R(a,b)$ is
infinite-dimensional.
\end{exercise}

\begin{exercise}[Linear spaces or not?]\label{AppA:ex:spaces}
Which of the following sets are linear spaces with the usual operations?
Give the dimension of those that are.
\begin{enumerate}[label=(\alph*)]
\item The vectors of $\R^3$ with $x_1+x_2+x_3=0$.
\item The vectors of $\R^3$ with $x_1+x_2+x_3=1$.
\item The normalized vectors of $\C^n$.
\item The real solutions $y(t)$ of $\ddot y+\omega^2y=0$.
\item The Hermitian $2\times2$ matrices, as a real space; and as a complex
  space.
\end{enumerate}
\end{exercise}

\begin{exercise}[The Hilbert--Schmidt scalar product]\label{AppA:ex:HS}
\begin{enumerate}[label=(\alph*)]
\item Verify that $\langle A|B\rangle=\operatorname{Tr}[A^\dagger B]$ of
  \eqref{AppA:eq:HS} satisfies \eqref{AppA:eq:spa}--\eqref{AppA:eq:spd}: $\langle A|B
  \rangle=\langle B|A\rangle^*$, $\langle A|A\rangle\geq0$ with equality only for $A=0$, and
  $\langle A|\bigl(\beta|B\rangle+\gamma|C\rangle\bigr)=\beta\langle A|B\rangle+\gamma\langle A|C
  \rangle$.
\item Show that the identity and the Pauli matrices
  \begin{equation*}
    \sigma_0=\begin{bmatrix}1&0\\0&1\end{bmatrix},\quad
    \sigma_x=\begin{bmatrix}0&1\\1&0\end{bmatrix},\quad
    \sigma_y=\begin{bmatrix}0&-i\\i&0\end{bmatrix},\quad
    \sigma_z=\begin{bmatrix}1&0\\0&-1\end{bmatrix}
  \end{equation*}
  are orthogonal, with $\langle\sigma_a|\sigma_b\rangle=2\delta_{ab}$.
\item Deduce that every $A\in M_2(\C)$ can be written $A=\frac12\sum_a
  \operatorname{Tr}(\sigma_aA)\,\sigma_a$, and find the four coefficients in
  terms of the $a_{ij}$. When are they real?
\end{enumerate}
\end{exercise}

\begin{exercise}[Gram--Schmidt and Legendre]\label{AppA:ex:GS}
Apply the Gram--Schmidt procedure \eqref{AppA:eq:GS} to the functions $1,t,
t^2$ on $[-1,1]$, with $\langle f|g\rangle=\int_{-1}^1f(t)g(t)\,\dd t$. Compare the
result with the Legendre polynomials $P_0=1$, $P_1=t$, $P_2=(3t^2-1)/2$.
\end{exercise}

\begin{exercise}[Adjoints and Hermitian operators]\label{AppA:ex:herm}
\begin{enumerate}[label=(\alph*)]
\item Show that $(\hat A^\dagger)^\dagger=\hat A$, $(\alpha\hat A+\beta\hat B)^\dagger=
  \alpha^*\hat A^\dagger+\beta^*\hat B^\dagger$, and $\bigl(|u\rangle\langle v|\bigr)^\dagger=
  |v\rangle\langle u|$.
\item Let $\hat A$ be Hermitian. Show that $\langle u|\hat A|u\rangle$ is real for
  every $|u\rangle$, that the eigenvalues of $\hat A$ are real, and that
  eigenvectors belonging to different eigenvalues are orthogonal.
\end{enumerate}
\end{exercise}

\begin{exercise}[Rotations]\label{AppA:ex:rot}
\begin{enumerate}[label=(\alph*)]
\item Find the axis and the angle of the rotations $\hat R_1\hat R_2$ and $\hat
  R_2\hat R_1$ of \eqref{AppA:eq:R2R1}--\eqref{AppA:eq:R1R2}. (Hint: the axis is
  the vector left unchanged, and the trace of a rotation matrix by the angle
  $\alpha$ is $1+2\cos\alpha$ in every orthonormal basis.)
\item Show that the Rodrigues formula \eqref{AppA:eq:rodrigues} with $|f_3\rangle=
  |1\rangle$ and $\alpha=\pi/2$ reproduces \eqref{AppA:eq:R1action}.
\item Verify that the matrix \eqref{AppA:eq:R1} satisfies $R^TR=I$.
\end{enumerate}
\end{exercise}

\begin{exercise}[Commutators]\label{AppA:ex:comm}
\begin{enumerate}[label=(\alph*)]
\item Prove \eqref{AppA:eq:commAB} and the Jacobi identity
  \begin{equation*}
    [\hat A,[\hat B,\hat C]]+[\hat B,[\hat C,\hat A]]+[\hat C,[\hat A,\hat B]]=0 .
  \end{equation*}
\item Given $[\ah,\ad]=\Id$, use \eqref{AppA:eq:commBC} to show by induction
  that $[\ah,(\ad)^n]=n(\ad)^{n-1}$.
\item Show that there are no $n\times n$ matrices $X$ and $P$ with $[X,P]=
  i\hbar I$. (Hint: take the trace.) What does this imply for the space on
  which $\ah$ and $\ad$ act?
\end{enumerate}
\end{exercise}

\begin{exercise}[Tensor products]\label{AppA:ex:tensor}
\begin{enumerate}[label=(\alph*)]
\item Show that $\bigl(|1\rangle\otimes|2\rangle-|2\rangle\otimes|1\rangle\bigr)/\sqrt2$ is not
  a product vector.
\item Show that $\operatorname{Tr}(A\otimes B)=\operatorname{Tr}A\operatorname{Tr}B$
  and $(A\otimes B)^\dagger=A^\dagger\otimes B^\dagger$.
\item Show that $\bigl(|u\rangle\otimes|v\rangle,|u'\rangle\otimes|v'\rangle\bigr)=\langle u|u'
  \rangle\langle v|v'\rangle$ for vectors of $\C^2$.
\item Write down $\sigma_x\otimes\sigma_z$ and $\sigma_z\otimes\sigma_x$, and check
  that they differ.
\end{enumerate}
\end{exercise}

\ifsolutions
\section{Solutions to the exercises}\label{AppA:sec:solutions}

\paragraph{Exercise~\ref*{AppA:ex:poly}.}
Suppose that $\sum_{k=0}^nc_kt^k=0$ for every $t\in[a,b]$. Choose $n+1$
distinct points $t_0,\dots,t_n$ in $[a,b]$. Then $\sum_kc_kt_j^k=0$ for $j=0,
\dots,n$, a homogeneous linear system whose matrix $[t_j^k]$ is a Vandermonde
matrix, with determinant $\prod_{i<j}(t_j-t_i)\neq0$. Hence all $c_k=0$.
(Equivalently: a nonzero polynomial of degree at most $n$ has at most $n$
roots, while this one would vanish on a whole interval.) Since $\R(a,b)$
contains $n+1$ linearly independent vectors for every $n$, it has no finite
dimension.

\paragraph{Exercise~\ref*{AppA:ex:spaces}.}
(a)~Yes: sums and multiples of solutions of $x_1+x_2+x_3=0$ are solutions.
Dimension 2, with basis $(1,-1,0)$, $(0,1,-1)$: a plane through the origin.
(b)~No: the sum of two such vectors has $x_1+x_2+x_3=2$, and the zero vector
is missing. It is a plane that does not pass through the origin, an affine
(not a linear) subset.
(c)~No: if $\|u\|=\|v\|=1$, then in general $\|u+v\|\neq1$ (for instance $v=-u$
gives the zero vector), and $\|2u\|=2$.
(d)~Yes: the equation is linear and homogeneous. Dimension 2, with basis
$\cos\omega t$, $\sin\omega t$.
(e)~As a real space, yes, of dimension 4, with basis $\sigma_0,\sigma_x,\sigma_y,
\sigma_z$ of \cref{AppA:ex:HS}: real combinations of Hermitian matrices are
Hermitian. As a complex space, no: $i\sigma_x$ is not Hermitian.

\paragraph{Exercise~\ref*{AppA:ex:HS}.}
(a)~Since $\langle A|B\rangle=\sum_{ij}a_{ij}^*b_{ij}$ is the scalar product of $\C^4$
applied to the entries, all properties follow from those of
\eqref{AppA:eq:spCn}. In particular $\langle A|A\rangle=\sum_{ij}|a_{ij}|^2\geq0$, with
equality only if every entry vanishes.
(b)~The Pauli matrices are Hermitian, square to $\sigma_0$ and are traceless,
and $\sigma_a\sigma_b$ for $a\neq b$ is $\pm i$ times the third one. Hence
$\langle\sigma_a|\sigma_b\rangle=\operatorname{Tr}(\sigma_a\sigma_b)=2\delta_{ab}$.
(c)~The four orthogonal (hence independent) matrices form a basis of the
four-dimensional space $M_2(\C)$. Writing $A=\sum_bc_b\sigma_b$ and taking
the scalar product with $\sigma_a$ gives $c_a=\frac12\operatorname{Tr}(\sigma_a
A)$, that is,
\begin{equation*}
  c_0=\tfrac12(a_{11}+a_{22}) , \quad c_x=\tfrac12(a_{12}+a_{21}) , \quad
  c_y=\tfrac i2(a_{12}-a_{21}) , \quad c_z=\tfrac12(a_{11}-a_{22}) .
\end{equation*}
They are all real if and only if $a_{11},a_{22}\in\R$ and $a_{21}=a_{12}^*$,
that is, if $A$ is Hermitian (compare \cref{AppA:ex:spaces}(e)).

\paragraph{Exercise~\ref*{AppA:ex:GS}.}
$\langle1|1\rangle=2$, so $e_0=1/\sqrt2$. Next, $\langle e_0|t\rangle=0$ and $\langle t|t
\rangle=2/3$, so $e_1=\sqrt{3/2}\,t$. Finally $\langle e_0|t^2\rangle=\sqrt2/3$ and
$\langle e_1|t^2\rangle=0$, so $w_2=t^2-\frac13$, with $\langle w_2|w_2\rangle=\frac25-
\frac49+\frac29=\frac8{45}$, and $e_2=\sqrt{45/8}\,(t^2-\frac13)=\sqrt{5/8}\,
(3t^2-1)$. Hence
\begin{equation*}
  e_l(t) = \sqrt{\frac{2l+1}{2}}\,P_l(t) , \qquad l=0,1,2 :
\end{equation*}
up to normalization, the Gram--Schmidt procedure produces the Legendre
polynomials. With the weight $e^{-t^2}$ on the whole real line it would
produce the Hermite polynomials of Lecture~1.

\paragraph{Exercise~\ref*{AppA:ex:herm}.}
(a)~By \eqref{AppA:eq:Adagelem}, $\langle u|(\hat A^\dagger)^\dagger|v\rangle=\langle v|\hat
A^\dagger|u\rangle^*=\langle u|\hat A|v\rangle$ for all $|u\rangle,|v\rangle$. Similarly $\langle u|
(\alpha\hat A+\beta\hat B)^\dagger|v\rangle=[\alpha\langle v|\hat A|u\rangle+\beta\langle v|\hat
B|u\rangle]^*=\langle u|(\alpha^*\hat A^\dagger+\beta^*\hat B^\dagger)|v\rangle$. Finally,
$\langle a|(|u\rangle\langle v|)^\dagger|b\rangle=(\langle b|u\rangle\langle v|a\rangle)^*=\langle a|v\rangle\langle
u|b\rangle$, so $(|u\rangle\langle v|)^\dagger=|v\rangle\langle u|$.
(b)~$\langle u|\hat A|u\rangle^*=\langle u|\hat A^\dagger|u\rangle=\langle u|\hat A|u\rangle$. If $\hat
A|u\rangle=\lambda|u\rangle$ with $|u\rangle\neq0$, then $\lambda=\langle u|\hat A|u\rangle/\langle u|u
\rangle$ is real. If also $\hat A|v\rangle=\mu|v\rangle$, then $\langle v|\hat A|u\rangle=\lambda
\langle v|u\rangle$ and, acting to the left with $\langle v|\hat A=(\hat A|v\rangle)^\dagger=
\mu^*\langle v|=\mu\langle v|$, $\langle v|\hat A|u\rangle=\mu\langle v|u\rangle$; hence $(\lambda-\mu)\langle v|u\rangle=
0$, and $\langle v|u\rangle=0$ if $\lambda\neq\mu$.

\paragraph{Exercise~\ref*{AppA:ex:rot}.}
(a)~By \eqref{AppA:eq:R1R2}, $\hat R_1\hat R_2$ leaves $(1,1,1)$ unchanged, and
its trace is $0=1+2\cos\alpha$, so $\alpha=120^\circ$. Since it sends $|1\rangle\to
|2\rangle\to|3\rangle\to|1\rangle$, the rotation is counterclockwise when seen from the
tip of $(1,1,1)/\sqrt3$. Similarly, $\hat R_2\hat R_1$ of \eqref{AppA:eq:R2R1}
leaves $(1,1,-1)$ unchanged and has trace $0$: it is the rotation by
$120^\circ$ about $(1,1,-1)/\sqrt3$. (The sense of rotation can be checked
with \eqref{AppA:eq:rodrigues}.)
(b)~With $\cos\alpha=0$ and $\sin\alpha=1$, \eqref{AppA:eq:rodrigues} becomes $\hat
R|u\rangle=|1\rangle\times|u\rangle+|1\rangle\langle1|u\rangle$. Then $\hat R|1\rangle=0+|1\rangle$,
$\hat R|2\rangle=|1\rangle\times|2\rangle=|3\rangle$, and $\hat R|3\rangle=|1\rangle\times|3\rangle=
-|2\rangle$, as in \eqref{AppA:eq:R1action}.
(c)~The columns of \eqref{AppA:eq:R1}, $(1,0,0)$, $(0,0,1)$ and $(0,-1,0)$,
are orthonormal; this is the content of $R^TR=I$.

\paragraph{Exercise~\ref*{AppA:ex:comm}.}
(a)~$\hat A[\hat B,\hat C]+[\hat A,\hat C]\hat B=\hat A\hat B\hat C-\hat A\hat C\hat
B+\hat A\hat C\hat B-\hat C\hat A\hat B=[\hat A\hat B,\hat C]$. In the Jacobi
identity, expanding the three double commutators gives twelve terms, which
cancel in pairs.
(b)~For $n=1$ the statement is $[\ah,\ad]=\Id$. If it holds for $n-1$, then by
\eqref{AppA:eq:commBC} with $\hat B=\ad$ and $\hat C=(\ad)^{n-1}$,
\begin{equation*}
  [\ah,(\ad)^n] = \ad[\ah,(\ad)^{n-1}]+[\ah,\ad](\ad)^{n-1} =
  (n-1)(\ad)^{n-1}+(\ad)^{n-1} = n(\ad)^{n-1} .
\end{equation*}
(c)~$\operatorname{Tr}(XP)=\operatorname{Tr}(PX)$ for any square matrices,
so $\operatorname{Tr}[X,P]=0$, while $\operatorname{Tr}(i\hbar I)=i\hbar n\neq0$.
The same argument applies to $[\ah,\ad]=\Id$: the annihilation and creation
operators can only act on an infinite-dimensional space
(\cref{AppA:sec:infinite}).

\paragraph{Exercise~\ref*{AppA:ex:tensor}.}
(a)~The components are $(0,1,-1,0)/\sqrt2$; arranged as a $2\times2$ matrix,
$[w_{ik}]=\left[\begin{smallmatrix}0&1\\-1&0\end{smallmatrix}\right]/\sqrt2$, with
determinant $1/2\neq0$. By the remark after \eqref{AppA:eq:entangled}, the
vector is not a product.
(b)~The diagonal elements of $A\otimes B$ are $c_{\alpha\alpha}=a_{ii}b_{kk}$, one for
each pair $(i,k)$, so their sum is $\sum_ia_{ii}\sum_kb_{kk}$. Let the row
$\alpha$ and the column $\beta$ of $A\otimes B$ correspond to the pairs $(i,k)$
and $(j,l)$ as in \eqref{AppA:eq:kron}. The element of $(A\otimes B)^\dagger$ in
row $\beta$ and column $\alpha$ is $c_{\alpha\beta}^*=a_{ij}^*b_{kl}^*=(A^\dagger)_{ji}
(B^\dagger)_{lk}$, which is the element of $A^\dagger\otimes B^\dagger$ in the same
position.
(c)~By \eqref{AppA:eq:kronvec}, the scalar product is $\sum_{i,k}(u_iv_k)^*u_i'
v_k'=\bigl(\sum_iu_i^*u_i'\bigr)\bigl(\sum_kv_k^*v_k'\bigr)$.
(d)~
\begin{align*}
  \sigma_x\otimes\sigma_z &= \begin{bmatrix}0&\sigma_z\\\sigma_z&0\end{bmatrix}
  = \begin{bmatrix}0&0&1&0\\0&0&0&-1\\1&0&0&0\\0&-1&0&0\end{bmatrix} , \\
  \sigma_z\otimes\sigma_x &= \begin{bmatrix}\sigma_x&0\\0&-\sigma_x\end{bmatrix}
  = \begin{bmatrix}0&1&0&0\\1&0&0&0\\0&0&0&-1\\0&0&-1&0\end{bmatrix} .
\end{align*}
They differ: the Kronecker product is not commutative.
\fi

%
%
%
%
\appendixchapter{2}{Probability}\label{AppB:chap}
\renewcommand{\origprefix}{PR}    

\begin{lecturesummary}
Quantum mechanics predicts probabilities, and the lectures use
probability theory throughout: to compare quantum observables with
classical random variables (Lectures~12--13), to read the Wigner and P
functions as quasi-probability distributions, and to describe the
statistics of photon counts. This appendix collects the basic notions:
Kolmogorov's axioms, the probability of a union of events, conditional
probability and Bayes' theorem, independence, discrete and continuous
random variables with their distribution functions, expectation values,
moments and characteristic functions, and pairs of random variables with
their covariance.
\end{lecturesummary}

\lecturetoc

\needspace{6\baselineskip}
\section{Sample space and Kolmogorov's axioms}\label{AppB:sec:axioms}
\origpage{1}
Consider an experiment whose outcome cannot be predicted with certainty,
such as rolling a die. The set $S$ of all its possible outcomes is called
the \emph{sample space}. For a die,
\begin{equation}\label{AppB:eq:die}
  S=\{1,2,3,4,5,6\} .
\end{equation}
Subsets $A,B,\dots$ of $S$ are called \emph{events}: the event $A$ occurs if
the outcome belongs to $A$. For instance, $A=\{2,4,6\}$ is the event
\enquote{the die shows an even number}. The sample space $S$ is the
certain event, and the empty set $\emptyset$ the impossible one. The event
$A\cup B$ occurs if $A$ or $B$ (or both) occurs, and $A\cap B$ if both occur.
Two events are \emph{disjoint}, or mutually exclusive, if $A\cap B=\emptyset$.
The complement $\bar A=S\setminus A$ occurs when $A$ does not.

\begin{definition}[Kolmogorov]\label{AppB:def:prob}
A \emph{probability} on $S$ is a real-valued function $P$ that assigns to
every event $A\subseteq S$ a number $P(A)$ such that
\begin{enumerate}[label=\arabic*.]
\item $P(A)\geq0$ for every $A\subseteq S$;
\item if $A\cap B=\emptyset$, then $P(A\cup B)=P(A)+P(B)$;
\item $P(S)=1$.
\end{enumerate}
\end{definition}
These axioms were formulated by Kolmogorov in 1933 \citep{Kolmogorov1933}.
For infinite sample spaces axiom~2 is required for countably many
pairwise disjoint events, $P(\bigcup_iA_i)=\sum_iP(A_i)$, and $P$ is defined on
a suitable family of subsets of $S$; we shall not need these refinements.
In physics, the probability of an event is measured by the \emph{relative
frequency} with which it occurs in a long series of repetitions of the
experiment. The axioms are the rules that relative frequencies obey: they
are nonnegative, they add up for mutually exclusive outcomes, and the
frequency of the certain event is one.

\begin{proposition}\label{AppB:prop:elem}
For all events $A,B\subseteq S$:
$P(\emptyset)=0$; $P(\bar A)=1-P(A)$; if $A\subseteq B$, then $P(A)\leq P(B)$;
$P(A)\leq1$.
\end{proposition}
\begin{proof}
$S$ and $\emptyset$ are disjoint, so $P(S)=P(S\cup\emptyset)=P(S)+P(\emptyset)$.
$A$ and $\bar A$ are disjoint with $A\cup\bar A=S$, so $P(A)+P(\bar A)=1$. If
$A\subseteq B$, then $B=A\cup(B\setminus A)$ with disjoint terms, so $P(B)=P(A)+
P(B\setminus A)\geq P(A)$. Finally $A\subseteq S$ gives $P(A)\leq P(S)=1$.
\end{proof}

\begin{example}[A fair die]\label{AppB:ex:die}
For the die \eqref{AppB:eq:die}, the elementary events $\{k\}$ are disjoint and
their union is $S$. If the die is fair, they are equally likely, and
axioms~2 and~3 give
\begin{equation}\label{AppB:eq:Pk}
  P(k) = \frac16 , \quad k=1,\dots,6 , \qquad \sum_{k=1}^6P(k) = 1 ,
\end{equation}
where we write $P(k)$ for $P(\{k\})$. Let $A=\{1,6\}$ and $B=\{3,5\}$. Here
$P(A)$ is the probability to get either 1 or 6, and $P(A\cup B)$ the
probability to get either 1, or 6, or 3, or 5. Since $A\cap B=\emptyset$,
\begin{equation}\label{AppB:eq:PAB-disj}
  P(A\cup B) = P(A)+P(B) = \bigl[P(1)+P(6)\bigr]+\bigl[P(3)+P(5)\bigr] =
  \frac46 = \frac23 .
\end{equation}
\end{example}

\section{The union of two events}\label{AppB:sec:union}
\origpage{2}
If $A\cap B\neq\emptyset$, axiom~2 cannot be used directly, because the
outcomes in $A\cap B$ would be counted twice.
\begin{proposition}[Inclusion--exclusion]\label{AppB:prop:union}
For any two events,
\begin{equation}\label{AppB:eq:union}
  P(A\cup B) = P(A)+P(B)-P(A\cap B) .
\end{equation}
\end{proposition}
For example, let $A=\{1,6\}$ and $B=\{3,6\}$, so that $A\cap B=\{6\}$. Then
\begin{equation}\label{AppB:eq:union-ex}
  P(A\cup B) = \bigl[P(1)+P(6)\bigr]+\bigl[P(3)+P(6)\bigr]-P(6) = \frac36 =
  \frac12 :
\end{equation}
the outcome 6 must not be counted twice.

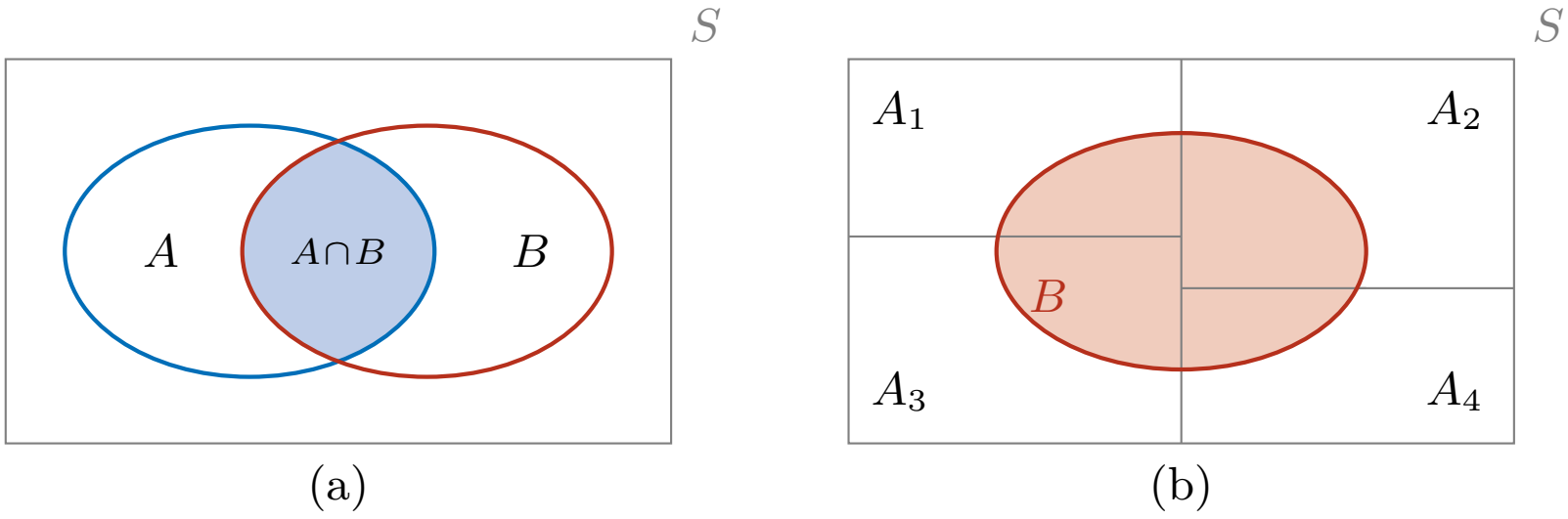
\begin{figure}[t]
\centering
\begin{tikzpicture}[font=\small]
  \begin{scope}
    \draw[gray] (-2.1,-1.3) rectangle (2.4,1.3);
    \node[gray, anchor=south west] at (2.4,1.3) {$S$};
    \begin{scope}
      \clip (-0.45,0) ellipse (1.25 and 0.85);
      \fill[NavyBlue!25] (0.75,0) ellipse (1.25 and 0.85);
    \end{scope}
    \draw[NavyBlue, thick] (-0.45,0) ellipse (1.25 and 0.85);
    \draw[BrickRed, thick] (0.75,0) ellipse (1.25 and 0.85);
    \node at (-1.05,0) {$A$};
    \node at (1.45,0) {$B$};
    \node[font=\scriptsize] at (0.15,0) {$A\!\cap\! B$};
    \node at (0.15,-1.6) {(a)};
  \end{scope}
  \begin{scope}[xshift=5.7cm]
    \draw[gray] (-2.1,-1.3) rectangle (2.4,1.3);
    \node[gray, anchor=south west] at (2.4,1.3) {$S$};
    \draw[gray] (0.15,-1.3) -- (0.15,1.3);
    \draw[gray] (-2.1,0.1) -- (0.15,0.1);
    \draw[gray] (0.15,-0.25) -- (2.4,-0.25);
    \node at (-1.75,0.95) {$A_1$};
    \node at (2.0,0.95) {$A_2$};
    \node at (-1.75,-0.95) {$A_3$};
    \node at (2.0,-0.95) {$A_4$};
    \fill[BrickRed!20] (0.15,0) ellipse (1.25 and 0.8);
    \draw[gray] (0.15,-0.8) -- (0.15,0.8);
    \draw[gray] (-1.1,0.1) -- (0.15,0.1);
    \draw[gray] (0.15,-0.25) -- (1.4,-0.25);
    \draw[BrickRed, thick] (0.15,0) ellipse (1.25 and 0.8);
    \node[BrickRed] at (-0.75,-0.3) {$B$};
    \node at (0.15,-1.6) {(b)};
  \end{scope}
\end{tikzpicture}
\caption{(a)~Two events $A$ and $B$ with a nonempty intersection (shaded).
$A\cup B$ is the disjoint union of $A$ and of $B\setminus(A\cap B)$; adding
$P(A)$ and $P(B)$ counts $A\cap B$ twice. (b)~A partition of the sample
space into disjoint events $A_1,\dots,A_4$; the event $B$ (shaded) is the
disjoint union of the pieces $B\cap A_i$, which gives the law of total
probability \eqref{AppB:eq:total}.}
\label{AppB:fig:venn}
\end{figure}

\begin{proof}
Let $B\setminus(A\cap B)$, which the notes write $B-A\cap B$, be the set of the
elements of $B$ that are not in $A$ (\cref{AppB:fig:venn}a). Then
\begin{align*}
  A\cup B &= A\cup\bigl(B\setminus(A\cap B)\bigr) , &
  A\cap\bigl(B\setminus(A\cap B)\bigr) &= \emptyset ,\\
  B &= \bigl(B\setminus(A\cap B)\bigr)\cup(A\cap B) , &
  \bigl(B\setminus(A\cap B)\bigr)\cap(A\cap B) &= \emptyset .
\end{align*}
Both unions are disjoint, so by axiom~2
\begin{align*}
  P(A\cup B) &= P(A)+P\bigl(B\setminus(A\cap B)\bigr) ,\\
  P(B) &= P\bigl(B\setminus(A\cap B)\bigr)+P(A\cap B) .
\end{align*}
Taking the difference, $P(A\cup B)-P(B)=P(A)-P(A\cap B)$, which is
\eqref{AppB:eq:union}.
\end{proof}

\section{Conditional probability and Bayes' theorem}
\label{AppB:sec:conditional}
\origpage{3}
The \emph{conditional probability} $P(A|B)$, read \enquote{probability of $A$
given $B$}, is defined as
\begin{equation}\label{AppB:eq:cond}
  P(A|B) = \frac{P(A\cap B)}{P(B)} , \qquad\text{if } P(B)>0 .
\end{equation}
Once we know that $B$ has occurred, the outcomes outside $B$ are excluded:
the sample space shrinks to $B$, and $P(A|B)$ is the fraction of $B$
occupied by $A\cap B$. For the die, the probability of a 6 given that the
number is even is $P(\{6\}|\{2,4,6\})=(1/6)/(1/2)=1/3$, twice the
unconditional value $1/6$.

Since $A\cap B=B\cap A$, we can exchange $A$ and $B$ to obtain
\begin{equation}\label{AppB:eq:condBA}
  P(B|A) = \frac{P(A\cap B)}{P(A)} = P(A|B)\,\frac{P(B)}{P(A)} , \qquad P(A)>0 ,
\end{equation}
where we used \eqref{AppB:eq:cond} in the second step, and therefore
\begin{equation}\label{AppB:eq:bayes}
  P(A|B) = \frac{P(A)}{P(B)}\,P(B|A) .
\end{equation}
This is \emph{Bayes' theorem} \citep{Bayes1763}. It tells us how to reverse
a conditional probability: $P(A|B)$ and $P(B|A)$ are in general different,
and their ratio is $P(A)/P(B)$.

\paragraph{The law of total probability.}
Let $A_1,A_2,\dots$ be a \emph{partition} of $S$: the $A_i$ are pairwise
disjoint, and their union is $S$,
\begin{equation}\label{AppB:eq:partition}
  A_i\cap A_j = \emptyset \quad (i\neq j) , \qquad \bigcup_iA_i = S
\end{equation}
(\cref{AppB:fig:venn}b).
By \eqref{AppB:eq:cond},
\begin{equation}\label{AppB:eq:BAi}
  P(B\cap A_i) = P(B|A_i)\,P(A_i) .
\end{equation}
The events $B\cap A_i$ are disjoint and their union is $B$. Summing over $i$,
\begin{equation}\label{AppB:eq:total}
  \sum_iP(B\cap A_i) = P(B) = \sum_iP(B|A_i)\,P(A_i) .
\end{equation}
This is called the \emph{law of total probability}. Combined with Bayes'
theorem, it gives
\begin{equation}\label{AppB:eq:bayes-total}
  P(A_k|B) = \frac{P(B|A_k)\,P(A_k)}{\sum_iP(B|A_i)\,P(A_i)} .
\end{equation}

\begin{example}[A photodetector with dark counts]\label{AppB:ex:detector}
In a given time window a photon arrives at a detector with probability
$p$. If a photon arrives, the detector clicks with probability $\eta$ (the
efficiency); if no photon arrives, it still clicks with probability $d$ (a
dark count). The events \enquote{photon} and \enquote{no photon} form a
partition, so by \eqref{AppB:eq:total} the probability of a click is
$P(\text{click})=\eta p+d(1-p)$, and by \eqref{AppB:eq:bayes-total} the
probability that a click was caused by a photon is
\begin{equation}\label{AppB:eq:detector}
  P(\text{photon}|\text{click}) = \frac{\eta p}{\eta p+d(1-p)} .
\end{equation}
For $\eta=0.9$ and $d=0.01$, this is $0.91$ if $p=0.1$, but only $0.48$ if
$p=0.01$: when photons are rare, about half of the clicks are dark counts,
although the detector stays silent in $99\%$ of the empty windows. The
small prior probability $P(\text{photon})=p$ makes all the difference.
\end{example}

\section{Independent events}\label{AppB:sec:independent}
\origpage{4}
From \eqref{AppB:eq:cond} and \eqref{AppB:eq:condBA} we have the
\emph{product rule}
\begin{equation}\label{AppB:eq:product}
  P(A\cap B) = P(A|B)\,P(B) = P(B|A)\,P(A) .
\end{equation}
Two events are \emph{independent} if knowing that one of them has occurred
does not change the probability of the other: $P(A|B)=P(A)$ and $P(B|A)=
P(B)$. Then \eqref{AppB:eq:product} gives
\begin{equation}\label{AppB:eq:indep}
  P(A\cap B) = P(A)\,P(B) .
\end{equation}
We take \eqref{AppB:eq:indep} as the definition of independence: it is
symmetric in $A$ and $B$, and it makes sense also when $P(A)$ or $P(B)$
vanishes.

\begin{example}[Two dice]\label{AppB:ex:twodice}
The sample space of two dice is the set of the 36 ordered pairs $(n_1,n_2)$,
$n_1,n_2=1,\dots,6$, where $n_1$ is the number shown by die \#1 and $n_2$ the
number shown by die \#2. For fair dice the 36 outcomes are equally likely,
each with probability $1/36$, and probabilities are obtained by counting.
\begin{enumerate}[label=\arabic*)]
\item Let $A$ be \enquote{die \#1 shows 1} and $B$ \enquote{die \#2 shows 2}.
  Then $A\cap B=\{(1,2)\}$ and
  \begin{equation*}
    P(A\cap B) = \frac1{36} = \frac16\cdot\frac16 = P(A)\,P(B) , \qquad
    P(A|B) = \frac{1/36}{1/6} = \frac16 = P(A) .
  \end{equation*}
\item Let $A$ be \enquote{die \#1 shows 1 or 6} and $B$ \enquote{die \#2 shows 3
  or 5}. Then $P(A|B)$ is the probability to obtain 1 or 6 with die \#1,
  provided that die \#2 gave 3 or 5. Now $A\cap B=\{(1,3),(1,5),(6,3),
  (6,5)\}$, so that
  \begin{equation*}
    P(A\cap B) = \frac4{36} = \frac19 = \frac13\cdot\frac13 , \quad
    P(B) = \frac26 = \frac13 , \quad
    P(A|B) = \frac{1/9}{1/3} = \frac13 = P(A) .
  \end{equation*}
\end{enumerate}
In both cases the events are independent: what one die shows tells us
nothing about the other.
\end{example}

\begin{remark}[Independent is not disjoint]
Disjoint events with nonzero probabilities are never independent, because
$P(A\cap B)=0\neq P(A)P(B)$: if they exclude each other, learning that $B$
occurred tells us that $A$ did not. For a single die, $A=\{1,6\}$ and $B=
\{3,5\}$ are disjoint and $P(A|B)=0$. Events defined on the same die can
nevertheless be independent: $\{2,4,6\}$ (even) and $\{1,2\}$ (less than
three) have $P(A\cap B)=1/6=\frac12\cdot\frac13$.
\end{remark}

\section{Random variables}\label{AppB:sec:rv}
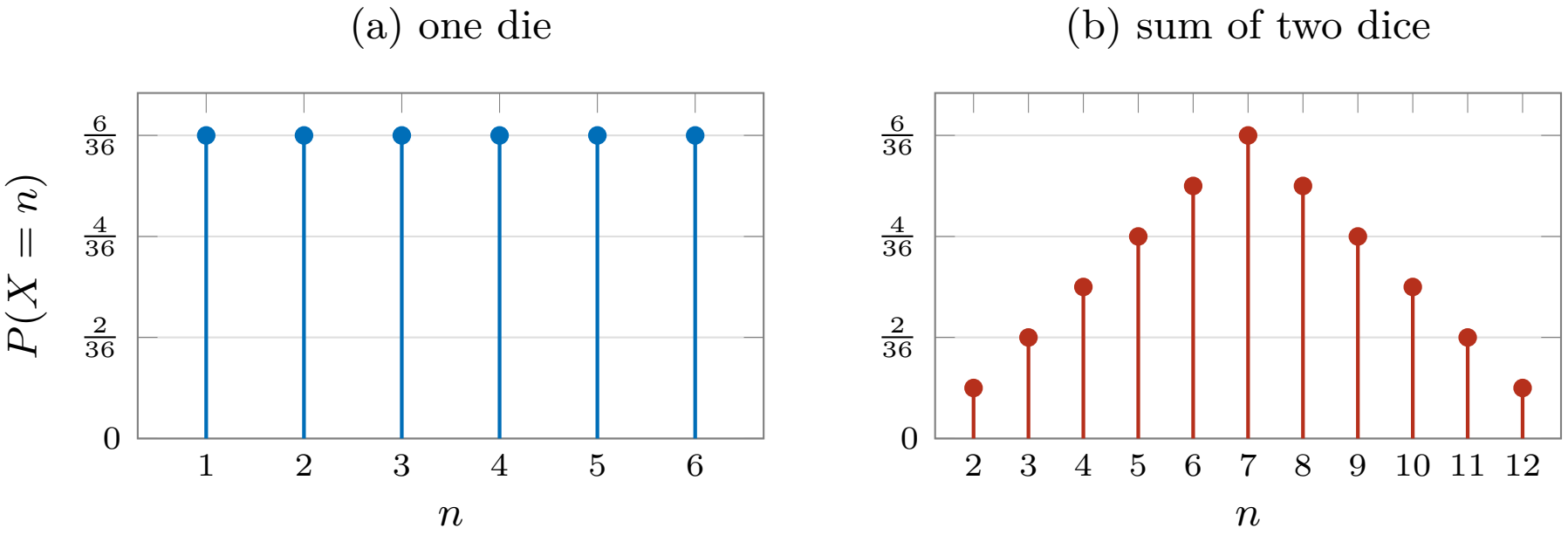
\begin{figure}[t]
\centering
\begin{tikzpicture}
\begin{groupplot}[
    group style={group size=2 by 1, horizontal sep=1.3cm},
    width=0.5\linewidth, height=4.2cm,
    every axis label/.style={font=\small}, ticklabel style={font=\scriptsize},
    title style={font=\small},
    axis line style={gray}, tick style={gray},
    ymin=0, ymax=0.19, xlabel={$n$},
    ytick={0,0.0556,0.1111,0.1667},
    yticklabels={$0$,$\frac{2}{36}$,$\frac{4}{36}$,$\frac{6}{36}$},
    ymajorgrids, grid style={gray!25}]
  \nextgroupplot[title={(a) one die}, xmin=0.3, xmax=6.7,
      xtick={1,...,6}, ylabel={$P(X=n)$}]
    \addplot[NavyBlue, thick, ycomb, mark=*, mark size=1.6pt] coordinates {
      (1,0.16667) (2,0.16667) (3,0.16667) (4,0.16667) (5,0.16667)
      (6,0.16667)};
  \nextgroupplot[title={(b) sum of two dice}, xmin=1.3, xmax=12.7,
      xtick={2,...,12}]
    \addplot[BrickRed, thick, ycomb, mark=*, mark size=1.6pt] coordinates {
      (2,0.02778) (3,0.05556) (4,0.08333) (5,0.11111) (6,0.13889)
      (7,0.16667) (8,0.13889) (9,0.11111) (10,0.08333) (11,0.05556)
      (12,0.02778)};
\end{groupplot}
\end{tikzpicture}
\caption{Probability mass functions of (a)~the number shown by a fair die
and (b)~the sum of the numbers shown by two fair dice,
\eqref{AppB:eq:sumdist}.}
\label{AppB:fig:dice}
\end{figure}

\origpage{5}
A \emph{random variable} is a number assigned to each element of the
sample space $S$; that is, a function $X:S\to\R$. Its values are random
because the outcome is.
\begin{example}[One die]
$X$ is the number shown, $n=1,2,\dots,6$, each with probability $P(X=n)=1/6$
(\cref{AppB:fig:dice}a).
\end{example}
\begin{example}[Two dice]\label{AppB:ex:sum}
$X$ is the sum $n=n_1+n_2=2,3,\dots,12$ of the numbers shown by the two dice.
Now different outcomes give the same value of $X$. For instance,
\begin{equation}\label{AppB:eq:P7}
\begin{split}
  P(X=7) &= P(4\cap3)+P(5\cap2)+P(6\cap1)\\
  &\quad+P(3\cap4)+P(2\cap5)+P(1\cap6) = \frac6{36} ,
\end{split}
\end{equation}
where $P(4\cap3)$ is the probability that die \#1 shows 4 and die \#2 shows 3,
which is $1/36$. In general (\cref{AppB:ex:dice2}),
\begin{equation}\label{AppB:eq:sumdist}
  P(X=n) = \frac{6-|n-7|}{36} , \qquad n=2,3,\dots,12
\end{equation}
(\cref{AppB:fig:dice}b): 7 is the most probable sum, because it can be
obtained in the largest number of ways.
\end{example}
The function $p(n)=P(X=n)$ is called the \emph{probability mass function}
of a discrete random variable; it satisfies $p(n)\geq0$ and $\sum_np(n)=1$.

\section{Continuous random variables}\label{AppB:sec:continuous}
In physics we often deal with \emph{continuous} random variables, such as
the position of a particle, the phase of a field, or the time at which a
photon is detected. For these we write
\begin{equation}\label{AppB:eq:pdf}
  P(x'\leq X\leq x'+\dd x') = f(x')\,\dd x' ,
\end{equation}
where $f(x')\geq0$ is the \emph{probability density function} (pdf), and by
hypothesis (axiom~3)
\begin{equation}\label{AppB:eq:norm}
  \int_{-\infty}^\infty f(x)\,\dd x = 1 .
\end{equation}

\paragraph{Single points have zero probability.}
For a continuous variable, the probability that $X$ takes exactly the value
$x'$ must vanish, $P(X=x')=0$. The notes argue as follows: any interval
contains infinitely many distinct points $x',x'',x''',\dots$, the events
$X=x'$, $X=x''$, \dots\ are disjoint, and if each had the same nonzero
probability, their sum $P(x')+P(x'')+\dots$ would be infinite, while it must be
$\leq1$.
More precisely, at most $n$ points can have a probability larger than
$1/n$, so at most countably many points can carry a nonzero probability.
For a variable with a density, none does: $P(X=x')=\int_{x'}^{x'}f(x)\,\dd x=0$.
Probabilities of continuous variables are assigned to intervals, not to
points.

\begin{remark}[Probability as a linear functional]
The probability of an interval $A$ is $P(X\in A)=\int_Af(x)\,\dd x=\int\chi_A(x)
f(x)\,\dd x$, where the indicator function $\chi_A$ equals 1 in $A$ and 0
outside. More generally, the density defines the \emph{linear functional}
$u\mapsto\int u(x)f(x)\,\dd x$ on functions, which is the expectation value of
\cref{AppB:sec:moments}; probabilities are its values on indicator
functions, and the normalization \eqref{AppB:eq:norm} is its value on the
constant function 1. Discrete variables fit into the same scheme with the
generalized density $f(x)=\sum_np(n)\,\delta(x-n)$, as in Lecture~12.
\end{remark}

\subsection{The cumulative distribution function}
\origpage{6}
For $\dd x'>0$,
\begin{equation}\label{AppB:eq:cdfdiff}
  P(-\infty<X\leq x'+\dd x')-P(-\infty<X\leq x') = P(x'<X\leq x'+\dd x') .
\end{equation}
So we define the \emph{cumulative distribution function} (CDF)
\begin{equation}\label{AppB:eq:cdf}
  F(x) = P(-\infty<X\leq x) ,
\end{equation}
so that
\begin{equation}\label{AppB:eq:dF}
  f(x)\,\dd x = F(x+\dd x)-F(x) = \dd F(x) , \qquad
  F(x) = \int_{-\infty}^xf(x')\,\dd x' , \qquad f(x)=\frac{\dd F}{\dd x} .
\end{equation}
Since $f\geq0$ and $\int_{-\infty}^\infty f(x)\,\dd x=1$, we have $0\leq F(x)\leq1$,
$F(x)$ is non-decreasing, $F(-\infty)=0$ and $F(\infty)=1$, and
\begin{equation}\label{AppB:eq:Fab}
  P(a<X\leq b) = F(b)-F(a) .
\end{equation}
For a continuous variable it does not matter whether the endpoints are
included, since single points have zero probability.

\subsection{Two examples}
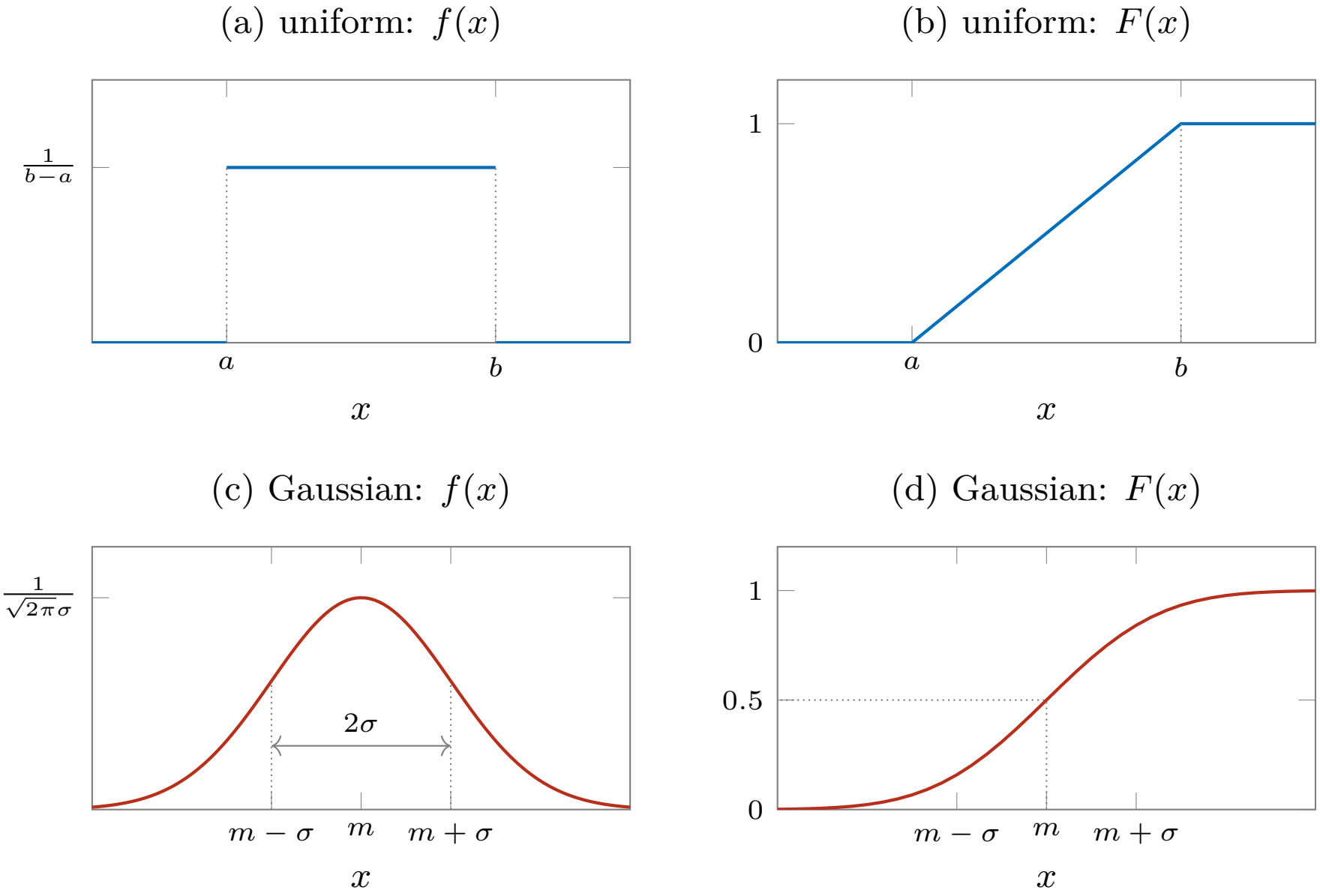
\begin{figure}[t]
\centering
\begin{tikzpicture}
\begin{groupplot}[
    group style={group size=2 by 2, horizontal sep=1.3cm,
      vertical sep=1.8cm},
    width=0.5\linewidth, height=3.9cm,
    every axis label/.style={font=\small}, ticklabel style={font=\scriptsize},
    title style={font=\small},
    axis line style={gray}, tick style={gray}, xlabel={$x$}]
  \nextgroupplot[title={(a) uniform: $f(x)$}, xmin=0, xmax=4, ymin=0,
      ymax=0.75, xtick={1,3}, xticklabels={$a$,$b$}, ytick={0.5},
      yticklabels={$\frac{1}{b-a}$}]
    \addplot[NavyBlue, thick] coordinates {(0,0) (1,0)};
    \addplot[NavyBlue, thick] coordinates {(1,0.5) (3,0.5)};
    \addplot[NavyBlue, thick] coordinates {(3,0) (4,0)};
    \addplot[gray, densely dotted] coordinates {(1,0) (1,0.5)};
    \addplot[gray, densely dotted] coordinates {(3,0) (3,0.5)};
  \nextgroupplot[title={(b) uniform: $F(x)$}, xmin=0, xmax=4, ymin=0,
      ymax=1.2, xtick={1,3}, xticklabels={$a$,$b$}, ytick={0,1}]
    \addplot[NavyBlue, thick] coordinates {(0,0) (1,0) (3,1) (4,1)};
    \addplot[gray, densely dotted] coordinates {(3,0) (3,1)};
  \nextgroupplot[title={(c) Gaussian: $f(x)$}, xmin=-4.5, xmax=4.5, ymin=0,
      ymax=0.33, xtick={-1.5,0,1.5}, xticklabels={$m-\sigma$,$m$,$m+\sigma$},
      ytick={0.26596}, yticklabels={$\frac{1}{\sqrt{2\pi}\sigma}$}]
    \addplot[BrickRed, thick, domain=-4.5:4.5, samples=121]
      {exp(-x^2/4.5)/(1.5*sqrt(2*pi))};
    \addplot[gray, densely dotted] coordinates {(-1.5,0) (-1.5,0.16131)};
    \addplot[gray, densely dotted] coordinates {(1.5,0) (1.5,0.16131)};
    \draw[<->, gray] (axis cs:-1.5,0.08) -- (axis cs:1.5,0.08)
      node[midway, above, font=\scriptsize, text=black] {$2\sigma$};
  \nextgroupplot[title={(d) Gaussian: $F(x)$}, xmin=-4.5, xmax=4.5, ymin=0,
      ymax=1.2, xtick={-1.5,0,1.5}, xticklabels={$m-\sigma$,$m$,$m+\sigma$},
      ytick={0,0.5,1}]
    \addplot[BrickRed, thick] coordinates {
      (-4.50,0.0013) (-4.25,0.0023) (-4.00,0.0038) (-3.75,0.0062)
      (-3.50,0.0098) (-3.25,0.0151) (-3.00,0.0228) (-2.75,0.0334)
      (-2.50,0.0478) (-2.25,0.0668) (-2.00,0.0912) (-1.75,0.1217)
      (-1.50,0.1587) (-1.25,0.2023) (-1.00,0.2525) (-0.75,0.3085)
      (-0.50,0.3694) (-0.25,0.4338) (0.00,0.5000) (0.25,0.5662)
      (0.50,0.6306) (0.75,0.6915) (1.00,0.7475) (1.25,0.7977)
      (1.50,0.8413) (1.75,0.8783) (2.00,0.9088) (2.25,0.9332)
      (2.50,0.9522) (2.75,0.9666) (3.00,0.9772) (3.25,0.9849)
      (3.50,0.9902) (3.75,0.9938) (4.00,0.9962) (4.25,0.9977)
      (4.50,0.9987)};
    \addplot[gray, densely dotted] coordinates {(0,0) (0,0.5) (-4.5,0.5)};
\end{groupplot}
\end{tikzpicture}
\caption{Probability density (left) and cumulative distribution function
(right) of the uniform distribution on $[a,b]$, \eqref{AppB:eq:uniform}, and
of the Gaussian distribution, \eqref{AppB:eq:gauss}--\eqref{AppB:eq:gaussF}.
The inflection points of the Gaussian are at $m\pm\sigma$; its CDF equals
$\frac12$ at $x=m$, and $0.841$ at $x=m+\sigma$.}
\label{AppB:fig:uniform-gauss}
\end{figure}

\origpage{7}
\paragraph{The uniform distribution.}
A variable that is equally likely to lie anywhere in $[a,b]$ has
\begin{equation}\label{AppB:eq:uniform}
  f(x) = \begin{cases}\dfrac{1}{b-a} , & a\leq x\leq b ,\\[1ex]
  0 , & x<a , \ x>b ,\end{cases} \qquad
  F(x) = \begin{cases}0 , & x<a ,\\[0.5ex] \dfrac{x-a}{b-a} , & a\leq x\leq b ,\\[1ex]
  1 , & x>b\end{cases}
\end{equation}
(\cref{AppB:fig:uniform-gauss}a,b).

\paragraph{The Gaussian distribution.}
The Gaussian or normal distribution is
\begin{equation}\label{AppB:eq:gauss}
  f(x) = \frac{1}{\sqrt{2\pi}\,\sigma}\,\exp\Bigl[-\frac{(x-m)^2}{2\sigma^2}
  \Bigr] , \qquad \sigma>0
\end{equation}
(\cref{AppB:fig:uniform-gauss}c). It is symmetric about $x=m$, where it has
the maximum value $1/(\sqrt{2\pi}\,\sigma)$, and its inflection points are $m\pm
\sigma$, a distance $2\sigma$ apart. Its CDF is
\begin{equation}\label{AppB:eq:gaussF}
  F(x) = \frac{1}{\sqrt{2\pi}\,\sigma}\int_{-\infty}^x\exp\Bigl[-\frac{(x'-m)^2}
  {2\sigma^2}\Bigr]\dd x' = \frac12\Bigl[1+\operatorname{erf}\Bigl(\frac{x-m}{\sqrt2\,
  \sigma}\Bigr)\Bigr]
\end{equation}
(\cref{AppB:fig:uniform-gauss}d), where
\begin{equation}\label{AppB:eq:erf}
  \operatorname{erf}(z) \equiv \frac{2}{\sqrt\pi}\int_0^ze^{-t^2}\dd t
\end{equation}
is the \emph{error function}.
To obtain \eqref{AppB:eq:gaussF}, substitute $t=(x'-m)/(\sqrt2\,\sigma)$: $F(x)=
\pi^{-1/2}\int_{-\infty}^{z}e^{-t^2}\dd t$ with $z=(x-m)/(\sqrt2\,\sigma)$, and split
the integral at $t=0$, using $\int_{-\infty}^0e^{-t^2}\dd t=\sqrt\pi/2$.

\section{Expectation values and moments}\label{AppB:sec:moments}
\origpage{8}
The \emph{expectation value} of a function $u(X)$ of the random variable is
\begin{equation}\label{AppB:eq:E}
  E[u(X)] = \int_{-\infty}^\infty u(x)\,f(x)\,\dd x ,
\end{equation}
assuming that the integral is finite. By definition it is linear:
\begin{equation}\label{AppB:eq:Elin}
  E[\alpha u(X)+\beta v(X)] = \alpha E[u(X)]+\beta E[v(X)] .
\end{equation}
For a discrete variable, $E[u(X)]=\sum_nu(n)\,p(n)$. In the lectures we also
write $\langle u(X)\rangle$ for $E[u(X)]$.

The $n$-th \emph{moment} of a random variable $X$ is
\begin{equation}\label{AppB:eq:alpha}
  \alpha_n \equiv E[X^n] = \int_{-\infty}^\infty x^nf(x)\,\dd x ,
\end{equation}
and the $n$-th \emph{central moment} of $X$ (about the mean $\alpha_1$) is
\begin{equation}\label{AppB:eq:mn}
  m_n \equiv E\bigl[(X-\alpha_1)^n\bigr] = \int_{-\infty}^\infty(x-\alpha_1)^n
  f(x)\,\dd x .
\end{equation}
The most commonly used are the \emph{mean} $\mu$ and the \emph{variance}
$\sigma^2$:
\begin{equation}\label{AppB:eq:meanvar}
  \mu\equiv\alpha_1 , \qquad \sigma^2 = V[X] \equiv m_2 = \alpha_2-\mu^2 .
\end{equation}
The last equality follows from linearity: $E[(X-\mu)^2]=E[X^2]-2\mu E[X]+\mu^2=
\alpha_2-\mu^2$. The \emph{standard deviation} $\sigma=\sqrt{V[X]}$ measures
the spread of the values of $X$ about the mean. Note that
\begin{equation}\label{AppB:eq:Vlin}
  V[cX+k] = c^2\,V[X] ,
\end{equation}
because $E[cX+k]=c\mu+k$, so that $V[cX+k]=E[(cX-c\mu)^2]=c^2V[X]$: a shift does
not change the spread, and a change of scale multiplies $\sigma$ by $|c|$.

\begin{remark}[What $\sigma$ means]
The Chebyshev inequality,
\begin{equation}\label{AppB:eq:chebyshev}
  P\bigl(|X-\mu|\geq k\sigma\bigr) \leq \frac{1}{k^2} ,
\end{equation}
holds for every distribution with finite variance, because
\begin{equation*}
  \sigma^2 = \int(x-\mu)^2f(x)\,\dd x \geq \int_{|x-\mu|\geq k\sigma}k^2\sigma^2f(x)\,\dd x =
  k^2\sigma^2P\bigl(|X-\mu|\geq k\sigma\bigr) .
\end{equation*}
Values many standard deviations away from the mean are rare. For a Gaussian
they are much rarer than the bound: $P(|X-m|\leq\sigma)=\operatorname{erf}(1/
\sqrt2)=0.683$ and $P(|X-m|\leq2\sigma)=0.954$.
\end{remark}

\origpage{9}
\paragraph{Examples.}
For the uniform distribution \eqref{AppB:eq:uniform},
\begin{equation}\label{AppB:eq:uniform-mv}
  \mu = E[X] = \frac{1}{b-a}\int_a^bx\,\dd x = \frac{a+b}{2} , \qquad
  \sigma^2 = \frac{1}{b-a}\int_a^b\Bigl(x-\frac{a+b}{2}\Bigr)^2\dd x =
  \frac{(b-a)^2}{12} .
\end{equation}
For the Gaussian distribution \eqref{AppB:eq:gauss}, the substitution $x=m+\sigma
t$ gives
\begin{equation}\label{AppB:eq:gauss-mv}
  \mu = m , \qquad E\bigl[(X-m)^2\bigr] = \frac{\sigma^2}{\sqrt{2\pi}}\int_{-\infty}
  ^\infty t^2e^{-t^2/2}\,\dd t = \sigma^2 ,
\end{equation}
because $f$ is symmetric about $m$ and $\int t^2e^{-t^2/2}\dd t=\sqrt{2\pi}$.
So the parameters $m$ and $\sigma$ of the Gaussian are its mean and its
standard deviation. For the sum of two dice, \eqref{AppB:eq:sumdist} gives
$\mu=7$ and $\sigma^2=35/6$ (\cref{AppB:ex:dice2}).

\section{The characteristic function}\label{AppB:sec:charfun}
The \emph{characteristic function} $\phi(u)$ associated to the pdf $f(x)$ is
\begin{equation}\label{AppB:eq:phi}
  \phi(u) = E\bigl[e^{iuX}\bigr] = \int_{-\infty}^\infty e^{iux}f(x)\,\dd x ,
  \qquad u\in\R .
\end{equation}
It is the Fourier transform of $f$, and it exists for every distribution,
because $|e^{iux}|=1$; moreover $\phi(0)=1$ and $|\phi(u)|\leq1$. (Lecture~12
writes $s$ for $u$.) The function $\phi$ uniquely determines $f$, and vice
versa, through the Fourier inversion
\begin{equation}\label{AppB:eq:inversion}
  f(x) = \frac{1}{2\pi}\int_{-\infty}^\infty e^{-iux}\,\phi(u)\,\dd u .
\end{equation}
It is easy to see that
\begin{equation}\label{AppB:eq:moments-phi}
  \alpha_n = \int_{-\infty}^\infty x^nf(x)\,\dd x = \Bigl(\frac1i\Bigr)^n\,
  \frac{\dd^n\phi}{\dd u^n}\Big|_{u=0} :
\end{equation}
differentiating \eqref{AppB:eq:phi} $n$ times under the integral sign gives
\begin{equation*}
  \frac{\dd^n\phi}{\dd u^n} = \int_{-\infty}^\infty(ix)^ne^{iux}f(x)\,\dd x ,
\end{equation*}
which equals $i^n\alpha_n$ at $u=0$.
Equivalently, when the moments exist and the series converges,
$\phi(u)=\sum_n\alpha_n(iu)^n/n!$: the characteristic function generates the
moments.

\begin{example}
For the Gaussian \eqref{AppB:eq:gauss}, completing the square in the exponent
gives
\begin{equation}\label{AppB:eq:phigauss}
  \phi(u) = \exp\Bigl(imu-\frac{\sigma^2u^2}{2}\Bigr) ,
\end{equation}
again a Gaussian, now in $u$, with width $1/\sigma$: a narrow distribution has a
broad characteristic function, and vice versa. From \eqref{AppB:eq:moments-phi},
$\alpha_1=\phi'(0)/i=m$ and $\alpha_2=-\phi''(0)=m^2+\sigma^2$, in agreement with
\eqref{AppB:eq:gauss-mv}. For the uniform distribution \eqref{AppB:eq:uniform},
\begin{equation}\label{AppB:eq:phiuniform}
  \phi(u) = \frac{e^{iub}-e^{iua}}{iu(b-a)} .
\end{equation}
\end{example}

\section{Two random variables}\label{AppB:sec:two}
\origpage{10}
Two random variables $X$ and $Y$ are described by a \emph{joint pdf}
$f(x,y)$:
\begin{equation}\label{AppB:eq:joint}
  P\bigl(x\leq X\leq x+\dd x\ \text{and}\ y\leq Y\leq y+\dd y\bigr) = f(x,y)\,\dd x\,
  \dd y , \qquad \iint f(x,y)\,\dd x\,\dd y = 1 .
\end{equation}
The distributions of $X$ and of $Y$ alone are the \emph{marginal
distributions}
\begin{equation}\label{AppB:eq:marginal}
  f_1(x) = \int_{-\infty}^\infty f(x,y)\,\dd y , \qquad
  f_2(y) = \int_{-\infty}^\infty f(x,y)\,\dd x .
\end{equation}
The variables are \emph{independent} if
\begin{equation}\label{AppB:eq:indep-rv}
  f(x,y) = f_1(x)\,f_2(y) ,
\end{equation}
which is \eqref{AppB:eq:indep} for the events \enquote{$X$ lies in $[x,x+\dd x]$}
and \enquote{$Y$ lies in $[y,y+\dd y]$}. The \emph{conditional pdf} of $Y$ for a
fixed value $x$ of $X$ with $f_1(x)\neq0$ is
\begin{equation}\label{AppB:eq:f3}
  f_3(y|x) = \frac{f(x,y)}{f_1(x)} ,
\end{equation}
and, similarly,
\begin{equation}\label{AppB:eq:f4}
  f_4(x|y) = \frac{f(x,y)}{f_2(y)} .
\end{equation}
From Bayes' theorem, or directly, since both sides equal $f(x,y)$,
\begin{equation}\label{AppB:eq:bayes-pdf}
  f_3(y|x)\,f_1(x) = f_4(x|y)\,f_2(y) .
\end{equation}

\paragraph{Means and covariance.}
The mean of $X$ is
\begin{equation}\label{AppB:eq:mux}
  \mu_x = \int_{-\infty}^\infty\int_{-\infty}^\infty x\,f(x,y)\,\dd x\,\dd y =
  \int_{-\infty}^\infty x\,f_1(x)\,\dd x ,
\end{equation}
and the same for $\mu_y$. The \emph{covariance} of $X$ and $Y$ is
\begin{equation}\label{AppB:eq:cov}
  \operatorname{cov}[X,Y] = E\bigl[(X-\mu_x)(Y-\mu_y)\bigr] = E[XY]-\mu_x\mu_y =
  \langle XY\rangle-\langle X\rangle\langle Y\rangle ,
\end{equation}
where the second form follows by expanding the product and using linearity.
It is positive if $X$ and $Y$ tend to be above (or below) their means
together, and negative if one tends to be above when the other is below.
Its normalized version, the \emph{correlation coefficient}
\begin{equation}\label{AppB:eq:rho}
  \rho = \frac{\operatorname{cov}[X,Y]}{\sigma_x\sigma_y} , \qquad -1\leq\rho\leq1 ,
\end{equation}
is bounded by the Schwarz inequality of Appendix~A: $E[UV]$ is a scalar
product for real functions $U$, $V$ of the random variables, and $\rho$ is the
cosine of the angle between $U=X-\mu_x$ and $V=Y-\mu_y$. The value $|\rho|=1$ is
reached when $Y-\mu_y$ is proportional to $X-\mu_x$.

If $X$ and $Y$ are independent, $E[XY]=\iint xy\,f_1(x)f_2(y)\,\dd x\,\dd y=\mu_x\mu_y$,
so their covariance vanishes. The converse is false: uncorrelated
variables can be strongly dependent (\cref{AppB:ex:uncorr}). From
\eqref{AppB:eq:cov},
\begin{equation}\label{AppB:eq:Vsum}
  V[X+Y] = V[X]+V[Y]+2\operatorname{cov}[X,Y] ,
\end{equation}
so the variances of independent variables add. For two dice, each with
variance $35/12$, this gives the variance $35/6$ of the sum. Moreover, for
independent variables $E[e^{iu(X+Y)}]=E[e^{iuX}]\,E[e^{iuY}]$: the characteristic
function of a sum of independent variables is the product of their
characteristic functions, a fact used in Lecture~12.

\begin{remark}[Further reading]
Feller's books \citep{Feller1968,Feller1971} are the classic introduction to
probability theory; \citep{PapoulisPillai2002} is oriented toward physics
and engineering.
\end{remark}

\section{Exercises}\label{AppB:sec:exercises}
\ifsolutions
Solutions are given in \cref{AppB:sec:solutions}.
\fi

\begin{exercise}[Three events]\label{AppB:ex:three}
Show that
\begin{multline*}
  P(A\cup B\cup C) = P(A)+P(B)+P(C)\\
  -P(A\cap B)-P(A\cap C)-P(B\cap C)+P(A\cap B\cap C) ,
\end{multline*}
and check it for one die with $A=\{1,2,3\}$, $B=\{2,4,6\}$, $C=\{3,6\}$.
\end{exercise}

\begin{exercise}[Two dice]\label{AppB:ex:dice2}
Let $X=n_1+n_2$ be the sum of the numbers shown by two fair dice.
\begin{enumerate}[label=(\alph*)]
\item Derive \eqref{AppB:eq:sumdist}.
\item Find $P(X\geq10)$, and the probability that die \#1 shows 6 given
  that $X=10$.
\item Find the mean and the variance of $X$, directly from
  \eqref{AppB:eq:sumdist} and from \eqref{AppB:eq:Vsum}.
\end{enumerate}
\end{exercise}

\begin{exercise}[The Monty Hall problem]\label{AppB:ex:monty}
A prize is behind one of three closed doors, with equal probabilities. You
choose door~1. The host, who knows where the prize is, opens one of the two
other doors, never the one with the prize, and chooses at random if he
can choose. He opens door~3. Use Bayes' theorem to compute the probability
that the prize is behind door~2. Should you switch?
\end{exercise}

\begin{exercise}[The exponential distribution]\label{AppB:ex:exp}
Let $f(x)=\lambda e^{-\lambda x}$ for $x\geq0$ and $f(x)=0$ for $x<0$, with $\lambda>0$.
This is the distribution of the waiting time for a random event of rate
$\lambda$, such as a radioactive decay or a photodetection.
\begin{enumerate}[label=(\alph*)]
\item Find $F(x)$, the mean, the variance and $\phi(u)$.
\item Show that $P(X>s+t\,|\,X>s)=P(X>t)$: having waited for a time $s$ does
  not change the distribution of the remaining waiting time.
\end{enumerate}
\end{exercise}

\begin{exercise}[The Gaussian distribution]\label{AppB:ex:gauss}
\begin{enumerate}[label=(\alph*)]
\item Show that \eqref{AppB:eq:gauss} is normalized, and derive
  \eqref{AppB:eq:phigauss}.
\item Use \eqref{AppB:eq:phigauss} with $m=0$ to find all the moments; in
  particular, show that $m_3=0$ and $m_4=3\sigma^4$.
\item Compare $P(|X-m|\geq k\sigma)$ for $k=1,2$ with the Chebyshev bound
  \eqref{AppB:eq:chebyshev}.
\end{enumerate}
\end{exercise}

\begin{exercise}[The Poisson distribution]\label{AppB:ex:poisson}
Let $p(n)=e^{-\lambda}\lambda^n/n!$, $n=0,1,2,\dots$, with $\lambda>0$. Show that
$\sum_np(n)=1$, that $\phi(u)=\exp[\lambda(e^{iu}-1)]$, and that the mean and the
variance are both equal to $\lambda$. (This is the photon-number distribution of
a coherent state $|\alpha\rangle$, with $\lambda=|\alpha|^2$; see Lectures~16--17.)
\end{exercise}

\begin{exercise}[Uncorrelated but dependent]\label{AppB:ex:uncorr}
Let $X$ be uniformly distributed in $[-1,1]$ and $Y=X^2$. Show that
$\operatorname{cov}[X,Y]=0$, although $Y$ is completely determined by $X$.
Show explicitly that $X$ and $Y$ are not independent.
\end{exercise}

\begin{exercise}[The bivariate Gaussian]\label{AppB:ex:bivariate}
Let
\begin{equation*}
  f(x,y) = \frac{1}{2\pi\sigma_1\sigma_2\sqrt{1-\rho^2}}\exp\biggl\{-\frac{1}{2(1-
  \rho^2)}\Bigl[\frac{x^2}{\sigma_1^2}-\frac{2\rho xy}{\sigma_1\sigma_2}+\frac{y^2}
  {\sigma_2^2}\Bigr]\biggr\} ,
\end{equation*}
with $\sigma_1,\sigma_2>0$ and $-1<\rho<1$.
\begin{enumerate}[label=(\alph*)]
\item Show that the marginals are Gaussians with zero mean and variances
  $\sigma_1^2$ and $\sigma_2^2$.
\item Show that the conditional pdf $f_3(y|x)$ is a Gaussian with mean
  $\rho\sigma_2x/\sigma_1$ and variance $\sigma_2^2(1-\rho^2)$.
\item Show that $\operatorname{cov}[X,Y]=\rho\sigma_1\sigma_2$, so that $\rho$ is the
  correlation coefficient, and that $X$ and $Y$ are independent if and only if
  $\rho=0$.
\end{enumerate}
\end{exercise}

\ifsolutions
\section{Solutions to the exercises}\label{AppB:sec:solutions}

\paragraph{Exercise~\ref*{AppB:ex:three}.}
Apply \eqref{AppB:eq:union} to $A\cup(B\cup C)$, then to $B\cup C$ and to $(A\cap B)
\cup(A\cap C)$, whose intersection is $A\cap B\cap C$. For the die, $A\cup B\cup C=
\{1,2,3,4,6\}$, so the left-hand side is $5/6$; on the right, $\frac36+\frac36+
\frac26-\frac16-\frac16-\frac16+0=\frac56$, since $A\cap B=\{2\}$, $A\cap C=\{3\}$, $B\cap
C=\{6\}$ and $A\cap B\cap C=\emptyset$.

\paragraph{Exercise~\ref*{AppB:ex:dice2}.}
(a)~For $2\leq n\leq7$ the pairs with $n_1+n_2=n$ are $(1,n-1),\dots,(n-1,1)$, that
is, $n-1$ pairs; for $7\leq n\leq12$ they are $(n-6,6),\dots,(6,n-6)$, that is,
$13-n$ pairs. Both counts equal $6-|n-7|$, and each pair has probability
$1/36$.
(b)~$P(X\geq10)=(3+2+1)/36=1/6$. Of the three outcomes with $X=10$, namely
$(4,6)$, $(5,5)$, $(6,4)$, only one has $n_1=6$, so the conditional
probability is $(1/36)/(3/36)=1/3$.
(c)~By symmetry about $n=7$, $\mu=7$. Directly, $\sigma^2=\sum_n(n-7)^2(6-|n-7|)/36=
2(25\cdot1+16\cdot2+9\cdot3+4\cdot4+1\cdot5)/36=210/36=35/6$. A single die has
$\mu=7/2$ and $\sigma^2=91/6-49/4=35/12$, and the two dice are independent, so
\eqref{AppB:eq:Vsum} gives $2\cdot35/12=35/6$.

\paragraph{Exercise~\ref*{AppB:ex:monty}.}
Let $C_k$ be \enquote{the prize is behind door $k$}, with $P(C_k)=1/3$, and
$H_3$ \enquote{the host opens door 3}. Then $P(H_3|C_1)=1/2$ (he can open 2 or
3), $P(H_3|C_2)=1$ (he must open 3), $P(H_3|C_3)=0$. By \eqref{AppB:eq:total},
$P(H_3)=\frac13(\frac12+1+0)=\frac12$, and by Bayes' theorem
\begin{equation*}
  P(C_2|H_3) = \frac{P(H_3|C_2)P(C_2)}{P(H_3)} = \frac{1\cdot\frac13}{\frac12}
  = \frac23 , \qquad P(C_1|H_3) = \frac{\frac12\cdot\frac13}{\frac12} = \frac13 .
\end{equation*}
You should switch: the host's choice carries information, because he
is not allowed to open the door with the prize. (A simulation with
$2\times10^5$ games gives $0.666$.)

\paragraph{Exercise~\ref*{AppB:ex:exp}.}
(a)~$F(x)=1-e^{-\lambda x}$ for $x\geq0$; $\mu=\int_0^\infty x\lambda e^{-\lambda x}\dd x=
1/\lambda$, $\alpha_2=2/\lambda^2$, so $\sigma^2=1/\lambda^2$; $\phi(u)=\int_0^\infty\lambda e^{-(\lambda-iu)x}
\dd x=\lambda/(\lambda-iu)$, which gives again $\alpha_1=\phi'(0)/i=1/\lambda$.
(b)~$P(X>t)=1-F(t)=e^{-\lambda t}$, and $P(X>s+t\,|\,X>s)=P(X>s+t)/P(X>s)=
e^{-\lambda(s+t)}/e^{-\lambda s}=e^{-\lambda t}$, since the event $X>s+t$ is contained in
$X>s$.

\paragraph{Exercise~\ref*{AppB:ex:gauss}.}
(a)~With $t=(x-m)/\sigma$, $\int f\,\dd x=(2\pi)^{-1/2}\int e^{-t^2/2}\dd t=1$. For
$\phi$, write $iux-(x-m)^2/(2\sigma^2)=-[x-m-i\sigma^2u]^2/(2\sigma^2)+imu-\sigma^2u^2/2$; the
Gaussian integral over the shifted variable equals $\sqrt{2\pi}\,\sigma$
(the shift of the contour into the complex plane is allowed because the
integrand decays fast).
(b)~For $m=0$, $\phi(u)=e^{-\sigma^2u^2/2}=\sum_k(-\sigma^2u^2/2)^k/k!$. Comparing with
$\phi(u)=\sum_n\alpha_n(iu)^n/n!$, the odd moments vanish and $\alpha_{2k}=(2k)!\,
\sigma^{2k}/(2^kk!)$, that is, $\sigma^2,3\sigma^4,15\sigma^6,\dots$. Since $m=0$, these are
the central moments: $m_3=0$ and $m_4=3\sigma^4$.
(c)~$P(|X-m|\geq\sigma)=1-\operatorname{erf}(1/\sqrt2)=0.317$ and
$P(|X-m|\geq2\sigma)=1-\operatorname{erf}(\sqrt2)=0.046$, whereas the Chebyshev
bounds are $1$ and $1/4$.

\paragraph{Exercise~\ref*{AppB:ex:poisson}.}
Using the exponential series,
\begin{equation*}
  \sum_np(n) = e^{-\lambda}\sum_n\frac{\lambda^n}{n!} = e^{-\lambda}e^\lambda = 1 , \qquad
  \phi(u) = e^{-\lambda}\sum_n\frac{(\lambda e^{iu})^n}{n!} = \exp\bigl[\lambda(e^{iu}-1)\bigr] .
\end{equation*}
Then $\phi'(u)=i\lambda e^{iu}\phi(u)$ gives $\alpha_1=\lambda$, and $\phi''(0)=-\lambda-\lambda^2$
gives $\alpha_2=\lambda+\lambda^2$, so that $\sigma^2=\alpha_2-\alpha_1^2=\lambda$.

\paragraph{Exercise~\ref*{AppB:ex:uncorr}.}
$E[X]=0$ and $E[XY]=E[X^3]=\frac12\int_{-1}^1x^3\,\dd x=0$, so $\operatorname{cov}[X,Y]
=0$. But the events $A=\{|X|<\frac12\}$ and $B=\{Y>\frac14\}$ are incompatible,
since $|X|<\frac12$ implies $Y<\frac14$: $P(A\cap B)=0$, whereas $P(A)=P(B)=\frac12$,
so $P(A\cap B)\neq P(A)P(B)$. The covariance detects only linear relations
between the variables, and $Y=X^2$ has no linear part.

\paragraph{Exercise~\ref*{AppB:ex:bivariate}.}
(a), (b)~Completing the square in $y$,
\begin{equation*}
  \frac{x^2}{\sigma_1^2}-\frac{2\rho xy}{\sigma_1\sigma_2}+\frac{y^2}{\sigma_2^2}
  = \frac{(y-\rho\sigma_2x/\sigma_1)^2}{\sigma_2^2}+(1-\rho^2)\frac{x^2}{\sigma_1^2} ,
\end{equation*}
so that
\begin{equation*}
  f(x,y) = \frac{e^{-x^2/(2\sigma_1^2)}}{\sqrt{2\pi}\,\sigma_1}\cdot
  \frac{1}{\sqrt{2\pi\sigma_2^2(1-\rho^2)}}\exp\Bigl[-\frac{(y-\rho\sigma_2x/\sigma_1)^2}
  {2\sigma_2^2(1-\rho^2)}\Bigr] .
\end{equation*}
The second factor integrates to one over $y$, so the first factor is
$f_1(x)$, and the second is $f_3(y|x)$ by \eqref{AppB:eq:f3}. By symmetry,
$f_2(y)$ is a Gaussian of variance $\sigma_2^2$.
(c)~$E[XY]=\int x\,f_1(x)\bigl[\int y\,f_3(y|x)\,\dd y\bigr]\dd x=\int x\,f_1(x)\,\rho
\sigma_2x/\sigma_1\,\dd x=\rho\sigma_1\sigma_2$. For $\rho=0$, $f(x,y)=f_1(x)f_2(y)$; for
$\rho\neq0$ the covariance does not vanish, so the variables are dependent.
For jointly Gaussian variables, uncorrelated implies independent; in
general it does not (\cref{AppB:ex:uncorr}).
\fi

%
%
%
\appendixchapter{3}{Commutator Identities}\label{AppC:chap}
\renewcommand{\origprefix}{C}    

\begin{lecturesummary}
Commutators are the working tool of operator algebra in quantum
mechanics: almost every calculation in the lectures, from normal ordering
to disentanglement formulas, reduces to the evaluation of commutators of
products and powers of operators. This appendix collects the identities
used throughout: the elementary properties of the commutator, the product
rule and its extension to products of $N$ operators, the commutator of two
products, and the commutator with a power of an operator, which simplifies
when the commutator commutes with that operator.
\end{lecturesummary}

\lecturetoc

\section{Elementary properties}\label{AppC:sec:elementary}
The \emph{commutator} of two operators is
\begin{equation}\label{AppC:eq:def}
  [\hat A,\hat B] = \hat A\hat B-\hat B\hat A .
\end{equation}
It vanishes if and only if the two operators commute, and it measures by
how much they fail to do so. Directly from the definition:
\begin{enumerate}[label=(\roman*)]
\item it is antisymmetric, $[\hat A,\hat B]=-[\hat B,\hat A]$, so that $[\hat A,\hat
  A]=0$;
\item it is linear in each argument, $[\hat A,\beta\hat B+\gamma\hat C]=\beta[\hat A,
  \hat B]+\gamma[\hat A,\hat C]$;
\item every operator commutes with the identity and with its own powers,
  $[\hat A,c\,\Id]=0$ and $[\hat A,\hat A^n]=0$, hence with every power series
  $f(\hat A)$;
\item its adjoint is $[\hat A,\hat B]^\dagger=(\hat A\hat B-\hat B\hat A)^\dagger=\hat
  B^\dagger\hat A^\dagger-\hat A^\dagger\hat B^\dagger=[\hat B^\dagger,\hat A^\dagger]$.
  Hence the commutator of two Hermitian operators is anti-Hermitian, and
  $i[\hat A,\hat B]$ is Hermitian, as in $[\hat x,\hat p]=i\hbar$;
\item three operators satisfy the \emph{Jacobi identity}
  \begin{equation}\label{AppC:eq:jacobi}
    \bigl[\hat A,[\hat B,\hat C]\bigr]+\bigl[\hat B,[\hat C,\hat A]\bigr]+
    \bigl[\hat C,[\hat A,\hat B]\bigr] = 0
  \end{equation}
  (\cref{AppC:ex:jacobi}).
\end{enumerate}
For operators on a finite-dimensional space, $\operatorname{Tr}[\hat A,\hat B]=0$,
because $\operatorname{Tr}(\hat A\hat B)=\operatorname{Tr}(\hat B\hat A)$. This is
why a commutator proportional to the identity, such as $[\ah,\ad]=\Id$, can
only be realized in an infinite-dimensional space (Appendix~A).

\section{The product rule}\label{AppC:sec:product}
\origpage{1}
The basic identity is
\begin{equation}\label{AppC:eq:ABC}
  [\hat A,\hat B\hat C] = [\hat A,\hat B]\,\hat C+\hat B\,[\hat A,\hat C] .
\end{equation}
To verify it, expand the right-hand side:
\begin{align*}
  [\hat A,\hat B]\,\hat C+\hat B\,[\hat A,\hat C]
  &= (\hat A\hat B-\hat B\hat A)\,\hat C+\hat B\,(\hat A\hat C-\hat C\hat A)\\
  &= \hat A(\hat B\hat C)-\hat B\hat A\hat C+\hat B\hat A\hat C-(\hat B\hat C)\hat A
   = [\hat A,\hat B\hat C] .
\end{align*}
The two middle terms cancel: inserting and removing $\hat B\hat A\hat C$ is the
whole trick. Identity \eqref{AppC:eq:ABC} is the \emph{product rule} of
differentiation, $\dd(bc)=(\dd b)\,c+b\,(\dd c)$, with the derivative replaced
by \enquote{taking the commutator with $\hat A$}, and with the order of the
factors preserved. By antisymmetry, the same rule applies to a product in
the first slot:
\begin{equation}\label{AppC:eq:ABC2}
  [\hat A\hat B,\hat C] = \hat A\,[\hat B,\hat C]+[\hat A,\hat C]\,\hat B .
\end{equation}
Indeed, $[\hat A\hat B,\hat C]=-[\hat C,\hat A\hat B]=-[\hat C,\hat A]\hat B-\hat A[\hat C,
\hat B]$ by \eqref{AppC:eq:ABC}, which is \eqref{AppC:eq:ABC2}.

\section{The commutator of two products}\label{AppC:sec:twoproducts}
To compute $[\hat A\hat B,\hat C\hat D]$, set
\begin{equation}\label{AppC:eq:greek}
  [\hat A\hat B,\hat C\hat D] \equiv [\alpha,\beta\gamma] , \qquad
  \alpha=\hat A\hat B , \quad \beta=\hat C , \quad \gamma=\hat D .
\end{equation}
By \eqref{AppC:eq:ABC},
\begin{align*}
  [\alpha,\beta\gamma] &= [\alpha,\beta]\,\gamma+\beta\,[\alpha,\gamma]
  = [\hat A\hat B,\hat C]\,\hat D+\hat C\,[\hat A\hat B,\hat D]\\
  &= -[\hat C,\hat A\hat B]\,\hat D-\hat C\,[\hat D,\hat A\hat B] .
\end{align*}
Each of the two remaining commutators has again the form $[\alpha,\beta\gamma]$,
now with $\alpha=\hat C$ (or $\hat D$), $\beta=\hat A$, $\gamma=\hat B$:
\begin{align*}
  [\hat C,\hat A\hat B] &= [\hat C,\hat A]\,\hat B+\hat A\,[\hat C,\hat B]
  = -[\hat A,\hat C]\,\hat B-\hat A\,[\hat B,\hat C] ,\\
  [\hat D,\hat A\hat B] &= [\hat D,\hat A]\,\hat B+\hat A\,[\hat D,\hat B]
  = -[\hat A,\hat D]\,\hat B-\hat A\,[\hat B,\hat D] .
\end{align*}
\origpage{2}
Then
\begin{equation}\label{AppC:eq:ABCD}
  [\hat A\hat B,\hat C\hat D] = [\hat A,\hat C]\,\hat B\hat D+\hat A\,[\hat B,\hat C]\,
  \hat D+\hat C\,[\hat A,\hat D]\,\hat B+\hat C\hat A\,[\hat B,\hat D] .
\end{equation}
Each of the four terms contains the commutator of one factor of the first
product with one factor of the second.

\paragraph{A shorter route, and a different-looking result.}
Applying \eqref{AppC:eq:ABC2} and then \eqref{AppC:eq:ABC} we get, in two lines,
\begin{align}
  [\hat A\hat B,\hat C\hat D] &= \hat A\,[\hat B,\hat C\hat D]+[\hat A,\hat C\hat D]\,
  \hat B \notag\\
  &= \hat A\,[\hat B,\hat C]\,\hat D+\hat A\hat C\,[\hat B,\hat D]+[\hat A,\hat C]\,\hat
  D\hat B+\hat C\,[\hat A,\hat D]\,\hat B . \label{AppC:eq:ABCD2}
\end{align}
This does not look like \eqref{AppC:eq:ABCD}: two terms have their factors in
a different order. The two forms are nevertheless equal, because
\begin{equation*}
  \hat A\hat C\,[\hat B,\hat D]-\hat C\hat A\,[\hat B,\hat D] = [\hat A,\hat C]\,[\hat B,
  \hat D] , \qquad [\hat A,\hat C]\,\hat D\hat B-[\hat A,\hat C]\,\hat B\hat D = -[\hat A,
  \hat C]\,[\hat B,\hat D] ,
\end{equation*}
and the two differences cancel. Commutator identities can often be written
in several equivalent forms; when two results disagree in appearance,
their difference should be reduced to commutators before concluding that
one of them is wrong.

\begin{example}\label{AppC:exm:a2ad2}
With $\hat A=\hat B=\ah$, $\hat C=\hat D=\ad$ and $[\ah,\ad]=\Id$,
\eqref{AppC:eq:ABCD} gives
\begin{equation}\label{AppC:eq:a2ad2}
  [\ah^2,(\ad)^2] = \ah\ad+\ah\ad+\ad\ah+\ad\ah = 4\,\ad\ah+2 = 4\hat n+2 ,
\end{equation}
where we used $\ah\ad=\ad\ah+1$ and $\hat n=\ad\ah$. The operators $\ah^2$ and
$(\ad)^2$ appear in the theory of squeezed light \citep{GerryKnight2005}.
\end{example}

\section{Products of \texorpdfstring{$N$}{N} operators}\label{AppC:sec:N}
Applying \eqref{AppC:eq:ABC} repeatedly, the commutator of $\hat A$ with a
product of $N$ operators is
\begin{equation}\label{AppC:eq:N}
\begin{split}
  [\hat A,\hat B_1\hat B_2\cdots\hat B_N] &= [\hat A,\hat B_1]\,\hat B_2\cdots\hat B_N
  +\hat B_1\,[\hat A,\hat B_2]\,\hat B_3\cdots\hat B_N+\cdots\\
  &\quad+\hat B_1\hat B_2\cdots\hat B_{N-1}\,[\hat A,\hat B_N]
  = \sum_{j=1}^N\hat B_1\cdots\hat B_{j-1}\,[\hat A,\hat B_j]\,\hat B_{j+1}\cdots\hat B_N .
\end{split}
\end{equation}
The commutator with $\hat A$ \emph{acts like a derivative}: each factor is
\enquote{differentiated} in turn, while the others stay in their places.
\begin{proof}
For $N=1$ there is nothing to prove, and $N=2$ is \eqref{AppC:eq:ABC}.
If \eqref{AppC:eq:N} holds for $N-1$ factors, write $\hat B_1\cdots\hat B_N=(\hat
B_1\cdots\hat B_{N-1})\,\hat B_N$ and apply \eqref{AppC:eq:ABC}:
\begin{equation*}
  [\hat A,\hat B_1\cdots\hat B_N] = [\hat A,\hat B_1\cdots\hat B_{N-1}]\,\hat B_N+
  \hat B_1\cdots\hat B_{N-1}\,[\hat A,\hat B_N] .
\end{equation*}
The first term gives, by hypothesis, the terms $j=1,\dots,N-1$ of the sum,
and the second term is the term $j=N$.
\end{proof}
This is the rule used in Lecture~3 to show that $\partial/\partial\ah=[\,\cdot\,,
\ad]$ and $\partial/\partial\ad=[\ah,\,\cdot\,]$ act on products of $\ah$ and $\ad$
like ordinary derivatives, with the order of the factors preserved.

\section{Powers of an operator}\label{AppC:sec:powers}
With $\hat B_1=\hat B_2=\dots=\hat B_N=\hat B$, \eqref{AppC:eq:N} implies
\begin{equation}\label{AppC:eq:BN}
\begin{split}
  [\hat A,\hat B^N] &= [\hat A,\hat B]\,\hat B^{N-1}+\hat B\,[\hat A,\hat B]\,\hat B^{N-2}+
  \cdots+\hat B^{N-1}[\hat A,\hat B]\\
  &= \sum_{j=0}^{N-1}\hat B^j\,[\hat A,\hat B]\,\hat B^{N-1-j} .
\end{split}
\end{equation}
If the commutator $[\hat A,\hat B]$ commutes with $\hat B$, it can be moved to
the left in every term, and all the $N$ terms become equal:
\begin{equation}\label{AppC:eq:BNsimple}
  \bigl[\hat B,[\hat A,\hat B]\bigr]=0 \quad\Longrightarrow\quad
  [\hat A,\hat B^N] = N\,[\hat A,\hat B]\,\hat B^{N-1} .
\end{equation}
This covers the most important case, a commutator that is a multiple of
the identity. For instance,
\begin{equation}\label{AppC:eq:examples}
  [\ah,(\ad)^N] = N(\ad)^{N-1} , \qquad [\ah^N,\ad] = N\ah^{N-1} , \qquad
  [\hat x,\hat p^N] = i\hbar N\,\hat p^{N-1} ,
\end{equation}
where the second identity follows from \eqref{AppC:eq:BNsimple} with $\hat A=-\ad$
and $\hat B=\ah$. Since \eqref{AppC:eq:BNsimple} is the rule $\dd(b^N)=Nb^{N-1}\dd
b$, it extends by linearity to every power series $f(\hat B)=\sum_Nc_N\hat B^N$:
\begin{equation}\label{AppC:eq:fB}
  \bigl[\hat B,[\hat A,\hat B]\bigr]=0 \quad\Longrightarrow\quad
  [\hat A,f(\hat B)] = [\hat A,\hat B]\,f'(\hat B) .
\end{equation}
Examples are $[\ah,f(\ad)]=f'(\ad)$, $[\hat p,V(\hat x)]=-i\hbar\,V'(\hat x)$, which
gives the force in the Heisenberg equation of motion $\dot{\hat p}=[\hat p,\hat
H]/(i\hbar)$, and $[\hat x,e^{-ia\hat p/\hbar}]=a\,e^{-ia\hat p/\hbar}$ (\cref{AppC:ex:transl}).

\begin{remark}[The condition matters]
If $[\hat B,[\hat A,\hat B]]\neq0$, only the general formula \eqref{AppC:eq:BN} can be
used. Take $\hat A=\ah$ and $\hat B=\hat n=\ad\ah$. Then $[\ah,\hat n]=\ah$, and
$[\hat n,\ah]=-\ah\neq0$. Formula \eqref{AppC:eq:BN} with $N=2$ gives the correct
result,
\begin{equation*}
  [\ah,\hat n^2] = \ah\,\hat n+\hat n\,\ah = (\hat n+1)\,\ah+\hat n\,\ah = (2\hat n+1)\,\ah ,
\end{equation*}
where we used $\ah\hat n=(\hat n+1)\ah$, whereas \eqref{AppC:eq:BNsimple} would
give $2\,\ah\hat n=(2\hat n+2)\,\ah$, which is wrong. The general rule for
functions of $\hat n$ is found in \cref{AppC:ex:fn}.
\end{remark}

\begin{remark}
Commutators of $\hat A$ with \emph{nested} commutators, $[\hat A,[\hat A,\hat B]]$
and so on, appear in the expansion of $e^{\hat A}\hat B\,e^{-\hat A}$ given by the
operator expansion theorem of Lecture~3. When $[\hat A,\hat B]$ commutes with
both $\hat A$ and $\hat B$, the expansion stops after the first commutator, and
the Baker--Campbell--Hausdorff formula takes its simplest form.
\end{remark}

\begin{remark}[Further reading]
The algebra of commutators and its use in quantum optics are treated in
\citep{Louisell1973}; \citep{Wilcox1967} develops the related techniques
for exponential operators.
\end{remark}

\section{Exercises}\label{AppC:sec:exercises}
\ifsolutions
Solutions are given in \cref{AppC:sec:solutions}.
\fi

\begin{exercise}[Jacobi identity and adjoints]\label{AppC:ex:jacobi}
Prove the Jacobi identity \eqref{AppC:eq:jacobi}, and show that $i[\hat A,\hat
B]$ is Hermitian if $\hat A$ and $\hat B$ are Hermitian.
\end{exercise}

\begin{exercise}[Anticommutators]\label{AppC:ex:anti}
With the \emph{anticommutator} $\{\hat A,\hat B\}=\hat A\hat B+\hat B\hat A$, show that
\begin{equation*}
  [\hat A,\hat B\hat C] = \{\hat A,\hat B\}\,\hat C-\hat B\,\{\hat A,\hat C\} , \qquad
  [\hat A\hat B,\hat C] = \hat A\,\{\hat B,\hat C\}-\{\hat A,\hat C\}\,\hat B .
\end{equation*}
These forms are useful for fermionic operators, which obey anticommutation
relations.
\end{exercise}

\begin{exercise}[Squeezing operators]\label{AppC:ex:a2ad2}
Compute $[\ah^2,(\ad)^2]$ by bringing $\ah^2(\ad)^2$ into normal order, and
compare with \eqref{AppC:eq:a2ad2}. Then compute $[\ah^2,\hat n]$ and $[(\ad)^2,
\hat n]$.
\end{exercise}

\begin{exercise}[Functions of the number operator]\label{AppC:ex:fn}
\begin{enumerate}[label=(\alph*)]
\item Show that $\ah\,\hat n^N=(\hat n+1)^N\ah$ for $N=0,1,2,\dots$, and deduce that
  $[\ah,f(\hat n)]=\bigl[f(\hat n+1)-f(\hat n)\bigr]\,\ah$ for every power series
  $f$.
\item Check the result against the remark in \cref{AppC:sec:powers} for
  $f(\hat n)=\hat n^2$, and find $[\ad,f(\hat n)]$.
\end{enumerate}
\end{exercise}

\begin{exercise}[Inverse]\label{AppC:ex:inverse}
Show that $[\hat A,\hat B^{-1}]=-\hat B^{-1}[\hat A,\hat B]\,\hat B^{-1}$ if $\hat B$ is
invertible. Does \eqref{AppC:eq:BNsimple} hold for $N=-1$ when $[\hat B,[\hat A,\hat
B]]=0$?
\end{exercise}

\begin{exercise}[Translations]\label{AppC:ex:transl}
Let $[\hat x,\hat p]=i\hbar$ and $\hat T(a)=e^{-ia\hat p/\hbar}$, with $a$ real. Use
\eqref{AppC:eq:fB} to show that $[\hat x,\hat T(a)]=a\,\hat T(a)$, and deduce that if
$\hat x|x\rangle=x|x\rangle$, then $\hat T(a)|x\rangle$ is an eigenvector of $\hat x$
with eigenvalue $x+a$.
\end{exercise}

\ifsolutions
\section{Solutions to the exercises}\label{AppC:sec:solutions}

\paragraph{Exercise~\ref*{AppC:ex:jacobi}.}
Expanding, $[\hat A,[\hat B,\hat C]]=\hat A\hat B\hat C-\hat A\hat C\hat B-\hat B\hat C\hat A+
\hat C\hat B\hat A$, and the other two double commutators follow by the cyclic
permutations $\hat A\to\hat B\to\hat C\to\hat A$. Each of the six products of three
different operators then appears twice, with opposite signs, so the sum
vanishes. For Hermitian $\hat A$, $\hat B$, property (iv) of
\cref{AppC:sec:elementary} gives $(i[\hat A,\hat B])^\dagger=-i[\hat B,\hat A]=
i[\hat A,\hat B]$.

\paragraph{Exercise~\ref*{AppC:ex:anti}.}
$\{\hat A,\hat B\}\hat C-\hat B\{\hat A,\hat C\}=\hat A\hat B\hat C+\hat B\hat A\hat C-\hat B\hat A
\hat C-\hat B\hat C\hat A=[\hat A,\hat B\hat C]$. Similarly, $\hat A\{\hat B,\hat C\}-\{\hat A,
\hat C\}\hat B=\hat A\hat B\hat C+\hat A\hat C\hat B-\hat A\hat C\hat B-\hat C\hat A\hat B=[\hat A\hat
B,\hat C]$.

\paragraph{Exercise~\ref*{AppC:ex:a2ad2}.}
Using $\ah\ad=\ad\ah+1$ twice, $\ah^2(\ad)^2=\ah(\ad\ah+1)\ad=\ah\ad\ah\ad+\ah\ad=(\ad
\ah+1)^2+\ad\ah+1=\hat n^2+3\hat n+2$, while $(\ad)^2\ah^2=\ad(\ah\ad-1)\ah=\hat n^2-
\hat n$. The difference is $4\hat n+2$, as in \eqref{AppC:eq:a2ad2}. From
\eqref{AppC:eq:ABC2}, $[\ah^2,\hat n]=\ah[\ah,\hat n]+[\ah,\hat n]\ah=2\ah^2$, and
taking the adjoint, $[(\ad)^2,\hat n]=-2(\ad)^2$.

\paragraph{Exercise~\ref*{AppC:ex:fn}.}
(a)~From $[\ah,\hat n]=\ah$ we have $\ah\hat n=(\hat n+1)\ah$, and by induction
$\ah\hat n^N=(\hat n+1)\ah\,\hat n^{N-1}=\dots=(\hat n+1)^N\ah$. By linearity, $\ah f(\hat
n)=f(\hat n+1)\ah$, so $[\ah,f(\hat n)]=[f(\hat n+1)-f(\hat n)]\ah$: the commutator
with $\ah$ acts on functions of $\hat n$ as a finite difference rather than as
a derivative.
(b)~For $f(\hat n)=\hat n^2$, $f(\hat n+1)-f(\hat n)=2\hat n+1$, in agreement with the
remark. Taking the adjoint of $\ah f(\hat n)=f(\hat n+1)\ah$ for real $f$ gives
$f(\hat n)\ad=\ad f(\hat n+1)$, so that $[\ad,f(\hat n)]=-\ad\,[f(\hat n+1)-f(\hat
n)]=-[f(\hat n)-f(\hat n-1)]\,\ad$.

\paragraph{Exercise~\ref*{AppC:ex:inverse}.}
$0=[\hat A,\Id]=[\hat A,\hat B\hat B^{-1}]=[\hat A,\hat B]\hat B^{-1}+\hat B[\hat A,\hat
B^{-1}]$; multiplying from the left by $\hat B^{-1}$ gives the result. If $[\hat
A,\hat B]$ commutes with $\hat B$, it also commutes with $\hat B^{-1}$, and
$[\hat A,\hat B^{-1}]=-[\hat A,\hat B]\,\hat B^{-2}$, which is \eqref{AppC:eq:BNsimple}
with $N=-1$.

\paragraph{Exercise~\ref*{AppC:ex:transl}.}
With $\hat B=\hat p$, $[\hat x,\hat p]=i\hbar$ commutes with $\hat p$, and
$f(\hat p)=e^{-ia\hat p/\hbar}$ has $f'(\hat p)=-(ia/\hbar)\,e^{-ia\hat p/\hbar}$. So
$[\hat x,\hat T(a)]=i\hbar\,(-ia/\hbar)\,\hat T(a)=a\,\hat T(a)$. Then $\hat x\,\hat T(a)|x
\rangle=\hat T(a)\,\hat x|x\rangle+a\,\hat T(a)|x\rangle=(x+a)\,\hat T(a)|x\rangle$: the
operator $\hat T(a)$ translates the position by $a$.
\fi

\backmatter
\bibliographystyle{unsrtnat}
\bibliography{references}

@book{Spivak2008,
  author    = {Michael Spivak},
  title     = {Calculus},
  edition   = {4th},
  publisher = {Publish or Perish},
  address   = {Houston, TX},
  year      = {2008},
  isbn      = {978-0-914098-91-1}
}

@book{Volterra1930,
  author    = {Vito Volterra},
  title     = {Theory of Functionals and of Integral and Integro-Differential Equations},
  note      = {Edited by L. Fantappi{\`e}, translated by M. Long.
               Reprinted by Dover, New York, 1959},
  publisher = {Blackie \& Son},
  address   = {London and Glasgow},
  year      = {1930}
}

@article{Gateaux1913,
  author  = {Ren{\'e} Gateaux},
  title   = {Sur les fonctionnelles continues et les fonctionnelles analytiques},
  journal = {Comptes Rendus de l'Acad{\'e}mie des Sciences de Paris},
  volume  = {157},
  pages   = {325--327},
  year    = {1913}
}

@article{Gateaux1919,
  author  = {Ren{\'e} Gateaux},
  title   = {Fonctions d'une infinit{\'e} de variables ind{\'e}pendantes},
  journal = {Bulletin de la Soci{\'e}t{\'e} Math{\'e}matique de France},
  volume  = {47},
  pages   = {70--96},
  year    = {1919}
}

@book{GelfandFomin1963,
  author    = {Izrail M. Gelfand and Sergei V. Fomin},
  title     = {Calculus of Variations},
  note      = {Revised English edition, translated and edited by R. A. Silverman.
               Reprinted by Dover, Mineola, NY, 2000},
  publisher = {Prentice-Hall},
  address   = {Englewood Cliffs, NJ},
  year      = {1963}
}

@book{ParrYang1989,
  author    = {Robert G. Parr and Weitao Yang},
  title     = {Density-Functional Theory of Atoms and Molecules},
  series    = {International Series of Monographs on Chemistry},
  number    = {16},
  publisher = {Oxford University Press},
  address   = {New York and Oxford},
  year      = {1989}
}

@book{EngelDreizler2011,
  author    = {Eberhard Engel and Reiner M. Dreizler},
  title     = {Density Functional Theory: An Advanced Course},
  series    = {Theoretical and Mathematical Physics},
  publisher = {Springer},
  address   = {Berlin and Heidelberg},
  year      = {2011},
  doi       = {10.1007/978-3-642-14090-7},
  note      = {See Appendix~A, ``Functionals and the Functional Derivative''}
}

@article{Capelle2006,
  author  = {Klaus Capelle},
  title   = {A Bird's-Eye View of Density-Functional Theory},
  journal = {Brazilian Journal of Physics},
  volume  = {36},
  number  = {4A},
  pages   = {1318--1343},
  year    = {2006},
  doi     = {10.1590/S0103-97332006000700035},
  eprint  = {cond-mat/0211443},
  archivePrefix = {arXiv}
}

@book{GreinerReinhardt1996,
  author    = {Walter Greiner and Joachim Reinhardt},
  title     = {Field Quantization},
  publisher = {Springer},
  address   = {Berlin and Heidelberg},
  year      = {1996},
  doi       = {10.1007/978-3-642-61485-9}
}

@book{Dirac1958,
  author    = {Paul A. M. Dirac},
  title     = {The Principles of Quantum Mechanics},
  edition   = {4th},
  publisher = {Clarendon Press},
  address   = {Oxford},
  year      = {1958}
}

@book{Lighthill1958,
  author    = {M. J. Lighthill},
  title     = {An Introduction to {F}ourier Analysis and Generalised Functions},
  publisher = {Cambridge University Press},
  address   = {Cambridge},
  year      = {1958}
}

@book{Schwartz1950,
  author    = {Laurent Schwartz},
  title     = {Th{\'e}orie des distributions},
  publisher = {Hermann},
  address   = {Paris},
  year      = {1950--1951},
  note      = {Two volumes}
}

@book{Coleman2019,
  author    = {Sidney Coleman},
  title     = {Quantum Field Theory: Lectures of {S}idney {C}oleman},
  note      = {Edited by B. G. Chen, D. Derbes, D. Griffiths, B. Hill,
               R. Sohn and Y.-S. Ting},
  publisher = {World Scientific},
  address   = {Singapore},
  year      = {2019},
  doi       = {10.1142/9371}
}

@book{BarnettRadmore1997,
  author    = {Stephen M. Barnett and Paul M. Radmore},
  title     = {Methods in Theoretical Quantum Optics},
  series    = {Oxford Series in Optical and Imaging Sciences},
  number    = {15},
  publisher = {Clarendon Press},
  address   = {Oxford},
  year      = {1997}
}

@book{CohenTannoudji1977,
  author    = {Claude Cohen-Tannoudji and Bernard Diu and Franck Lalo{\"e}},
  title     = {Quantum Mechanics},
  volume    = {1},
  publisher = {Wiley},
  address   = {New York},
  year      = {1977},
  note      = {Chapter~V: The one-dimensional harmonic oscillator}
}

@book{Louisell1973,
  author    = {William H. Louisell},
  title     = {Quantum Statistical Properties of Radiation},
  publisher = {Wiley},
  address   = {New York},
  year      = {1973}
}

@article{Glauber1963,
  author  = {Roy J. Glauber},
  title   = {Coherent and Incoherent States of the Radiation Field},
  journal = {Physical Review},
  volume  = {131},
  pages   = {2766--2788},
  year    = {1963},
  doi     = {10.1103/PhysRev.131.2766}
}

@book{MandelWolf1995,
  author    = {Leonard Mandel and Emil Wolf},
  title     = {Optical Coherence and Quantum Optics},
  publisher = {Cambridge University Press},
  address   = {Cambridge},
  year      = {1995}
}

@misc{DLMF,
  key          = {DLMF},
  title        = {{NIST} Digital Library of Mathematical Functions},
  howpublished = {\url{https://dlmf.nist.gov/}},
  year         = {2026},
  note         = {Edited by F. W. J. Olver et al. Chapter~18: Orthogonal
                  Polynomials; Mehler's formula is Eq.~(18.18.28)}
}

@article{Mehler1866,
  author  = {F. G. Mehler},
  title   = {Ueber die {E}ntwicklung einer {F}unction von beliebig vielen
             {V}ariablen nach {L}aplaceschen {F}unctionen h{\"o}herer
             {O}rdnung},
  journal = {Journal f{\"u}r die reine und angewandte Mathematik},
  volume  = {66},
  pages   = {161--176},
  year    = {1866}
}

@book{Jackson1999,
  author    = {John David Jackson},
  title     = {Classical Electrodynamics},
  edition   = {3rd},
  publisher = {Wiley},
  address   = {New York},
  year      = {1999}
}

@book{CohenTannoudjiPhotons1989,
  author    = {Claude Cohen-Tannoudji and Jacques Dupont-Roc and Gilbert Grynberg},
  title     = {Photons and Atoms: Introduction to Quantum Electrodynamics},
  publisher = {Wiley},
  address   = {New York},
  year      = {1989}
}

@book{Loudon2000,
  author    = {Rodney Loudon},
  title     = {The Quantum Theory of Light},
  edition   = {3rd},
  publisher = {Oxford University Press},
  address   = {Oxford},
  year      = {2000}
}

@article{Blow1990,
  author  = {K. J. Blow and Rodney Loudon and Simon J. D. Phoenix and T. J. Shepherd},
  title   = {Continuum fields in quantum optics},
  journal = {Physical Review A},
  volume  = {42},
  number  = {7},
  pages   = {4102--4114},
  year    = {1990},
  doi     = {10.1103/PhysRevA.42.4102}
}

@article{Wilcox1967,
  author  = {R. M. Wilcox},
  title   = {Exponential Operators and Parameter Differentiation in Quantum Physics},
  journal = {Journal of Mathematical Physics},
  volume  = {8},
  number  = {4},
  pages   = {962--982},
  year    = {1967},
  doi     = {10.1063/1.1705306}
}

@article{AgarwalWolf1970,
  author  = {G. S. Agarwal and E. Wolf},
  title   = {Calculus for Functions of Noncommuting Operators and General
             Phase-Space Methods in Quantum Mechanics. {I}. {M}apping Theorems
             and Ordering of Functions of Noncommuting Operators},
  journal = {Physical Review D},
  volume  = {2},
  pages   = {2161--2186},
  year    = {1970},
  doi     = {10.1103/PhysRevD.2.2161}
}

@book{Hall2015,
  author    = {Brian C. Hall},
  title     = {Lie Groups, Lie Algebras, and Representations: An Elementary Introduction},
  edition   = {2nd},
  series    = {Graduate Texts in Mathematics},
  number    = {222},
  publisher = {Springer},
  address   = {Cham},
  year      = {2015}
}

@book{Higham2008,
  author    = {Nicholas J. Higham},
  title     = {Functions of Matrices: Theory and Computation},
  publisher = {SIAM},
  address   = {Philadelphia},
  year      = {2008}
}

@book{SakuraiNapolitano2020,
  author    = {J. J. Sakurai and Jim Napolitano},
  title     = {Modern Quantum Mechanics},
  edition   = {3rd},
  publisher = {Cambridge University Press},
  address   = {Cambridge},
  year      = {2020}
}

@book{GerryKnight2005,
  author    = {Christopher C. Gerry and Peter L. Knight},
  title     = {Introductory Quantum Optics},
  publisher = {Cambridge University Press},
  address   = {Cambridge},
  year      = {2005}
}

@article{WeiNorman1963,
  author  = {James Wei and Edward Norman},
  title   = {Lie Algebraic Solution of Linear Differential Equations},
  journal = {Journal of Mathematical Physics},
  volume  = {4},
  pages   = {575--581},
  year    = {1963},
  doi     = {10.1063/1.1703993}
}

@incollection{Schwinger1965,
  author    = {Julian Schwinger},
  title     = {On Angular Momentum},
  booktitle = {Quantum Theory of Angular Momentum},
  editor    = {L. C. Biedenharn and H. Van Dam},
  publisher = {Academic Press},
  address   = {New York},
  year      = {1965}
}

@article{Yurke1986,
  author  = {Bernard Yurke and Samuel L. McCall and John R. Klauder},
  title   = {{SU}(2) and {SU}(1,1) Interferometers},
  journal = {Physical Review A},
  volume  = {33},
  pages   = {4033--4054},
  year    = {1986},
  doi     = {10.1103/PhysRevA.33.4033}
}

@article{Campos1989,
  author  = {Richard A. Campos and Bahaa E. A. Saleh and Malvin C. Teich},
  title   = {Quantum-Mechanical Lossless Beam Splitter: {SU}(2) Symmetry and
             Photon Statistics},
  journal = {Physical Review A},
  volume  = {40},
  pages   = {1371--1384},
  year    = {1989},
  doi     = {10.1103/PhysRevA.40.1371}
}

@book{Perelomov1986,
  author    = {Askold Perelomov},
  title     = {Generalized Coherent States and Their Applications},
  publisher = {Springer},
  address   = {Berlin},
  year      = {1986}
}

@article{LoudonKnight1987,
  author  = {Rodney Loudon and Peter L. Knight},
  title   = {Squeezed Light},
  journal = {Journal of Modern Optics},
  volume  = {34},
  pages   = {709--759},
  year    = {1987}
}

@book{GradshteynRyzhik2007,
  author    = {I. S. Gradshteyn and I. M. Ryzhik},
  title     = {Table of Integrals, Series, and Products},
  edition   = {7th},
  note      = {Edited by A. Jeffrey and D. Zwillinger},
  publisher = {Academic Press},
  address   = {Amsterdam},
  year      = {2007}
}

@article{CahillGlauber1969,
  author  = {K. E. Cahill and R. J. Glauber},
  title   = {Ordered Expansions in Boson Amplitude Operators},
  journal = {Physical Review},
  volume  = {177},
  pages   = {1857--1881},
  year    = {1969},
  doi     = {10.1103/PhysRev.177.1857}
}

@article{Mufti1993,
  author  = {A. Mufti and H. A. Schmitt and M. Sargent III},
  title   = {Finite-Dimensional Matrix Representations as Calculational Tools
             in Quantum Optics},
  journal = {American Journal of Physics},
  volume  = {61},
  number  = {8},
  pages   = {729--733},
  year    = {1993}
}

@book{Gilmore1974,
  author    = {Robert Gilmore},
  title     = {Lie Groups, Lie Algebras, and Some of Their Applications},
  publisher = {Wiley},
  address   = {New York},
  year      = {1974}
}

@book{KlauderSudarshan1968,
  author    = {John R. Klauder and E. C. G. Sudarshan},
  title     = {Fundamentals of Quantum Optics},
  publisher = {W. A. Benjamin},
  address   = {New York},
  year      = {1968}
}

@article{FanZaidiKlauder1987,
  author  = {Fan, {Hong-yi} and Zaidi, H. R. and Klauder, John R.},
  title   = {New Approach for Calculating the Normally Ordered Form of
             Squeeze Operators},
  journal = {Physical Review D},
  volume  = {35},
  number  = {6},
  pages   = {1831--1834},
  year    = {1987},
  doi     = {10.1103/PhysRevD.35.1831}
}

@article{Fan2003,
  author  = {Fan, {Hong-yi}},
  title   = {Operator Ordering in Quantum Optics Theory and the Development
             of {D}irac's Symbolic Method},
  journal = {Journal of Optics B: Quantum and Semiclassical Optics},
  volume  = {5},
  pages   = {R147--R163},
  year    = {2003}
}

@article{FanLuFan2006,
  author  = {Fan, {Hong-yi} and Lu, {Hai-liang} and Fan, Yue},
  title   = {{N}ewton--{L}eibniz Integration for Ket--Bra Operators in
             Quantum Mechanics and Derivation of Entangled State
             Representations},
  journal = {Annals of Physics},
  volume  = {321},
  pages   = {480--494},
  year    = {2006},
  doi     = {10.1016/j.aop.2005.09.011}
}

@article{Wunsche1999,
  author  = {Alfred W{\"u}nsche},
  title   = {About Integration within Ordered Products in Quantum Optics},
  journal = {Journal of Optics B: Quantum and Semiclassical Optics},
  volume  = {1},
  number  = {3},
  pages   = {R11--R21},
  year    = {1999}
}

@article{Diosi2018,
  author  = {Lajos Di{\'o}si},
  title   = {Normal Ordering the Squeeze Operator by Generalized {W}ick
             Theorem},
  journal = {Journal of Russian Laser Research},
  volume  = {39},
  pages   = {349--352},
  year    = {2018},
  doi     = {10.1007/s10946-018-9728-y}
}

@article{VogelRisken1989,
  author  = {K. Vogel and H. Risken},
  title   = {Determination of Quasiprobability Distributions in Terms of
             Probability Distributions for the Rotated Quadrature Phase},
  journal = {Physical Review A},
  volume  = {40},
  pages   = {2847},
  year    = {1989},
  doi     = {10.1103/PhysRevA.40.2847}
}

@article{LvovskyRaymer2009,
  author  = {A. I. Lvovsky and M. G. Raymer},
  title   = {Continuous-Variable Optical Quantum-State Tomography},
  journal = {Reviews of Modern Physics},
  volume  = {81},
  pages   = {299--332},
  year    = {2009},
  doi     = {10.1103/RevModPhys.81.299}
}

@article{Namias1980,
  author  = {V. Namias},
  title   = {The Fractional Order {F}ourier Transform and its Application to
             Quantum Mechanics},
  journal = {Journal of the Institute of Mathematics and its Applications},
  volume  = {25},
  number  = {3},
  pages   = {241--265},
  year    = {1980}
}

@book{Ballentine1998,
  author    = {Leslie E. Ballentine},
  title     = {Quantum Mechanics: A Modern Development},
  publisher = {World Scientific},
  address   = {Singapore},
  year      = {1998}
}

@article{Campos1998,
  author  = {Richard A. Campos},
  title   = {Correlation Coefficient for Incompatible Observables of the
             Quantum Harmonic Oscillator},
  journal = {American Journal of Physics},
  volume  = {66},
  number  = {8},
  pages   = {712--718},
  year    = {1998}
}

@article{Case2008,
  author  = {William B. Case},
  title   = {{W}igner Functions and {W}eyl Transforms for Pedestrians},
  journal = {American Journal of Physics},
  volume  = {76},
  number  = {10},
  pages   = {937--946},
  year    = {2008}
}

@article{deLaMadrid2005,
  author  = {Rafael de la Madrid},
  title   = {The Role of the Rigged {H}ilbert Space in Quantum Mechanics},
  journal = {European Journal of Physics},
  volume  = {26},
  number  = {2},
  pages   = {287},
  year    = {2005}
}

@book{Dragoman2004,
  author    = {Daniela Dragoman and Mircea Dragoman},
  title     = {Quantum-Classical Analogies},
  series    = {The Frontiers Collection},
  publisher = {Springer},
  address   = {Berlin, Heidelberg},
  year      = {2004}
}

@book{Feller1971,
  author    = {William Feller},
  title     = {An Introduction to Probability Theory and Its Applications},
  volume    = {II},
  edition   = {2nd},
  publisher = {John Wiley \& Sons},
  address   = {New York},
  year      = {1971}
}

@book{RieszNagy1990,
  author    = {Frigyes Riesz and B{\'e}la Sz.-Nagy},
  title     = {Functional Analysis},
  publisher = {Dover Publications},
  address   = {New York},
  year      = {1990}
}

@article{Gillespie1983,
  author  = {Daniel T. Gillespie},
  title   = {A Theorem for Physicists in the Theory of Random Variables},
  journal = {American Journal of Physics},
  volume  = {51},
  number  = {6},
  pages   = {520--533},
  year    = {1983}
}

@book{HornJohnson1985,
  author    = {Roger A. Horn and Charles R. Johnson},
  title     = {Matrix Analysis},
  publisher = {Cambridge University Press},
  address   = {Cambridge},
  year      = {1985}
}

@misc{Mathematica2022,
  author       = {{Wolfram Research, Inc.}},
  title        = {Mathematica, Version 13.2},
  howpublished = {Champaign, IL},
  year         = {2022}
}

@book{Jordan1997,
  author    = {Thomas F. Jordan},
  title     = {Linear Operators for Quantum Mechanics},
  publisher = {Dover Publications},
  address   = {Mineola, New York},
  year      = {1997}
}

@incollection{KronzLupher2021,
  author    = {Fred Kronz and Tracy Lupher},
  title     = {Quantum Theory and Mathematical Rigor},
  booktitle = {The Stanford Encyclopedia of Philosophy},
  note      = {Edited by E. N. Zalta, Winter 2021 edition},
  publisher = {Metaphysics Research Lab, Stanford University},
  year      = {2021}
}

@article{LevyLeblond1986,
  author  = {Jean-Marc L{\'e}vy-Leblond},
  title   = {Correlation of Quantum Properties and the Generalized
             {H}eisenberg Inequality},
  journal = {American Journal of Physics},
  volume  = {54},
  number  = {2},
  pages   = {135--136},
  year    = {1986}
}

@book{PapoulisPillai2002,
  author    = {Athanasios Papoulis and S. Unnikrishna Pillai},
  title     = {Probability, Random Variables, and Stochastic Processes},
  edition   = {4th},
  publisher = {McGraw-Hill},
  address   = {New York},
  year      = {2002}
}

@article{PaveriFontana1991,
  author  = {S. L. Paveri-Fontana},
  title   = {A Note on the Random Variable Transformation Theorem},
  journal = {American Journal of Physics},
  volume  = {59},
  number  = {9},
  pages   = {854},
  year    = {1991}
}

@article{Ramshaw1985,
  author  = {John D. Ramshaw},
  title   = {Probability Densities and the Random Variable Transformation
             Theorem},
  journal = {American Journal of Physics},
  volume  = {53},
  number  = {2},
  pages   = {178--179},
  year    = {1985}
}

@book{Sakurai1994,
  author    = {J. J. Sakurai},
  title     = {Modern Quantum Mechanics},
  edition   = {Revised},
  publisher = {Addison-Wesley},
  address   = {Reading, MA},
  year      = {1994}
}

@book{Taboga2017,
  author    = {Marco Taboga},
  title     = {Lectures on Probability Theory and Mathematical Statistics},
  edition   = {3rd},
  publisher = {CreateSpace Independent Publishing Platform},
  year      = {2017}
}

@book{vonNeumann2018,
  author    = {John von Neumann},
  title     = {Mathematical Foundations of Quantum Mechanics},
  note      = {New edition},
  publisher = {Princeton University Press},
  address   = {Princeton},
  year      = {2018}
}

@book{GalindoPascual1990,
  author    = {Alberto Galindo and Pedro Pascual},
  title     = {Quantum Mechanics {I}},
  series    = {Texts and Monographs in Physics},
  publisher = {Springer},
  address   = {Berlin, Heidelberg},
  year      = {1990}
}

@article{XuEtAl2021,
  author  = {Ye-Jun Xu and Xiu-Chun Ding and Ji-Zhu Peng and Shu-Dong Fang},
  title   = {Simple Derivation of the Explicit Forms of Quantum-Mechanical
             Fundamental Representations},
  journal = {American Journal of Physics},
  volume  = {89},
  number  = {5},
  pages   = {535--537},
  year    = {2021}
}

@misc{WeissteinDelta,
  author       = {Eric W. Weisstein},
  title        = {Delta Function},
  howpublished = {From MathWorld---A Wolfram Web Resource},
  url          = {https://mathworld.wolfram.com/DeltaFunction.html},
  year         = {online}
}

@misc{WeissteinHeaviside,
  author       = {Eric W. Weisstein},
  title        = {Heaviside Step Function},
  howpublished = {From MathWorld---A Wolfram Web Resource},
  url          = {https://mathworld.wolfram.com/HeavisideStepFunction.html},
  year         = {online}
}

@misc{WeissteinIncBeta,
  author       = {Eric W. Weisstein},
  title        = {Incomplete Beta Function},
  howpublished = {From MathWorld---A Wolfram Web Resource},
  url          = {https://mathworld.wolfram.com/IncompleteBetaFunction.html},
  year         = {online}
}

@misc{WeissteinK0,
  author       = {Eric W. Weisstein},
  title        = {Modified {B}essel Function of the Second Kind},
  howpublished = {From MathWorld---A Wolfram Web Resource},
  url          = {https://mathworld.wolfram.com/ModifiedBesselFunctionoftheSecondKind.html},
  year         = {online}
}

@book{Messiah1961,
  author    = {Albert Messiah},
  title     = {Quantum Mechanics},
  volume    = {I},
  publisher = {North-Holland},
  address   = {Amsterdam},
  year      = {1961}
}

@article{Kirkwood1933,
  author  = {John G. Kirkwood},
  title   = {Quantum Statistics of Almost Classical Assemblies},
  journal = {Physical Review},
  volume  = {44},
  pages   = {31--37},
  year    = {1933},
  doi     = {10.1103/PhysRev.44.31}
}

@article{Dirac1945,
  author  = {P. A. M. Dirac},
  title   = {On the Analogy between Classical and Quantum Mechanics},
  journal = {Reviews of Modern Physics},
  volume  = {17},
  pages   = {195--199},
  year    = {1945},
  doi     = {10.1103/RevModPhys.17.195}
}

@article{MargenauHill1961,
  author  = {Henry Margenau and Robert Nyden Hill},
  title   = {Correlation between Measurements in Quantum Theory},
  journal = {Progress of Theoretical Physics},
  volume  = {26},
  pages   = {722},
  year    = {1961},
  doi     = {10.1143/PTP.26.722}
}

@article{Wigner1932,
  author  = {E. Wigner},
  title   = {On the Quantum Correction for Thermodynamic Equilibrium},
  journal = {Physical Review},
  volume  = {40},
  pages   = {749--759},
  year    = {1932},
  doi     = {10.1103/PhysRev.40.749}
}

@article{Weyl1927,
  author  = {Hermann Weyl},
  title   = {Quantenmechanik und {G}ruppentheorie},
  journal = {Zeitschrift f{\"u}r Physik},
  volume  = {46},
  pages   = {1--46},
  year    = {1927}
}

@article{HilleryEtAl1984,
  author  = {M. Hillery and R. F. O'Connell and M. O. Scully and E. P. Wigner},
  title   = {Distribution Functions in Physics: Fundamentals},
  journal = {Physics Reports},
  volume  = {106},
  number  = {3},
  pages   = {121--167},
  year    = {1984},
  doi     = {10.1016/0370-1573(84)90160-1}
}

@article{Royer1977,
  author  = {Antoine Royer},
  title   = {{W}igner Function as the Expectation Value of a Parity Operator},
  journal = {Physical Review A},
  volume  = {15},
  number  = {2},
  pages   = {449--450},
  year    = {1977},
  doi     = {10.1103/PhysRevA.15.449}
}

@article{Fano1957,
  author  = {U. Fano},
  title   = {Description of States in Quantum Mechanics by Density Matrix and
             Operator Techniques},
  journal = {Reviews of Modern Physics},
  volume  = {29},
  number  = {1},
  pages   = {74--93},
  year    = {1957},
  doi     = {10.1103/RevModPhys.29.74}
}

@book{Schleich2001,
  author    = {Wolfgang P. Schleich},
  title     = {Quantum Optics in Phase Space},
  publisher = {Wiley-VCH},
  address   = {Berlin},
  year      = {2001}
}

@article{Schrodinger1926,
  author  = {Erwin Schr{\"o}dinger},
  title   = {Der stetige {\"U}bergang von der Mikro- zur Makromechanik},
  journal = {Die Naturwissenschaften},
  volume  = {14},
  pages   = {664--666},
  year    = {1926},
  doi     = {10.1007/BF01507634}
}

@article{Sudarshan1963,
  author  = {E. C. G. Sudarshan},
  title   = {Equivalence of Semiclassical and Quantum Mechanical Descriptions
             of Statistical Light Beams},
  journal = {Physical Review Letters},
  volume  = {10},
  pages   = {277--279},
  year    = {1963},
  doi     = {10.1103/PhysRevLett.10.277}
}

@article{Bargmann1961,
  author  = {V. Bargmann},
  title   = {On a {H}ilbert Space of Analytic Functions and an Associated
             Integral Transform. {P}art {I}},
  journal = {Communications on Pure and Applied Mathematics},
  volume  = {14},
  pages   = {187--214},
  year    = {1961},
  doi     = {10.1002/cpa.3160140303}
}

@article{Husimi1940,
  author  = {K{\^o}di Husimi},
  title   = {Some Formal Properties of the Density Matrix},
  journal = {Proceedings of the Physico-Mathematical Society of Japan, 3rd
             Series},
  volume  = {22},
  pages   = {264--314},
  year    = {1940},
  doi     = {10.11429/ppmsj1919.22.4_264}
}

@book{KlauderSkagerstam1985,
  author    = {John R. Klauder and Bo-Sture Skagerstam},
  title     = {Coherent States: Applications in Physics and Mathematical
               Physics},
  publisher = {World Scientific},
  address   = {Singapore},
  year      = {1985}
}

@article{ZhangFengGilmore1990,
  author  = {Wei-Min Zhang and Da Hsuan Feng and Robert Gilmore},
  title   = {Coherent States: Theory and Some Applications},
  journal = {Reviews of Modern Physics},
  volume  = {62},
  pages   = {867--927},
  year    = {1990},
  doi     = {10.1103/RevModPhys.62.867}
}

@article{Glauber1963coherence,
  author  = {Roy J. Glauber},
  title   = {The Quantum Theory of Optical Coherence},
  journal = {Physical Review},
  volume  = {130},
  pages   = {2529--2539},
  year    = {1963},
  doi     = {10.1103/PhysRev.130.2529}
}

@article{Mehta1967,
  author  = {C. L. Mehta},
  title   = {Diagonal Coherent-State Representation of Quantum Operators},
  journal = {Physical Review Letters},
  volume  = {18},
  pages   = {752--754},
  year    = {1967},
  doi     = {10.1103/PhysRevLett.18.752}
}

@article{Cahill1965,
  author  = {K. E. Cahill},
  title   = {Coherent-State Representations for the Photon Density Operator},
  journal = {Physical Review},
  volume  = {138},
  pages   = {B1566--B1576},
  year    = {1965},
  doi     = {10.1103/PhysRev.138.B1566}
}

@article{TitulaerGlauber1965,
  author  = {U. M. Titulaer and R. J. Glauber},
  title   = {Correlation Functions for Coherent Fields},
  journal = {Physical Review},
  volume  = {140},
  pages   = {B676--B682},
  year    = {1965},
  doi     = {10.1103/PhysRev.140.B676}
}

@article{Mandel1979,
  author  = {L. Mandel},
  title   = {Sub-{P}oissonian Photon Statistics in Resonance Fluorescence},
  journal = {Optics Letters},
  volume  = {4},
  pages   = {205},
  year    = {1979},
  doi     = {10.1364/OL.4.000205}
}

@book{Hatfield1992,
  author    = {Brian Hatfield},
  title     = {Quantum Field Theory of Point Particles and Strings},
  series    = {Frontiers in Physics},
  volume    = {75},
  publisher = {Addison-Wesley},
  address   = {Redwood City, CA},
  year      = {1992},
  note      = {Reprinted by Westview Press, Boulder, CO}
}

@article{HongOuMandel1987,
  author  = {C. K. Hong and Z. Y. Ou and L. Mandel},
  title   = {Measurement of Subpicosecond Time Intervals between Two Photons
             by Interference},
  journal = {Physical Review Letters},
  volume  = {59},
  pages   = {2044--2046},
  year    = {1987},
  doi     = {10.1103/PhysRevLett.59.2044}
}

@article{Reck1994,
  author  = {Michael Reck and Anton Zeilinger and Herbert J. Bernstein and
             Philip Bertani},
  title   = {Experimental Realization of Any Discrete Unitary Operator},
  journal = {Physical Review Letters},
  volume  = {73},
  pages   = {58--61},
  year    = {1994},
  doi     = {10.1103/PhysRevLett.73.58}
}

@article{GerlachStern1922,
  author  = {Walther Gerlach and Otto Stern},
  title   = {Der experimentelle {N}achweis der {R}ichtungsquantelung im
             {M}agnetfeld},
  journal = {Zeitschrift f{\"u}r Physik},
  volume  = {9},
  pages   = {349--352},
  year    = {1922},
  doi     = {10.1007/BF01326983}
}

@article{DaviesLewis1970,
  author  = {E. B. Davies and J. T. Lewis},
  title   = {An Operational Approach to Quantum Probability},
  journal = {Communications in Mathematical Physics},
  volume  = {17},
  pages   = {239--260},
  year    = {1970},
  doi     = {10.1007/BF01647093}
}

@book{Peres1993,
  author    = {Asher Peres},
  title     = {Quantum Theory: Concepts and Methods},
  series    = {Fundamental Theories of Physics},
  volume    = {72},
  publisher = {Kluwer Academic Publishers},
  address   = {Dordrecht},
  year      = {1993}
}

@book{NielsenChuang2000,
  author    = {Michael A. Nielsen and Isaac L. Chuang},
  title     = {Quantum Computation and Quantum Information},
  publisher = {Cambridge University Press},
  address   = {Cambridge},
  year      = {2000}
}

@book{Shankar1994,
  author    = {Ramamurti Shankar},
  title     = {Principles of Quantum Mechanics},
  edition   = {2nd},
  publisher = {Springer},
  address   = {New York},
  year      = {1994},
  doi       = {10.1007/978-1-4757-0576-8}
}

@book{Gamow1966,
  author    = {George Gamow},
  title     = {Thirty Years that Shook Physics: The Story of Quantum Theory},
  publisher = {Doubleday},
  address   = {Garden City, NY},
  year      = {1966},
  note      = {Reprinted by Dover, New York, 1985}
}

@book{Shilov1977,
  author    = {Georgi E. Shilov},
  title     = {Linear Algebra},
  note      = {Revised English edition, translated and edited by Richard
               A. Silverman},
  publisher = {Dover},
  address   = {New York},
  year      = {1977}
}

@book{Halmos1974,
  author    = {Paul R. Halmos},
  title     = {Finite-Dimensional Vector Spaces},
  edition   = {2nd},
  series    = {Undergraduate Texts in Mathematics},
  publisher = {Springer},
  address   = {New York},
  year      = {1974},
  note      = {Reprint of the 1958 Van Nostrand edition},
  doi       = {10.1007/978-1-4612-6387-6}
}

@article{Dirac1939,
  author  = {Paul A. M. Dirac},
  title   = {A new notation for quantum mechanics},
  journal = {Mathematical Proceedings of the Cambridge Philosophical Society},
  volume  = {35},
  pages   = {416--418},
  year    = {1939},
  doi     = {10.1017/S0305004100021162}
}

@article{Rodrigues1840,
  author  = {Olinde Rodrigues},
  title   = {Des lois g{\'e}om{\'e}triques qui r{\'e}gissent les
             d{\'e}placements d'un syst{\`e}me solide dans l'espace, et de la
             variation des coordonn{\'e}es provenant de ces d{\'e}placements
             consid{\'e}r{\'e}s ind{\'e}pendamment des causes qui peuvent les
             produire},
  journal = {Journal de Math{\'e}matiques Pures et Appliqu{\'e}es},
  volume  = {5},
  pages   = {380--440},
  year    = {1840}
}

@article{Schmidt1907,
  author  = {Erhard Schmidt},
  title   = {Zur {T}heorie der linearen und nichtlinearen
             {I}ntegralgleichungen. {I}. {T}eil: {E}ntwicklung
             willk{\"u}rlicher {F}unktionen nach {S}ystemen vorgeschriebener},
  journal = {Mathematische Annalen},
  volume  = {63},
  pages   = {433--476},
  year    = {1907}
}

@book{Heisenberg1971,
  author    = {Werner Heisenberg},
  title     = {Physics and Beyond: Encounters and Conversations},
  note      = {Translated by Arnold J. Pomerans},
  publisher = {Harper \& Row},
  address   = {New York},
  year      = {1971}
}

@book{HornJohnson1991,
  author    = {Roger A. Horn and Charles R. Johnson},
  title     = {Topics in Matrix Analysis},
  publisher = {Cambridge University Press},
  address   = {Cambridge},
  year      = {1991}
}

@book{Kolmogorov1933,
  author    = {Andrei N. Kolmogorov},
  title     = {Grundbegriffe der {W}ahrscheinlichkeitsrechnung},
  series    = {Ergebnisse der Mathematik und ihrer Grenzgebiete},
  volume    = {2},
  publisher = {Springer},
  address   = {Berlin},
  year      = {1933},
  doi       = {10.1007/978-3-642-49888-6},
  note      = {English translation: \emph{Foundations of the Theory of
               Probability}, Chelsea, New York, 1956}
}

@article{Bayes1763,
  author  = {Thomas Bayes and Richard Price},
  title   = {An Essay towards Solving a Problem in the Doctrine of Chances},
  journal = {Philosophical Transactions of the Royal Society of London},
  volume  = {53},
  pages   = {370--418},
  year    = {1763},
  doi     = {10.1098/rstl.1763.0053}
}

@book{Feller1968,
  author    = {William Feller},
  title     = {An Introduction to Probability Theory and Its Applications},
  volume    = {I},
  edition   = {3rd},
  publisher = {John Wiley \& Sons},
  address   = {New York},
  year      = {1968}
}

\end{document}